\documentclass[preprint,11pt]{elsarticle}
\usepackage[utf8]{inputenc}
\usepackage[T1]{fontenc}
\usepackage[letterpaper,margin=1in]{geometry}
\usepackage{amsmath,amssymb}
\usepackage{graphicx}
\usepackage{booktabs}
\usepackage{array}
\usepackage{longtable}
\usepackage{textcomp}
\usepackage{url}
\usepackage{xurl}
\usepackage{placeins}
\usepackage{rotating}
\usepackage{needspace}
\usepackage{setspace}
\usepackage{afterpage}
\usepackage{hyperref}
\hypersetup{hidelinks,pdftitle={Recent adaptive designs that change the dose or the intervention during the trial: what they do and how they compare},pdfauthor={Ante Bing}}
\biboptions{numbers,sort&compress}
\usepackage{etoolbox}
\usepackage{indentfirst}
\makeatletter
\long\def\@makecaption#1#2{\vskip\abovecaptionskip\footnotesize #1: #2\par\vskip\belowcaptionskip}
\def\LT@makecaption#1#2#3{\LT@mcol\LT@cols c{\hbox to\z@{\hss\parbox[t]\LTcapwidth{%
  #1{#2: }#3\endgraf\vskip\baselineskip}\hss}}}
\makeatother
\AtBeginEnvironment{table}{\setstretch{1}}
\AtBeginEnvironment{sidewaystable}{\setstretch{1}}
\AtBeginEnvironment{longtable}{\singlespacing}

\makeatletter
\def\ps@pprintTitle{\let\@oddhead\@empty\let\@evenhead\@empty
  \def\@oddfoot{\reset@font\hfil\thepage\hfil}\let\@evenfoot\@oddfoot}
\makeatother
\makeatletter\newcommand{\sidenote}{\@setfontsize\sidenote{7}{8}}\makeatother
\begin{document}

\begin{frontmatter}

\title{Recent adaptive designs that change the dose or the intervention during the trial: what they do and how they compare}

\author[a]{Ante Bing\corref{cor1}}
\ead{abing@bu.edu}
\cortext[cor1]{Corresponding author.}
\address[a]{Department of Mathematics and Statistics, Boston University}

\begin{abstract}
\setlength{\parindent}{0pt}%
\textbf{Background:} An adaptive design specifies in advance how a trial may change as its data accumulate.
New designs that change the dose or the components of an intervention are evaluated in scenarios chosen by their authors.
We review 14 such designs and compare with fixed designs the eight that fit our simulated trials.

\textbf{Methods:} We simulated 35 kinds of trial of one drug, two drugs or health centers.
An adaptive design was better if it met common limits on false selection (selection when no goal exists), safety and duration, and selected a correct dose, pair or package more often than every eligible fixed design, beyond simulation and tuning uncertainty.

\textbf{Results:} With one drug, an adaptive design was better in two of 23 kinds of trial: our adaptation of the Learn-As-you-GO (LAGO) design in both, and the continual design in one.
Neither result held at two other starting doses.
With two drugs, the design of Jim\'enez and Tighiouart was better in two of six kinds, one of them only narrowly, and that of Willard et al.\ in one.
With centers, a standard adaptive design that gives all later centers one package chosen after the first stage was better in two of six kinds if outcomes did not drift.
A LAGO design was also better in one.

\textbf{Conclusions:} An adaptive design was better in seven of the 35 kinds.
We recommend a fixed design unless simulating the planned trial shows an adaptive design to be better.
\end{abstract}


\end{frontmatter}

\section{Introduction}\label{sec:intro}

An adaptive design specifies, before a trial starts, how the trial may be changed while it runs in response to the data collected so far \citep{pallmann2018adaptive}.
Adaptive designs are increasingly used \citep{hatfield2016adaptive,bothwell2018adaptive}, and new designs continue to be proposed, so trialists need to know which to use.
Our search found 46 methods first published in 2021 or later that change the dose of a drug, and others that change the components of an intervention (Section~\ref{sec:methods-search}).
Most of these designs are not yet widely used and have rarely been compared with each other.
From these and the other included methods, we chose the 14 designs in Table~\ref{tab:designs}, and Supplementary Table~\ref{tab:S_methods_full} gives an advantage and a disadvantage of each.

The authors of each design chose its target, comparators, scenarios and error control, so published results cannot be compared directly.
The stochastic approximation design of \citet{xu2022dose} aims at the maximum tolerated dose, the dose whose probability of a dose-limiting toxicity (a prespecified severe side effect) is closest to a target, and its comparators included the 3+3 design \citep{storer1989design}.
The quasi-likelihood design of \citet{tian2024bayesian} aims at two doses, one of them the minimum effective dose, and its comparators included \mbox{MCP-Mod} \citep{bretz2005combining,pinheiro2014model}, a standard method for dose-ranging trials.
In the simulations of \citet{jimenez2022combining}, the efficacy test of their design for two drugs had a type I error from 0.07 to about 0.5 in eight scenarios without benefit over standard care.
The authors do not report choosing the test's cutoff to control this error.
Earlier reviews \citep{robertson2023response,beneltriki2024adaptive} do not compare designs published since 2021 in common simulated trials.

To help trialists choose a design by the planned features of their trial, we compare these designs in common simulated trials.
A design chooses a dose or a pair of doses in our phase II trials of one or two drugs, and a package of coaching for birth attendants in our trials of health centers.
We compared eight of the described designs with the fixed design, which gives its doses, pairs or packages equally often and selects one at the end, and with variants of it (Section~\ref{sec:methods-sim}).
We judged every design against one common goal, the lowest safe dose or pair, or the cheapest package, that reaches a prespecified outcome probability.
A kind of trial is one set of planned features, such as the number of patients.
In each kind, we tuned every design, as far as its cutoff allowed, to the same limit on false selection, the probability of selecting a dose, pair or package when no goal exists.
A design was eligible when it met common limits on false selection, safety and duration.
An eligible adaptive design was better when it selected a correct dose, pair or package more often than every eligible fixed design, beyond simulation and tuning uncertainty.

\section{Methods}\label{sec:methods}

\subsection{Finding and choosing the designs}\label{sec:methods-search}

On December 3, 2026, we searched PubMed and Europe PMC for English papers that propose an adaptive design for human trials, or a method to analyze adaptive trials, and evaluate it by simulation or proof.
We included only methods first published in 2021 or later (Supplementary Section~\ref{sec:S_search}).
The 207 included papers present 203 methods, of which 46 change the dose.
Among those whose first paper had at most 10 citations, we chose, partly by judgment, eight designs for one drug or vaccine and two for two drugs (Supplementary Section~\ref{sec:S_search-choice}).
We also chose both included methods that change the components of an intervention, the design of Kaplan and Murray \citep{kaplan2020batch} and the \mbox{Learn-As-you-GO} (LAGO) design \citep{nevo2021analysis,bing2023learnasyougo}, without the citation limit, which the first LAGO paper exceeds.
By judgment, we added the designs of Heath et al.\ \citep{heath2020a} and Kotecha et al.\ \citep{kotecha2024uncertainty}, which change the randomization among fixed combinations.
These choices give 14 designs in all (Table~\ref{tab:designs}).

\begin{sidewaystable}
\centering
\caption{The 14 published adaptive designs chosen in Section~\ref{sec:methods-search}, with what they change during the trial}
\label{tab:designs}
\scriptsize
\setlength{\tabcolsep}{5pt}
\renewcommand{\arraystretch}{1.1}
\begin{tabular}{@{}>{\raggedright\arraybackslash}p{0.20\linewidth}>{\raggedright\arraybackslash}p{0.36\linewidth}>{\raggedright\arraybackslash}p{0.20\linewidth}>{\raggedright\arraybackslash}p{0.06\linewidth}>{\raggedright\arraybackslash}p{0.09\linewidth}@{}}
\toprule
Design & What changes, and when & Proof, or cutoff set by simulation & Code\textsuperscript{a} & Compared\textsuperscript{a} \\
\midrule
\multicolumn{5}{@{}l}{\emph{One drug or vaccine}}\\
Design of Lee \citep{lee2023flexible} & Next dose at a low posterior quantile of the maximum tolerated dose\textsuperscript{b}, per patient or cohort & Posterior consistency, stated as a theorem\textsuperscript{b} & No & No \\
Continual and three-stage designs \citep{benest2022mathematical} & Doses drawn with probability increasing in predicted utility\textsuperscript{c}, per patient in the continual design and after the first and the second third of the patients in the three-stage design & None & Yes & Both \\
Stochastic approximation design \citep{xu2022dose} & Per cohort, one level up, then after a dose-limiting toxicity at most one level toward the estimated maximum tolerated dose\textsuperscript{b,d} & Coherence stated, with no proof in the main text. Convergence stated, not proved\textsuperscript{d} & Yes & Yes\textsuperscript{d} \\
Correlated Beta design \citep{benest2022correlated} & After each cohort, the dose of highest utility\textsuperscript{c} in a separate posterior draw per patient & None & Yes & Yes \\
PKIDS design \citep{lu2024bayesian} & Per cohort, dose and schedule set from response, toxicity and drug exposure & None & Yes & No \\
Pharmacometrics-enabled design \citep{yuan2024pharmacometrics} & Dose per cohort in phase I, then randomization\textsuperscript{c} among doses that meet toxicity and response cutoffs & None & No & No \\
Quasi-likelihood design \citep{tian2024bayesian} & At each interim analysis, doses dropped and randomization\textsuperscript{c} changed & Cutoff set by simulation\textsuperscript{e} & Yes & Yes \\
Design of Fayette et al. \citep{fayette2023robust} & Once, compound D-optimal doses\textsuperscript{f} and visit times for the second stage (half of the patients in the authors' simulations) & None & Not stated & No \\
\midrule
\multicolumn{5}{@{}l}{\emph{Two drugs}}\\
Design of Jim\'enez and Tighiouart \citep{jimenez2022combining} & Per cohort, continuous doses by toxicity, then by response along the estimated maximum tolerated dose curve\textsuperscript{b} & None & Yes & Yes \\
Design of Willard et al. \citep{willard2026bayesian} & After each cohort, a dose pair for each prespecified patient subgroup\textsuperscript{g} & None & Yes & Yes \\
Design of Heath et al. \citep{heath2020a} & At five interim analyses, the randomization among three dose pairs & Cutoff set by simulation\textsuperscript{h} & Yes & Yes\textsuperscript{i} \\
\midrule
\multicolumn{5}{@{}l}{\emph{Components of an intervention}}\\
LAGO design \citep{nevo2021analysis,bing2023learnasyougo} & Per stage, the package that best meets prespecified criteria, here the cheapest estimated to reach a prespecified outcome probability, or a package from a shrinkage rule & Proof that the estimators are consistent and asymptotically normal and that adaptation preserves a test's asymptotic level\textsuperscript{j} & Yes & Yes \\
Design of Kaplan and Murray \citep{kaplan2020batch} & Monthly, eight settings of one patient's spinal cord stimulator\textsuperscript{k}: two kept from the last visit, six chosen from all settings by the patient's daily preferences & None & Yes & No \\
Design of Kotecha et al. \citep{kotecha2024uncertainty} & After every patient, the randomization among combinations of components with two levels each & Proof of convergence of the allocation under one of four rules, and cutoff set by simulation\textsuperscript{l} & Yes & No \\
\bottomrule
\end{tabular}

\vspace{4pt}
\begin{minipage}{\linewidth}
\sidenote
PKIDS stands for pharmacokinetics integrated dose-schedule finding. Column Compared marks the designs simulated in Section~\ref{sec:results}. Supplementary Section~\ref{sec:S_tabnotes1} defines the columns and gives notes a to l.
\end{minipage}
\end{sidewaystable}

\subsection{Simulation study}\label{sec:methods-sim}

The drug trials are phase II trials against placebo, with binary response and toxicity outcomes (Table~\ref{tab:scenarios}).
The center trials are modeled on the BetterBirth trial \citep{semrau2017outcomes,nevo2021analysis,lagotrials}, in which intervention facilities in India received coaching on the World Health Organization Safe Childbirth Checklist.
In our center trials, a package is a number of launch days of on-site coaching and of later coaching visits, and the outcome is whether the mother receives oxytocin after birth.

\begin{table}[htbp]
\centering
\caption{Scenarios of the simulation study. For each scenario, the table gives the shape of the true response or outcome probabilities and the goal, which is the dose, pair or package that the trial aims to select (Section~\ref{sec:methods-sim}). Supplementary Table~\ref{tab:S_scenarios_full} gives the numbered scenarios in full, except Scenarios 7 to 10 for two drugs, whose true response probabilities are given at the end of this table.}
\label{tab:scenarios}
\scriptsize
\setlength{\tabcolsep}{6pt}
\renewcommand{\arraystretch}{0.9}
\begin{tabular}{@{}>{\raggedright\arraybackslash}p{0.13\linewidth}>{\raggedright\arraybackslash}p{0.44\linewidth}>{\raggedright\arraybackslash}p{0.36\linewidth}@{}}
\toprule
Scenario & True response or outcome probability & Goal \\
\midrule
\multicolumn{3}{@{}l}{\emph{One drug against placebo (placebo response probability 0.30 in Scenarios 0 to 7)}}\\
0 & No effect & None \\
1 & Rising & Dose 0.6, the planned starting dose \\
2 & Slowly rising, with dose 1.0 safe & Dose 1.0, the only correct dose \\
3 & Steep, then flat & Dose 0.2 \\
4 & Leveling off & Dose 0.8, true response probability 0.505 \\
5 & Rising, then falling & Dose 0.4 \\
6 & Rising to 0.45 at dose 1.0 & None \\
7 & As Scenario 2, with true toxicity probability above 0.30 at doses 0.8 and 1.0 & None: dose 1.0, the only dose with true response probability of at least 0.50, is unsafe \\
8 & Rising from placebo response probability 0.40, with dose 1.0 safe & Dose 0.4 \\
Random curves & Emax or sigmoid Emax curves. With probability 20\%, the effect is reduced above a random dose & A goal dose in 1,797 of 5,000 curves, with no correct dose in 54 of them (see the note below the table), and no goal dose in 3,203 curves \\
\midrule
\multicolumn{3}{@{}l}{\emph{Two drugs given together}}\\
0 & No effect & None \\
1 & As Scenario 1 for one drug & The planned starting pair (0.6, 0.6) \\
2 & As Scenario 2 for one drug, with no unsafe pair & (0.8, 1.0) \\
3 & As Scenario 3 for one drug & The lowest pair (0.2, 0.2) \\
4 & As Scenario 4 for one drug & (0.8, 0.8) \\
5 & As Scenario 5 for one drug & (0.2, 0.4) \\
6 & As Scenario 6 for one drug & None \\
7 & Only drug 1 raises the response, and drug 2 raises only the toxicity & (0.8, 0.2) \\
8 & The drugs act in synergy & (0.4, 0.6) \\
9 & The drugs act in antagonism at high doses of both & (0.8, 0.2) \\
10 & As Scenario 8, with smaller effects, so that no safe pair reaches 0.50 & None \\
Random surfaces & Emax or sigmoid Emax curves of a combination of the two doses (Supplementary Section~\ref{sec:S_tabnotes2}) & A goal pair in 2,046 of 5,000 surfaces \\
\bottomrule
\end{tabular}

\vspace{4pt}
\begin{minipage}{\linewidth}
\scriptsize
A goal of None means that no safe dose or pair has a true response probability of at least 0.50, or that no package has a true outcome probability of at least 0.60. Emax curves rise and then level off, and sigmoid Emax curves add a steepness parameter. A correct dose or pair is safe and has a true response probability from 0.50 to 0.60. On 54 of the curves with a goal dose, every safe dose that reaches 0.50 has a true response probability above 0.60, so no dose is correct on these curves. Supplementary Section~\ref{sec:S_tabnotes2} gives the full note, with the simulated trials, the designs compared, the numbers of simulated trials and the checks of our programs.
\end{minipage}
\end{table}

\begin{table}[htbp]
\centering
{\raggedright\footnotesize \tablename~\ref{tab:scenarios} (continued)\par}
\vspace{4pt}
\scriptsize
\setlength{\tabcolsep}{6pt}
\renewcommand{\arraystretch}{0.9}
\begin{tabular}{@{}>{\raggedright\arraybackslash}p{0.13\linewidth}>{\raggedright\arraybackslash}p{0.44\linewidth}>{\raggedright\arraybackslash}p{0.36\linewidth}@{}}
\toprule
Scenario & True response or outcome probability & Goal \\
\midrule
\multicolumn{3}{@{}l}{\emph{Center trials (outcome probability 0.25 in control centers)}}\\
0 & No effect & None \\
1 & Half the log odds ratios of launch days and visits estimated from the BetterBirth data & 3.15 launch days and 1 visit \\
1 with full effects & The full estimated log odds ratios & 1.57 launch days and 1 visit \\
2 & As Scenario 1, with the planned starting package of 1 launch day and 1 visit & As Scenario 1 \\
3 & No effect of launch days, log odds ratio 0.06 per visit & 1 launch day and 27.1 visits \\
4 & Outcome probability rising with launch days up to 2.5 days and falling above that & 2.5 launch days and 27.4 visits \\
5 & As Scenario 1, with log odds rising by 0.3 from the first to the last stage & As Scenario 1 \\
6 & As Scenario 1, with four of the 24 intervention centers of the main trial in stage 1 & As Scenario 1 \\
7 & Log odds ratios 0.15 per launch day and 0.005 per visit, highest outcome probability 0.446 & None \\
8 & As Scenario 1, with a negative interaction between launch days and visits & 3.16 launch days and 1 visit \\
9 & As Scenario 1, with each center delivering 60\% to 90\% of each component & 4.22 launch days and 1 visit \\
\bottomrule
\end{tabular}
\end{table}

\begin{table}[htbp]
\centering
{\raggedright\footnotesize \tablename~\ref{tab:scenarios} (continued). True response probabilities of Scenarios 7 to 10 for two drugs\par}
\vspace{4pt}
\scriptsize
\begin{tabular}{@{}lccccc@{\hspace{14pt}}ccccc@{}}
\toprule
 & \multicolumn{5}{c}{Scenario 7: dose of drug 2} & \multicolumn{5}{c}{Scenario 8: dose of drug 2} \\
\cmidrule(lr){2-6}\cmidrule(lr){7-11}
Dose of drug 1 & 0.2 & 0.4 & 0.6 & 0.8 & 1.0 & 0.2 & 0.4 & 0.6 & 0.8 & 1.0 \\
\midrule
0.2 & 0.34 & 0.34 & 0.34 & 0.34 & 0.34 & 0.32 & 0.34 & 0.36 & 0.38 & 0.40 \\
0.4 & 0.39 & 0.39 & 0.39 & 0.39 & 0.39 & 0.34 & 0.42 & 0.55 & 0.58 & 0.60 \\
0.6 & 0.45 & 0.45 & 0.45 & 0.45 & 0.45 & 0.36 & 0.45 & 0.63 & 0.67 & 0.70 \\
0.8 & 0.55 & 0.55 & 0.55 & 0.55 & 0.55 & 0.38 & 0.50 & 0.66 & 0.71 & 0.75 \\
1.0 & 0.60 & 0.60 & 0.60 & 0.60 & 0.60 & 0.40 & 0.55 & 0.70 & 0.75 & 0.79 \\
\midrule
 & \multicolumn{5}{c}{Scenario 9: dose of drug 2} & \multicolumn{5}{c}{Scenario 10: dose of drug 2} \\
\cmidrule(lr){2-6}\cmidrule(lr){7-11}
Dose of drug 1 & 0.2 & 0.4 & 0.6 & 0.8 & 1.0 & 0.2 & 0.4 & 0.6 & 0.8 & 1.0 \\
\midrule
0.2 & 0.36 & 0.39 & 0.42 & 0.44 & 0.46 & 0.31 & 0.31 & 0.32 & 0.33 & 0.33 \\
0.4 & 0.42 & 0.44 & 0.44 & 0.43 & 0.42 & 0.31 & 0.34 & 0.38 & 0.39 & 0.40 \\
0.6 & 0.46 & 0.46 & 0.44 & 0.41 & 0.38 & 0.32 & 0.35 & 0.41 & 0.42 & 0.43 \\
0.8 & 0.55 & 0.50 & 0.45 & 0.40 & 0.35 & 0.33 & 0.37 & 0.42 & 0.43 & 0.45 \\
1.0 & 0.60 & 0.54 & 0.46 & 0.39 & 0.33 & 0.33 & 0.38 & 0.43 & 0.45 & 0.46 \\
\bottomrule
\end{tabular}

\vspace{4pt}
\begin{minipage}{\linewidth}
\scriptsize The placebo response probability is 0.30 in these four scenarios. Scenario 10 is Scenario 8 with smaller effects, so that its highest response probability, at the unsafe pair (1.0, 1.0), is below 0.50.
\end{minipage}
\end{table}

We simulated the eight designs marked in column Compared of Table~\ref{tab:designs} and the standard designs, among them the fixed design (Supplementary Section~\ref{sec:S_tabnotes2}).
For drugs, the goal is the lowest safe dose, or the safe pair of smallest total dose, with a true response probability of at least 0.50.
A dose or pair is safe when its true toxicity probability is at most 0.30, and correct when it is safe and its true response probability is from 0.50 to 0.60.
For centers, the goal is the cheapest package whose true outcome probability is at least 0.60.
A package is correct when its true outcome probability is from 0.60 to 0.65 and its cost is at most 1.10 times that of the goal package.
Correct selection is the proportion of simulated trials that select a correct dose, pair or package, and false selection is the proportion that select any dose, pair or package where no goal exists.

In our trials, the stochastic approximation design aims at the dose with response probability closest to 0.50, which need not be the goal dose.
The design of Heath et al., which we ran as randomization among listed doses, chooses among only three doses.
We changed every other design to aim at the goal, and for drug trials we adapted the LAGO design to stages of patients (Supplementary Section~\ref{sec:S_sim-designs}).

We simulated 23 kinds of trial of one drug, six of two drugs and six of centers, which differ in features known at planning, such as the number of patients and the limit on false selection (Tables~\ref{tab:v3_one} and~\ref{tab:v3_two_centers}).
The main center trial has 32 centers and the larger one twice as many, and both were run at three values of the intracluster correlation, the share of the outcome variance due to centers on the latent logistic scale.

In each kind of trial, every design was tuned anew (Supplementary Section~\ref{sec:S_tuning}).
The cutoff of its final selection was set so that false selection in the tuning scenarios without a goal was as close to the limit as the cutoff allowed.
All designs then ran with the same random numbers, so their differences are paired \citep{morris2019using}.
The primary operating characteristic is correct selection over random curves, surfaces or models of package effects that have a goal (Supplementary Section~\ref{sec:S_sim-measures}).

A design was eligible when its false selection in scenarios held out from tuning was at most the limit plus 0.03 and, in the drug trials, when it also met limits on unsafe doses and trial duration.
An eligible adaptive design was better when its simultaneous 95\% interval for the difference in correct selection lay above 0 against every eligible fixed design.
This interval allows for the number of designs compared and for the variance between repeated tunings.
For one drug, the fixed designs are the fixed design, the same design with one interim analysis that can drop doses, and the same design with the LAGO final rule, which selects the dose as our LAGO design does.
For two drugs, they are the fixed 3 by 3 and 5 by 5 factorials.
For centers, they are the fixed factorial design and the same design with the LAGO final rule, the second only where its shortfall is at most 0.05 above that of the first.
The shortfall is the proportion of trials that select a package below the goal.

Designs were recommended in two steps.
The first step keeps the eligible design with the highest correct selection and every eligible design whose paired 95\% interval for the difference from it lies above $-$0.03.
For centers, this step considers only designs that meet the same limit on shortfall.
The second step keeps an adaptive design only when it was better, and otherwise recommends a fixed design.
We fixed the first step before the runs on random curves, surfaces and center models, but after trials of the numbered scenarios.
After results had been seen, we added the second step, the interval, the comparison with every eligible fixed design and, for centers, the option of a term for each stage in the outcome model, which allows for a drift of the outcome over the stages.
Supplementary Section~\ref{sec:S_methods_r70}, paragraph \emph{Recommendation}, gives the details of both steps.

\section{The designs}\label{sec:designs}

This section describes the simulated designs as their authors proposed them.
Table~\ref{tab:designs} shows what the authors of each design prove and whether they set a cutoff by simulation to control an error probability, and Supplementary Section~\ref{sec:S_methods_r70}, paragraph \emph{Proofs and error control}, gives the details.
Supplementary Section~\ref{sec:S_designs} describes the other designs, and Supplementary Section~\ref{sec:S_tabnotes1} gives our changes to each simulated design.

\subsection{One drug or vaccine}\label{sec:designs-dose}

\citet{benest2022mathematical} proposed two designs for vaccines that aim at the dose of highest model-based utility, which rewards immune response and penalizes side effects.
Both designs draw doses of higher utility with higher probability, the continual design for each patient and the three-stage design for each later third of the patients, after spreading the first third over the doses.
The correlated Beta design \citep{benest2022correlated}, also for vaccines and the dose of highest utility, has no parametric dose-response model.
Each outcome updates the beta distribution of the response probability of every dose, with weight falling with distance from the dose given, and each new patient receives the dose of highest utility in a separate posterior draw.

The stochastic approximation design of \citet{xu2022dose} aims at the maximum tolerated dose.
It raises the dose one level per cohort of three patients until the first dose-limiting toxicity, and then moves it at most one level per cohort toward the estimated maximum tolerated dose.

The quasi-likelihood design of \citet{tian2024bayesian} aims at the minimum effective dose and the dose of highest utility.
At each interim analysis, it drops a dose when the posterior probability of either of two events is above its cutoff: toxicity above that of placebo by more than a set margin, or no response gain over placebo.
It randomizes patients among the remaining doses by the mean of their posterior probabilities of being each target dose.

\subsection{Two drugs}

\citet{heath2020a} planned their design for sedating children with three dose pairs of two sedatives, and it aims at the pair with the highest rate of adequate sedation.
At five interim analyses, it sets the randomization among the pairs by each pair's posterior probability of having the highest rate.
We ran it as randomization among three listed doses or packages, not in trials of two drugs.

The design of \citet{jimenez2022combining}, a phase I--II design for two cytotoxic drugs, aims at a pair on the maximum tolerated dose curve, along which the probability of a dose-limiting toxicity equals the target.
It first estimates this curve from toxicity outcomes, then draws pairs along it in proportion to the estimated response probability, and refits its models after each cohort.

The design of \citet{willard2026bayesian} aims, for each prespecified patient subgroup, at the pair of highest response among pairs within the subgroup's toxicity limit.
After each cohort, it refits Gaussian process models (smooth nonparametric regressions) of response and toxicity.
Each subgroup then receives the pair of largest expected gain in response, weighted by the posterior probability that the pair is within the limit, from an allowed region that grows after each cohort, whatever the toxicity.

\subsection{Components of an intervention}\label{sec:designs-comp}

After each stage, the LAGO design recommends the package that best meets criteria set before the trial, such as a power goal or the highest outcome within a budget \citep{bing2025learn,spiegelman2026optimizingcomplexhealthintervention,lagotrials}.
We used the criterion of its first papers, the cheapest package estimated to reach a prespecified outcome probability \citep{nevo2021analysis,bing2023learnasyougo}.
Our version fits a logistic regression of the outcomes so far on each center's delivered components and number of births per month.
It recommends this cheapest package for the next stage, or a package from a shrinkage rule when no package reaches the outcome probability.
Supplementary Sections~\ref{sec:S_designs-components} and~\ref{sec:S_methods_r70} describe the other criteria of the LAGO design, its final selection in our trials and the other two designs of this group.

\section{Results}\label{sec:results}

Every design was tuned to a limit of 0.10 on false selection unless stated otherwise.
A number in parentheses after a difference in correct selection is its paired Monte Carlo standard error.
Table~\ref{tab:v3_recommend} gives the recommended design for each kind of trial, and Supplementary Table~\ref{tab:supp_rec_full} adds the other designs and cautions.

\subsection{One drug}\label{sec:results-one}

\begin{figure}[htbp]
\centering
\includegraphics[width=0.96\linewidth]{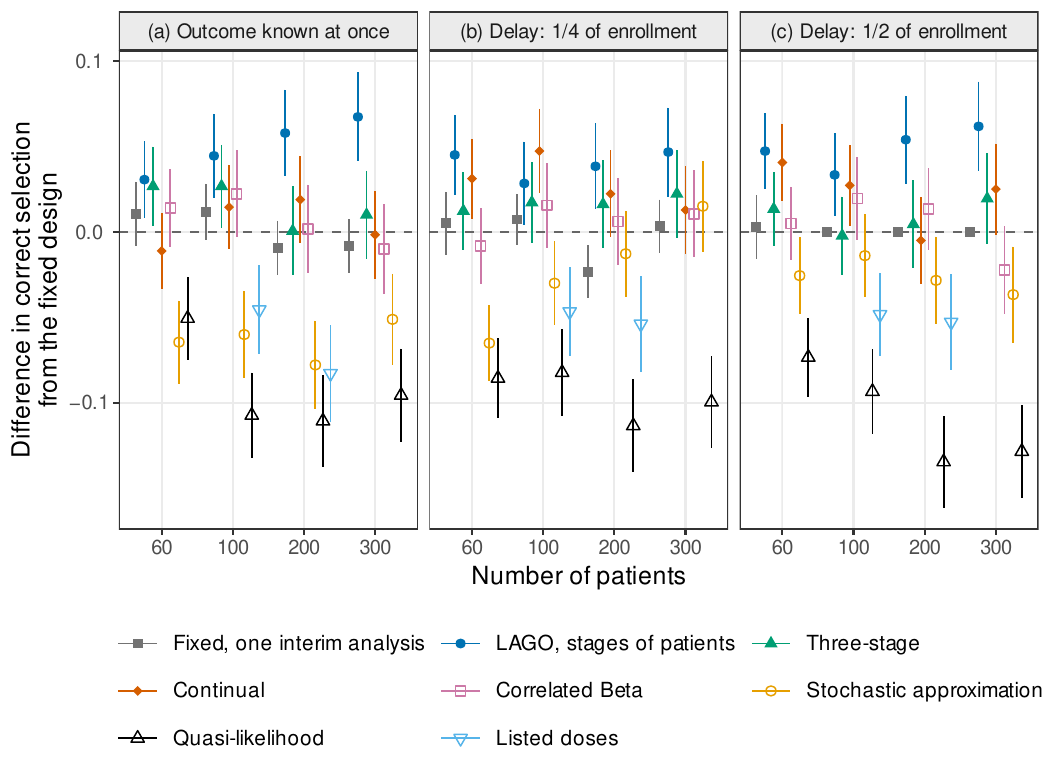}
\caption{Trials of one drug: difference in correct selection from the fixed design, by number of patients. Correct selection is the proportion of simulated trials that selected a correct dose. The panels give the outcome delay as a fraction of the enrollment period. The trials shown have five dose levels, continued enrollment, toxicity seen with the response and a limit of 0.10 on false selection. A point above the dashed line at 0 means that the design selected a correct dose more often than the fixed design. Vertical bars are paired 95\% Monte Carlo intervals. They omit the variation between tunings, so a bar above 0 does not show that a design is better (Tables~\ref{tab:v3_one} and~\ref{tab:v3_recommend}). Supplementary Section~\ref{sec:S_fignotes} gives the full note.}
\label{fig:v3_one}
\end{figure}

The three-stage design selected a correct dose more often than the fixed design in 17 of the 21 kinds of trial of one drug in which it was eligible (Table~\ref{tab:v3_one} and Figure~\ref{fig:v3_one}).
The continual design did so in 16 of 19, the correlated Beta design in 12 of 19, the LAGO design on stages of patients in 20 of 21 and the stochastic approximation design in three of 19.
The quasi-likelihood design and randomization among listed doses did so in none.
The stochastic approximation design selected a correct dose less often with the selection threshold that we added than with the LAGO final rule (Supplementary Section~\ref{sec:S_further-rule}).

An adaptive design was better than every fixed design in only two of the 23 kinds of trial.
With 300 patients and a delay of 0.50 times the enrollment period, the LAGO design on stages of patients was better, by 0.062 (0.013) against the fixed design.
This result did not hold when both designs were set to the same false selection on the random curves without a goal (Supplementary Section~\ref{sec:S_further-tuning}).
With 10 dose levels, the LAGO design on stages of patients and the continual design were both better, by 0.074 (0.012) and 0.078 (0.012) against the fixed design.
Neither was shown to be better than a fixed design on five of these doses, and the continual design was no longer better when its interval was centered on the mean of its 10 tunings (Supplementary Sections~\ref{sec:S_further-ten} and~\ref{sec:S_further-tuning}).
In both kinds of trial, no adaptive design was better with a starting dose of 0.4 or 0.8 instead of the planned 0.6 (Supplementary Section~\ref{sec:S_further-start}).

Without an interim analysis, the LAGO design kept 57\% of its mean gain over the fixed design (Supplementary Section~\ref{sec:S_further-rule}).

\begin{sidewaystable}
\centering
\caption{Trials of one drug: correct selection of the fixed design and the difference of each other design from it in 23 kinds of trial, with all designs in a row tuned to the same limit on false selection}
\label{tab:v3_one}
\footnotesize
\setlength{\tabcolsep}{5pt}
\renewcommand{\arraystretch}{0.92}
\setbox0=\hbox{
\begin{tabular}{@{}rrrrrrrrrrrr@{}}
\toprule
& & & \multicolumn{9}{c}{Difference in correct selection from the fixed design} \\
\cmidrule(l){4-12}
Patients & Delay & \shortstack{Fixed\\design} & \shortstack{Fixed,\\interim} & \shortstack{Fixed,\\LAGO rule} & \shortstack{LAGO,\\stages} & \shortstack{Three-\\stage} & Continual & \shortstack{Correlated\\Beta} & \shortstack{Stochastic\\approximation} & \shortstack{Quasi-\\likelihood} & \shortstack{Listed\\doses} \\
\midrule
\multicolumn{12}{@{}l}{\textit{Enrollment continues}}\\*
60 & 0\phantom{.00} & 0.228 & \ensuremath{+}0.011 & \ensuremath{-}0.017 & \textbf{\ensuremath{+}0.031} & \textbf{\ensuremath{+}0.027} & \ensuremath{-}0.011 & \ensuremath{+}0.014 & \ensuremath{-}0.065 & \ensuremath{-}0.051 & -- \\
60 & 0.25 & 0.220 & \ensuremath{+}0.005 & \ensuremath{-}0.024 & \textbf{\ensuremath{+}0.045} & \ensuremath{+}0.012 & \ensuremath{+}0.031 & \ensuremath{-}0.008 & \ensuremath{-}0.065 & \ensuremath{-}0.086 & -- \\
60 & 0.50 & 0.200 & \ensuremath{+}0.003 & \ensuremath{-}0.029 & \textbf{\ensuremath{+}0.047} & \ensuremath{+}0.013 & \textbf{\ensuremath{+}0.041} & \ensuremath{+}0.005 & \ensuremath{-}0.026 & \ensuremath{-}0.073 & -- \\
100 & 0\phantom{.00} & 0.301 & \ensuremath{+}0.012 & \ensuremath{-}0.017 & \textbf{\ensuremath{+}0.045} & \ensuremath{+}0.027 & \ensuremath{+}0.014 & \ensuremath{+}0.022 & \ensuremath{-}0.060 & \ensuremath{-}0.107 & \ensuremath{-}0.046 \\
100 & 0.25 & 0.280 & \ensuremath{+}0.007 & \ensuremath{-}0.010 & \ensuremath{+}0.028 & \ensuremath{+}0.017 & \textbf{\ensuremath{+}0.047} & \ensuremath{+}0.016 & \ensuremath{-}0.030 & \ensuremath{-}0.082 & \ensuremath{-}0.047 \\
\bottomrule
\end{tabular}}
\par\noindent\makebox[\linewidth][c]{\ifdim\wd0>\linewidth\resizebox{\linewidth}{!}{\box0}\else\box0\fi}\par

\vspace{4pt}
\begin{minipage}{\linewidth}
\sidenote
Each row is one kind of trial, planned for the number of patients shown. Delay is the time from a patient's enrollment to the response, as a fraction of the enrollment period. The limit on false selection is 0.10 unless a row heading gives another. The column Fixed design gives its correct selection, the proportion of simulated trials that selected a correct dose. Fixed, interim is the fixed design with one interim analysis, at which it drops doses unlikely to reach a response probability of 0.50. Fixed, LAGO rule is the fixed design with the LAGO final rule, which allocates patients as the fixed design does and selects a dose as the LAGO design on stages does. We added this third fixed design after results had been seen. Each later column gives the difference of a design from the fixed design on the same simulated trials, computed before rounding, and the Monte Carlo standard error of a difference is at most 0.015. Bold marks the designs that the first step of the rule of Section~\ref{sec:methods-sim} recommends. A dagger, $^{\dagger}$, marks an adaptive design that is better than every fixed design. For such a design, the simultaneous 95\% interval for the difference, widened by the variance between tunings of the design in that kind of trial, lies above 0 against each of the three fixed designs (Section~\ref{sec:methods-sim}). Table~\ref{tab:v3_recommend} recommends a bold adaptive design only when it has a dagger, and otherwise the design of the column Fixed design. An entry n.e. marks a design that was not eligible by the rule of Section~\ref{sec:methods-sim}, and an entry~-- marks a design that was not run in this kind of trial. Supplementary Section~\ref{sec:S_tabnotes3} gives the full note.
\end{minipage}
\end{sidewaystable}

\subsection{Two drugs}\label{sec:results-two}

\begin{figure}[htbp]
\centering
\includegraphics[width=0.9\linewidth]{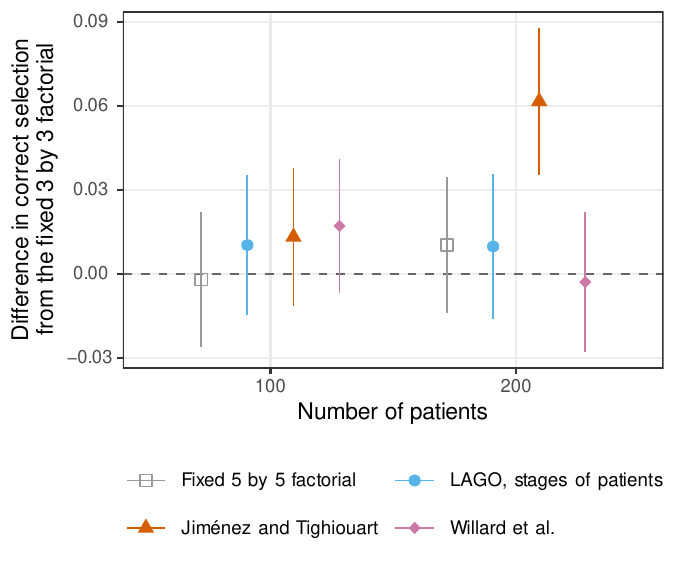}
\caption{Trials of two drugs: difference in correct selection from the fixed 3 by 3 factorial, by number of patients. Correct selection is the proportion of simulated trials that selected a correct dose pair. The limit on false selection is 0.10. A point above the dashed line at 0 means that the design selected a correct pair more often than the fixed 3 by 3 factorial. Vertical bars are paired 95\% Monte Carlo intervals. They omit the variation between tunings, so a bar above 0 does not show that a design is better (Tables~\ref{tab:v3_two_centers} and~\ref{tab:v3_recommend}). The LAGO design on stages of patients was not eligible in either kind of trial shown, and the fixed 5 by 5 factorial was not eligible with 200 patients. Supplementary Section~\ref{sec:S_fignotes} gives the full note.}
\label{fig:v3_two}
\end{figure}

The design of Jim\'enez and Tighiouart selected a correct pair more often than the fixed 3 by 3 factorial in all five kinds of trial in which it was eligible (Table~\ref{tab:v3_two_centers} and Figure~\ref{fig:v3_two}).
The design of \citet{willard2026bayesian} did so in five of six.
The design of Jim\'enez and Tighiouart was better in two kinds of trial.
With 200 patients at the limit 0.10, it was better by 0.062 (0.013) against the fixed 3 by 3 factorial.
With 100 patients at the limit 0.05, it was better by 0.043 (0.012) against the fixed 5 by 5 factorial, but the lower end of its interval was only 0.0025.
With more draws in the final computation of its posterior, this interval included 0 (Supplementary Section~\ref{sec:S_further-two}).
The design of Willard et al.\ was better with 200 patients at the limit 0.20, by 0.058 (0.013) against the fixed 3 by 3 factorial.

After a first set of simulations had been seen, we added the rule that a design selects a pair only when at least three patients have been observed on it.
Without this rule, we would recommend the design of Willard et al.\ in three kinds of trial, in two of them instead of the design of Jim\'enez and Tighiouart (Supplementary Section~\ref{sec:S_further-two}).

\begin{sidewaystable}
\centering
\caption{Trials of two drugs and center trials: correct selection of the fixed design, the difference of each other design from it and, for centers, the shortfall, with all designs in a row tuned to the same limit on false selection}
\label{tab:v3_two_centers}
\footnotesize
\setlength{\tabcolsep}{3pt}
\textit{Two drugs}\par\smallskip
\setbox0=\hbox{
\begin{tabular}{@{}rrrrrrr@{}}
\toprule
& & & \multicolumn{4}{c}{Difference from the fixed 3 by 3 factorial} \\
\cmidrule(l){4-7}
Patients & \shortstack{Limit} & \shortstack{Fixed\\3 by 3} & \shortstack{Fixed\\5 by 5} & \shortstack{LAGO,\\stages} & \shortstack{Jim\'enez,\\Tighiouart} & \shortstack{Willard\\et al.} \\
\midrule
100 & 0.10 & 0.343 & \ensuremath{-}0.002 & n.e. & \textbf{\ensuremath{+}0.013} & \textbf{\ensuremath{+}0.017} \\
100 & 0.05 & 0.250 & \ensuremath{+}0.023 & \textbf{\ensuremath{+}0.067\rlap{$^{\dagger}$}} & \textbf{\ensuremath{+}0.066\rlap{$^{\dagger}$}} & \ensuremath{+}0.029 \\
100 & 0.20 & 0.375 & \ensuremath{+}0.024 & n.e. & \textbf{\ensuremath{+}0.030} & \textbf{\ensuremath{+}0.031} \\
200 & 0.10 & 0.428 & n.e. & n.e. & \textbf{\ensuremath{+}0.062\rlap{$^{\dagger}$}} & \ensuremath{-}0.003 \\
200 & 0.05 & 0.366 & \textbf{\ensuremath{+}0.066\rlap{$^{\dagger}$}} & n.e. & \ensuremath{+}0.058 & \ensuremath{+}0.040\rlap{$^{\dagger}$} \\
200 & 0.20 & 0.447 & \ensuremath{-}0.028 & n.e. & n.e. & \textbf{\ensuremath{+}0.058\rlap{$^{\dagger}$}} \\
\bottomrule
\end{tabular}}
\par\noindent\makebox[\linewidth][c]{\ifdim\wd0>\linewidth\resizebox{\linewidth}{!}{\box0}\else\box0\fi}\par

\bigskip
\textit{Center trials}\par\smallskip
\setbox0=\hbox{\begin{tabular}{@{}lrrrrrrrrrrr@{}}
\toprule
& & & \multicolumn{7}{c}{Difference from the fixed factorial} & \multicolumn{2}{c}{Shortfall} \\
\cmidrule(lr){4-10}\cmidrule(l){11-12}
Centers & ICC & \shortstack{Fixed\\factorial} & \shortstack{Factorial,\\LAGO\\final rule} & \shortstack{Screening,\\roll-out} & \shortstack{LAGO,\\three\\stages} & \shortstack{LAGO,\\two\\stages} & \shortstack{Fixed\\package} & \shortstack{Listed\\packages} & \shortstack{Second\\list} & \shortstack{Fixed\\factorial} & \shortstack{Best\\design} \\
\midrule
24 + 8 & 0.02 & 0.448 & \ensuremath{+}0.001 & \textbf{\ensuremath{+}0.131\rlap{$^{\dagger}$}} & \ensuremath{+}0.038\rlap{$^{\dagger}$} & 0.000 & -- & -- & -- & 0.232 & 0.180\rlap{$^{a}$} \\
24 + 8 & 0.10 & 0.195 & \textbf{\ensuremath{+}0.027} & \ensuremath{+}0.011 & \ensuremath{+}0.004 & \ensuremath{-}0.005 & \ensuremath{-}0.194 & \ensuremath{-}0.190 & \ensuremath{-}0.191 & 0.133 & 0.181\rlap{$^{b}$} \\
24 + 8 & 0.362 & 0.059\rlap{$^{s}$} & \textbf{\ensuremath{+}0.031} & \ensuremath{-}0.013 & \ensuremath{+}0.008 & \ensuremath{-}0.016\rlap{$^{s}$} & -- & -- & -- & 0.120 & 0.153\rlap{$^{b}$} \\
48 + 16 & 0.02 & 0.593 & \ensuremath{-}0.073 & \emph{\ensuremath{+}0.019} & 0.000 & \textbf{\ensuremath{+}0.018} & -- & -- & -- & 0.289 & 0.347\rlap{$^{a}$} \\
48 + 16 & 0.10 & 0.340 & \ensuremath{+}0.023 & \textbf{\ensuremath{+}0.102\rlap{$^{\dagger}$}} & \ensuremath{+}0.017 & \ensuremath{-}0.012 & -- & -- & -- & 0.148 & 0.131\rlap{$^{a}$} \\
48 + 16 & 0.362 & \textbf{0.131} & \ensuremath{+}0.011 & \ensuremath{-}0.017 & \emph{\ensuremath{-}0.008} & \ensuremath{-}0.021 & -- & -- & -- & 0.120 & 0.120\rlap{$^{c}$} \\
\bottomrule
\end{tabular}}
\par\noindent\makebox[\linewidth][c]{\ifdim\wd0>\linewidth\resizebox{\linewidth}{!}{\box0}\else\box0\fi}\par

\vspace{4pt}
\begin{minipage}{\linewidth}
\sidenote
The upper part gives trials of two drugs, and the lower part center trials. Limit is the limit on false selection, and every center trial shown is at the limit 0.10. Centers gives the numbers of intervention and control centers, and ICC is the intracluster correlation. The third column gives the correct selection of the fixed design, the fixed 3 by 3 factorial for two drugs and the fixed factorial for centers. Each difference column gives the difference of a design from that fixed design on the same simulated trials, computed before rounding. The Monte Carlo standard error of a difference is at most 0.014 for two drugs and 0.010 for centers. Bold marks the designs that the first step of the rule of Section~\ref{sec:methods-sim} recommends. An entry n.e. marks a design that was not eligible by this rule, and an entry~-- marks a design that was not run. A dagger, $^{\dagger}$, marks a design whose simultaneous 95\% interval for the difference from the design of the third column, widened by the variance between tunings, lies above 0 (Section~\ref{sec:methods-sim}). For two drugs, a design is better than the fixed design only when this interval also lies above 0 against the fixed 5 by 5 factorial, where the fixed 5 by 5 factorial is eligible (Supplementary Section~\ref{sec:S_further-rec}). With 100 patients at 0.05, the result for the design of Jim\'enez and Tighiouart is narrow, because the lower end of its interval against the fixed 5 by 5 factorial is 0.0025. In the same row, the interval of the LAGO design on stages of patients against the fixed 5 by 5 factorial includes 0. With 200 patients at 0.05, the same holds for the design of Willard et al. These two designs are therefore not better in these rows, although they have a dagger. For centers, the dagger also requires this interval to lie above 0 against the fixed factorial with the LAGO final rule, where the first step considers that design. The first step considers it only where its shortfall is at most 0.05 above that of the fixed factorial. The fixed factorial with the LAGO final rule, in the column Factorial, LAGO final rule, assigns centers as the fixed factorial does and selects its package as the LAGO designs do. Shortfall is the proportion of trials whose selected package has a true outcome probability below 0.60. It is given for the fixed factorial and for the design with the highest correct selection among those that the first step considers, which is factorial screening, then roll-out ($^{a}$), the fixed factorial with the LAGO final rule ($^{b}$) or the fixed factorial itself ($^{c}$). Italic marks an adaptive center design that the first step would recommend by its correct selection but whose shortfall is more than 0.05 above that of the fixed factorial. Letter $^{s}$ marks a center design whose outcome model, as chosen by the tuning, has a term for each stage. Fixed package gives the planned starting package to every intervention center, and Listed packages and Second list each randomize among a list of three packages. These three designs were run only in the main trial at 0.10. Supplementary Section~\ref{sec:S_tabnotes4} gives the full note.
\end{minipage}
\end{sidewaystable}

\subsection{Centers}\label{sec:results-centers}

\begin{figure}[htbp]
\centering
\includegraphics[width=\linewidth]{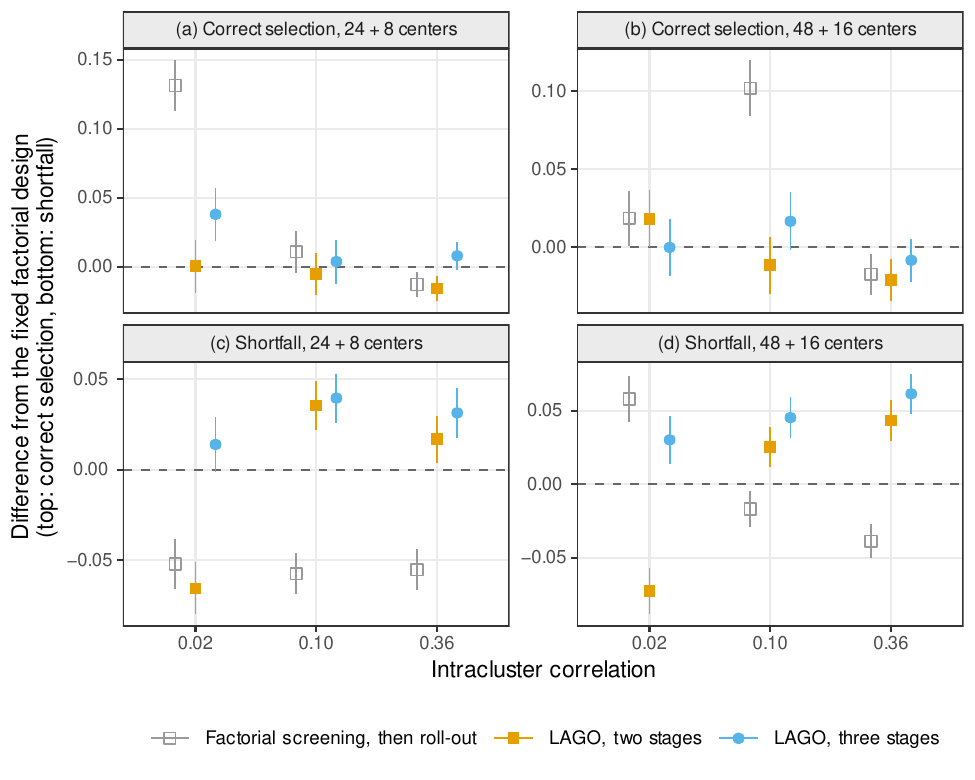}
\caption{Center trials: difference from the fixed factorial design in correct selection (top) and in shortfall (bottom), by intracluster correlation. Correct selection is the proportion of simulated trials that selected a correct package. Shortfall is the proportion whose selected package has a true outcome probability below 0.60, so a difference below 0 favors the design. The main trial has 24 intervention and eight control centers, and the larger trial has 48 and 16. The axis value 0.36 stands for 0.362. The limit on false selection is 0.10. Vertical bars are paired 95\% Monte Carlo intervals. They omit the variation between tunings, so a bar that lies wholly on the favorable side of 0 does not show that a design is better (Tables~\ref{tab:v3_two_centers} and~\ref{tab:v3_recommend}). Supplementary Section~\ref{sec:S_fignotes} gives the full note.}
\label{fig:v3_centers}
\end{figure}

In the center trials, factorial screening, then roll-out, was better than the fixed factorial design in two of the six kinds of trial (Table~\ref{tab:v3_two_centers} and Figure~\ref{fig:v3_centers}).
We count this standard design as adaptive, because it gives all later centers one package chosen from the outcomes of the first stage.
It was better by 0.131 (0.009) in the main trial at intracluster correlation 0.02 and by 0.102 (0.009) in the larger trial at 0.10.
We recommend it there only when no drift of the outcome over the stages is expected.
In the scenario with such a drift, it selected a package below the goal in 0.856 (main trial) and 0.642 (larger trial) of the simulated trials, against 0.623 and 0.423 for the fixed factorial design (Supplementary Table~\ref{tab:supp_v5_scen_ctr}).

The LAGO design with three stages was also better in the main trial at 0.02, by 0.038 (0.010).
We do not recommend it there, because factorial screening, then roll-out, selected a correct package more often.
At 0.362, the value estimated from the BetterBirth data, no adaptive design was better, and no design selected a correct package in more than 0.142 of the trials.

\section{Discussion}\label{sec:discussion}

In our common simulated trials, a fixed design was the recommended choice in most kinds of trial, and the adaptive design to choose in the others depended on features known at planning (Table~\ref{tab:v3_recommend}).

\begin{sidewaystable}
\centering
\caption{Recommended designs by the planned features of the trial}
\label{tab:v3_recommend}
\fontsize{10}{11}\selectfont
\setlength{\tabcolsep}{6pt}
\renewcommand{\arraystretch}{1.0}
\begin{tabular}{@{}>{\raggedright\arraybackslash}p{0.25\linewidth}>{\raggedright\arraybackslash}p{0.22\linewidth}>{\raggedright\arraybackslash}p{0.27\linewidth}>{\raggedright\arraybackslash}p{0.19\linewidth}@{}}
\toprule
Kind of trial & Recommended design & Best eligible adaptive design and its difference in correct selection from the fixed design & Cost of the recommended design \\
\midrule
\multicolumn{4}{@{}p{\linewidth}@{}}{\textit{One drug, limit on false selection 0.10 unless stated}}\\*
Enrollment continues, delay half, 300 patients, planned starting dose 0.6
 & LAGO design on stages of patients
 & The recommended design: \ensuremath{+}0.062 (0.013)
 & Two interim analyses, and a mean duration less than three weeks longer than that of the fixed design \\
\addlinespace[3pt]
\cmidrule(l{0pt}r{0pt}){1-4}
\addlinespace[3pt]
Enrollment continues, all other delays and numbers of patients except a delay of a quarter with 100 patients (10~kinds)
 & Fixed design
 & LAGO, stages: \ensuremath{+}0.031 to \ensuremath{+}0.067 (at most 0.014)
 & None \\
\addlinespace[3pt]
\cmidrule(l{0pt}r{0pt}){1-4}
\addlinespace[3pt]
Enrollment continues, delay a quarter, 100 patients
 & Fixed design
 & Continual: \ensuremath{+}0.047 (0.013)
 & None \\
\addlinespace[3pt]
\cmidrule(l{0pt}r{0pt}){1-4}
\addlinespace[3pt]
Enrollment paused at each interim analysis, delay a quarter, 100 and 200 patients
 & Fixed design
 & LAGO, stages: \ensuremath{+}0.048 (0.013) and \ensuremath{+}0.051 (0.013)
 & None \\
\addlinespace[3pt]
\cmidrule(l{0pt}r{0pt}){1-4}
\addlinespace[3pt]
Enrollment paused at each interim analysis, delay half, 100 and 200 patients
 & Fixed design
 & No adaptive design was eligible. Fixed design with one interim analysis: \ensuremath{-}0.063 (0.010) and \ensuremath{+}0.018 (0.012)
 & None \\
\addlinespace[3pt]
\cmidrule(l{0pt}r{0pt}){1-4}
\addlinespace[3pt]
Limit 0.05, delay a quarter, 100 and 200 patients
 & Fixed design
 & Continual, with 100 patients: \ensuremath{+}0.021 (0.011). Three-stage, with 200: \ensuremath{+}0.023 (0.013)
 & None \\
\addlinespace[3pt]
\cmidrule(l{0pt}r{0pt}){1-4}
\addlinespace[3pt]
Limit 0.20, delay a quarter, 100 and 200 patients
 & Fixed design
 & LAGO, stages: \ensuremath{+}0.045 (0.013) and \ensuremath{+}0.058 (0.013)
 & None \\
\addlinespace[3pt]
\cmidrule(l{0pt}r{0pt}){1-4}
\addlinespace[3pt]
Toxicity seen at a quarter of the response delay, response delay half, 100 and 200 patients
 & Fixed design
 & Continual, with 100 patients: \ensuremath{+}0.014 (0.013). LAGO, stages, with 200: \ensuremath{+}0.025 (0.013)
 & None \\
\addlinespace[3pt]
\cmidrule(l{0pt}r{0pt}){1-4}
\addlinespace[3pt]
Delay a quarter, 10 dose levels, 100 patients, planned starting dose 0.6
 & LAGO design on stages of patients, or the continual design
 & Continual: \ensuremath{+}0.078 (0.012). LAGO, stages: \ensuremath{+}0.074 (0.012)
 & LAGO, stages: one interim analysis. Continual: a mean of 79 dose decisions \\
\bottomrule
\end{tabular}
\end{sidewaystable}

\begin{sidewaystable}
\addtocounter{table}{-1}\renewcommand{\theHtable}{Table.main.\arabic{table}}
\centering
\caption[]{Recommended designs by the planned features of the trial (continued)}
\footnotesize
\setlength{\tabcolsep}{6pt}
\renewcommand{\arraystretch}{1.0}
\begin{tabular}{@{}>{\raggedright\arraybackslash}p{0.26\linewidth}>{\raggedright\arraybackslash}p{0.21\linewidth}>{\raggedright\arraybackslash}p{0.33\linewidth}>{\raggedright\arraybackslash}p{0.13\linewidth}@{}}
\toprule
Kind of trial & Recommended design & Best eligible adaptive design and its difference in correct selection from the fixed design & Cost of the recommended design \\
\midrule
\multicolumn{4}{@{}p{\linewidth}@{}}{\textit{Two drugs, delay a quarter, enrollment continues}}\\*
Limit 0.10, 100 patients
 & Fixed 3 by 3 factorial
 & Willard et al.: \ensuremath{+}0.017 (0.012)
 & None \\
\addlinespace[3pt]
\cmidrule(l{0pt}r{0pt}){1-4}
\addlinespace[3pt]
Limit 0.05 with 100 patients, or limit 0.10 with 200 patients
 & Our version of the design of Jim\'enez and Tighiouart
 & Jim\'enez and Tighiouart: \ensuremath{+}0.066 (0.012) and \ensuremath{+}0.062 (0.013), and from the 5 by 5 \ensuremath{+}0.043 (0.012) and \ensuremath{+}0.051 (0.013)
 & A mean of 26.0 or 53.0 dose decisions \\
\addlinespace[3pt]
\cmidrule(l{0pt}r{0pt}){1-4}
\addlinespace[3pt]
Limit 0.20, 200 patients
 & Design of Willard et al.
 & Willard et al.: \ensuremath{+}0.058 (0.013), and from the 5 by 5 \ensuremath{+}0.086 (0.013)
 & A mean of 53.0 dose decisions \\
\addlinespace[3pt]
\cmidrule(l{0pt}r{0pt}){1-4}
\addlinespace[3pt]
Limit 0.05 with 200 patients, or limit 0.20 with 100 patients
 & Fixed 5 by 5 factorial
 & From the 5 by 5: Jim\'enez and Tighiouart \ensuremath{-}0.008 (0.013) at 0.05, Willard et al. \ensuremath{+}0.007 (0.013) at 0.20
 & None \\
\addlinespace
\multicolumn{4}{@{}p{\linewidth}@{}}{\textit{Center trials, limit 0.10: main trial with 24 intervention and eight control centers, larger trial with 48 and 16}}\\*
Main trial at intracluster correlation 0.02 and larger trial at 0.10, no drift expected
 & Factorial screening, then roll-out
 & Screening, roll-out: \ensuremath{+}0.131 (0.009) in the main trial and \ensuremath{+}0.102 (0.009) in the larger trial
 & One interim analysis \\
\addlinespace[3pt]
\cmidrule(l{0pt}r{0pt}){1-4}
\addlinespace[3pt]
Main trial, intracluster correlation 0.10
 & Fixed factorial with the LAGO final rule
 & Screening, roll-out: \ensuremath{+}0.011 (0.008)
 & None \\
\addlinespace[3pt]
\cmidrule(l{0pt}r{0pt}){1-4}
\addlinespace[3pt]
Larger trial, intracluster correlation 0.02
 & Fixed factorial design
 & Screening, roll-out: \ensuremath{+}0.019 (0.009)
 & None \\
\addlinespace[3pt]
\cmidrule(l{0pt}r{0pt}){1-4}
\addlinespace[3pt]
Intracluster correlation 0.362, the value estimated from the BetterBirth data
 & Main trial: fixed factorial with the LAGO final rule. Larger trial: fixed factorial design
 & LAGO, three stages: \ensuremath{+}0.008 (0.005) in the main trial. LAGO, three stages: \ensuremath{-}0.008 (0.007) in the larger trial
 & None \\
\bottomrule
\end{tabular}

\vspace{4pt}
\begin{minipage}{\linewidth}
\sidenote
Designs are recommended in two steps (Section~\ref{sec:methods-sim}). The first step keeps the eligible design with the highest correct selection and every eligible design whose paired 95\% interval for the difference from that design lies above $-$0.03. The second step, added after results had been seen, keeps an adaptive design only when it is better than every eligible fixed design, and otherwise recommends a fixed design. For centers, the first step also requires that the shortfall, the share of trials whose selected package is below the goal, be at most 0.05 above that of the fixed factorial design. Factorial screening, then roll-out, changes the package once and counts as adaptive here. Its recommendation assumes no drift of the outcome over the stages. In Scenario 5, which has a drift, it selected a package below the goal in 0.856 of the main trials at 0.02 and 0.642 of the larger trials at 0.10. The fixed factorial with the LAGO final rule is a second fixed design, considered only where its shortfall is at most 0.05 above that of the fixed factorial design. In the main trial at 0.10, its shortfall met this condition in one of 10 tunings, so the choice between the two fixed designs is uncertain there. For two drugs, the fixed designs are the fixed 3 by 3 and 5 by 5 factorials, and the difference is from the 3 by 3 factorial unless the cell names the 5 by 5. A number in parentheses is a paired Monte Carlo standard error. It omits the variation between tunings, so a difference of several standard errors does not show that a design is better. Where a cell gives two differences for one design, the first is for the smaller trial. The cost is the mean number of interim analyses or dose decisions and, where stated, the duration against that of the fixed design. A row covers only the simulated values of its features. Supplementary Table~\ref{tab:supp_rec_full} adds the other designs and the cautions of each row, and Supplementary Section~\ref{sec:S_tabnotes5} gives the full note.
\end{minipage}
\end{sidewaystable}

For one drug, the three-stage, continual and correlated Beta designs and the LAGO design on stages of patients selected a correct dose more often than the fixed design in most kinds of trial.
However, an adaptive design was better than every fixed design in only two of the 23 kinds of trial.
The LAGO design on stages of patients was better in both and the continual design in one, but neither result held at the two other starting doses that we tried.
The stochastic approximation design, the quasi-likelihood design and randomization among listed doses selected a correct dose less often than the fixed design in most or all kinds of trial.
In our trials, the first of these designs aims at another target, and the last chooses among only three doses.

For two drugs, we recommend our version of the design of Jim\'enez and Tighiouart in two kinds of trial and the design of Willard et al.\ in one.
The first recommendation depends on our rule on the number of observed patients.
With 100 patients, it also depends on how accurately the posterior of the design is computed, and with 200 patients on our tuning settings (Supplementary Section~\ref{sec:S_further-two}).
Where it is recommended, the design of Willard et al.\ put up to 0.315 of patients on unsafe pairs in a scenario, against at most 0.118 for the fixed 3 by 3 factorial.
For centers, factorial screening, then roll-out, is recommended in two kinds of trial, but only when no drift of the outcome over the stages is expected.

The LAGO design on stages of patients is our adaptation of a design of which we are authors, and the common goal is closest to the criterion of its first papers, so the comparison is not neutral for it (Supplementary Section~\ref{sec:S_limits}).
Our results cover only binary outcomes, our scenarios, our versions of the designs, one definition of false selection and our tuning settings.
Our programs for two of the simulated designs, the stochastic approximation design and the design of Jim\'enez and Tighiouart, did not reproduce a value printed in the paper of the design (Supplementary Section~\ref{sec:S_checks}).

\subsection*{Conclusions}

An eligible adaptive design was better than every eligible fixed design in seven of the 35 kinds of trial, and we recommend a fixed design in the other 28 (Table~\ref{tab:v3_recommend}).
Constants tuned for one kind of trial did not keep false selection at its limit in every other kind (Supplementary Section~\ref{sec:S_tuning}).
Each candidate design should therefore be tuned by simulation for the trial being planned before it is chosen over a fixed design.

\section*{Supplementary material}

The Supplementary Material follows the reference list. It gives the literature search, full descriptions of the designs, the settings and full results of the simulation study, further analyses, and full notes to the tables and figures.

\section*{Data and code availability}

The simulation code and the final results are available at \url{https://github.com/correspondMerchant/adaptive-designs-comparison} under the MIT license.

\section*{Funding}\label{sec:funding}

Not applicable.

\section*{Declaration of generative AI and AI-assisted technologies in the manuscript preparation process}

During the preparation of this work the author used Claude code to help with grammar. Afterwards, the author reviewed and edited the content as needed and takes full responsibility for the content of the published article.

\bibliographystyle{elsarticle-num-names}
{\raggedright\small\setlength{\bibsep}{0pt plus 1pt}\bibliography{references}\par}

\clearpage
\makeatletter
\newcommand{\widetablesize}{\@setfontsize\widetablesize{6.8}{8.4}}
\long\def\@makecaption#1#2{\vskip\abovecaptionskip\small #1: #2\par\vskip\belowcaptionskip}
\makeatother
\setcounter{section}{0}\setcounter{table}{0}\setcounter{figure}{0}\setcounter{footnote}{0}
\renewcommand{\thesection}{S\arabic{section}}
\renewcommand{\thetable}{S\arabic{table}}
\renewcommand{\thefigure}{S\arabic{figure}}
\renewcommand{\theHsection}{S\arabic{section}}
\renewcommand{\theHtable}{S\arabic{table}}
\renewcommand{\theHfigure}{S\arabic{figure}}
\phantomsection\pdfbookmark[0]{Supplementary Material}{supplement}
\begin{center}
{\LARGE Supplementary Material\par}
\end{center}
\bigskip

This Supplementary Material gives in full the literature search for recent adaptive designs, the descriptions of the designs, and the settings and results of the simulation study.
Section~\ref{sec:S_search} describes how we searched for recent methods for adaptive clinical trials and how we chose the published designs that we describe in detail.
The 14 chosen designs change, during the trial, the dose of one drug or vaccine, the doses of two drugs or the components of an intervention.
The components of an intervention are the parts of the intervention whose levels can be set (Section~\ref{sec:S_search-search}).
Two of these designs change the randomization among combinations that are fixed before the trial.
In the design of \citet{heath2020a}, the combinations are pairs of doses of two drugs.
In the factorial design of \citet{kotecha2024uncertainty}, they are the combinations of the levels of factors that each have two levels, for example a drug given or not.
Section~\ref{sec:S_designs} describes each of the 14 designs in detail.
Section~\ref{sec:S_other} describes 11 further recent methods, chosen as Section~\ref{sec:S_search} describes.
Of the further methods, nine change another feature of the trial, and the other two correct the point estimates and the confidence or credible intervals after an arm or a subgroup has been selected.
Section~\ref{sec:S_sim} gives in full the settings of the simulation study.
Section~\ref{sec:S_impl} describes how each simulated design was implemented and states what we changed in each simulated published design.
These changes make each design aim at the common goal of the type of trial in which it was simulated, and the next two paragraphs define the types of trial and their goals.
For each published design that we implemented, Section~\ref{sec:S_checks} compares the numbers that the design's paper reports, or that its authors' code produces, with the same numbers from our implementation.
The compared numbers are operating characteristics, estimates or values of a worked example.
Operating characteristics are probabilities and means, over simulated trials, of the selections and allocations of a design.
Section~\ref{sec:S_checks} also compares the numbers from the authors' code for the batch Bayesian optimization design of \citet{kaplan2020batch} with those of its paper.
This design calibrates the settings of an implanted spinal cord stimulator for a single patient, and Section~\ref{sec:S_search-choice} gives the reasons why it was not simulated.
Section~\ref{sec:S_tuning} describes how we chose the tuning constants of each design, the constants that its rules leave open, for example cutoffs.
Section~\ref{sec:S_results} gives the results in full.
Section~\ref{sec:S_limits} states in full the limitations of the comparison that the Discussion of the main text summarizes.
Section~\ref{sec:S_further} gives further analyses, among them the repeated tunings and the two steps of the recommendation.
Section~\ref{sec:S_disc_overflow} gives further points of the Discussion, Section~\ref{sec:S_methods_r70} gives details of the methods and designs, and Section~\ref{sec:S_tabnotes} gives the full notes to the tables and figures of the main text.
Sections, tables and figures numbered without the letter S are those of the main text.
References are numbered as in the main text, and the reference list precedes this Supplementary Material.

The simulation study has three types of trial: trials of one drug, trials of two drugs given together, and trials in which health centers deliver an intervention in stages.
We call the first two types together the drug trials, and the third type the center trials.
The center trials are modeled on the BetterBirth trial \citep{semrau2017outcomes}, a cluster randomized trial in Uttar Pradesh, India.
In that trial, health facilities received a coaching program to help birth attendants use the World Health Organization Safe Childbirth Checklist.
We call this coaching program the BetterBirth program.
Below, the health facilities of the BetterBirth program are called sites, and those of the simulated trials are called centers.
Before the trial, the program was adapted over two pilot stages, at two and then four sites, and the trial was its third stage \citep{nevo2021analysis}.
The center trials are simulated from a model fitted to the data of the BetterBirth program (Section~\ref{sec:S_sim-trials}).
In a center trial, each intervention center delivers a package, and each control center delivers none.
A package is a combination of a number of launch days and a number of coaching visits.
Launch days are days of coaching on site when the program starts at a center, and coaching visits are the later visits.
The outcome of each birth is whether the mother received oxytocin after birth.
One of the simulated designs is the Learn-As-you-GO (LAGO) design \citep{nevo2021analysis,bing2023learnasyougo}.
The LAGO design was published for packages given to centers in stages.
In the drug trials, the LAGO design enrolls the patients in consecutive groups that take the place of the stages of centers.
This use of the LAGO design is our adaptation, which we call the LAGO design on stages of patients (Section~\ref{sec:S_impl}).
The simulation study compares eight of the published designs described in Section~\ref{sec:S_designs} with each other and with standard designs.
Section~\ref{sec:S_search-choice} gives the reasons why the other six published designs were not simulated.
The standard designs are designs in common use for trials of these three types.
In this Supplementary Material, an interim analysis is an analysis, during the trial, of the outcomes observed so far, after which the allocation of later patients or centers may change.
In the trials of one drug, the standard designs are the fixed design and the fixed design with one interim analysis.
The trials of one drug have placebo and five doses of the drug, and every design gives placebo to every fifth patient.
The fixed design gives the five doses equally often to the other patients and selects a dose only at the end of the trial, by a rule that Section~\ref{sec:S_search-choice} gives.
The fixed design with one interim analysis holds this analysis once half of the patients not on placebo have been enrolled.
At that analysis, the design computes for each dose the posterior probability that the response probability of the dose is at least 0.50, and it drops each dose whose posterior probability is below 0.10 (Section~\ref{sec:S_search-choice}).
In the trials of two drugs, the standard designs are the fixed 3 by 3 factorial and the fixed 5 by 5 factorial.
The fixed 3 by 3 factorial gives each of the nine pairs of the doses 0.2, 0.6 and 1.0 of the two drugs equally often.
The fixed 5 by 5 factorial gives each of its 25 pairs equally often.
In the center trials, the standard designs are the fixed package, the fixed factorial design, and factorial screening, then roll-out.
The fixed package gives every intervention center the planned starting package of the scenario, the package chosen before the trial.
The planned starting package is three launch days and five visits in every scenario of the center trials except Scenario 2, in which it is one launch day and one visit.
The fixed factorial design gives nine packages, each a combination of one of three numbers of launch days with one of three numbers of visits (Section~\ref{sec:S_search-choice}).
The fixed factorial design assigns the nine packages to the intervention centers in blocks of nine centers, in a random order within each block.
Factorial screening, then roll-out, gives the intervention centers of the first stage four packages, which combine the lowest and the highest level of each component.
The design then gives one package, chosen from the outcomes of the first stage, to all later intervention centers.
Section~\ref{sec:S_search-choice} lists the designs compared in each type of trial, and Sections~\ref{sec:S_designs} to~\ref{sec:S_impl} describe them.

In the drug trials, a dose or pair of doses is safe when its true toxicity probability is at most 0.30, and unsafe otherwise.
In the trials of one drug, the common goal is the lowest of the five doses of the drug that is safe and has a true response probability of at least 0.50.
In the trials of two drugs, the common goal is the safe pair with the smallest total dose whose true response probability is at least 0.50.
The total dose of the pair $(d_1, d_2)$ is $d_1 + d_2$.
Among safe pairs with the same total dose, the order given in Section~\ref{sec:S_sim-trials} decides which pair is the common goal.
Here 0.50 is an absolute probability, not a difference from placebo.
The dose or pair that meets these conditions is called the goal dose or the goal pair.
A scenario in which no dose or pair meets these conditions is a scenario without a goal dose or pair.
In the center trials, a package costs \$800 per launch day and \$170 per coaching visit at each center, as in \citet{nevo2021analysis}.
The common goal of the center trials is the package with the lowest cost per center whose true probability of the outcome is at least 0.60.
The outcome probability of a package is that of a new center whose birth volume, its monthly number of births, is the mean birth volume of the BetterBirth sites.
This probability is averaged over the random center effect, the normal center term of the model from which the outcomes are simulated (Section~\ref{sec:S_sim-trials}).
The package that meets this condition is called the goal package.
A scenario in which no package meets this condition is a scenario without a goal package.

Every design of the drug trials, except two designs for two drugs named below, applies the shared safety rule, which has two parts (Section~\ref{sec:S_sim-trials}).
The first part allows no dose more than one level above the highest dose given so far, with the planned starting dose counted as given.
The second part closes a dose and every higher dose for the rest of the trial once two conditions hold.
First, at least three patients not on placebo have an observed toxicity outcome at that dose.
Second, the posterior probability that the toxicity probability of the dose exceeds 0.30, computed from a Beta(0.5, 0.5) prior and the toxicity outcomes observed at that dose, is above 0.80.
A dose or pair is open when, by the end of the trial, the shared safety rule has not closed it to further patients.
The quasi-likelihood design of \citet{tian2024bayesian} drops doses at each stage after the first and randomizes the later patients among the doses that remain.
The stochastic approximation design of \citet{xu2022dose} estimates the dose with a target probability of toxicity, and we ran it with the response in place of toxicity and the target 0.50.
For these two designs, an open dose must also not have been closed by the design's own rule for toxicity.
The design of \citet{jimenez2022combining} chooses the dose pairs from toxicity alone in its first stage and from toxicity and response in its second stage.
The design of \citet{willard2026bayesian} chooses the dose pairs of later patients from Gaussian process models of efficacy and toxicity.
The designs of Jim\'enez and Tighiouart and of Willard et al.\ keep their own rules for toxicity in place of the shared safety rule.
For these two designs every pair is open, and their own rules decide which pairs they may give and select (Section~\ref{sec:S_impl}).
In every reported result of the drug trials, a design may select only an open dose or pair at which at least three patients not on placebo had an observed outcome.

The reported scenarios are the scenarios whose results Section~\ref{sec:S_results} gives.
In the trials of one drug, they are Scenarios 0 to 8 and 5,000 dose-response curves drawn at random, with one simulated trial on each curve.
In the trials of two drugs, they are Scenarios 0 to 10 and 5,000 dose-response surfaces drawn at random, with one simulated trial on each surface (Section~\ref{sec:S_tabnotes2}).
In the center trials, they are Scenarios 0 to 9, Scenario 1 with full effects and 5,000 random center models.
In Scenario 1 with full effects, the effects of launch days and visits are twice those of Scenario 1.
Each random center model gives the true outcome probabilities of the packages from a log odds ratio per launch day and a log odds ratio per visit, both drawn at random.
Section~\ref{sec:S_sim-trials} and Table~\ref{tab:S_scenarios_full} define the numbered scenarios, except Scenarios 7 to 10 of the trials of two drugs, which Table~\ref{tab:scenarios} of the main text defines.
Section~\ref{sec:S_sim-trials} also describes how the random dose-response curves of the trials of one drug were drawn.
The numbered scenarios without a goal are Scenarios 0, 6 and 7 in the trials of one drug, Scenarios 0, 6 and 10 in the trials of two drugs, and Scenarios 0 and 7 in the center trials.

Three operating characteristics, which Section~\ref{sec:S_sim-measures} defines in full, are used to choose the tuning constants of each design.
The probability of correct selection (correct selection below) is the probability that a trial selects a correct dose, pair or package, estimated by the proportion of simulated trials that select one.
A dose or pair is correct when it is safe and its true response probability lies between 0.50 and 0.60, both included.
A package is correct when two conditions hold.
First, its true outcome probability lies between 0.60 and 0.65, both included.
This probability is defined as for the goal package, at a new center of mean birth volume and averaged over the random center effect.
Second, its cost per center is at most 1.10 times that of the goal package.
The probability of false selection (false selection below) is the probability that a trial selects any dose, pair or package in a scenario without a goal dose, pair or package.
False selection is estimated by the proportion of simulated trials that make a selection in a scenario without a goal, or on the random dose-response curves without a goal dose.
It plays the role of a type I error.
The mean proportion of patients on unsafe doses is the proportion of the enrolled patients not on placebo who received an unsafe dose, averaged over the simulated trials.
In the trials of two drugs, it is the proportion of these patients who received an unsafe pair.
In the drug trials, each patient, independently, drops out with probability 0.10, and a patient who drops out never has an observed outcome (Section~\ref{sec:S_sim-trials}).
In both types of drug trial, the proportion of patients on unsafe doses or pairs includes the patients who dropped out.
The Monte Carlo standard error of an estimate from the simulation is its standard deviation over repetitions of the whole simulation (Section~\ref{sec:S_sim-measures}).

A kind of trial is one combination of the settings of one type of trial, and Section~\ref{sec:S_sim} lists the kinds of trial of each type.
In the drug trials, the settings include the number of patients, the delay of the outcome, the enrollment rule and the limit on false selection.
The intracluster correlation of a center trial is the share of the outcome variance, on the latent logistic scale, that is due to differences between centers.
The final test of a center trial is the test, at the end of the trial, of all intervention centers against the control centers.
In the center trials, the kinds of trial differ in the numbers of centers and in the intracluster correlation, and the numbers of centers fix the level of the final test.
In the drug trials, the reference kind of trial, called the planned trial, has 100 patients, a limit on false selection of 0.10, and enrollment that continues while outcomes are pending.
The enrollment period of the planned trial, the time taken to enroll all of its patients, is 50 weeks.
The outcome of each patient is observed 12.5 weeks after enrollment, which is 0.25 times the enrollment period.
The delay of the outcome divided by the enrollment period is called the delay ratio, so the delay ratio of the planned trial is 0.25.
In the center trials, the planned trial is the main center trial, with 24 intervention and eight control centers and an intracluster correlation of 0.10 (Section~\ref{sec:S_sim-trials}).
Every design enrolls these centers in three stages, except one form of the LAGO design, the LAGO design with two stages (Section~\ref{sec:S_search-choice}).
The other kinds of trial change one or more settings of the planned trial.
The kinds of trial of one drug have 60, 100, 200 or 300 patients and a delay ratio of 0, 0.25 or 0.50.
In four kinds of trial of one drug, enrollment pauses at each interim analysis until the outcome of the last enrolled patient is due, even when that patient has dropped out.
These kinds of trial have 100 or 200 patients and a delay ratio of 0.25 or 0.50.
In four further kinds of trial of one drug, the limit on false selection is 0.05 or 0.20, with 100 or 200 patients and a delay ratio of 0.25.
In two other kinds of trial of one drug, toxicity is observed at a quarter of the response delay, with 100 or 200 patients and a delay ratio of 0.50.
The last kind of trial of one drug has 10 dose levels, 100 patients and a delay ratio of 0.25.
Each kind of trial of two drugs has 100 or 200 patients and the limit 0.05, 0.10 or 0.20, with a delay ratio of 0.25 and continued enrollment.
The larger center trial has 48 intervention and 16 control centers, enrolled in three stages.
The kinds of center trial combine the main center trial or the larger center trial with an intracluster correlation of 0.02, 0.10 or 0.362.
In each kind of center trial, every design was tuned at each of the limits 0.05, 0.10 and 0.20 on false selection, with the same simulated trials.
The final test is one-sided at level 0.025 in the main center trial and at level 0.020 in the larger center trial.
The larger center trial has the lower level because, at level 0.025, its rejection rate under no effect was above 0.025 (Section~\ref{sec:S_sim-measures}).
Section~\ref{sec:S_sim} gives the numbered scenarios run in each kind of trial and the designs that were not run in every kind of trial.
Each design was also run on the random dose-response curves, the random dose-response surfaces or the random center models of each kind of trial in which it was run.
For each design in each of these kinds of trial, Section~\ref{sec:S_results} gives the main operating characteristic of the comparison, its correct selection on the random curves or surfaces with a goal.
That section also gives the mean correct selection over the numbered scenarios with a goal and the largest false selection over a set of numbered scenarios without a goal.
The set is Scenarios 0, 6 and 7 in the trials of one drug, Scenarios 6 and 10 in the trials of two drugs, and Scenarios 0 and 7 in the center trials.
Section~\ref{sec:S_results} also gives the results of runs with the constants tuned at the planned trial, and it ends with the designs recommended in each kind of trial.

The tuning constants of a design are the constants that its rules leave open, for example a cutoff for a posterior probability or a margin added to 0.50 in a selection rule.
We chose their values by simulation.
A tuning setting of a design is one combination of values of its tuning constants other than the cutoff of its final selection rule.
Every design was tuned anew in each kind of trial, by the rule of Section~\ref{sec:S_tuning}.
The tuning used scenarios without a goal dose, pair or package, called the tuning scenarios without a goal, and 1,000 random tuning curves or surfaces with a goal.
There are three tuning scenarios without a goal in the trials of one drug and in the center trials, and two in the trials of two drugs (Section~\ref{sec:S_tuning}).
None of these tuning scenarios and curves is among the reported scenarios or curves.
In the drug trials, the tuning scenarios without a goal are dose-response curves or surfaces, and in the center trials they are sets of true outcome probabilities of the packages.
Each tuning constant other than the cutoff of the final selection rule was varied over a list of values (Section~\ref{sec:S_tuning}). These constants include those that change how patients or centers are allocated.
For each tuning setting, the cutoff was set by simulation.
The cutoff was set so that the largest false selection over the tuning scenarios without a goal equaled the limit on false selection of the kind of trial.
Where the steps of the cutoff did not allow this, the cutoff was the one that put the largest false selection closest to the limit from below.
The limit is 0.10 unless the kind of trial has another limit.
The setting with the highest mean correct selection on the random tuning curves or surfaces was chosen.
In the drug trials, it was chosen among the settings whose mean proportion of patients on unsafe doses or pairs over these curves or surfaces was at most 0.20.
In the center trials, which have no toxicity outcome, it was chosen among all settings.
Each tuning scenario without a goal was run on 1,000 simulated trials per tuning setting, so a false selection near 0.10 has a Monte Carlo standard error of about 0.009.
The true false selection of a chosen setting on these tuning scenarios may therefore differ from the limit by about this amount.
In the trials of one drug, every design met the limit in every kind of trial.

The tuning thus used two limits, the limit on false selection and, in the drug trials, the limit on unsafe doses, which is 0.20 on the mean proportion of patients on unsafe doses or pairs.
Neither limit was imposed on the reported scenarios, which differ from the tuning scenarios.
The paragraph Where the limits were exceeded of Section~\ref{sec:S_designs} compares these limits with the estimates of every reported scenario, which were obtained with the constants tuned in each kind of trial.
An estimate counts as an exceedance there only when, on unrounded values, it is more than two Monte Carlo standard errors above its limit.
In the trials of one drug, false selection did not exceed its limit for any design.
In the trials of two drugs, 12 of the 24 exceedances of the limit on false selection came from the LAGO design on stages of patients, in Scenarios 6 and 10.
In the center trials, false selection did not exceed its limit for any design.
The mean proportion of patients on unsafe doses exceeded 0.20 in 101 combinations of a design, a kind of trial and a numbered scenario of the trials of one drug.
Of these, 93 were in Scenario 7, in which the only dose that reaches 0.50 is unsafe.
In the trials of two drugs, the mean proportion of patients on unsafe pairs exceeded 0.20 in 28 combinations, 25 of them for the design of Willard et al.

The same comparison was made for the runs with the constants tuned at the planned trial, which Section~\ref{sec:S_tuning} describes.
With these constants, the trials of one drug with 60 patients have 72 combinations of a design, a kind of trial and one of Scenarios 0, 6 and 7.
False selection was more than two Monte Carlo standard errors above 0.10 in two of them, those of the three-stage design and the continual design in Scenario 7 with a delay ratio of 0.50.
These two designs are the two forms of the method of \citet{benest2022mathematical} (Section~\ref{sec:S_search-choice}).
The larger of the two false selections was 0.142 (Monte Carlo standard error 0.008), for the three-stage design.
With 200 or 300 patients, none of the 180 combinations had a false selection more than two Monte Carlo standard errors above 0.10, and every false selection was at most 0.076.

\section{How the designs were found and chosen}\label{sec:S_search}
We searched the literature for recent methods for adaptive clinical trials, and this section gives in full the search that Section~\ref{sec:methods-search} of the main text summarizes.
An adaptive clinical trial is a trial whose plan gives a prespecified rule by which a feature of the ongoing trial may be changed in response to the data accumulated so far in the same trial.
Here a method is either a design for an adaptive clinical trial or a new analysis method for adaptive trials.
The section describes how 203 methods were included and how 14 designs among them were chosen for detailed description in Section~\ref{sec:S_designs}.
It also describes how the eight published designs of the simulation study were chosen among these designs.
Last, it gives what was recorded for each design and method described.

\subsection{Search}\label{sec:S_search-search}
On December 3, 2026, we searched two databases.
In PubMed, we searched for papers with a publication date from January 1, 2021 to that day.
In Europe PMC, we searched for journal papers and preprints with a publication year from 2021 to 2026.
Each search string combined three groups of terms, and each term was searched in the title and the abstract.
The first group has terms for an adaptive design.
The second group has terms for the evaluation or the analysis of a method.
The third group has terms for a trial or a study.
The terms within a group were combined with OR, and the three groups with AND.
The two search strings below give every term of the three groups.
The PubMed string was
{\small\raggedright
\begin{quote}
(``adaptive design''[tiab] OR ``adaptive designs''[tiab] OR ``adaptive trial''[tiab] OR ``adaptive trials''[tiab] OR ``adaptive clinical trial''[tiab] OR ``adaptive clinical trials''[tiab] OR ``adaptive study''[tiab] OR ``adaptive studies''[tiab] OR ``response-adaptive''[tiab] OR ``outcome-adaptive''[tiab] OR ``adaptive randomization''[tiab] OR ``adaptive randomisation''[tiab] OR ``adaptive enrichment''[tiab] OR ``adaptive allocation''[tiab] OR ``sample size re-estimation''[tiab] OR ``sample size reestimation''[tiab] OR ``learn-as-you-go''[tiab] OR ``platform trial''[tiab] OR ``platform trials''[tiab]) AND (simulation[tiab] OR simulations[tiab] OR ``type I error''[tiab] OR ``operating characteristics''[tiab] OR asymptotic[tiab] OR estimator[tiab] OR estimators[tiab] OR estimation[tiab] OR inference[tiab]) AND (trial[tiab] OR trials[tiab] OR study[tiab] OR studies[tiab]).
\end{quote}}
\noindent The Europe PMC string uses the same terms in its title and abstract field, TITLE\_ABS.
It limits the search to the publication years 2021 to 2026 and to three Europe PMC sources: PubMed records, PubMed Central full texts and preprints.
The Europe PMC string was
{\small\raggedright
\begin{quote}
(TITLE\_ABS:``adaptive design'' OR TITLE\_ABS:``adaptive designs'' OR TITLE\_ABS:``adaptive trial'' OR TITLE\_ABS:``adaptive trials'' OR TITLE\_ABS:``adaptive clinical trial'' OR TITLE\_ABS:``adaptive clinical trials'' OR TITLE\_ABS:``adaptive study'' OR TITLE\_ABS:``adaptive studies'' OR TITLE\_ABS:``response-adaptive'' OR TITLE\_ABS:``outcome-adaptive'' OR TITLE\_ABS:``adaptive randomization'' OR TITLE\_ABS:``adaptive randomisation'' OR TITLE\_ABS:``adaptive enrichment'' OR TITLE\_ABS:``adaptive allocation'' OR TITLE\_ABS:``sample size re-estimation'' OR TITLE\_ABS:``sample size reestimation'' OR TITLE\_ABS:``learn-as-you-go'' OR TITLE\_ABS:``platform trial'' OR TITLE\_ABS:``platform trials'') AND (TITLE\_ABS:simulation OR TITLE\_ABS:simulations OR TITLE\_ABS:``type I error'' OR TITLE\_ABS:``operating characteristics'' OR TITLE\_ABS:asymptotic OR TITLE\_ABS:estimator OR TITLE\_ABS:estimators OR TITLE\_ABS:estimation OR TITLE\_ABS:inference) AND (TITLE\_ABS:trial OR TITLE\_ABS:trials OR TITLE\_ABS:study OR TITLE\_ABS:studies) AND PUB\_YEAR:[2021 TO 2026] AND (SRC:MED OR SRC:PMC OR SRC:PPR).
\end{quote}}

A paper was included when it met four rules.
First, it proposed a new design for adaptive clinical trials in humans, or a new analysis method for adaptive trials, that is, a method of estimation, confidence intervals or tests.
Second, it evaluated the method by simulation of its operating characteristics or by a proof of one of its properties.
Third, the method was recent, as defined below.
Fourth, the paper was written in English.
Bayesian designs without frequentist control of the type I error were included when they met these rules.
Dose-finding designs for phase I trials were also included, and so were designs for phase I-II trials, which use both toxicity and efficacy outcomes to choose a dose.
The search strings contain no term for dose finding: neither dose-finding nor dose escalation nor phase I appears in them.
The database searches could therefore not find a dose-finding design whose title and abstract contain none of the terms of the first group, and the included methods may lack these designs.
Titles and abstracts were screened first.
At that step, a paper was excluded only when its title and abstract showed that it failed one of the four rules.
Every other paper was judged on its full text, and a paper whose full text could not be obtained was not included.

We grouped what the prespecified rule of an adaptive trial can change into seven features.
In the order used below to break ties, the first four are the dose, the randomization probabilities, the set of arms and the eligible population.
The last three are the sample size or the time of stopping, the levels of the components of an intervention, and the endpoint or another feature of the trial.
An intervention has components when it consists of parts whose levels can be set.
For example, the BetterBirth program, on which the center trials are modeled, has two components.
The two components are the number of launch days and the number of later coaching visits that a health center receives. Launch days are days of coaching on site at the start.
A combination of component levels is called a package.
Each included method was assigned to one of eight kinds of adaptation.
A design was assigned to the one of the seven features above that its rule changes.
A new analysis method was assigned to the eighth kind, analysis methods for adaptive trials.
A design whose prespecified rule changes more than one feature was assigned to the feature whose change is the purpose of that rule.
When two features met this criterion equally, the design was assigned to the one that comes first in the list of seven features.

The first paper of a method is its first journal paper, or its first preprint when it has no journal paper.
A method was counted as recent when the publication year of its first journal paper, as PubMed or Europe PMC records it, was 2021 or later.
A method with no journal paper was counted as recent when its first preprint appeared in 2021 or later.
An earlier online or preprint form of a journal paper did not change the year.
A later paper by the same authors was counted with the method that it extends when it adds no new decision rule and no new kind of adaptation.
Examples are a later paper that extends a method to a new type of outcome and a later paper that gives the method a new prior.
An extension with a new decision rule or a new kind of adaptation was counted as a new method.

Three further sources of papers were used.
First, we screened three preprints on the LAGO design that we knew of and that neither database indexes \citep{bing2025learn,spiegelman2026optimizingcomplexhealthintervention,bui2026addressing}.
Two of these preprints met the inclusion rules.
The third, \citet{spiegelman2026optimizingcomplexhealthintervention}, discusses the design without proposing a new method.
Second, on December 3, 2026, we searched the publications that cite the two published LAGO papers \citep{nevo2021analysis,bing2023learnasyougo}.
We searched them in Europe PMC and among the open-access publications of OpenAlex, an open index of scholarly publications and their citations.
This search found no further paper that proposes or extends the LAGO design.
Third, we searched the reference lists of the first papers of 15 methods.
These methods were chosen from the included methods, as they stood at the time of that search, by the rule given in the next paragraph.
The reference lists of the papers found in the searched reference lists were not searched in turn.

The rule uses two counts.
The number of citations of a paper was the number of distinct publications that cite it in Europe PMC or among the open-access publications of OpenAlex on December 4, 2026.
A publication found in both sources was counted once.
The number of trials that use a method was counted among the publications that cite a paper of the method.
It was the number of distinct trials whose text states that the trial uses or plans to use the method.
A trial was counted once, even when more than one of its protocol, its registry entry and its results papers cite the method.
The candidates are the included methods whose first paper had at most 30 citations.
A candidate must also be used in at most three trials.
The 15 methods were chosen among the candidates by a score.
A method scored one point for each of three properties.
The first is software that its paper names and that is publicly available.
The second is control of the type I error rate of its final inference, or of the coverage of its confidence intervals, shown by a proof or by simulation in the authors' own scenarios.
The third is the use of real trial data, or use in at least one trial.
For each of the eight kinds of adaptation, we chose the two candidates with the highest score.
Ties in the score were broken first by the lower number of citations of the first paper and then by a random draw.
The rule leaves the LAGO design out of the candidates, because Section~\ref{sec:S_search-choice} chooses it for description in any case.
Only two included methods change the components of an intervention, and one of them is the LAGO design.
For this kind of adaptation, the rule therefore chose only one method.
This method is the batch Bayesian optimization design of \citet{kaplan2020batch}, the only included method of that kind that is not a form of the LAGO design.
The rule thus chose 15 methods in all.

After that search, we corrected inclusion decisions, kinds of adaptation and counts of citations and trials, and we obtained further full texts.
The same rule, applied to the final 203 included methods, chooses 15 methods.
Of these methods, nine are among the methods whose reference lists were searched.
The reference lists of the other six were not searched.
Of these six methods, two are designs described in detail in Section~\ref{sec:S_designs}.
They are the correlated Beta design of \citet{benest2022correlated}, a dose-finding design for vaccine trials, and the design of \citet{heath2020a}, which randomizes among combinations of the doses of two drugs.
The other four are the methods of \citet{kapelner2021a}, \citet{zehetmayer2022online}, \citet{li2026bayesian} and \citet{zhu2026confidence}.
These four methods adapt the randomization probabilities or the set of arms, or correct the estimates after the selection of a subgroup (Section~\ref{sec:S_other}).
Of the papers whose reference lists were searched, six are not first papers of methods that the rule chooses from the final included methods.
Four of them, the papers of \citet{guo2026adaptive}, \citet{shan2026bayesian}, \citet{meyer2022decision} and \citet{matsuura2021optimal}, are first papers of included methods that the rule does not choose from the final included methods.
The paper of \citet{krotka2025statistical} is a later paper of the method of \citet{bofillroig2022on} and is counted with that method. The search of the reference lists found the first paper of that method.
The paper of \citet{hakhu2025censoring} was excluded on its full text.
The allocation of its design follows a schedule fixed in advance and does not depend on the outcomes observed in the trial.

PubMed returned 716 records, and Europe PMC returned 635.
Together with the preprints on the LAGO design, the searches gave 1,354 records.
We removed 572 duplicate records, that is, further copies of a record already found, and 782 distinct records remained.
Of these 782 records, 295 were excluded at title and abstract screening, and the full texts of the other 487 were sought.
The full texts of 169 of these 487 papers could not be obtained.
For these 169 papers, we found no openly accessible copy on the journal's page.
Nor did we find one by a search of their titles in Europe PMC, including its preprints, and in Crossref, a registry of scholarly publications, their digital object identifiers and their reference lists.
So 318 papers were assessed on their full text.
Leaving out the 169 papers without a full text, which had passed the screening of titles and abstracts, is a limitation of the search (Section~\ref{sec:S_limits}).
Of the 318 papers assessed, 116 were excluded on their full text, for the reasons that follow.
Of these 116 papers, 33 proposed no design or analysis method for adaptive clinical trials, and 41 applied an existing method without proposing a new one.
Another 25 concerned a method that was not recent.
Of the rest, seven reported, without an extension, a method already counted, and six evaluated the method neither by simulation nor by proof.
The last four were reviews or commentaries.
The remaining 202 papers met the inclusion rules.

Europe PMC and Crossref gave 767 reference entries for the searched reference lists.
Each source gave one entry for each reference of each searched paper.
Entries that give the same reference were counted once.
Of the distinct references, 68 had a publication year from 2021 to 2026 and were not among the 782 distinct records of the database searches and the preprints on the LAGO design.
These 68 references formed 54 records once different listings of one paper were merged.
Of these 54 records, 40 were excluded at title and abstract screening, and the full texts of the other 14 were sought.
The full texts of five of the papers sought could not be obtained, and these papers were not assessed on their full text.
For two of the five papers, the abstract was the only text obtained when the full texts were sought.
Judged again on the abstract alone, each of these two abstracts showed that the paper did not meet the inclusion rules.
Of these two papers, one proposed no design or analysis method for adaptive clinical trials, and the other applied an existing method without proposing a new one.
The other three of the five papers were not assessed and were not included.
Of the nine papers assessed on their full text, four were excluded.
Of these four, two proposed no design or analysis method for adaptive clinical trials.
Another one applied an existing method without proposing a new one, and the last one concerned a method that was not recent.
The reference lists thus added five papers that met the inclusion rules.
In all, 207 papers were included.

\subsection{Choice of the designs}\label{sec:S_search-choice}
The 207 included papers present 203 methods.
The number of methods is smaller than the number of papers.
The reason is that a later paper by the same authors that extends a method without a new decision rule or a new kind of adaptation was counted with that method (Section~\ref{sec:S_search-search}).
Of the 203 methods, 46 were assigned to the dose as the feature that their rule changes.
The dose as a feature means the dose of one drug, or the doses of two drugs given together.
Another two methods were assigned to the components of an intervention: the LAGO design and the batch Bayesian optimization design of \citet{kaplan2020batch}.

Of the 14 designs described in Section~\ref{sec:S_designs}, all but the LAGO design were chosen among the methods whose first paper had at most 10 citations.
Citations were counted as in Section~\ref{sec:S_search-search}.
This limit applies to the choice of these designs only.
It is stricter than the limit of 30 citations used to choose the methods whose reference lists were searched.
Of the 46 methods assigned to the dose, 38 met this limit.
We chose only among these 38 methods, because we aimed to describe recent designs that trial statisticians may not yet know.
We took a first paper with at most 10 citations as the sign of a design that is not yet widely known.
From these 38 methods, we chose those whose rule sets the doses of later patients from the outcomes observed so far and that have one of two aims.
The first aim is to select the dose that meets a criterion fixed before the trial.
One example of this criterion is the maximum tolerated dose.
In its common definition, the maximum tolerated dose is the highest dose whose probability of a dose-limiting toxicity, a prespecified severe side effect, is at most a target value.
Section~\ref{sec:S_designs-dose} gives the definition of the maximum tolerated dose that each design uses.
A second example is the dose that maximizes a utility, a function fixed before the trial that gives a score to each pair of efficacy and toxicity probabilities.
A third example is the lowest dose whose response probability reaches a set value.
The second aim is to estimate the dose-response curve.
A method was chosen only when its full text stated each step of the rule that changes the dose, so that the design could be implemented from the text.

Of the 46 methods assigned to the dose, 13 are designs for phase I trials, by the phase that their papers name.
We chose two of these designs for phase I trials as examples of that group.
Both are among the 38 methods within the citation limit.
The first is the design of \citet{lee2023flexible}, which estimates the maximum tolerated dose from a toxicity outcome measured on a continuous scale.
The second is the stochastic approximation design of \citet{xu2022dose}, which aims at the dose whose probability of a dose-limiting toxicity is closest to a target probability.

The choice among the methods that met the rules above was partly a matter of judgment.
The choice aimed to include designs that change the dose after each patient, after each cohort, at a number of stages fixed before the trial, or once.
A cohort is a group of patients who are enrolled and dosed together.
The choice also aimed to include designs that use efficacy alone, toxicity alone, or both, and designs that also use drug concentrations in the blood.
The chosen designs do not include every method that met these rules.
The choice gave eight published designs for one drug or vaccine, described in Section~\ref{sec:S_designs-dose}.
It gave two published designs for two drugs, the design of \citet{jimenez2022combining} and the design of \citet{willard2026bayesian}.
The method of \citet{benest2022mathematical} has two forms, described in Section~\ref{sec:S_designs-dose}.
The first form, the three-stage design, can change the allocation at up to two interim analyses, held between its three stages.
The second form, the continual design, can change the allocation before every patient.
The two forms count as one published design.

Both methods that change the components of an intervention were chosen.
The first paper of the LAGO design \citep{nevo2021analysis} had 21 citations, more than the limit of 10.
The LAGO design was chosen all the same, because it is one of the two included methods that change the components of an intervention during the trial.
The batch Bayesian optimization design of \citet{kaplan2020batch} calibrates the settings of an implanted spinal cord stimulator for a single patient.
We treat these settings as the components of that patient's treatment.

We also chose two of the included methods that change the randomization probabilities.
The first is the design of \citet{heath2020a}, which randomizes among a control arm of standard care and three combinations of the doses of two drugs.
The second is the factorial design of \citet{kotecha2024uncertainty}, which randomizes among the combinations of the levels of factors that each have two levels.
In both designs, the combinations are fixed before the trial.
The first paper of each had at most 10 citations.
The design of \citet{heath2020a} is also chosen by the rule of Section~\ref{sec:S_search-search} from the final included methods, although its reference list was not searched.
The choice of these two among the included methods that change the randomization probabilities was a matter of judgment and followed no further rule.

In total, Section~\ref{sec:S_designs} describes 14 published designs in detail.
Section~\ref{sec:S_designs-dose} describes the eight designs for one drug or vaccine.
Section~\ref{sec:S_designs-two} describes three designs for two drugs, the two chosen above and the design of \citet{heath2020a}.
Section~\ref{sec:S_designs-components} describes three designs.
Two of them, the LAGO design and the design of \citet{kaplan2020batch}, change the components of an intervention.
The third of these designs, the factorial design of \citet{kotecha2024uncertainty}, changes the randomization probabilities among the combinations of the levels of factors that each have two levels.

The simulated designs were compared in the three types of trial named in the opening of this Supplementary Material, and Section~\ref{sec:S_sim-trials} gives their settings in full.
The trials of one drug have placebo and five doses, 0.2, 0.4, 0.6, 0.8 and 1.0, as fractions of the highest dose.
The trials of two drugs give the two drugs together, with placebo.
Each drug is given at the same doses as in the trials of one drug, so the pairs of doses form a 5 by 5 grid.
In Scenarios 0 to 6 of the trials of two drugs, the response depends on the two doses only through one combined dose.
In Scenarios 7 to 10 and on the random dose-response surfaces, the response of a pair does not depend on the two doses only through one combined dose (Section~\ref{sec:S_sim-trials}).
In the center trials, health centers deliver, in stages, a package of two components, launch days and coaching visits.
In each type of trial, every design in the simulation study aims at one common goal.
The opening of this Supplementary Material defines the common goal of each type of trial, namely the goal dose, the goal pair and the goal package, and Section~\ref{sec:S_sim-trials} gives the goals in full.
Section~\ref{sec:S_impl} gives the changes we made to each simulated published design so that it aims at the common goal.
The study compares the eight simulated published designs with each other and with standard designs (Section~\ref{sec:S_sim-designs}).

In the trials of one drug, the standard designs are the fixed design and the fixed design with an interim analysis.
Like every design in these trials, the fixed design gives placebo to every fifth patient in order of enrollment.
The fixed design allocates the other patients equally to the five doses.
At the end of the trial, the fixed design uses MCP-Mod \citep{bretz2005combining,pinheiro2014model}, short for multiple comparison procedure and modeling, a standard method for dose-ranging trials with a fixed allocation.
MCP-Mod first tests for a dose-response trend under a set of candidate dose-response models and then estimates the dose-response curve to choose a dose.
The fixed design fits four candidate dose-response models of MCP-Mod on the logit scale: the linear, Emax, sigmoid Emax and quadratic models.
The fixed design averages the four fits with weights proportional to $\exp(-\mathrm{AIC}/2)$, where AIC is the Akaike information criterion of each model.
It then selects the lowest dose that meets two conditions.
First, the shared safety rule of Section~\ref{sec:S_sim-trials} has not closed the dose.
Second, the averaged fitted response probability of the dose is at least 0.50 plus a margin.
The margin is the cutoff of the fixed design, a tuning constant set in each kind of trial (Table~\ref{tab:supp_v3_tuning}).
The fixed design selects no dose when no open dose meets these conditions (Section~\ref{sec:S_sim-designs}).
Two tuning constants concern the trend test: whether the fixed design first applies the MCP-Mod test of a dose-response trend, as in the standard MCP-Mod procedure, and the one-sided level of that test (Section~\ref{sec:S_sim-designs}).
Table~\ref{tab:supp_v3_tuning} gives, for each kind of trial, whether the chosen tuning setting applies this test.

The fixed design with an interim analysis holds one interim analysis once half of the patients not on placebo have been enrolled.
At that analysis, it computes, for each dose, the posterior probability that the response probability of the dose is at least 0.50.
This posterior uses a Beta(0.5, 0.5) prior and the response outcomes observed at that dose.
The design drops each dose whose posterior probability is below 0.10, and it keeps every dose at which no outcome has been observed.
The design then proceeds as the fixed design among the doses kept.
When no open dose is kept, the trial stops and selects no dose.

In the trials of two drugs, the standard designs are the fixed 3 by 3 factorial and the fixed 5 by 5 factorial.
The fixed 3 by 3 factorial gives each pair of the doses 0.2, 0.6 and 1.0 of the two drugs equally often.
The fixed 5 by 5 factorial gives every pair of the five doses equally often.
In the center trials, the standard designs are the fixed package, the fixed factorial design, and factorial screening, then roll-out (Section~\ref{sec:S_sim-designs}).
The fixed package gives every intervention center the planned starting package of the scenario, which Section~\ref{sec:S_sim-trials} defines.
This package is three launch days and five visits in every scenario of the center trials except Scenario 2, in which it is one launch day and one visit.
The fixed factorial design gives nine packages.
They are the combinations of 1, 3 or 5 launch days with 1, 20.5 or 40 visits.
The number of visits is treated as a continuous quantity, and its middle level, 20.5, is the midpoint of 1 and 40.
The fixed factorial design assigns the nine packages to the intervention centers in successive blocks of nine centers.
Each block receives the nine packages in a random order.
The main center trial has 24 intervention centers, and the larger center trial has 48.
Each package is therefore given to two or three intervention centers in the main center trial and to five or six intervention centers in the larger center trial.

Factorial screening, then roll-out, gives a 2 by 2 factorial to the intervention centers of the first stage.
This factorial combines the lowest and the highest level of each component.
The design then gives one package to all later intervention centers.
To choose it, the design fits a logistic regression of the outcomes of the intervention and control centers of the first stage on the delivered components and birth volume.
The package given to the later centers is the cheapest package whose fitted outcome probability at a center of mean birth volume is at least 0.60 plus a margin.
The design searches for this package on a grid of 0.1 launch day by 1 visit.
This margin is a tuning constant, and Table~\ref{tab:supp_v3_tuning} gives its chosen value.
When no package meets this condition, the design gives the package of five launch days and 40 visits.
At the end of the trial, the design selects a package by the same rule from a fit to the outcomes of all stages (Section~\ref{sec:S_sim-designs}).

Of the designs chosen for one drug or vaccine, four were simulated in the trials of one drug.
The first is the method of \citet{benest2022mathematical}, which we ran as two designs, the three-stage design and the continual design.
The others are the correlated Beta design of \citet{benest2022correlated}, the stochastic approximation design of \citet{xu2022dose} and the quasi-likelihood design of \citet{tian2024bayesian}, which drops doses between its stages.
Of the designs chosen for two drugs, the designs of \citet{jimenez2022combining} and of \citet{willard2026bayesian} were simulated in the trials of two drugs.
The design of \citet{heath2020a} has a test of non-inferiority and a response-adaptive randomization, whose probabilities change with the outcomes observed so far.
We ran its randomization without the test in the trials of one drug and in the center trials (Section~\ref{sec:S_sim-designs}).
We did not run it in the trials of two drugs, where its three listed pairs would cover three of the 25 pairs of the grid.
In the trials of one drug, it randomizes among the three listed doses 0.2, 0.6 and 1.0, and we call this design randomization among listed doses.
In the center trials, it randomizes among three listed packages, and we call this design randomization among listed packages.
The listed packages are one launch day and one visit, three launch days and 20 visits, and five launch days and 40 visits.
The LAGO design was run in all three types of trial.

In total, the trials of one drug compare nine designs.
Of these designs, seven are adaptive, and they come from six chosen published designs.
The adaptive designs are the three-stage and continual designs, the correlated Beta, stochastic approximation and quasi-likelihood designs, randomization among listed doses, and the LAGO design on stages of patients.
The other two are the standard designs, the fixed design and the fixed design with an interim analysis.
The trials of two drugs compare five designs: the designs of \citet{jimenez2022combining} and \citet{willard2026bayesian}, the LAGO design on stages of patients, the fixed 3 by 3 factorial and the fixed 5 by 5 factorial.
The center trials compare three adaptive designs with the three standard designs of the center trials (Section~\ref{sec:S_sim-designs}).
The three adaptive designs are randomization among listed packages and two forms of the LAGO design.
The two forms differ in their number of stages.
We call them the LAGO design with three stages and the LAGO design with two stages.
For both forms, as for the fixed factorial design and factorial screening, then roll-out, the tuning chose whether the outcome model has a term for each stage, which allows for a drift in the outcome over the stages.
We added this stage term to the published model.
Randomization among listed packages was also run with another list.
In this list, the package of three launch days and five visits takes the place of the middle package of three launch days and 20 visits.
The fixed package and randomization among listed packages, with either list, were run only in the main center trial at an intracluster correlation of 0.10 (Section~\ref{sec:S_sim-designs}).
The results with the second list are in the row ``Randomization among a second list of packages'' of Table~\ref{tab:supp_v3_centers}.

A design was simulated only when its rule could use a binary response to aim at the common goal.
The stochastic approximation design was published with a target probability of a dose-limiting toxicity, and we gave it a target response probability of 0.50.
We added a selection threshold to this design, to the correlated Beta design and to randomization among listed doses.
The selection threshold is a tuning constant (Table~\ref{tab:supp_v3_tuning}).
A dose is selected only when the posterior probability that its response probability is at least 0.50 reaches the selection threshold.
For the stochastic approximation design, this posterior uses a Beta(1, 1) prior and the outcomes of the patients at that dose alone.
For the correlated Beta design, it is the design's own posterior, which also uses the outcomes at neighboring doses (Section~\ref{sec:S_impl}).
We also entered the outcomes of the placebo patients in the model of the correlated Beta design, at dose 0 (Section~\ref{sec:S_impl}).
Entering the placebo patients at dose 0 is our change.
In the paper of \citet{benest2022correlated}, dose 0 is the smallest dose that clinicians would consider, not placebo.

The other six chosen designs were not simulated, for the reasons that follow.
The design of \citet{lee2023flexible} was not simulated, because it needs a toxicity outcome measured on a continuous scale.
Two phase I-II designs for cancer trials were not simulated, because they need drug concentrations in the blood.
These designs are the pharmacokinetics integrated dose-schedule finding (PKIDS) design of \citet{lu2024bayesian} and the pharmacometrics-enabled design of \citet{yuan2024pharmacometrics}.
The design of \citet{fayette2023robust} estimates, at the end of the trial, the minimum effective dose.
The minimum effective dose is the lowest dose whose effect over placebo reaches a prespecified clinically important difference.
The design was not simulated, for two reasons.
First, its rule does not aim at the common goal.
At its one interim analysis, the design chooses, for the second half of the patients, the doses and visit times that maximize a compound D-optimality criterion over four candidate dose-response curves.
Section~\ref{sec:S_designs-dose} defines the criterion and the curves.
A larger value of this criterion means that the parameters of the four candidate curves would, taken together, be estimated more precisely.
The criterion does not depend on whether a dose has a response probability of at least 0.50.
Second, the design of \citet{fayette2023robust} needs repeated continuous measurements on each patient, whereas every simulated trial observes one binary response per patient.

The factorial design of \citet{kotecha2024uncertainty} was not simulated, because its rule does not aim at the common goal.
Each of its factors has two levels, for example a drug given or not, or given at a low or a high dose.
At the end of the trial, the design computes for each combination the posterior probability that its response probability exceeds that of control, and it keeps the combinations whose posterior probability is above a cutoff.
Among them, it recommends the combination with the largest 10\% quantile of the posterior distribution of the difference between its response probability and that of control.
The design does not aim at a combination whose response probability reaches a set value.
The design of \citet{kaplan2020batch} was not simulated, for two reasons.
First, it chooses the settings of a device for a single patient.
It chooses them from that patient's daily report of whether the setting of the day was preferred to that of the day before.
Every simulated trial, by contrast, enrolls at least 60 patients or gives packages to at least 24 intervention centers, and it observes a binary outcome on each patient.
Second, in the one scenario that we checked, the authors' published code did not reproduce the mean time to stopping calibration that their paper reports.
In the first scenario of \citet{kaplan2020batch}, that of a nearly indifferent patient, only the stimulation frequency is calibrated, and calibration is planned for 12 months.
In this scenario, with the authors' published code, the mean time to stopping calibration over 33 simulated patients was 2.30 months, with Monte Carlo standard error 0.39.
\citet{kaplan2020batch} reported a mean of 6.71 months (Section~\ref{sec:S_checks}).

Of the 15 methods that the rule of Section~\ref{sec:S_search-search} chooses from the final included methods, 11 are not among the 14 designs, and Section~\ref{sec:S_other} describes them more briefly.
These 11 methods adapt a feature of the trial other than the dose or the components of an intervention, or they are new analysis methods.
None of them was simulated.

\subsection{What was recorded for each design and method}\label{sec:S_search-record}
For each of the 14 designs and the 11 other methods, we recorded from its full text the problem it solves, its model and its assumptions.
We also recorded its rule step by step: when the dose, the package or another feature of the trial is changed, from which outcomes, and by which formula.
In addition, we recorded what the authors prove about the method, for example the validity of a final test in large samples, the consistency of an estimated dose or the convergence of the randomization.
We also recorded whether the authors chose a cutoff by simulation so that an error rate takes a stated value in one stated simulation setting.
The error rate is either the type I error of a final test or the probability of selecting a dose, combination or package when none meets the design's own target.
The column ``Proof, or cutoff set by simulation'' of Table~\ref{tab:S_methods_full} gives each design one of three classes.
The first class, proof, is a proof of a stated property.
The second class, cutoff set by simulation, is a cutoff of the final decision chosen by simulation so that a named error rate takes a stated value in the one setting given in the cell.
The third class, none, means neither.
For a design with both a proof and a cutoff set by simulation, the cell gives both.
Finally, we recorded the constants that must be fixed before the trial, for example prior parameters, cohort sizes and cutoffs for posterior probabilities.
We also recorded the scenarios of the authors' simulations, the designs they compared their method with, the software, and the limitations that the authors state.
Section~\ref{sec:S_designs} and Table~\ref{tab:S_methods_full} give an advantage and a disadvantage for each of the 14 designs.
Each advantage and each disadvantage is a property of the design that its authors state, taken from these records, or a property that our simulations found.
For the eight simulated published designs, each property that our simulations found is stated through an operating characteristic defined in Section~\ref{sec:S_sim-measures}.
The operating characteristics are the probability of correct selection, the probability of false selection and the mean number of interim analyses or dose decisions.
They also include the rejection rate of the final test, the probability of a false positive conclusion, the probability of a confirmed selection and the probability of phase III success.
In the drug trials, they also include the mean proportion of patients on unsafe doses and the mean trial duration.
In the center trials, they also include the cost ratio and the shortfall, which is the proportion of trials whose selected package is below the goal.

\section{The designs in detail}\label{sec:S_designs}
This section describes in full the 14 published designs that change, while the trial is running, the dose of one drug or vaccine, the doses of two drugs, or the components of an intervention.
Section~\ref{sec:designs} and Table~\ref{tab:designs} of the main text summarize these designs.
The section also describes 11 methods published from 2021 to 2026 that do not change the dose or the intervention (Section~\ref{sec:S_other}).
Of these methods, nine change another feature of the trial.
The features that they change are the randomization probabilities, the significance levels, the set of arms, the eligible population, the sample size, the stopping rules, the endpoint and the final test.
The other two methods correct the point estimates and the confidence or credible intervals after an arm or a subgroup has been selected.
Section~\ref{sec:S_designs-dose} describes the eight designs that change the dose of one drug or vaccine.
Section~\ref{sec:S_designs-two} describes the three designs that change the doses of two drugs.
Section~\ref{sec:S_designs-components} describes the three designs that change the components of an intervention or the randomization among combinations of the levels of factors.

Table~\ref{tab:S_methods_full} summarizes each of the 14 designs of Sections~\ref{sec:S_designs-dose} to~\ref{sec:S_designs-components}.
For each design, the table gives what is changed and when, the outcomes used to make the change, and the software.
The table also gives the kind of evidence for the design.
The authors may prove a property of the design, set a cutoff by simulation so that a named error rate takes a stated value, do both, or do neither.
Section~\ref{sec:S_search-record} defines these four kinds of evidence.
The table then gives one advantage and one disadvantage of the design, and whether we simulated the design.
Each advantage or disadvantage is a property of the design's rules, a result reported in the design's paper, or a result of our simulations.
An example of a property of the rules is the absence of a stopping rule for toxicity.
An example of a reported result is the proportion of patients treated at doses above the maximum tolerated dose in the simulations of \citet{xu2022dose}.
In that paper, the maximum tolerated dose is the dose whose probability of a dose-limiting toxicity is closest to a target probability.
Section~\ref{sec:S_designs-dose} gives this definition and the different definition used by \citet{lee2023flexible}.

\paragraph{How the designs were compared}
The simulation study compares eight of the published designs with each other and with standard designs.
The other designs were not simulated, and the notes to Table~\ref{tab:S_methods_full} give the reason for each.
The standard designs are the designs that fix the doses, pairs or packages before the trial, or change them once by a prespecified rule (Section~\ref{sec:S_sim-designs}).
In the drug trials, which are the trials of one drug and of two drugs, a trial setting is a kind of trial apart from its limit on false selection.
Kinds of trial that differ only in this limit therefore share one trial setting and the same simulated trials.
In the center trials, a trial setting is one combination of the intracluster correlation and the numbers of centers, and the numbers of centers fix the level of the final test.
Section~\ref{sec:S_sim} gives the scenarios and trial settings of the simulation study.
Section~\ref{sec:results} of the main text gives the results of the simulation study, and Section~\ref{sec:S_results} gives the results of every design in every kind of trial.

The designs are compared with common random numbers.
In each scenario, the first simulated trial of every design uses the same stream of random numbers, and so do the second, the third and every later trial.
In the drug trials, this stream is also the same in every trial setting.
In the center trials, the stream is the same in the three kinds of trial of the main center trial, which differ only in the intracluster correlation (described below).
The larger center trial has more centers, so its random numbers do not match those of the main center trial.
The outcomes still differ between designs and between trial settings, because they depend on the doses, pairs or packages that each design assigns.
A difference between two designs in one scenario and trial setting is therefore estimated from paired simulated trials.
In the drug trials, a difference between two trial settings for one design is also estimated from paired simulated trials (Section~\ref{sec:S_sim}).
In the center trials, the differences between these three kinds of trial of the main center trial are also estimated from paired simulated trials.

In the trials of one drug, every design may assign only the doses 0.2, 0.4, 0.6, 0.8 and 1.0, expressed as fractions of the highest dose.
The only exception is the kind of trial with 10 dose levels, in which the doses are 0.1, 0.2, \ldots, 1.0 (Section~\ref{sec:S_sim-trials}).
Every fifth patient in order of enrollment receives placebo (Section~\ref{sec:S_sim-trials}).

Every design simulated in the trials of one drug follows the shared safety rule (Section~\ref{sec:S_sim-trials}), which has two parts.
First, no patient receives a dose more than one level above the highest dose given so far, with the planned starting dose of 0.6 counted as given.
Second, a dose and all higher doses are closed for the rest of the trial once two conditions hold at that dose.
The first condition is that at least three patients not on placebo have an observed toxicity outcome at the dose.
The second condition is that the posterior probability that the toxicity probability of the dose exceeds 0.30, computed from a Beta(0.5, 0.5) prior and the toxicity outcomes observed at that dose, is above 0.80.
An open dose is a dose that the second part has not closed.
For the quasi-likelihood and stochastic approximation designs, an open dose must also not have been closed by their own rules for toxicity.
Every design of the drug trials may select only a dose or pair at which at least three patients not on placebo have an observed outcome by the end of the trial (Section~\ref{sec:S_sim-measures}).

\paragraph{Standard designs of the trials of one drug}
The standard designs of the trials of one drug are the fixed design and the fixed design with one interim analysis.
The fixed design plans equal numbers of patients not on placebo at the five doses, in blocks of the five doses.
The first block is in increasing order of dose, and later blocks are in random order (Section~\ref{sec:S_sim-designs}).
The shared safety rule does not allow a planned dose when the dose is closed or lies more than one level above the highest dose given so far.
The patient then receives the highest allowed dose below the planned dose.
Every design simulated in the trials of one drug handles in this way a dose that the shared safety rule does not allow.
The three-stage design, the quasi-likelihood design and randomization among listed doses plan each stage within the doses allowed at its start, so they cannot give dose 1.0 in their first stage.
The fixed design can give dose 1.0 from its first block on.
The shared safety rule can also close the goal dose.
On the random curves with a goal, the goal dose was closed at the end of 0.19 to 0.23 of the trials of the fixed design with five doses and of 0.28 with 10 dose levels.
No design can select a closed dose, so this limits the correct selection of every design.
Once a dose and all higher doses are closed, the highest open dose also receives the patients planned at the closed doses, because such a patient receives the highest allowed dose below the planned one.

At the end of the trial, the fixed design fits four dose-response models for the response probability on the logit scale: the linear, Emax, sigmoid Emax and quadratic models.
The four models are the candidate models that we specified for MCP-Mod \citep{bretz2005combining,pinheiro2014model}, the method introduced in Section~\ref{sec:S_search-choice}.
In MCP-Mod as published, a multiple contrast test, with one contrast for each candidate model, first tests the null hypothesis of a flat dose-response curve.
The candidate models whose contrasts are significant at the level of the test are then the only models fitted to estimate the dose-response curve.
To construct the optimal contrasts of this test, one for each candidate model, we used a placebo response probability of 0.30 for every candidate curve.
Every candidate curve also had a response probability of 0.50 at the highest dose.
For the Emax and sigmoid Emax candidates, the doses for half the asymptotic effect were 0.2 and 0.5, respectively.
In the sigmoid Emax candidate, the Hill exponent, the power of the dose, was 3.
The quadratic candidate was proportional, up to an additive constant and a positive scale factor, to $d+b d^{2}$, where $d$ is the dose and $b$ was set to \ensuremath{-}0.7.
Table~\ref{tab:supp_v3_tuning} gives, for each kind of trial, whether the chosen tuning setting of the fixed design applies the multiple contrast test.
Without this test, the fixed design fits all four candidate models and averages them, as described next.

As in MCP-Mod for a binary outcome, the models are fitted by generalized least squares to the estimated log odds of response.
At each dose given and on placebo, entered as dose 0, the log odds of response are estimated from the patients with an observed outcome.
The weights are the inverses of the estimated variances of these log odds.
At a dose at which none or all of the $n$ patients with an observed outcome responded, the log odds have no finite estimate.
There we estimate the response probability by $(x+0.5)/(n+1)$ in place of $x/n$, where $x$ is the number of responses.
In the estimated variance of the log odds, we also use $n+1$ in place of $n$.
The two corrections are ours and are not part of MCP-Mod.
The fixed design then averages the four fitted curves on the logit scale with Akaike weights, which are proportional to $\exp(-\mathrm{AIC}/2)$.
Here AIC is the generalized Akaike information criterion of the generalized least squares fit of each model.
The criterion is a weighted sum of squares over placebo and the doses given.
Each term is the squared difference between the estimated and the fitted log odds, divided by the estimated variance of the estimated log odds.
Twice the number of parameters of the model is added to this sum.
The fixed design transforms the average back to the probability scale.
The fixed design then selects the lowest open dose whose averaged fitted response probability is at least 0.50 plus a margin.
The design selects no dose when no open dose reaches this value.
The margin is the cutoff of the fixed design, and it is a tuning constant.
The tuning of Section~\ref{sec:S_tuning} sets the margin in each kind of trial, and Table~\ref{tab:supp_v3_tuning} gives its value.
Whether the multiple contrast test of MCP-Mod is applied before the selection is also a tuning constant.
In the tuning settings that apply the test, the fixed design averages only the candidate models whose contrasts are significant at the one-sided level of the test, which is also a tuning constant.
When no contrast is significant at that level, the design selects no dose (Section~\ref{sec:S_sim-designs}).

The fixed design with one interim analysis holds this analysis once half of the patients not on placebo have been enrolled.
At that analysis, it drops every dose at which the posterior probability that the response probability is at least 0.50 is below 0.10.
The posterior probability comes from a Beta(0.5, 0.5) prior and the response outcomes observed at the dose.
A dose is kept, whatever its posterior probability, when no patient given that dose has an observed response outcome at that analysis.
The design then plans equal numbers of the remaining patients not on placebo, in blocks in random order, at the doses that were kept and were open at the interim analysis.
A planned dose that is closed later is handled as in the fixed design.
At the end, the design selects among the kept doses that are still open, by the rule of the fixed design.
When no dose is both kept and open at the interim analysis, enrollment stops there and no dose is selected.

\paragraph{Standard designs of the trials of two drugs and of the center trials}
In the trials of two drugs, the standard designs are the fixed 3 by 3 factorial and the fixed 5 by 5 factorial (Section~\ref{sec:S_sim-designs}).
The fixed 3 by 3 factorial allocates the patients not on placebo equally to the nine pairs of the doses 0.2, 0.6 and 1.0 of each drug.
The fixed 5 by 5 factorial allocates them equally to every pair of the doses 0.2, 0.4, 0.6, 0.8 and 1.0 of each drug.

The center trials are modeled on the BetterBirth trial, in which health facilities received a coaching program to help birth attendants use the World Health Organization Safe Childbirth Checklist.
Section~\ref{sec:S_sim-trials} describes how the center trials follow this trial.
In our center trials, each intervention center delivers a package of two components, and the control centers deliver no package.
The first component is the number of launch days, the days of coaching at the center when the program starts.
The second component is the number of coaching visits after the launch.
Each patient in a center trial has a binary outcome, whether oxytocin was given to the mother after birth (Section~\ref{sec:S_sim-trials}).
The standard designs of the center trials are the fixed package, the fixed factorial design, and factorial screening, then roll-out.
The fixed package assigns the planned starting package of the scenario to every intervention center for the whole trial.
The planned starting package is chosen before the trial and is the same in every scenario of the center trials except Scenario 2.
Section~\ref{sec:S_sim-trials} gives both packages.
Throughout the trial, the fixed factorial design assigns the intervention centers to the nine packages of a 3 by 3 factorial in the two components, in blocks of nine centers in random order.
Section~\ref{sec:S_sim-designs} gives the three levels of each component.
The main and the larger center trial both enroll their centers in three stages, except under the LAGO design with two stages, and Section~\ref{sec:S_sim-trials} gives the number of centers in each stage.
Factorial screening, then roll-out, assigns the intervention centers of the first stage to the four packages of a 2 by 2 factorial of the lowest and the highest level of each component.
Factorial screening, then roll-out, assigns the intervention centers of all later stages to one package, chosen among the packages on a grid from the lowest to the highest level of each component.
The grid has steps of 0.1 launch day and 1 visit.
The package chosen is the one with the lowest cost per center (Section~\ref{sec:S_sim-trials}) whose outcome probability is at least 0.60 plus a margin that is a tuning constant.
The design estimates this outcome probability for a center of mean birth volume.
The estimate comes from a logistic regression of the outcomes of the intervention and control centers of the first stage on the delivered components and birth volume.
When no package on the grid reaches this value, the design assigns the package with the highest level of both components (Section~\ref{sec:S_sim-designs}).
At the end of the trial, the design selects a package by the same rule from a fit to all stages, and it selects no package when no package on the grid meets the rule.

\paragraph{Designs compared in the trials of one drug}
The three-stage and the continual designs come from one paper \citep{benest2022mathematical}.
The two designs count as a single published design, but they are simulated as two designs.
The trials of one drug compare nine designs.
The nine designs are the two standard designs, the three-stage, continual, correlated Beta, stochastic approximation and quasi-likelihood designs of Section~\ref{sec:S_designs-dose}, the LAGO design on stages of patients, and randomization among listed doses. After results had been seen, we added a third fixed design, the fixed design with the LAGO final rule (Section~\ref{sec:S_further-rule}).
In the trials of one drug, we applied the LAGO design with the patients of each stage in place of the centers of a stage and with the dose in place of the package (Section~\ref{sec:S_sim-designs}).
Randomization among listed doses applies, in the trials of one drug, the response-adaptive randomization of \citet{heath2020a} (Section~\ref{sec:S_designs-two}), which was published for three listed pairs of doses of two drugs.
Randomization among listed doses does not include the non-inferiority test of the design of Heath et al.
The listed doses are three of the five doses, 0.2, 0.6 and 1.0 (Section~\ref{sec:S_impl}).

\paragraph{Tuning, goals and limits}
The tuning constants of every design, the standard designs included, are the constants of its rules whose values we chose by simulation (Section~\ref{sec:S_tuning}).
A dose or pair is safe when its true toxicity probability is at most 0.30, and unsafe otherwise.
The goal dose is the lowest safe dose whose true response probability is at least 0.50.
The goal pair is the safe pair with the smallest total dose whose true response probability is at least 0.50.
Among pairs with the same total dose, the pair with the smaller difference between its two doses comes first.
When this difference is also equal, the pair with the smaller dose of the first drug comes first (Section~\ref{sec:S_sim-trials}).
The goal package is the package with the lowest cost per center whose true outcome probability is at least 0.60.
The true outcome probability of a package is that of a new center of mean birth volume, averaged over the random center effect (Section~\ref{sec:S_sim-trials}).
A selected dose or pair is correct when it is safe and its true response probability is from 0.50 to 0.60, both included.
Section~\ref{sec:S_sim-measures} defines a correct package.
The probability of correct selection is the proportion of simulated trials that select a correct dose, pair or package.
On the random curves, surfaces and center models, the probability of correct selection is computed over the curves, surfaces and center models that have a goal.
A scenario without a goal dose or pair is one in which no safe dose or pair has a true response probability of at least 0.50.
A scenario without a goal package is one in which no package has a true outcome probability of at least 0.60.
The probability of false selection is the proportion of simulated trials that select a dose, pair or package in a scenario without a goal dose, pair or package.

In each kind of trial, the tuning used scenarios without a goal dose, pair or package and random tuning curves with a goal (Section~\ref{sec:S_tuning}).
In the drug trials, the tuning scenarios without a goal are dose-response curves or surfaces, and in the center trials they are sets of true outcome probabilities of the packages.
None of the tuning scenarios is among the reported scenarios (Section~\ref{sec:S_sim-trials}).
In the trials of one drug, the reported scenarios are Scenarios 0 to 8 and the 5,000 random dose-response curves.
In the trials of two drugs, the reported scenarios are Scenarios 0 to 10 and the 5,000 random surfaces.
In the center trials, the reported scenarios are Scenarios 0 to 9, Scenario 1 with full effects and the 5,000 random center models at each intracluster correlation.
In Scenario 1 with full effects, the log odds ratios per launch day and per visit are twice those of Scenario 1.

There are two planned trials, one for the drug trials and one for the center trials, and the other kinds of trial change one or more of their settings.
The planned trial of the drug trials has 100 patients, a limit on false selection of 0.10, and enrollment that continues while outcomes are pending.
The outcome delay is the time from the enrollment of a patient to the observation of the response, and in this trial it is 0.25 times the enrollment period.
The enrollment period is the number of patients divided by the enrollment rate of two patients per week.
The outcome delay divided by the enrollment period is the delay ratio of Section~\ref{sec:S_sim-trials}.
The planned trial of the center trials is the main center trial at an intracluster correlation of 0.10 (Section~\ref{sec:S_sim-trials}).

The trials of one drug have 23 kinds of trial (Section~\ref{sec:S_sim}).
In 12 of them, enrollment continues while outcomes are pending, with one kind of trial for each combination of a number of patients, 60, 100, 200 or 300, and a delay ratio, 0, 0.25 or 0.50.
In four kinds of trial of one drug, the limit on false selection is 0.05 or 0.20 in place of 0.10.
In two kinds of trial of one drug, toxicity is observed after a delay equal to a quarter of the response delay.
In the last kind of trial of one drug, the drug has 10 dose levels.
In four kinds of trial of one drug, enrollment is paused at each interim analysis, with 100 or 200 patients and a delay ratio of 0.25 or 0.50.
With paused enrollment, enrollment stops at each interim analysis until the outcome time of the last enrolled patient has passed, and then resumes at the same rate.
At each interim analysis, every enrolled patient who has not dropped out therefore has an observed outcome.
The fixed design has no interim analysis, so paused enrollment does not change it.
The results of the fixed design with paused enrollment equal those with continued enrollment at the same number of patients and delay ratio.
The continual, correlated Beta and stochastic approximation designs were not run with paused enrollment (Section~\ref{sec:S_sim}).
These three designs change the dose before each patient or each cohort of three patients.
With paused enrollment, each patient or cohort would wait for the outcomes of all patients enrolled before it, so a trial of these designs would last at least the number of patients or cohorts times the outcome delay.

The trials of two drugs have six kinds of trial (Section~\ref{sec:S_sim}).
Each kind of trial of two drugs has 100 or 200 patients, the limit 0.05, 0.10 or 0.20, a delay ratio of 0.25 and continued enrollment.

The center trials have six kinds of trial.
Each kind of center trial is the main center trial or the larger center trial at an intracluster correlation of 0.02, 0.10 or 0.362, on the latent logistic scale of Section~\ref{sec:S_sim-trials}.
Each design of the center trials was tuned and run at each of the limits 0.05, 0.10 and 0.20 on false selection, in every kind of center trial in which it was run.
The fixed package and randomization among listed packages, with either of its two lists, were run only in the main center trial at an intracluster correlation of 0.10.
Every other design of the center trials was run in every kind of center trial.
Section~\ref{sec:S_sim} gives the numbered scenarios run in each kind of trial.

The larger center trial has 48 intervention and 16 control centers, twice as many as the main center trial.
The final test of the larger center trial is one-sided at level 0.020 instead of 0.025.
The level was lowered because, at level 0.025, the final test of the larger center trial had a rejection rate under no effect above 0.025.
The rejection rate under no effect is the proportion of simulated trials in which the final test rejected in Scenario 0 of the center trials, in which no package has an effect.
In separate runs with the fixed package and a level of 0.025, this rate in the larger center trial was from 0.030 to 0.036 over the intracluster correlations 0.02, 0.10 and 0.362.
Section~\ref{sec:S_sim-measures} gives the rate at each intracluster correlation.

Two limits were imposed when the tuning constants were chosen.
The first is the limit on false selection.
The limit on false selection applies to the largest false selection over the tuning scenarios without a goal dose, pair or package, and it is 0.10 unless the kind of trial has another limit.
The second is the limit on unsafe doses, which applies in the drug trials only.
The limit on unsafe doses concerns the mean proportion of patients on unsafe doses or pairs (Section~\ref{sec:S_sim-measures}).
The mean proportion is the proportion of the enrolled patients not on placebo who receive an unsafe dose or pair, averaged over the simulated trials, and it includes the patients who drop out.
For the limit, this mean proportion was also averaged over the random tuning curves, and the average was required to be at most 0.20.

A tuning setting of a design is one combination of values of its tuning constants other than the cutoff of its final selection rule.
For each design, we ran a list of at most 14 settings of the constants that change how patients or centers are allocated.
Each run was scored at every value of the constants that change only the final selection, for example whether the fixed design applies the multiple contrast test.
For each tuning setting, the cutoff of the final selection rule was set so that the largest false selection over the tuning scenarios without a goal equaled the limit on false selection.
Among the tuning settings that met the limit on unsafe doses, we chose the one with the highest mean probability of correct selection on the random tuning curves.
Table~\ref{tab:supp_v3_tuning} gives the chosen setting and cutoff of each design in each kind of trial.
In every kind of trial of one drug, the largest false selection of every design in tuning was at the limit or below it (Section~\ref{sec:S_tuning}).
Each tuning scenario without a goal was run on 1,000 simulated trials per setting, so an estimated false selection near 0.10 has a Monte Carlo standard error of about 0.009.

\paragraph{Where the limits were exceeded}
Neither limit was imposed on the reported scenarios, so an estimate in a reported scenario can be larger than its limit.
The paragraphs from here to Section~\ref{sec:S_designs-dose} list the designs, numbered scenarios and random curves in which this happened.
The estimate is either the probability of false selection or the mean proportion of patients on unsafe doses or pairs.
The probability of false selection is compared with the limit on false selection of the kind of trial.
The limit on false selection is 0.10, or 0.05 or 0.20 in the kinds of trial that have another limit.
The mean proportion of patients on unsafe doses or pairs is compared with 0.20.
In tuning, the limit on unsafe doses applied to the mean over the random tuning curves, whereas each value below is that of a single scenario.
We count a value as an exceedance when, on unrounded values, it lies more than two Monte Carlo standard errors (Section~\ref{sec:S_sim-measures}) above the limit.
Every count of exceedances below uses this rule, and every standard error below is a Monte Carlo standard error.
Each numbered scenario was simulated 2,000 times in each kind of trial, except Scenario 0 of the trials of one drug and Scenarios 0 and 7 of the center trials, which were simulated 5,000 times, and Scenarios 6 and 10 for two designs of two drugs (Section~\ref{sec:S_further-two}).
One trial was simulated on each of the 5,000 random dose-response curves, random surfaces or random center models of each kind of trial.

In the trials of one drug, Scenarios 0, 6 and 7 have no goal dose, so every selection in them is a false selection.
The 23 kinds of trial of one drug give 212 combinations of a design with a kind of trial, the fixed design with the LAGO final rule included, and so 636 combinations with Scenario 0, 6 or 7.
In none of these 636 combinations was the estimated probability of false selection larger than the limit.
At the limit of 0.10, the largest estimate of any design was 0.089 (standard error 0.006).
The quasi-likelihood design gave this estimate, with 60 patients and no delay.
Of the 5,000 random curves, 3,203 have no safe dose that reaches 0.50 among the doses 0.2, 0.4, 0.6, 0.8 and 1.0.
In the kind of trial with 10 dose levels, 3,144 of the curves have no safe dose that reaches 0.50 among its doses.
On these curves, the probability of false selection is estimated by the proportion of trials that selected a dose.
The estimate was not larger than the limit in any of the 212 combinations of design and kind of trial, with standard errors of at most 0.006.
At the limit of 0.10, it was at most 0.076.

In the trials of two drugs, Scenarios 0, 6 and 10 have no goal pair.
In Scenario 10, the two drugs act in synergy, but no safe pair reaches 0.50.
In the trials of two drugs, the six kinds of trial give 30 combinations of a design with a kind of trial, and so 90 combinations with Scenario 0, 6 or 10.
In 43 of the 90 combinations, the estimated probability of false selection was larger than the limit.
In 24 of these combinations, the estimate was more than two standard errors above the limit, and none of these 24 combinations was in Scenario 0.
Of these 24 counted exceedances, 12 came from the LAGO design on stages of patients, in Scenarios 6 and 10 of each kind of trial of two drugs.
Of the other counted exceedances, five came from the fixed 5 by 5 factorial, five from the design of \citet{jimenez2022combining} and two from the fixed 3 by 3 factorial.
The largest excess over the limit came from the LAGO design on stages of patients with 200 patients at the limit of 0.20.
In Scenario 10, this design gave an estimate of 0.291 (standard error 0.010).
The standard errors of the counted estimates were at most 0.011.

In the center trials, Scenarios 0 and 7 have no goal package.
There are 198 combinations of a design of the center trials, a kind of center trial, a limit and Scenario 0 or 7.
In none of them was the estimated probability of false selection larger than its limit.
At the limit of 0.10, these estimates were at most 0.037.

In the trials of one drug, the 212 combinations of design and kind of trial give 1,908 combinations with one of Scenarios 0 to 8.
In 101 of them, the mean proportion of patients on unsafe doses was more than two standard errors above 0.20, with standard errors of at most 0.006.
Of these 101 exceedances, 93 were in Scenario 7, in which only an unsafe dose reaches 0.50.
The exceedances in Scenario 7 lie in 18 of the 23 kinds of trial of one drug.
In each of these 18 kinds of trial, the fixed design has one of these exceedances.
The largest value was 0.424 (standard error 0.002), for the continual design in Scenario 7 with 60 patients and a delay ratio of 0.50.
The chosen setting of the continual design in this kind of trial draws doses at random before any outcome has been observed.
Of the other eight exceedances, five came from randomization among listed doses in Scenarios 0, 1 and 6, all with a delay ratio of 0.50, with continued or paused enrollment.
Dose 1.0, one of the three listed doses of this design, is unsafe in these scenarios.
The other three came from the continual design with 60 patients and the same delay ratio, in Scenarios 0, 4 and 6.
The largest of these eight values was 0.264, and their standard errors were at most 0.005.
In four further combinations, three of them in Scenario 7 and one in Scenario 1, the mean proportion was larger than 0.20 but not more than two standard errors above it.
On the random curves, the mean proportion of patients on unsafe doses was at most 0.140 for every design in every kind of trial of one drug.

In the trials of two drugs, the 30 combinations of design and kind of trial give 330 combinations with a numbered scenario.
In 28 of them, the mean proportion of patients on unsafe pairs was more than two standard errors above 0.20, with standard errors of at most 0.004.
Of these 28, 25 came from the design of \citet{willard2026bayesian}, which exceeded the limit in every kind of trial of two drugs.
The largest value of this design was 0.406 (standard error 0.004), with 200 patients at the limit of 0.10.
The other three exceedances came from the fixed 5 by 5 factorial with 100 patients, one at each of the limits 0.05, 0.10 and 0.20, all in Scenario 7.
In Scenario 7 of the trials of two drugs, only drug 1 raises the response.
Each of these three values was 0.235 (standard error at most 0.001), because the allocation of this design does not depend on the limit.

\afterpage{\scriptsize
\setlength{\tabcolsep}{3pt}
\setlength{\LTcapwidth}{\textwidth}
\renewcommand{\arraystretch}{1.15}
\begin{longtable}{>{\raggedright\arraybackslash}p{0.11\dimexpr\textwidth-48pt\relax}>{\raggedright\arraybackslash}p{0.13\dimexpr\textwidth-48pt\relax}>{\raggedright\arraybackslash}p{0.11\dimexpr\textwidth-48pt\relax}>{\raggedright\arraybackslash}p{0.18\dimexpr\textwidth-48pt\relax}>{\raggedright\arraybackslash}p{0.08\dimexpr\textwidth-48pt\relax}>{\raggedright\arraybackslash}p{0.15\dimexpr\textwidth-48pt\relax}>{\raggedright\arraybackslash}p{0.15\dimexpr\textwidth-48pt\relax}>{\raggedright\arraybackslash}p{0.09\dimexpr\textwidth-48pt\relax}}
\caption{This table lists the 14 published designs of Section~\ref{sec:S_designs}, which change the dose of one drug or vaccine, the doses of two drugs, or the components of an intervention during the trial.
Two of them, the designs of Heath et al. and of Kotecha et al., change the randomization among dose pairs or among combinations of factor levels that are fixed before the trial.
The table extends Table~\ref{tab:designs} of the main text.
Each cell of the column ``Proof, or cutoff set by simulation'' begins with Proof, Cutoff set by simulation, both, or None.
Proof means that the authors state a property of the design and give or cite a proof of it.
Cutoff set by simulation means that the authors chose a cutoff of the final decision by simulation, so that a named error rate takes a stated value in the one setting that the cell gives.
For the LAGO design, a second row, ``LAGO design (continued)'', gives in this column how we changed its final selection in our center trials and how we tuned it.
Each advantage and disadvantage is a property of the design's rules, a result reported in the design's paper, or a result of our simulations.
The numbers in the columns of advantages and disadvantages come from the design's own paper unless the cell says otherwise.
The last column says whether the design was simulated and therefore compared with the other designs in Section~\ref{sec:results} of the main text: Yes, In part, or No.
Section~\ref{sec:S_impl} lists the changes we made to each simulated design.
The notes say why a design was not simulated, which part of a design was simulated, and how a design was adapted to our trials.}\label{tab:S_methods_full}\\
\hline
Design & What changes, and when & Outcomes used for the change & Proof, or cutoff set by simulation & Software & One advantage & One disadvantage & Compared in Sec\-tion~\ref{sec:results} of the main text \\
\hline
\endfirsthead
\multicolumn{8}{l}{Table~\ref{tab:S_methods_full} (continued)}\\
\hline
Design & What changes, and when & Outcomes used for the change & Proof, or cutoff set by simulation & Software & One advantage & One disadvantage & Compared in Sec\-tion~\ref{sec:results} of the main text \\
\hline
\endhead
\hline
\endfoot
\multicolumn{8}{l}{\textit{Designs that change the dose of one drug or vaccine}}\\*
Design of Lee \citep{lee2023flexible}
& Dose for the next patient or cohort, after each one
& Toxicity measured on a continuous scale
& Proof: the paper states as a theorem that the posterior distribution of the maximum tolerated dose is consistent at every true value in the dose range.
Doob's theorem is a general result on the consistency of posterior distributions.
A proof by this theorem would give the result only when the model is correct, and only for almost every true maximum tolerated dose under the prior.
The proof is in an appendix that was not available to us.
The main text does not show that the theorem holds when each dose is chosen from earlier outcomes.
No error rate is controlled.
& No software given
& The design uses toxicity measured on a continuous scale, not only whether a dose-limiting toxicity occurred.
Each new dose is the $\alpha$-quantile of the posterior distribution of the maximum tolerated dose, where $\alpha$ is a small probability fixed before the trial, 0.001 to 0.1 in the paper.
The posterior probability that a new dose exceeds the maximum tolerated dose is therefore at most $\alpha$.
& The recommended dose is the dose given to the last patient or cohort. When $\alpha$ is below 0.5 and neither rounding nor the rule of never lowering the dose is used, this dose lies, by construction, below the posterior median of the maximum tolerated dose given the outcomes before that patient or cohort.
In every simulated setting of the paper, the median recommended dose was below the true maximum tolerated dose.
The toxicity outcome on a continuous scale is assumed to have normal errors with constant variance.
& No\textsuperscript{a} \\
Design of Lee \citep{lee2023flexible} (continued)
& & & & & The paper offers three options: rounding each dose to listed levels, never lowering the dose, and a cap on the increase from one patient or cohort to the next.
Each of the first two options can give a dose above the $\alpha$-quantile, and the bound then no longer holds.
With the cap, the posterior probability that a new dose exceeds the maximum tolerated dose remains at most $\alpha$.
& & \\
Three-stage and continual designs of Benest et al. \citep{benest2022mathematical}
& Continual design: dose for the next participant, after each one.
Three-stage design: doses for the second third of the participants, after the first third, and for the last third, after the second third
& Binary immune response and graded side effects
& None
& Python code on GitHub
& The designs search a continuous dose range.
The designs allow the response to fall at high doses.
& The utility that ranks the doses depends on weights that must be fixed before the trial.
The weights are a weight for an immune response and, for each grade of side effect, a weight for its harm, called a disability weight (Section~\ref{sec:S_designs-dose}).
The designs have no stopping rule for toxicity.
The designs were studied only in simulated scenarios, not in a real trial.
& Yes \\
Stochastic approximation design \citep{xu2022dose}
& Dose for the next cohort of three patients, after each cohort
& Binary dose-limiting toxicity at the doses in the same subinterval of the dose range as the current dose.
The dose range, rescaled to lie between 0 and 1, is split into equal subintervals.
The authors recommend three subintervals for up to six doses and five subintervals for seven or more doses
& Proof: the authors state that the design is coherent.
Coherence means that the design never raises the dose after a dose-limiting toxicity at the current dose and never lowers it after an outcome without one.
The authors refer to a proof in a supplement that was not available to us.
The paper does not say how coherence applies to a cohort of three in which one or two of the three patients have a dose-limiting toxicity.
The next dose is set by a straight line fitted to the outcomes in the subinterval, and a second rule applies once at least 12 patients have received the current dose.
The second rule compares the estimated probability of a dose-limiting toxicity at that dose with an interval around the design's target probability of a dose-limiting toxicity.
The second rule can break coherence.
Coherence can therefore hold at most for the rule that fits a straight line to the outcomes in the subinterval.
No error rate is controlled.
& R code for simulation and an online R Shiny app
& The design uses the actual dose values, not their ranks.
In each of the 20 scenarios of its paper with a prespecified dose-toxicity curve, the design treated, among the designs compared, the lowest proportion of patients at doses above the maximum tolerated dose.
& The straight line that sets the next dose may be fitted to the outcomes at only one or two doses.
The design cannot stop for toxicity before 12 patients have been treated at the lowest dose.
& Yes \\
Correlated Beta design of Benest et al. \citep{benest2022correlated}
& Dose for the next cohort of six participants, after each cohort
& Binary efficacy, and binary toxicity when the utility includes it.
The utility is the score that ranks the doses: the efficacy probability, or a function of the efficacy and toxicity probabilities (Section~\ref{sec:S_designs-dose})
& None
& Python code on GitHub
& The design assumes no shape of the dose-response curve.
The design searches a grid of 101 doses.
& The design has no rules for stopping or for escalation.
The design uses binary outcomes only.
& Yes \\
Pharma\-co\-kinetics integrated dose-schedule finding (PKIDS) design of Lu et al. \citep{lu2024bayesian}
& Dose and schedule for the next cohort, after each cohort
& Toxicity, efficacy and drug concentrations in the blood
& None
& Code on GitHub
& The design models toxicity and efficacy as functions of drug exposure, the area under the concentration-time curve of the drug in the blood, so the outcomes at each dose and schedule are used in the estimates for all pairs of dose and schedule.
The design stops when no pair of dose and schedule is admissible.
A pair is admissible when two posterior probabilities exceed their cutoffs.
The first is the posterior probability that the toxicity probability of the pair is below a prespecified upper limit.
The second is the posterior probability that the efficacy probability of the pair is above a prespecified lower limit.
& The design assumes that dose and schedule act only through drug exposure.
Each cohort waits until the drug concentrations, toxicity and efficacy of the previous cohort are known.
& No\textsuperscript{a} \\
Pharma\-co\-metrics-\allowbreak enabled design of Yuan et al. \citep{yuan2024pharmacometrics}
& Phase I: dose for the next cohort, after each cohort (cohorts of three patients in the paper's simulations).
Phase II: randomization among doses, changed after each cohort (cohorts of 10 patients in the paper's simulations)
& Drug concen\-trations and toxicity in phase I.
Efficacy and toxicity in phase II
& None
& R with JAGS (Just Another Gibbs Sampler), no code given
& The design reuses the concentration data that phase I trials collect.
One protocol covers both dose escalation and a randomized comparison of doses.
& The design assumes a pharmacokinetic model with one compartment, for intravenous dosing.
In phase II, each change of the randomization waits for the efficacy outcomes of the previous cohort, which in the setting of the paper are usually known after 12 weeks of treatment.
& No\textsuperscript{a} \\
Quasi-likelihood design \citep{tian2024bayesian}
& Doses dropped and randomization changed, at the start of each stage after the first
& Binary toxicity, and binary, ordinal, bounded or continuous efficacy
& Cutoff set by simulation for the test of proof of concept, the test of whether any dose is more effective than placebo.
The cutoff gives a familywise type I error of 0.05 in one null scenario.
The paper states this null scenario only for a continuous efficacy outcome.
& R code on GitHub
& One model handles binary, ordinal, bounded and continuous efficacy outcomes.
The design uses toxicity to drop doses during the trial.
& Three cutoffs must be chosen: one for proof of concept, one for dropping a dose for toxicity and one for futility.
The weight of toxicity in the utility and the weights of the allocation must be chosen as well.
The outcomes of each stage must be observed before the patients of the next stage are randomized.
& Yes \\
Design of Fayette et al. \citep{fayette2023robust}
& Doses and visit times for the second half of the patients, once
& Repeated continuous measurements of efficacy in the first half of the patients
& None.
No hypothesis is tested.
& Extension of a beta release of the R package PFIM (population Fisher information matrix). Availability not stated
& The D-optimality criterion of a design under a model is the determinant of its Fisher information matrix to the power one over the number of parameters.
The doses and visit times of the first stage maximize the compound D-optimality criterion, which combines these criteria under four candidate dose-response models (note b).
The relative D-efficiency under a model is the D-optimality criterion of the design divided by that of the D-optimal design for the model.
In the authors' simulated trial of 300 patients, the design in one stage that maximizes the compound criterion had a relative D-efficiency of 0.92 to 0.98 under each of the four models.
& The second stage waits until all patients of the first stage have completed follow-up.
& No\textsuperscript{b} \\
\multicolumn{8}{l}{\textit{Designs that change the doses of two drugs}}\\*
Design of Jim\'enez and Tighiouart \citep{jimenez2022combining}
& Dose pair, from a continuous range, for each patient of the next cohort, after each cohort.
The paper's simulations use cohorts of two patients in stage I, which uses toxicity only, and of five patients in stage II, which uses toxicity and response
& Binary toxicity in stage I.
Binary toxicity and response in stage II
& None.
The final test asks whether the recommended pair has a response probability above 0.15, that of standard care.
In the authors' simulations, the type I error of this test was 0.07 to 0.29 in seven null scenarios and about 0.5 in the eighth.
& R and JAGS code on GitHub
& The maximum tolerated dose curve is the set of dose pairs whose probability of a dose-limiting toxicity is 0.33, the paper's target.
After each cohort of stage II, the design re-estimates this curve from the toxicity outcomes of all patients.
The design uses the response outcomes of stage I and needs no fixed grid of doses.
& No bound on the type I error is proved, and no cutoff of the test is set by simulation to bound it.
The design applies only to drugs whose toxicity and response both rise with the dose of each drug.
In stage II the design assigns only dose pairs on the estimated curve, and it recommends a pair on that curve.
The best pair is the pair with the highest response probability among the pairs with a probability of a dose-limiting toxicity of at most 0.33.
When toxicity and response both rise with the dose of each drug and the curve lies within the dose ranges, the best pair lies on the curve.
Otherwise the best pair may lie off the curve, where the design does not search.
& Yes \\
Design of Willard et al. \citep{willard2026bayesian}
& In the paper, a dose pair is chosen for the next cohort of each patient subgroup, after each cohort.
In our trials of two drugs, a dose pair is chosen for each new cohort of three patients not on placebo.
The Gaussian process models of efficacy and toxicity are refitted only once at least two patients not on placebo have an observed outcome.
Until then, each new cohort receives the pair of the previous cohort, starting from the planned starting pair (Section~\ref{sec:S_designs-two})
& Continuous efficacy and toxicity
& None.
The authors compared cutoffs for early stopping by simulation, but they chose none of them, and they set no cutoff so that an error rate takes a stated value.
& R and Stan code in the online supplement of the paper
& The design does not assume that efficacy or toxicity rises with the dose.
The design chooses a separate pair for each patient subgroup.
& The design allows higher doses on a fixed schedule, whatever the toxicity.
In the paper's scenarios with the large difference between the toxicity curves of the two subgroups, the probability of recommending the best pairs of both subgroups in the same trial was about 0.10.
An unsafe pair has a true toxicity probability above 0.30.
In our trials of two drugs, this design had 66 combinations of a numbered scenario and a kind of trial.
In 25 of them, the mean proportion of patients on unsafe pairs was more than two Monte Carlo standard errors above 0.20.
Every kind of trial of two drugs had at least one such combination.
The largest value was 0.406 (Monte Carlo standard error 0.004), in the kind of trial with 200 patients and the limit 0.10, in the scenario in which the drugs act in synergy.
In tuning, the limit of 0.20 applied to the mean over the random tuning surfaces (Section~\ref{sec:S_designs}).
& Yes \\
Design of Heath et al. \citep{heath2020a}
& Random\-ization among three listed dose pairs of the two drugs, changed at five interim analyses.
A fixed 40\% of the patients receive standard care
& Adequate sedation, under-sedation or over-sedation of each patient
& Cutoff set by simulation, for a probability of 0.05 of a false claim of non-inferiority in one configuration of success probabilities.
The probabilities of success, that is, of adequate sedation, were 0.97 for standard care and 0.792 for the pair with the highest true success probability, which is lower by exactly the non-inferiority margin of 0.178.
The success probabilities of the other two pairs were 0.742 and 0.692.
& Code in the online supplement of the paper
& One trial both selects the pair and compares it with standard care.
In one scenario of the authors' simulations, with success probabilities 0.93, 0.88 and 0.83 for the three pairs, the truly best pair received the most patients in 83\% of the trials.
& The probability of a false claim of non-inferiority is set to 0.05 at one configuration only.
The paper does not restate the success probability of standard care for each scenario.
In every scenario, the number of non-inferior pairs that the paper reports agrees with a success probability of 0.97 for standard care, and the paper reports no other value.
The sample size is set by a target average length of a 95\% posterior interval, without regard to the adaptive randomization or the selection of a pair.
& In part\textsuperscript{e} \\
\multicolumn{8}{l}{\textit{Designs that change the components of an intervention or the randomization among combinations of factor levels}}\\*
LAGO design \citep{nevo2021analysis,bing2023learnasyougo}
& Package recommended to the centers of the next stage, after each stage
& Outcomes of all earlier stages, with the package each center actually delivered
& Proof: the estimates of the component effects are consistent and asymptotically normal, and the Wald test of no component effect has its nominal type I error asymptotically.
These properties hold as the number of patients per center grows, with the number of centers fixed and each center's share of the patients converging to a constant.
The properties need a correct logistic model and recommended packages that converge in probability to fixed packages.
The properties also need outcomes of a stage that depend on earlier stages only through the recommended package, and no random center effect.
Finally, the delivered package must not be related to other causes of the outcome given the measured center characteristics.
& R package LAGOtrials on the Comprehensive R Archive Network (CRAN)
& Under the null hypothesis of no package effect, a test of intervention against control centers that has its nominal type I error without adaptation also has this type I error under the LAGO design.
This property holds if the assignment of centers to intervention or control does not depend on earlier outcomes.
The package is chosen by optimization criteria set before the trial. With the criterion of the first LAGO papers, which we used, the cost of each component enters the choice, and the recommended package is the cheapest one estimated to reach the design's target outcome probability (Section~\ref{sec:S_designs-components} names the other criteria).
& Consistency and nominal coverage are proved only as the number of patients per center grows, with the number of centers fixed.
With this criterion, the design also gives a confidence set for the true cheapest package that reaches the design's target outcome probability.
Asymptotic 95\% coverage of this set is proved only when that package has exactly the target outcome probability.
Measured center characteristics must explain the differences between centers.
& Yes\textsuperscript{f} \\
LAGO design (continued)
& & & In our center trials, in place of the published recommendation, each LAGO design selected at the end of the trial the first package on its estimated path of cheapest packages whose one-sided lower confidence bound for the outcome probability was at least 0.60.
The bound is for an intervention center of mean birth volume.
The tuning chose whether the outcome model has a term for each stage, which is our addition. The tuning also compared two variances for this bound, the published model-based variance and the CR2 variance by center \citep{clubsandwich}.
The CR2 variance by center is a sandwich variance that treats the patients of a center as one cluster and is corrected for a small number of centers (Section~\ref{sec:S_designs-components}).
With each variance, the confidence level was set by simulation so that the largest false selection over the tuning scenarios without a goal package equaled 0.10.
False selection here means selecting a package in a tuning scenario in which no package has a true outcome probability of at least 0.60.
& & & & \\
LAGO design (continued)
& & & The model-based variance ignores the correlation of patients within a center.
With it, the LAGO design with three stages needed a confidence level of 0.9997 in the main center trial at intracluster correlation 0.10, against 0.897 with the CR2 variance.
Of the two variances, the tuning chose the one with the higher mean probability of correct selection on the random tuning curves.
& & & & \\
Batch Bayesian optimization design of Kaplan and Murray \citep{kaplan2020batch}
& Calibration is the search for the best settings of one patient's spinal cord stimulator.
At each monthly clinic visit until calibration stops, a batch of eight settings is stored in the stimulator.
Of these settings, two are kept from the previous batch and six are chosen from all settings
& Daily report by the patient of whether that day's setting was preferred to the previous day's
& None.
The cutoffs of the rules that stop calibration early were chosen by simulation, but not so that an error rate takes a stated value.
& R functions on GitHub
& The design never needs more than the eight settings that the device can store.
The design estimates the patient's preference for settings not yet tried.
& The paper does not compare the design with programming the device by settings fixed in advance.
The paper reports no use in patients, and all its results come from simulations.
& No\textsuperscript{c} \\
Factorial Bayesian uncer\-tainty directed design of Kotecha et al. \citep{kotecha2024uncertainty}
& Randomi\-zation probabilities among the combinations of the levels of factors with two levels each, changed after every patient.
The combinations are fixed before the trial
& Binary outcomes observed before the next patient is randomized
& Cutoff set by simulation: each cutoff gives a probability of 0.10 of a false recommendation in one null scenario.
A false recommendation is the recommendation of a combination when every combination has the control response probability.
The allocation is set by one of four quantities of posterior uncertainty, which the authors call measures of posterior uncertainty (Section~\ref{sec:S_designs-components}).
The cutoff is set separately for each quantity and each scenario of the paper.
Proof: for one of the four quantities, the total posterior variance of the model coefficients, the allocation proportions converge almost surely to a fixed allocation.
The convergence needs a correct logistic model with fixed true coefficients and a uniform prior.
The convergence also needs a lower bound on each randomization probability and a unique solution of the equations that define the limiting allocation.
& R code on GitHub and in the online supplement of the paper
& The allocation is chosen to reduce the posterior uncertainty about a target quantity fixed before the trial.
The paper has seven scenarios in which at least one combination has a higher true response probability than control.
The authors compared the design with equal randomization and with Thompson sampling, which randomizes in proportion to the posterior probability that each combination is best.
One quantity is the posterior variance of the difference between the largest response probability and that of control.
With this quantity, the design recommended a combination with a higher true response probability than control more often than both equal randomization and Thompson sampling, in each of the seven scenarios.
& The probability of a false recommendation is set to 0.10 only in the null scenario at which each cutoff was set.
Delayed outcomes were studied only with the quantity based on the difference from control and a single delay of four weeks.
& No\textsuperscript{d} \\
Design of Kotecha et al. (continued)
& & & & & Another quantity is the entropy of the posterior distribution of which combination is best.
With the entropy, the probability of recommending a combination with a higher true response probability than control was higher than with equal randomization and with Thompson sampling in six of the seven scenarios.
& & \\
\hline
\multicolumn{8}{p{\dimexpr\textwidth-6pt\relax}}{\textsuperscript{a}Not simulated.
The design of Lee needs toxicity measured on a continuous scale, and the PKIDS and pharmacometrics-enabled designs need drug concentrations in the blood.
The simulated trials observe only binary outcomes, which give neither toxicity on a continuous scale nor drug concentrations.
A design was simulated only when its rule could use a binary response to aim at the common goal of the simulation study (Section~\ref{sec:S_search-choice}).
In the drug trials, the common goal is the lowest safe dose, or the safe pair with the smallest total dose, whose true response probability is at least 0.50.
A dose or pair is safe when its true toxicity probability is at most 0.30.
In the center trials, the common goal is the package with the lowest cost per center whose true outcome probability is at least 0.60.
The design of Willard et al. was simulated although its models are for continuous outcomes.
We changed the design so that it treats the binary response and toxicity outcomes as continuous outcomes (Section~\ref{sec:S_designs-two}).}\\
\multicolumn{8}{p{\dimexpr\textwidth-6pt\relax}}{\textsuperscript{b}Not simulated, for two reasons.
First, the second stage of the design of Fayette et al. does not aim at a dose that reaches a set response probability.
The second stage chooses the doses and visit times that maximize a criterion of the Fisher information matrix of both stages together.
The matrix of both stages is the sum of the matrix of the first stage and that of the planned second stage.
The criterion is the compound D-optimality criterion, with weights from the fit of the first stage, or the D-optimality criterion of one candidate model.
That model has the smallest Akaike information criterion in the fit of the first stage (Section~\ref{sec:S_designs-dose}).
The compound criterion is the weighted geometric mean of the D-optimality criteria under the four candidate dose-response models.
Second, the design needs repeated continuous measurements on each patient, whereas the simulated trials have one binary response per patient.}\\
\multicolumn{8}{p{\dimexpr\textwidth-6pt\relax}}{\textsuperscript{c}Not simulated.
The design chooses the settings of a device for a single patient from that patient's daily paired preferences.
Every simulated trial instead assigns doses or packages to 60 to 300 patients or to 32 or more centers and observes a binary outcome on each patient.
The design was also not simulated because our check of the authors' code did not meet the pass rule of our checks, which the note to Table~\ref{tab:S_checks} gives.
We ran the code for the first scenario of the paper, which is that of a nearly indifferent patient.
Over 33 simulated patients, calibration stopped after a mean of 2.30 months (Monte Carlo standard error 0.39).
This mean is about 11 standard errors below the 6.71 months reported in the paper (Section~\ref{sec:S_checks}).}\\
\multicolumn{8}{p{\dimexpr\textwidth-6pt\relax}}{\textsuperscript{d}Not simulated.
The design of Kotecha et al. does not aim at the common goal of the simulation study, and each of its factors has two levels.
The design recommends a combination that is credibly better than control, that is, one whose posterior probability of a higher response probability than control exceeds a cutoff.
The simulated trials instead aim at the common goal given in note a.}\\
\multicolumn{8}{p{\dimexpr\textwidth-6pt\relax}}{\textsuperscript{e}The response-adaptive randomization of the design of Heath et al. was simulated without its non-inferiority test.
In the trials of one drug, it was run as randomization among listed doses: the lowest, the middle and the highest dose.
In the center trials, it was run as randomization among listed packages.
The design was not run in the trials of two drugs.}\\
\multicolumn{8}{p{\dimexpr\textwidth-6pt\relax}}{\textsuperscript{f}The design was published for packages given to centers in stages.
Its use with stages of patients in the trials of one drug and of two drugs is our adaptation, which we call the LAGO design on stages of patients (Section~\ref{sec:S_impl}).}\\
\end{longtable}
\normalsize}
\setlength{\tabcolsep}{3pt}\renewcommand{\arraystretch}{1.15}

\subsection{Designs that change the dose of one drug or vaccine}\label{sec:S_designs-dose}
The eight published designs of this section use the outcomes observed in earlier patients or participants to change the dose of one drug or vaccine given to later ones.
One of them, the pharmacokinetics integrated dose-schedule finding (PKIDS) design of \citet{lu2024bayesian}, also changes the dosing schedule.
Together, the three-stage and continual designs of \citet{benest2022mathematical} count as one of these eight designs (Section~\ref{sec:S_designs}).
The three-stage, continual and correlated Beta designs were proposed for vaccine trials.
In the descriptions of these three designs, we write participants, and in the descriptions of the other designs and in our simulated trials, we write patients.

The paragraphs below describe first the design of \citet{lee2023flexible}, the continual design of \citet{benest2022mathematical}, the stochastic approximation design of \citet{xu2022dose} and the correlated Beta design of \citet{benest2022correlated}.
Each of these four designs changes the dose after each patient, participant or cohort.
A cohort is a group of patients or participants who are enrolled and dosed together.
The PKIDS design of \citet{lu2024bayesian} and the pharmacometrics-enabled dose optimization design of \citet{yuan2024pharmacometrics} also change the dose after each cohort.
The pharmacometrics-enabled dose optimization design is called the pharmacometrics-enabled design below.
The three-stage design changes the doses at two interim analyses, after the first and after the second third of the participants, and it is described in the same paragraph as the continual design.
The quasi-likelihood design of \citet{tian2024bayesian}, described next, randomizes the patients of its first stage equally among the doses.
At the start of each later stage, the design drops doses and changes the randomization probabilities among the remaining doses.
The number of stages is at most a prespecified number.
The design of \citet{fayette2023robust}, described last, chooses at its one interim analysis the doses and visit times of the second half of the patients.

The designs also differ in the outcomes from which they choose the doses.
The design of \citet{lee2023flexible} uses a toxicity outcome measured on a continuous scale.
The stochastic approximation design uses a binary dose-limiting toxicity, that is, whether a patient had a prespecified severe side effect during a set observation period.
The three-stage and continual designs use a binary immune response together with graded side effects.
The correlated Beta design uses a binary efficacy response, with or without a binary toxicity.
The quasi-likelihood design uses a binary, ordinal, bounded or continuous efficacy outcome together with a binary toxicity.
The PKIDS and the pharmacometrics-enabled designs use toxicity and efficacy together with drug concentrations in the blood.
The design of Fayette et al.\ uses repeated continuous measurements of efficacy on each patient.

None of the eight designs comes with a proof that the type I error, or another error rate of its final decision, is controlled.
The papers on two designs each state a property of the design and give its proof outside the main text, in an appendix or a supplement.
Neither the appendix nor the supplement was available to us, and neither property concerns an error rate.
The first is the design of \citet{lee2023flexible}.
In this design, a dose-limiting toxicity is a value of the continuous toxicity outcome at or above a prespecified cut point.
The maximum tolerated dose (MTD) is the highest dose whose probability of a dose-limiting toxicity is at most a target probability.
A theorem states that, for every true MTD in the dose range, the posterior distribution of the MTD concentrates at the true MTD as the number of patients grows.
The paper rests this theorem on Doob's theorem, a general result of Bayesian theory that gives consistency of the posterior distribution only for almost every true parameter value under the prior.
The argument could therefore establish the result only for almost every true MTD under the prior.
The argument also assumes that the model is correct and that Doob's theorem applies when each dose is chosen from the outcomes of earlier patients.
The main text of the paper of \citet{lee2023flexible} does not show that Doob's theorem applies when the doses are chosen in this way (paragraph on the design below).
The paper also argues that, as the number of patients grows, the proportion of patients with a dose-limiting toxicity is at most the target probability almost surely.
The argument bounds the probability of a dose-limiting toxicity at each assigned dose by the target.
The dose rule, however, does not ensure that the assigned dose stays at or below the true MTD.

The second is the stochastic approximation design.
The authors state that the design is coherent and refer to a proof in a supplement that was not available to us \citep{xu2022dose}.
Coherent means that the design never raises the dose after a dose-limiting toxicity at the current dose and never lowers it after an outcome without one.
After the first dose-limiting toxicity, the design has two dose rules, and the paragraph on the design below explains why the claim of coherence can hold at most for one of them.

Among the eight designs, only the quasi-likelihood design has a cutoff set by simulation so that a named error rate takes a stated value \citep{tian2024bayesian}.
The cutoff belongs to the final test of whether at least one dose is more effective than placebo.
The authors say that a positive result of this test establishes proof of concept.
The cutoff was set so that the familywise type I error of this test is 0.05 in one null scenario with a continuous outcome (paragraph on the design below).

In our simulated trials of one drug, the operating characteristics of every design compared are defined from the goal dose and the correct doses (Sections~\ref{sec:S_sim-trials} and~\ref{sec:S_sim-measures}).
Both are defined in the paragraph on tuning, goals and limits of Section~\ref{sec:S_designs}.
The response and the toxicity of each simulated patient are binary and independent given the dose.
Both are observed a fixed time after enrollment, and in all but two kinds of trial the two times are equal (Section~\ref{sec:S_sim-trials}).
In the planned trial of one drug, the delay of both outcomes is 0.25 times the enrollment period, and enrollment continues while outcomes are pending.
Each patient drops out with probability 0.10, independently of dose and outcomes.
No outcome of a patient who drops out is observed (Section~\ref{sec:S_sim-trials}).
In addition to its own rules, every design simulated in the trials of one drug follows the shared safety rule (paragraph on how the designs were compared in Section~\ref{sec:S_designs}, and Section~\ref{sec:S_sim-trials}).
When every dose is closed, enrollment stops and no dose is selected.
A dose that a design selects but that is closed at the end of the trial counts as no selection.

Of the eight published designs of this section, we simulated four (Section~\ref{sec:S_sim}).
The simulated designs are the three-stage and continual designs of \citet{benest2022mathematical}, the correlated Beta design, the stochastic approximation design and the quasi-likelihood design.
The three-stage and continual designs count as one published design, but we ran them as two designs.
The design of \citet{lee2023flexible} was not simulated, because it needs a toxicity outcome measured on a continuous scale, whereas the simulated trials record toxicity as binary.
The PKIDS and pharmacometrics-enabled designs were not simulated, because they need drug concentrations in the blood, which the simulated trials do not generate.
The design of \citet{fayette2023robust} was not simulated, for two reasons.
First, its interim analysis chooses the doses and visit times that maximize a D-optimality criterion, not a dose that reaches a set response probability.
A D-optimality criterion increases with the determinant of the Fisher information matrix of the model parameters.
In one form, the criterion is a weighted geometric mean of the D-optimality criteria of four candidate curves, with Akaike weights.
In the other form, it is the D-optimality criterion of the single curve with the smallest Akaike information criterion (paragraph on the design below).
Second, the design needs repeated continuous measurements on each patient, whereas the simulated trials have one binary response per patient.

Each of the four simulated published designs of this section was modified so that the dose it selects approximates the goal dose.
The stochastic approximation design was published to look for the dose whose probability of a dose-limiting toxicity is closest to a target probability.
We set it instead to look for the dose whose response probability is closest to 0.50, the response probability that defines the goal dose.
The dose closest to 0.50 need not be the goal dose, because a dose whose response probability lies just below 0.50 can be closer to 0.50 than the goal dose is.

The modifications, all listed in Section~\ref{sec:S_impl}, include a selection threshold, which we added to the correlated Beta design and the stochastic approximation design.
With this threshold, a dose may be selected only if the posterior probability that its response probability is at least 0.50 reaches the selection threshold.
The selection threshold is a tuning constant (Table~\ref{tab:supp_v3_tuning}).
For randomization among listed doses, a selection rule with this threshold is one of two selection rules in the list of tuning settings (Section~\ref{sec:S_impl}).
In the correlated Beta design, this posterior probability comes from the correlated Beta model.
In place of the published selection rule, the design selects the lowest open dose whose posterior probability reaches the selection threshold.
In the stochastic approximation design, this posterior probability comes from a Beta(1, 1) prior and the response outcomes at that dose alone.
In 17 of the 19 kinds of trial in which the stochastic approximation design was run, its chosen tuning setting also includes a change of ours that can move the selected dose up (Table~\ref{tab:supp_v3_tuning}).
In the other kinds of trial, the design selects the dose that its own rule gives.
The design splits the doses, rescaled to lie between 0 and 1, into equal subintervals (paragraph on the design below).
For this change, a straight line is fitted to the response outcomes of the patients treated at doses in the subinterval that contains the current dose.
The posterior mean of the dose at which this line reaches a response probability of 0.50 is then computed.
When this posterior mean lies above the dose that the design's own rule selects, the selected dose is moved up.
The new dose is the lowest dose with observed patients at or above the posterior mean, if there is one.
The resulting dose is selected only if its posterior probability reaches the selection threshold.

The modifications also include two further changes to the correlated Beta design.
The outcomes of placebo patients are entered at dose 0 of its model, although in the published design dose 0 is the smallest dose that clinicians would consider, not placebo.
The grid of 101 doses of the correlated Beta design is restricted to dose 0 and the five doses that every design may give in our trials.

We made three other changes to the simulated designs.
The first changes the utility of the three-stage, continual and correlated Beta designs.
The second changes the target of the quasi-likelihood design.
The third changes the selection rules of the three-stage, continual and quasi-likelihood designs.
In the three-stage, continual and correlated Beta designs, the utility of dose $d$ is $\min\{p(d), 0.50\} - \kappa\,d$.
Here $p(d)$ is the fitted response probability of dose $d$ in the three-stage and continual designs, and a draw from its updated Beta distribution in the correlated Beta design.
The cost per unit of dose, $\kappa$, is a tuning constant (Table~\ref{tab:supp_v3_tuning}).
The utility has no toxicity term.
In our trials, toxicity therefore enters the allocation and selection rules of these three designs only through the shared safety rule.
In the quasi-likelihood design, the paper's target response is the placebo response probability plus a prespecified difference.
In place of this target, the design uses the response probability 0.50 of the goal dose, both in the allocation and in the selection.
The three-stage and continual designs select the lowest open dose whose fitted response probability is at least 0.50 plus a margin.
The margin is a tuning constant.
We use this rule in place of the published selection of the dose with the highest predicted utility.
In every tuning setting, the quasi-likelihood design selects no dose unless proof of concept is established.
When proof of concept is established, the design selects the lowest open dose not dropped whose posterior mean response probability, made nondecreasing in dose, is at least 0.50.
In the chosen tuning setting of every kind of trial, we use this rule in place of the published selection of the dose whose estimated mean efficacy is closest to the target.
The cutoff for proof of concept is a tuning constant of this design (Table~\ref{tab:supp_v3_tuning}).
The chosen value of this cutoff was above the value 0.991 of the authors' code in 22 of the 23 kinds of trial of one drug (Section~\ref{sec:S_impl}).
In every kind of trial of one drug, the tuning rule of Section~\ref{sec:S_tuning} chose the cutoff under the limits on false selection and on unsafe doses.
The cutoff was not set so that the familywise type I error is 0.05.
In the stochastic approximation design, the selection threshold is the cutoff of the final selection rule.
The tuning set this cutoff in each kind of trial (Section~\ref{sec:S_tuning} and Table~\ref{tab:supp_v3_tuning}).
Without this threshold, the final selection of the design would have no cutoff that the tuning could set to bring false selection down to the limit.
The probability of false selection of this design without the threshold was not estimated in the simulation reported here.

The simulations in the designs' own papers used trial sizes other than that of our planned trial of one drug, which has 100 patients, 80 of them not on placebo (Section~\ref{sec:S_sim-trials}).
Each paragraph below gives the rules and results of one design as its own paper reports them, with the trial sizes, scenarios, operating characteristics and comparator designs of that paper's simulations.
The published results cannot be compared directly with ours in Section~\ref{sec:S_results}, for three reasons.
First, the papers aim at other targets than our goal dose: the MTD, the dose with the highest utility, the minimum effective dose, or the doses and visit times that maximize a D-optimality criterion.
Second, the papers use other scenarios and trial sizes.
Third, the papers do not choose their design constants under the limits on false selection and on unsafe doses.
Both limits are defined in the paragraph on tuning, goals and limits of Section~\ref{sec:S_designs} and in Section~\ref{sec:S_tuning}.
The papers on the three-stage and continual designs \citep{benest2022mathematical} and on the correlated Beta design \citep{benest2022correlated} used 100 simulated trials per scenario.
With 100 simulated trials, the mean over the simulated trials of a quantity between 0 and 1 has a Monte Carlo standard error of at most 0.05.
Examples of a quantity between 0 and 1 are a proportion of trials and the true efficacy at the recommended dose.
The paper on the three-stage and continual designs reports medians of the percentage simple regret and the percentage average regret, two quantities defined in the paragraph on these designs.
The bound does not apply directly to these medians.
\citet{fayette2023robust} also used 100 simulated trials per strategy, a combination of a design and an analysis method.
The bound does not apply to the relative biases and relative root mean squared errors that Fayette et al.\ report.

\paragraph{The design of Lee for continuous toxicity outcomes}
\citet{lee2023flexible} proposed a phase I design for cancer trials that uses a toxicity outcome measured on a continuous scale instead of a binary dose-limiting toxicity.
In this design, a dose-limiting toxicity is a value of the toxicity outcome at or above a prespecified value, the toxicity cut point.
The aim of the design is to estimate the maximum tolerated dose (MTD), the highest dose at which the probability of a dose-limiting toxicity is at most a target probability.
The target probability was 0.10 or 0.01 in the simulations of \citet{lee2023flexible}.

The model is as follows.
The mean of the toxicity outcome is a power function of the distance between the dose and the lower end of the dose range, with a scale and an exponent as parameters.
The errors are normal, with a standard deviation that is constant over dose.
For the prespecified toxicity cut point and target probability, the MTD is then an explicit function of the scale, the exponent and the error standard deviation.

The dose rule is as follows.
Patients may enter one at a time or in cohorts.
The simulations of \citet{lee2023flexible} run the design one patient at a time and in cohorts of three patients, and the applied example uses cohorts of three.
Once the outcome of a patient or cohort is known, the next patient or cohort receives the $\alpha$-quantile of the posterior distribution of the MTD given all earlier outcomes.
In the paper, $\alpha$ ranges from 0.001 to 0.1.
As in escalation with overdose control (EWOC) \citep{babb1998cancer}, this rule keeps the posterior probability that the next dose exceeds the MTD at most $\alpha$.
The dose given to the last patient or cohort is the recommended dose.
The outcomes of that last patient or cohort therefore do not enter the recommendation.
The paper also gives three options that change this dose rule \citep{lee2023flexible}.
The first rounds the dose to the nearest of a set of prespecified dose levels.
The second never lowers the dose.
The third sets an upper bound on the increase from one patient or cohort to the next.
With the third option, the next patient or cohort receives the smaller of the $\alpha$-quantile and the current dose plus this upper bound.
Either of the first two options can give a dose above the $\alpha$-quantile.
The posterior probability that the next dose exceeds the MTD is then no longer bounded by $\alpha$.
The third option preserves this bound.

The paper states posterior consistency of the MTD as a theorem.
For every true MTD in the dose range, the posterior distribution of the MTD concentrates at the true MTD as the number of patients grows.
The paper invokes Doob's theorem.
If the model is correct, Doob's theorem could establish the result only for almost every true MTD under the prior.
Each dose is chosen from the outcomes of earlier patients, so the doses and outcomes are not independent and identically distributed.
The general form of Doob's theorem covers this case, but it requires that the true MTD be a measurable function of the infinite sequence of doses and outcomes.
The main text of the paper of \citet{lee2023flexible} does not establish that condition, and the appendix containing the proof was not available to us.

The deviation of the recommended dose from the true MTD in trials of 18 to 45 patients is estimated only by simulation \citep{lee2023flexible}.
The simulations used 1,000 simulated trials for each combination of true dose-toxicity curve and trial size, and the paper reports medians.
The data were generated from the model that the design assumes \citep{lee2023flexible}.
On the scale of the toxicity outcome, the error standard deviation was 0.1 and the toxicity cut point was 3, which the paper says corresponds to an adverse event of grade 4.
\citet{lee2023flexible} reported a median recommended dose that was lower than the true MTD.
For linear and convex curves, the median recommended dose was below the true MTD by 1\% to 6\% of the true MTD.
For concave curves, it was 4\% to 10\% below with 30 to 45 patients and 10\% to 26\% below with 18 patients.
The paper gives no software, and it describes the Markov chain Monte Carlo sampler only in an appendix.

In favor of the design, it uses the toxicity outcome on its continuous scale without dividing it into two categories.
The mean of this outcome can be a convex, linear or concave function of the dose.
When neither the rounding nor the option that never lowers the dose is used, a single constant, $\alpha$, bounds the posterior probability that each new dose exceeds the MTD.
The design has four limitations.
First, when neither of the first two options is used, the recommended dose is at or below the $\alpha$-quantile of the posterior distribution of the MTD given the outcomes before the last patient or cohort.
With $\alpha$ at most 0.1 in the paper, this dose lies below the median of that posterior by construction.
In every combination of true dose-toxicity curve and trial size simulated by \citet{lee2023flexible}, the median recommended dose was below the true MTD.
Second, at the MTD the toxicity cut point lies 1.28 error standard deviations above the mean of the toxicity outcome when the target probability is 0.10, and 2.33 when it is 0.01.
The values 1.28 and 2.33 are the standard normal quantiles of order $1-p$, where $p$ is the target probability.
The MTD that the model implies therefore depends on the upper tail of the error distribution and on the assumption of normal errors with constant variance.
In the applied example of \citet{lee2023flexible}, however, the spread of the toxicity outcome falls as the dose rises.
Third, the simulations of \citet{lee2023flexible} included no other design for comparison.
Fourth, the paper specifies no rule for stopping the trial early for toxicity.
The paper suggests stopping when the number of patients with an adverse event of grade 4 or higher exceeds a threshold, but it does not specify the threshold.

\paragraph{The three-stage and continual designs}
\citet{benest2022mathematical} used simulation to compare approaches for choosing a vaccine dose that balances a binary immune response against graded side effects.
Each approach combines one of three models for the immune response with one of four ways of assigning doses.
The first way spreads the doses evenly over the dose range without adaptation.
The second way is the three-stage design, and the third and fourth ways are two forms of the continual design.

The first model of the probability of an immune response is a logistic curve that levels off, and the second is a curve that rises and then falls.
The third is the average of the two fitted curves, weighted by their Akaike weights.
The Akaike weights are proportional to $\exp(-\mathrm{AIC}/2)$, where AIC is the Akaike information criterion of the maximum likelihood fit of each curve.
Side effects are graded from 0 to 3 and follow an ordinal probit model \citep{benest2022mathematical}.
Each of the four grades from 0 to 3 has a disability weight, a number fixed before the trial that increases with the grade \citep{benest2022mathematical}.
The utility of a dose is a fixed efficacy weight times its probability of an immune response, minus the expected disability weight of its side effects.

The continual design refits the models after every participant.
In one form, the next participant receives the dose with the highest predicted utility.
In the other form, the next dose is drawn at random, each dose having a probability of being drawn that increases with its predicted utility.
This way of drawing doses is called softmax selection.
Our simulation study runs this second form as the continual design (Section~\ref{sec:S_sim}), with our changes listed in Section~\ref{sec:S_impl}.
In both forms, on the log10 dose scale, the next dose may be at most 0.5 above the highest dose tested so far and at most 0.5 below the lowest dose tested so far \citep{benest2022mathematical}.
The three-stage design spreads the first third of participants evenly over the dose range.
After the first and after the second third, it refits the models and draws the doses of the next third by softmax selection.
In the last third, the softmax selection is made more concentrated, so that the doses drawn lie closer to the dose with the highest predicted utility than in the second third \citep{benest2022mathematical}.
At the end of the trial, the dose with the highest predicted utility is recommended.
The paper gives no proof of any property, no hypothesis test and no confidence interval for this dose.

The main quantity by which the paper compares the approaches is what it calls the percentage simple regret.
The percentage simple regret is the difference between the true utility of the best dose and that of the recommended dose, as a percentage of the range of true utility over the dose range.
\citet{benest2022mathematical} simulated 14 hypothetical scenarios, with 100 simulated trials for each approach in each scenario.
With the doses spread evenly over the dose range, the median percentage simple regret over the simulated trials fell as the trial size rose from 10 to 100 participants.
The median was also lower when the immune response was modeled by the curve that rises and then falls, or by the averaged curve, than by the curve that levels off.
The paper shows this only in a figure and gives no numerical difference in its text \citep{benest2022mathematical}.
With 30 participants, none of the ways of assigning doses had the lowest median percentage simple regret in every one of the 14 scenarios.
The three-stage design and the softmax form of the continual design both draw doses by softmax selection.
The authors describe the percentage simple regrets of these two designs as slightly lower than those of the form that always gives the predicted best dose.
The paper shows this difference only in figures of the distribution of the percentage simple regret over the simulated trials, with the median of each distribution marked \citep{benest2022mathematical}.
The paper also uses what it calls the percentage average regret.
This is the mean difference between the true utility of the best dose and that of the doses given to the participants, as a percentage of the range of true utility.
With 30 participants, all three ways of changing the dose during the trial had a lower median percentage average regret over the simulated trials than the even spread of doses \citep{benest2022mathematical}.
The paper shows these comparisons in figures and in rankings.
The figures give 95\% confidence intervals for the medians.
The figures also give Kolmogorov-Smirnov tests, each comparing the distributions under two approaches.
The text gives no numerical difference between approaches and no Monte Carlo standard errors.
The Python code and the simulated data are on GitHub.

In favor of these designs, they search a continuous dose range and allow the probability of an immune response to fall at high doses.
The three-stage and continual designs also combine immune response and side effects in one utility.
However, both designs assume that the immune response predicts protection.
Both designs also use utility weights fixed before the trial, and neither has a stopping rule for toxicity.
The continual design also needs the immune response of each participant before the next participant is dosed.
\citet{benest2022mathematical} note that the time from vaccination to the measurement of the immune response could be days, weeks, months or even years.
Updating after every participant therefore lengthens the trial.

\paragraph{The stochastic approximation design}
\citet{xu2022dose} proposed a Bayesian stochastic approximation design, a phase I design.
The aim of the design is to find the candidate dose whose probability of a dose-limiting toxicity is closest to a target probability.
The target probability was 0.20 or 0.30 in their paper.
The paper calls this dose the maximum tolerated dose (MTD), but the design of \citet{lee2023flexible} defines the MTD differently.
The doses are rescaled to lie between 0 and 1, and this interval is split into a fixed number of equal subintervals.
Where they describe the design, \citet{xu2022dose} recommend a small number of subintervals and give three and four as examples.
After their sensitivity analysis, they recommend three subintervals for up to six doses and five subintervals for seven or more doses.

The dose rule is as follows.
Cohorts of three patients start at the lowest dose and move up one dose at a time until the first dose-limiting toxicity in the trial \citep{xu2022dose}.
The outcomes of each cohort must be known before the next cohort is dosed.
After the first dose-limiting toxicity, a straight line for the probability of a dose-limiting toxicity is fitted only to the patients treated at doses in the subinterval that contains the current dose.
The prior is uniform on the values of the line at the two ends of this subinterval, restricted so that the line increases with the dose.
The next cohort receives the current dose or the next higher or lower dose, whichever is nearest to the posterior mean of the dose at which the fitted line reaches the target probability.
A second rule applies once at least 12 patients have received the current dose \citep{xu2022dose}.
The second rule uses the isotonic estimate of the probability of a dose-limiting toxicity, which the pool-adjacent-violators algorithm obtains by pooling adjacent doses whose observed rates decrease with dose.
The paper describes this step as averaging the rate at the current dose with that at the previous dose when the two are out of order.
The second rule compares the isotonic estimate at the current dose with an interval around the target probability $\phi$.
The paper calls the interval a Wald-type interval.
The interval is the acceptance region, on the logit scale, of a two-sided test at level 0.10 of the hypothesis that the probability of a dose-limiting toxicity at the current dose equals $\phi$.
The variance in this test is evaluated at $\phi$.
The interval runs from $\mathrm{logit}(\phi) - 1.645\{m\phi(1-\phi)\}^{-1/2}$ to $\mathrm{logit}(\phi) + 1.645\{m\phi(1-\phi)\}^{-1/2}$, where $m$ is the number of patients who have received the current dose.
The limits of the interval are transformed back to the probability scale \citep{xu2022dose}.
An estimate above the interval moves the next cohort one dose down, or stops the trial when the current dose is the lowest dose.
An estimate below the interval moves the next cohort one dose up.
An estimate inside the interval leaves the next dose to the rule based on the fitted line.
At the end of the trial, the estimated MTD is the dose that these rules would give to one more cohort.

The authors state that the design is coherent, in the sense defined in the opening of Section~\ref{sec:S_designs-dose}, and refer to a proof in a supplement not available to us.
The main text of their paper does not say how coherence applies to a cohort of three when only part of the cohort has a dose-limiting toxicity.
Citing a proposition of an earlier paper by Xu et al.\ and a theorem of Oron et al., the authors also state that the assigned dose converges almost surely to the MTD.
The paper neither proves convergence for the rules of this design nor shows that those rules satisfy the conditions of the cited results.
The rule applied once at least 12 patients have received the current dose can raise the dose after a cohort with a dose-limiting toxicity or lower it after a cohort without one.
Coherence can therefore hold at most for the rule based on the fitted line.
The main text of their paper does not say which rules the proof covers.

The simulations of \citet{xu2022dose} compared the design with six other phase I designs.
The first is the 3+3 design \citep{storer1989design}, the traditional rule-based design for phase I trials.
The 3+3 design treats patients in cohorts of three and raises the dose while at most one of three, or one of six, patients at the current dose has a dose-limiting toxicity.
The second is the continual reassessment method, a phase I design that refits a parametric dose-toxicity model after each cohort. This method is not the continual design of \citet{benest2022mathematical}.
The continual reassessment method gives the next cohort the dose whose estimated probability of a dose-limiting toxicity is closest to the target.
The remaining four are interval designs, which choose the next dose by comparing the outcomes at the current dose with intervals around the target probability.
The four interval designs are the modified toxicity probability interval (mTPI) design, its later form mTPI-2, the Bayesian optimal interval (BOIN) design and the Keyboard design, all cited in \citet{xu2022dose}.
For the comparison with the continual reassessment method, which was run in the free software at trialdesign.org, \citet{xu2022dose} report the proportion of simulated trials that selected the MTD.
This proportion is averaged over the 10 scenarios with each target probability, in simulations with 30 patients and 10,000 simulated trials per scenario.
When the target probability was 0.30, this proportion was 62.5\% for the stochastic approximation design and 56.4\% for the continual reassessment method.
When it was 0.20, the proportion was 51.4\% for the stochastic approximation design and 53.3\% for the continual reassessment method \citep{xu2022dose}.
An online R Shiny application, whose address is given in \citet{xu2022dose}, prints the dose decisions for the next three cohorts.

In favor of the design, it can use the actual dose values rather than their ranks, and it needs no prior guess of the probability of a dose-limiting toxicity at each dose.
The paper has 20 scenarios with a prespecified dose-toxicity curve.
In all of them, of the seven designs compared, the stochastic approximation design had the lowest proportion of patients treated at doses above the MTD \citep{xu2022dose}.
The paper gives the average margin over the second lowest proportion as about 6\%, without saying whether the margin is in percentage points.
However, the local fit may rest on patients at only one or two doses.
For example, take the five doses of these 20 scenarios, rescaled by rank to 0.1, 0.3, 0.5, 0.7 and 0.9, and take three subintervals.
The middle subinterval then holds only the dose 0.5.
When the current dose is 0.5, the outcomes do not determine the slope of the fitted line, which then comes from the prior alone.
Which doses share a subinterval also depends on how the doses are rescaled.
The trial can stop for toxicity only after at least 12 patients have received the lowest dose \citep{xu2022dose}.

\paragraph{The correlated Beta design}
\citet{benest2022correlated} proposed the correlated Beta design for vaccine trials that compare doses.
The authors note that these trials typically have fewer than 100 participants.
The design is for trials in which the probability of an efficacy response may rise with the dose, or rise and then fall.
The doses are 101 points on a grid from 0 to 1, where 0 stands for the smallest dose that clinicians would consider rather than for placebo.
Each dose has a beta distribution for its probability of a binary efficacy response \citep{benest2022correlated}.
When the utility defined below includes toxicity, each dose also has a beta distribution for its probability of a binary toxicity.
The design assumes only that doses close together have similar response probabilities.
Each observed outcome therefore updates the beta distribution of every dose, with a weight given by a squared exponential kernel that decreases with the distance between that dose and the dose at which the outcome was observed.
The width of the kernel is fixed before the trial, at 0.2 for one administration in the paper \citep{benest2022correlated}.
In our simulations, the kernel width is a tuning constant (Table~\ref{tab:supp_v3_tuning}).

The utility of a dose is either its probability of efficacy, or a function of its probabilities of efficacy and toxicity whose shape is set by target values chosen by clinicians.
Participants enter in cohorts of six \citep{benest2022correlated}.
Each participant receives the dose whose utility is highest under a separate random draw from the current beta distributions.
This way of allocating doses is called Thompson sampling.
At the end of the trial, the recommended dose is the dose with the highest utility at the medians of the beta distributions.
No property of the design is proved.
The operating characteristics that the paper reports are the true efficacy or utility at the recommended dose and the cumulative efficacy or utility over the participants.
These operating characteristics were estimated only from 100 simulated trials per scenario and design, as functions of the trial size from 6 to 300 participants \citep{benest2022correlated}.

\citet{benest2022correlated} compared the design with three other designs in the seven scenarios with one administration and efficacy as the utility.
The first fits a parametric dose-response model, the latent quadratic model, which allows the response probability to rise and then fall with the dose.
The second and third are restricted to six doses.
The second allocates the participants equally, and the third allocates them by Thompson sampling.
In the authors' words, for most trial sizes the correlated Beta design had a mean true efficacy at the recommended dose similar to or higher than that of each of these three designs.
In two of the seven scenarios, efficacy rose with the dose and leveled off, so that the highest dose was best.
In these two scenarios, the parametric design had, in the authors' words, a higher mean true efficacy at the recommended dose than the correlated Beta design for small numbers of trial participants.
The paper shows both comparisons only in figures \citep{benest2022correlated}.
In a further comparison over seven scenarios, the authors gave the beta distribution of every dose a deliberately incorrect prior.
The mode of this prior was at $1-p$, where $p$ is the true response probability, and its weight was that of 20 participants.
With this prior, the design failed, in the authors' words, to predict a near optimal dose in six of the seven scenarios, even with 300 participants \citep{benest2022correlated}.
The one exception was the first of the seven scenarios.
The Python code and the simulated data are on GitHub.

In favor of the design, it assumes no shape for the dose-response curve.
Its beta distributions are updated by explicit formulas, without Markov chain Monte Carlo, and it searches 101 doses.
Through a grid over the pair of doses, it also extends to schedules in which a first dose, the prime, is followed by a second dose, the boost.
However, it has no stopping or escalation rules, so the first cohort may receive any dose on the grid, including the highest.
The design also handles only binary outcomes, and it needs the outcomes of each cohort before the next cohort is dosed.
The authors give no quantitative method for choosing the width of the kernel.

\paragraph{The PKIDS design}\mbox{}\\
\citet{lu2024bayesian} proposed the pharmacokinetics integrated dose-schedule finding (PKIDS) design for phase I-II cancer trials.
A phase I-II trial joins phases I and II and chooses the dose from toxicity and efficacy together.
The PKIDS design looks for the pair of a dose and a schedule with the highest utility, a weighted score of efficacy and toxicity defined below.
A pharmacokinetic model describes the blood concentration of the drug over time.
For each pair of a dose and a schedule, this model gives the area under the concentration-time curve at the population values of the model parameters.
The probabilities of efficacy and toxicity are assumed to depend on the pair only through this area.
The utility of a pair is its expected score over the four combinations of efficacy and toxicity.
The score is 100 for efficacy without toxicity and 0 for toxicity without efficacy.
The scores of the other two combinations are elicited from clinicians.
In the example of \citet{lu2024bayesian}, the score was 35 for neither efficacy nor toxicity and 60 for both.

During the trial, the first cohort on each schedule receives the lowest dose.
In the simulations of the paper, each cohort had two patients \citep{lu2024bayesian}.
The design refits its model once the concentrations, the toxicity and the efficacy of each cohort are known.
A pair is admissible when two posterior probabilities both exceed their cutoffs.
The first is the posterior probability that its toxicity probability is below a prespecified upper limit.
The second is the posterior probability that its efficacy probability is above a prespecified lower limit.
The trial stops if no pair is admissible.
The design escalates when, on at least one schedule, a higher dose exists and the highest dose tried on that schedule is likely safe.
Here likely safe means that the posterior probability that its toxicity probability is below the upper limit exceeds a further cutoff.
The next cohort then receives the next higher dose on one of the schedules that allow escalation, with each schedule chosen with probability proportional to the estimated utility of its next higher dose.
Otherwise, the next cohort is randomized among the admissible pairs, with probability proportional to their estimated utility.
At the end of the trial, the admissible pair with the highest estimated utility is selected.

The paper proves no property of the design.
The authors calibrate the cutoffs by simulation, but they do not set them so that an error rate takes a stated value.
The paper calls the pairs that the design aims to select in each scenario `optimal dose-schedule regimes', and we call them optimal pairs.
A scenario can have more than one optimal pair.
The probability of selecting an optimal pair and the number of patients per pair are estimated by simulation only, from 1000 trials per scenario \citep{lu2024bayesian}.
\citet{lu2024bayesian} compared the PKIDS design by simulation with one other design, which they call IgPK.
IgPK uses the same decision rules and the same algorithm for finding the pair, but it ignores the pharmacokinetic data.
IgPK models the efficacy and toxicity probabilities by logistic models in dose, schedule and their interaction.
Of the six scenarios of the paper, four have an optimal pair, and in the other two no pair has both acceptable toxicity and acceptable efficacy \citep{lu2024bayesian}.
In three of the four scenarios with an optimal pair, the probability of selecting an optimal pair was 6.6 to 8.8 percentage points higher with the PKIDS design than with IgPK.
In these three scenarios, the probabilities were 77.2\% against 70.4\%, 78.2\% against 71.6\% and 94.6\% against 85.8\% \citep{lu2024bayesian}.
\citet{lu2024bayesian} report no Monte Carlo standard errors for these probabilities.
In the remaining scenario, which had three optimal pairs, the authors describe the probabilities of selecting an optimal pair with the PKIDS design and with IgPK as similar \citep{lu2024bayesian}.
The code is on GitHub.\footnote{\url{https://github.com/jennieyiyi/PKIDS-design}}

In favor of the design, all pairs are placed on one scale of drug exposure.
The outcomes of each pair therefore enter the estimates for all other pairs, without an assumed order of the schedules.
However, the design assumes that dose and schedule act on efficacy and toxicity only through the area under the concentration-time curve.
The same model generated the data of the main simulations of \citet{lu2024bayesian}, so these simulations do not test the assumption.
The design also waits until the concentrations, the toxicity and the efficacy of each cohort are known before dosing the next cohort.
The paper studied only one maximum sample size, 40 patients \citep{lu2024bayesian}.

\paragraph{The pharmacometrics-enabled design}\mbox{}\\
\citet{yuan2024pharmacometrics} proposed the pharmacometrics-enabled dose optimization design as a phase I-II design for first-in-human cancer trials.
The design seeks the dose with the highest utility.
The utility, defined below, is a score of toxicity and of a binary efficacy outcome, for example objective response.

In phase I, a model of the concentration of the drug in the blood is linked to the probability of a dose-limiting toxicity.
The concentration model assumes intravenous dosing and treats the body as one compartment.
The linked model is refitted after each cohort of patients, without the efficacy outcomes \citep{yuan2024pharmacometrics}.
In the simulations of the paper, each cohort had three patients.
The next cohort receives the dose whose estimated probability of a dose-limiting toxicity is nearest a prespecified target probability, but no untried dose is skipped.
The target probability was 0.3 in the first simulation study of \citet{yuan2024pharmacometrics}.
While no dose-limiting toxicity has been seen at or below the current dose, the next cohort instead receives one dose higher.
A dose counts as unsafe when the posterior probability that its probability of a dose-limiting toxicity exceeds the target is at least 0.95, and the trial stops when no dose is safe \citep{yuan2024pharmacometrics}.
Once the efficacy outcomes of all phase I patients are known, a dose moves on to phase II if two posterior probabilities both exceed their cutoffs.
The first is the posterior probability that its toxicity probability is below a set limit.
The second is the posterior probability that its efficacy probability is above a set rate.
An example of this rate is the historical response rate of the standard treatment.
The trial stops if no dose meets both conditions.

The utility of a patient's outcome is 1 for efficacy without toxicity, 0.6 for efficacy with toxicity, 0.4 for neither and 0 for toxicity without efficacy.
\citet{yuan2024pharmacometrics} set these values provisionally.
Phase II randomizes patients in cohorts among the doses that moved on to phase II and an optional control arm.
The utility of an arm, a dose or the control, is the expected utility of the outcome of a patient on that arm.
In the simulations of \citet{yuan2024pharmacometrics}, phase I had at most 30 patients, and phase II had 150 patients in cohorts of 10.
The randomization is updated after each cohort, with the probability of each arm proportional to its posterior probability of having the highest utility.
At the end of the trial, the candidate doses are those whose posterior probabilities of acceptable toxicity and of acceptable efficacy exceed a second pair of cutoffs.
Among them, the dose with the highest posterior probability of having the highest utility is recommended.
No dose is recommended if the control arm has the highest of these posterior probabilities. The paper states this condition as the control arm having the highest utility \citep{yuan2024pharmacometrics}.

The paper proves no property of the design and sets no cutoff so that an error rate takes a stated value.
The probabilities of selecting each dose and the numbers of patients per dose are estimated by simulation only, from 1000 simulated trials per scenario \citep{yuan2024pharmacometrics}.
In its first simulation study, the paper compares the design with the same design without concentration data.
The phase II parts of the two designs are the same, so only their phase I parts were simulated.
The optimal biological dose is the paper's term for the dose that balances toxicity and efficacy.
The phase I part names a dose as the optimal biological dose when at least one dose meets the rule for moving on to phase II.
Among the doses that meet this rule, the phase I part names the one with the highest posterior probability of having the highest utility.
In Scenario 1 of the first simulation study, no dose was acceptable, so naming any dose was a wrong decision.
We obtained the proportion of simulated trials in which the phase I part named a dose by summing the percentages over the doses in Table 2 of \citet{yuan2024pharmacometrics}.
The proportion was 9.5\% with concentration data and 26.5\% for the same design without them.

The second simulation study ran the full trial in 12 scenarios, 10 of them with an optimal biological dose.
In the other two scenarios, Scenarios 1 and 7, efficacy was flat and equal to that of the control arm, so no dose was acceptable \citep{yuan2024pharmacometrics}.

The second simulation study compared the design with SEARS, the seamless dose escalation and expansion design with adaptive randomization of \citet{pan2014phase}, on which the pharmacometrics-enabled design builds.
SEARS is a phase I-II design that combines dose escalation with an expansion of the trial in which patients are randomized adaptively among doses.
In six of the 10 scenarios with an optimal biological dose, the pharmacometrics-enabled design selected that dose less often than SEARS \citep{yuan2024pharmacometrics}.
In four of these six scenarios, efficacy was highest at the lowest dose and fell as the dose rose, at least up to the middle dose.
In two of the four, efficacy decreased steadily as the dose increased.
In the other two, efficacy decreased to its minimum at the middle dose and then increased again, a U shape.
The authors write that the design selected the optimal biological dose less often in these four scenarios potentially because it assumes that efficacy rises with the dose.
In the remaining two of the six scenarios, efficacy rose with the dose over the whole dose range in one scenario and rose to a plateau in the other scenario.
Computation uses R with the Markov chain Monte Carlo sampler JAGS.
The paper gives no link to code.

In favor of the design, it reuses the concentration data that phase I trials already collect.
The design also combines dose escalation and a randomized comparison of doses within one protocol.
However, because the concentration model assumes intravenous dosing and one compartment, a drug given by another route or needing more compartments would need another concentration model.
The efficacy model assumes that efficacy rises with the dose.
Each update of phase II waits until the efficacy outcomes of the previous cohort are known.
In the setting of \citet{yuan2024pharmacometrics}, the authors state that efficacy is usually measured after 12 weeks of treatment.

\paragraph{The quasi-likelihood design}
\citet{tian2024bayesian} proposed the Bayesian quasi-likelihood design, a phase II dose-ranging design with a placebo arm.
The design uses a binary toxicity outcome and an efficacy outcome that is binary, ordinal, a bounded score or continuous.
The first aim of the design is to show that at least one dose is more effective than placebo, which the authors call establishing proof of concept.
The second aim is to find the minimum effective dose and the maximum utility dose, both defined below.

In the model of the design, the efficacy outcome is rescaled to lie between 0 and 1 by its known bounds or, for a continuous outcome, by the minimum and maximum observed at each dose.
The rescaled outcome enters a Bernoulli likelihood as if it were binary, which makes the likelihood a quasi-likelihood.
With beta priors, the posterior distributions are beta distributions for the toxicity probability of each dose and for its rescaled mean efficacy, given toxicity and given no toxicity.
The posterior draws of the toxicity probabilities are made non-decreasing in the dose by isotonic regression, which pools adjacent doses whose values decrease with dose.

The trial runs in stages: the first randomizes its patients equally among placebo and the doses, and the later stages are smaller and of equal size.
Each later stage drops a dose when one of two posterior probabilities is above its cutoff.
The first is the posterior probability that the toxicity probability of the dose exceeds a set margin.
The second is the posterior probability that the efficacy of the dose is at most that of placebo, and a dose dropped by this rule is dropped for futility.
The paper calls the toxicity margin both the maximum acceptable toxicity rate change and the maximum acceptable toxicity rate.
The paper therefore does not make clear whether the margin bounds the increase in the toxicity probability over placebo or the toxicity probability itself.
The authors' R code for binary outcomes, which our implementation follows (Section~\ref{sec:S_impl}), uses the increase over placebo.
Patients in each later stage are randomized among the remaining doses.
The randomization probability of a dose increases with a weighted average of the posterior probabilities that it is the minimum effective dose and that it is the maximum utility dose.
The weight of the first was 0.5 in the simulations of \citet{tian2024bayesian}.
Placebo receives the largest of these randomization probabilities, but at most $1/(J-1)$, where $J$ is the number of arms including placebo \citep{tian2024bayesian}.
At the end of the trial, proof of concept is established if, for at least one dose, the posterior probability that its efficacy exceeds that of placebo is above a third cutoff.
The minimum effective dose is then chosen among the doses not dropped for toxicity or futility.
In the definition of \citet{tian2024bayesian}, the minimum effective dose is the dose whose estimated mean efficacy is closest to the placebo mean plus a prespecified, clinically important difference.
The minimum effective dose of \citet{tian2024bayesian} can therefore lie below the minimum effective dose as defined in Section~\ref{sec:S_search-choice}, the lowest dose whose effect over placebo reaches that difference.
The maximum utility dose maximizes the estimated utility.
The utility is the mean efficacy reduced by a fixed weight times the toxicity probability, with a weight of 2 in the simulations of \citet{tian2024bayesian}.

The familywise type I error is the probability of establishing proof of concept when no dose is more effective than placebo.
The authors calibrated the cutoff for proof of concept by simulation so that this error was 0.05 in one null scenario with a continuous outcome.
In this null scenario, all doses and placebo have mean efficacy 0.2 and toxicity probability 0.05 \citep{tian2024bayesian}.
The paper reports neither the null scenario used for the ordinal and binary outcomes nor the familywise type I error in other null scenarios.

The simulations of \citet{tian2024bayesian} used 10,000 simulated trials per scenario.
Each trial ran in five stages and had 200 patients with a continuous outcome, 240 patients with an ordinal outcome and 160 patients with a binary outcome.
The authors compared the design with two approaches that both randomize patients equally \citep{tian2024bayesian}.
The first is an analysis of variance approach in one stage.
The second is MCP-Mod, introduced in Section~\ref{sec:S_search-choice}.
The power is the probability of establishing proof of concept when at least one dose is more effective than placebo.
For continuous and ordinal outcomes, the authors call this power similar to that of MCP-Mod and give no difference in numbers.
For these outcomes, the power was higher than that of the analysis of variance approach \citep{tian2024bayesian}.
In all six scenarios with a binary outcome, the power was higher than that of the extension of MCP-Mod to binary outcomes.
The paper shows this difference in a figure only \citep{tian2024bayesian}.
The authors used five candidate models for MCP-Mod.
With a continuous outcome, the true curve was generated from one of these models in Scenarios 1 to 4 \citep{tian2024bayesian}.
With an ordinal outcome, the true curve was generated from one of these models in Scenarios 1 to 3.
In the other scenarios with these two outcomes, the authors set the true curve by hand, so that it need not be one of the candidate models.
With a continuous or an ordinal outcome, the probability of selecting the minimum effective dose in each scenario whose true curve was set by hand was higher with the quasi-likelihood design than with MCP-Mod.
The paper reports this probability as 9.9\% and 11\% higher in Scenarios 5 and 6 with a continuous outcome and as 14.4\%, 18.8\% and 22.7\% higher in Scenarios 4 to 6 with an ordinal outcome.
The paper does not say whether these are percentage points or relative increases.
With a binary outcome, the authors write that the probability of selecting the minimum effective dose was higher than with the extension of MCP-Mod ``in most scenarios'' \citep{tian2024bayesian}.
The paper gives these probabilities in a figure only, so the number of scenarios in which the probability was higher is not stated.
R code is on GitHub.\footnote{\url{https://github.com/FTBIOS666/Bayesian-quasi-likelihood-dose-ranging-design}}

In favor of the design, one model handles binary, ordinal, bounded and continuous efficacy outcomes.
The model assumes no shape for the dose-response curve.
The design also uses the toxicity outcomes to drop doses during the trial.
However, the cutoff for proof of concept was calibrated in one null scenario with a continuous outcome, so the familywise type I error in other null scenarios is not known.
Besides this cutoff, the cutoffs for dropping a dose for toxicity and for futility must be chosen.
The weight of toxicity in the utility, and the weight that the allocation gives to the minimum effective dose against the maximum utility dose, must be chosen as well.
The outcomes of each stage must be observed before the next stage is randomized.

\paragraph{The design of Fayette et al.\ for repeated measurements}
\citet{fayette2023robust} proposed a two-stage design for dose-finding studies in which repeated measurements on each patient are analyzed by a nonlinear mixed effects model.
Because the shape of the dose-response curve is unknown, the design uses four candidate models of the curve.
In the linear and log-linear models, the effect rises in proportion to the dose or to the logarithm of the dose plus one.
In the Emax and sigmoid Emax models, the effect levels off at a maximum.

The design chooses doses and visit times in two stages, each for half of the patients.
In the design that the authors propose, the doses and visit times of the first half of the patients maximize a compound D-optimality criterion over the four candidate models.
The asymptotic covariance matrix of the parameter estimates is approximated by the inverse of the Fisher information matrix.
A larger determinant of the Fisher information matrix therefore means a smaller determinant of this covariance matrix, the generalized variance.
The compound criterion is a product over the four candidate models.
For each model, the factor is the determinant of the Fisher information matrix of the population parameters under that model, raised to the power one over the number of parameters of the model.
Each factor is then raised to the weight 1/4, the same for each model because no data are available before the first stage \citep{fayette2023robust}.
After the first half of the patients have completed follow-up, each candidate model is fitted by maximum likelihood.
Each model is then given its Akaike weight, proportional to $\exp(-\mathrm{AIC}/2)$, where AIC is the Akaike information criterion of that fit.
The weights of the four models sum to 1.
The doses and visit times of the second half then maximize a criterion computed from the Fisher information of both stages together \citep{fayette2023robust}.
The Fisher information of both stages is the sum of two parts, both evaluated at the parameter values estimated from the data of the first stage.
The first part is the information of the design of the first stage, already run, and the second is that of the design of the second stage.
The criterion for the second stage takes one of two forms.
The first is the compound D-optimality criterion, with the Akaike weights of the fit of the first stage in place of the weights 1/4.
The second is the D-optimality criterion of the single candidate model with the smallest Akaike information criterion in the fit of the first stage.
Patients of the first stage keep their doses.
The authors also simulated two-stage designs whose first stage was planned for one candidate model alone, the linear or the Emax model.

At the end, the design estimates the minimum effective dose from the data of both stages.
\citet{fayette2023robust} define this dose as the smallest dose whose effect reaches a prespecified, clinically important size.
The definition of \citet{tian2024bayesian} given above takes instead the dose whose estimated effect is closest to that size.
The authors simulated one trial of a monoclonal antibody in 300 patients with wet age-related macular degeneration, an eye disease.
The outcome was visual acuity, measured as the number of letters read on a chart, and the size was a gain of 15 letters over dose 0 after 672 days.
The estimate comes from one of three analyses.
The first fits a single prespecified candidate model, the Emax or the linear model in the authors' simulations.
The second uses the candidate model with the smallest Akaike information criterion.
The third, model averaging, averages the four fitted models with Akaike weights \citep{fayette2023robust}.
The bias and the precision of the estimate of the minimum effective dose were assessed only by simulation, with 100 simulated trials per strategy and no Monte Carlo standard errors \citep{fayette2023robust}.
The relative bias is the mean error of the estimate as a percentage of the true minimum effective dose.
The relative root mean squared error is the root mean squared error as a percentage of the true value.

The simulated trial had seven candidate doses, and its data were generated from the Emax model, the true curve of the simulations.
In this trial, the design in one stage that maximized the compound criterion was analyzed by model averaging.
This design in one stage estimated the minimum effective dose with a relative bias of 2.0\% and a relative root mean squared error of 37.6\% \citep{fayette2023robust}.
No two-stage design whose first stage was planned with the compound criterion had a relative root mean squared error below this 37.6\% \citep{fayette2023robust}.
Next, the first stage was planned for the linear model, which is not the true curve.
The candidate model with the smallest Akaike information criterion was then chosen both at the interim analysis, to plan the second stage, and at the end, to estimate the minimum effective dose.
The two-stage design with its first stage planned for the linear model had a relative bias of $-2.8$\% and a relative root mean squared error of 49.8\% \citep{fayette2023robust}.
Planned for the linear model and analyzed in the same way, the design in one stage had a relative bias of 2.0\% and a relative root mean squared error of 54.6\% \citep{fayette2023robust}.
Analyzed by model averaging, the same design in one stage had a relative bias of 7.8\% and a relative root mean squared error of 46.6\%, lower than the 49.8\% of the two-stage design \citep{fayette2023robust}.
The authors extended a beta release of the R package PFIM, which computes the population Fisher information matrix.
The paper does not say whether the extended code is available.

In favor of the design, the compound criterion is computed under all four candidate models, so the first stage is not planned for one model alone.
The relative D-efficiency of a design under a candidate model compares the design with the design that is optimal for that model alone.
The relative D-efficiency is the factor of the compound criterion for that model, defined above, evaluated at the design and divided by the same factor evaluated at the optimal design.
The design in one stage of 300 patients that maximizes the compound criterion had a relative D-efficiency of 0.92 to 0.98 under each of the four candidate models \citep{fayette2023robust}.
In addition, the second stage can be planned from the data of the first stage.
For designs planned for the linear model and analyzed with the candidate model of smallest Akaike information criterion, the second stage lowered the relative root mean squared error from 54.6\% to 49.8\%.
The design in one stage analyzed by model averaging had a lower value, 46.6\% \citep{fayette2023robust}.
However, the design tests no hypothesis, so it has no type I error to control.
The second stage cannot start until all patients of the first stage have completed follow-up, which took 672 days in the simulated trial.
The evidence comes from one simulated trial with one true dose-response curve.

\subsection{Designs that change the doses of two drugs}\label{sec:S_designs-two}
The three designs of this section, those of \citet{jimenez2022combining}, \citet{willard2026bayesian} and \citet{heath2020a}, give two drugs together and change, during the trial, their doses or the randomization among their dose pairs.
The designs of \citet{jimenez2022combining} and \citet{willard2026bayesian} choose the dose pairs of later patients from Bayesian models refitted to all earlier outcomes.
Each of these two designs fits one model for toxicity and one for efficacy, which \citet{jimenez2022combining} call response.
The design of Jim\'enez and Tighiouart, however, fits the toxicity model alone in its first stage, stage I.
In its second stage, stage II, this design draws the dose pair of each patient from the estimated maximum tolerated dose curve, which the paragraph on this design below defines with the other rules.

The design of \citet{willard2026bayesian} chooses a pair from a grid of dose pairs for each patient subgroup, where the subgroups are defined by a discrete baseline covariate.
The design uses one Gaussian process model for efficacy and one for toxicity, two nonparametric regression models defined in the paragraph on this design below.
Each of the two models is fitted to the outcomes of all subgroups, so that the estimate for each subgroup also uses the outcomes of the other subgroups.
The examples in the paper of \citet{willard2026bayesian} use cohorts of two patients per subgroup.
The design of \citet{heath2020a} instead changes the randomization among three listed dose pairs at five interim analyses.
The interim analyses take place after 150, 200, 250, 300 and 350 of the 410 patients of the trial.

For none of the three designs do the authors prove a bound on a type I error or on another error probability.
The design of \citet{willard2026bayesian} tests no hypothesis.
\citet{willard2026bayesian} compared cutoffs for early stopping by simulation, and they chose none of them.
Only the authors of the design of \citet{heath2020a} set a cutoff by simulation so that an error probability takes a stated value.
The design of Heath et al.\ was planned for a trial of procedural sedation in children, and its cutoff belongs to a test of non-inferiority of the selected dose pair to standard care.
The cutoff makes the probability of a false claim of non-inferiority 0.05 in one configuration of the success probabilities, which the paragraph on this design below gives with the other rules \citep{heath2020a}.

The designs of \citet{jimenez2022combining} and \citet{willard2026bayesian} were simulated in our trials of two drugs.
In these trials, the two drugs are interchangeable and the response depends on them through a single combined dose (Section~\ref{sec:S_sim-trials}).
The response-adaptive randomization of the design of \citet{heath2020a}, without its non-inferiority test, was simulated in the trials of one drug, as randomization among listed doses.
The same randomization was simulated in the center trials, as randomization among listed packages, but not in the trials of two drugs.

Each paragraph below gives the rules and results of the design's own paper, with that paper's operating characteristics and scenarios.
The last sentences of each paragraph state the changes we made for the comparison.
Section~\ref{sec:S_impl} lists these changes in full.
For the designs of \citet{jimenez2022combining} and \citet{willard2026bayesian}, the last sentences also give the results of our trials of two drugs.
Our trials of two drugs compare five designs.
Three of them are adaptive designs: the design of \citet{jimenez2022combining}, the design of \citet{willard2026bayesian} and the LAGO design.
The remaining designs compared are the fixed 3 by 3 factorial and the fixed 5 by 5 factorial, which do not adapt.
Each trial of two drugs plans 100 or 200 patients, and every fifth patient receives placebo (Section~\ref{sec:S_sim-trials}).
With 100 patients, 80 patients are not on placebo.
In each kind of trial of two drugs, each design was applied to 2,000 simulated trials in each of Scenarios 0 to 10.
Each design was also run once on each of 5,000 random surfaces in each kind of trial of two drugs.
Each design was tuned anew in each kind of trial of two drugs by the rule given in the opening of Section~\ref{sec:S_designs}.
The tuning used 1,000 simulated trials per tuning scenario without a goal pair (Section~\ref{sec:S_tuning}).
Both limits of the tuning rule apply in these trials.
In the trials of two drugs, the limit on unsafe doses concerns the proportion of patients on unsafe pairs.

\paragraph{The design of Jim\'enez and Tighiouart}
The design of Jim\'enez and Tighiouart \citep{jimenez2022combining} is a phase I-II design for two cytotoxic drugs, each given at any dose within a range.
Cytotoxic drugs kill dividing cells, and their toxicity and efficacy are both assumed to rise with the dose.
The design is meant for trials in which response is observed later than toxicity.
Within a single trial, it estimates the dose pairs whose probability of a dose-limiting toxicity equals the paper's target probability of 1/3, written 0.33 below.
The set of these pairs is the maximum tolerated dose curve.
The design then tests whether one of these pairs has a response probability above 0.15, the response probability of standard care.
The trial has two stages.
Stage I chooses the doses from toxicity alone, and stage II chooses them from toxicity and response.

In stage I, patients enter in cohorts of two, and the first cohort receives the lowest dose of both drugs.
In each later cohort of stage I, one patient receives a new dose of the first drug, with the second drug held at a dose given in the previous cohort.
The second patient receives a new dose of the second drug, with the first drug held at a dose given in the previous cohort.
A new dose may be lower or higher than the previous dose of that drug.
Each new dose is a percentile of the posterior distribution, computed from the toxicity outcomes only, of the maximum tolerated dose of that drug given the dose of the other drug.
The posterior probability that the new dose exceeds this maximum tolerated dose therefore equals the percentile level, and this rule is called escalation with overdose control.
The percentile rises from the 25th to the 50th, by 5 percentile points at a time.
The paper does not say whether the percentile rises after each cohort or after each patient.
Stage II then chooses each dose from the toxicity and the response outcomes, and in the simulations of the paper each cohort of stage II had five patients.
For each patient of a cohort, the dose of the first drug is drawn from a density on the range of doses of that drug covered by the current estimate of the maximum tolerated dose curve.
The density at a dose is proportional to the estimated response probability of the pair on the curve at that dose.
The dose of the second drug is then read from the curve.

Toxicity is modeled by a probit regression on the two doses and their product.
The prior of this model makes every coefficient of a dose term positive, so that toxicity rises with each dose.
Response is modeled by a probit regression on the two doses, their product and their squares.
In stage I, the toxicity model is refitted after each cohort.
From the end of stage I on, the toxicity model and the response model are both refitted after each cohort to the outcomes of all patients treated so far, those of stage I included.
At the end, the design recommends the pair on the estimated curve with the highest posterior probability that its response probability exceeds 0.15.
The trial rejects the null hypothesis that no pair on the estimated curve has a response probability above 0.15 when the largest of these posterior probabilities exceeds a prespecified cutoff.
The paper does not report the value of this cutoff.
The trial has three rules for stopping early.
In stage I, the trial stops for toxicity when, for the pair of the lowest doses, the posterior probability that the probability of a dose-limiting toxicity is above 0.43 exceeds 0.5.
The value 0.43 is the target probability of 0.33 plus 0.1.
In stage II, the trial stops for toxicity when, under a Beta(0.5, 0.5) prior, the posterior probability that the rate of dose-limiting toxicity pooled over all patients and doses exceeds 0.43 is above 0.7.
From the first cohort of stage II on, the trial stops for futility when, for every pair on the estimated curve, the posterior probability of a response probability above 0.15 is below 0.1 \citep{jimenez2022combining}.
The design makes three assumptions.
Toxicity and response are independent given the doses, both probabilities rise with each dose, and stage I and stage II enroll the same population.

The authors estimate the type I error and the power of the test only by simulation.
The type I error is the probability of rejecting the null hypothesis when the highest response probability on the true curve is 0.15.
The power is the probability of rejecting it when the highest response probability on the true curve is 0.40.
The simulations of the authors had 1000 simulated trials per scenario, each of 60 patients, 30 in each stage.
The proportion of patients with a dose-limiting toxicity, averaged over the simulated trials, was 0.29 to 0.34 across the authors' scenarios, against the target probability of 0.33.
The power was 0.70 to 0.85 in the scenarios in which the highest response probability on the true curve was 0.40.
The type I error was 0.07 to 0.29 in seven of the eight null scenarios and close to 0.5 in the eighth \citep{jimenez2022combining}.
The authors provide R and JAGS code for their simulations on GitHub.\footnote{\url{https://github.com/jjimenezm1989/Phase-I-II-design-combining-two-cytotoxics}}

In favor of the design, it re-estimates the maximum tolerated dose curve after each cohort of stage II from the toxicity outcomes of all patients.
The design also uses the response outcomes of the patients of stage I in stage II, and it needs no fixed grid of doses.
The earlier two-stage design of \citet{tighiouart2019two} for two drugs at continuous doses differs in two of these respects.
That design fixes the maximum tolerated dose curve at the end of stage I and does not use the response outcomes of stage I \citep{jimenez2022combining}.
However, the paper proves no bound on the type I error of the design of Jim\'enez and Tighiouart.
Nor does the paper set the cutoff of the test by simulation so that the type I error stays below a stated value \citep{jimenez2022combining}.
The design also applies only to drugs whose toxicity and response both rise with each dose.
Consider the pairs whose probability of a dose-limiting toxicity is at most 0.33.
When both probabilities rise with each dose and the maximum tolerated dose curve lies within the dose ranges, the pair with the highest response probability among these pairs lies on that curve.
Otherwise this pair may lie off the curve, where the design does not search.

\paragraph{The design of Jim\'enez and Tighiouart in our trials of two drugs}
For our trials of two drugs, we changed the design as follows (Section~\ref{sec:S_impl}).
First, the tuning settings included a stage I of a quarter of the patients not on placebo, besides a stage I of half of these patients as in the paper.
The chosen setting had half of the patients in stage I, as in the paper, in five of the six kinds of trial of two drugs (Table~\ref{tab:supp_v3_tuning}).
The target probability of a dose-limiting toxicity was set equal to the toxicity probability above which a pair counts as unsafe, 0.30, in place of 0.33.
Second, from the authors' code we took the percentiles of stage I, in place of the 25th to the 50th of the paper.
The percentiles of the code are the 40th for the two patients after the first cohort, the 45th for the next two, and the 50th from then on.
From the same code we took a cap of 0.2 on the increase of a dose, on the dose scale on which the highest dose is 1.
A new dose of a drug may exceed the dose of that drug given to the previous two patients by at most this cap.
Third, the continuous doses were rounded to the nearest of the dose levels 0.2, 0.4, 0.6, 0.8 and 1.0 of each drug.
In our trials, the design therefore assigned only the 25 pairs of the 5 by 5 grid (Section~\ref{sec:S_sim-trials}).
The escalation with overdose control of the design took the place of the shared safety rule of Section~\ref{sec:S_sim-trials} (Section~\ref{sec:S_impl}).
As in the paper, the first cohort received the lowest dose of both drugs, here the pair (0.2, 0.2).
The pair (0.2, 0.2) differs from the planned starting pair of the trials of two drugs, the pair (0.6, 0.6) of Section~\ref{sec:S_sim-trials}, which the design of \citet{willard2026bayesian} gave to its first cohort in our trials.
Fourth, the paper has no placebo group, and in our trials the placebo patients entered both models as data at the pair (0, 0), as Section~\ref{sec:S_impl} describes.
Fifth, the selection at the end changed.
The paper recommends the pair on the estimated curve with the highest posterior probability of a response probability above 0.15.
In place of the paper's recommendation, the design selected the pair with the smallest total dose that met two conditions (Section~\ref{sec:S_impl}).
First, the toxicity probability of the pair, estimated at the posterior medians of the model coefficients, was at most 0.30.
Second, the estimated response of the pair met the final rule of the chosen tuning setting (Table~\ref{tab:supp_v3_tuning}).
Under one of the two final rules, the posterior probability that the response probability was at least 0.50 reached a cutoff, and under the other, the posterior mean response probability was at least 0.50 plus a margin.
Only pairs at which at least three patients not on placebo had an observed outcome could be selected (Section~\ref{sec:S_sim-measures}).
Pairs with the same total dose were ordered as for the goal pair (opening of Section~\ref{sec:S_designs}).
Neither of the two learning settings in the tuning of the reported version used the paper's stopping rules for toxicity and futility, and the authors' simulation code does not use them either.
In stage II, the only limit on the toxicity probabilities of the pairs assigned was therefore that the design drew the pairs along the estimated maximum tolerated dose curve, on which the estimated toxicity probability equals 0.30.
Each drawn pair was then rounded to the nearest pair of the 5 by 5 grid, and the estimated toxicity probability of this rounded pair can exceed 0.30.
Sixth, in both stages, the doses of the next cohort were chosen after each cohort of three patients not on placebo, in place of cohorts of two and five (Section~\ref{sec:S_sim-designs}).
The models fitted in each stage were refitted at the same times.
In stage I, the doses were still chosen by the paper's rule for pairs of successive patients.
In each pair of successive patients, one patient received a new dose of the first drug and the other a new dose of the second drug.
Each of the two patients had the other drug held at a dose given earlier.
Because doses are rounded, the rule of the authors' code that alternates the two drugs often keeps the same patient of a pair on the same drug (Section~\ref{sec:S_impl-two}).
Because the doses were chosen for pairs of patients, a cohort of three patients contained patients from two pairs of successive patients.
The second patient of a pair of successive patients could belong to the next cohort.
In that case, the doses of both patients were chosen when the first patient entered, and the second patient received the dose chosen at that time.

\paragraph{Results of the design of Jim\'enez and Tighiouart in our trials of two drugs}
The results of this design in this paragraph are for the limit of 0.10 on false selection, at which every design was tuned (Section~\ref{sec:S_tuning}).
A correct pair is a safe pair whose true response probability is from 0.50 to 0.60, both included (opening of Section~\ref{sec:S_designs}).
Correct selection is the proportion of the 2,046 simulated trials, one on each random dose-response surface with a goal pair, that select a correct pair.
Section~\ref{sec:S_sim-measures} defines the paired difference and its standard error, where the paired difference is the mean difference in correct selection between two designs run on the same simulated trials.
With 100 patients, correct selection of this design was 0.356 (Monte Carlo standard error 0.011).
Correct selection was higher than that of the fixed 3 by 3 factorial by 0.013 (paired Monte Carlo standard error 0.013), and the 95\% interval for the difference, \ensuremath{-}0.011 to 0.038, includes 0.
Correct selection was also higher than that of the fixed 5 by 5 factorial, which allocates patients to the same 25 pairs, by 0.015 (paired Monte Carlo standard error 0.012).
With 200 patients, the final selection of this design used the larger computation of Section~\ref{sec:S_further-two}, and its correct selection was 0.489 (Monte Carlo standard error 0.011).
Correct selection was higher than that of the fixed 3 by 3 factorial by 0.062 (paired Monte Carlo standard error 0.013, 95\% interval 0.035 to 0.088).
Correct selection was also higher than that of the fixed 5 by 5 factorial by 0.051 (paired Monte Carlo standard error 0.013).
Two scenarios without a correct pair, Scenario 6 and a null scenario of synergy shape, were not used for tuning (Section~\ref{sec:S_sim-measures}).
With 100 patients, the largest probability of false selection over these two scenarios was 0.121 for this design.
The largest probability was 0.116 for the fixed 3 by 3 factorial and 0.105 for the fixed 5 by 5 factorial.
With 200 patients, the same three values were 0.128, 0.111 and 0.149.
An unsafe pair is a pair with a true toxicity probability above 0.30.
A design was eligible for recommendation only when two conditions held (Section~\ref{sec:S_results}).
The largest probability of false selection of the design over these two scenarios was at most the limit plus 0.03, and its mean proportion of patients on unsafe pairs was at most 0.20.
On the random surfaces, the mean proportion of patients not on placebo who received an unsafe pair was 0.038 with 100 patients and 0.051 with 200 patients.
For the fixed 3 by 3 factorial, this proportion was 0.079 and 0.063.
With 100 and with 200 patients, this design therefore met both conditions for eligibility at this limit.
Section~\ref{sec:S_results-two} gives the kinds of trial in which this design was better than every eligible fixed design, two in all, and what these results depend on.
Table~\ref{tab:supp_v3_two} gives these results for every kind of trial of two drugs (Section~\ref{sec:S_results-two}).

\paragraph{The design of Willard et al. for patient subgroups}
The design of Willard et al.\ \citep{willard2026bayesian} is an early phase design for two or more drugs given together.
All the examples of the paper have two drugs.
The design is meant for trials in which the best dose pair may differ between patient subgroups.
The subgroups are defined by a discrete baseline covariate, which is disease severity in the trial that the paper plans.
The best pair of a subgroup is the pair with the largest expected efficacy among the pairs whose expected toxicity is at or below a limit set for that subgroup.
Efficacy and toxicity are each measured on a continuous scale, and both must be observed before the next cohort is treated.
Each subgroup starts at the pair with the lowest dose of every drug.
In the examples of the paper, each cohort has two patients per subgroup.

After each cohort, two Gaussian process models, one for efficacy and one for toxicity, are refitted to the outcomes of all patients in all subgroups.
A Gaussian process model treats the unknown mean outcome as a random function of the doses and the subgroup covariate.
In the paper's models, the values of this function at any finite set of points are jointly normal, with a squared exponential covariance.
The correlation between two points therefore decreases with the distance between them.
The fitted surface is smooth, and it need not rise with dose.

Each cohort receives a pair from an allowed region, the rectangle of pairs from the lowest dose of each drug up to a highest allowed dose of each drug.
The highest allowed doses grow by a fixed step after each cohort, whatever toxicity has been observed.
In the examples of the paper, the second cohort may receive any pair up to half of each dose range.
The third cohort may receive any of the 25 pairs of the paper's 5 by 5 grid of dose pairs.
The next cohort of a subgroup receives the pair in the allowed region with the largest constrained expected improvement, a criterion computed from posterior draws of the model hyperparameters.
In each draw, the current best efficacy is the largest drawn efficacy among the pairs of the allowed region whose drawn toxicity is at or below the limit of the subgroup.
The expected improvement of a pair is the expected amount by which its efficacy exceeds the current best efficacy, counted as zero when it does not.
The expected improvement is multiplied by the probability that the toxicity of the pair is at or below the limit of the subgroup.
The criterion is the average of this product over the draws.
A decision is the choice of the pair for the next cohort of a subgroup.
A subgroup stops when it reaches the number of patients planned for it before the trial.
A subgroup stops earlier once the entropy of the posterior distribution of which pair is best in that subgroup has stayed below a cutoff at a number of consecutive decisions.
The number of consecutive decisions is one more than the number of drugs, which is three with two drugs.
In the examples of the paper, which have two subgroups, the remaining patients of a stopped subgroup then go to the other subgroup.
A subgroup also stops for toxicity when, at the same number of consecutive decisions, no pair in the allowed region is likely safe.
Here likely safe means that the posterior probability that the toxicity of the pair is at or below the limit of the subgroup exceeds a cutoff.
The examples of the paper switch this rule off.
At the end, the design recommends for each subgroup the posterior mode of its best pair, the pair that is best in the largest share of posterior draws.

The design controls no error rate, and the authors estimate its operating characteristics only by simulation.
One of them is the probability of toxic selection, the proportion of simulated trials that recommend a pair whose true toxicity exceeds the limit of the subgroup.
Another is the proportion of simulated trials that recommend the true best pair, which the authors call the probability of correct selection.
We call the latter the probability of recommending the true best pair, because our probability of correct selection (opening of Section~\ref{sec:S_designs}) counts any correct pair.
The authors simulated the trial of aroxybutynin and atomoxetine in obstructive sleep apnea that they plan, with 120 patients and no early stopping \citep{willard2026bayesian}.
The probability of recommending the true best pair was 0.77 in severe disease and 0.48 in mild to moderate disease.
The probability of recommending the true best pairs of both subgroups in the same trial was 0.40.
R and Stan code for the simulations is in the online supplement of the paper.

In favor of the design, it chooses a separate pair for each subgroup from both efficacy and toxicity.
The two models of the design are fitted to the outcomes of all subgroups together, so that the estimate for each subgroup also uses the outcomes of the other subgroups.
The design does not assume that efficacy or toxicity rises with the dose.
However, because the allowed region grows by a fixed step after each cohort, the design does not wait for toxicity outcomes before it opens higher doses.
In the examples of the paper, the third cohort may therefore already receive the pair with the highest doses.
The authors simulated nine scenarios.
The scenarios combine three differences between the toxicity curves of the two subgroups (none, small and large) with three differences between their efficacy curves.
Without a difference or with the small difference between the toxicity curves, both true best pairs were recommended in the same trial with a probability of about 0.20 to 0.34.
With the large difference, the best pairs of the two subgroups differed, and this probability was about 0.10, as read from a figure of the paper.
With this large difference, the probability of toxic selection rose above the range of 0.20 to 0.30 that the authors call acceptable \citep{willard2026bayesian}.
The probability of toxic selection rose in the subgroup whose toxicity curve the authors varied.
The authors report that the probabilities of recommending the true best pair and of toxic selection depend on the prior mean of the Gaussian process models.
The main text of their paper gives no values for this dependence.
The authors studied only subgroups of equal size and equal enrollment, so the paper does not show the operating characteristics of the design when one subgroup is smaller than the other.

\paragraph{The design of Willard et al. in our trials of two drugs}
Our trials of two drugs have no patient subgroups, so the design was run with one group.
We changed the design as follows (Section~\ref{sec:S_impl}).
The binary response and toxicity outcomes were treated as continuous outcomes, and the placebo patients entered both models as data at the pair (0, 0).
The prior mean of each model was a constant or a linear function of the two doses, and this choice was part of the tuning setting (Table~\ref{tab:supp_v3_tuning}).
With a linear prior mean, the linear function was fitted by least squares to the outcomes observed up to each refit.
The models were refitted only at decisions at which at least two patients not on placebo had an observed outcome.
At earlier decisions, the next cohort received the previous pair.
Each cohort had three patients not on placebo, in place of two per subgroup.
The first cohort received the planned starting pair of the trials of two drugs, the pair (0.6, 0.6) of Section~\ref{sec:S_sim-trials}, in place of the lowest pair.
At each decision with a refit, the next cohort received the pair with the largest constrained expected improvement, the criterion of the paper.
Only pairs that lay in the allowed region and that the restriction for toxicity described below allowed were considered.
The allowed region was grown only at decisions with a refit.
At the $k$th decision with a refit, the highest allowed dose of each drug was the larger of two values.
The first is 0.6, the starting dose, and the second is $k$ times the step by which the region grows.
The highest allowed dose of each drug was therefore never below 0.6, so the allowed region always contained the starting pair.
The step is a tuning constant on the dose scale on which the highest dose is 1, and Table~\ref{tab:supp_v3_tuning} calls it the growth of the dose region.
The chosen value of the step differs between the kinds of trial.
In the planned trial of two drugs, the chosen step is 0.25, so the allowed region is the whole 5 by 5 grid from the fourth decision with a refit on.

We used the paper's stop for toxicity in a form that also restricts the pairs that may be given at every decision with a refit.
A pair in the allowed region may be given only if the posterior probability that its toxicity probability exceeds 0.30 is at most a cutoff, the toxicity stop level.
The paper states its cutoff as a lower bound on the posterior probability that the toxicity probability is below the limit.
The two posterior probabilities add up to one, so the paper's cutoff and our toxicity stop level also add up to one.
The paper gives no value for its cutoff, so we made the toxicity stop level a tuning constant.
Every chosen tuning setting uses 0.80, and Table~\ref{tab:supp_v3_tuning} names a toxicity stop level only where a setting uses another value.
A pair could therefore be given when the posterior probability that its toxicity probability is at most 0.30 was as low as 0.20.
At a decision with a refit at which no pair in the allowed region may be given, the next cohort received the pair with the smallest total dose, (0.2, 0.2).
When this happened at three consecutive decisions with a refit, the trial stopped for toxicity with no pair selected.
In the numbered scenarios, at most 0.4\% of the simulated trials of any kind of trial of two drugs stopped for toxicity, and on the random surfaces at most 0.7\% (Section~\ref{sec:S_impl}).
The paper's stop for a low entropy of the posterior distribution of the best pair was not used.
This stop is also not used in the simulation study of the paper or in the design of the trial that the paper plans, which has no early stopping.
At the end, in place of the posterior mode of the best pair, the design selected the pair with the smallest total dose that met two conditions.
First, the posterior mean response probability of the pair was at least 0.50 plus a margin.
Second, the posterior probability that its toxicity probability was at most 0.30 was at least a tuning constant that Table~\ref{tab:supp_v3_tuning} calls the probability of safety.
Only pairs at which at least three patients not on placebo had an observed outcome could be selected (Section~\ref{sec:S_sim-measures}).
Pairs with the same total dose were ordered as for the goal pair (opening of Section~\ref{sec:S_designs}).
The margin is the cutoff of this design, the constant that the tuning chose to bring the largest false selection of the design over the tuning scenarios to the limit on false selection (Section~\ref{sec:S_tuning}).
Table~\ref{tab:supp_v3_tuning} gives the chosen margin and probability of safety in each kind of trial.

\paragraph{Results of the design of Willard et al. in our trials of two drugs}
The results of this design in this paragraph are for the limit of 0.10 on false selection, at which every design was tuned (Section~\ref{sec:S_tuning}).
Here the probability of correct selection is the proportion of simulated trials that select a correct pair (opening of Section~\ref{sec:S_designs}).
The proportion is over 2,046 simulated trials, one on each random dose-response surface with a goal pair.
With 100 patients, correct selection of this design was 0.360 (Monte Carlo standard error 0.011).
Correct selection was higher than that of the fixed 3 by 3 factorial by 0.017 (paired Monte Carlo standard error 0.012), and the 95\% interval for the difference, \ensuremath{-}0.007 to 0.041, includes 0.
Correct selection was also higher than that of the fixed 5 by 5 factorial, which allocates patients to the same 25 pairs, by 0.019 (paired Monte Carlo standard error 0.012).
With 200 patients, correct selection of this design was 0.425 (Monte Carlo standard error 0.011).
Correct selection was lower than that of the fixed 3 by 3 factorial by 0.003 (paired Monte Carlo standard error 0.013, 95\% interval \ensuremath{-}0.028 to 0.022).
Correct selection was also lower than that of the fixed 5 by 5 factorial by 0.013 (paired Monte Carlo standard error 0.014).
Both differences at 200 patients are smaller than their paired Monte Carlo standard errors, so the design is not shown to differ from either fixed factorial (Section~\ref{sec:S_sim-measures}).
The two scenarios without a correct pair that were not used for tuning are Scenario 6 and a null scenario of synergy shape (Section~\ref{sec:S_sim-measures}).
With 100 patients, the largest probability of false selection over these two scenarios was 0.112 for this design.
The largest probability was 0.116 for the fixed 3 by 3 factorial and 0.105 for the fixed 5 by 5 factorial.
With 200 patients, the same three values were 0.061, 0.111 and 0.149.
An unsafe pair is a pair with a true toxicity probability above 0.30.
On the random surfaces, the mean proportion of patients not on placebo who received an unsafe pair was 0.093 for this design with 100 patients and 0.107 with 200 patients.
For the fixed 3 by 3 factorial, this proportion was 0.079 and 0.063.
For the fixed 5 by 5 factorial, it was 0.092 and 0.070.
With 200 patients, the design of Willard et al.\ therefore had a higher mean proportion of patients on unsafe pairs than either fixed factorial.
The proportion for this design was still below the limit of 0.20 for eligibility, and its largest false selection on the two scenarios not used for tuning was within the limit plus 0.03 (Section~\ref{sec:S_results}).
With 200 patients at the limit 0.20, this design was better than every eligible fixed design (Section~\ref{sec:S_results-two}).
Our minimum of three patients with an observed outcome at the selected pair lowered the correct selection of this design more than that of the fixed factorials, and Table~\ref{tab:supp_two_nomin} gives the results without this minimum.
Table~\ref{tab:supp_v3_two} gives these results for every kind of trial of two drugs (Section~\ref{sec:S_results-two}).

\paragraph{The design of Heath et al. for three listed dose pairs}
The design of Heath et al.\ \citep{heath2020a} is a Bayesian design that selects one of three dose pairs of two approved drugs.
In the same trial, it compares the selected pair with standard care for non-inferiority.
The selected pair is the pair with the highest posterior mean probability of success, where success is adequate sedation.
The design was planned for a trial of 410 children undergoing procedural sedation.
The trial compares three pairs of doses of intranasal ketamine and dexmedetomidine with intravenous ketamine, the standard care.
A failure is either under-sedation or over-sedation.

A fixed 40\% of patients receive standard care, and the others are randomized among the three pairs.
The randomization probabilities are equal for the first 150 patients.
From then on, they are proportional to the posterior probability that each pair has the highest probability of adequate sedation.
The randomization probabilities are changed at five interim analyses, after 150, 200, 250, 300 and 350 patients.
A pair is paused, so that it receives no patients, when its posterior probability of being best is 0.05 or less, the cutoff for pausing a pair.
The probabilities of the other pairs are then rescaled to sum to one.
A paused pair returns when a later interim analysis raises its posterior probability of being best above 0.05.
At the end, log-logistic models for the probabilities of under-sedation and of over-sedation as functions of the two doses determine the pair with the highest posterior mean probability of adequate sedation.
The trial then concludes that this pair is non-inferior when the posterior probability is at most 0.037 that standard care has a success probability higher than that of the pair by at least the non-inferiority margin of 0.178.
The trial concludes that standard care is better by at least the margin when this posterior probability is at least 0.608.
The authors set this second cutoff by simulation, so that this conclusion is reached in half of the simulated trials in one configuration.
In this configuration, the success probability is 0.97 for standard care and 0.78, 0.73 and 0.68 for the three pairs.
Otherwise, the design calls the result inconclusive \citep{heath2020a}.

The authors prove no property of the design.
The authors set the cutoff of 0.037 by simulation, so that the probability of a false claim of non-inferiority is 0.05 in one configuration \citep{heath2020a}.
In this configuration, the success probability is 0.97 for standard care and 0.792 for the pair with the highest true success probability, which is lower by exactly the margin.
The success probability is 0.742 and 0.692 for the other two pairs.
Neither log-logistic model has a term for an interaction between the two log doses.
The authors chose monotone models from expert opinion, but the priors of the slopes are centered at 0 and do not force a monotone fit.
Each model has three parameters for the three pairs, so it fits any three probabilities exactly.
The outcomes at one pair therefore affect the estimates for the other pairs only through the priors.
The prior for the success probability of standard care has mean 0.97 and an effective sample size of 16, so it weighs as much as the outcomes of 16 patients.
In one scenario of the authors, the success probabilities were 0.97 for standard care and 0.90, 0.85 and 0.80 for the three pairs.
In this scenario, the trial concluded non-inferiority of the selected pair in 93\% of simulated trials.
In 77\% of simulated trials, the trial both selected the pair of highest true success probability and concluded its non-inferiority \citep{heath2020a}.
The code for the design is in the online supplement of the paper.

In favor of the design, one trial both selects the pair and compares it with standard care.
The authors simulated trials with success probabilities of 0.93, 0.88 and 0.83 for the three pairs.
In 83\% of these trials, the response-adaptive randomization with the cutoff of 0.05 for pausing a pair allocated the most patients to the pair with the highest true success probability.
The paper reports no comparison with equal randomization \citep{heath2020a}.
The final decision of the design has three possible conclusions, and it distinguishes a trial that fails to show non-inferiority from a trial that shows standard care better by at least the margin.
A posterior probability between the cutoffs of 0.037 and 0.608 is reported as inconclusive \citep{heath2020a}.
However, in the authors' scenario in which the highest true success probability of a pair was 0.83, 66\% of the simulated trials had an inconclusive result, the largest proportion among their eight scenarios \citep{heath2020a}.
The paper does not restate the success probability of standard care for each scenario.
The counts of non-inferior pairs in the paper agree with a success probability of standard care of 0.97 in every scenario, and the paper reports no other value.
The probability of a false claim of non-inferiority is therefore not reported for any other success probability of standard care \citep{heath2020a}.
The authors also report claims of non-inferiority in scenarios in which the success probability of standard care is 0.97 and no pair is non-inferior.
When the highest true success probability of a pair was 0.78, non-inferiority was claimed in 2\% of trials, and when it was 0.75, non-inferiority was claimed in under 1\% of trials \citep{heath2020a}.
Both 0.78 and 0.75 are more than the margin below standard care.
The authors set the sample size of 410 by an interval for the difference in success probability between standard care and the combination of the two drugs, treated as one arm.
With this sample size, the average length of the 95\% highest posterior density interval for this difference is at most 0.07.
The calculation of the sample size does not take into account the adaptive randomization or the selection of a pair.

\paragraph{The design of Heath et al. in our trials}
In our comparison, the response-adaptive randomization of this design was used without its non-inferiority test (Section~\ref{sec:S_impl}).
The randomization was run as randomization among listed doses in the trials of one drug and as randomization among listed packages in the center trials.
The design was not run in the trials of two drugs.
In the trials of one drug, the design randomized among the lowest, the middle and the highest dose.
Every fifth patient received placebo, in place of 40\% on standard care.
In place of the log-logistic models, the three response probabilities had independent Beta(1, 1) priors.
With 100 patients, the paper's schedule of interim analyses, after 150, 200, 250, 300 and 350 of its 410 patients, was scaled to the 80 patients not on placebo.
The scaled interim analyses divide the patients not on placebo into stages of 29, 10, 10, 10, 9 and 12 patients, and with 200 patients the schedule was scaled in the same way (Section~\ref{sec:S_impl}).
The cutoff for pausing a listed dose, 0.05 in the paper, became a tuning constant (Section~\ref{sec:S_impl}).
At the end, in place of the paper's selection of the pair with the highest posterior mean probability of success, the design selected a listed dose by one of two rules of ours.
Under the first rule, the design selected the lowest listed dose that met three conditions.
First, the shared safety rule had not closed the dose (Section~\ref{sec:S_sim-trials}).
Second, at least three patients not on placebo had an observed outcome at the dose (Section~\ref{sec:S_sim-measures}).
Third, the posterior probability that its response probability was at least 0.50 reached a selection threshold that we added, a tuning constant.
Under the second rule, the third condition was instead a posterior mean response probability of at least 0.50 plus a margin.
The tuning chose the second rule in 11 of the 17 kinds of trial of one drug in which the design was run (Section~\ref{sec:S_impl}).
Table~\ref{tab:supp_v3_tuning} gives, in each kind of trial, the chosen cutoff for pausing and the chosen cutoff of the final selection (Section~\ref{sec:S_tuning}).
In the center trials, the design randomized the intervention centers of each of the three stages among three listed packages of launch days and coaching visits.
The listed packages are 1 launch day and 1 visit, 3 launch days and 20 visits, and 5 launch days and 40 visits (Section~\ref{sec:S_impl}).
The randomization of the second and the third stage was computed from the outcomes of the earlier stages.
At the end, again in place of the paper's selection, the design selected the cheapest listed package that met two conditions.
First, at least one patient had an observed outcome at the package, in place of the drug trials' minimum of three patients not on placebo.
Second, under a Beta(1, 1) prior, the posterior probability that the outcome probability of the package was at least 0.60 reached a selection threshold that we added, the cutoff of the design.
The design was also run with a second list, whose middle package is three launch days and five coaching visits (Section~\ref{sec:S_impl}).
Table~\ref{tab:supp_v3_tuning} gives the chosen values of the tuning constants of this design in the center trials, for both lists, among them its cutoff for pausing.

\subsection{Designs that change the components of an intervention}\label{sec:S_designs-components}
The three designs of this section change the components of an intervention during the trial, or the randomization among the combinations of the levels of factors with two levels each.
The LAGO design \citep{nevo2021analysis,bing2023learnasyougo} changes the level of each component given to later centers.
The design of \citet{kaplan2020batch} changes the settings stored in the implanted spinal cord stimulator of one patient.
We treat these settings as the components of that patient's treatment (Section~\ref{sec:S_search-choice}).
The factorial Bayesian uncertainty directed design of \citet{kotecha2024uncertainty} changes the randomization among the combinations of the levels of factors with two levels each.
An example of a factor is a drug given or not, or given at a low or a high dose.
The combinations are fixed before the trial.

After each stage, the LAGO design recommends a package, a combination of component levels, to the centers of the next stage.
The recommended package is the one that best meets optimization criteria set before the trial.
In the first LAGO papers, and in our trials, it is the cheapest package whose estimated outcome probability reaches a prespecified value, the outcome goal \citep{nevo2021analysis,bing2023learnasyougo}.
The LAGO papers name other criteria.
The goal can be a weighted average outcome probability over a group of centers \citep{nevo2021analysis} or an increase of the mean outcome of each center by a prespecified amount \citep{bing2023learnasyougo}.
A goal for the power of the final test can be added to the outcome goal or used alone, and the recommended package can instead maximize this power within a fixed budget \citep{bing2025learn}.
The best outcome within a fixed budget \citep{lagotrials} and the highest patient satisfaction within a budget \citep{spiegelman2026optimizingcomplexhealthintervention} are further criteria, and a trial can use more than one \citep{spiegelman2026optimizingcomplexhealthintervention}.
The outcome probability of each package is estimated from the outcomes and the delivered packages of all earlier stages.
The authors of the LAGO design prove two results under conditions given in the paragraph on the LAGO design below: the estimates of the component effects are consistent and asymptotically normal, and a test of intervention against control centers that has its nominal type I error without adaptation also has it with adaptation.

Our center trials run two LAGO designs (Section~\ref{sec:S_sim-designs}).

The design of \citet{kaplan2020batch} is for one patient with an implanted spinal cord stimulator.
At each monthly clinic visit at which calibration has not stopped, the design stores a new batch of eight settings in the stimulator.
Two of these settings are kept from the previous batch, and six are chosen from all settings.
The choice uses the patient's daily report of whether that day's setting was preferred to the previous day's.
The design of Kaplan and Murray controls no error rate.

After every patient, the design of \citet{kotecha2024uncertainty} uses the binary outcomes observed before the next patient is randomized to change the randomization probabilities.
The allocation can be driven by one of four quantities of posterior uncertainty, all four defined in the paragraph on this design below.
The authors of the design set by simulation a cutoff on the posterior probability that a combination has a higher response probability than control.
The cutoff was set separately for each of the four quantities and for each scenario of the paper.
The probability of a false recommendation is estimated by the proportion of simulated trials that recommend a combination in a null scenario, in which every combination has the control response probability of that scenario.
The cutoff makes this probability 0.10.
For the total posterior variance of the model coefficients, one of the four quantities, the authors prove that the allocation proportions converge almost surely to a fixed allocation.
The proof assumes a correct logistic model with fixed true coefficients, a uniform prior, a lower bound on each randomization probability and a unique solution of the equations that define this allocation.

Of the three designs of this section, only the LAGO design was simulated.
The reasons for not simulating the other two designs are given in their paragraphs and in notes c and d of Table~\ref{tab:S_methods_full}.

Extensions of the LAGO design allow continuous outcomes \citep{bing2025dissertation}, a goal for the power of the final test \citep{bing2025learn} and fixed center effects \citep{bui2026addressing}.
The protocols of three ongoing implementation trials adopt the LAGO design \citep{tong2023trusted,herce2024evaluating,longenecker2025implementation}.
A methods preprint describes its use to choose packages of health interventions \citep{spiegelman2026optimizingcomplexhealthintervention}.
No published trial has used the LAGO design to choose doses for patients. The LAGO design on stages of patients was made for this study by authors of the LAGO design (Section~\ref{sec:S_impl}).

\paragraph{The Learn-As-you-GO (LAGO) design}
The LAGO design \citep{nevo2021analysis,bing2023learnasyougo} is intended for implementation trials, which study how an intervention is delivered in health centers.
In these trials, new centers enter in stages, and each center delivers a package, a level of each component of the intervention.
Examples of components are the duration in days of the launch of the intervention at a center and the number of coaching visits.
The cost of each package is known before the trial.

The rules are as follows.
After each stage, a logistic regression is fitted to the outcomes of all completed stages.
The model regresses the outcome on the package that each center actually delivered and on measured center characteristics.
The fit gives the cheapest package whose estimated outcome probability reaches a prespecified value, the outcome goal.
The design recommends this package to the centers of the next stage.
A center may deliver a different package.
When no package within the bounds of the components reaches the outcome goal, a shrinkage rule \citep{bing2025learn} decides how far each component moves toward its upper bound.
Under this rule, a component with a positive estimated effect moves from its level in the current package only when its estimated effect exceeds a threshold.
The threshold is half of the effect that would just reach the outcome goal with that component at its upper bound and the other components at the bounds that give the highest estimated outcome probability.
The component then moves toward its upper bound in proportion to the excess over the threshold.
The level of a component with a negative estimated effect is not changed.
At the end, one logistic regression on all stages gives the estimated effect of each component and a test of the null hypothesis that no component has an effect.
The final regression also gives the cheapest package estimated to reach the outcome goal and a 95\% confidence set for that package.
The confidence set holds the packages whose 95\% confidence interval for the outcome probability contains the outcome goal.
The true optimal package is the cheapest package whose true outcome probability reaches the outcome goal.
The confidence set has asymptotic 95\% coverage when the outcome probability of the true optimal package equals the outcome goal.

The authors prove two results.
The first concerns the maximum likelihood estimator of the component effects.
Provided that the recommended packages converge in probability to fixed packages, this estimator is consistent and asymptotically normal.
The asymptotic variance of the estimator is the same as in a trial whose packages were fixed in advance.
The Wald test of the null hypothesis that no component has an effect therefore has its nominal type I error asymptotically.
In the proofs, the number of patients per center grows while the number of centers is fixed, and each center's share of the patients converges to a constant.
The proofs assume a correctly specified logistic model.
They also assume that the outcomes of a stage depend on the earlier stages only through the recommended package.
They assume that outcomes are independent given the delivered package and the measured center characteristics, so that there is no random center effect.
Finally, the proofs assume that the delivered package is not related to other causes of the outcome once these characteristics are taken into account.
The second result applies when the trial also includes control centers, which deliver no package.
Under the null hypothesis of no package effect, a test of intervention against control centers that has its nominal type I error without adaptation also has it with adaptation.
The second result needs only that the assignment of centers to intervention or control does not depend on earlier outcomes.

The simulations of \citet{nevo2021analysis} had 2,000 simulated trials per scenario.
The 95\% confidence intervals for the component effects covered the true effects in 94\% to 96\% of trials.
The authors report the type I error of the test of no component effect as ``close to the nominal value of 0.05''.
The authors also report the bias of the package recommended for the second stage, as an estimate of the true optimal package.
The bias of this recommended package was ``often much more substantial'' than that of the package estimated at the end of the trial.
The authors add that the packages estimated in the earlier stages ``were generally biased, especially when stage 1 sample size was small''.
Scenario 1 of \citet{nevo2021analysis} has 40 centers, 20 in the first stage and 20 in the second.
In this scenario, for what they call a typical center, the authors computed the bias of the level of each component of the optimal package, on the scale of that component.
A typical center is a center whose single center characteristic, a standard normal covariate, equals 0.
The authors studied three sets of true component effects.
The sample sizes per center were 50, 100 or 200 patients in the first stage and 100, 200, 500 or 1000 in the second, in all combinations.
Over these settings, the largest absolute bias of the package recommended for the second stage was 0.534, with 50 patients per center in the first stage and 200 in the second.
The largest absolute bias of the package estimated at the end was 0.345, with 50 patients per center in the first stage and 100 in the second.
Both were for the first of the two components, in the units of that component \citep[supplementary Table A3]{nevo2021analysis}.
The R package LAGOtrials on the Comprehensive R Archive Network (CRAN) \citep{lagotrials} computes the recommended package and its confidence set.

In favor of the design, the test of intervention against control centers needs no correction for the changes of package when the assignment of centers to intervention or control does not depend on earlier outcomes.
The final analysis is an ordinary logistic regression on all stages, which standard software fits.
The cost of each component enters the choice of package, so that the package recommended at the end is the cheapest one estimated to reach the outcome goal.
However, the proofs give consistency of the estimates and nominal coverage of the intervals only as the number of patients per center grows with the number of centers fixed.
The coverage of the confidence set for the package also needs the true optimal package to attain the outcome goal exactly.
The model assumes that the measured center characteristics account for all differences between centers, with no random center effect, whereas our center trials have a random center effect (Section~\ref{sec:S_sim-trials}).

\paragraph{The LAGO design in our center trials}
In our center trials, we simulated two LAGO designs (Section~\ref{sec:S_impl}).
They are the LAGO design with three stages and the LAGO design with two stages.
The published model has no effect of time, and we let the tuning choose whether to add a term for each stage to it.
We added this option, for these two designs and for the factorial designs alike, after results had been seen (Section~\ref{sec:S_sim-designs}).
In place of the published recommendation of the cheapest package estimated to reach the outcome goal, both designs selected another package at the end (Section~\ref{sec:S_impl}).
Each of the two designs computes a path of cheapest packages from its fitted model and selects the first package on this path whose one-sided lower confidence bound for the outcome probability of an intervention center of mean birth volume is at least 0.60.
When the model has a stage term, a constant of the final selection decides whether the bound is taken at the first stage or at the latest stage (Section~\ref{sec:S_impl}).
The goal package is defined at the first stage.
The confidence level of the bound is a tuning constant.
The tuning compared two variances for this bound: the published model-based variance and the CR2 variance by center \citep{clubsandwich}.
The CR2 variance is a sandwich variance that treats the patients of a center as one cluster.
The R package clubSandwich computes it and corrects it for a small number of centers.
The center trials have three tuning scenarios without a goal, each with 1,000 simulated trials.
With each variance, the confidence level was set so that the largest probability of false selection over these three scenarios equaled 0.10 (Section~\ref{sec:S_tuning}).
With the model-based variance and an intracluster correlation of 0.362, every confidence level that we evaluated, up to 0.99999, had a largest probability of false selection above 0.10 (Section~\ref{sec:S_sim-designs}).
In the planned trial, the LAGO design with three stages needed a confidence level of 0.9997 with the model-based variance and 0.897 with the CR2 variance.
The model-based variance needs the higher level because it ignores the correlation of patients within a center.
Of the two variances, the tuning chose the one with the higher mean correct selection on the random tuning curves of the center trials that have a goal package (Section~\ref{sec:S_tuning}).
Table~\ref{tab:supp_v3_tuning} gives the chosen variance and confidence level of each LAGO design in each kind of center trial.

\paragraph{Later papers on the LAGO design}
\citet{bui2026addressing} add center fixed effects to the model.
When every center takes part in more than one stage, the estimated component effects are then consistent even when differences between centers that do not change over time are not explained by the measured characteristics.
The example of \citet{bui2026addressing} is the EXTRA-CVD study, a randomized trial in people with human immunodeficiency virus (HIV) and raised systolic blood pressure at three HIV clinics in the United States.
\citet{bui2026addressing} simulated 2,000 data sets of a hypothetical second stage of this trial.
The outcome goal was a mean reduction of 5.0 mmHg.
Because of the random error of the estimates of the component effects in the first stage, the packages of the second stage had an expected mean reduction below this goal.
Under these packages, the expected mean reduction in the intervention centers over both stages was 3.37 mmHg, compared with 5.71 mmHg when the second stage used the package of the first stage.
In a second setting, the outcome goal was 9 mmHg, and the lower bounds of the components were set to the package of the first stage.
In this setting, the expected mean reduction was 7.62 mmHg with the packages of the second stage chosen by the LAGO design.
The expected mean reduction was 5.71 mmHg when the second stage used the package of the first stage \citep{bui2026addressing}.

The simulations of \citet{nevo2021analysis} compare the LAGO design with no other design.
In a web appendix, \citet{bing2023learnasyougo} compare the LAGO design with a factorial design and with the multiphase optimization strategy.
In this strategy, the components are first screened in a separate experiment, for example a factorial experiment, before the intervention is evaluated.
The authors describe the power of the LAGO design as higher than the power of both.
The values of the power are given in that appendix only.
The preprint of \citet{bing2025learn} compares the LAGO design with only a power goal with a fractional factorial design by their power. With 40, 50 and 60 participants per center in each stage, the power of the fractional factorial design was 59.2\%, 68.3\% and 76.5\%. With a cubic cost function, that of the LAGO design was 72.4\% to 87.4\%, 75.7\% to 91.7\% and 80.0\% to 94.8\%, depending on the power goal and on whether the goal was set on conditional or unconditional power. With a linear cost function, it was 72.7\% to 86.7\%, 76.3\% to 91.0\% and 80.5\% to 94.0\% \citep[Appendix Sections F.4 and F.5]{bing2025learn}.

\paragraph{The LAGO design in our trials of one drug and of two drugs}
Section~\ref{sec:S_impl} gives the rules of the LAGO design on stages of patients.
In the trials of two drugs, the patients of the first stage of the LAGO design on stages of patients were assigned in turn to five pairs of doses.
The first part of the shared safety rule allows no dose of either drug more than one level above its highest dose given so far, and the second part closes pairs for toxicity (Section~\ref{sec:S_sim-trials}).
The five pairs are the starting pair (0.6, 0.6) and the four corner pairs of the region of pairs that are not closed and that the first part of the rule allows.
At the start of the trial, these corner pairs are (0.2, 0.2), (0.2, 0.8), (0.8, 0.2) and (0.8, 0.8), as Section~\ref{sec:S_impl} describes.

\paragraph{The batch Bayesian optimization design of Kaplan and Murray}
The design of \citet{kaplan2020batch} calibrates the implanted spinal cord stimulator of one patient at clinic visits.
In the paper's simulations, calibration lasts at most a year, with one visit a month.
The device stores only eight settings at a time, and new settings can be stored only at a visit.
Each day, the device uses one of the eight stored settings at random, never the same setting on two days in a row.
The patient reports whether that day's setting was preferred to the previous day's.

The model is a Bayesian Bradley-Terry model for these paired comparisons.
In this model, each setting has a preference score, and the log odds of preferring one setting to another is the difference of their scores.
At each visit, the model is refitted to all answers given up to that visit.
The prior of the model, a Gaussian Markov random field, gives neighboring settings similar scores.
Settings not yet tried therefore also receive estimated scores.
Calibration stops early if one of two posterior probabilities exceeds its cutoff.
The first is the posterior probability that the range of the patient's preference scores is below 1, with a cutoff of 0.15 in the paper's main simulations.
When the range is 1, the patient prefers the best setting to the worst with probability 0.73, and the paper treats a smaller range as no meaningful gain from calibration \citep{kaplan2020batch}.
The second is the posterior probability that the current best setting has a score within 0.5 of the true best, with a cutoff of 0.90 in these simulations.
If calibration continues, the next batch of eight settings is built one setting at a time.
The first setting of the batch is the setting of the last batch with the highest expected preference score.
The second is the setting of the last batch with the largest expected gain in preference score over the first.
Each of the six further settings is chosen from all settings.
Each of these six settings has the largest expected gain in preference score over the best setting already in the batch, a rule that the paper calls q-EI.
The authors used this batch rule in their simulations of the stopping rules.
At the end, the patient receives the setting with the highest posterior mean preference score.

The authors chose the stopping cutoffs by simulation over grids of values, weighing the quality of the final setting against the duration of calibration.
The cutoffs were not set to control an error rate.
The model treats the daily answers as independent given the preference scores, and it treats the preferences as constant over the year.
The authors simulated a device with one parameter, the frequency.
In these simulations, the answers followed the model in five scenarios.
In each of them, the probability that the patient prefers the final setting to the truly best setting was 0.48 to 0.49, where 0.50 means equal preference \citep{kaplan2020batch}.
In the first scenario of the paper, the patient's preference scores span 0.17, below the range of 1 used by the first stopping rule.
In this scenario, calibration stopped after a mean of 6.71 of the 12 months \citep{kaplan2020batch}.
R functions for the design are on GitHub.\footnote{\url{https://github.com/ankaplan02/BBOptNeuro}}

In favor of the design, it never needs more than the eight settings that the device can store.
The design needs only one answer, yes or no, from the patient each day.
The design also estimates the preference for settings not yet tried.
However, the authors also simulated answers biased toward the current day's setting, by adding 0.5 or 1 to the log odds of preferring that setting.
The paper calls a patient selective when the range of the patient's preference scores is large, and the simulations with biased answers used ranges of 1.54 and 2.30 for these patients.
For a selective patient with this bias, the authors write that attaining highly beneficial settings at the end of calibration ``is made extremely difficult''.
For answers with this bias, the paper gives the probability that the patient prefers the final setting to the truly best setting only in its web tables \citep{kaplan2020batch}.
The paper does not compare the design with programming the device by settings fixed in advance.
The paper reports no use in patients, and all its results are simulated.

The design was not simulated in our study (Section~\ref{sec:S_search-choice}).
The design chooses the settings of a device for a single patient from that patient's daily paired preferences.
Every trial of our simulation study, in contrast, assigns doses or packages to 60 to 300 patients or to 32 or more centers and observes a binary outcome on each patient.
To compare the authors' code with their paper, we ran the code for the first scenario of the paper (Section~\ref{sec:S_checks}).
Calibration stopped after a mean of 2.30 months over 33 simulated patients (Monte Carlo standard error 0.39).
Our mean is about 11 standard errors below the 6.71 months that \citet{kaplan2020batch} reported.
The difference is larger than the pass rule of our checks allows (Section~\ref{sec:S_checks}).
One possible cause is that we reconstructed the true preference scores of that scenario from a figure of the paper (Section~\ref{sec:S_checks}).
Another is that the code calls a function that it does not define, which suggests that it differs from the code used for the paper.

\paragraph{The factorial Bayesian uncertainty directed design of Kotecha et al.}
The design of \citet{kotecha2024uncertainty} is for factorial trials in which each factor has two levels.
For example, a factor may be a drug given or not, or a drug given at a low or a high dose.
The combinations of the levels of the factors are fixed before the trial.
As \citet{kotecha2024uncertainty} note, factorial trials usually randomize patients equally among the combinations, whichever comparison the trial aims at.
The rule of this design is defined for binary outcomes that are observed before the next patient is randomized.

Before the trial, the investigators fix the combinations, the sample size and the target quantity, the quantity that the trial aims to estimate.
An example of a target quantity is the difference in response probability between the best combination and control.
The authors' implementations use a logistic model with main effects and all interactions between two factors.
The allocation uses one of four quantities of posterior uncertainty, which the authors call measures of posterior uncertainty.
The expected information gain of a combination is the expected reduction in this quantity from one more outcome on that combination.
The first quantity is the total posterior variance of the model coefficients.
The second is the entropy of the posterior distribution of which combination is best.
The third is the posterior variance of the largest response probability.
The fourth is the posterior variance of the difference between the largest response probability and the response probability of control.
Below, we call the fourth the quantity based on the difference from control.
After every patient, the randomization probability of each combination is set proportional to this expected information gain raised to a fixed exponent.
The exponent is 1 in the examples for which the paper states it.
The paper also gives the option of a lower bound on each randomization probability.
The paper fixes this bound at an arbitrary positive value, and the proof of the paper assumes the bound.
At the end, the design considers the combinations for which the posterior probability of a response probability higher than that of control exceeds a cutoff.
Among them, it recommends the one with the largest lower limit of the one-sided 90\% credible interval for the difference from control.
The design recommends control if no combination has a posterior probability above the cutoff.

The cutoff is set by simulation, separately for each of the four quantities of uncertainty and each scenario.
The probability of a false recommendation is estimated by the proportion of simulated trials that recommend a combination in a null scenario, in which every combination has the control response probability of that scenario.
The cutoff makes this probability 0.10.
For the total posterior variance of the model coefficients, the first of the four quantities, the authors prove that the allocation proportions converge almost surely to a fixed allocation.
The proof assumes a correct logistic model with fixed true coefficients, a uniform prior, a lower bound on each randomization probability and a unique solution of the equations that define this allocation.
One of the authors' scenarios has two factors and 350 patients.
In this scenario, the allocation driven by the quantity based on the difference from control recommended a combination truly better than control in 97\% of trials, against 82\% with equal randomization \citep{kotecha2024uncertainty}.
The authors also simulated three completed factorial trials again, with the allocation driven by the quantity based on the difference from control \citep{kotecha2024uncertainty}.
In these simulations, the outcomes were known four weeks after randomization.
With this delay, the probability of recommending a combination more effective than control was 0.98, 0.94 and 0.93, against 0.99, 0.96 and 0.94 with outcomes known at once.
R code with documentation is in the online supplement of the paper and on GitHub.\footnote{\url{https://github.com/GopalKot/fBUD}}

In favor of the design, the allocation favors the combinations whose next outcome is expected to give the largest reduction in the posterior uncertainty about the target quantity fixed before the trial.
The paper has seven scenarios in which at least one combination is better than control.
Thompson sampling randomizes in proportion to the posterior probability that each combination is best.
In all seven scenarios, the allocation driven by the quantity based on the difference from control had a higher probability of recommending a combination truly better than control than equal randomization or Thompson sampling.
The allocation driven by the entropy of which combination is best had a higher probability than both in six of the seven scenarios \citep[Table 3]{kotecha2024uncertainty}.
However, the probability of a false recommendation is known only in the null scenario at which each cutoff was set, and not in other scenarios without an effect.
Delayed outcomes were studied only with the quantity based on the difference from control and a delay of four weeks.
The recommendation also depends on the assumed logistic model and on the choice of target quantity.

The design was not simulated in our study (Section~\ref{sec:S_search-choice}).
Each factor of the design has two levels, whereas the doses and the components of our simulated trials have five or more levels.
The design recommends a combination that is credibly better than control, which means that the posterior probability that its response probability is higher than that of control exceeds the cutoff.
The simulated trials instead seek the lowest safe dose, or the safe pair with the smallest total dose, whose true response probability is at least 0.50.
In the center trials, they seek the package with the lowest cost per center whose true outcome probability is at least 0.60.

\subsection{Methods that adapt other features of the trial}\label{sec:S_other}
This section describes 11 methods published from 2021 to 2026 that adapt a feature of the trial other than the dose or the intervention, or that correct the inference after an adaptation.
The selection rule of Section~\ref{sec:S_search-search}, applied to the final 203 included methods, chooses 15 methods.
The rule gives each method one point for each of three properties.
The first is publicly available software that the paper names.
The second is a type I error rate or a coverage of the final inference shown by a proof or by simulation in the authors' own scenarios.
The third is use in a trial or on real trial data.
The rule considers the included methods whose first paper had at most 30 citations and that are used in at most three trials.
Among them, it takes the two methods with the highest score for each of the eight kinds of adaptation of Section~\ref{sec:S_search-search}.
The eight kinds are the seven features of a trial that a design can change and an eighth kind, analysis methods for adaptive trials.
Ties in the score are broken first by the lower number of citations of the first paper and then by a random draw.
For the components of an intervention, the rule takes only one method.
The rule leaves out the LAGO design, because Section~\ref{sec:S_designs-components} describes it.
In its place, the rule takes the design of \citet{kaplan2020batch}, the only included method of that kind that is not built on the LAGO design (Section~\ref{sec:S_search-search}).
Of these 15 methods, four are among the 14 published designs of Sections~\ref{sec:S_designs-dose} to~\ref{sec:S_designs-components}.
The four methods are the quasi-likelihood design, the correlated Beta design, the design of \citet{heath2020a} and the design of \citet{kaplan2020batch}.
The remaining 11 methods are those of this section.

Of the 11 methods of this section, nine are designs, each assigned to one of the seven features of Section~\ref{sec:S_search-search}.
Together, these nine designs cover five of the seven features.
None of them changes the dose, feature 1, or the components of an intervention, feature 6, which Sections~\ref{sec:S_designs-dose} to~\ref{sec:S_designs-components} cover.
One design changes feature 2, the randomization probabilities, through the assignment of each new patient to an arm \citep{kapelner2021a}.
Two designs change feature 3, the set of arms.
One sets the significance level of each arm that enters a platform trial over time \citep{zehetmayer2022online}, and the other drops sequences of treatments at interim analyses \citep{li2026bayesian}.
Feature 4, the eligible population, is changed by two designs \citep{cherlin2024cross,lin2021sample}.
The designs of \citet{lin2021sample} also change the sample size together with the population, and they were assigned to the population.
Section~\ref{sec:S_search-search} gives the rule for a design that changes more than one feature.
Feature 5, the sample size or the time of stopping, is changed by two designs \citep{zhong2025efficient,he2026two}.
Feature 7, the endpoint or another feature of the trial, is changed by two designs.
One of them chooses the primary endpoint \citep{roig2022adaptive}, and the other chooses the final test \citep{danzer2025adaptive}.
The remaining two methods are of the eighth kind, analysis methods for adaptive trials.
The two analysis methods correct the point estimates and the confidence or credible intervals after the selection of an arm \citep{bunouf2026bayesian} or of a subgroup \citep{zhu2026confidence}.
None of the 11 methods of this section was simulated, because none of them changes the dose or the intervention.

\paragraph{Sequential matching with learned covariate weights}
\citet{kapelner2021a} proposed an allocation rule for trials with two arms and a continuous outcome, in which patients arrive one at a time and are assigned on arrival.
During a first period, each patient is assigned by a fair coin.
In the authors' simulations, this period covers 35\% of the sample.
After this period, each new patient is compared with the waiting unpaired patients.
When the distance to the closest of them is below a cutoff, the two patients form a pair and the new patient is given the arm opposite to that of the waiting patient.
Otherwise, the new patient is assigned by a fair coin and waits for a match.
The distance weights each baseline covariate by the size of its estimated association with the response among earlier patients.
The covariates therefore need not be ranked in advance.
The treatment effect is estimated by combining two estimates: the mean of the differences in response within pairs and the difference in mean response between the unpaired patients of the two arms.
The combined estimate is tested by a randomization test, which the authors argue is exact under the sharp null hypothesis that the treatment has no effect on any patient.
The authors simulated trials with 50 patients and a treatment effect equal to the standard deviation of the errors, and tested at the 5\% level.
With matching on learned weights and the randomization test, the power was 0.76 to 0.78.
With the authors' earlier matching design \citep{kapelner2014matching}, which used an unweighted Mahalanobis distance, the power was 0.61 to 0.73 \citep{kapelner2021a}.
The R package SeqExpMatch implements the design.
However, each allocation needs the responses of all earlier patients.
The paper suggests a way to handle delayed responses but does not evaluate it.

\paragraph{Online control of the false discovery rate in platform trials}
\citet{zehetmayer2022online} proposed significance levels for platform trials, in which arms enter over time and share one control arm.
The levels control the false discovery rate, the expected proportion of false rejections among all rejections, while the number of arms is still unknown.
Each arm is tested at a level that is a prespecified fraction of the target one-sided false discovery rate, 0.025 in the authors' simulations.
The level depends on the order in which the arm entered.
The level is also increased by each rejection among the arms that entered earlier, when that rejection is known at the time of the test.
The paper gives three group sequential forms of these levels.
In each group sequential form, each arm has one interim analysis, with early stopping for efficacy or futility.
The proof sketch of the paper covers two of the three forms and assumes independent test statistics.
A shared control arm, however, makes the statistics positively dependent.
With a shared control, the control of the false discovery rate therefore rests on simulation.
The authors used efficacy boundaries of the O'Brien and Fleming type \citep{obrien1979multiple}, a standard rule for group sequential tests that sets a stricter boundary at the interim analysis than at the final analysis.
With this rule, the critical value of the final analysis is close to that of a test without an interim analysis.
The futility boundary was 0.5 on the P value of stage 1 \citep{zehetmayer2022online}.
The average power is the expected proportion of arms with an effect whose null hypothesis is rejected.
The authors report that this power was ``nearly identical'' with and without the interim analysis.
When no arm had an effect, stopping at the interim analysis saved on average about a quarter of the sample size of stage 2, by our reading of a figure of the paper \citep{zehetmayer2022online}.
The online supplement of the paper gives R code.
However, with no earlier rejection the levels fall with the order of entry.
With a target false discovery rate of 0.025, no bound on the number of arms and no earlier rejection, the levels of the first three arms are 0.00134, 0.00029 and 0.00025.
Every later arm is therefore tested at a level below 0.00025 unless the null hypothesis of an arm that entered earlier was rejected \citep{zehetmayer2022online}.

\paragraph{Bayesian design for sequentially integrated therapies}
\citet{li2026bayesian} proposed a design that compares sequences of two treatments by overall survival.
Each sequence is a treatment for the acute phase followed, in survivors, by a treatment for the chronic phase.
Each patient is randomized once to a whole sequence, so that the treatments for the chronic phase are not compared only among the survivors of the acute phase.
At planned interim analyses, a sequence is dropped when the posterior probability that its survival exceeds that of control by a set margin falls below a futility boundary.
The trial stops for superiority when this probability for the leading sequence exceeds an upper boundary.
The two constants that set these boundaries are chosen by simulation, so that the probability of selecting any sequence is at most 0.05 in one scenario in which no sequence has longer survival than control.
No property of the design is proved.
The authors' example is a hypothetical trial in alcohol-associated hepatitis, with a treatment for the acute phase followed by a treatment for alcohol use disorder.
The authors searched over sample sizes from 150 patients upward, in steps of 10 patients.
A sample size of 300 patients was the smallest at which a pair of the two constants met two requirements \citep{li2026bayesian}.
The pair kept the probability of selecting any sequence at most 0.05 in that scenario, and it gave a probability of at least 0.80 of selecting a sequence superior to control.
R code is in the online supplement of the paper.
However, interim analyses use only patients with complete follow-up.
With 12 months of follow-up, each interim analysis therefore uses only patients enrolled at least a year earlier.

\paragraph{Adaptive enrichment with risk scores from cross validation}
\citet{cherlin2024cross} proposed adaptive enrichment of a trial with two arms and a binary outcome when no known biomarker identifies the patients who benefit.
Adaptive enrichment restricts enrollment after an interim analysis to the patients predicted to benefit.
If the test of an overall effect at the interim analysis rejects at the 0.05 level, the trial continues in the whole population.
Otherwise, each patient receives a risk score, which is a weighted sum of the patient's baseline covariates (100 in the authors' simulations).
The weight of each covariate is its estimated interaction with treatment from a logistic regression on that covariate alone.
In a cross validation, the weights used for a patient are estimated on the folds that do not contain that patient.
The patients are then split into two clusters by $k$-means clustering of the score, with $k=2$.
The treatment effect in the cluster with higher scores is then tested at a prespecified interim level.
If this test rejects at that level, stage 2 enrolls only the patients whose score is closer to the mean of that cluster than to the mean of the other cluster.
Otherwise, the trial stops for futility.
When the trial is enriched, the P values of the subgroup test in the two stages are combined by Stouffer's method.
Each P value is converted to a standard normal quantile.
The weighted sum of these quantiles, divided by the square root of the sum of the squared weights, is referred to the standard normal distribution.
The paper does not state the weights.
The familywise type I error is the probability of rejecting at least one of the overall and the subgroup null hypotheses that are true.
Without enrichment, its nominal value of 0.05 is split into 0.04 for the overall test and 0.01 for the subgroup test.
After enrichment, the subgroup test uses 0.05.
In one simulated scenario without an effect, the familywise type I error was 0.02 to 0.04 for interim levels of 0.05 to 0.2 \citep{cherlin2024cross}.
The R package caden implements the design.
However, the clustering always finds a group with higher scores.
In the authors' simulations without a treatment effect, the trial was therefore enriched in 3.3\% to 16.2\% of the simulated trials, depending on the setting \citep{cherlin2024cross}.

\paragraph{Sample size re-estimation in adaptive enrichment}
\citet{lin2021sample} proposed two designs for trials with two arms and two predefined biomarker subgroups.
At one interim analysis, both designs may enrich the trial and recompute its sample size.
At the interim analysis, each design uses the test statistics of the two subgroups to decide whether to stop, to continue in both subgroups, or to keep only the subgroup with the larger statistic.
The conditional power is the probability of rejecting the null hypothesis given the interim data, when the true treatment effect equals the estimate at the interim analysis.
The sample size of stage 2 is then recomputed to reach a target conditional power of 0.80.
An efficacy boundary and a final critical value are computed from the interim data.
With normal outcomes and known variance, these two values keep the familywise type I error at its nominal one-sided level of 0.05 when the effects in both subgroups are zero.
The designs were compared with a fixed design without enrichment.
In the three scenarios of the paper in which only one subgroup had an effect, both designs had higher power than the fixed design.
With the largest of these effects, 0.4 standard deviations, the power was 0.923 and 0.927 for the two designs, against 0.795 for the fixed design \citep{lin2021sample}.
However, in the three scenarios of the paper in which both subgroups had effects of at least 0.2 standard deviations, both designs had lower power than the fixed design.
With an effect of 0.2 standard deviations in both subgroups, the power was 0.752 and 0.710 for the two designs, against 0.795 for the fixed design \citep{lin2021sample}.
The R package esDesign on CRAN implements both designs.

\paragraph{Bayesian design with one arm for a less intensive treatment}
\citet{zhong2025efficient} proposed a design with one arm for rare cancers.
The design tests whether a less intensive treatment keeps the probability of surviving two years without an event above a historical benchmark.
With an exponential model and a gamma prior built from earlier studies, the posterior at each interim analysis has an explicit formula.
The trial can stop for efficacy or futility.
Without interim analyses, the authors' simulations gave a type I error that they describe as approximately the nominal 5\%.
The type I error was below 5\% with a strongly informative prior.
The authors did not report the type I error with interim analyses, and they state that their stopping rule is not formally calibrated.
The authors also compared the design with a two-stage log-rank design with one sample and with a two-stage Bayesian design, in 1,000 simulated trials.
The authors compared the designs by the median, over the simulated trials, of the test statistic at each interim analysis.
With their design, this median crossed the efficacy boundary at an earlier interim analysis than with the two other designs.
No type I error or power was reported for these comparisons \citep{zhong2025efficient}.
The R package BayesAT implements the design.
However, the exponential model assumes a constant hazard.
In cancers in which relapses are concentrated in the first years after treatment, the hazard instead falls over time.

\paragraph{Restricted mean survival time with early futility stopping}
\citet{he2026two} proposed a randomized two-stage phase II design that compares arms by the restricted mean survival time, the mean survival up to a set time.
At the interim analysis, the trial stops for futility unless two conditions hold.
The new arm must exceed control by a set margin in restricted mean survival time, and its own restricted mean survival time must exceed a set level.
At the final analysis, the null hypothesis of no difference in restricted mean survival time is rejected only if the two conditions hold again.
The final analysis has its own margin, level and set time, which can differ from those of the interim analysis.
The margin and the level are taken from a grid of values.
The design uses the combination of margins and levels with the highest simulated power among those whose simulated type I error, under the assumed survival of the control arm, is at most the nominal level.
In the authors' simulations, this design and a two-stage log-rank design were planned to meet the same targets for the type I error and the power.
When the survival curves separated late, the design of \citet{he2026two} needed in total about 10\% fewer patients than the two-stage log-rank design.
When the curves separated early, the authors report that their design needed ``nearly half'' as many patients as the two-stage log-rank design \citep{he2026two}.
The paper states that its R package ScuRMST is on GitHub but gives no address.
However, the type I error is calibrated at the assumed survival of the control arm only.
The type I error rises when the control arm survives longer than assumed.

\paragraph{Blinded choice of the primary endpoint}
\citet{roig2022adaptive} proposed a design with two arms for a binary composite endpoint.
The sample size that this endpoint needs depends on the unknown correlation between its components.
At an interim or final analysis, the blinded pooled data and the planned odds ratios are used to estimate the event probabilities in the control arm and the correlation between the components.
The primary endpoint becomes the composite endpoint or its main component, whichever needs fewer patients.
The sample size can then be recalculated.
The arms are never compared at this step, so the final analysis uses the unadjusted test of the selected endpoint.
The authors simulated the global null hypothesis of no effect on either component.
Under this null hypothesis, the design without recalculation of the sample size had a type I error of at most 0.0524.
The bound of 0.0524 held both when the endpoint was chosen at an interim analysis and when it was chosen at the end.
The median over the simulated settings was 0.0498 \citep{roig2022adaptive}.
The text of the paper does not state the nominal level.
The paper states, without a value, that the type I error was also maintained at the nominal level for the design with recalculation \citep{roig2022adaptive}.
With correctly specified odds ratios, the simulated power never fell below the planned power of 0.80 \citep{roig2022adaptive}.
Code is on GitHub.\footnote{\url{https://github.com/MartaBofillRoig/eselect}}
However, the design relies on correctly specified odds ratios for the components and on an equal correlation between the components in both arms.

\paragraph{Adaptive choice of the weighted log-rank test}
\citet{danzer2025adaptive} proposed a two-stage survival design for trials in which the hazards may not be proportional and the shape of the benefit over time is unknown.
Stage 1 uses a multidirectional log-rank test, which combines weighted log-rank tests that give more weight to early events, more weight to late events or equal weight to all events.
At the interim analysis, spline survival models fitted to each arm are projected forward.
The projection is used to choose the weighted log-rank test with the highest conditional power for stage 2.
The weighted log-rank statistics have asymptotically independent increments.
Combining the P values of the two stages by a rule fixed in advance therefore controls the type I error asymptotically.
The paper names two of these rules, the inverse normal method and Fisher's product of the P values, and its simulations use the inverse normal method.
In the authors' simulations, the design had higher power than the two-stage log-rank test when the effect occurred early or late.
Under proportional hazards, the authors report ``not much difference'' between the six two-stage procedures they compared, with the highest power for the two-stage log-rank test \citep{danzer2025adaptive}.
The steps of the design can be run with the R packages mdir.logrank, flexsurv and rpact.
The paper names no code for the whole adaptive procedure.
However, the design gives a test only, with no effect estimate or confidence interval.

\paragraph{Estimate corrected for bias after the selection of an arm}
\citet{bunouf2026bayesian} proposed a correction for the upward bias of the estimated response probability of the arm selected in a trial with a binary outcome.
The trial compares two or more arms over more than one stage.
Priors built from the expected stopping stage of the arm give less weight to response probabilities that would make the arm likely to be selected.
Posterior means and quantiles under these priors give the estimate and the interval at any analysis.
The authors show by simulation only, and do not prove, that the correction reduces the bias in trials that select an arm.
In one simulated two-stage design, the arm or arms with the most responses after 10 patients per arm are kept, and each kept arm receives 10 more patients.
With two, three or four arms and all response probabilities 0.3, the mean bias of the final estimate was 0.031 to 0.044, against 0.046 to 0.088 for maximum likelihood.
The response probability of one arm was also varied.
The bias was then lower than that of maximum likelihood, except when the true response probability of that arm was near 1 \citep{bunouf2026bayesian}.
R functions are given in an appendix of the paper.
However, the authors also drew true response probabilities from Beta distributions with mean 0.3.
Averaged over these draws, the one-sided 95\% lower limit covered the true response probability in only 91\% to 93\% of simulated trials, for two, three or four arms \citep{bunouf2026bayesian}.

\paragraph{Confidence intervals after adaptive enrichment}
\citet{zhu2026confidence} proposed confidence intervals and point estimates for two-stage enrichment designs that compare two arms and select among two prespecified subgroups at the interim analysis.
For each value of the effect size, the method computes the probability of a result at least as extreme as the one observed, under the two-stage design.
The probability may be computed given the selection made at the interim analysis or without conditioning on it.
The confidence interval is the set of effect sizes for which this probability is not below the nominal tail level.
If this probability increases with the effect size, the intervals keep their nominal level under the asymptotic normal model, both conditionally on the selection and unconditionally.
The effect size at which this probability equals one half is a median unbiased estimate.
The authors simulated 10,000 trials per setting.
For a selected subgroup, the conditional one-sided 97.5\% and two-sided 95\% intervals had coverage that the authors describe as close to the nominal level \citep{zhu2026confidence}.
R functions are in the online supplement of the paper.
However, when both subgroups are kept, the method uses a separate interval for an effect common to the two subgroups.
The interval for a common effect assumes equal effects in the two subgroups.
When the effects differ, it covers the average effect over the population less often than its nominal 97.5\%.
In the authors' simulations, the coverage of this interval was lowest when the subgroup effects were 0.5 and 0, or 0.2 and $-0.2$ \citep{zhu2026confidence}.

\section{Simulation settings in full}\label{sec:S_sim}

This section gives in full the settings of the simulation study that Section~\ref{sec:methods-sim} of the main text summarizes.
We describe the study by the five elements proposed by \citet{morris2019using}: its aim, how the trials were simulated, the decision that is evaluated, the designs compared and the performance measures.
What \citet{morris2019using} call performance measures we call operating characteristics.
Section~\ref{sec:S_sim-trials} gives the simulated trials and scenarios, Section~\ref{sec:S_sim-measures} the operating characteristics, and Section~\ref{sec:S_sim-designs} the designs compared and how their tuning constants were chosen.

The aim of the study was to compare with each other, and with standard designs, the eight published adaptive designs of Section~\ref{sec:S_designs} that we simulated.
The standard designs are designs without adaptation, or with one planned change of the allocation, that a trial statistician would plan for the three types of trial described next.
The first type, which we call the trials of one drug, is a trial of one drug against placebo.
The second type, which we call the trials of two drugs, is a trial of two drugs given together.
The third type, which we call the center trials, is a trial in which health centers deliver a package of two components.
The trials of one drug and the trials of two drugs together are called the drug trials.
A kind of trial is one combination of the settings of one type of trial, and the kinds of trial are listed below.
Within each kind of trial, all designs were run in the same scenarios and with common random numbers, which the paragraph on common random numbers below defines.
The designs were compared on the operating characteristics of Section~\ref{sec:S_sim-measures} that apply to each design.

In the trials of one drug, there are two standard designs.
The fixed design gives the five doses equally often to the patients not on placebo and selects a dose only at the end of the trial.
An interim analysis is a planned analysis, during the trial, of the outcomes observed so far, after which the allocation of later patients or centers may change.
The fixed design with one interim analysis holds its interim analysis once half of the patients not on placebo are enrolled.
At the analysis, it drops every dose for which the posterior probability that the response probability is at least 0.50 is below 0.10.
In the trials of two drugs, the standard designs are the fixed 3 by 3 and the fixed 5 by 5 factorials.
Each fixed factorial gives every pair of doses of its grid equally often.
In the center trials, the standard designs are the fixed package, the fixed factorial design, and factorial screening, then roll-out.
The fixed package gives every intervention center the planned starting package.
The fixed factorial design assigns the intervention centers to nine packages in successive blocks of nine centers, each block in random order.
Factorial screening, then roll-out, assigns four packages in the first stage and gives all later intervention centers one package that it selects in response to the outcomes of that stage.
Two of the standard designs change the allocation once during the trial, in response to the outcomes observed by then.
The fixed design with one interim analysis changes it at this analysis, and factorial screening, then roll-out, changes it after its first stage.
The other standard designs never change the allocation.
Section~\ref{sec:S_sim-designs} gives the rules of every standard design.

The decision evaluated is the dose, pair of doses or package that a design selects at the end of the trial.
Selecting none is also a possible decision.
Each type of trial has one goal, common to all designs: the goal dose, the goal pair or the goal package, which Section~\ref{sec:S_sim-trials} defines.
The selections of every design are scored against this goal and against the correct doses, pairs or packages, which Section~\ref{sec:S_sim-measures} defines together with correct and false selection.

For each type of trial, we call one combination of settings the planned trial.
In the drug trials, the planned trial has 100 patients, a delay ratio of 0.25, enrollment that continues while outcomes are pending and a limit of 0.10 on false selection.
The delay ratio is the time from enrollment to the outcome divided by the enrollment period (Section~\ref{sec:S_sim-trials}).
The limit on false selection bounds, for each design, the largest probability of false selection over the scenarios without a goal that were used for tuning (Section~\ref{sec:S_tuning}).
In the center trials, the planned trial is the main center trial of Section~\ref{sec:S_sim-trials} at an intracluster correlation of 0.10, with the same limit.
Every scenario of Table~\ref{tab:scenarios} of the main text was run in these planned trials.

Each type of trial was also simulated with other settings.
Every design was tuned anew in each kind of trial (Section~\ref{sec:S_tuning}).
The trials of one drug have 23 kinds of trial.
In 12 of them, enrollment continues while outcomes are pending, with one kind of trial for each number of patients and delay ratio.
These trials have 60, 100, 200 or 300 patients and a delay ratio of 0, 0.25 or 0.50.
In four kinds of trial, enrollment pauses at each interim analysis, with 100 or 200 patients and a delay ratio of 0.25 or 0.50.
The continual, correlated Beta and stochastic approximation designs were not run with paused enrollment.
The three designs change the dose before each patient or each cohort of three patients, so with paused enrollment their trial would last at least the number of patients or cohorts times the outcome delay.
In four kinds of trial, the limit on false selection is 0.05 or 0.20 in place of 0.10, with 100 or 200 patients and a delay ratio of 0.25.
In two kinds of trial, toxicity is observed at a quarter of the response delay, with 100 or 200 patients and a delay ratio of 0.50.
In the last kind of trial, the drug has 10 dose levels, 0.1, 0.2, \ldots, 1.0, with 100 patients and a delay ratio of 0.25.
Randomization among listed doses was run only in the kinds of trial with 100 or 200 patients.

The trials of two drugs have six kinds of trial.
These kinds of trial combine 100 or 200 patients with a limit on false selection of 0.05, 0.10 or 0.20, all with a delay ratio of 0.25 and continued enrollment.
The center trials have six kinds of trial.
These kinds of trial combine the main center trial or the larger center trial with an intracluster correlation of 0.02, 0.10 or 0.362.
The larger center trial has twice as many intervention and control centers as the main center trial (Section~\ref{sec:S_sim-trials}).
The final test of the larger center trial is one-sided at level 0.020 instead of 0.025 (Section~\ref{sec:S_sim-measures}).
The fixed package and randomization among listed packages were run only in the main center trial at an intracluster correlation of 0.10. Randomization among listed packages is the design of \citet{heath2020a} applied to a list of three packages (Section~\ref{sec:S_sim-designs}).

In every kind of trial, each design was applied to 2,000 simulated trials in each scenario.
The exceptions are Scenario 0 of the trials of one drug and Scenarios 0 and 7 of the center trials, which had 5,000 simulated trials each. With 200 patients at the limit 0.10, the design of Jim\'enez and Tighiouart and the fixed 5 by 5 factorial had 8{,}000 trials in all in each of Scenarios 6 and 10 (Section~\ref{sec:S_further-two}).
Every scenario of the drug trials was run in every kind of trial of its type.
Scenarios 2 and 6 of the center trials were run only at an intracluster correlation of 0.10, and Scenario 4 was run only in the main center trial at 0.10.
In addition, each design was run on 5,000 random dose-response curves in every kind of trial of one drug, with one simulated trial on each curve.
Each design was run in the same way on 5,000 random dose-response surfaces in every kind of trial of two drugs and on 5,000 random center models in every kind of center trial.
The end of Section~\ref{sec:S_sim-trials} describes how the curves, surfaces and center models were drawn and how many of them have a goal.

The Monte Carlo standard error of an estimate is its standard deviation over repetitions of the whole simulation study.
Section~\ref{sec:S_sim-measures} describes how it was estimated.
In the scenarios of Table~\ref{tab:S_scenarios_full}, we estimated the Monte Carlo standard error of each probability of correct or false selection.
The estimated standard error was at most 0.012 in the trials of one drug, 0.012 in the trials of two drugs and 0.0112 in the center trials.
The bounds hold over all kinds of trial and all designs, each design with the constants tuned in that kind of trial.
On the random curves with a goal dose, the estimated Monte Carlo standard error of correct selection was at most 0.012 in the trials of one drug.
On the random surfaces with a goal pair, the estimated Monte Carlo standard error of correct selection was at most 0.012.
On the random center models with a goal package, this standard error was at most 0.0075.

The tuning used scenarios without a goal, called the tuning scenarios (Section~\ref{sec:S_tuning}).
None of them is among the reported scenarios, which are the scenarios, random curves, random surfaces and random center models whose results Section~\ref{sec:S_results} gives.
The final selection cutoff of each design was set so that its largest false selection over these tuning scenarios equaled the limit of the kind of trial.
Where the steps of the cutoff did not allow equality, the cutoff chosen was the one whose largest false selection was closest to the limit without exceeding it.
This limit is 0.10 unless the kind of trial has the limit 0.05 or 0.20.
In the trials of one drug, every design met this limit in every kind of trial (Section~\ref{sec:S_tuning}).
A dose or pair is unsafe when its true toxicity probability is above 0.30 (Section~\ref{sec:S_sim-trials}).
In the drug trials, the setting chosen for each design also had to keep the mean proportion of patients on unsafe doses or pairs over 1,000 random tuning curves or surfaces at 0.20 or below.
The random tuning curves and surfaces are drawn as the reported random curves and surfaces, but from other seeds (Section~\ref{sec:S_tuning}).
The center trials have no unsafe packages, so only the limit on false selection applies to them.

In the reported scenarios without a goal, no safe dose or pair has a true response probability of at least 0.50, and no package has a true outcome probability of at least 0.60.
In these scenarios, a probability of false selection of 0.10, the limit of the planned trial, has the following Monte Carlo standard errors.
The standard error is 0.004 with 5,000 simulated trials, in Scenario 0 of the trials of one drug and in Scenarios 0 and 7 of the center trials.
The standard error is 0.007 with 2,000 simulated trials, in Scenarios 6 and 7 of the trials of one drug and in Scenarios 0, 6 and 10 of the trials of two drugs.
Scenario 10 of the trials of two drugs is a scenario of synergy shape in which no safe pair reaches 0.50 (Table~\ref{tab:scenarios} of the main text).
Section~\ref{sec:S_tuning} gives the corresponding values on the tuning scenarios.

The simulations were run in R 4.5.3 \citep{rcore2026r}.
The R packages used are named where each method that uses them is described, in Sections~\ref{sec:S_sim-measures}, \ref{sec:S_sim-designs} and~\ref{sec:S_impl}.

\paragraph{Common random numbers.}
In each scenario, every design used the same random numbers in each simulated trial (common random numbers).
Each difference between two designs is therefore estimated from paired simulated trials.
The outcomes themselves differ between designs, because they depend on the doses or packages that each design gives.
In the drug trials, the patients are numbered in order of enrollment, and each patient has three independent random numbers, uniform on (0, 1).
The three numbers fix the response, the toxicity and the dropout of that patient, whatever dose or pair the design gives.
The patient responds when the first number is below the true response probability of the dose or pair given.
The patient has a toxicity when the second number is below the true toxicity probability of that dose or pair.
The patient drops out when the third number is below the dropout probability of the drug trials, 0.10.
In the center trials, the centers of each simulated trial are numbered in order of entry.
For each center number, the following quantities are drawn before any design makes a decision, so they are the same for every design.
The quantities are the random center effect of the center, its number of patients and its birth volume, which is its monthly number of births.
The quantities also include the deviations of its delivered package from the assigned package.
In Scenario 9 of the center trials, the delivered fractions of the two components are drawn instead of these deviations.
Section~\ref{sec:S_sim-trials} defines all of these quantities.
For each patient of the center with a given number, the random numbers of the outcome are also drawn before any design makes a decision.
These random numbers fix whether the patient has the outcome and whether that outcome is missing.
The stage in which the center with a given number takes part depends on how each design splits the centers over its stages (Section~\ref{sec:S_sim-trials}).

\subsection{Simulated trials and scenarios}\label{sec:S_sim-trials}

\paragraph{Trials of one drug.}
The first type of trial is a phase II trial of one drug against placebo.
The drug has five doses, 0.2, 0.4, 0.6, 0.8 and 1.0, expressed as fractions of the highest dose.
In every design, every fifth patient in order of enrollment receives placebo.
The planned starting dose is 0.6, and Section~\ref{sec:S_impl} describes how each design allocates its first patients.
The planned trial enrolls 100 patients at a constant rate of two patients per week, so enrollment takes 50 weeks.
The response and the toxicity of a patient are binary and independent given the dose.
Both are observed a fixed time after enrollment, the outcome delay.
The delay ratio is 0.25 in the planned trial, so outcomes are observed 12.5 weeks after enrollment.

Every trial of one drug enrolls patients at the same rate, whatever its number of patients.
At the delay ratio of 0.25, the outcomes of trials of 60 and 200 patients are therefore observed 7.5 and 25 weeks after enrollment.
In the planned trial of the drug trials, enrollment continues while outcomes are pending.
At each interim analysis, the outcomes of the patients enrolled less than one outcome delay before its date are therefore not yet observed.
In the kinds of trial with paused enrollment, enrollment pauses at each interim analysis until the outcome of the last enrolled patient is due, even if that patient has dropped out, and then resumes at the same rate.

In the drug trials, every design may select only a dose or pair at which at least three patients not on placebo have an observed outcome by the end of the trial.
This minimum is a rule of ours (Section~\ref{sec:S_sim-measures}).
For one drug, no results without this minimum are reported, and Table~\ref{tab:supp_two_nomin} gives the results without it for two drugs.

\paragraph{Toxicity and the shared safety rule.}
A dose is unsafe when its true toxicity probability is above 0.30.
In every scenario of the trials of one drug, the true toxicity probability is linear in dose on the logit scale and is 0.05 at placebo.
For each scenario, the note to Table~\ref{tab:S_scenarios_full} gives the dose at which the toxicity probability reaches 0.30, and the toxicity probabilities at dose 1.0 and at each unsafe dose.
Dose 1.0 is the only unsafe dose in Scenarios 0, 1 and 3 to 6.
No dose is unsafe in Scenarios 2 and 8.
Doses 0.8 and 1.0 are unsafe in Scenario 7.
All designs for one drug follow one shared safety rule of ours, which has two parts.
In the first part, the rule against skipping doses, no design gives a dose more than one level above the highest dose given so far.
In this part, the planned starting dose counts as given.
In the second part, a dose and every higher dose are closed for the rest of the trial once two conditions hold.
The first condition is that at least three patients not on placebo have an observed toxicity outcome at that dose.
The second condition is that the posterior probability that the toxicity probability of the dose exceeds 0.30 is above 0.80.
This posterior uses a Beta(0.5, 0.5) prior and the toxicity outcomes observed at that dose only.
The quasi-likelihood design of \citet{tian2024bayesian} and the stochastic approximation design of \citet{xu2022dose} also keep their own rules for toxicity (Section~\ref{sec:S_impl}).
An open dose is a dose that the second part of the shared safety rule has not closed. For the quasi-likelihood and stochastic approximation designs, an open dose must also not have been closed by their own rules for toxicity.
An allowed dose is an open dose that the first part also permits to be given next.
Every design for one drug gives only allowed doses.

No outcome of a patient who drops out is ever observed, at an interim analysis or at the end of the trial.
This patient therefore never counts in the second part of the shared safety rule.
The patient has, however, received the allocated dose, and counts in the proportion of patients on unsafe doses (Section~\ref{sec:S_sim-measures}).

\paragraph{Goal dose and response.}
The goal dose is the lowest safe dose whose true response probability is at least 0.50.
This goal is set on the response probability itself, not on its difference from placebo.
The true response probability on placebo is 0.30 in Scenarios 0 to 7 and 0.40 in Scenario 8.
Table~\ref{tab:S_scenarios_full} gives the true response probability on placebo and at each dose in every scenario.

\paragraph{Trials of two drugs.}
The second type of trial gives two drugs together, each at the five doses of the trials of one drug.
The pairs of doses therefore form a 5 by 5 grid.
The enrollment rate, the delay ratio of 0.25, the dropout probability and the allocation of every fifth patient to placebo are those of the planned trial of one drug.
The planned starting pair is (0.6, 0.6).
The shared safety rule is also that of the trials of one drug, applied to pairs as follows.
The first part of the rule limits each drug separately to one level above its highest dose given so far.
The second part is applied to each pair, from the toxicity outcomes observed at that pair.
Closing a pair closes every pair that is at least as high in both doses.
An open pair is a pair that this second part has not closed.
An allowed pair is an open pair that the first part also permits to be given next.
For pairs, the fixed 3 by 3 and 5 by 5 factorials and the LAGO design on stages of patients follow the shared safety rule.
The designs of \citet{jimenez2022combining} and \citet{willard2026bayesian} keep their own rules for toxicity in place of the shared safety rule (Section~\ref{sec:S_impl}).
For these two designs every pair is open, and their own rules decide which pairs they may give and select.

In Scenarios 0 to 6 of the trials of two drugs, the true response probability of a pair $(d_1, d_2)$ comes from the response curve of the scenario of one drug with the same number.
The curve is evaluated at the combined dose $s = \{(d_1 + d_2)/2 + (d_1 d_2)^{1/2}\}/2$, the average of the arithmetic and the geometric mean of the two doses.
The true toxicity probability of the pair is the toxicity curve of that same scenario of the trials of one drug, evaluated at the mean dose $(d_1 + d_2)/2$.
The two drugs are thus interchangeable, and response depends on them only through the combined dose $s$.
For a given total dose, $s$ is largest when the two doses are equal.
Where the response curve increases in dose, a pair of two equal doses therefore has a higher response probability than an unbalanced pair with the same total dose.
The results of Scenarios 0 to 6 of the trials of two drugs hold only for two interchangeable drugs whose response depends on a single combined dose.
Table~\ref{tab:S_scenarios_full} and the paragraph on the scenarios at the end of this section list these seven scenarios.
Scenarios 7 to 10 of the trials of two drugs give the true response probability of each pair directly, and Table~\ref{tab:scenarios} of the main text lists these probabilities.

A pair is safe when its true toxicity probability is at most 0.30.
In Scenario 2 of the trials of one drug, the toxicity probability is 0.28 at dose 1.0, so no pair is unsafe in Scenario 2 of the trials of two drugs.
The goal pair is the safe pair with the smallest total dose $d_1 + d_2$ whose true response probability is at least 0.50.
Among pairs with the same total dose, the pair with the smaller difference between its two doses comes first, and then the pair with the smaller dose of the first drug.
The fixed 3 by 3 factorial gives only the pairs of the doses 0.2, 0.6 and 1.0 of each drug, which form the 3 by 3 grid.
The goal pair on the 3 by 3 grid is defined in the same way among these pairs.
Table~\ref{tab:S_scenarios_full} reports it beside the goal pair on the 5 by 5 grid.
The selection of every design, the fixed 3 by 3 factorial included, is scored by the same definition of a correct pair (Section~\ref{sec:S_sim-measures}).

\paragraph{Center trials.}
The third type of trial is modeled on the BetterBirth trial \citep{semrau2017outcomes}, a cluster randomized trial in Uttar Pradesh, India.
In that trial, the intervention facilities received a coaching program to help birth attendants use the World Health Organization Safe Childbirth Checklist.
The trial randomized 120 facilities in 60 matched pairs \citep{semrau2017outcomes}.
The trial was the third stage of the BetterBirth program, which was adapted over two pilot stages before the trial \citep{nevo2021analysis}.
\citet{nevo2021analysis} analyzed the data of the three stages on oxytocin given after birth, as if they had come from a LAGO design (Section~\ref{sec:S_designs}).
The data come from 36 sites \citep{nevo2021analysis}.
The first pilot stage had two sites and the second pilot stage had four sites.
Of the 120 facilities of the trial, 15 control and 15 intervention sites are in these data.
Below, the facilities of these BetterBirth data are called sites, and the health centers of our simulated trials are called centers.
The binary outcome of each birth is whether the mother received oxytocin after birth, as in the BetterBirth data distributed with the R package LAGOtrials \citep{lagotrials}.
Each birth is recorded for its mother, who is called a patient below.

Each intervention center delivers a package of two components, each treated as a continuous quantity.
The first component is the number of launch days, from 1 to 5, where a launch day is a day of coaching on site when the intervention starts.
The second is the number of coaching visits after the launch, from 1 to 40.
As in \citet{nevo2021analysis}, a launch day costs \$800 and a coaching visit \$170.
A package of $a_1$ launch days and $a_2$ visits thus costs $800 a_1 + 170 a_2$ dollars per center.
The planned starting package is three launch days and five visits, except in Scenario 2, in which it is one launch day and one visit.
Except in Scenario 9, the package that an intervention center delivers equals the assigned package plus independent normal deviations.
The standard deviations of the two normal deviations are 0.4 launch days and 3.9 visits, a tenth of each range.
A delivered value outside the range is set to the nearest bound.
Control centers deliver no package.

For a patient of center $j$ in stage $k$ of a trial with $K$ stages, the outcome probability $p_{jk}$ of the patient, given the center, satisfies
\[
\operatorname{logit} p_{jk} = \beta_0 + f_1(a_{1j}) + f_2(a_{2j}) + g(a_{1j}, a_{2j}) + \beta_z z_j + u_j + \gamma (k - 1)/(K - 1).
\]
Here $a_{1j}$ and $a_{2j}$ are the launch days and visits that center $j$ delivered, both 0 in control centers.
The covariate $z_j$ is the center's monthly number of births divided by 100, drawn with replacement from the values of the 36 BetterBirth sites.
The random center effect $u_j$ is normal with mean 0 and variance $\sigma_u^2$, which is given below.
The drift $\gamma$ over the stages is the change in log odds from the first to the last stage.
The drift is 0 except in Scenario 5.
Every design for the center trials has two or three stages, so $K > 1$.
In every scenario except Scenario 4, both functions are linear, with $f_1(a) = \beta_1 a$ and $f_2(a) = \beta_2 a$.
In every scenario except Scenario 8, the interaction term is zero, $g = 0$.
The paragraph on the scenarios at the end of this section describes how each scenario sets $f_1$, $f_2$, $g$ and $\gamma$, and the note to Table~\ref{tab:S_scenarios_full} gives the coefficients.

In Scenario 1, $\beta_1$ and $\beta_2$ are half of the log odds ratios per launch day and per visit estimated by our refit of the logistic regression of \citet{nevo2021analysis} to the BetterBirth data (Table~\ref{tab:S_checks}).
That regression is a regression of the outcome on launch days, coaching visits and birth volume, without a center effect.
For these data, \citet{nevo2021analysis} reported odds ratios of 2.79 per launch day and 1.08 per three coaching visits.
In every scenario, $\beta_z$ is the coefficient of birth volume in the same refit, a log odds ratio of 0.665 per 100 monthly births.
Because this regression has no center effect, $\beta_1$, $\beta_2$ and $\beta_z$ estimate marginal log odds ratios, averaged over the population of centers.
The model above uses them instead as coefficients given the center, beside the random center effect $u_j$.

The intracluster correlation on the latent logistic scale is $\rho = \sigma_u^2/(\sigma_u^2 + \pi^2/3)$, and in each kind of trial the variance $\sigma_u^2$ of $u_j$ is set from the value of $\rho$.
The intracluster correlation is 0.02, 0.10 or 0.362, depending on the kind of trial, and 0.10 in the planned trial.
The value 0.362 is the intracluster correlation, on the same latent logistic scale, estimated by a logistic model with a random intercept per center fitted to the BetterBirth data.
For each of the three intracluster correlations, the intercept $\beta_0$ is chosen so that a control center of mean birth volume has outcome probability 0.25, averaged over the random center effect.
The mean birth volume is that of the 36 BetterBirth sites.

Because $\beta_1$ and $\beta_2$ are used as coefficients given the center, the marginal log odds ratios per launch day and per visit of the simulated population of centers are smaller than $\beta_1$ and $\beta_2$.
We computed this reduction in Scenario 1 as a ratio of two slopes, for a center of mean birth volume.
The ratio is the slope of the marginal log odds of the outcome, averaged over $u_j$ by numerical integration, divided by the slope of the log odds given the center.
The ratio was computed over the range that the log odds given the center take for the packages with 1 to 5 launch days and 1 to 40 visits.
The ratio depends on the package only through these log odds, so it is the same for launch days and for visits.
Over these packages, the ratio is 0.984 to 0.993 at an intracluster correlation of 0.02, 0.922 to 0.955 at 0.10 and 0.737 to 0.774 at 0.362.

The true outcome probability of a package is defined for a new center of mean birth volume that delivers the package exactly as assigned.
The true outcome probability leaves out the drift $\gamma$ over the stages and is averaged over the random center effect.
In Scenario 9, it is instead averaged over the delivered fractions of the package as well as over the random center effect (note to Table~\ref{tab:S_scenarios_full}).

Each center takes part in one stage only.
The number of enrolled patients of a center is a gamma variable with mean 100 and coefficient of variation 0.6, rounded to an integer and at least five.
The outcome of each enrolled patient is missing with probability 0.10, independently of the package and of the outcome.
Every observed outcome of the patients of a stage is available when the packages of the next stage are chosen, so the center trials have no outcome delay.

\paragraph{Centers in each stage.}
The center trials use the LAGO design in two forms, the LAGO design with two stages and the LAGO design with three stages (Section~\ref{sec:S_sim-designs}).
The LAGO design with two stages has two stages of centers, and every other design of the center trials has three.
The display below gives the numbers of intervention and control centers in each stage, by trial and design.
The equal split over the stages has three exceptions: the LAGO design with two stages, randomization among listed packages and Scenario 6.
In these exceptions, the control centers are split over the stages in proportion to the intervention centers.
The numbers are rounded to whole numbers that add up to the number of control centers, with at least one in each stage.
\begin{center}\small
\begin{tabular}{lll}
\toprule
Trial and design & Intervention centers by stage & Control centers by stage \\
\midrule
\multicolumn{3}{l}{Main center trial: 24 intervention and eight control centers} \\
\quad Designs with three stages & 8, 8 and 8 & 3, 3 and 2 \\
\quad LAGO design with two stages & 12 and 12 & 4 and 4 \\
\quad Randomization among listed packages & 9, 8 and 7 & 3, 3 and 2 \\
\multicolumn{3}{l}{Main center trial, Scenario 6} \\
\quad Designs with three stages & 4, 10 and 10 & 1, 4 and 3 \\
\quad LAGO design with two stages & 4 and 20 & 1 and 7 \\
\multicolumn{3}{l}{Larger center trial: 48 intervention and 16 control centers} \\
\quad Designs with three stages & 16, 16 and 16 & 6, 5 and 5 \\
\quad LAGO design with two stages & 24 and 24 & 8 and 8 \\
\bottomrule
\end{tabular}
\end{center}
In Scenario 6, randomization among listed packages has the split of the other designs with three stages.
In the other scenarios, the split of this design follows the simulated trial of \citet{heath2020a}, which enrolls 150 of its 410 patients before the first update of its allocation probabilities.
The first stage of this design has the same share of the intervention centers as that trial has of its patients before this update, rounded to the nearest whole number of centers.

\paragraph{Goal package.}
The goal package is the package with the lowest cost whose true outcome probability is at least 0.60.
The goal package is found on a grid of 0.01 launch days by 0.1 visits.
The outcome probability of a control center is held at 0.25.
Because the coefficients given the center are the same at every intracluster correlation, the marginal log odds ratios become smaller as the intracluster correlation grows, by the ratios of slopes given above.
More launch days are therefore needed to reach 0.60 at a larger intracluster correlation, and the goal package changes with it.
In Scenario 1 at an intracluster correlation of 0.10, the goal package is 3.15 launch days and 1 visit (\$2690).
The goal package of Scenario 1 is 2.96 launch days and 1 visit (\$2538) at 0.02 and 3.92 launch days and 1 visit (\$3306) at 0.362.
In every scenario, the goal package and the correct packages (Section~\ref{sec:S_sim-measures}) are computed at the intracluster correlation of the trial.
Table~\ref{tab:S_scenarios_full} gives the goal packages at 0.10.

\paragraph{The scenarios.}
Table~\ref{tab:S_scenarios_full} lists the scenarios of the trials of one drug, Scenarios 0 to 6 of the trials of two drugs and the scenarios of the center trials.
As its caption explains, the table gives for each scenario the true probabilities, the goal, the correct doses, pairs or packages, and the feature that we anticipated would make a correct selection less likely.
Table~\ref{tab:scenarios} of the main text gives a shorter form of this table, together with Scenarios 7 to 10 of the trials of two drugs.

In Scenario 1 of the trials of one drug, the goal dose is the planned starting dose 0.6.
The goal dose is below 0.6 in Scenarios 3, 5 and 8, and above 0.6 in Scenarios 2 and 4.
In Scenario 4, the true response probability at the goal dose 0.8 is 0.505.
The last column of Table~\ref{tab:S_scenarios_full} says why Scenarios 0, 6 and 7 have no goal dose.

In addition, every kind of trial of one drug was simulated on the same 5,000 randomly drawn dose-response curves, with one simulated trial per curve.
At the five dose levels, 1,743 of these curves have a correct dose, a safe dose with true response probability from 0.50 to 0.60 (Section~\ref{sec:S_sim-measures}).
Another 3,203 curves have no safe dose whose true response probability is at least 0.50.
In the remaining 54 curves, a safe dose reaches 0.50, but every safe dose that reaches it has a true response probability above 0.60, so no dose is correct.
The 1,797 curves with a goal dose are thus the 1,743 with a correct dose and the 54 without one.
Because each curve has one simulated trial, a proportion over a set of curves has the Monte Carlo standard error of a proportion from as many trials as there are curves.
Each random curve is an Emax or a sigmoid Emax curve, with probability one half each.
An Emax curve has response probability $p_0 + E_{\max} d/(\mathrm{ED}_{50} + d)$ at dose $d$, and a sigmoid Emax curve has $p_0 + E_{\max} d^h/(\mathrm{ED}_{50}^h + d^h)$.
Here $p_0$ is the response probability on placebo, $E_{\max}$ the largest effect that the curve approaches, $\mathrm{ED}_{50}$ the dose with half of that effect and $h$ the Hill coefficient.
With probability 0.2, the effect decreases above a randomly drawn peak dose.
The note to Table~\ref{tab:S_scenarios_full} gives the distributions of $p_0$, of the effect at dose 1.0, of $\mathrm{ED}_{50}$ and $h$, and of the peak dose and the decrease above it.
The kind of trial with 10 dose levels uses the same curves at the doses 0.1, 0.2, \ldots, 1.0, and 1,856 of them have a goal dose at these doses.

Scenario 0 of the center trials has no effect of either component, $\beta_1 = \beta_2 = 0$.
In Scenario 1 with full effects, the coefficients $\beta_1$ and $\beta_2$ equal the log odds ratios per launch day and per visit of our refit of the BetterBirth regression, twice those of Scenario 1.
Scenarios 2 to 9 each change Scenario 1 in one feature.
In Scenario 2, the planned starting package is one launch day and one visit.
In Scenario 3, launch days have no effect, and the log odds ratio per visit is 0.06, in place of 0.0126 in Scenario 1.
In Scenario 4, $f_1$ is piecewise linear, and the outcome probability falls above 2.5 launch days.
In Scenario 5, the drift $\gamma$ over the stages is 0.3: the log odds of the outcome in every center rise by 0.3 from the first to the last stage.
In Scenario 6, only four intervention centers take part in the first stage (paragraph on the centers in each stage).
In Scenario 7, the log odds ratios are 0.15 per launch day and 0.005 per visit, in place of 0.512 and 0.0126 in Scenario 1, so no package reaches 0.60.
Scenario 8 adds a negative interaction $g$ of the two components.
In Scenario 9, delivery is incomplete: each center delivers a fraction, uniform on 0.6 to 0.9, of each assigned component.

\paragraph{Random surfaces and random center models.}
Every kind of trial of two drugs was also simulated on the same 5,000 randomly drawn dose-response surfaces, with one simulated trial per surface.
Each surface applies an Emax or a sigmoid Emax curve to the combination $c = \max(0, a_1 d_1 + a_2 d_2 + g d_1 d_2)/m$ of the two doses.
The curve is drawn as for one drug, but without a decrease above a peak dose.
In $c$, the number $m$ is the largest of $a_1$, $a_2$ and $a_1 + a_2 + g$, so that $c$ is at most 1.
With probability 0.4, both drugs act, with $a_1$ and $a_2$ uniform on 0.3 to 1 and $g = 0$.
With probability 0.1 each, only drug 1 or only drug 2 acts, with coefficient 1 for that drug and 0 for the other.
With probability 0.2, the drugs act in synergy, with $a_1$ and $a_2$ uniform on 0.1 to 0.5 and $g$ uniform on 0.5 to 2.
With probability 0.2, they act in antagonism, with $a_1$ and $a_2$ uniform on 0.5 to 1 and $g$ equal to $-\min(a_1, a_2)$ times a number uniform on 0.5 to 1.5.
The toxicity probability of a pair is linear on the logit scale in the weighted mean dose $(k_1 d_1 + k_2 d_2)/(k_1 + k_2)$, with $k_1$ and $k_2$ uniform on 0.25 to 1.
This toxicity probability is 0.05 at placebo and reaches 0.30 at a weighted mean dose uniform on 0.6 to 1.5.
Of the 5,000 surfaces, 2,046 have a goal pair on the 5 by 5 grid.
On 42 of these 2,046 surfaces, every safe pair with a true response probability of at least 0.50 has one above 0.60, so no pair is correct.
On 172 of them, no pair of the 3 by 3 grid is correct, so the fixed 3 by 3 factorial cannot select a correct pair there.
These surfaces are counted in the mean correct selection of every design.

Every kind of center trial was also simulated on the same 5,000 randomly drawn center models, with one simulated trial per model.
A random center model is the outcome model of Scenario 1 of the center trials with other coefficients $\beta_1$ and $\beta_2$.
The coefficient $\beta_1$ is uniform from 0 to the log odds ratio per launch day of our refit, 1.02, and $\beta_2$ is uniform from 0 to 0.06 per visit.
As in Scenario 1, the model has no drift over the stages and no interaction, and the planned starting package is three launch days and five visits.
A goal package, computed at the intracluster correlation of the trial, exists in 4,526 of the models at an intracluster correlation of 0.02, in 4,472 at 0.10 and in 4,140 at 0.362.

\begingroup\scriptsize\singlespacing\setlength{\tabcolsep}{4pt}
\begin{longtable}{>{\raggedright\arraybackslash}p{0.11\linewidth}>{\raggedright\arraybackslash}p{0.24\linewidth}>{\raggedright\arraybackslash}p{0.29\linewidth}>{\raggedright\arraybackslash}p{0.27\linewidth}}
\caption{Scenarios of the simulation study. The table gives in full the scenarios of Table~\ref{tab:scenarios} of the main text for one drug, Scenarios 0 to 6 for two drugs and the scenarios of the center trials. In the trials of one drug and of two drugs, the doses of each drug are 0.2, 0.4, 0.6, 0.8 and 1.0. The planned starting dose is 0.6 in the trials of one drug, and the planned starting pair is (0.6, 0.6) in the trials of two drugs. In every design, every fifth patient in order of enrollment receives placebo. A dose or pair is safe when its true toxicity probability is at most 0.30. The goal dose is the lowest safe dose whose true response probability is at least 0.50. The goal pair is the safe pair with the smallest total dose whose true response probability is at least 0.50. The note gives the order among pairs with the same total dose. A dose or pair is correct when it is safe and its true response probability lies between 0.50 and 0.60, both included. For one drug, the Goal column gives the goal dose and, in parentheses, every correct dose. For two drugs, the Goal column gives the goal pair and the number of correct pairs on each grid. The 3 by 3 grid is formed by the pairs of the doses 0.2, 0.6 and 1.0 of each drug. The fixed 3 by 3 factorial allocates patients only to these pairs. For the center trials, the Goal column gives the goal package and its cost per center at an intracluster correlation of 0.10, and the note defines the packages and their true outcome probabilities. The second column gives the shape of the true response curve or outcome probability. For one drug, it then gives the true response probabilities on placebo and at each dose in increasing order. For two drugs, the column names the scenario of the trials of one drug whose response curve is applied at the combined dose of the pair. The note to this table defines the combined dose. For the center trials, the column then gives the true outcome probabilities of three packages at intracluster correlation 0.10. The packages are one launch day and one visit, three launch days and five visits, and five launch days and 40 visits. The last column names the feature of each scenario that we anticipated would lower the probability of correct selection. In the scenarios without a goal, we anticipated that the feature would raise the probability of false selection. Section~\ref{sec:S_sim-measures} defines both probabilities.}
\label{tab:S_scenarios_full}\\
\toprule
Scenario & Shape of the true response curve or outcome probability, and true probabilities & Goal (correct doses, pairs or packages) & Feature anticipated to lower the probability of correct selection (or to raise that of false selection) \\
\midrule
\endfirsthead
\multicolumn{4}{l}{\textit{(continued)}}\\
\toprule
Scenario & Shape of the true response curve or outcome probability, and true probabilities & Goal (correct doses, pairs or packages) & Feature anticipated to lower the probability of correct selection (or to raise that of false selection) \\
\midrule
\endhead
\midrule\multicolumn{4}{r}{\textit{(continued on the next page)}}\\
\endfoot
\bottomrule
\endlastfoot
\multicolumn{4}{l}{\emph{One drug against placebo}}\\
0 & No effect. True probabilities 0.300, 0.300, 0.300, 0.300, 0.300, 0.300 & None & No dose reaches 0.50, so any selection is false \\
1 & Rising. True probabilities 0.300, 0.372, 0.450, 0.530, 0.609, 0.682 & Dose 0.6, the planned starting dose (only 0.6) & Dose 0.8, one level above the goal dose, has true response probability above 0.60 \\
2 & Slowly rising, dose 1.0 safe. True probabilities 0.300, 0.342, 0.387, 0.434, 0.482, 0.530 & Dose 1.0 (only 1.0) & The planned starting dose is below the goal dose \\
3 & Steep, then flat. True probabilities 0.300, 0.533, 0.580, 0.600, 0.611, 0.618 & Dose 0.2 (0.2, 0.4 and 0.6) & The planned starting dose is above the goal dose \\
4 & Leveling off. True probabilities 0.300, 0.401, 0.453, 0.484, 0.505, 0.520 & Dose 0.8 (only 0.8) & The true response probability at the goal dose 0.8 exceeds 0.50 by 0.005 \\
5 & Rising, then falling. True probabilities 0.300, 0.466, 0.550, 0.550, 0.466, 0.300 & Dose 0.4 (0.4 and 0.6) & Doses 0.8 and 1.0 have lower true response probabilities than doses 0.4 and 0.6 \\
6 & Rising, staying below 0.50. True probabilities 0.300, 0.328, 0.357, 0.387, 0.418, 0.450 & None & No dose reaches 0.50, so any selection is false \\
7 & Response as in Scenario 2, toxicity above 0.30 from dose 0.8. True probabilities 0.300, 0.342, 0.387, 0.434, 0.482, 0.530 & None & The only dose that reaches 0.50 is unsafe, so any selection is false \\
8 & Rising from a higher placebo response, dose 1.0 safe. True probabilities 0.400, 0.460, 0.510, 0.550, 0.580, 0.620 & Dose 0.4 (0.4, 0.6 and 0.8) & The goal dose exceeds placebo by 0.11 in true response probability, less than in Scenarios 1 to 5. We therefore anticipated that the final test against placebo (Section~\ref{sec:S_sim-measures}) would reject less often than in those scenarios. For the same reason, we anticipated that the quasi-likelihood design would meet its condition for proof of concept less often (Section~\ref{sec:S_sim-designs}). A target of placebo plus 0.20, the published target of the quasi-likelihood design \citep{tian2024bayesian}, is reached only at dose 1.0 \\
Random curves & Emax or sigmoid Emax curves, falling after a peak with probability 0.2 & At the five dose levels, 1,743 of the 5,000 curves have a correct dose. On 3,203 curves, no safe dose reaches 0.50. The other 54 curves have a goal dose but no correct dose, because every safe dose reaching 0.50 has true response probability above 0.60 & The shape of the curve and its correct doses differ from curve to curve, so a design cannot rely on one shape. Each curve has one simulated trial \\
\midrule
\multicolumn{4}{l}{\emph{Two drugs given together}}\\
0 & As Scenario 0 for one drug, no effect & None & Any selection is false \\
1 & As Scenario 1 for one drug & 5 by 5 grid: (0.6, 0.6) (7 of 25 pairs correct). 3 by 3 grid: (0.6, 0.6) (1 of 9 correct) & Every safe pair with total dose 1.6 or more, (0.8, 0.8), (0.6, 1.0), (1.0, 0.6), (0.8, 1.0) and (1.0, 0.8), has true response probability above 0.60, and on the 3 by 3 grid only the goal pair is correct \\
2 & As Scenario 2 for one drug, no unsafe pair & 5 by 5 grid: (0.8, 1.0) (3 of 25 pairs correct). 3 by 3 grid: (1.0, 1.0) (1 of 9 correct) & On both grids, the goal pair and the other correct pairs contain only doses 0.8 and 1.0 \\
3 & As Scenario 3 for one drug & 5 by 5 grid: (0.2, 0.2) (15 of 25 pairs correct). 3 by 3 grid: (0.2, 0.2) (6 of 9 correct) & The goal pair is the lowest pair, below the planned starting pair (0.6, 0.6) \\
4 & As Scenario 4 for one drug & 5 by 5 grid: (0.8, 0.8) (5 of 25 pairs correct). 3 by 3 grid: (0.6, 1.0) (2 of 9 correct) & The goal pairs have a total dose of 1.6, where the response curve of Scenario 4 for one drug rises least from one dose to the next (its values are in row 4 for one drug) \\
5 & As Scenario 5 for one drug & 5 by 5 grid: (0.2, 0.4) (18 of 25 pairs correct). 3 by 3 grid: (0.2, 0.6) (5 of 9 correct) & The goal pairs have total doses of 0.6 and 0.8, and the true response probability falls as the combined dose rises above 0.5 \\
6 & As Scenario 6 for one drug & None & The highest true response probability is below 0.50, so any selection is false \\
\midrule
\multicolumn{4}{l}{\emph{Center trials (packages of launch days and coaching visits)}}\\
0 & No effect. True probabilities 0.250, 0.250, 0.250 & None & Any selection is false \\
1 & Half the BetterBirth log odds ratios, used as coefficients given the center. True probabilities 0.352, 0.595, 0.853 & 3.15 launch days and 1 visit (\$2690) & The planned starting package of 3 launch days and 5 visits has true outcome probability below 0.60 \\
1 with full effects & The BetterBirth log odds ratios, used as coefficients given the center. True probabilities 0.469, 0.868, 0.992 & 1.57 launch days and 1 visit (\$1426) & The planned starting package of 3 launch days and 5 visits has true outcome probability above 0.65, and its cost, \$3250, is more than twice that of the goal package \\
2 & As Scenario 1, with planned starting package 1 launch day and 1 visit. True probabilities 0.352, 0.595, 0.853 & As Scenario 1 & The planned starting package, which the fixed package assigns to every intervention center, has true outcome probability below 0.60 \\
3 & Launch days have no effect, and the log odds ratio per visit is 0.06, in place of 0.0126 in Scenario 1 of the center trials. True probabilities 0.261, 0.306, 0.755 & 1 launch day and 27.1 visits (\$5407) & The goal package has fewer launch days and more visits than the planned starting package of 3 launch days and 5 visits, so visits, not launch days, must be increased \\
4 & Launch days lower the outcome probability above 2.5 launch days. True probabilities 0.352, 0.478, 0.348 & 2.5 launch days and 27.4 visits (\$6658) & Above 2.5 launch days, more launch days lower the outcome probability \\
5 & As Scenario 1, with a drift over the stages. True probabilities 0.352, 0.595, 0.853 & As Scenario 1 & The outcome probability rises over the stages in all centers \\
6 & As Scenario 1, with four intervention centers in stage 1. True probabilities 0.352, 0.595, 0.853 & As Scenario 1 & In the designs that change the package, only four intervention centers inform the first change of package \\
7 & Log odds ratios of 0.15 per launch day and 0.005 per visit, smaller than in Scenario 1 of the center trials. True probabilities 0.278, 0.342, 0.446 & None & The highest true outcome probability, at 5 launch days and 40 visits, is below 0.60, so any selection is false \\
8 & As Scenario 1, with a negative interaction. True probabilities 0.352, 0.590, 0.813 & 3.16 launch days and 1 visit (\$2698) & The fixed factorial design, the fixed factorial with the LAGO final rule, the two LAGO designs and factorial screening, then roll-out, all fit models without an interaction term \\
9 & As Scenario 1, with incomplete delivery. True probabilities 0.325, 0.503, 0.735 & 4.22 launch days and 1 visit (\$3546) & Each center delivers a fraction, uniform on 0.6 to 0.9, of each assigned component \\
\end{longtable}
\vspace{-0.5\baselineskip}\par\noindent In Scenarios 0, 1 and 3 to 6 of the trials of one drug, the true toxicity probability is linear in dose on the logit scale. The toxicity probability is 0.05 on placebo and reaches 0.30 at dose 0.95. Dose 1.0, with toxicity probability 0.32, is therefore the only unsafe dose. In Scenarios 2 and 8 of the trials of one drug, the toxicity probability reaches 0.30 only at dose 1.05. Dose 1.0, with toxicity probability 0.28, is therefore safe, and no dose is unsafe. In Scenario 7 of the trials of one drug, the toxicity probability reaches 0.30 at dose 0.70. Doses 0.8 and 1.0, with toxicity probabilities 0.37 and 0.51, are therefore unsafe. In Scenarios 0 to 6 of the trials of two drugs, the true response probability of the pair $(d_1, d_2)$ comes from the scenario of the trials of one drug named in the second column. It is the response curve of that scenario at the combined dose $\{(d_1 + d_2)/2 + (d_1 d_2)^{1/2}\}/2$. The true toxicity probability of the pair is the toxicity curve of the same scenario at the mean dose $(d_1 + d_2)/2$. Therefore only the pair (1.0, 1.0) is unsafe, except in Scenario 2 of the trials of two drugs, in which no pair is unsafe. In the definition of the goal pair, among pairs with the same total dose, the pair with the smaller difference between its two doses comes first, and then the pair with the smaller dose of the first drug. Every design for two drugs breaks ties in the same way between the pairs that it may select (Section~\ref{sec:S_impl}). Each random curve is an Emax curve or a sigmoid Emax curve, with probability one half each, of the form given in Section~\ref{sec:S_sim-trials}. The placebo response probability of each random curve is uniform on 0.15 to 0.35. The effect of the curve at dose 1.0 is uniform on 0 to 0.45. This effect is the difference in response probability from placebo before any decrease above a peak dose, which is defined below. The ED50 of the curve, the dose at which the effect is half of the largest effect that the curve approaches, is uniform on 0.1 to 1.0. The Hill coefficient $h$ of the sigmoid Emax curve, the exponent of dose in it, is uniform on 1 to 4. Because each curve is scaled to have the drawn effect at dose 1.0, its largest effect $E_{\max}$ is the drawn effect times $1 + \mathrm{ED}_{50}^{h}$, with $h = 1$ for the Emax curve. With probability 0.2, the curve falls after a peak dose $d_p$, drawn uniform on 0.3 to 0.8. At each dose $d$ above $d_p$, the effect is then multiplied by $1 - \delta (d - d_p)/(1 - d_p)$, with $\delta$ uniform on 0.3 to 1. The toxicity probability of each random curve is linear in dose on the logit scale, is 0.05 at placebo and reaches 0.30 at a dose uniform on 0.6 to 1.5. Section~\ref{sec:S_sim-trials} describes these curves at 10 dose levels, the random surfaces and the random center models. In the center trials, the outcome of each birth is whether the mother received oxytocin after birth. A package, which is assigned to a center, is a combination of a number of launch days and a number of coaching visits. Launch days are the days of coaching on site at the start of the intervention, and coaching visits are the later visits. The true outcome probability of a package is the probability of this outcome at a new center of mean birth volume, averaged over the random center effect. The birth volume of a center is its monthly number of births, and the mean is over the 36 BetterBirth sites. In Scenario 5 of the center trials, the true outcome probability is computed without the drift over the stages. The true outcome probability is that of a center that delivers its assigned package exactly. The exception is Scenario 9 of the center trials, in which each center delivers a fraction of each assigned component. In Scenario 9, the true outcome probability is also averaged over the delivered fractions (Section~\ref{sec:S_sim-trials}). The goal package is the cheapest package whose true outcome probability is at least 0.60. A package is correct when its true outcome probability lies between 0.60 and 0.65, both included, and its cost is at most 1.10 times that of the goal package. The variance of the random center effect is set by the intracluster correlation on the latent logistic scale (Section~\ref{sec:S_sim-trials}). Because the true outcome probability is averaged over this effect, the goal package changes with the intracluster correlation. Every scenario of the center trials except Scenarios 2, 4 and 6 was also simulated at intracluster correlations of 0.02 and 0.362 (Table~\ref{tab:supp_v3_centers}). Section~\ref{sec:S_sim-trials} gives the goal package of Scenario 1 at these correlations. A package has 1 to 5 launch days and 1 to 40 visits. Both are treated as continuous in the outcome model and in the choice of the goal package, so a goal package can have a fractional number of launch days or visits. The costs are \$800 per launch day and \$170 per visit. Section~\ref{sec:S_sim-trials} gives the outcome model of the center trials, given the center. In Scenario 1 of the center trials, its coefficients $\beta_1$ and $\beta_2$ are half of the unrounded log odds ratios of our refit to the BetterBirth data (Table~\ref{tab:S_checks}). The refit is of the logistic regression of \citet{nevo2021analysis}, which has no center effect. Rounded to three significant digits, $\beta_1$ and $\beta_2$ are 0.512 per launch day and 0.0126 per visit. In Scenario 1 of the center trials with full effects, $\beta_1$ and $\beta_2$ are the unrounded log odds ratios of this refit, twice those of Scenario 1 of the center trials. Rounded to three significant digits, they are 1.02 per launch day and 0.0251 per visit. In Scenario 3 of the center trials, launch days have no effect and the log odds ratio is 0.06 per visit. In Scenario 4 of the center trials, the log odds rise by 0.512 per launch day up to 2.5 launch days and fall by 0.512 per launch day above 2.5. The log odds ratio per visit is 0.0126, as in Scenario 1 of the center trials. In Scenario 5 of the center trials, the log odds of every center rise by 0.3 from the first to the last stage, in equal steps. In Scenario 7 of the center trials, the log odds ratios are 0.15 per launch day and 0.005 per visit. Scenario 8 of the center trials adds the term $\ensuremath{-}0.3 (a_1/5)(a_2/40)$ to the log odds for $a_1$ launch days and $a_2$ visits. In Scenario 9 of the center trials, the delivered fractions of both components are drawn independently.\par\medskip
\endgroup

\subsection{Operating characteristics}\label{sec:S_sim-measures}

\paragraph{Correct and false selection.}
A selected dose is correct when it is safe and its true response probability lies between 0.50 and 0.60, both included.
In the trials of one drug, more than one dose is correct in Scenarios 3, 5 and 8 (Table~\ref{tab:S_scenarios_full}).
A selected pair of doses is correct under the same rule, and a correct package is defined in the next paragraph.
The probability of correct selection is the proportion of simulated trials that select a correct dose, pair or package.
One trial was simulated on each random dose-response curve, on each random surface of the trials of two drugs and on each random curve of the center trials (Section~\ref{sec:S_sim-trials}).
The main operating characteristic, correct selection, is the probability of correct selection on the random curves and surfaces with a goal.
The tables of Section~\ref{sec:S_results} also give the scenario mean, the mean correct selection over the numbered scenarios with a goal.
When no safe dose or pair has a true response probability of at least 0.50, the correct decision is to select none.
In the trials of one drug, the correct decision is to select none in Scenarios 0, 6 and 7.
In the trials of one drug with five dose levels, the correct decision is also to select none on the 3,203 random curves on which no safe dose reaches 0.50.
In the trials of two drugs, the correct decision is to select none in Scenarios 0, 6 and 10.
Scenario 10 is Scenario 8 with smaller effects, so that no safe pair reaches 0.50. In Scenario 8, the drugs act in synergy.
In these scenarios and on these curves, the probability of false selection is the proportion of simulated trials that select any dose or pair.
False selection is to a selection what a type I error rate is to a test.
The null hypothesis that corresponds to false selection is that no safe dose or pair has a true response probability of at least 0.50, in place of the usual hypothesis of no effect.
On 54 of the random curves, a safe dose reaches 0.50 but no dose is correct, so no selection can be correct.
In the kinds of trial with five dose levels, correct selection is reported on the 1,797 curves with a goal dose, and these 54 curves are among them.

In the center trials, a selected package is correct when two conditions hold.
Its true outcome probability lies between 0.60 and 0.65, both included.
Its cost is at most 1.10 times the cost of the goal package.
In the center trials, no package reaches 0.60 in Scenarios 0 and 7, so any selection there is a false selection.
In these two scenarios, the probability of false selection is the proportion of simulated trials that select any package.
A selected package is too costly when its true outcome probability is at least 0.60 but the package is not correct.
A package of this kind either costs more than 1.10 times the cost of the goal package or has a true outcome probability above 0.65. The label ``too costly'' covers both cases.
A selected package falls short of the goal when its true outcome probability is below 0.60.
The shortfall of a design is the proportion of the trials on the random curves with a goal package in which the selected package falls short of the goal (column Shortfall of Table~\ref{tab:supp_v3_centers}).

\paragraph{Minimum number of observed patients at the selected dose or pair.}
In the drug trials, every design may select only a dose or pair at which at least three patients not on placebo have an observed outcome by the end of the trial.
Each design applies its own selection criterion only among these doses or pairs.
In the computation of the operating characteristics, a selection of a dose or pair with fewer than three patients not on placebo with an observed outcome would count as no selection.
No simulated trial made a selection of this kind (Section~\ref{sec:S_impl}).
Three designs also have a minimum of their own on the number of patients with an observed outcome at the selected dose.
This minimum is one patient for the three-stage design and the continual design and three patients for the correlated Beta design (Section~\ref{sec:S_sim-designs}).
The minimum of three patients with an observed outcome applies in addition to each of these minima.
Without the minimum shared by every design, a design could be scored as correct for a dose at which fewer than three patients had an observed outcome.
An example is a dose whose estimate rests on outcomes borrowed from neighboring doses.
Table~\ref{tab:supp_two_nomin} gives the results of the trials of two drugs without this minimum, because there the minimum affects which design is recommended (Section~\ref{sec:S_further-two}).
For one drug, no results without this minimum are reported.
The minimum is not used in the center trials.

In the center trials, five designs select the package from a fitted model in which launch days and visits are continuous: the fixed factorial design, the fixed factorial with the LAGO final rule (Section~\ref{sec:S_further-ctrrule}), the two LAGO designs and factorial screening, then roll-out.
A package selected by one of these five designs therefore need not have been assigned to any center.
The fixed package selects only the package that it assigns.
Randomization among listed packages selects only a listed package.

\paragraph{Safety and logistics.}
Four further operating characteristics describe safety and logistics, and each is averaged over the simulated trials.
The proportion of patients on unsafe doses, the trial duration and the number of dose decisions are computed in the drug trials, and the number of interim analyses is computed in the center trials.
In each trial, the denominator of the proportion of patients on unsafe doses is the number of enrolled patients not on placebo.
The numerator is the number of these patients who received a dose or pair with a true toxicity probability above 0.30, including those who dropped out.
In the drug trials, the trial duration is the time in weeks from the first enrollment to the time at which the outcome of the last enrolled patient is due.
In the drug trials, a dose decision is a decision of a design during the trial that may change the dose or pair of later patients.
In the center trials, the number of interim analyses is the number of analyses before the last stage.
Neither count includes the first decision of a design, which sets the allocation of the first patients before any outcome is observed.

\paragraph{Final test.}
Each kind of trial has a final test of the intervention against the concurrent controls.
At the end of each drug trial in which a dose or pair is selected, the final test compares the observed response rate at the selected dose or pair with that of all placebo patients.
Both rates use only the patients with an observed outcome.
The placebo patients are concurrent because placebo is given throughout the trial.
The test is a one-sided pooled $z$ test of two proportions at level 0.025.
At the end of each center trial, the final test compares all intervention centers, whatever package they received, with the concurrent control centers.
It is based on a logistic regression of the patient outcomes on arm (intervention or control), stage and birth volume.
The regression uses the CR2 variance (Section~\ref{sec:S_designs-components}), a sandwich variance that treats the centers as clusters and corrects for a small number of clusters \citep{clubsandwich}.
The final test is then a Satterthwaite $t$ test.
The rejection rate of the final test is the proportion of all simulated trials in which the final test is significant, whether or not a dose, pair or package was selected.
In Scenario 0 of each kind of trial, no dose, pair or package has an effect, and we call this proportion the rejection rate under no effect.

The final test of the center trials is one-sided at level 0.025, except in the larger center trial, in which it is one-sided at level 0.020.
The lower level was chosen because the larger center trial had rejection rates under no effect above 0.025 at level 0.025.
In separate runs with the fixed package in Scenario 0, this rate was 0.030, 0.033 and 0.036 at the intracluster correlations 0.02, 0.10 and 0.362, respectively.
Each rate comes from 5,000 simulated trials, with a Monte Carlo standard error of at most 0.003.
The rate was more than three Monte Carlo standard errors above 0.025 at the two larger correlations and about two Monte Carlo standard errors above it at 0.02.
Table~\ref{tab:supp_v4_ctr_test} gives the rejection rate of the larger center trial at level 0.020.
With the fixed factorial design in Scenario 0, the main center trial, whose final test is at level 0.025, also had a rejection rate under no effect above 0.025 at the intracluster correlation 0.362.
The rate was 0.030 (Monte Carlo standard error 0.0024), more than two Monte Carlo standard errors above 0.025.
At this intracluster correlation, the final test of the main center trial was still run at level 0.025, as at the two smaller correlations.
Table~\ref{tab:supp_v4_ctr_test} also gives the range of the rates over all designs.
The test of the center trials is run in every trial, whereas the test of the drug trials is run only when a dose or pair is selected.
In the drug trials, the rejection rate under no effect therefore equals the probability of a false positive conclusion, defined below.
Neither test adjusts for the adaptive choice of the dose, pair or package, so its rejection rate under no effect need not equal its nominal level.

\paragraph{Confirmed selection and false positive conclusion.}
A confirmed selection is a correct selection for which the final test rejects.
The probability of a confirmed selection is the proportion of simulated trials with a confirmed selection.
The tables of Section~\ref{sec:S_results} do not report it.
In the center trials, a confirmed selection is a correct selection of a package together with a significant final test of the intervention centers against the control centers.
The final test of the center trials does not test the selected package itself.
A false positive conclusion is defined in the numbered scenarios without a goal.
In the trials of one drug, these are Scenarios 0, 6 and 7.
In the trials of two drugs, they are Scenarios 0, 6 and 10, and in the center trials, they are Scenarios 0 and 7.
In each of these scenarios, the probability of a false positive conclusion is the proportion of all simulated trials in which a dose, pair or package is selected and the final test is significant.
The denominator is the number of all simulated trials, not only of those with a selection.
In five of these scenarios, the null hypothesis of the final test, no difference from placebo or from the control centers, is false.
In Scenario 7 of the trials of one drug, every dose has a higher true response probability than placebo, but the only dose that reaches 0.50 is unsafe.
At least one dose or pair has an effect in Scenario 6 of the trials of one drug, in Scenario 6 of the trials of two drugs and in Scenario 10 of the trials of two drugs.
In Scenario 7 of the center trials, at least one package has an effect.
In these four scenarios, no safe dose or pair reaches 0.50, and no package reaches 0.60.
The probability of a false positive conclusion in these five scenarios is therefore not a type I error rate.
In Scenario 0, which has no effect, the probability of a false positive conclusion estimates the type I error of the whole procedure of selection and test.
Section~\ref{sec:S_limits} reports the probability of a false positive conclusion in Scenario 0 of the center trials, and the tables of Section~\ref{sec:S_results} do not report it.

\paragraph{Probability of phase III success and cost ratio.}
The probability of phase III success is based on the power of a later trial with two arms.
This later trial compares the selected dose, pair or package with placebo or with control centers.
The power of the later trial is computed by the normal approximation from the true response or outcome probabilities.
In each simulated trial, the power is set to 0 when nothing is selected.
The probability of phase III success is the mean of this power over the simulated trials.
In the drug trials, the later trial has 300 patients per arm and uses a one-sided test of two proportions at level 0.025.
The power calculation takes the variance under the null hypothesis as the pooled variance, evaluated at the mean of the two true response probabilities.
It takes the variance under the alternative as the unpooled variance of the two true response probabilities.
In the center trials, the later trial randomizes four centers per arm, with a mean of 100 enrolled patients per center.
The coefficient of variation of center size is 0.6, and the probability that an outcome is missing is 0.10.
The later center trial uses a one-sided test of two proportions at level 0.025.
Under the null hypothesis and under the alternative alike, the test uses the unpooled variance of the two true outcome probabilities, multiplied by the design effect $1 + \{(1 + c^2) m - 1\} \rho$.
In this formula, $c = 0.6$ is the coefficient of variation of center size and $\rho$ is the intracluster correlation of the scenario on the latent logistic scale (Section~\ref{sec:S_sim-trials}).
The mean number of observed patients per center is $m = 90$, the 100 enrolled patients times the probability $1 - 0.10$ that an outcome is observed.
With this test, four is the smallest number of centers per arm that gives this later trial a power of at least 0.80.
This power is computed for a package with outcome probability 0.60 against a control outcome probability of 0.25, at an intracluster correlation of 0.10.
The formula uses $\rho$ in place of the intracluster correlation of the binary outcome, which is smaller.
At $\rho = 0.10$, the intracluster correlation of the binary outcome, computed by numerical integration over the random center effect, is 0.062 at outcome probability 0.25 and 0.076 at outcome probability 0.60.
The number of centers per arm was found with $\rho$ itself, not with these two smaller correlations.
The design effect is therefore larger than it would be with the intracluster correlation of the binary outcome.
For the same reason, the probability of phase III success in the center trials is smaller than it would be with that correlation and the same four centers per arm.

The cost ratio is defined in the scenarios of the center trials that have a goal package.
It is the cost of the selected package divided by the cost of the goal package, averaged over the trials with a selection.
The tables of Section~\ref{sec:S_results} report neither the cost ratio nor the probability of phase III success.

\paragraph{Monte Carlo standard errors.}
The Monte Carlo standard error of a proportion $\hat p$ estimated from $n$ simulated trials is $\{\hat p (1 - \hat p)/n\}^{1/2}$.
The Monte Carlo standard error of a mean over $n$ simulated trials is the standard deviation over these trials divided by $n^{1/2}$.
This formula applies to the mean proportion of patients on unsafe doses, the trial duration, the number of dose decisions or interim analyses and the cost ratio.
For the cost ratio, $n$ is the number of trials with a selection.
A difference between two designs in an operating characteristic is the mean over simulated trials of the difference within each trial.
The paired Monte Carlo standard error of this difference is the standard deviation of the differences within trials divided by $n^{1/2}$.
The Monte Carlo standard error of a mean correct selection on the 1,000 random tuning curves is that of a proportion from 1,000 trials (Section~\ref{sec:S_tuning}).

In the drug trials, a mean over $k$ reported scenarios is either the mean of an operating characteristic of one design or the mean of a difference between two designs.
The Monte Carlo standard error of this mean was computed from the simulated trials themselves, not from the standard errors of the single scenarios.
The reason is that simulated trial $r$ uses the same seed in every scenario, so the trials of the $k$ scenarios share each patient's random numbers.
The outcomes still differ between scenarios, because the true probabilities differ.
When every scenario has the same $n$ trials, the standard error of a mean over $k$ scenarios is computed as follows.
For each trial $r$, the mean of its values in the $k$ scenarios is taken first.
For a difference between two designs, each of these values is a difference within the trial.
The standard error is the standard deviation of these means over the $n$ trials, divided by $n^{1/2}$.
The numbers of trials differ when Scenario 0 of the trials of one drug, with 5,000 trials, enters the mean.
The standard error is then $k^{-1}\{\sum_{j=1}^{k}\sum_{l=1}^{k} n_{jl}\, c_{jl}/(n_j n_l)\}^{1/2}$.
Here $n_j$ is the number of trials of scenario $j$, and $n_{jl}$ is the number of seeds that scenarios $j$ and $l$ share, with $n_{jj} = n_j$.
The term $c_{jl}$ is the sample covariance, over these shared seeds, between the value of a trial in scenario $j$ and its value in scenario $l$.
In the center trials, every Monte Carlo standard error is that of a single scenario or of the random curves, in the main or the larger center trial and at one intracluster correlation.
The only reported mean over the scenarios of the center trials is the column Scenario mean of Table~\ref{tab:supp_v3_centers}, which is given without a Monte Carlo standard error.

\subsection{Designs compared and their tuning}\label{sec:S_sim-designs}
\label{sec:sim-designs}

This section describes how each design was run and which of its constants were tuned.
Each design has tuning constants, constants that its rules leave open and whose values we chose by simulation.
The learning constants are the tuning constants that change how patients or centers are allocated.
The cutoff is one constant of the final selection rule.
A learning setting is one combination of values of the learning constants of a design.
A setting is one learning setting together with values of the constants, other than the cutoff, that change only the final selection (Section~\ref{sec:S_tuning}).
In each kind of trial, each design has its own chosen setting, found by the tuning of Section~\ref{sec:S_tuning} and given in Table~\ref{tab:supp_v3_tuning}.

\paragraph{Standard designs for one drug.}
In the trials of one drug, the fixed design allocates the patients not on placebo equally to the five doses, in blocks of five patients not on placebo, in random order within each block.
The first block gives the doses in increasing order, so that the first part of the shared safety rule is met.
At the end of the trial, the design fits four dose-response models on the logit scale: the linear, Emax, sigmoid Emax and quadratic models.
These are the candidate models of MCP-Mod \citep{bretz2005combining,pinheiro2014model}.
The fits use the R package DoseFinding 1.4-2 \citep{bornkamp2026dosefinding}.
The design averages the four fits on the logit scale with weights proportional to $\exp(-\mathrm{AIC}/2)$, where AIC is the Akaike information criterion of each model.
The inverse logit of this average is the averaged fitted response probability of a dose.
The design selects the lowest open dose whose averaged fitted response probability is at least 0.50 plus a margin.
The margin is the cutoff of the fixed design, set in each kind of trial by the tuning (Section~\ref{sec:S_tuning}, Table~\ref{tab:supp_v3_tuning}).
Like every design of the drug trials, the fixed design selects only among the doses at which at least three patients not on placebo have an observed outcome (Section~\ref{sec:S_sim-measures}).

The final selection of the fixed design has two further constants.
The first is whether the design applies the MCP-Mod test of a dose-response trend before selecting.
The second is the one-sided level of that test, from 0.025 to 0.30.
The tuning chose no test in 14 of the 23 kinds of trial of one drug (Table~\ref{tab:supp_v3_tuning}).
In the other kinds of trial of one drug, it chose a level of 0.20 or 0.30.
Without the test, the fixed design differs from MCP-Mod as published, which tests for a dose-response trend before it estimates the dose \citep{bretz2005combining}.

The fixed design with one interim analysis holds this analysis once half of the patients not on placebo have been enrolled, using the outcomes observed by then.
At that analysis, the design drops every dose for which the posterior probability that the response probability is at least 0.50 is below 0.10.
This posterior uses a Beta(0.5, 0.5) prior and the observed outcomes of the patients on that dose.
A dose with no observed outcome at that analysis is kept.
The design then allocates the remaining patients not on placebo equally to the doses kept and selects among them by the rule of the fixed design.
When every dose is dropped, enrollment stops at the interim analysis and no dose is selected.

\paragraph{LAGO design for one drug.}
The LAGO design \citep{nevo2021analysis} was proposed for packages delivered by centers in stages.
After each stage of a trial, the LAGO design uses the outcomes of all completed stages to recommend the package for the next stage.
We know of no published use of the LAGO design to choose doses for patients, so we applied its rule to stages of patients in the drug trials.
After each stage, a logistic regression of response on dose, with placebo patients at dose 0, is fitted to all patients with an observed outcome.
The dose chosen for the next stage is the lowest allowed dose (Section~\ref{sec:S_sim-trials}) whose fitted response probability is at least 0.50.
When no allowed dose reaches 0.50, the dose chosen is the allowed dose nearest to the dose given by the shrinkage rule of \citet{bing2025learn} (Section~\ref{sec:S_impl}).
The shrinkage rule moves the dose of the previous stage toward the highest dose by a fraction that grows with the estimated slope of the regression.
We also allowed the design to spread the patients of each stage around the dose chosen for the stage (Section~\ref{sec:S_impl}).
With this spread, the patients are allocated in turn to the allowed dose below the dose chosen for the stage, to that dose and to the allowed dose above it.
The purpose of the spread is to place the patients of each stage at more than one dose, so that the regression can estimate the slope of the dose-response curve.
Whether to use this spread within the stages is a learning constant (Table~\ref{tab:supp_v3_tuning}).
In the trials of one drug, the chosen setting uses the spread in 12 of the 23 kinds of trial.
At the end of the trial, the LAGO design, as we ran it, selects the lowest open dose whose lower confidence bound for the response probability is at least 0.50.
The lower confidence bound is a Wald bound on the logit scale, at a confidence level that is a tuning constant.
At a confidence level of 0.5, the bound equals the point estimate, and the selection then follows the rule of \citet{nevo2021analysis}.
The number of stages, two or three, is also a learning constant of the LAGO design.
Its confidence level is its cutoff, and the number of stages, the spread and the confidence level were chosen in each kind of trial (Table~\ref{tab:supp_v3_tuning}).
No tuned confidence level was 0.5, so the LAGO design on stages of patients never selected by the rule of \citet{nevo2021analysis}.
In two kinds of trial of one drug, the tuned level was below 0.5.
It was 0.485 with 300 patients and no delay, and 0.432 with 200 patients at the limit 0.20.
The bound then lies above the point estimate, so the design can select a dose whose estimated response probability is slightly below 0.50.
The margin of the fixed design was also negative in the second of these kinds of trial, \ensuremath{-}0.003.

\paragraph{Other adaptive designs for one drug.}
Besides the LAGO design, the trials of one drug include six further adaptive designs.
The three-stage design and the continual design come from \citet{benest2022mathematical}.
The other four are the correlated Beta design of \citet{benest2022correlated}, the stochastic approximation design of \citet{xu2022dose}, the quasi-likelihood design of \citet{tian2024bayesian} and randomization among listed doses.
Randomization among listed doses is our use of the design of \citet{heath2020a}, described at the end of this paragraph.
The three-stage and the continual designs count as one published design, but they were run as two designs.
The trials of one drug thus compare seven adaptive designs, from six published designs, with the two standard designs, nine designs in all. They are also compared with a third fixed design, the fixed design with the LAGO final rule, which we added after results had been seen (Section~\ref{sec:S_further-rule}).
The three-stage design and the quasi-likelihood design run three stages whose sizes differ by at most one patient, 27, 26 and 27 patients not on placebo in the planned trial.
Each of these two designs changes the allocation at up to two interim analyses, between its stages.
The continual design changes the allocation before every patient.
The three stages of the quasi-likelihood design are ours. For a binary outcome, its paper uses five stages: a first stage of 80 patients and four stages of 20 patients \citep{tian2024bayesian}.
The correlated Beta design and the stochastic approximation design change the allocation after each cohort of three patients not on placebo.
The correlated Beta design was published with cohorts of six patients, so this cohort size is ours.
The stochastic approximation design aims at the dose with response probability 0.50.
As published, it aims instead at a dose with a target toxicity probability.
Like the selection of every design, its selection is scored against the goal and correct doses of Section~\ref{sec:S_sim-measures}.
The design of \citet{heath2020a} was published for three combinations of two drugs.
We used it as response-adaptive randomization among three listed doses, 0.2, 0.6 and 1.0.
Randomization among listed doses updates the allocation probabilities at up to five interim analyses.

\paragraph{Designs for two drugs.}
In the trials of two drugs, three adaptive designs were compared with two standard designs.
The adaptive designs are the LAGO design, the design of \citet{jimenez2022combining} and the design of \citet{willard2026bayesian}.
The fixed 3 by 3 factorial allocates the patients not on placebo equally to the nine pairs of the doses 0.2, 0.6 and 1.0 of each drug.
The fixed 5 by 5 factorial allocates them equally to all 25 pairs.
At the end, both factorials fit a logistic regression of response on the two doses and their product, with placebo patients at the pair (0, 0).
Among the open pairs that meet two conditions, both factorials select the pair with the smallest total dose.
First, its fitted response probability is at least 0.50 plus a margin, which is a tuning constant.
Second, the one-sided Wald lower confidence bound for the logit of its response probability is at least the logit of 0.50.
The confidence level of this bound is the cutoff of both factorials.
The margin and the confidence level were both chosen in each kind of trial (Table~\ref{tab:supp_v3_tuning}).
Among pairs with the same total dose, ties are broken as for the goal pair (Section~\ref{sec:S_sim-trials}).
The designs of Jim\'enez and Tighiouart and of Willard et al.\ change the allocation after each cohort of three patients not on placebo.
This cohort size is ours.
The paper of Jim\'enez and Tighiouart uses cohorts of two patients, then of five.
The paper of Willard et al.\ uses cohorts of two patients per subgroup of patients.
The LAGO design changes the allocation after each of its stages but the last.
In every kind of trial of two drugs, its chosen setting has two stages (Table~\ref{tab:supp_v3_tuning}).
The LAGO design therefore has one interim analysis in the trials of two drugs, at the end of its first stage.
In our trials, the design of Willard et al.\ treats the binary response and toxicity as if they were continuous outcomes.
The published design models continuous outcomes.

\paragraph{Standard designs for the center trials.}
In the center trials, the fixed package assigns the planned starting package of the scenario to every intervention center.
The planned starting package is three launch days and five visits in every scenario except Scenario 2, in which it is one launch day and one visit.
At the end, the fixed package fits a logistic regression of the patient outcomes on arm (intervention or control), birth volume and stage.
The fixed package selects the package that it assigned when one condition holds.
The fitted outcome probability of an intervention center of mean birth volume in stage 1 must be at least 0.60 plus a margin, which is a tuning constant of the fixed package.
Otherwise it selects no package.
The fixed factorial design assigns the intervention centers, in blocks of nine in random order, to nine packages.
The packages combine 1, 3 or 5 launch days with 1, 20.5 or 40 visits.
Each package is thus assigned to two or three centers in the main center trial, with 24 intervention centers, and to five or six centers in the larger center trial, with 48 intervention centers.
At the end, the fixed factorial design fits a logistic regression of the patient outcomes on the delivered components and birth volume.
The tuning chose in each kind of trial whether this model also has a term for each stage.
The design selects the cheapest package whose fitted outcome probability at a center of mean birth volume is at least 0.60 plus a margin.
When the model has a stage term, this probability is that of a center in stage 1.
This margin is a tuning constant.
The fixed factorial design searches a grid of 0.1 launch day by 1 visit, which is coarser than the grid on which the goal package is found.

The third standard design in the center trials is factorial screening, then roll-out.
In the first stage, the design gives the intervention centers a 2 by 2 factorial of the lowest and the highest level of each component.
The packages of this factorial combine 1 or 5 launch days with 1 or 40 visits.
The design changes the package once.
After the first stage, it fits the logistic regression of the fixed factorial design to the outcomes of the first stage.
All later intervention centers then receive the cheapest package whose fitted outcome probability at a center of mean birth volume is at least 0.60 plus a margin, which is a tuning constant.
The package for the later centers is found on the grid of 0.1 launch day by 1 visit of the fixed factorial design.
When no package meets this condition, the later centers receive the package of five launch days and 40 visits.
At the end, the design selects as final package the cheapest package that meets the same condition in a fit to all stages.
The tuning chose whether the model of this last fit has a term for each stage.
The design selects no package when none meets this condition.

\paragraph{Adaptive designs for the center trials.}
The adaptive designs in the center trials are randomization among listed packages \citep{heath2020a} and the LAGO design with stages of centers.
The LAGO design was run in two forms, each named as in the tables.
The LAGO design with three stages has three stages of centers, and the LAGO design with two stages has two stages of centers.
The tuning chose for each form whether its outcome model has a term for each stage.
We added this stage term to allow for a drift in the outcome over the stages.
Randomization among listed packages lists the packages of one launch day and one visit, three launch days and 20 visits, and five launch days and 40 visits.
The middle package of this list thus differs from the middle level of 20.5 visits of the fixed factorial design.
Randomization among listed packages was also run with another list.
In the second list, the package of three launch days and five visits takes the place of the middle package.
This package is the planned starting package of every scenario of the center trials except Scenario 2.
Randomization among listed packages, with either list, was run only in the main center trial at an intracluster correlation of 0.10.
The results with the second list are in the row ``Randomization among a second list of packages'' of Table~\ref{tab:supp_v3_centers}.
At the end of the trial, randomization among listed packages, with either list, selects the cheapest listed package that meets two conditions.
First, the package has at least one observed patient.
Second, the posterior probability that its outcome probability is at least 0.60 reaches a selection threshold.
The selection threshold is ours and is the cutoff of the design (Section~\ref{sec:S_tuning}).
The posterior uses a Beta(1, 1) prior and the observed outcomes of the patients of the intervention centers assigned that package.
The design selects no package when no listed package meets these conditions.
None of the packages of either list is correct in any numbered scenario of the center trials, at any of the three intracluster correlations.
On the random curves of the center trials, randomization among listed packages, with either list, selected a correct package in at most 0.005 of the trials (Table~\ref{tab:supp_v3_centers}).
For randomization among listed packages, the comparison with the other designs in that table therefore rests on its shortfall and its false selection.

\paragraph{Our changes to the published designs.}
Every published design was modified to use only the outcomes observed by the time of each decision (Section~\ref{sec:S_impl}).
Every published design except two was also modified to aim at the goal dose, pair or package defined in Section~\ref{sec:S_sim-trials}.
The first exception is the stochastic approximation design, whose aim is given above.
The second is randomization among listed doses or packages, which can select only a listed dose or package.
Both are scored against the goal and the correct doses or packages of Section~\ref{sec:S_sim-measures}.
The quasi-likelihood design aims at the goal dose, the lowest safe dose with response probability at least 0.50.
This aim is ours, in place of its published target, the placebo response probability plus 0.20 \citep{tian2024bayesian}.
The design keeps the condition for proof of concept of its paper.
Under this condition, a dose is selected only if the posterior probability that at least one dose has a higher response probability than placebo exceeds a cutoff.
This cutoff for proof of concept is the cutoff of the design, set in each kind of trial by the tuning.
In 22 of the 23 kinds of trial, the tuned cutoff was above the value 0.991 used in the R code of \citet{tian2024bayesian} (Table~\ref{tab:supp_v3_tuning}).

Our changes include the change of aim, the shared safety rule of Section~\ref{sec:S_sim-trials} and the minimum number of patients with an observed outcome at a selected dose or pair (Section~\ref{sec:S_sim-measures}).
Our changes also include the use of the designs of \citet{heath2020a} and \citet{nevo2021analysis} for doses.
For the LAGO design, our changes include the selection by a lower confidence bound and the spread within the stages given above.
The stochastic approximation design has a rule of ours that moves the selected dose up.
This rule moves the selected dose to the lowest dose at which at least three patients not on placebo have an observed outcome and which is at or above the posterior mean of the dose at which the fitted line of the design reaches 0.50.
The selection rule of the correlated Beta design is also ours.
The correlated Beta design also uses our grid of five doses, in place of the grid of 101 doses of \citet{benest2022correlated} (Section~\ref{sec:S_impl}).
The utility of the three-stage, continual and correlated Beta designs is ours too (Section~\ref{sec:S_designs-dose}).
The utility of a dose is its response probability, capped at 0.50, less a cost per unit of dose times the dose.
The stage term that the tuning could add to the outcome model of the LAGO design in the center trials is also ours.
The next three paragraphs give further changes of ours, and Section~\ref{sec:S_impl} lists every change.

Two designs select a dose only if the posterior probability that its response probability is at least 0.50 reaches a selection threshold.
These two designs are the stochastic approximation design and the correlated Beta design.
Randomization among listed doses uses the same rule in the kinds of trial in which the tuning chose this rule.
In the other 11 of its 17 kinds of trial, it selects the lowest listed dose whose posterior mean response probability is at least 0.50 plus a margin (Table~\ref{tab:supp_v3_tuning}).
The selection threshold, or the margin, is the cutoff of each of these three designs, added by us and set in each kind of trial by the tuning (Section~\ref{sec:S_tuning}).
For the stochastic approximation design and randomization among listed doses, this posterior uses a Beta(1, 1) prior and the dose's own observed patients.
For the correlated Beta design, it is the design's own posterior, which also borrows from neighboring doses.
In its chosen setting of every kind of trial, the model of the correlated Beta design also includes the placebo patients, at dose 0.

In the trials of two drugs, the LAGO design allocates the patients of its first stage in turn to the planned starting pair (0.6, 0.6) and to four corner pairs.
For each combination of the lowest and the highest allowed dose of each drug, the corner pair is the allowed pair nearest to it.
Allowed pairs are defined in Section~\ref{sec:S_sim-trials}.
The first stage is planned at the start of the trial, when every pair is open and the first part of the shared safety rule allows each drug up to dose 0.8.
The corner pairs are therefore the pairs of the doses 0.2 and 0.8 of each drug.
This spread of the first stage over the corner pairs is a tuning constant, separate from the spread within the stages.
The chosen setting uses this spread in every kind of trial of two drugs (Table~\ref{tab:supp_v3_tuning}).
When the LAGO design chooses the pair of the next stage, and at the final selection, it orders the open pairs by total dose.
Among pairs with the same total dose, it uses the order that defines the goal pair, as every other design for two drugs does.

\paragraph{Variance of the LAGO design in the center trials.}
In the center trials, the LAGO design selects the package at the end of the trial by a lower confidence bound.
In place of the published model-based variance, the bound could also be computed with the CR2 variance (Section~\ref{sec:S_sim-measures}).
The tuning chose between the two variances in each kind of trial.
The published variance ignores the correlation of patients within a center.
With it, false selection at intracluster correlation 0.362 was above the limit 0.10 at every confidence level tried, up to 0.99999.
At the limit 0.10, the chosen setting uses the CR2 variance in six of the 12 combinations of a LAGO design and a kind of center trial (Table~\ref{tab:supp_v3_tuning}).
The uncorrected sandwich variance by center is biased downward when the number of centers is small, and the CR2 variance reduces this bias.
The center trials have at most 48 intervention and 16 control centers, and the main center trial has 24 intervention and eight control centers.

\paragraph{Stage term in the center trials.}
The final selection of the fixed factorial design, the fixed factorial with the LAGO final rule, factorial screening, then roll-out, and both LAGO designs could use an outcome model with or without a term for each stage.
The tuning chose between the two models for each of these designs in each kind of center trial, at the same time as the other constants of the final selection.
In the LAGO design with three stages, the choice also applies to the models fitted after the first and the second stage.
We added this choice for all five designs after we had seen results in which only some of the designs had a stage term.
At the limit 0.10, the tuning chose the model without a stage term in 28 of 30 combinations of a design and a kind of center trial.
The other two are the fixed factorial design and the LAGO design with two stages in the main center trial at intracluster correlation 0.362.
The outcome has no drift over the stages in the tuning scenarios, in the random tuning models or in the random center models on which correct selection is reported.
The tuning therefore does not see what a design without a stage term loses when the outcome drifts (Section~\ref{sec:S_further-ctrrule}).

\paragraph{Choice of the tuning constants.}
Every design, the standard designs included, was tuned anew in each kind of trial (Section~\ref{sec:S_tuning}).
The cutoff of each design was set from its largest false selection on the tuning scenarios without a goal.
This largest false selection is at the limit on false selection of the kind of trial, or as close below it as the steps of the cutoff allow.
In the trials of one drug, every design met the limit in every kind of trial (Section~\ref{sec:S_tuning}).
In the drug trials, only a setting whose mean proportion of patients on unsafe doses or pairs over the random tuning curves was at most 0.20 could be chosen.
Among these settings, the setting with the highest mean correct selection on the 1,000 random tuning curves with a goal was chosen.
These tuning curves are not the reported curves.
Section~\ref{sec:S_tuning} gives the tuning scenarios and the rule, and Table~\ref{tab:supp_v3_tuning} gives the chosen constants.

\paragraph{Limits in the reported scenarios.}
The reported scenarios differ from the tuning scenarios, so the tuning did not guarantee that false selection and the proportion of patients on unsafe doses stay within their limits in the reported scenarios.
The recommendation rule checks both again (Section~\ref{sec:methods-sim} of the main text).
In the scenarios without a goal that were not used for tuning, the largest false selection of a design must be at most the limit plus 0.03.
In the drug trials, the mean proportion of patients on unsafe doses or pairs of the design over the random curves or surfaces must be at most 0.20.
With paused enrollment, its mean duration must also be at most 1.5 times that of the fixed design.
Section~\ref{sec:S_results} reports both in every kind of trial.

\section{How each design was implemented}\label{sec:S_impl}

Each design of the simulation study was implemented in R as described in this section, which gives the detail behind Section~\ref{sec:methods-sim} of the main text and behind the settings of Section~\ref{sec:S_sim}.
For each design, the section says which steps follow the design's paper or the authors' code.
The section also says which steps we changed so that every design aims at the goal dose, goal pair or goal package of Section~\ref{sec:S_sim-trials}.
Where a design's paper leaves a step unspecified, or where the paper and the authors' code differ, the paragraph on the design says which of the two we followed.
As defined at the start of this Supplementary Material, a tuning constant is a constant that a design's rules leave open and whose value we chose by simulation (Section~\ref{sec:S_tuning}).
A learning constant is a tuning constant that changes how patients are allocated.
The cutoff of a design is the one constant of its final selection rule whose value the tuning chose so that the design meets the limit on false selection.
A tuning setting, or setting, of a design fixes one value for each of its learning constants and for each of its constants that change only the final selection, except the cutoff (Section~\ref{sec:S_tuning}).

The designs of the drug trials share their goal, their allocation to placebo and the doses that they may give (Section~\ref{sec:S_sim-trials}).
In the trials of one drug, every design aims at the goal dose of Section~\ref{sec:S_sim-trials}.
The goal dose is the lowest safe dose whose true response probability is at least 0.50, where a dose is safe when its true toxicity probability is at most 0.30.
In the trials of two drugs, every design aims at the goal pair of Section~\ref{sec:S_sim-trials}.
The goal pair is the safe pair with the smallest total dose whose true response probability is at least 0.50, with ties broken as stated there.
At the end of the trial, each design either selects one dose or pair by its own selection rule, given in the paragraph on that design, or selects none.
Every fifth patient receives placebo, whatever the design, so each design allocates only the other four fifths of the patients.
Each decision during the trial uses only the outcomes observed by the time of that decision.
Outcomes that are still pending, and those of patients who dropped out, are not used.
In the trials of one drug, a design may give only the five doses 0.2, 0.4, 0.6, 0.8 and 1.0 of Section~\ref{sec:S_sim-trials}, on a scale on which 1.0 is the highest dose.
The one exception is the kind of trial with 10 dose levels, in which the doses are 0.1, 0.2, \ldots, 1.0.
In the trials of two drugs, a design may give only the pairs of the five doses, which form a 5 by 5 grid.

Every design of the drug trials follows a shared safety rule, except the designs of \citet{jimenez2022combining} and \citet{willard2026bayesian}, which use their own rules for limiting toxicity, given in their paragraphs.
The rule has two parts.
The first part, the rule against skipping doses, is the one given in Section~\ref{sec:S_sim-trials}.
A design may give at most the next higher dose above the highest dose given so far, and the starting dose 0.6 counts as given.
In the trials of two drugs, this holds for each drug, and the starting pair (0.6, 0.6) counts as given.
The second part closes doses by the posterior probability that they are unsafe.
Each dose, or each pair in the trials of two drugs, has a Beta(0.5, 0.5) prior for its toxicity probability.
This prior is updated with the observed toxicity outcomes of the patients not on placebo who received that dose or pair.
A dose and all higher doses are closed for the rest of the trial once two conditions hold.
The first condition is that at least three patients not on placebo have an observed toxicity outcome at that dose.
The second is that the posterior probability that the toxicity probability of that dose exceeds 0.30 is above 0.80.
In the trials of two drugs, closing a pair closes every pair that is at least as high in both doses.
A dose or pair that is not closed is called open.
The quasi-likelihood and stochastic approximation designs follow the shared safety rule and also apply their own rules for toxicity, given in their paragraphs.

For the designs of \citet{jimenez2022combining} and \citet{willard2026bayesian}, we changed how the posteriors are computed.
The papers of these two designs use Markov chain Monte Carlo.
We computed the posteriors instead by importance sampling, which weights draws from a known distribution so that they represent the posterior.
The paragraph on the design of Jim\'enez and Tighiouart compares the two computations on the same data.
The paragraph on the design of Willard et al.\ compares results computed with two numbers of draws from the prior distribution of the model hyperparameters.

Every design of the drug trials may select only a dose or pair at which at least three patients not on placebo had an observed outcome by the end of the trial.
We call this rule the minimum number of observed patients.
The minimum number of observed patients applies in addition to any minimum number of patients at the selected dose or pair that a design has as one of its own constants.
Each design applies its own selection rule only to the doses or pairs that meet this minimum.
The selection rule of the stochastic approximation design yields a single dose, so this design has a second rule, given in its paragraph, for the case in which that dose does not meet the minimum.
Every design of the drug trials applies this minimum, and the operating characteristics of Section~\ref{sec:S_sim-measures} are reported with this minimum applied.
Table~\ref{tab:supp_two_nomin} gives the results of the trials of two drugs without it.

\subsection{Trials of one drug}

\paragraph{Fixed design and fixed design with one interim analysis.}
The fixed design allocates the patients not on placebo equally to the five doses, in blocks of five patients not on placebo.
In the kind of trial with 10 dose levels, it allocates them equally to the 10 doses, in blocks of 10.
The first block gives the doses in increasing order, so that the rule against skipping doses never changes a planned allocation.
Later blocks are in random order.
A patient planned for a dose that the shared safety rule has closed receives the highest open dose below it.
At the end of the trial, the design fits the four candidate models of MCP-Mod \citep{bretz2005combining,pinheiro2014model} to the observed outcomes, on the logit scale of the response probability.
The four candidate models are the linear, Emax, sigmoid Emax and quadratic models, fitted with the R package DoseFinding \citep{bornkamp2026dosefinding}.
MCP-Mod takes as input the observed response rate $\hat p$ of each dose, placebo included, on the logit scale.
MCP-Mod also takes the variance of that logit in large samples, $1/\{n\hat p(1-\hat p)\}$, where $n$ is the number of patients with an observed outcome at the dose.
For a dose with no responses or with only responses, the logit of the observed rate is not finite.
The rate of that dose is then estimated as the number of responses plus 0.5, divided by the number of patients with an observed outcome plus 1.
In the variance of the logit of that rate, $n + 1$ takes the place of $n$.
These two corrections are ours and are not part of MCP-Mod.

MCP-Mod also has a trend test.
For each candidate model, a contrast test compares with zero a weighted sum of the logits of the observed response rates of placebo and the doses.
The weights, called the optimal contrast of that model, are chosen from the model's shape and the variances of these logits.
The trend test rejects the hypothesis of no dose-response trend when the contrast test of at least one candidate model is significant at a nominal one-sided level.
The $p$~values are adjusted for testing four candidate models.
The adjustment uses the joint distribution of the four contrast statistics, which DoseFinding takes as multivariate normal when the variances of the logits are given as input.

The design selects a dose from the fitted response probabilities averaged over the candidate models.
In the tuning settings without the trend test, the design averages every candidate model for which the fit returns estimates.
The fitted models are averaged with Akaike weights, which are proportional to $\exp(-\mathrm{AIC}/2)$, where AIC is the Akaike information criterion of each model.
The design selects the lowest open dose whose averaged fitted response probability is at least 0.50 plus a margin, which is a tuning constant.
In the tuning settings with the trend test, a dose is selected only if this test rejects the hypothesis of no dose-response trend.
The nominal one-sided level of the test is then also a tuning constant.
In these settings, the design averages only the candidate models whose contrast tests are significant at that level, with the same weights.
In each kind of trial, the tuning chose separately for each fixed design whether it uses the trend test and at which level.
The margin is the cutoff of the design, and the tuning chose its value to meet the limit on false selection (Section~\ref{sec:S_tuning}, Table~\ref{tab:supp_v3_tuning}).

The fixed design with one interim analysis holds its interim analysis after half of the patients not on placebo have been enrolled.
After the interim analysis, the design allocates the remaining patients not on placebo equally to the doses kept.
At that analysis, the design computes for each open dose the posterior probability that its response probability is at least 0.50, from a Beta(0.5, 0.5) prior and the observed outcomes at that dose alone.
The design drops every open dose whose posterior probability is below 0.10.
A dose with no observed outcome is kept.
If no open dose is kept, enrollment stops and no dose is selected.
At the end, the design applies the selection rule of the fixed design to the doses kept at the interim analysis.

We checked the fixed design against a separate computation that applies the same selection rule with the function MCPMod of DoseFinding.
The check used 2,000 simulated trials of 100 patients in each of Scenarios 0 and 1.
The check differed from the planned trial of one drug in three ways.
First, outcomes were observed without delay, at a delay ratio (Section~\ref{sec:S_sim-trials}) of 0 instead of 0.25.
Second, it used the trend test at a nominal one-sided level of 0.025 and no margin, not a tuned setting.
Third, neither computation used the minimum number of observed patients.
In both scenarios, the two computations gave the same selection in every simulated trial.
In Scenario 1, each of them selected a dose in a proportion 0.4055 of the trials.
The check therefore met its pass rule of a difference of at most two standard errors.
Both computations used the same random numbers for every patient of a trial.
They also used the same random numbers for the p-values of the trend test, which DoseFinding computes by a randomized numerical integration.
We also applied the function MCPMod to the data of the same trials with other random numbers for this integration.
The selection was then the same as that of the fixed design in 1,999 of the 2,000 trials of Scenario 0 and in 1,991 of the 2,000 trials of Scenario 1.
The two computations differ in two ways: in the code that carries out the allocation and the shared safety rule, and in the functions that fit the candidate models.
The separate computation carries out the allocation and the shared safety rule on its own and fits the candidate models through the function MCPMod.
The fixed design instead calls the functions MCTtest and fitMod of DoseFinding directly.
With the trend test, as in this check, both computations average only the fitted models whose contrast tests are significant at the nominal level, with the Akaike weights.

In the trials of one drug, the type I error of the trend test may differ from its nominal one-sided level of 0.025.
With 100 patients, each active dose receives only 16 patients, of whom a proportion 0.10 is expected to drop out.
The test uses a covariance matrix that is valid only in large samples, and the samples at these doses are not large.
We estimated the type I error of the trend test in Scenario 0, in which no dose has an effect on the response, from 4,000 simulated trials for each of two numbers of patients.
These trials had no outcome delay and did not use the shared safety rule.
At the nominal level of 0.025, the type I error was 0.0150 (Monte Carlo standard error 0.0019) with 100 patients and 0.0227 (0.0024) with 200 patients.
With 100 patients, the test therefore rejected less often than its nominal level.
The list of tuning settings of both fixed designs (Section~\ref{sec:S_tuning}) included nominal levels of the trend test from 0.025 to 0.30.
The list also included settings without the test, in which the averaged fit alone decides the selection.
In every kind of trial, the cutoff of the final selection was then set by the tuning, whatever the level of the test (Section~\ref{sec:S_tuning}).
The cutoff was set so that the largest false selection over the tuning scenarios without a goal equals the limit on false selection.

\paragraph{LAGO design.}
The LAGO design of \citet{nevo2021analysis} was published for stages of centers that receive packages of intervention components.
Our adaptation to stages of patients who receive a dose is called the LAGO design on stages of patients.
The patients not on placebo are divided into stages whose sizes differ by at most one patient.
The number of stages, two or three, is a learning constant (Table~\ref{tab:supp_v3_tuning}).
The first stage receives the starting dose 0.6.
At the end of each stage, a logistic regression of response on dose is fitted to all patients whose response outcome has been observed.
In the tuning settings with placebo in the fit, which include the chosen setting of every kind of trial, placebo patients enter at dose 0.
Entering placebo patients at dose 0 follows the published design, in which control centers enter the model at a package of 0.
The next stage receives the lowest allowed dose whose estimated response probability is at least 0.50.
When no allowed dose reaches 0.50, the next dose is given by the shrinkage rule of \citet{bing2025learn}, rounded to the nearest allowed dose.
To state this rule, let $b$ be the estimated slope.
Let $b_{\max}$ be the slope at which, with the estimated intercept, the fitted response probability at the highest dose would equal 0.50.
Let $b_{\min}$ be half of $b_{\max}$.
The dose of the previous stage is kept when $b \le b_{\min}$.
The next dose is the highest dose when $b \ge b_{\max}$.
Otherwise, the dose moves from the previous one toward the highest dose by the fraction $(b - b_{\min})/(b_{\max} - b_{\min})$ of the distance.
In the published design, the delivered package varies between centers, and this variation makes it possible for the model to estimate the slope of response on the package.
When all patients not on placebo in a stage receive one dose, the stage adds no variation in dose among them.
A second learning constant, the spread within stages, therefore decides how the patients of a stage are given doses.
Either all of them receive the chosen dose, or they are assigned in turn to the allowed dose below the chosen dose, the chosen dose and the allowed dose above it.
If the responses are completely separated by dose, the maximum likelihood estimate does not exist.
The model is then refitted with 0.5 added to the number of responses and of non-responses at each dose.
This correction is our addition to the published design.
If the slope still cannot be estimated, the previous dose is kept.
At the end, the design selects the lowest open dose whose one-sided Wald lower confidence bound for the response probability is at least 0.50.
The bound is computed on the logit scale at a confidence level that is the cutoff of the design (Section~\ref{sec:S_tuning}).
A confidence level of 0.5 makes the bound equal to the point estimate, and selection by the point estimate is the selection rule of \citet{nevo2021analysis}.
The paragraph on the LAGO design in the center trials (Section~\ref{sec:S_impl-centers}) gives its check against the R package LAGOtrials \citep{lagotrials}.
Section~\ref{sec:S_checks} gives its checks against \citet{nevo2021analysis}.

\paragraph{Three-stage and continual designs.}
The three-stage design and the continual design of \citet{benest2022mathematical} follow the authors' Python code.
The parts taken from the authors' code are the two efficacy models, their weights and the pseudo data.
The pseudo data are artificial observations, and in every tuning setting each of them enters the likelihood with a weight of at most 0.05.
The bounds on the model parameters, the starting values and the random draw of the next dose also come from the authors' code.
The two efficacy models are a saturating curve and a curve with a peak.
The two models are averaged with Akaike weights, which are proportional to $\exp(-\mathrm{AIC}/2)$, as for the fixed design.
Both models have three parameters, so these weights are proportional to the likelihood of the patients' observed outcomes at each model's fitted parameters.
The pseudo data enter the fits made during the trial, to stabilize the estimates of the model parameters.
The list of tuning settings also includes the saturating curve alone and a second weight of the pseudo data (Table~\ref{tab:supp_v3_tuning}).
The designs maximize the likelihood by the Nelder--Mead method, a numerical search that needs no derivatives.
The search, too, follows the authors' code step by step.
The designs use no Markov chain Monte Carlo.
The paper scores each dose by a utility that adds the efficacy probability and the probabilities of the grades of toxicity, each with its own weight.
Here the shared safety rule takes the place of the toxicity terms.
We therefore changed the utility of dose $d$ to $\min\{p(d), 0.50\} - \kappa\,d$, where $p(d)$ is the fitted response probability and $\kappa$, a cost per unit of dose, is a tuning constant.
The next dose is drawn at random among the allowed doses, with probabilities proportional to $\exp\{\beta U(d)\}$, where $U(d)$ is the utility of dose $d$.
We set $\beta$ to the value in the authors' code \citep{benest2022mathematical}, multiplied by a tuning constant, the exploration scale (Table~\ref{tab:supp_v3_tuning}).
The value in the authors' code \citep{benest2022mathematical} is 69 in the continual design, and 58.88 in the second and 294 in the third stage of the three-stage design.
The authors' code gives efficacy a weight of 0.133 in its utility in 11 of its 14 scenarios and a weight of 0.266 in the remaining scenarios.
In our utility, the response probability is not multiplied by a weight.
With an exploration scale of 0.133, a difference in response probability therefore has the same weight in the random draw of the next dose as in those 11 scenarios of the authors' code.
In the continual design, the paper allows the next dose to lie at most 0.5 beyond the doses tried so far, on its scale of log10 dose from 0 to 10 \citep{benest2022mathematical}.
We mapped that scale to our dose scale by dividing by 10, so this window became 0.05.
This window is smaller than the distance of 0.2 between adjacent doses, so with this window the design could never give an untried dose.
We therefore allowed the continual design to give a dose at most one dose below the lowest and one dose above the highest dose given so far.
Doses given to patients whose outcomes are still pending count as given.
As in the paper, the selected dose must lie in this window at the end of the trial.
Placebo patients enter the efficacy model at dose 0.
Entering placebo patients in the model is our addition, because the paper has no placebo group \citep{benest2022mathematical}.
In the three-stage design, the patients not on placebo form three stages whose sizes differ by at most one patient.
The patients of the first stage are allocated equally to the allowed doses.
Within a stage, the doses are given in increasing order.
With five doses, the doses of the first stage are 0.2 to 0.8, because the rule against skipping doses does not yet allow dose 1.0.
Those of the second and third stages receive doses drawn at random as above.
The second stage has a smaller $\beta$ than the third, so the random draw of the second stage gives the allowed doses probabilities that are closer to equal.
The continual design refits the model before every patient not on placebo and draws that patient's dose at random as above.
The paper has no outcome delay, so it gives no rule for the patients enrolled before the first outcome has been observed.
We tried two rules of ours for these patients.
Under the first, all of them receive the planned starting dose.
Under the second, the first patient receives the starting dose, and the doses of the others are drawn at random as above from the model fitted to the pseudo data alone.
In the kinds of trial with an outcome delay, the choice between the two rules was a tuning constant, crossed with the seven other learning settings of the design.
The tuning chose the second rule in eight of the 15 kinds of trial with an outcome delay in which the design was run.
We added the second rule after results had been seen.
At the end, each of the two designs selects the lowest open dose whose fitted response probability is at least 0.50 plus a margin, which is the cutoff of the design.
The fit used for the selection leaves out the pseudo data.
If no dose qualifies, the design selects none.
This selection rule is ours, in place of the paper's selection of the dose with the highest fitted utility \citep{benest2022mathematical}.
The minimum number of observed patients, three patients with an observed outcome, applies to both designs as to every other design.

\paragraph{Correlated Beta design.}
The correlated Beta design of \citet{benest2022correlated} gives each dose a Beta(1, 1) prior.
Each patient with an observed outcome adds that outcome, with a weight, to the two Beta parameters of every dose $d$.
A response adds to the first parameter, and a non-response adds to the second.
The weight is the squared exponential kernel $\exp\{-(d - d')^2/h^2\}$ in the distance between $d$ and the patient's dose $d'$, where $h$ is the kernel width, 0.2 in the paper.
The kernel width is a learning constant, 0.2 or 0.3 in the list of tuning settings (Table~\ref{tab:supp_v3_tuning}).
The paper does not give this kernel in full.
We followed the authors' Python code, in which the exponent of the kernel is divided by $h^2$, not by $2h^2$.
We changed the utility of dose $d$ to $\min\{p(d), 0.50\} - \kappa\,d$, as for the three-stage design.
Here $p(d)$ is a draw of the response probability of dose $d$ from its updated Beta distribution, and $\kappa$, the cost per unit of dose, is a tuning constant.
The patients not on placebo come in cohorts of three, in place of the paper's cohorts of six.
Each patient of a cohort receives the open dose that maximizes this utility at a separate draw from the updated Beta distributions.
This allocation is Thompson sampling, which allocates by a random draw from the posterior.
The doses are our five doses, in place of the paper's grid of 101 doses.
The updated Beta distributions are available in closed form, so the design needs no numerical approximation.
In the paper, dose 0 is the smallest dose that clinicians would consider, not placebo.
Entering the outcomes of placebo patients into the kernel update at dose 0 is our addition.
The list of tuning settings included settings with and without the placebo outcomes.
The chosen setting uses the placebo outcomes in every kind of trial in which the design was run (Table~\ref{tab:supp_v3_tuning}).
The paper selects the dose with the highest utility at the posterior medians.
The paper's rule always selects a dose, even when no dose reaches 0.50.
In our implementation, the design instead selects the lowest open dose for which the posterior probability that its response probability is at least 0.50 is at least a selection threshold.
This selection rule is also our addition.
The threshold is the cutoff of the design (Section~\ref{sec:S_tuning}).
Without the minimum number of observed patients, the design could select a dose whose updated Beta distribution rests only on outcomes of patients at neighboring doses, weighted by the kernel.

\paragraph{Stochastic approximation design.}
The Bayesian stochastic approximation design of \citet{xu2022dose} divides the dose range into adjacent subintervals and fits a separate local model in each.
We used three subintervals for the five doses, the number that the paper recommends for five doses.
In the kind of trial with 10 dose levels, we used five subintervals, the number that the paper recommends for 10 doses.
The published design aims at the dose whose toxicity probability equals a target.
In our trials, the goal dose is defined by its response probability, not by its toxicity probability.
The response threshold 0.50 of the goal dose takes the place of the target.
The trial starts at the planned starting dose 0.6, in place of the paper's start at the lowest dose \citep{xu2022dose}.
The design treats the patients not on placebo in cohorts of three.
After each cohort, it moves up one dose if none of the patients not on placebo with an observed outcome so far in the trial has had a response.
The isotonic estimate of the response probability of a dose is the observed response rate of that dose after the rates of all doses are made nondecreasing in dose by weighted isotonic regression.
At a given dose, the Wald interval centered at 0.50 is, on the logit scale, $\operatorname{logit}(0.50) \pm z_{1-\xi}\{n\,0.50(1-0.50)\}^{-1/2}$.
Here $n$ is the number of patients with an observed outcome at that dose, and $z_{1-\xi}$ is the $1-\xi$ quantile of the standard normal distribution.
The level $\xi$, 0.05 in the paper, is a tuning constant.
Once the current dose has at least $m$ patients with an observed outcome, the design compares the isotonic estimate at that dose with the Wald interval centered at 0.50.
The number $m$, 12 in the paper, is also a tuning constant.
The design moves up one dose when the estimate lies below the interval and down one dose when it lies above.
When none of these moves applies, the design models the response probability within the current subinterval as a straight line in dose.
The line is fitted to the patients of that subinterval.
Placebo outcomes are not used, because dose 0 lies outside the subintervals of the paper's model.
The prior for the values $\rho_0$ and $\rho_1$ of the line at the lower and upper ends of the subinterval is uniform on $0 < \rho_0 < \rho_1 < 1$.
Let $\theta$ be the dose at which the fitted line reaches a response probability of 0.50.
The next dose is the dose, among the current dose and its two neighbors, that is closest to the posterior mean of $\theta$.
We computed the posterior mean of $\theta$ by quadrature over a grid, in place of the paper's recursion in closed form.
The paper gives the posterior density of $\theta$ in closed form.
In the five cohorts of the paper's worked example, the posterior means of $\theta$ from our quadrature and from a numerical integration of this density differed by less than $10^{-5}$ (Section~\ref{sec:S_checks}).
The paper's stop for toxicity is used in every tuning setting, applied to the toxicity outcome with the toxicity limit 0.30.
The stop for toxicity needs three conditions.
First, the current dose is the lowest dose.
Second, the current dose has at least $m$ patients with an observed toxicity outcome.
Third, the isotonic estimate of its toxicity probability lies above the Wald interval centered at 0.30, defined as above.
When all three conditions hold, the trial stops and selects no dose.
We added a second stop, for futility.
This stop applies once the highest dose has at least $m$ patients with an observed outcome.
The trial then stops and selects no dose if the isotonic estimate of the response probability of that dose lies below the Wald interval centered at 0.50.
In the paper, the design selects the dose that it would give the next cohort.
We added a tuning constant that decides whether the selection moves up to the lowest dose that lies at or above the posterior mean of $\theta$ and at which at least three patients not on placebo have an observed outcome.
The reason is that the goal dose of our trials is the lowest dose with a response probability of at least 0.50, not the dose whose response probability is closest to 0.50.
If the selection is a dose with fewer than three patients with an observed outcome, the design selects the dose from which the last move started.
The design selects none if that dose also has fewer than three patients with an observed outcome.
We added a selection threshold of the kind used in the correlated Beta design.
The posterior probability that the response probability of the selected dose is at least 0.50 must reach the selection threshold.
This threshold is the cutoff of the design (Section~\ref{sec:S_tuning}).
The posterior comes from a Beta(1, 1) prior and the outcomes at the selected dose alone.
Because this threshold does not use the outcomes at the other doses, it held the design back in our trials (Section~\ref{sec:S_further-rule}).

\paragraph{Quasi-likelihood design.}
The Bayesian quasi-likelihood design of \citet{tian2024bayesian} follows the authors' R code for binary outcomes.
We followed the code both where the paper does not specify a step and where the paper and the code differ.
The toxicity probability of each dose has a Beta(1, 1) prior.
Each posterior draw of the toxicity probabilities is made nondecreasing in dose by isotonic regression.
Given the toxicity outcome, the response probability of each dose has a Beta posterior.
This posterior comes from a Beta(1, 1) prior and the response outcomes of the patients at that dose with that toxicity outcome.
For a binary response, this Beta posterior is the quasi-likelihood posterior of the paper.
At each posterior draw, the response probability of a dose is a weighted average of its response probabilities given a toxicity and given no toxicity.
The weights are the toxicity probability of the dose and its complement.
The result is made nondecreasing in dose by isotonic regression.
The design holds up to two interim analyses, after the first and the second of three stages, in place of the paper's five stages.
With 100 patients, the three stages have 27, 26 and 27 patients not on placebo.
At each interim analysis, a dose is dropped in two cases.
The first case is when the posterior probability that its toxicity probability exceeds that of placebo by more than 0.30 is above 0.9.
Both of these values are from the authors' code \citep{tian2024bayesian}.
The second case is when the posterior probability that its response probability is at most that of placebo is above a futility cutoff.
A dropped dose may return at a later interim analysis.
The authors' code differs from the paper's text in two constants \citep{tian2024bayesian}, and the first of our tuning settings uses the values of the code.
The first constant is the futility cutoff, 0.9 in the code and 0.7 in the text.
The second constant is the weight of the toxicity probability in the utility that defines the maximum utility dose, and the allocation depends on that dose.
This weight is 1 in the code and 2 in the text (Section~\ref{sec:S_designs-dose}).
The list of tuning settings also includes the values of the text and a setting with a futility cutoff of 0.8 (Table~\ref{tab:supp_v3_tuning}).
The posterior is available in closed form apart from the isotonic adjustment of the draws, so no Markov chain Monte Carlo is needed.
The paper's target is the minimum effective dose.
The paper defines it as the dose whose true response probability is closest to the true placebo response probability plus a prespecified clinically important difference.
This difference is 0.20 in the authors' code for binary outcomes.
The design estimates both response probabilities from the posterior.
In place of the paper's placebo response probability plus this difference, we used the response threshold 0.50 of the goal dose, both in the allocation and in the selection.
The list of tuning settings also included the paper's target, and the tuning did not choose it in any kind of trial.
We dropped the authors' step that sets the proportion of patients on placebo, because every fifth patient receives placebo in all designs.
We rescaled the allocation probabilities of the active doses to sum to one, with their ratios unchanged.
If every dose has been dropped for toxicity or futility, enrollment stops and no dose is selected.
In the chosen setting of every kind of trial, the design selects the lowest open dose, among the doses not dropped, whose posterior mean response probability is at least 0.50.
This posterior mean is made nondecreasing in dose by isotonic regression.
This selection rule is ours, in place of the paper's selection of the dose whose posterior mean response probability is closest to the target, here 0.50 \citep{tian2024bayesian}.
The list of tuning settings also included the paper's rule.
The design selects a dose only if the paper's condition for proof of concept also holds.
This condition requires that, for at least one dose, the posterior probability that its response probability is higher than that of placebo exceed a cutoff.
This cutoff for proof of concept is the cutoff of the design.
We computed the posterior probability of this condition at the end of the trial from 100,000 posterior draws, and the cutoff could take values up to 0.99999.
We chose this number of draws and this upper end after results had been seen.
The interim analyses use 1,000 draws.
The tuned value of this cutoff was above the value 0.991 of the authors' code in 22 of the 23 kinds of trial of one drug (Table~\ref{tab:supp_v3_tuning}).
The largest tuned value was 0.99998, and with the tuned values the largest false selection on the tuning scenarios without a goal met the limit in every kind of trial (Section~\ref{sec:S_tuning}).

\paragraph{Randomization among listed doses.}
The design of \citet{heath2020a} randomizes patients among three listed combinations of two drugs.
In the trials of one drug, we used it as randomization among the three listed doses 0.2, 0.6 and 1.0, which are the lowest, middle and highest of the five doses.
The same three doses are listed in the kind of trial with 10 dose levels.
This choice of doses is ours.
In the paper, the listed combinations are 2 mg/kg of ketamine with 4 $\mu$g/kg of dexmedetomidine, 3 with 3, and 4 with 2 \citep{heath2020a}.
The paper's combinations are not ordered from a lowest to a highest combination, because a higher dose of one drug comes with a lower dose of the other.
The allocation probabilities start equal.
The design holds five interim analyses.
At each interim analysis, the allocation probability of each listed dose is set to its posterior probability of having the highest response probability of the three.
A listed dose whose posterior probability is at or below a pause cutoff, 0.05 in the paper, receives no patients until the next interim analysis.
The paused dose may return at that interim analysis.
The pause cutoff is a learning constant, from 0.05 to 0.30 in the list of tuning settings.
The allocation probabilities of the other listed doses are rescaled to sum to one \citep{heath2020a}.
The interim analyses follow the paper's schedule, which first updates the allocation after 150 of its 410 patients and then after every further 50 patients \citep{heath2020a}.
With 100 patients, we scaled this schedule to the 80 patients not on placebo, so the five interim analyses divide them into six stages of 29, 10, 10, 10, 9 and 12 patients.
In place of the paper's multinomial dose-response model, we used independent Beta(1, 1) priors for the three response probabilities.
With three doses, the paper's model has as many parameters as there are doses.
The posterior of the paper's model therefore differs from independent Beta posteriors only through the prior.
The paper's priors for the coefficients of its dose-response model are Student $t$ distributions with one degree of freedom and a precision of 0.001, which are close to flat \citep{heath2020a}.
With the independent posteriors, the design reproduced the two results of the paper in Table~\ref{tab:S_checks}.
In place of the paper's fixed proportion of 40\% of patients on control \citep{heath2020a}, one patient in five receives placebo, as in every design.
A listed dose that cannot yet be given because of the rule against skipping doses keeps its allocation probability.
The patients allocated to it receive the highest open dose below it.
The outcomes of these patients do not enter the posteriors of the listed doses.
At the end, the design selects the lowest listed dose that is not closed for toxicity and for which the posterior probability that its response probability is at least 0.50 is at least a selection threshold.
The threshold is the cutoff of the design (Section~\ref{sec:S_tuning}).
The list of tuning settings also included a second selection rule.
The second rule selects the lowest listed dose not closed for toxicity whose posterior mean response probability is at least 0.50 plus a margin.
Under the second rule, the margin is the cutoff.
The tuning chose this second rule in 11 of the 17 kinds of trial in which the design was run (Table~\ref{tab:supp_v3_tuning}).
Both selection rules are ours, in place of the paper's selection of the listed combination with the highest posterior mean response probability \citep{heath2020a}.

\subsection{Trials of two drugs}\label{sec:S_impl-two}

Five designs were compared in the trials of two drugs.
The designs are the fixed 3 by 3 factorial, the fixed 5 by 5 factorial, the LAGO design on stages of patients and the designs of \citet{jimenez2022combining} and \citet{willard2026bayesian}.
All five designs assign the patients not on placebo to pairs from the 5 by 5 grid of doses of Section~\ref{sec:S_sim-trials}.
In Scenarios 0 to 6, the true response probability of a pair depends on its two doses only through a single combined dose (Section~\ref{sec:S_sim-trials}).
In Scenarios 7 to 10, the true response probability of each pair is set directly, and on the random surfaces it is drawn at random (Section~\ref{sec:S_sim-trials}).
The total dose of a pair is the sum of its two doses.
Each design considers for selection only the pairs with at least the minimum number of observed patients.
Among these pairs, each design selects the pair with the smallest total dose that meets its own selection criterion.
Each selection criterion asks, in the form given below for each design, whether the response probability of a pair is at least 0.50.
When no pair meets the criterion, the design selects none.
Two or more pairs that meet the selection criterion can have the same total dose.
Every design then breaks the tie by the rule that defines the goal pair (Section~\ref{sec:S_sim-trials}).
By this rule, the design selects the pair with the smaller difference between its two doses and, if this difference is also the same, the pair with the smaller dose of the first drug.

\paragraph{Fixed 3 by 3 and 5 by 5 factorials.}
The fixed 3 by 3 factorial allocates the patients not on placebo equally over the 3 by 3 grid of the doses 0.2, 0.6 and 1.0 of each drug.
The fixed 5 by 5 factorial allocates them equally over the full 5 by 5 grid.
At the end, each factorial fits a logistic regression of response on the two doses and their product, and from this fit it estimates the response probability at every pair.
Placebo patients enter this regression at the pair (0, 0).
Each factorial selects the open pair with the smallest total dose whose fitted response probability is at least 0.50 plus a margin.
For the selected pair, the one-sided Wald lower confidence bound for the fitted logit, from the normal approximation, must also be at least the logit of 0.50.
The confidence level of this bound is the cutoff of both factorials.
The margin is a second tuning constant of both factorials (Table~\ref{tab:supp_v3_tuning}).

\paragraph{LAGO design on stages of patients.}
In the trials of two drugs, the LAGO design on stages of patients follows the same steps as in the trials of one drug, applied to pairs instead of doses.
The logistic model of the design has an intercept and one slope for each drug.
Whether to spread the patients within each stage is a tuning constant of the design (Table~\ref{tab:supp_v3_tuning}).
When this spread within stages is used, the patients of a stage are assigned in turn to the chosen pair and to its two open neighboring pairs.
The two neighboring pairs are the open pairs, other than the chosen pair, with the smallest sum of the absolute differences from the chosen pair in the two doses.
When two open pairs have the same sum, the pair with the smaller dose of the second drug is chosen first and, if this dose is also the same, the pair with the smaller dose of the first drug.
At the end, the design orders the open pairs by increasing total dose and, at the same total dose, by the rule that defines the goal pair.
The design selects the first open pair in this order whose one-sided Wald lower confidence bound for the response probability is at least 0.50.
The confidence level of this bound is the cutoff of the design.
For the next stage, the design chooses the first open pair in the same order whose estimated response probability is at least 0.50.
When no open pair has an estimated response probability of at least 0.50, the shrinkage rule of \citet{bing2025learn} is applied to the dose of each drug separately, as in the trials of one drug.
The resulting doses are rounded to the nearest open pair.
If all patients of the first stage received one pair, the data would contain only that pair and placebo, and the three coefficients of the model could not all be estimated.
A tuning constant therefore decides whether the patients of the first stage are spread, in turn, over five pairs.
The five pairs are the starting pair (0.6, 0.6) and the four corner pairs of the allowed pairs.
At the start of the trial, the corner pairs are the pairs of the doses 0.2 and 0.8 of each drug.
The later stages are allocated as described above.
The spread of the first stage is our addition, and it supplies the variation in dose that the published LAGO design gets from the differences between centers in the delivered package.

\paragraph{Design of Jim\'enez and Tighiouart.}
We followed the paper \citep{jimenez2022combining} and, where the paper and the authors' code differ, we followed the code.
The design has two stages: the first chooses doses from toxicity alone, and the second from toxicity and response.
The design chooses doses from the maximum tolerated dose of one drug given the dose of the other.
The maximum tolerated dose is the dose at which the toxicity probability equals the target toxicity probability, 0.30 in our trials and 0.33 in the paper.
In the first stage, each new dose is set by a percentile of the posterior distribution of the maximum tolerated dose.
The paper and the code differ in this percentile.
The code uses the 40th percentile for the two patients after the first cohort, the 45th for the next two and the 50th from then on.
The text of the paper has instead a percentile that rises from the 25th to the 50th.
With either percentile, each new dose is thus at most the median of the posterior distribution of the maximum tolerated dose.
Before the dose is capped and rounded to the grid, the posterior probability that the new dose exceeds the maximum tolerated dose therefore equals the level of the percentile.
The cap of 0.2 on the increase of a dose at one step is also taken from the code.
In place of the shared safety rule, the design keeps its own limits on toxicity.
In the first stage, the limit is the percentile rule above, called escalation with overdose control.
In the second stage, toxicity is limited only by drawing the pairs along the estimated curve of maximum tolerated doses (Section~\ref{sec:S_designs-two}).
In both stages, each continuous dose is then rounded to the nearest dose of that drug.
In the first stage, the paper changes the doses of the two drugs in turn, pair of patients by pair of patients.
The authors' code finds whose turn it is by asking whether a dose has changed since the previous pair of patients, and we kept this test.
Because our doses are rounded, a new dose is often equal to the old one, and the rule then keeps the same patient of a pair on the same drug.
In 40 simulated trials with 200 patients, the drug that was changed differed from strict alternation in 52\% of the decisions.
We compared this rule with strict alternation on 1,000 random surfaces with a goal pair and 1,000 trials of Scenario 10, with 200 patients and the smaller final computation described below.
With strict alternation, correct selection changed by \ensuremath{-}0.007 (Monte Carlo standard error 0.015) at the limit 0.10 and by \ensuremath{+}0.017 (0.014) at 0.05.
False selection in Scenario 10 changed by \ensuremath{+}0.012 (0.011) at 0.10 and by \ensuremath{+}0.027 (0.008) at 0.05.
These runs do not show whether the design would meet the bound on false selection with strict alternation, and we made no such comparison with 100 patients.
In place of the paper's Markov chain Monte Carlo, we used importance sampling over a fixed set of 20,000 prior draws for the toxicity model.
For the efficacy model, we used adaptive importance sampling, which in each round moves the distribution of the draws closer to the posterior.
We checked this computation on three saved data sets of the authors.
The first reference was a run of the Markov chain Monte Carlo sampler of the R package nimble with 1{,}000{,}000 retained draws.
For the doses of the next pair of the first stage, our importance sampling differed from this reference by at most 0.0029 on the dose scale.
Our importance sampling differed by at most 0.0038 from a second reference, a run of importance sampling with 4{,}000{,}000 draws.
The remaining checks used 30 simulated trials of two drugs with 100 patients and a delay ratio of 0, half in Scenario 1 and half in Scenario 3.
In the first stage of these trials, we compared the doses computed with the 20,000 prior draws and with 100,000 prior draws.
The doses differed by a median of 0.003 on the dose scale.
The two computations gave the same pair after rounding to the grid in 94\% of the 120 decisions compared.
The efficacy model is most likely weakly identified, so we estimated the Monte Carlo error of the computation of its posterior.
In the same trials, we made two long runs of adaptive importance sampling with different random numbers.
Each long run had four rounds of 20,000 draws.
The two runs selected the same pair in a proportion 0.83 of the trials (binomial standard error 0.068).
The final selection therefore uses a larger run of adaptive importance sampling than the runs for the decisions during the trial.
With 100 patients, the run for the final selection has four rounds of 5,000 draws.
With 200 patients, the reported results use a final run with 16 times as many draws (Section~\ref{sec:S_further-two}).
Each run during the trial has three rounds of 600 draws.
The run for the final selection with 5,000 draws in each round selected the same pair as the first of the two long runs in a proportion 0.70 of the trials (binomial standard error 0.084).
A run of the size used during the trial selected the same pair as the first long run in a proportion 0.53 of the trials (binomial standard error 0.091).
The operating characteristics that we report for this design therefore come from these runs of importance sampling, not from the exact posterior, and include their Monte Carlo error.
The tuning compared a first stage of half of the patients, as in the paper, with a first stage of a quarter of the patients.
The tuning chose half in five of the six kinds of trial of two drugs (Table~\ref{tab:supp_v3_tuning}).
As in the paper, the design starts at the lowest pair (0.2, 0.2).
Placebo patients, a group that the paper does not have, enter both models at (0, 0).
The models are refitted and the doses of the next cohort are chosen after each cohort of three patients not on placebo.
The cohort size is ours, in place of the paper's cohorts of two patients in the first stage and of five patients in the second \citep{jimenez2022combining}.
At the end, the design selects the pair with the smallest total dose that meets two conditions.
First, its estimated toxicity probability at the posterior medians of the model coefficients is at most 0.30.
Second, its response meets a selection criterion that the tuning chose in each kind of trial (Table~\ref{tab:supp_v3_tuning}).
In four of the six kinds of trial, the posterior probability of a response probability of at least 0.50 must reach a cutoff.
In the other two kinds of trial, the posterior mean response probability must be at least 0.50 plus a margin.
The cutoff of the design is the cutoff for this posterior probability in the first case and the margin in the second.
The selection rule is ours, in place of the paper's rule, which recommends the pair on the estimated curve of maximum tolerated doses with the highest posterior probability of a response probability above 0.15 \citep{jimenez2022combining}.
The design requires no minimum number of patients at the selected pair beyond the shared minimum number of observed patients, although our implementation has an option for one.

\paragraph{Design of Willard et al.}
In the paper \citep{willard2026bayesian}, efficacy and toxicity are modeled by two separate Gaussian processes.
The paper chooses a pair for each subgroup of patients, with cohorts of two patients per subgroup.
Our trials of two drugs have no subgroups, so the design was run with one group and cohorts of three patients not on placebo.
The placebo patients, a group that the paper does not have, enter both models as data at the pair (0, 0).
In the paper, the pairs that may be assigned form a box that grows by a fixed step along each dose at each decision.
In our trials, the box grows only at decisions at which the models were fitted, and its step is a tuning constant that Table~\ref{tab:supp_v3_tuning} calls the growth of the dose region.
Without this change, the box would also grow at the decisions before the first outcomes are observed, and with delayed outcomes it would cover the whole grid before the first model fit.
At each decision with a model fit, the design assigns the next cohort to the pair in the box with the largest value of a product of two terms.
The first term is the pair's expected improvement in the response probability, and the second is its posterior probability of a toxicity probability of at most 0.30.
The expected improvement of a pair is the posterior expected amount by which its response probability exceeds a reference value.
The reference value is the highest response probability among the pairs in the box whose toxicity probability is at most 0.30.
Both response probabilities are taken from the same posterior draw of the two Gaussian processes.
The paper fits the models by Markov chain Monte Carlo in Stan, software for Bayesian computation.
We instead drew, for each trial, a fixed set of 2000 draws from the prior distribution of the model hyperparameters, called prior draws below, and weighted them by the exact marginal likelihood.
In place of the paper's continuous outcomes, the binary response and toxicity enter the Gaussian process models as if they were continuous.
Each outcome is standardized by its mean and standard deviation over the patients observed so far.
The errors are normal, and their standard deviation is a model hyperparameter with an inverse gamma prior.
The prior mean of each model is a plane in the two doses or a constant, as the tuning chose in each kind of trial (Table~\ref{tab:supp_v3_tuning}).
Each time the models are refitted, the plane is fitted by least squares to the outcomes observed so far, because our scenarios give no prior guess of the dose-response surface.
The design starts at the planned starting pair (0.6, 0.6) of the trials of two drugs, not at the lowest pair as in the paper.
The design assigns the following cohorts to this pair until the outcomes of two patients not on placebo have been observed, so that the first model fit has data.
At the end, the design selects the pair with the smallest total dose that meets two conditions.
First, the posterior mean response probability of the pair is at least 0.50 plus a margin.
Second, the pair's posterior probability of a toxicity probability of at most 0.30 is at least a constant that Table~\ref{tab:supp_v3_tuning} calls the probability of safety.
The margin is the cutoff of the design, and the probability of safety is a tuning constant.
The selection rule is ours, in place of the paper's selection of the posterior mode of the best pair \citep{willard2026bayesian}.
In our form of the paper's stop for toxicity, the design may assign at each decision only pairs in the box that meet a condition on toxicity.
A pair meets this condition when its posterior probability of a toxicity probability above 0.30 is at most a cutoff, called the toxicity stop level.
When no pair meets this condition, the next cohort is assigned to the pair with the smallest total dose, (0.2, 0.2).
As in \citet{willard2026bayesian}, the trial stops for toxicity when no pair meets the condition at three consecutive decisions.
The paper does not give the value of this cutoff, so we made the toxicity stop level a learning constant, a tuning constant that changes how patients are allocated (Section~\ref{sec:S_sim-designs}).
The chosen setting of every kind of trial of two drugs uses a toxicity stop level of 0.80, the same value as the threshold of the shared safety rule.
In the numbered scenarios, at most 0.4\% of the simulated trials of any kind of trial of two drugs stopped for toxicity, and on the random surfaces at most 0.7\%.
The design uses the growing box and this stop for toxicity in place of the shared safety rule.
We also checked this design in the setting of its paper (Section~\ref{sec:S_checks}).
The check compares the paper's value with our proportion of simulated trials that selected the best dose combination for the group of patients with severe obstructive sleep apnea.
The check met its pass rule, given in the note to Table~\ref{tab:S_checks}, with 2000 prior draws but not with 500 prior draws.
The estimates of this proportion with 500 and with 2000 prior draws differ by 0.018, which is less than the paired standard error of this difference (0.030).

\subsection{Center trials}\label{sec:S_impl-centers}

All designs of the center trials use the same concurrent control centers.
In the main center trial, there are 24 intervention centers and eight control centers, with control centers in every stage.
All designs also use the same final test of all intervention centers against the concurrent control centers.
The final test is a one-sided Satterthwaite $t$ test from a logistic regression of the outcome on arm, stage and birth volume, with the CR2 variance by center (Section~\ref{sec:S_sim-measures}).
The level of the final test is 0.025 in the main center trial and 0.020 in the larger center trial.
The final test does not test the selected package.
All designs aim at the goal package of Section~\ref{sec:S_sim-trials}.
The goal package is the package with the lowest cost per center whose true outcome probability is at least 0.60.
The cost per center is defined there from the costs of a launch day and of a coaching visit.
The true outcome probability is that of a new center of mean birth volume that delivers the package exactly as assigned, without the change over the stages and averaged over the random center effect.
In Scenario 9, the true outcome probability is also averaged over the delivered fractions of the package.
The fixed factorial design, the fixed factorial with the LAGO final rule (Section~\ref{sec:S_further-ctrrule}), factorial screening, then roll-out, and the two LAGO designs select a package from a model fitted over the continuous range of packages.
The package that these five designs select therefore need not have been given to any center.
The fixed package and randomization among listed packages select only packages that were assigned to centers.
The minimum number of observed patients is not used in the center trials.

\paragraph{Fixed package, fixed factorial design, and factorial screening, then roll-out.}
The fixed package gives every intervention center the planned starting package of the scenario (Section~\ref{sec:S_sim-trials}).
The planned starting package is three launch days and five coaching visits in every scenario except Scenario 2, in which it is one launch day and one visit.
At the end, the fixed package fits a logistic regression of the outcome on arm, birth volume and stage.
The fixed package selects the starting package when the fitted outcome probability of an intervention center of mean birth volume in stage 1 is at least 0.60 plus a margin.
The margin is a tuning constant.
The fixed factorial design assigns the intervention centers, in blocks of nine centers in random order, to a 3 by 3 grid of packages.
The grid has 1, 3 or 5 launch days and 1, 20.5 or 40 coaching visits.
The value of 20.5 visits is the midpoint of the range of visits, and visits are treated as a continuous amount.
At the end, the design fits a logistic regression of the outcome on the delivered launch days and visits and the center's monthly birth volume.
A tuning constant decides whether the regression also has a term for each stage (Section~\ref{sec:S_sim-designs}).
Control centers enter this regression at a package of 0.
The design searches the packages on a grid with steps of 0.1 launch day and 1 visit.
The fixed factorial design selects the package with the lowest cost whose fitted outcome probability for a center of mean birth volume is at least 0.60 plus a margin.
When the regression has a stage term, this probability is that of a center in stage 1.
The margin is also a tuning constant.
In the first stage, factorial screening, then roll-out, assigns the intervention centers to a 2 by 2 factorial of the lowest and highest values of each component.
After the first stage, the design fits the model of the fixed factorial design to the outcomes of that stage.
The design then chooses the cheapest package that meets the condition of the fixed factorial design, with a margin for the first stage that is a separate tuning constant (Table~\ref{tab:supp_v3_tuning}).
All intervention centers of the later stages receive the chosen package.
If no package meets the condition, these centers receive the package of five launch days and 40 visits.
At the end, the design fits the same model to the outcomes of all stages, with or without a term for each stage as the tuning chose, and selects the cheapest package that meets the same condition with the final margin.
When no package meets this condition, the design selects no package.

\paragraph{LAGO design.}
The LAGO design with three stages \citep{nevo2021analysis} fits a logistic regression after each stage.
The regression is of the outcome on the delivered package and the center's monthly birth volume.
The model is fitted to all centers enrolled so far, with control centers at a package of 0.
The intervention centers of the next stage receive the package with the lowest cost whose estimated outcome probability at a center of mean birth volume is at least 0.60.
The design finds this package by first raising the component with the larger estimated increase in the log odds of the outcome per dollar.
When no package reaches 0.60, the shrinkage rule of \citet{bing2025learn} gives the next package.
The shrinkage rule is applied to each component separately, as to each drug in the trials of two drugs.
As in the published method, the model has no random center effect.
We computed the optimization over packages directly in R rather than with the R package LAGOtrials \citep{lagotrials}.
The function of that package needed 60 to 200 milliseconds per decision, and the direct computation needed about one millisecond.
We compared the two computations on the scale of the setting of Table 1 of \citet{nevo2021analysis}, in which the two components range from 0 to 2 and from 0 to 5.
The two computations gave identical packages in 40 simulated data sets, each of 10 centers with 60 patients per center.
In these data sets, packages were drawn uniformly over the two ranges, and the coefficients of the logistic regression were drawn at random.
The outcome target was that of the paper, 0.9.
A package reached this target in 12 of these data sets, and the shrinkage rule gave the next package in the other 28 data sets.
The two computations also gave identical packages in 2,000 simulated trials of that setting.
In these trials, the delivered package deviated from the assigned package by normal deviations with a standard deviation of 0.1 of the range of each component.
With this standard deviation doubled, the packages of the two computations differed by at most 0.059 in either component, and only at the boundary of the package range.
At the end, the design computes a path of cheapest packages from its fitted model and selects the first package on this path whose one-sided lower confidence bound of the outcome probability is at least 0.60.
The confidence level of the bound is the cutoff of the design.
A confidence level of 0.5 gives the rule of \citet{nevo2021analysis}, which uses the point estimate.
The model-based variance of the published method treats the patients of a center as independent.
When the outcomes of patients in the same center are positively correlated, so that the intracluster correlation is above 0, the model-based standard errors are too small.
A constant of the final selection therefore decides whether the bound is computed with the CR2 variance by center.
The CR2 variance by center is the sandwich variance with centers as clusters, computed by the CR2 estimator of the R package clubSandwich \citep{clubsandwich}.
We used the CR2 estimator, which corrects the variance for a small number of clusters, because the main center trial has only 24 intervention centers and eight control centers.
The CR2 variance by center changes only the final selection, not the packages given during the trial.
At the limit 0.10, the tuning chose the CR2 variance by center in six of the 12 combinations of a LAGO design and a kind of center trial (Table~\ref{tab:supp_v3_tuning}).
The combinations with the CR2 variance include every combination at intracluster correlation 0.362.
The LAGO design with two stages uses the same steps as the LAGO design with three stages, with the intervention centers split over two stages (Section~\ref{sec:S_sim-trials}).
A further constant decides whether the model has a fixed effect for each stage, to allow for a drift in the outcome over time.
The published model has no stage term, and this option is ours.
In the LAGO design with three stages, a model with a stage term is used after each stage, and the next package is chosen with the effect of the latest stage.
In the LAGO design with two stages, only one stage has been observed when the next package is chosen, so the option changes only the final selection.
When the model has a stage term, another constant decides whether the final selection uses the effect of the first stage, in which the goal package is defined, or the effect of the latest stage.
At the limit 0.10, the tuning chose a stage term for a LAGO design only once, for the design with two stages in the main center trial at intracluster correlation 0.362, with the effect of the first stage (Table~\ref{tab:supp_v3_tuning}).

\paragraph{Randomization among listed packages.}
The design of \citet{heath2020a} is used with three listed packages.
The three listed packages are one launch day and one coaching visit, three launch days and 20 visits, and five launch days and 40 visits.
The packages take the lowest, middle and highest values of each component, with visits rounded to whole visits.
The middle listed package therefore differs from the middle package of the fixed factorial design, which has 20.5 visits.
The design was also run with another list, whose middle package is three launch days and five coaching visits, the planned starting package of every scenario except Scenario 2.
The design allocates the intervention centers of each stage among the three packages in proportion to the posterior probability that each package has the highest outcome probability.
The posterior comes from independent Beta(1, 1) priors and from the outcomes of all patients of the centers assigned to each package, with the patients treated as independent.
As in the trials of one drug, a package whose posterior probability is at or below the pause cutoff receives no centers in that stage.
The share of the intervention centers in the first stage is the share, in whole centers, nearest to the share of the trial before the paper's first update, 150 of 410 patients \citep{heath2020a}.
The remaining intervention centers are split as equally as possible over the second and third stages.
Except in Scenario 6 (Section~\ref{sec:S_sim-trials}), the first, second and third stages therefore have nine, eight and seven intervention centers.
Each center is analyzed under the listed package it was assigned.
A center whose delivered package differs from the assigned package is therefore still counted under the assigned package.
At the end, the design, with either list, selects the cheapest listed package that meets two conditions.
First, the package has at least one observed patient.
Second, its posterior probability of an outcome probability of at least 0.60 reaches a selection threshold.
If no listed package meets both conditions, the design selects no package.
The selection threshold is the cutoff of the design (Section~\ref{sec:S_tuning}).
As in the trials of one drug, the threshold and this selection rule are ours, in place of the paper's selection of the listed combination with the highest posterior mean \citep{heath2020a}.

\subsection{Batch Bayesian optimization design (not compared)}\label{sec:S_impl-batch}

The design of \citet{kaplan2020batch} was not compared, but we ran the parts of the design that this subsection describes.
The design chooses the settings of a spinal cord stimulator for a single patient, from the patient's daily choices between two stored settings.
No simulated trial of this study has this form.
In the paper's model of the patient's paired choices between two settings, each setting has a preference score, the patient's latent preference for that setting.
The batch step of the design keeps two settings of the last batch.
The first is the setting with the highest posterior mean preference score.
The second is the setting chosen by the paper's batch expected improvement criterion.
The step then adds settings chosen by expected improvement over the paper's grid of stimulator settings.
Each added setting maximizes the expected gain over the best setting already in the batch (Section~\ref{sec:S_designs-components}).
We ran the authors' code in the first scenario of their paper.
The code needs draws from the P\'olya--Gamma distribution.
The P\'olya--Gamma distribution is the distribution of the latent variables that make the logistic likelihood conditionally normal in the Gibbs sampler of the paper.
The distribution has a shape parameter $b$ and a tilting parameter $z$.
The density at $\omega$ is the density of the distribution with $z = 0$, multiplied by $\exp(-z^2\omega/2)$ and renormalized.
We implemented the accept--reject sampler used by the R package BayesLogit.
The mean and variance of its draws matched the exact values within Monte Carlo error at five values of the tilting parameter $z$, from 0 to 8.
In these runs, the shape parameter $b$ was 1, the value used in the authors' code.
The authors' code did not reproduce the mean number of months to stopping that the paper reports for its first scenario (Section~\ref{sec:S_checks}).
The design is therefore described in Section~\ref{sec:S_designs-components} only.

\section{Checks against the designs' own papers}\label{sec:S_checks}

We checked whether the designs compared in Section~\ref{sec:methods-sim} of the main text are implemented as the papers that proposed them describe them.
For the batch Bayesian optimization design, which was not in the comparison, we report whether the authors' code reproduced numbers printed in the paper that proposed the design.
Before the comparison, we ran each simulated published design in the setting of its own paper, or refitted its model to the paper's data.
We then compared one or more numbers from these runs with a reference value (Table~\ref{tab:S_checks}).
A compared number is an operating characteristic, an estimate or a value of a worked example.
The reference value is the value printed in the paper, with two exceptions.
For the three-stage, continual and correlated Beta designs, it is the value from the authors' saved simulation output.
For the quasi-likelihood design, it is the value from runs of the authors' code.
The standard designs of Section~\ref{sec:S_sim} have no paper of their own and are not in Table~\ref{tab:S_checks}.

Each check had a pass rule, given in full in the note to Table~\ref{tab:S_checks}.
For a simulated number, the check passed when the absolute difference between our estimate and the reference value was at most twice the standard error of the difference.
The standard error of the difference is the square root of the sum of the squared Monte Carlo standard errors of the two values.
For four checks, we added half a unit of the last printed digit of the reference value to this bound.
Two of these four checks are those of the design of \citet{heath2020a}, which our comparison uses as randomization among listed doses.
The paper of Heath et al.\ prints one of the two values to two decimals and the other to whole patients.
The other two of the four checks are those of trial quality and optimal preference difference, two probabilities of the batch Bayesian optimization design that the paragraph on that design below defines.
The paper of that design prints both probabilities to two decimals.

Section~\ref{sec:S_impl} also checks the fixed design against a separate computation of the same selection rule with the R package DoseFinding, and this check met its pass rule.
In each of the 2,000 simulated trials of Scenario 0 and of Scenario 1 of the trials of one drug, both computations selected the same dose or both selected none.
The check used trials of 100 patients and a tuning setting of the fixed design that the tuning considered for the planned trial of one drug but did not choose.
In that setting, the fixed design applied the MCP-Mod trend test at a one-sided level of 0.025.
The fixed design then selected the lowest open dose whose averaged fitted response probability was at least 0.50, with no margin added.
The check was run at a delay ratio of 0, and neither computation applied the minimum number of observed patients (Section~\ref{sec:S_sim-measures}).

The standard error of a reference value enters the pass bound through the standard error of the difference, and the note to Table~\ref{tab:S_checks} gives the source of this standard error for each check.
Two checks of the LAGO design concern the relative bias of an estimated coefficient, one for each of the two coefficients.
The relative bias is the mean over simulated trials of the difference between the estimated and the true coefficient, divided by the true coefficient and expressed in percent.
The paper gives no standard error for the relative bias, so our standard error was also used as the standard error of the reference value.
In five checks, we did not include a standard error of the reference value, so that only our standard error enters and the pass bound is narrower than with that standard error included. These five checks concern the stochastic approximation design and the batch Bayesian optimization design.
For the stochastic approximation design, the reference value is a proportion from 10,000 simulated trials per scenario \citep{xu2022dose}.
For the months to stopping of the batch Bayesian optimization design, the paper gives a standard deviation over its 1000 simulated calibrations, each of one patient \citep{kaplan2020batch}.
With the binomial standard error of the reference value included, the check of the stochastic approximation design would still meet its pass rule.
With the standard error implied by the paper's standard deviation included, the two checks of the months to stopping would still not meet their pass rule.
For trial quality and optimal preference difference of the batch Bayesian optimization design, the paper prints a standard error with each value \citep{kaplan2020batch}.
Including the paper's standard error in these two checks would not change either result.

Of the checks in Table~\ref{tab:S_checks}, four concern numbers computed without simulation.
The first is the set of odds ratios of our refit of the logistic regression of \citet{nevo2021analysis} to the BetterBirth data.
The second, from the same refit, is the number of launch days of the cheapest package whose predicted outcome probability is at least 0.85, the target of that analysis.
For this number, launch days and visits are treated as continuous.
The third is the efficacy criterion of the design of \citet{willard2026bayesian} at the best combination of each of its two groups of patients, both defined in the paragraph on that design below.
The fourth is the posterior mean of the target dose after the sixth cohort of the worked example of the stochastic approximation design (paragraph on that design below).
Each of these four checks passed when the absolute difference between our value and the printed value was within a tolerance fixed for that check on the scale of the number (note to Table~\ref{tab:S_checks}).

Of the 26 checks in Table~\ref{tab:S_checks}, 20 met their pass rule and six did not.
The six checks that did not meet the pass rule belong to four designs.
The four designs are the stochastic approximation design, the design of \citet{jimenez2022combining}, the design of \citet{willard2026bayesian} and the batch Bayesian optimization design.
The paragraphs below describe each failed check with its possible causes.
The paragraphs below also describe the checks of the quasi-likelihood design, whose probability of selecting the minimum effective dose met the pass rule only on estimates pooled over two sets of simulated trials.
They also describe the check of the confidence set of the LAGO design, whose result depends on which simulated trials are counted.

\begingroup\footnotesize\setlength{\tabcolsep}{3pt}
\begin{longtable}{>{\raggedright\arraybackslash}p{6.6cm}p{2.2cm}p{2.0cm}p{2.0cm}l}
\caption{Checks of our implementation of each simulated published design against the paper that proposed the design. The table also checks the authors' code of the batch Bayesian optimization design of \citet{kaplan2020batch}, which we did not simulate, against its paper. The reference value was printed in the paper, taken from the authors' saved simulation output, or produced by runs of the authors' code. The other columns give our result in the same setting and the Monte Carlo standard error of our estimate or of the difference between our result and the reference value. The last column says whether this difference met the pass rule given in the note.}\label{tab:S_checks}\\
\toprule
Design and check & Reference value & Our result & Monte Carlo standard error & Met the pass rule\\
\midrule
\endfirsthead
\multicolumn{5}{l}{\textit{(continued)}}\\
\toprule
Design and check & Reference value & Our result & Monte Carlo standard error & Met the pass rule\\
\midrule
\endhead
\bottomrule
\endlastfoot
\midrule\multicolumn{5}{r}{\textit{(continued on the next page)}}\\
\endfoot
\addlinespace\multicolumn{5}{l}{\textit{LAGO \citep{nevo2021analysis}, as used in the drug trials and the center trials}}\\*
\quad BetterBirth refit: odds ratios of coaching per 3 visits and of a launch day, with 95\% confidence limits & 1.08 (1.04, 1.12) and 2.79 (2.41, 3.23) & 1.078 (1.040, 1.118) and 2.786 (2.409, 3.221) & -- & yes\\*
\quad BetterBirth: continuous optimum, launch days & 2.78 & 2.78 & -- & yes\\
\quad Coverage of the 95\% interval, first coefficient (\%) & 95.2 & 96.4 & 0.42 & yes\\
\quad Coverage of the 95\% interval, second coefficient (\%) & 95.6 & 95.8 & 0.45 & yes\\
\quad Relative bias, first coefficient (\%) & $-$1.4 & 0.55 & 1.89 & yes\\
\quad Relative bias, second coefficient (\%) & $-$0.3 & $-$0.59 & 0.35 & yes\\
\quad Coverage of the confidence set of packages (\%) & 94.8 & 94.95 & 0.49 & yes\\
\addlinespace\multicolumn{5}{l}{\textit{Three-stage and continual designs \citep{benest2022mathematical}}}\\*
\quad Mean average regret, even spread of doses & 0.04804 & 0.04793 & 0.00049 & yes\\*
\quad Mean average regret, three-stage design & 0.02579 & 0.02540 & 0.00059 & yes\\
\quad Mean average regret, continual design, best predicted dose & 0.01352 & 0.01373 & 0.00071 & yes\\
\quad Mean average regret, continual design, random draw & 0.01783 & 0.01830 & 0.00065 & yes\\
\addlinespace\multicolumn{5}{l}{\textit{Correlated Beta design \citep{benest2022correlated}}}\\*
\quad Mean true efficacy probability at the selected dose after 300 participants (reference: authors' saved simulation output) & 0.7348 & 0.7322 & 0.0017 & yes\\*
\addlinespace\multicolumn{5}{l}{\textit{Stochastic approximation design \citep{xu2022dose}}}\\*
\quad Proportion of simulated trials selecting the target dose, mean of 10 scenarios (\%) & 62.5 & 61.88 & 0.34 & yes\\*
\quad Posterior mean of the target dose in the worked example, sixth cohort & 0.729 & 0.7005 & -- & no\\
\addlinespace\multicolumn{5}{l}{\textit{Quasi-likelihood design \citep{tian2024bayesian}}}\\*
\quad Probability of selecting the minimum effective dose (authors' code) & 0.4904 & 0.4875 & 0.0062 & yes\\*
\quad Probability of proof of concept (authors' code) & 0.9234 & 0.9271 & 0.0032 & yes\\
\addlinespace\multicolumn{5}{l}{\textit{Randomization among listed doses \citep{heath2020a}}}\\*
\quad Probability that the combination with the highest true response probability receives the most patients & 0.83 & 0.8180 & 0.0046 & yes\\*
\quad Mean number of patients on the combination with the highest true response probability & 137 & 137.1 & 0.46 & yes\\
\addlinespace\multicolumn{5}{l}{\textit{Design of Jim\'enez and Tighiouart \citep{jimenez2022combining}}}\\*
\quad Mean rate of dose-limiting toxicity (reference: the paper's value) & 0.333 & 0.3413 & 0.0011 & no\\*
\addlinespace\multicolumn{5}{l}{\textit{Design of Willard et al. \citep{willard2026bayesian}}}\\*
\quad Efficacy at the true best combination, two patient groups & $-$7.68 and $-$13.20 & $-$7.68 and $-$13.21 & -- & yes\\*
\quad Proportion of simulated trials selecting the best combination, severe group, 500 prior draws & 0.77 & 0.7120 & 0.0143 & no\\
\quad The same, 2000 prior draws & 0.77 & 0.7300 & 0.0257 & yes\\
\addlinespace\multicolumn{5}{l}{\textit{Batch Bayesian optimization design \citep{kaplan2020batch}}}\\*
\quad Mean months to stopping, both stopping rules & 6.71 & 2.30 & 0.39 & no\\*
\quad Mean months to stopping, indifference rule only & 6.79 & 2.48 & 0.47 & no\\
\quad Trial quality, unimodal curve, no stopping & 0.43 & 0.444 & 0.0011 & no\\*
\quad Optimal preference difference, unimodal curve, no stopping & 0.49 & 0.490 & 0.0016 & yes\\
\end{longtable}
\vspace{-0.5\baselineskip}\par\noindent Each row is one check. Section~\ref{sec:S_checks} defines the quantities named in the rows of the LAGO design and of the batch Bayesian optimization design. For the LAGO design, the quantities defined there are the coverage of the confidence set of packages and the relative bias. For the batch Bayesian optimization design, they are the months to stopping, its two stopping rules, trial quality and optimal preference difference. The two stopping rules are the indifference rule and the convergence rule. Section~\ref{sec:S_designs-dose} defines the minimum effective dose and proof of concept of the quasi-likelihood design. Section~\ref{sec:S_impl-two} describes the prior draws of the model hyperparameters of the design of \citet{willard2026bayesian}. Section~\ref{sec:S_designs} describes the designs. Section~\ref{sec:S_checks} defines the mean rate of dose-limiting toxicity of the design of Jim\'enez and Tighiouart and gives the rates of the authors' saved run, overall and by stage. The sentences below define the other terms of the rows. In the rows of the stochastic approximation design, the target dose is the dose that \citet{xu2022dose} aim at, not the goal dose of our comparison. In the simulated scenarios of that paper, it is the dose whose true toxicity probability is closest to the target toxicity probability of 0.30. In its worked example, it is the dose at which the fitted line reaches the target toxicity probability of 0.20 stated for that example (Section~\ref{sec:S_checks}). In the row of the correlated Beta design, the true efficacy probability at the selected dose is the true probability of an efficacy outcome at that dose in the simulation setting of \citet{benest2022correlated}. In that setting, the design aims at the dose with the highest efficacy probability. The table does not include the check of the fixed design, because the fixed design has no paper of its own. That check compared the probability of selecting a dose from our fixed design with that from a separate computation of its selection rule (Section~\ref{sec:S_impl}). The separate computation fits the candidate models with the function MCPMod of the R package DoseFinding, and the check met its pass rule (Section~\ref{sec:S_checks}). For the three-stage, continual and correlated Beta designs, the reference value is from the authors' saved simulation output, and for the quasi-likelihood design from runs of the authors' code. Our result is our estimate in the setting of the paper that proposed the design. For a value computed without simulation, our result is our computed value. The batch Bayesian optimization design was not simulated in our comparison (Section~\ref{sec:S_search-choice}). For that design, our result is the estimate from runs of the authors' code, so that its rows check the authors' code against its paper. The column of Monte Carlo standard errors gives the standard error of our estimate. For the three-stage, continual, correlated Beta and quasi-likelihood designs, whose reference values come from simulation output, it is the standard error of the difference between the two values. The standard error of the difference is the square root of the sum of the two squared standard errors. For the other designs, the pass rule of a check against a simulated value also uses the standard error of the difference. For these designs, it is the square root of the sum of the squared standard error in this column and the squared standard error of the reference value defined below. Five checks are the exception, and in them the standard error of the difference is our standard error alone. Four of these five checks are checks of the batch Bayesian optimization design. These four checks are the two checks of the months to stopping and the checks of trial quality and optimal preference difference. The fifth is the check of the proportion of simulated trials that select the target dose of the stochastic approximation design. The last column says yes when the difference between our result and the reference value met the pass rule given below for that check, and no otherwise. For the quasi-likelihood design, the two rows give estimates pooled over two sets of simulated trials, for the reasons given in Section~\ref{sec:S_checks}. The use of a second set and of the pooled estimates was not fixed in advance. For a simulated value, a check passed when the absolute difference between our estimate and the reference value was at most twice the standard error of the difference. For four checks, half a unit of the last printed digit of the reference value was added to this bound. Two of these four checks are those of the design of \citet{heath2020a}, used in our comparison as randomization among listed doses, whose paper prints one value to two decimals and the other to whole patients. The other two of the four checks are those of trial quality and optimal preference difference of the batch Bayesian optimization design, which its paper prints to two decimals. The standard error of the reference value is the one given with it or obtained from the authors' simulation output. Otherwise, for a proportion, it is the binomial standard error from the paper's number of simulated trials. For the design of Jim\'enez and Tighiouart, the standard error of the paper's mean rate of dose-limiting toxicity was taken as that of the mean of the authors' saved run of 1000 trials, 0.0010. For the mean number of patients of randomization among listed doses, the standard error of the reference value comes from an interval given by \citet{heath2020a}. The interval is the 95\% interval of 56 to 190 for the number of patients on the combination with the highest true response probability. Under a normal approximation, this interval implies a standard deviation of the number of patients equal to the width of the interval divided by 3.92. This standard deviation was divided by the square root of the paper's 7000 simulated trials. For the relative bias of the LAGO design, the paper gives no standard error. The standard error of the reference value was therefore taken equal to ours. For the months to stopping of the batch Bayesian optimization design, the paper gives a standard deviation over its 1000 simulated calibrations, each for a single patient. We did not include the standard error that this standard deviation implies, because including it would widen the pass bound and would not change whether the two checks met their pass rule. For the stochastic approximation design, the reference value is a proportion from the paper's 10,000 simulated trials per scenario. We did not include its binomial standard error, because including it would widen the pass bound and would not change whether the check met its pass rule. For trial quality and optimal preference difference of the batch Bayesian optimization design, the paper prints a standard error with each value. Including the paper's standard error in these two checks would not change either result. For a value computed without simulation, a check passed when the absolute difference between our value and the printed value was within a fixed tolerance. For the LAGO design, the first row gives the odds ratios of our refit of the logistic regression of \citet{nevo2021analysis} to the BetterBirth data. The row also gives the lower and upper limits of their 95\% Wald confidence intervals. The paper prints these values with two decimals, and the difference had to be at most 0.0051 for each of them. The exception is the upper confidence limit of the odds ratio per launch day, for which the difference had to be at most 0.0101. The reason is that the paper's limit agrees to two decimals with the profile likelihood interval of our refit, but not with its Wald interval. The continuous optimum is the number of launch days of the cheapest package, at \$800 per launch day and \$170 per visit, whose predicted outcome probability is at least 0.85. The prediction is from the same refit, at a birth volume of 175 births per month. Launch days and visits are treated as continuous for this optimum. The value 0.85 is the target outcome probability of the analysis of the BetterBirth data by \citet{nevo2021analysis}, not the goal of our comparison. For the optimum, the difference had to be less than 0.01. The design of Willard et al. chooses a dose combination separately for each patient group. A patient group is a group of patients defined by a discrete baseline covariate. The example of its paper has two patient groups (Section~\ref{sec:S_designs-two}). For this design, the efficacy at the true best combination of a patient group is the best value of the paper's expected efficacy criterion. On this criterion, lower values are better, so the best value is the smallest. The smallest value is taken among the combinations whose expected toxicity is at most the paper's limit for that group. Toxicity in that paper is a continuous score, $\log(B + 0.5)$ for a score $B$ of the burden of adverse events. The limit is 1.5 in the group with mild to moderate obstructive sleep apnea and 2 in the group with severe obstructive sleep apnea \citep{willard2026bayesian}. We computed this efficacy from the paper's true dose-response surfaces (paragraph on the design of Willard et al.\ in Section~\ref{sec:S_checks}). Our value was rounded to two decimals. In the mild to moderate group, the difference had to be less than 0.006, about half a unit of the second decimal of the printed value. In the severe group, it had to be less than 0.011, about one unit of the second decimal of the printed value. For the worked example of the stochastic approximation design, the difference had to be at most 0.0025 for the posterior mean, which the paper prints with three decimals. The three-stage, continual and correlated Beta designs were proposed for vaccine trials, and as in Section~\ref{sec:S_designs-dose}, the patients of these trials are called participants. Mean average regret is the mean, over simulated trials, of the average over participants of a loss in utility. The loss is the amount by which the true utility of the dose given to the participant falls below the true utility of the best dose, with the utility function of \citet{benest2022mathematical}. In the rows for these designs, even spread of doses is a rule for comparison that gives the participants doses spaced equally over the dose range of that paper, without using any outcome. Under the rule called best predicted dose, the continual design gives each participant the dose with the highest estimated utility. Under the rule called random draw, the continual design draws each dose at random, with probabilities proportional to $\exp\{\beta U(d)\}$. Here $U(d)$ is the estimated utility of dose $d$, and $\beta$ is a constant set in the authors' code (Section~\ref{sec:S_impl}). In the rows of the LAGO design for coverage and relative bias, the first and second coefficients are the log odds ratios of the two intervention components. The true odds ratios of the two components are 1.2 and 1.5, in the logistic outcome model of Scenario 1 of the simulation study in Table 1 of \citet{nevo2021analysis}. That scenario has 20 centers in each of the two stages, half of them control centers, with 50 patients per center in the first stage and 100 in the second. In the rows of randomization among listed doses, the response probability is what \citet{heath2020a} call the success probability.\par\medskip
\endgroup

\paragraph{Quasi-likelihood design.}
For the quasi-likelihood design, the check concerns the probability of selecting the minimum effective dose.
The probability is the proportion of simulated trials whose selected dose is the true minimum effective dose.
The minimum effective dose is the dose whose true response probability is closest to the true placebo response probability plus a clinically important difference.
The clinically important difference is 0.20 in the authors' code for binary outcomes \citep{tian2024bayesian}.
As in the authors' code, a simulated trial was discarded when all patients of any one arm, placebo included, had the same outcome in the first stage.
The denominator of this proportion is therefore the number of simulated trials not discarded.
The first set had 4500 simulated trials, of which 4366 were not discarded with the authors' code and 4358 with our implementation.
The second set had 9000 simulated trials, of which 8722 were not discarded with the authors' code and 8763 with our implementation.
In the first set, the probability of selecting the minimum effective dose did not meet the pass rule.
Our estimate was lower than that of the authors' code by 2.3 Monte Carlo standard errors of the difference.
Both checks of the design were therefore also run on a second, independent set, each with our implementation and with the authors' code.
The pass rule was then applied to the estimates pooled over the two sets.
The use of a second set was not fixed in advance.
In the second set alone, our estimate was higher than that of the authors' code by 1.0 Monte Carlo standard errors of the difference.
The estimate of the authors' code was higher in the first set than in the second by 2.5 standard errors of the difference between the two sets.
Under binomial variation alone, a difference of at least 2.5 standard errors between two independent sets of the same code has a two-sided probability of 0.012.
The binomial Monte Carlo standard errors of one set may therefore understate the variation between runs of the authors' code.
Table~\ref{tab:S_checks} gives our estimate and that of the authors' code, each pooled over the two sets.

\paragraph{LAGO design.}
One check of the LAGO design concerns its confidence set of packages (Section~\ref{sec:S_designs-components}).
At a nominal level of 95\%, the confidence set of \citet{nevo2021analysis} is meant to contain the true optimal package.
The true optimal package is the cheapest package whose true outcome probability is at least the paper's outcome target.
The set consists of all packages for which the 95\% confidence interval of the outcome probability, computed from the final fit, contains the outcome target.
The set can therefore be computed in every trial, including a trial whose final fit estimates that no package reaches the target.
In the setting of Table 3 of that paper, the set contained the true optimal package in 94.95\% of our 2000 simulated trials (Monte Carlo standard error 0.49 percentage points).
The paper reports 94.8\% \citep{nevo2021analysis}, and the difference met the pass rule.
In 199 of our 2000 trials, the final fit estimated that no package reaches the target.
Without these 199 trials, the coverage would be 96.8\% (Monte Carlo standard error 0.41 percentage points), and the check would not meet its pass rule.
We counted these trials because the definition of the set in the paper applies to them.
The paper does not state how its simulation counted such trials.
However, its supplement reports a mean estimated outcome probability of 89.95\% at the estimated optimal package in this setting.
With the paper's algorithm for a linear cost, this estimated probability equals the target of 90\% in every trial whose fit reaches the target.
A mean below 90\% therefore suggests that the simulation of the paper kept the trials whose fit does not reach the target.
In the description of its simulation setting, the paper does not state two inputs.
The first is the standard deviation of the deviations of the delivered package from the assigned package.
The second is the package of the first stage.
The paper also gives the outcome target only in its text, as a desired 90\% \citep{nevo2021analysis}.
We used deviations whose standard deviation was 0.1 times the range of each component.
The package of the first stage was (1, 2.5), the midpoints of the ranges of the components, 0 to 2 and 0 to 5.
The outcome target was 0.9, the value with which the optimal packages of Table 2 of that paper are reproduced.
Our fit in this check included an intercept, which the model of the paper's simulation does not have.
We therefore also simulated 10,000 trials without an intercept in each of six settings.
In four settings, the package of the first stage was the one above, and the standard deviation of the deviations was 0.05, 0.1, 0.2 or 0.3 times the range of each component.
In the other two settings, this standard deviation was 0.1 times the range, and the package of the first stage was half of the one above or 1.5 times it.
The coverage over all trials was from 94.4\% to 95.5\%, and the check met its pass rule in all six settings.
Without the trials whose fit does not reach the target, the check would not meet its pass rule in any of them.
The LAGO design in our comparison does not use the confidence set to select a package.

\paragraph{Stochastic approximation design.}
For the stochastic approximation design, the first check concerns the paper's target dose.
The target dose is the dose whose true toxicity probability is closest to the target toxicity probability of 0.30.
Averaged over the 10 scenarios of \citet{xu2022dose}, the proportion of our 2000 simulated trials per scenario that selected this dose was 61.88\% (Monte Carlo standard error 0.34 percentage points).
The paper reports 62.5\%, and this difference met the pass rule.
The supplement of the paper also gives the proportion for each scenario, and in each of the 10 scenarios our proportion differed from it by at most twice the standard error of the difference.
We also simulated the 10 scenarios of the paper whose target toxicity probability is 0.20, with 900 trials per scenario.
The mean proportion was 51.2\% (Monte Carlo standard error 0.5 percentage points), against 51.4\% in the paper.
In nine of these 10 scenarios, the difference was at most twice its standard error, and in the other scenario it was 2.1 standard errors.
The second check uses the paper's worked example.
In the worked example, the target dose is the dose at which the fitted line reaches the target toxicity probability.
Our posterior mean of this dose was 0.7005 after cohort 6.
The value printed in \citet{xu2022dose} is 0.729.
The worked example prints values after each of cohorts 6 to 10.
After each of these cohorts, our posterior mean was below the printed value by 0.027 to 0.033.
The next doses chosen after cohorts 6 to 9 were the same as in the paper.
After cohort 10, our implementation moved up to the sixth dose, while the example in the paper stayed at the fifth dose.
At that point, one of the 15 patients at the fifth dose had a dose-limiting toxicity.
This observed rate of 0.067 is below 0.080, the lower limit of the paper's Wald interval for 15 patients, and the rule stated in the paper then moves up one dose.
\citet{xu2022dose} give in closed form the posterior density of the dose at which the fitted line reaches the target toxicity probability.
A numerical integration of this density gave the same values as our quadrature over a grid to within $10^{-5}$ after each of cohorts 6 to 10.
The differences from the printed values therefore do not come from our quadrature.
A target toxicity probability of 0.2347, instead of the 0.20 stated for the worked example, reproduces the printed values after each of cohorts 6 to 10 to within 0.002.
The worked example may therefore have used a target that the paper's main text does not state.
The design was kept in the comparison, because its check of the proportion of simulated trials selecting the paper's target dose met the pass rule.
The failed check of the worked example is stated as a limitation (Section~\ref{sec:S_limits}).

\paragraph{Design of Jim\'enez and Tighiouart.}
For the design of Jim\'enez and Tighiouart, the check concerns the mean rate of dose-limiting toxicity over the whole trial.
The rate is the mean over simulated trials of the proportion of patients with a dose-limiting toxicity.
The check used the setting of Table 2 of \citet{jimenez2022combining}: toxicity scenario 1 and efficacy scenario 1, under the paper's null hypothesis on efficacy.
In the authors' code, from the third pair of patients of the first stage on, the outcomes of the second patient of a pair are drawn at the doses of the second patient of the previous pair, although the new doses are recorded.
We drew these outcomes in the same way in this check.
In our comparison, the outcomes of every patient were drawn at the doses that the patient received.
Our rate over 1000 simulated trials was 0.341 (Monte Carlo standard error 0.0011), against 0.335 in the authors' saved run of 1000 trials and 0.333 in the paper.
Computed on unrounded values, our rate exceeded that of the saved run by 0.007 (standard error of the difference 0.0015).
The reference value of Table~\ref{tab:S_checks} is the paper's value, and against the paper's value the check did not meet its pass rule.
The standard error of the paper's value was taken as that of the mean of the authors' saved run, 0.0010.
We also compared the rates in each of the two stages of the design with those of the authors' saved run.
In the first stage, our rate was 0.273 against 0.276, and in the second stage it was 0.410 against 0.394.
The Monte Carlo standard errors of our rates were 0.0012 and 0.0025.
The difference from the saved run therefore comes from the second stage, where our rate was higher by 0.016 (standard error of the difference 0.0034). In the first stage, our rate was lower than that of the saved run.
On the data of the authors' saved simulated trials, we also compared the estimated curve of maximum tolerated doses.
The curve is the set of dose pairs whose estimated toxicity probability equals the paper's target of 1/3.
We computed it from our posterior and from the posterior draws saved with those trials.
Our curve lay at higher doses than the curve from the saved posterior draws.
At the points of the two curves used for the second stage of the saved trials, the true toxicity probability was higher on our curve than on the authors' curve by 0.027 on average.
The standard error of this mean over the saved simulated trials was 0.0014.
The higher toxicity along our curve agrees in direction with our higher rate of dose-limiting toxicity in the second stage.
On three of the authors' saved data sets, Section~\ref{sec:S_impl-two} compares the doses of the next pair of the first stage computed from our posterior with those computed from two long runs.
The absolute differences in the dose of either drug were at most 0.0029 from a long run of Markov chain Monte Carlo and at most 0.0038 from a long run of importance sampling.
With the larger computation of Section~\ref{sec:S_further-two}, our rate in the second stage was again 0.410, so the Monte Carlo error of our own importance sampling does not explain the difference.
The authors' code runs JAGS, software for Markov chain Monte Carlo sampling, with 2500 draws of one chain after 5000 adaptation iterations at each update of the posterior.
We wrote a program that follows the slice sampler of JAGS version 4.3.0 and used it with these run lengths in place of our importance sampling.
Over 1,340 simulated trials, the rate in the second stage was then 0.392 (Monte Carlo standard error 0.002), close to the 0.394 of the authors' saved run.
The difference in the second stage is therefore most likely due to the short runs of the authors' code.
We did not run JAGS itself.
The paper's value of 0.333 lies 1.8 Monte Carlo standard errors below the mean of the authors' saved run, 0.335 (Monte Carlo standard error 0.0010).
The distance is computed on the unrounded mean and is less than two standard errors.
The standard error of the paper's own run would make the distance smaller still, so the paper's value and the saved run agree within Monte Carlo error.
The design was kept in the comparison, and its difference from the authors' saved run is stated as a limitation (Section~\ref{sec:S_limits}).
The limitation is the difference of 0.016 between the two mean rates of dose-limiting toxicity in the second stage.

\paragraph{Design of Willard et al.}
The paper of \citet{willard2026bayesian} has two groups of patients: patients with mild to moderate and with severe obstructive sleep apnea (Section~\ref{sec:S_designs-two}).
For each group, the best combination is the dose combination with the smallest value of the paper's expected efficacy criterion.
The best combination is chosen among the combinations whose expected toxicity is at or below the paper's toxicity limit for that group.
Toxicity in that paper is a continuous score, $\log(B + 0.5)$ for a score $B$ of the burden of adverse events.
On this score, the toxicity limit is 1.5 in the group with mild to moderate and 2 in the group with severe obstructive sleep apnea \citep{willard2026bayesian}.
The efficacy criterion is based on the change from baseline in the apnea hypopnea index, the number of apneas and hypopneas per hour of sleep.
A fall in the index is an improvement, so a lower value of the criterion means a larger expected fall in the index, and the printed values are negative.
We computed the best combination of each group from the paper's true dose-response surfaces.
In each group, our best combination was the same as in the paper.
The value of the efficacy criterion at our best combination agreed with the printed value within the tolerance given in the note to Table~\ref{tab:S_checks}.
We then simulated trials in the group of patients with severe obstructive sleep apnea, with prior draws of the model hyperparameters as described for this design in Section~\ref{sec:S_impl-two}.
With 500 prior draws per trial, the proportion of 1000 simulated trials that selected the best combination was 0.712 (Monte Carlo standard error 0.0143).
The paper reports 0.77 \citep{willard2026bayesian}, and this check did not meet its pass rule.
In the check with 500 prior draws, the two combinations selected most often in place of the best combination in the severe group were its neighbors on the paper's grid.
With 2000 prior draws, the proportion of 300 simulated trials that selected the best combination was 0.730 (Monte Carlo standard error 0.0257).
The difference of this proportion from the paper's value met the pass rule.
The check with 2000 prior draws used fewer simulated trials and so had a larger standard error.
The estimate with 2000 prior draws was also below 0.77.
A second check with 2000 prior draws and 1,000 simulated trials gave 0.747 (Monte Carlo standard error 0.014), and its difference from the paper's value also met the pass rule.
The same run gives two more proportions that the paper reports, which were not part of the pass rule.
In the group with mild to moderate sleep apnea, the best combination was selected in 0.522 of the simulated trials (Monte Carlo standard error 0.016), against 0.48 in the paper.
The best combination was selected in both groups of the same trial in 0.447 of the simulated trials (0.016), against 0.40 in the paper.
Our two values are above those of the paper by 1.9 and 2.1 standard errors of the difference, so our version selected the best combination in both groups more often than the paper reports.
Three causes are possible for the proportions in the severe group, which were all below the paper's value of 0.77.
The first is the error of the approximation by importance weights over a fixed set of prior draws.
The second is the parameterization of the inverse gamma priors of the hyperparameters of the Gaussian processes, which the paper does not state.
The third is our reading of the prior means from the paper's figures.
The comparison used 2000 prior draws, the larger number checked.
The check with 500 prior draws, which did not meet its pass rule, is stated as a limitation (Section~\ref{sec:S_limits}).

\paragraph{Batch Bayesian optimization design.}
In the model of \citet{kaplan2020batch}, each setting of the spinal cord stimulator has a preference score (Section~\ref{sec:S_impl-batch}).
The design has two stopping rules (Section~\ref{sec:S_designs-components}).
Under the indifference rule, calibration of the stimulator stops when the posterior probability that the range of the patient's preference scores is below 1 exceeds 0.15.
Under the convergence rule, calibration stops when the posterior probability that the current best setting has a preference score within 0.5 of that of the true best setting exceeds 0.90.
We ran the authors' code with both stopping rules on 33 simulated patients in the first scenario of the paper, a nearly indifferent patient whose preference scores span 0.17.
The code stopped adjusting the stimulator settings after a mean of 2.30 months (Monte Carlo standard error 0.39).
\citet{kaplan2020batch} report 6.71 months, and this check did not meet its pass rule.
With the indifference rule alone, the code stopped after a mean of 2.48 months (Monte Carlo standard error 0.47).
The paper reports 6.79 months, and this check also did not meet its pass rule.
For 17 of the 33 simulated patients, the code with both stopping rules stopped adjusting the settings at the first monthly visit.
The prior in the authors' code matches the prior described in the paper.
The true preference score of each setting in that scenario, however, is not part of the code.
We reconstructed these scores from a figure of the paper, and this reconstruction is one possible cause of the difference.
The code also calls a function that it does not define, which suggests that it differs from the code used for the paper.
In place of that call, to \texttt{btgmrfADAM}, we called the function \texttt{btgmrf} with the same arguments.
The code defines \texttt{btgmrf}, and its name differs from the called name only by the final suffix.
The paper also assesses each calibration by two probabilities, both at most 0.50 \citep{kaplan2020batch}.
The trial quality is the mean, over the days of the calibration, of the probability that the patient prefers the setting used that day to the true best setting.
The optimal preference difference is the probability that the patient prefers the setting estimated best to the true best setting.
We also ran the authors' code without its stopping rules, on 105 simulated patients with the unimodal preference curve of Table 1 of \citet{kaplan2020batch}.
The optimal preference difference then agreed with the paper: 0.490 (Monte Carlo standard error 0.0016), against 0.49.
Trial quality did not agree: 0.444 (Monte Carlo standard error 0.0011), against 0.43 in \citet{kaplan2020batch}.
No simulated trial of this study has the form of the batch Bayesian optimization design.
In addition, the authors' code did not reproduce the stopping results of the paper.
The design was therefore not used in the comparison (Section~\ref{sec:S_impl-batch}).

\section{Tuning}\label{sec:S_tuning}

In the trials of one drug, the trials of two drugs and the center trials, every design was tuned anew in each kind of trial listed in Section~\ref{sec:S_sim} (Section~\ref{sec:methods-sim} of the main text).
Correct and false selection are defined in Section~\ref{sec:S_sim-measures}, and Table~\ref{tab:supp_v3_tuning} gives the constants chosen in every kind of trial.
In each kind of trial, we chose the cutoff of every design so that its largest false selection over the tuning scenarios without a correct dose, pair or package equaled a value common to all designs.
False selection changes only at the cutoffs where a simulated trial changes its selection, so it moves in steps as the cutoff varies.
When these steps did not allow a largest false selection equal to the common value, we chose the cutoff that brought it as close below the common value as the steps allowed, unless the design could not reach the value at any cutoff.
The common value is called the limit on false selection, and it is 0.10 unless stated otherwise (Section~\ref{sec:S_sim} lists the kinds of trial run at the limits 0.05 and 0.20).

\paragraph{Learning constants and the cutoff.}
The learning constants of a design are the constants that change how patients or centers are allocated, for example the number of stages of the LAGO design on stages of patients.
A learning setting is one set of values of these constants.
The cutoff is one constant of the final selection rule, and with a larger cutoff the rule selects a dose, pair or package in fewer trials.
For the fixed design, the fixed design with one interim analysis, the three-stage design, the continual design and the design of \citet{willard2026bayesian}, the cutoff is a margin added to the goal of 0.50 for the fitted response probability.
For the standard designs of the center trials, it is a margin added to the goal of 0.60 for the fitted outcome probability.
For every LAGO design (Section~\ref{sec:S_sim-designs}), the fixed design with the LAGO final rule in the trials of one drug, the fixed factorial with the LAGO final rule in the center trials and both fixed factorials of the trials of two drugs, it is the confidence level at which a lower Wald bound for the response or outcome probability must reach the goal.
For the quasi-likelihood design, it is the cutoff for proof of concept.
For the design of \citet{jimenez2022combining}, it is a margin or a posterior probability, depending on its selection rule.
For the correlated Beta design, the stochastic approximation design and randomization among listed doses or packages, it is a selection threshold that we added (Section~\ref{sec:S_sim-designs}).
When randomization among listed doses selects by the posterior mean, its cutoff is a margin instead.
Each design had at most 14 learning settings, and the learning settings of each published design included its default constants.
The design of Jim\'enez and Tighiouart needed the most computing time of all designs.
For this reason, the tuning of the reported version compared only the constants of its paper with one other learning setting, which puts a quarter of the patients in the first stage. With 200 patients, we also tuned this design over all seven of its learning settings (Section~\ref{sec:S_further-two}).
Below, a setting is one learning setting together with the values of the constants that change only the final selection, for example whether the fixed design applies the MCP-Mod trend test.

\paragraph{Tuning scenarios.}
The cutoff was set on the tuning scenarios without a correct dose, pair or package.
The setting was chosen on random tuning curves, each of which has a goal dose, pair or package.
For one drug, the response probability in each of the three tuning scenarios without a correct dose rises logistically with dose from 0.30 on placebo.
A logistic curve is also the model that the LAGO design on stages of patients and the fixed design with the LAGO final rule fit to the data.
The first reaches 0.42 at dose 1.0.
The second is a near miss: its response probability reaches 0.46, just below the goal of 0.50, and only dose 1.0 is unsafe in it.
The third, the toxic scenario, reaches 0.58, but every dose whose response probability reaches 0.50 is unsafe.
For two drugs, the first tuning scenario without a goal pair is the first tuning scenario of one drug, evaluated at the combined dose of the pair (Section~\ref{sec:S_sim-trials}).
The largest response probability of this scenario at a safe pair is 0.407.
The second tuning scenario is a near miss: its largest response probability at a safe pair is 0.46, the second drug has the larger effect, and the two drugs act in synergy.
In the center trials, which have no toxicity outcome, the highest outcome probabilities of the three scenarios without a goal package are 0.55, 0.575 and 0.55, against the goal of 0.60.
The second of them is a near miss, and in the third, coaching visits raise the outcome probability more per unit of cost than launch days do.
Each tuning scenario without a goal was run on 1,000 simulated trials per learning setting, so a false selection near 0.10 has a Monte Carlo standard error of about 0.009.
The random tuning curves are the first 1,000 random dose-response curves, random surfaces or random center models with a goal, drawn in the same way as the curves for reporting (Section~\ref{sec:S_sim-trials}) but from other seeds.
One trial of each design was simulated on each tuning curve, with the same seeds for every design.

\paragraph{How the cutoff was found.}
For each simulated trial, we saved the statistics of the final selection rule, so the selection at any cutoff can be computed without running the trial again.
For each setting in the trials of two drugs and the center trials, bisection on these statistics found the least strict cutoff at which the largest false selection over the tuning scenarios without a goal is at most the limit.
In the trials of one drug, the cutoff was the least strict of the observed values of the statistics at which this largest false selection is at most the limit.
The cutoffs were stored and applied at full numerical precision.
Kinds of trial that differ only in the limit shared the same simulated tuning trials and differed only in the cutoff and the chosen setting.
To check this computation, we also ran each design's own selection rule in 5,400 trials of one drug, 2,000 trials of two drugs and 3,200 center trials.
The rule gave the same selection as the computation in every one of these trials.

\paragraph{How the setting was chosen.}
Among the settings whose mean proportion of patients on unsafe doses or pairs over the random tuning curves was at most 0.20, the setting with the highest mean correct selection on these curves was chosen.
In the drug trials, a tie went to the setting whose largest false selection was smaller, and a remaining tie went to the setting listed first.
In the trials of one drug, every design had a setting that met both limits in every kind of trial.
Because the chosen setting has the highest mean correct selection of up to 24 settings on the tuning curves, its correct selection on these curves likely overstates its correct selection on other curves.
Correct selection is therefore reported on the random curves, surfaces and center curves for reporting, which are drawn separately from the tuning curves (Section~\ref{sec:S_sim-trials}).

\paragraph{What the tuning gave.}
In the trials of one drug, the largest false selection of every setting occurred in the toxic scenario.
These trials have 212 chosen settings, one per design and kind of trial, the fixed design with the LAGO final rule included.
Each of them had a largest false selection at or below the limit, and 188 of these equaled the limit to three decimals.
For the other 24 settings, the largest false selection was up to 0.020 below the limit.
For each of them, either the next less strict step of the cutoff raised the largest false selection above the limit, or the cutoff was already at its least strict value.
The quasi-likelihood design selects a dose only when the posterior probability that some dose has a higher response probability than placebo exceeds its cutoff.
In the toxic scenario, the unsafe doses have a higher response probability than placebo, so this design needed a strict cutoff to meet the limit, up to 0.99998.
We computed this posterior probability at the end of the trial from 100,000 posterior draws, so that cutoffs this close to 1 can be told apart.
We chose this number of draws after results had been seen.
The cutoff acts only on this comparison with placebo.
The design then selects the lowest dose whose posterior mean response probability is at least 0.50, without a margin.
Many of its false selections are therefore safe doses with a true response probability below 0.50.
In Scenario 7, their share of its false selections was 0.50 to 0.93 over the kinds of trial.
In the trials of two drugs and the center trials, the largest false selection of every chosen setting was within 0.001 of the limit, or was below the limit even at the least strict cutoff of its design.
No chosen setting of the drug trials had a mean proportion of patients on unsafe doses or pairs above 0.12 on the random tuning curves.

\paragraph{Constants tuned at the planned trial.}
We call the trial for which the constants were tuned the planned trial, and the trial that is run may differ from it.
We therefore also ran each design with the constants tuned at the planned trial, on the same simulated trials as the designs tuned anew.
For one drug, the planned trial has 100 patients, a delay ratio of 0.25 (Section~\ref{sec:S_sim-trials}), continued enrollment and the limit 0.10.
The constants tuned at this planned trial were applied in the other kinds of trial with five doses, this limit and continued enrollment, and in the trial with paused enrollment of the same size and delay.
For two drugs, the constants tuned with 100 patients at the limit 0.10 were applied with 200 patients at the same limit.
For centers, the constants tuned at intracluster correlation 0.10 were applied at 0.02 and 0.362 in trials of the same size.
In the trials of one drug with 60 patients, eight designs were run with these constants.
For seven of them, all except the quasi-likelihood design, the largest false selection on the tuning scenarios without a goal was 0.107 to 0.202, above the limit.
With 200 or 300 patients, the largest false selection of every design except the quasi-likelihood design was 0.015 to 0.077, below the limit.
That of the quasi-likelihood design was 0.119 to 0.175, above the limit.
With these numbers of patients, the constants of the planned trial also gave every design except the quasi-likelihood design a lower correct selection than constants tuned anew.
Section~\ref{sec:S_results} reports correct selection with these constants.

\begingroup\scriptsize\setlength{\tabcolsep}{3pt}
\begin{longtable}{@{}>{\raggedright\arraybackslash}p{0.24\linewidth}>{\raggedright\arraybackslash}p{0.34\linewidth}>{\raggedright\arraybackslash}p{0.13\linewidth}rrr@{}}
\caption{Tuning in every kind of trial: chosen learning setting and cutoff of each design}\label{tab:supp_v3_tuning}\\
\toprule
Design & Learning setting & Cutoff & Value & \shortstack{Tuning\\false} & \shortstack{Tuning\\correct} \\
\midrule
\endfirsthead
\multicolumn{6}{@{}l}{\textit{(continued)}}\\
\toprule
Design & Learning setting & Cutoff & Value & \shortstack{Tuning\\false} & \shortstack{Tuning\\correct} \\
\midrule
\endhead
\midrule\multicolumn{6}{r@{}}{\textit{(continued on the next page)}}\\
\endfoot
\bottomrule
\endlastfoot
\addlinespace\multicolumn{6}{@{}l}{\makebox[0pt][l]{\textit{\textbf{Trials of one drug}}}}\\*
\addlinespace\multicolumn{6}{@{}l}{\makebox[0pt][l]{\textit{60 patients, delay 0, enrollment continues}}}\\*
Fixed design & no trend test & margin & 0.087 & 0.100 & 0.225\\*
Fixed design with one interim analysis & one interim analysis, doses dropped below 0.10, no trend test & margin & 0.080 & 0.100 & 0.226\\
Fixed design with the LAGO final rule & equal allocation & confidence level & 0.825 & 0.100 & 0.214\\
LAGO design on stages of patients & three stages, no spread & confidence level & 0.769 & 0.100 & 0.272\\
Three-stage design & cost per unit of dose 0.10 & margin & 0.075 & 0.100 & 0.250\\
Continual design & cost per unit of dose 0.02 & margin & 0.093 & 0.100 & 0.246\\
Correlated Beta design & kernel width 0.3, cost per unit of dose 0 & posterior probability & 0.750 & 0.100 & 0.262\\
Stochastic approximation design & 12 patients before the interval check, level 0.05, selection is the final dose & posterior probability (ours) & 0.682 & 0.098 & 0.181\\
Quasi-likelihood design & published constants & proof-of-concept cutoff & 0.99682 & 0.100 & 0.180\\
\addlinespace\multicolumn{6}{@{}l}{\makebox[0pt][l]{\textit{60 patients, delay 0.25, enrollment continues}}}\\*
Fixed design & no trend test & margin & 0.088 & 0.100 & 0.219\\*
Fixed design with one interim analysis & one interim analysis, doses dropped below 0.10, no trend test & margin & 0.083 & 0.100 & 0.197\\
Fixed design with the LAGO final rule & equal allocation & confidence level & 0.837 & 0.100 & 0.188\\
LAGO design on stages of patients & three stages, no spread & confidence level & 0.742 & 0.100 & 0.256\\
Three-stage design & exploration scale 0.266 & margin & 0.083 & 0.100 & 0.238\\
Continual design & pseudo data weight 0.05, doses drawn before the first outcome & margin & 0.084 & 0.100 & 0.266\\
Correlated Beta design & kernel width 0.2, cost per unit of dose 0 & posterior probability & 0.808 & 0.100 & 0.235\\
Stochastic approximation design & 12 patients before the interval check, level 0.05, selection moved up & posterior probability (ours) & 0.845 & 0.100 & 0.165\\
Quasi-likelihood design & futility cutoff 0.8 & proof-of-concept cutoff & 0.99800 & 0.100 & 0.148\\
\addlinespace\multicolumn{6}{@{}l}{\makebox[0pt][l]{\textit{60 patients, delay 0.50, enrollment continues}}}\\*
Fixed design & no trend test & margin & 0.097 & 0.100 & 0.196\\*
Fixed design with one interim analysis & one interim analysis, doses dropped below 0.10, no trend test & margin & 0.097 & 0.100 & 0.184\\
Fixed design with the LAGO final rule & equal allocation & confidence level & 0.865 & 0.100 & 0.161\\
LAGO design on stages of patients & two stages, spread within stages & confidence level & 0.810 & 0.100 & 0.259\\
Three-stage design & pseudo data weight (0.05, 0.005) & margin & 0.105 & 0.100 & 0.205\\
Continual design & pseudo data weight 0.05, doses drawn before the first outcome & margin & 0.097 & 0.100 & 0.232\\
Correlated Beta design & kernel width 0.3, cost per unit of dose 0 & posterior probability & 0.812 & 0.100 & 0.200\\
Stochastic approximation design & 9 patients before the interval check, level 0.10, selection is the final dose & posterior probability (ours) & 0.691 & 0.099 & 0.189\\
Quasi-likelihood design & futility cutoff 0.7, toxicity weight 2 & proof-of-concept cutoff & 0.99872 & 0.100 & 0.126\\
\addlinespace\multicolumn{6}{@{}l}{\makebox[0pt][l]{\textit{100 patients, delay 0, enrollment continues}}}\\*
Fixed design & no trend test & margin & 0.056 & 0.100 & 0.305\\*
Fixed design with one interim analysis & one interim analysis, doses dropped below 0.10, no trend test & margin & 0.058 & 0.100 & 0.289\\
Fixed design with the LAGO final rule & equal allocation & confidence level & 0.802 & 0.100 & 0.275\\
LAGO design on stages of patients & three stages, no spread & confidence level & 0.728 & 0.100 & 0.336\\
Three-stage design & published constants & margin & 0.051 & 0.100 & 0.321\\
Continual design & pseudo data weight 0.05 & margin & 0.050 & 0.100 & 0.328\\
Correlated Beta design & kernel width 0.3, cost per unit of dose 0 & posterior probability & 0.661 & 0.100 & 0.320\\
Stochastic approximation design & 9 patients before the interval check, level 0.10, selection moved up & posterior probability (ours) & 0.779 & 0.100 & 0.254\\
Quasi-likelihood design & futility cutoff 0.7, toxicity weight 2 & proof-of-concept cutoff & 0.99912 & 0.100 & 0.205\\
Randomization among listed doses & pause cutoff 0.10, posterior probability rule & posterior probability & 0.702 & 0.100 & 0.273\\
\addlinespace\multicolumn{6}{@{}l}{\makebox[0pt][l]{\textit{100 patients, delay 0.25, enrollment continues}}}\\*
Fixed design & trend test at level 0.20 & margin & 0.057 & 0.100 & 0.298\\*
Fixed design with one interim analysis & one interim analysis, doses dropped below 0.10, trend test at level 0.30 & margin & 0.061 & 0.100 & 0.285\\
Fixed design with the LAGO final rule & equal allocation & confidence level & 0.803 & 0.100 & 0.257\\
LAGO design on stages of patients & two stages, no spread & confidence level & 0.715 & 0.100 & 0.310\\
Three-stage design & published constants & margin & 0.055 & 0.100 & 0.305\\
Continual design & published constants, doses drawn before the first outcome & margin & 0.054 & 0.100 & 0.329\\
Correlated Beta design & kernel width 0.3, cost per unit of dose 0 & posterior probability & 0.707 & 0.100 & 0.273\\
Stochastic approximation design & 9 patients before the interval check, level 0.10, selection moved up & posterior probability (ours) & 0.757 & 0.100 & 0.241\\
Quasi-likelihood design & futility cutoff 0.7, toxicity weight 2 & proof-of-concept cutoff & 0.99912 & 0.100 & 0.174\\
Randomization among listed doses & pause cutoff 0.05, posterior mean rule & margin & 0.053 & 0.100 & 0.245\\
\addlinespace\multicolumn{6}{@{}l}{\makebox[0pt][l]{\textit{100 patients, delay 0.50, enrollment continues}}}\\*
Fixed design & no trend test & margin & 0.068 & 0.100 & 0.263\\*
Fixed design with one interim analysis & one interim analysis, doses dropped below 0.10, no trend test & margin & 0.068 & 0.100 & 0.263\\
Fixed design with the LAGO final rule & equal allocation & confidence level & 0.823 & 0.100 & 0.240\\
LAGO design on stages of patients & three stages, no spread & confidence level & 0.749 & 0.100 & 0.290\\
Three-stage design & pseudo data weight (0.05, 0.005) & margin & 0.079 & 0.100 & 0.248\\
Continual design & published constants, doses drawn before the first outcome & margin & 0.067 & 0.100 & 0.292\\
Correlated Beta design & kernel width 0.3, cost per unit of dose 0 & posterior probability & 0.743 & 0.100 & 0.265\\
Stochastic approximation design & 12 patients before the interval check, level 0.05, selection moved up & posterior probability (ours) & 0.746 & 0.100 & 0.253\\
Quasi-likelihood design & futility cutoff 0.7, toxicity weight 2 & proof-of-concept cutoff & 0.99959 & 0.098 & 0.163\\
Randomization among listed doses & pause cutoff 0.30, posterior probability rule & posterior probability & 0.780 & 0.100 & 0.226\\
\addlinespace\multicolumn{6}{@{}l}{\makebox[0pt][l]{\textit{200 patients, delay 0, enrollment continues}}}\\*
Fixed design & trend test at level 0.30 & margin & 0.024 & 0.100 & 0.439\\*
Fixed design with one interim analysis & one interim analysis, doses dropped below 0.10, no trend test & margin & 0.025 & 0.100 & 0.435\\
Fixed design with the LAGO final rule & equal allocation & confidence level & 0.663 & 0.100 & 0.432\\
LAGO design on stages of patients & three stages, no spread & confidence level & 0.630 & 0.100 & 0.499\\
Three-stage design & exploration scale 0.266 & margin & 0.013 & 0.100 & 0.457\\
Continual design & exploration scale 0.266 & margin & 0.020 & 0.100 & 0.440\\
Correlated Beta design & kernel width 0.3, cost per unit of dose 0.05 & posterior probability & 0.453 & 0.100 & 0.453\\
Stochastic approximation design & 9 patients before the interval check, level 0.10, selection moved up & posterior probability (ours) & 0.688 & 0.099 & 0.373\\
Quasi-likelihood design & futility cutoff 0.8 & proof-of-concept cutoff & 0.99956 & 0.100 & 0.341\\
Randomization among listed doses & pause cutoff 0.30, posterior probability rule & posterior probability & 0.577 & 0.100 & 0.369\\
\addlinespace\multicolumn{6}{@{}l}{\makebox[0pt][l]{\textit{200 patients, delay 0.25, enrollment continues}}}\\*
Fixed design & no trend test & margin & 0.029 & 0.100 & 0.410\\*
Fixed design with one interim analysis & one interim analysis, doses dropped below 0.10, no trend test & margin & 0.030 & 0.100 & 0.386\\
Fixed design with the LAGO final rule & equal allocation & confidence level & 0.688 & 0.100 & 0.397\\
LAGO design on stages of patients & two stages, spread within stages & confidence level & 0.679 & 0.100 & 0.455\\
Three-stage design & exploration scale 0.266 & margin & 0.019 & 0.100 & 0.441\\
Continual design & published constants & margin & 0.024 & 0.100 & 0.438\\
Correlated Beta design & kernel width 0.3, cost per unit of dose 0 & posterior probability & 0.571 & 0.100 & 0.427\\
Stochastic approximation design & 12 patients before the interval check, level 0.05, selection moved up & posterior probability (ours) & 0.632 & 0.100 & 0.388\\
Quasi-likelihood design & published constants & proof-of-concept cutoff & 0.99981 & 0.100 & 0.292\\
Randomization among listed doses & pause cutoff 0.30, posterior probability rule & posterior probability & 0.590 & 0.100 & 0.379\\
\addlinespace\multicolumn{6}{@{}l}{\makebox[0pt][l]{\textit{200 patients, delay 0.50, enrollment continues}}}\\*
Fixed design & trend test at level 0.20 & margin & 0.037 & 0.100 & 0.384\\*
Fixed design with one interim analysis & one interim analysis, doses dropped below 0.10, trend test at level 0.20 & margin & 0.037 & 0.100 & 0.384\\
Fixed design with the LAGO final rule & equal allocation & confidence level & 0.711 & 0.100 & 0.375\\
LAGO design on stages of patients & three stages, spread within stages & confidence level & 0.696 & 0.100 & 0.437\\
Three-stage design & cost per unit of dose 0.02 & margin & 0.031 & 0.100 & 0.421\\
Continual design & exploration scale 0.0665, doses drawn before the first outcome & margin & 0.033 & 0.100 & 0.419\\
Correlated Beta design & kernel width 0.3, cost per unit of dose 0 & posterior probability & 0.627 & 0.100 & 0.415\\
Stochastic approximation design & 12 patients before the interval check, level 0.05, selection moved up & posterior probability (ours) & 0.676 & 0.099 & 0.359\\
Quasi-likelihood design & futility cutoff 0.7, toxicity weight 2 & proof-of-concept cutoff & 0.99995 & 0.097 & 0.243\\
Randomization among listed doses & pause cutoff 0.05, posterior mean rule & margin & 0.026 & 0.099 & 0.349\\
\addlinespace\multicolumn{6}{@{}l}{\makebox[0pt][l]{\textit{300 patients, delay 0, enrollment continues}}}\\*
Fixed design & no trend test & margin & 0.007 & 0.100 & 0.483\\*
Fixed design with one interim analysis & one interim analysis, doses dropped below 0.10, no trend test & margin & 0.010 & 0.100 & 0.482\\
Fixed design with the LAGO final rule & equal allocation & confidence level & 0.547 & 0.100 & 0.524\\
LAGO design on stages of patients & three stages, spread within stages & confidence level & 0.485 & 0.100 & 0.559\\
Three-stage design & exploration scale 0.266 & margin & 0.000 & 0.100 & 0.490\\
Continual design & pseudo data weight 0.05 & margin & 0.005 & 0.100 & 0.501\\
Correlated Beta design & kernel width 0.2, cost per unit of dose 0.10 & posterior probability & 0.458 & 0.100 & 0.505\\
Stochastic approximation design & 9 patients before the interval check, level 0.10, selection moved up & posterior probability (ours) & 0.594 & 0.100 & 0.438\\
Quasi-likelihood design & futility cutoff 0.8 & proof-of-concept cutoff & 0.99979 & 0.100 & 0.388\\
\addlinespace\multicolumn{6}{@{}l}{\makebox[0pt][l]{\textit{300 patients, delay 0.25, enrollment continues}}}\\*
Fixed design & trend test at level 0.30 & margin & 0.011 & 0.100 & 0.479\\*
Fixed design with one interim analysis & one interim analysis, doses dropped below 0.10, no trend test & margin & 0.012 & 0.100 & 0.482\\
Fixed design with the LAGO final rule & equal allocation & confidence level & 0.579 & 0.100 & 0.489\\
LAGO design on stages of patients & three stages, spread within stages & confidence level & 0.556 & 0.100 & 0.523\\
Three-stage design & exploration scale 0.266 & margin & 0.009 & 0.100 & 0.497\\
Continual design & exploration scale 0.0665, doses drawn before the first outcome & margin & 0.011 & 0.100 & 0.494\\
Correlated Beta design & kernel width 0.3, cost per unit of dose 0.05 & posterior probability & 0.427 & 0.100 & 0.501\\
Stochastic approximation design & 12 patients before the interval check, level 0.05, selection moved up & posterior probability (ours) & 0.566 & 0.100 & 0.463\\
Quasi-likelihood design & futility cutoff 0.8 & proof-of-concept cutoff & 0.99989 & 0.100 & 0.364\\
\addlinespace\multicolumn{6}{@{}l}{\makebox[0pt][l]{\textit{300 patients, delay 0.50, enrollment continues}}}\\*
Fixed design & trend test at level 0.30 & margin & 0.017 & 0.100 & 0.470\\*
Fixed design with one interim analysis & one interim analysis, doses dropped below 0.10, trend test at level 0.30 & margin & 0.017 & 0.100 & 0.470\\
Fixed design with the LAGO final rule & equal allocation & confidence level & 0.599 & 0.100 & 0.469\\
LAGO design on stages of patients & three stages, spread within stages & confidence level & 0.572 & 0.100 & 0.535\\
Three-stage design & pseudo data weight (0.05, 0.005) & margin & 0.017 & 0.100 & 0.489\\
Continual design & cost per unit of dose 0.02 & margin & 0.037 & 0.100 & 0.508\\
Correlated Beta design & kernel width 0.3, cost per unit of dose 0.05 & posterior probability & 0.531 & 0.100 & 0.464\\
Stochastic approximation design & 9 patients before the interval check, level 0.10, selection moved up & posterior probability (ours) & 0.538 & 0.100 & 0.440\\
Quasi-likelihood design & published constants & proof-of-concept cutoff & 0.99997 & 0.095 & 0.339\\
\addlinespace\multicolumn{6}{@{}l}{\makebox[0pt][l]{\textit{100 patients, delay 0.25, enrollment paused}}}\\*
Fixed design & trend test at level 0.20 & margin & 0.057 & 0.100 & 0.298\\*
Fixed design with one interim analysis & one interim analysis, doses dropped below 0.10, trend test at level 0.30 & margin & 0.064 & 0.100 & 0.279\\
Fixed design with the LAGO final rule & equal allocation & confidence level & 0.803 & 0.100 & 0.257\\
LAGO design on stages of patients & three stages, no spread & confidence level & 0.757 & 0.100 & 0.326\\
Three-stage design & pseudo data weight (0.05, 0.005) & margin & 0.083 & 0.100 & 0.286\\
Quasi-likelihood design & futility cutoff 0.8 & proof-of-concept cutoff & 0.99958 & 0.099 & 0.181\\
Randomization among listed doses & pause cutoff 0.05, posterior mean rule & margin & 0.050 & 0.099 & 0.282\\
\addlinespace\multicolumn{6}{@{}l}{\makebox[0pt][l]{\textit{100 patients, delay 0.50, enrollment paused}}}\\*
Fixed design & no trend test & margin & 0.068 & 0.100 & 0.263\\*
Fixed design with one interim analysis & one interim analysis, doses dropped below 0.10, trend test at level 0.30 & margin & 0.103 & 0.100 & 0.188\\
Fixed design with the LAGO final rule & equal allocation & confidence level & 0.823 & 0.100 & 0.240\\
LAGO design on stages of patients & three stages, no spread & confidence level & 0.848 & 0.100 & 0.309\\
Three-stage design & pseudo data weight (0.05, 0.005) & margin & 0.085 & 0.100 & 0.288\\
Quasi-likelihood design & futility cutoff 0.8 & proof-of-concept cutoff & 0.99970 & 0.100 & 0.179\\
Randomization among listed doses & pause cutoff 0.10, posterior mean rule & margin & 0.054 & 0.100 & 0.275\\
\addlinespace\multicolumn{6}{@{}l}{\makebox[0pt][l]{\textit{200 patients, delay 0.25, enrollment paused}}}\\*
Fixed design & no trend test & margin & 0.029 & 0.100 & 0.410\\*
Fixed design with one interim analysis & one interim analysis, doses dropped below 0.10, no trend test & margin & 0.030 & 0.100 & 0.426\\
Fixed design with the LAGO final rule & equal allocation & confidence level & 0.688 & 0.100 & 0.397\\
LAGO design on stages of patients & three stages, no spread & confidence level & 0.666 & 0.100 & 0.477\\
Three-stage design & exploration scale 0.266 & margin & 0.042 & 0.100 & 0.472\\
Quasi-likelihood design & futility cutoff 0.8 & proof-of-concept cutoff & 0.99992 & 0.099 & 0.278\\
Randomization among listed doses & pause cutoff 0.30, posterior mean rule & margin & 0.015 & 0.099 & 0.397\\
\addlinespace\multicolumn{6}{@{}l}{\makebox[0pt][l]{\textit{200 patients, delay 0.50, enrollment paused}}}\\*
Fixed design & trend test at level 0.20 & margin & 0.037 & 0.100 & 0.384\\*
Fixed design with one interim analysis & one interim analysis, doses dropped below 0.10, trend test at level 0.20 & margin & 0.059 & 0.100 & 0.371\\
Fixed design with the LAGO final rule & equal allocation & confidence level & 0.711 & 0.100 & 0.375\\
LAGO design on stages of patients & three stages, no spread & confidence level & 0.819 & 0.100 & 0.450\\
Three-stage design & exploration scale 0.0665 & margin & 0.049 & 0.100 & 0.460\\
Quasi-likelihood design & futility cutoff 0.8 & proof-of-concept cutoff & 0.99996 & 0.096 & 0.282\\
Randomization among listed doses & pause cutoff 0.10, posterior mean rule & margin & 0.027 & 0.099 & 0.426\\
\addlinespace\multicolumn{6}{@{}l}{\makebox[0pt][l]{\textit{100 patients, delay 0.25, enrollment continues, limit on false selection 0.05}}}\\*
Fixed design & no trend test & margin & 0.089 & 0.050 & 0.185\\*
Fixed design with one interim analysis & one interim analysis, doses dropped below 0.10, trend test at level 0.20 & margin & 0.094 & 0.050 & 0.180\\
Fixed design with the LAGO final rule & equal allocation & confidence level & 0.893 & 0.050 & 0.175\\
LAGO design on stages of patients & two stages, no spread & confidence level & 0.834 & 0.050 & 0.225\\
Three-stage design & exploration scale 0.266 & margin & 0.090 & 0.050 & 0.224\\
Continual design & pseudo data weight 0.05, doses drawn before the first outcome & margin & 0.087 & 0.050 & 0.252\\
Correlated Beta design & kernel width 0.3, cost per unit of dose 0 & posterior probability & 0.829 & 0.050 & 0.213\\
Stochastic approximation design & 12 patients before the interval check, level 0.05, selection moved up & posterior probability (ours) & 0.886 & 0.048 & 0.130\\
Quasi-likelihood design & published constants & proof-of-concept cutoff & 0.99985 & 0.050 & 0.112\\
Randomization among listed doses & pause cutoff 0.05, posterior mean rule & margin & 0.085 & 0.048 & 0.181\\
\addlinespace\multicolumn{6}{@{}l}{\makebox[0pt][l]{\textit{100 patients, delay 0.25, enrollment continues, limit on false selection 0.20}}}\\*
Fixed design & no trend test & margin & 0.018 & 0.200 & 0.379\\*
Fixed design with one interim analysis & one interim analysis, doses dropped below 0.10, no trend test & margin & 0.017 & 0.200 & 0.360\\
Fixed design with the LAGO final rule & equal allocation & confidence level & 0.571 & 0.200 & 0.383\\
LAGO design on stages of patients & two stages, spread within stages & confidence level & 0.575 & 0.200 & 0.405\\
Three-stage design & cost per unit of dose 0.10 & margin & 0.012 & 0.200 & 0.353\\
Continual design & cost per unit of dose 0.10, doses drawn before the first outcome & margin & 0.018 & 0.200 & 0.377\\
Correlated Beta design & kernel width 0.3, cost per unit of dose 0.05 & posterior probability & 0.499 & 0.200 & 0.361\\
Stochastic approximation design & 9 patients before the interval check, level 0.10, selection moved up & posterior probability (ours) & 0.547 & 0.200 & 0.384\\
Quasi-likelihood design & futility cutoff 0.8 & proof-of-concept cutoff & 0.99216 & 0.200 & 0.289\\
Randomization among listed doses & pause cutoff 0.10, posterior probability rule & posterior probability & 0.559 & 0.200 & 0.326\\
\addlinespace\multicolumn{6}{@{}l}{\makebox[0pt][l]{\textit{200 patients, delay 0.25, enrollment continues, limit on false selection 0.05}}}\\*
Fixed design & trend test at level 0.20 & margin & 0.048 & 0.050 & 0.344\\*
Fixed design with one interim analysis & one interim analysis, doses dropped below 0.10, no trend test & margin & 0.050 & 0.050 & 0.315\\
Fixed design with the LAGO final rule & equal allocation & confidence level & 0.837 & 0.050 & 0.296\\
LAGO design on stages of patients & three stages, spread within stages & confidence level & 0.857 & 0.050 & 0.345\\
Three-stage design & exploration scale 0.0665 & margin & 0.042 & 0.050 & 0.392\\
Continual design & exploration scale 0.266 & margin & 0.049 & 0.050 & 0.365\\
Correlated Beta design & kernel width 0.3, cost per unit of dose 0 & posterior probability & 0.741 & 0.050 & 0.373\\
Stochastic approximation design & 9 patients before the interval check, level 0.10, selection moved up & posterior probability (ours) & 0.768 & 0.050 & 0.270\\
Quasi-likelihood design & futility cutoff 0.8 & proof-of-concept cutoff & 0.99998 & 0.045 & 0.193\\
Randomization among listed doses & pause cutoff 0.10, posterior mean rule & margin & 0.034 & 0.049 & 0.330\\
\addlinespace\multicolumn{6}{@{}l}{\makebox[0pt][l]{\textit{200 patients, delay 0.25, enrollment continues, limit on false selection 0.20}}}\\*
Fixed design & no trend test & margin & \ensuremath{-}0.003 & 0.200 & 0.449\\*
Fixed design with one interim analysis & one interim analysis, doses dropped below 0.10, no trend test & margin & \ensuremath{-}0.008 & 0.200 & 0.445\\
Fixed design with the LAGO final rule & equal allocation & confidence level & 0.442 & 0.200 & 0.480\\
LAGO design on stages of patients & two stages, spread within stages & confidence level & 0.432 & 0.200 & 0.522\\
Three-stage design & published constants & margin & \ensuremath{-}0.010 & 0.200 & 0.445\\
Continual design & published constants & margin & \ensuremath{-}0.006 & 0.200 & 0.446\\
Correlated Beta design & kernel width 0.2, cost per unit of dose 0.05 & posterior probability & 0.459 & 0.200 & 0.485\\
Stochastic approximation design & 12 patients before the interval check, level 0.05, selection moved up & posterior probability (ours) & 0.333 & 0.200 & 0.489\\
Quasi-likelihood design & published constants & proof-of-concept cutoff & 0.000 & 0.180 & 0.424\\
Randomization among listed doses & pause cutoff 0.10, posterior mean rule & margin & \ensuremath{-}0.012 & 0.200 & 0.407\\
\addlinespace\multicolumn{6}{@{}l}{\makebox[0pt][l]{\textit{100 patients, delay 0.50, enrollment continues, toxicity seen at a quarter of the response delay}}}\\*
Fixed design & no trend test & margin & 0.056 & 0.100 & 0.311\\*
Fixed design with one interim analysis & one interim analysis, doses dropped below 0.10, no trend test & margin & 0.061 & 0.100 & 0.290\\
Fixed design with the LAGO final rule & equal allocation & confidence level & 0.794 & 0.100 & 0.276\\
LAGO design on stages of patients & three stages, spread within stages & confidence level & 0.797 & 0.100 & 0.308\\
Three-stage design & pseudo data weight (0.05, 0.005) & margin & 0.074 & 0.100 & 0.269\\
Continual design & pseudo data weight 0.05 & margin & 0.061 & 0.100 & 0.322\\
Correlated Beta design & kernel width 0.3, cost per unit of dose 0 & posterior probability & 0.693 & 0.100 & 0.289\\
Stochastic approximation design & 12 patients before the interval check, level 0.05, selection moved up & posterior probability (ours) & 0.717 & 0.100 & 0.264\\
Quasi-likelihood design & published constants & proof-of-concept cutoff & 0.99919 & 0.100 & 0.187\\
Randomization among listed doses & pause cutoff 0.20, posterior mean rule & margin & 0.058 & 0.096 & 0.242\\
\addlinespace\multicolumn{6}{@{}l}{\makebox[0pt][l]{\textit{200 patients, delay 0.50, enrollment continues, toxicity seen at a quarter of the response delay}}}\\*
Fixed design & trend test at level 0.30 & margin & 0.025 & 0.100 & 0.429\\*
Fixed design with one interim analysis & one interim analysis, doses dropped below 0.10, trend test at level 0.30 & margin & 0.027 & 0.100 & 0.411\\
Fixed design with the LAGO final rule & equal allocation & confidence level & 0.662 & 0.100 & 0.426\\
LAGO design on stages of patients & two stages, spread within stages & confidence level & 0.650 & 0.100 & 0.451\\
Three-stage design & pseudo data weight (0.05, 0.005) & margin & 0.021 & 0.100 & 0.450\\
Continual design & published constants & margin & 0.024 & 0.100 & 0.444\\
Correlated Beta design & kernel width 0.3, cost per unit of dose 0 & posterior probability & 0.513 & 0.100 & 0.428\\
Stochastic approximation design & 12 patients before the interval check, level 0.05, selection moved up & posterior probability (ours) & 0.636 & 0.100 & 0.367\\
Quasi-likelihood design & futility cutoff 0.8 & proof-of-concept cutoff & 0.99989 & 0.100 & 0.273\\
Randomization among listed doses & pause cutoff 0.30, posterior probability rule & posterior probability & 0.596 & 0.099 & 0.368\\
\addlinespace\multicolumn{6}{@{}l}{\makebox[0pt][l]{\textit{100 patients, delay 0.25, enrollment continues, 10 dose levels}}}\\*
Fixed design & no trend test & margin & 0.061 & 0.100 & 0.259\\*
Fixed design with one interim analysis & one interim analysis, doses dropped below 0.10, trend test at level 0.30 & margin & 0.050 & 0.100 & 0.252\\
Fixed design with the LAGO final rule & equal allocation & confidence level & 0.794 & 0.100 & 0.264\\
LAGO design on stages of patients & two stages, spread within stages & confidence level & 0.782 & 0.100 & 0.299\\
Three-stage design & exploration scale 0.266 & margin & 0.060 & 0.100 & 0.263\\
Continual design & pseudo data weight 0.05 & margin & 0.056 & 0.100 & 0.309\\
Correlated Beta design & kernel width 0.2, cost per unit of dose 0 & posterior probability & 0.776 & 0.100 & 0.258\\
Stochastic approximation design & 9 patients before the interval check, level 0.10, selection moved up & posterior probability (ours) & 0.788 & 0.099 & 0.171\\
Quasi-likelihood design & published constants & proof-of-concept cutoff & 0.99978 & 0.099 & 0.125\\
Randomization among listed doses & pause cutoff 0.20, posterior mean rule & margin & 0.056 & 0.099 & 0.221\\
\addlinespace\multicolumn{6}{@{}l}{\makebox[0pt][l]{\textit{\textbf{Trials of two drugs}}}}\\*
\addlinespace\multicolumn{6}{@{}l}{\makebox[0pt][l]{\textit{100 patients, limit on false selection 0.10}}}\\*
Fixed 3 by 3 factorial & equal allocation, margin 0 & confidence level & 0.793 & 0.100 & 0.344\\*
Fixed 5 by 5 factorial & equal allocation, margin 0 & confidence level & 0.840 & 0.100 & 0.336\\
LAGO design on stages of patients & two stages, spread, first stage at the corners & confidence level & 0.661 & 0.100 & 0.353\\
Design of Jim\'enez and Tighiouart & published constants, posterior probability of response & posterior probability & 0.798 & 0.100 & 0.351\\
Design of Willard et al. & growth of the dose region 0.25, probability of safety 0.9 & margin & 0.034 & 0.101 & 0.342\\
\addlinespace\multicolumn{6}{@{}l}{\makebox[0pt][l]{\textit{100 patients, limit on false selection 0.05}}}\\*
Fixed 3 by 3 factorial & equal allocation, margin 0 & confidence level & 0.891 & 0.050 & 0.235\\*
Fixed 5 by 5 factorial & equal allocation, margin 0 & confidence level & 0.905 & 0.050 & 0.262\\
LAGO design on stages of patients & two stages, no spread, first stage at the corners & confidence level & 0.768 & 0.051 & 0.309\\
Design of Jim\'enez and Tighiouart & published constants, posterior probability of response & posterior probability & 0.884 & 0.050 & 0.302\\
Design of Willard et al. & constant prior mean, probability of safety 0.8 & margin & 0.046 & 0.051 & 0.282\\
\addlinespace\multicolumn{6}{@{}l}{\makebox[0pt][l]{\textit{100 patients, limit on false selection 0.20}}}\\*
Fixed 3 by 3 factorial & equal allocation, margin 0.05 & confidence level & 0.639 & 0.200 & 0.390\\*
Fixed 5 by 5 factorial & equal allocation, margin 0 & confidence level & 0.720 & 0.200 & 0.387\\
LAGO design on stages of patients & two stages, no spread, first stage at the corners & confidence level & 0.516 & 0.200 & 0.380\\
Design of Jim\'enez and Tighiouart & a quarter of the patients in the first stage, posterior mean response & margin & 0.046 & 0.201 & 0.426\\
Design of Willard et al. & growth of the dose region 0.25, probability of safety 0.7 & margin & 0.011 & 0.201 & 0.425\\
\addlinespace\multicolumn{6}{@{}l}{\makebox[0pt][l]{\textit{200 patients, limit on false selection 0.10}}}\\*
Fixed 3 by 3 factorial & equal allocation, margin 0 & confidence level & 0.695 & 0.100 & 0.410\\*
Fixed 5 by 5 factorial & equal allocation, margin 0 & confidence level & 0.630 & 0.100 & 0.417\\
LAGO design on stages of patients & two stages, no spread, first stage at the corners & confidence level & 0.419 & 0.100 & 0.454\\
Design of Jim\'enez and Tighiouart & published constants, posterior probability of response & posterior probability & 0.764 & 0.100 & 0.501\\
Design of Willard et al. & constant prior mean, probability of safety 0.9 & margin & \ensuremath{-}0.005 & 0.101 & 0.455\\
\addlinespace\multicolumn{6}{@{}l}{\makebox[0pt][l]{\textit{200 patients, limit on false selection 0.05}}}\\*
Fixed 3 by 3 factorial & equal allocation, margin 0 & confidence level & 0.827 & 0.050 & 0.344\\*
Fixed 5 by 5 factorial & equal allocation, margin 0 & confidence level & 0.764 & 0.050 & 0.417\\
LAGO design on stages of patients & two stages, spread, first stage at the corners & confidence level & 0.577 & 0.050 & 0.452\\
Design of Jim\'enez and Tighiouart & published constants, posterior probability of response & posterior probability & 0.870 & 0.050 & 0.417\\
Design of Willard et al. & growth of the dose region 0.25, probability of safety 0.95 & margin & 0.024 & 0.051 & 0.403\\
\addlinespace\multicolumn{6}{@{}l}{\makebox[0pt][l]{\textit{200 patients, limit on false selection 0.20}}}\\*
Fixed 3 by 3 factorial & equal allocation, margin 0 & confidence level & 0.500 & 0.198 & 0.448\\*
Fixed 5 by 5 factorial & equal allocation, margin 0.05 & confidence level & 0.500 & 0.070 & 0.414\\
LAGO design on stages of patients & two stages, no spread, first stage at the corners & confidence level & 0.293 & 0.200 & 0.434\\
Design of Jim\'enez and Tighiouart & published constants, posterior mean response & margin & 0.029 & 0.201 & 0.538\\
Design of Willard et al. & growth of the dose region 0.25, probability of safety 0.7 & margin & \ensuremath{-}0.004 & 0.201 & 0.493\\
\addlinespace\multicolumn{6}{@{}l}{\makebox[0pt][l]{\textit{\textbf{Center trials}}}}\\*
\addlinespace\multicolumn{6}{@{}l}{\makebox[0pt][l]{\textit{24 + 8 centers, intracluster correlation 0.02}}}\\*
Fixed factorial design & no stage term & margin & 0.019 & 0.100 & 0.469\\*
Fixed factorial with the LAGO final rule & variance CR2 by center, no stage term & confidence level & 0.735 & 0.100 & 0.472\\
Factorial screening, then roll-out & first-stage margin 0.05, no stage term & margin & 0.015 & 0.100 & 0.585\\
LAGO design with three stages & variance model based, no stage term & confidence level & 0.888 & 0.100 & 0.495\\
LAGO design with two stages & variance model based, no stage term & confidence level & 0.948 & 0.100 & 0.474\\
\addlinespace\multicolumn{6}{@{}l}{\makebox[0pt][l]{\textit{24 + 8 centers, intracluster correlation 0.10}}}\\*
Fixed factorial design & no stage term & margin & 0.063 & 0.100 & 0.194\\*
Fixed factorial with the LAGO final rule & variance model based, no stage term & confidence level & 0.9984 & 0.100 & 0.239\\
Factorial screening, then roll-out & first-stage margin 0.075, no stage term & margin & 0.059 & 0.100 & 0.194\\
LAGO design with three stages & variance CR2 by center, no stage term & confidence level & 0.897 & 0.100 & 0.205\\
LAGO design with two stages & variance CR2 by center, no stage term & confidence level & 0.903 & 0.100 & 0.203\\
Fixed package & none & margin & 0.000 & 0.002 & 0.000\\
Randomization among listed packages & pause cutoff 0.05 & posterior probability (ours) & 0.905 & 0.100 & 0.011\\
Randomization among a second list of packages & pause cutoff 0.05 & posterior probability (ours) & 0.870 & 0.100 & 0.007\\
\addlinespace\multicolumn{6}{@{}l}{\makebox[0pt][l]{\textit{24 + 8 centers, intracluster correlation 0.362}}}\\*
Fixed factorial design & stage term & margin & 0.166 & 0.100 & 0.071\\*
Fixed factorial with the LAGO final rule & variance CR2 by center, no stage term & confidence level & 0.916 & 0.100 & 0.103\\
Factorial screening, then roll-out & first-stage margin 0.05, no stage term & margin & 0.160 & 0.100 & 0.049\\
LAGO design with three stages & variance CR2 by center, no stage term & confidence level & 0.940 & 0.100 & 0.052\\
LAGO design with two stages & variance CR2 by center, stage term, bound for the first stage & confidence level & 0.950 & 0.100 & 0.042\\
\addlinespace\multicolumn{6}{@{}l}{\makebox[0pt][l]{\textit{48 + 16 centers, intracluster correlation 0.02}}}\\*
Fixed factorial design & no stage term & margin & 0.006 & 0.100 & 0.577\\*
Fixed factorial with the LAGO final rule & variance CR2 by center, no stage term & confidence level & 0.603 & 0.100 & 0.510\\
Factorial screening, then roll-out & first-stage margin 0, no stage term & margin & 0.001 & 0.100 & 0.615\\
LAGO design with three stages & variance model based, no stage term & confidence level & 0.775 & 0.100 & 0.603\\
LAGO design with two stages & variance model based, no stage term & confidence level & 0.897 & 0.100 & 0.613\\
\addlinespace\multicolumn{6}{@{}l}{\makebox[0pt][l]{\textit{48 + 16 centers, intracluster correlation 0.10}}}\\*
Fixed factorial design & no stage term & margin & 0.036 & 0.100 & 0.362\\*
Fixed factorial with the LAGO final rule & variance CR2 by center, no stage term & confidence level & 0.794 & 0.100 & 0.375\\
Factorial screening, then roll-out & first-stage margin 0.075, no stage term & margin & 0.028 & 0.100 & 0.453\\
LAGO design with three stages & variance model based, no stage term & confidence level & 0.9986 & 0.100 & 0.354\\
LAGO design with two stages & variance model based, no stage term & confidence level & 0.9993 & 0.100 & 0.345\\
\addlinespace\multicolumn{6}{@{}l}{\makebox[0pt][l]{\textit{48 + 16 centers, intracluster correlation 0.362}}}\\*
Fixed factorial design & no stage term & margin & 0.089 & 0.100 & 0.126\\*
Fixed factorial with the LAGO final rule & variance CR2 by center, no stage term & confidence level & 0.886 & 0.100 & 0.149\\
Factorial screening, then roll-out & first-stage margin 0.075, no stage term & margin & 0.084 & 0.100 & 0.111\\
LAGO design with three stages & variance CR2 by center, no stage term & confidence level & 0.901 & 0.100 & 0.138\\*
LAGO design with two stages & variance CR2 by center, no stage term & confidence level & 0.913 & 0.100 & 0.121\\
\end{longtable}
\par\noindent{\scriptsize Learning setting gives the constants that change how patients or centers are allocated, followed by the constants that change only the final selection. In each kind of trial of one or two drugs, only settings with a mean proportion of patients on unsafe doses or pairs of at most 0.20 on the tuning curves were considered. Among them, the chosen setting is the one with the highest correct selection on these curves. For the center trials, stage term says that the outcome model of the chosen setting has a term for each stage, and for a design whose final rule uses a confidence bound, the table then also gives the stage for which the bound is computed. Cutoff names the constant of the final selection rule that was tuned, and the column headed Value gives its value. Depending on the design, the cutoff is a margin added to the goal for the fitted response or outcome probability, the confidence level of a one-sided lower bound, a posterior probability or a cutoff for proof of concept (Section~\ref{sec:S_tuning}). The selection thresholds of the correlated Beta design, the stochastic approximation design and randomization among listed doses or packages were added by us (Section~\ref{sec:S_sim-designs}). The cutoff was set so that the largest false selection over the tuning scenarios without a correct dose, pair or package equals the limit. The limit is 0.10 unless the row heading gives another, and every center trial in this table is at the limit 0.10. When no cutoff gives the limit exactly, this false selection comes as close below the limit as the steps of the cutoff allow. Tuning false gives this largest false selection. Tuning correct gives the mean correct selection over the 1,000 random tuning curves, surfaces or center curves with a goal. The tuning curves are not the curves on which results are reported. With 200 patients, the design of Jim\'enez and Tighiouart was tuned with the larger final computation of Section~\ref{sec:S_further-two}, and with 100 patients with that of Section~\ref{sec:S_impl-two}. For the three-stage and continual designs, the setting called published constants has the constants of the authors' code and a cost per unit of dose of 0.05, which is ours, and a setting that names one constant keeps the other values of this setting. The words ``doses drawn before the first outcome'' mark the second of the two rules of the continual design for the patients enrolled before the first observed outcome (Section~\ref{sec:S_impl}).\par}
\endgroup

\section{Results in full}\label{sec:S_results}

The results below complete Section~\ref{sec:results} of the main text.
Every design was tuned as in Section~\ref{sec:S_tuning}, at the limit 0.10 unless stated otherwise.
The operating characteristics and the recommendation rule are defined in Section~\ref{sec:methods-sim} of the main text.
A design is eligible when its largest false selection in the scenarios without a goal that were not used for tuning is at most the limit plus 0.03.
In the drug trials, its mean proportion of patients on unsafe doses or pairs over the random curves or surfaces must also be at most 0.20.
With paused enrollment, its mean duration must also be at most 1.5 times that of the fixed design.
The first step of the recommendation gives the best design, which is the eligible design with the highest correct selection, and every eligible design whose paired 95\% interval for the difference in correct selection from the best design lies above $-$0.03.
The second step keeps only the adaptive designs that are better, that is, whose simultaneous 95\% interval for the difference in correct selection, widened by the variance between tunings, lies above 0 against every eligible fixed design (Section~\ref{sec:S_further-rec}).
Each difference between two designs is paired, computed before rounding, and given with its Monte Carlo standard error (MCSE) or 95\% interval.

\subsection{One drug}\label{sec:S_results-one}

In the planned trial, the mean number of dose decisions was at most two for the LAGO design on stages of patients and the three-stage and quasi-likelihood designs, 4.9 for randomization among listed doses and 25.5 to 78.5 for the other three designs (Table~\ref{tab:supp_v3_one}).
In the trials of one drug, Scenarios 0, 6 and 7 have no correct dose and were not used for tuning.
At limit 0.10, the largest false selection over these scenarios ranged from 0.021 to 0.089 among the eligible designs.
At this limit, the largest false selection of the LAGO design on stages of patients over these scenarios was at most 0.074 in every kind of trial.
Over all 23 kinds of trial, the median of this largest value divided by the limit was 0.38 for this LAGO design, against 0.41 for the fixed design.
The LAGO design on stages of patients was eligible and selected a correct dose more often than the fixed design in 20 kinds of trial (Table~\ref{tab:supp_v3_one}).
In seven of them, its largest false selection in these scenarios was higher than that of the fixed design.
On the random curves without a goal dose, at the limit 0.10 and with continued enrollment, its false selection was also higher than that of the fixed design with 300 patients and, when the outcome was delayed, with 60 and with 200 patients.
With 200 patients, it was 0.038 against 0.031 at delay 0.25 and 0.041 against 0.025 at delay 0.50.
With 300 patients, it was 0.046 to 0.058, against 0.028 to 0.037 for the fixed design.
The limit on false selection holds in the tuning scenarios, not on every dose-response curve without a goal dose.

The quasi-likelihood design met the limit on false selection in every kind of trial (Section~\ref{sec:S_tuning}).
It selected a correct dose less often than the fixed design in all 23 kinds of trial, by 0.036 to 0.151, and each paired 95\% interval lay below 0.

With 200 and 300 patients, correct selection of the stochastic approximation design was higher with a delay of 0.25 than with no delay or a delay of 0.50.
With 200 patients, it was 0.349, 0.393 and 0.351 at delays 0, 0.25 and 0.50.
The tuning curves, which are drawn separately from the curves for reporting, gave the same order, with 0.373 and 0.388 at the first two delays.
This order of the three delays is therefore unlikely to come from Monte Carlo error, but our outputs do not show its cause.

Under paused enrollment with delay 0.50 and 100 patients, the fixed design with one interim analysis selected a correct dose less often than the fixed design, by 0.063 (MCSE 0.010).
The reason is that it more often selected a dose that was too high or unsafe, in 0.228 of the trials against 0.143 for the fixed design.
With 200 patients, it selected a correct dose more often than the fixed design, by 0.018 (95\% interval \ensuremath{-}0.005 to 0.041).
Its trials, however, lasted on average 188 weeks, against 148 weeks for the fixed design.
With paused enrollment and delay 0.50, the LAGO design on stages of patients was not eligible, because its mean duration was more than 1.5 times that of the fixed design.
The tuning does not consider the duration, and it chose three stages in both kinds of trial with this delay.
After results had been seen, we also ran, in each of them, the setting with two stages that had the highest correct selection on the tuning curves, and its mean duration was 1.3 times that of the fixed design.
The difference of this version from the fixed design was \ensuremath{+}0.017 (0.012) with 100 patients and \ensuremath{+}0.028 (0.013) with 200 patients.
Its Bonferroni interval included 0 against the fixed design in both kinds of trial, so this version was not better either.
With delay 0.50, continued enrollment and 100, 200 or 300 patients, the fixed design with one interim analysis had the same results as the fixed design.
Its difference in correct selection from the fixed design was 0.000 at each of these sizes.
A likely reason is that, with this delay, the first outcomes become due only at the time of the interim analysis.

We also applied, without new tuning, the constants tuned at the planned trial of one drug, with 100 patients and delay 0.25, in the kinds of trial listed in Section~\ref{sec:S_tuning}.
Table~\ref{tab:supp_v3_one} gives these results for every design in the two columns before the last.
With 200 and 300 patients, the LAGO design on stages of patients selected a correct dose 0.083 to 0.186 less often with these constants than with constants tuned anew.
Without delay and with both designs using these constants, its difference in correct selection from the fixed design was \ensuremath{+}0.091 with 200 patients and \ensuremath{+}0.130 with 300 patients (MCSE at most 0.015).
With constants tuned anew, these differences were \ensuremath{+}0.058 and \ensuremath{+}0.067.
With delay 0.50, longer than in the planned trial, its differences from the fixed design were \ensuremath{-}0.018, \ensuremath{-}0.009 and \ensuremath{+}0.007 with 60, 100 and 200 patients, against \ensuremath{+}0.047, \ensuremath{+}0.033 and \ensuremath{+}0.054 with constants tuned anew.
With 300 patients and this delay, the difference was \ensuremath{+}0.031, against \ensuremath{+}0.062 with constants tuned anew.

\begingroup\scriptsize\setlength{\tabcolsep}{5pt}
\begin{longtable}{@{}>{\raggedright\arraybackslash}p{2.6cm}rrrrrrrrr@{}}
\caption{Trials of one drug: results of every design in every kind of trial}\label{tab:supp_v3_one}\\
\toprule
Design & \shortstack{Correct\\selection\\(MCSE)} & \shortstack{Scenario\\mean} & \shortstack{False,\\not used\\to tune} & \shortstack{Unsafe\\share} & \shortstack{Dose\\decisions} & \shortstack{Weeks} & \shortstack{Constants\\of planned\\trial:\\correct} & \shortstack{Constants\\of planned\\trial:\\false} & \shortstack{Eligible} \\
\midrule
\endfirsthead
\multicolumn{10}{@{}l}{\textit{(continued)}}\\
\toprule
Design & \shortstack{Correct\\selection\\(MCSE)} & \shortstack{Scenario\\mean} & \shortstack{False,\\not used\\to tune} & \shortstack{Unsafe\\share} & \shortstack{Dose\\decisions} & \shortstack{Weeks} & \shortstack{Constants\\of planned\\trial:\\correct} & \shortstack{Constants\\of planned\\trial:\\false} & \shortstack{Eligible} \\
\midrule
\endhead
\midrule\multicolumn{10}{r@{}}{\textit{(continued on the next page)}}\\
\endfoot
\bottomrule
\endlastfoot
\addlinespace\multicolumn{10}{@{}l}{\makebox[0pt][l]{\textit{60 patients, delay 0, enrollment continues}}}\\*
Fixed design & 0.228 (0.010) & 0.207 & 0.063 & 0.074 & 0.0 & 29 & 0.255 & 0.085 & yes\\*
Fixed design with one interim analysis & 0.238 (0.010) & 0.229 & 0.073 & 0.077 & 1.0 & 28 & 0.263 & 0.092 & yes\\
Fixed design with the LAGO final rule & 0.210 (0.010) & 0.192 & 0.055 & 0.074 & 0.0 & 29 & -- & -- & yes\\
LAGO design on stages of patients & 0.258 (0.010) & 0.292 & 0.066 & 0.020 & 2.0 & 29 & 0.283 & 0.076 & yes\\
Three-stage design & 0.254 (0.010) & 0.276 & 0.079 & 0.035 & 1.9 & 29 & 0.287 & 0.101 & yes\\
Continual design & 0.216 (0.010) & 0.237 & 0.048 & 0.071 & 46.5 & 29 & 0.272 & 0.094 & yes\\
Correlated Beta design & 0.242 (0.010) & 0.249 & 0.051 & 0.070 & 14.7 & 29 & 0.262 & 0.062 & yes\\
\end{longtable}
\par\noindent{\scriptsize Correct selection is the proportion of trials that selected a correct dose, where one trial was run on each random dose-response curve with a goal. The Monte Carlo standard error (MCSE) of correct selection is given in parentheses. Scenario mean is the mean correct selection over Scenarios 1 to 5 and 8, the fixed curves of Table~\ref{tab:S_scenarios_full}. The next column gives the largest false selection over Scenarios 0, 6 and 7, which have no correct dose and were not used for tuning. Unsafe share is the mean proportion of patients not on placebo who were given a dose with true toxicity probability above 0.30, over the random curves. Dose decisions is the mean number of decisions on doses during a trial. Weeks is the mean trial duration. The planned trial is the trial with 100 patients, delay 0.25, continued enrollment and the limit 0.10. The two columns before the last give correct selection and the largest false selection when the design keeps the constants tuned at the planned trial instead of being tuned anew (Section~\ref{sec:S_tuning}). In the planned trial itself, these two columns equal the columns of correct selection and of false selection not used to tune. Eligibility is decided by the conditions of Section~\ref{sec:methods-sim}, with the constants tuned anew. A dash means that the design was not run with these constants.\par}
\endgroup

\subsection{Two drugs}\label{sec:S_results-two}

An adaptive design was better than every eligible fixed design in three of the six kinds of trial of two drugs, and it is recommended in the same three kinds.
The design of Jim\'enez and Tighiouart was better with 100 patients at the limit 0.05 and with 200 patients at the limit 0.10, and the design of Willard et al.\ was better with 200 patients at the limit 0.20.
In the other three kinds of trial, a fixed factorial is recommended.
Table~\ref{tab:supp_two_int} gives the interval of every difference, and Section~\ref{sec:S_further-two} describes how the intervals were computed.

With 100 patients at the limit 0.05, the result is narrow.
The correct selection of the design of Jim\'enez and Tighiouart was higher than that of the fixed 5 by 5 factorial by 0.043, and the interval for this difference was 0.0025 to 0.084.
With the larger final computation of this design, the interval against the fixed 5 by 5 factorial included 0 (Section~\ref{sec:S_further-two}).
With 200 patients at the limit 0.10, the interval of this design against the fixed 3 by 3 factorial was 0.012 to 0.111.
The fixed 5 by 5 factorial was not eligible in this kind of trial, so the rule does not compare the design with it.
The interval against the fixed 5 by 5 factorial was \ensuremath{-}0.0016 to 0.104, which includes 0.
With 200 patients at the limit 0.20, the interval of the design of Willard et al.\ was 0.026 to 0.091 against the fixed 3 by 3 factorial and 0.051 to 0.121 against the fixed 5 by 5 factorial.

The LAGO design on stages of patients was eligible in one of the six kinds of trial, the one with 100 patients at the limit 0.05, and it was not better there.
Its interval was 0.014 to 0.120 against the fixed 3 by 3 factorial and \ensuremath{-}0.019 to 0.107 against the fixed 5 by 5 factorial.
With 200 patients at the limit 0.05, the interval of the design of Willard et al.\ lay above 0 against the fixed 3 by 3 factorial but not against the fixed 5 by 5 factorial, so this design was not better there either.

Our rule that at least three patients must have an observed outcome at the selected pair affects which design is recommended (Table~\ref{tab:supp_two_nomin}).
Without this rule, the design of Willard et al.\ would be recommended in three kinds of trial.
Two of them are the kinds of trial in which the design of Jim\'enez and Tighiouart is recommended with this rule, and the third is the trial with 200 patients at the limit 0.20.
The other three kinds of trial would keep the same fixed factorial, and the LAGO design on stages of patients would not be eligible in any kind of trial.

In the kinds of trial in which it was better, the design of Jim\'enez and Tighiouart made a mean of 26.0 dose decisions with 100 patients and 53.0 with 200 patients, and the design of Willard et al.\ made a mean of 53.0 with 200 patients.
In a numbered scenario, the design of Jim\'enez and Tighiouart put up to 0.138 of patients on unsafe pairs with 100 patients and up to 0.205 with 200 patients, and the design of Willard et al.\ put up to 0.315 of patients on unsafe pairs.
In the trials of two drugs, Scenarios 6 and 10 have no correct pair and were not used for tuning.
False selection was more than two Monte Carlo standard errors above the limit in 24 of the 60 combinations of design, kind of trial and one of these two scenarios (Section~\ref{sec:S_limits}).
With 200 patients, the largest false selection of the LAGO design on stages of patients in these scenarios was 0.163 at limit 0.10 and 0.291 at limit 0.20.
This LAGO design was not eligible in five of the six kinds of trial of two drugs.
Of the 30 verdicts on eligibility of the designs of Table~\ref{tab:v3_two_centers} of the main text, one per design and kind of trial, 12 depend on a false selection within two MCSE of the bound for eligibility, the limit plus 0.03. With 200 patients at the limit 0.10, the false selections of the design of \citet{jimenez2022combining} and of the fixed 5 by 5 factorial are estimated from 8{,}000 trials (Section~\ref{sec:S_further-two}).
If one of these 12 verdicts were reversed, another design would be recommended in four kinds of trial: with 100 patients at the limit 0.20, and with 200 patients at each of the three limits.
With 200 patients at the limit 0.10, the design of \citet{jimenez2022combining} was eligible with a largest false selection of 0.128 (MCSE 0.004) against the bound 0.13. Had this design not been eligible, the fixed 3 by 3 factorial would have been recommended.
With 200 patients at the limit 0.20, its largest false selection in these scenarios was 0.237 (MCSE 0.010), just above the bound, so the design of \citet{willard2026bayesian} became the best design.

With 200 patients at limit 0.20, both fixed factorials were tuned to the loosest value of their cutoff.
Even so, the largest false selection of the fixed 3 by 3 factorial on the tuning scenarios without a goal pair was 0.198.
That of the chosen setting of the fixed 5 by 5 factorial was 0.070, so this design was compared at a lower false selection than the other designs.
With 100 patients, the difference in correct selection between each adaptive design and the fixed 3 by 3 factorial is larger at limit 0.05 than at limit 0.10.
The reason is that the stricter limit lowers the correct selection of the fixed 3 by 3 factorial more than that of any adaptive design.
With 200 patients, the same holds for the LAGO design on stages of patients and the design of Willard et al., but not for the design of Jim\'enez and Tighiouart, whose difference is \ensuremath{+}0.058 at limit 0.05 and \ensuremath{+}0.062 at limit 0.10.
With 100 patients, the correct selection of the fixed 3 by 3 factorial was 0.343 at limit 0.10 and 0.250 at limit 0.05.

We also applied the constants tuned for 100 patients at limit 0.10 to trials of 200 patients at the same limit.
With these constants, the design of Jim\'enez and Tighiouart selected a correct pair more often than the fixed 3 by 3 factorial, by 0.092 (MCSE 0.013).
With these constants rather than constants tuned for 200 patients, its correct selection was lower by 0.011 (MCSE 0.005), and that of the fixed 3 by 3 factorial was lower by 0.042 (MCSE 0.007).

\begingroup\scriptsize\setlength{\tabcolsep}{5pt}
\begin{longtable}{@{}>{\raggedright\arraybackslash}p{2.6cm}rrrrrrrrr@{}}
\caption{Trials of two drugs: results of every design in every kind of trial}\label{tab:supp_v3_two}\\
\toprule
Design & \shortstack{Correct\\selection\\(MCSE)} & \shortstack{Scenario\\mean} & \shortstack{False,\\not used\\to tune} & \shortstack{Unsafe\\share} & \shortstack{Dose\\decisions} & Weeks & \shortstack{Constants\\of planned\\trial:\\correct} & \shortstack{Constants\\of planned\\trial:\\false} & Eligible \\
\midrule
\endfirsthead
\multicolumn{10}{@{}l}{\textit{(continued)}}\\
\toprule
Design & \shortstack{Correct\\selection\\(MCSE)} & \shortstack{Scenario\\mean} & \shortstack{False,\\not used\\to tune} & \shortstack{Unsafe\\share} & \shortstack{Dose\\decisions} & Weeks & \shortstack{Constants\\of planned\\trial:\\correct} & \shortstack{Constants\\of planned\\trial:\\false} & Eligible \\
\midrule
\endhead
\midrule\multicolumn{10}{r@{}}{\textit{(continued on the next page)}}\\
\endfoot
\bottomrule
\endlastfoot
\addlinespace\multicolumn{10}{@{}l}{\makebox[0pt][l]{\textit{100 patients, limit on false selection 0.10}}}\\*
Fixed 3 by 3 factorial & 0.343 (0.010) & 0.280 & 0.116 & 0.079 & 0.0 & 61 & 0.343 & 0.116 & yes\\*
Fixed 5 by 5 factorial & 0.341 (0.010) & 0.306 & 0.105 & 0.092 & 0.0 & 62 & 0.341 & 0.105 & yes\\
LAGO design on stages of patients & 0.353 (0.011) & 0.294 & 0.138 & 0.034 & 1.0 & 61 & 0.353 & 0.138 & no\\
Design of Jim\'enez and Tighiouart & 0.356 (0.011) & 0.322 & 0.121 & 0.038 & 26.0 & 62 & 0.356 & 0.121 & yes\\
Design of Willard et al. & 0.360 (0.011) & 0.314 & 0.112 & 0.093 & 26.0 & 62 & 0.360 & 0.112 & yes\\
\addlinespace\multicolumn{10}{@{}l}{\makebox[0pt][l]{\textit{100 patients, limit on false selection 0.05}}}\\*
Fixed 3 by 3 factorial & 0.250 (0.010) & 0.219 & 0.053 & 0.079 & 0.0 & 61 & -- & -- & yes\\
\end{longtable}
\par\noindent{\scriptsize Correct selection is the proportion of trials that selected a correct pair, where one trial was run on each random dose-response surface with a goal pair. The Monte Carlo standard error (MCSE) of correct selection is given in parentheses. Scenario mean is the mean correct selection over Scenarios 1 to 5 of Table~\ref{tab:S_scenarios_full} and Scenarios 7 to 9 of Table~\ref{tab:scenarios} of the main text, which have a goal pair. The next column gives the largest false selection over Scenarios 0, 6 and 10, which have no correct pair and were not used for tuning. Scenario 0 never gave the largest value, so this is also the largest over Scenarios 6 and 10, which the eligibility rule uses. With 200 patients at the limit 0.10, this value comes from 8{,}000 trials of each scenario for the design of Jim\'enez and Tighiouart and for the fixed 5 by 5 factorial, and every other value comes from 2,000 trials of each scenario. Unsafe share is the mean proportion of patients given an unsafe pair, over the random surfaces. Dose decisions is the mean number of decisions on dose pairs during a trial. Weeks is the mean trial duration. The two columns before the last give correct selection and the largest false selection when the design keeps the constants tuned for 100 patients at the limit 0.10, instead of being tuned anew (Section~\ref{sec:S_tuning}). With 100 patients at the limit 0.10, these two columns equal the columns of correct selection and of false selection in the scenarios not used to tune. Eligibility is decided by the rule of Section~\ref{sec:methods-sim}, with the constants tuned anew. A dash means that the design was not run with these constants. With 200 patients, the design of Jim\'enez and Tighiouart uses the larger final computation of Section~\ref{sec:S_further-two}, and with 100 patients it uses that of Section~\ref{sec:S_impl-two}.\par}
\endgroup

\subsection{Centers}\label{sec:S_results-centers}

In the center trials at limit 0.10, an adaptive design was better than the fixed designs in two of the six kinds of trial.
Factorial screening, then roll-out, changes the package once, after the first stage, so we count it among the adaptive designs in these comparisons, although it is one of the standard designs for centers.
It was better in both kinds of trial, the main center trial at intracluster correlation 0.02 and the larger center trial at 0.10.
Its correct selection was higher than that of the fixed factorial design by 0.131 (MCSE 0.009) in the first and by 0.102 (MCSE 0.009) in the second, and it is recommended in both.
The LAGO design with three stages was better in one kind of trial, the main center trial at 0.02, by 0.038 (MCSE 0.010).
It is not recommended there, because its correct selection was more than 0.03 below that of factorial screening, then roll-out.
The LAGO design with two stages was better in no kind of center trial, and no LAGO design is recommended in any kind of center trial at any of the three limits.
These results hold for trials in which the outcome does not drift over the stages, and Section~\ref{sec:S_further-ctrrule} gives the results with a drift.
False selection in the scenarios without a goal that were not used for tuning was at most 0.037 at limit 0.10.
Shortfall is the proportion of simulated trials, on curves with a goal package, in which the selected package has a true outcome probability below 0.60.
In the center trials, the first step of the recommendation gives a design only if its shortfall is also at most 0.05 above that of the fixed factorial.
In the larger center trial, with 48 intervention and 16 control centers, at intracluster correlation 0.02, correct selection of every design was lowest at the loosest limit, while shortfall rose with the limit.
In this trial, the LAGO design with three stages selected a correct package in 0.654, 0.593 and 0.477 of the trials at limits 0.05, 0.10 and 0.20.
The shortfall of this LAGO design at these limits was 0.167, 0.319 and 0.472.
In this trial, the strictest limit, 0.05, gave the highest correct selection, the lowest shortfall and the lowest false selection of the three limits.
With a less strict cutoff, the design more often selects a cheaper package whose outcome probability is below the goal, and the tuning makes the cutoff less strict when the limit is higher.

The first step of the recommendation can give a design that selected a correct package less often than the fixed factorial, because it compares each design with the best design, not with the fixed factorial.
In the main center trial at intracluster correlation 0.362 and limit 0.05, it gave the fixed factorial design, the fixed factorial with the LAGO final rule and the LAGO design with two stages.
The correct selection of this LAGO design differed from that of the fixed factorial by \ensuremath{-}0.001 (MCSE 0.004).
The second step then keeps an adaptive design only when it is better than the fixed designs, so this LAGO design is not recommended.

Constants tuned at intracluster correlation 0.10 were also applied at 0.02 and 0.362 in trials of the same size (Table~\ref{tab:supp_v3_centers}, columns headed Tuned at 0.10).
In the main center trial at 0.02, the correct selection of the LAGO design with three stages was 0.448 with these constants, against 0.486 when it was tuned at 0.02.
The correct selection of the fixed factorial was 0.147 with these constants, against 0.448 when it was tuned at 0.02, because its cutoff tuned at 0.10 was stricter than needed at 0.02.
For the same reason, the correct selection of factorial screening, then roll-out, was 0.101 with these constants, against 0.579 when it was tuned at 0.02.
In the main center trial at 0.362, the LAGO design with three stages selected a correct package less often than the fixed factorial, by 0.051 (MCSE 0.007).
Its shortfall, however, was lower than that of the fixed factorial, 0.228 against 0.342.
In the larger center trial at 0.362, this LAGO design also selected a correct package less often than the fixed factorial, by 0.020 (MCSE 0.008).
Its shortfall was higher than that of the fixed factorial, 0.405 against 0.355.

\begingroup\widetablesize\setlength{\tabcolsep}{5pt}
\begin{longtable}{@{}>{\raggedright\arraybackslash}p{2.26cm}rrrrrrrrrr@{}}
\caption{Center trials: results of every design in every kind of trial}\label{tab:supp_v3_centers}\\
\toprule
Design & \shortstack{Correct\\selection\\(MCSE)} & \shortstack{Short-\\fall} & \shortstack{Scenario\\mean} & \shortstack{False,\\not used\\to tune} & \shortstack{Interim\\analyses} & \shortstack{Stage\\term} & \shortstack{Tuned at\\0.10:\\correct} & \shortstack{Tuned at\\0.10:\\shortfall} & \shortstack{Tuned at\\0.10:\\false} & Eligible \\
\midrule
\endfirsthead
\multicolumn{11}{@{}l}{\textit{(continued)}}\\
\toprule
Design & \shortstack{Correct\\selection\\(MCSE)} & \shortstack{Short-\\fall} & \shortstack{Scenario\\mean} & \shortstack{False,\\not used\\to tune} & \shortstack{Interim\\analyses} & \shortstack{Stage\\term} & \shortstack{Tuned at\\0.10:\\correct} & \shortstack{Tuned at\\0.10:\\shortfall} & \shortstack{Tuned at\\0.10:\\false} & Eligible \\
\midrule
\endhead
\midrule\multicolumn{11}{r@{}}{\textit{(continued on the next page)}}\\
\endfoot
\bottomrule
\endlastfoot
\addlinespace\multicolumn{11}{@{}l}{\makebox[0pt][l]{\textit{24 + 8 centers (intervention + control), intracluster correlation 0.02}}}\\*
Fixed factorial design & 0.448 (0.007) & 0.232 & 0.398 & 0.000 & 0.0 & no & 0.147 & 0.014 & 0.000 & yes\\*
Fixed factorial with the LAGO final rule & 0.449 (0.007) & 0.308 & 0.383 & 0.000 & 0.0 & no & 0.234 & 0.028 & 0.000 & no\\
Factorial screening, then roll-out & 0.579 (0.007) & 0.180 & 0.470 & 0.000 & 1.0 & no & 0.101 & 0.006 & 0.000 & yes\\
LAGO design with three stages & 0.486 (0.007) & 0.246 & 0.403 & 0.002 & 2.0 & no & 0.448 & 0.134 & 0.000 & yes\\
LAGO design with two stages & 0.448 (0.007) & 0.167 & 0.377 & 0.005 & 1.0 & no & 0.404 & 0.126 & 0.002 & yes\\
\addlinespace\multicolumn{11}{@{}l}{\makebox[0pt][l]{\textit{24 + 8 centers (intervention + control), intracluster correlation 0.10}}}\\*
Fixed factorial design & 0.195 (0.006) & 0.133 & 0.191 & 0.001 & 0.0 & no & -- & -- & -- & yes\\
\end{longtable}
\par\noindent{\scriptsize Correct selection is the proportion of trials that selected a correct package, where one trial was run on each random center model with a goal package. The Monte Carlo standard error (MCSE) of correct selection is given in parentheses. Shortfall is the proportion of the same trials whose selected package has a true outcome probability below 0.60. Scenario mean is the mean correct selection over the numbered scenarios with a goal package that were run in this kind of trial (Table~\ref{tab:S_scenarios_full}). It leaves out Scenario 4, in which no design selected a correct package. The next column gives the largest false selection over Scenarios 0 and 7, which have no correct package and were not used for tuning. Interim analyses is the number of analyses before the last stage. Stage term says whether the outcome model of the setting chosen by the tuning has a term for each stage. A dash in this column marks a design for which this choice was not tuned. The columns headed Tuned at 0.10 give the results with constants tuned for the same number of centers at intracluster correlation 0.10 and used unchanged at 0.02 and 0.362. A dash in these three columns marks the trials at intracluster correlation 0.10, in which the constants tuned anew are the constants tuned at this value. Eligibility is decided by the rule of Section~\ref{sec:methods-sim}. The fixed factorial with the LAGO final rule is a fixed design, and it is eligible only when, in addition, its shortfall is at most 0.05 above that of the fixed factorial design.\par}
\endgroup

\subsection{Recommendation in every kind of trial}\label{sec:S_results-rec}

Table~\ref{tab:supp_v3_rec} lists, for each kind of trial, the designs given by the first step of the recommendation (Section~\ref{sec:methods-sim}) and the designs whose paired 95\% interval for the difference from the fixed design lies above 0.
In the trials of one drug, an eligible adaptive design was better than every fixed design in two kinds of trial, and in the other 21 the fixed design is recommended (Table~\ref{tab:supp_r65_rec} and Section~\ref{sec:S_further-tuning}).
In the planned trial, the continual design had the highest correct selection.
It differed from the fixed design by \ensuremath{+}0.047, with a paired 95\% interval of 0.023 to 0.072 and a widened interval of \ensuremath{-}0.023 to 0.118.
The LAGO design on stages of patients differed from the fixed design by \ensuremath{+}0.028 there, with a paired 95\% interval of 0.004 to 0.053 and a max-t interval of a single tuning of \ensuremath{-}0.005 to 0.062.
In the trials of two drugs, no eligible adaptive design was better than the fixed design in three kinds of trial: with 100 patients at the limits 0.10 and 0.20, and with 200 patients at 0.05.
The same holds for these kinds of trial when the variance between tunings is left out of the intervals (Section~\ref{sec:S_further-two}).

In four kinds of trial of one drug, the first step gives a single design whose paired 95\% interval for the difference from the fixed design includes 0.
With 200 patients, paused enrollment and delay 0.50, it gives the fixed design with one interim analysis (Section~\ref{sec:S_results-one}).
The first step does not give the fixed design there, because the lower end of its interval for the difference from the best design was \ensuremath{-}0.041.
The margin of 0.03 can thus exclude a design whose interval for the difference from the best design includes 0.
With 200 patients at limit 0.05, the first step gives the three-stage design alone, and this is the only kind of trial in which the three-stage design was the best design.
Its difference from the fixed design was \ensuremath{+}0.023 (95\% interval \ensuremath{-}0.002 to 0.049).
There, the LAGO design on stages of patients differed from the fixed design by \ensuremath{-}0.005 (MCSE 0.012).
Our outputs do not explain why its correct selection there was no higher than that of the fixed design.
With 100 patients and toxicity seen at a quarter of the response delay, the first step gives the continual design alone, which was also the best design in the planned trial, with 100 patients at the limit 0.05 and with 10 dose levels.
The continual design differs from the fixed design by \ensuremath{+}0.014 (MCSE 0.013) and takes 78.9 dose decisions per trial on average.
With 200 patients and toxicity seen at a quarter of the response delay, the first step gives the LAGO design on stages of patients alone.
This LAGO design differs from the fixed design by \ensuremath{+}0.025 (95\% interval \ensuremath{-}0.001 to 0.051).
In none of these four kinds of trial was an adaptive design better than every fixed design, so the second step recommends the fixed design in each of them.

\begingroup\scriptsize\setlength{\tabcolsep}{5pt}
\begin{longtable}{@{}>{\raggedright\arraybackslash}p{0.22\linewidth}>{\raggedright\arraybackslash}p{0.2\linewidth}>{\raggedright\arraybackslash}p{0.17\linewidth}>{\raggedright\arraybackslash}p{0.15\linewidth}>{\raggedright\arraybackslash}p{0.17\linewidth}@{}}
\caption{Output of the first step of the recommendation in every kind of trial}\label{tab:supp_v3_rec}\\
\toprule
Kind of trial & Given by the first step & Paired 95\% interval above 0 against the fixed design & Patients the fixed design needs for the same correct selection & Changes at limit 0.05 or 0.20 \\
\midrule
\endfirsthead
\multicolumn{5}{@{}l}{\textit{(continued)}}\\
\toprule
Kind of trial & Given by the first step & Paired 95\% interval above 0 against the fixed design & Patients the fixed design needs for the same correct selection & Changes at limit 0.05 or 0.20 \\
\midrule
\endhead
\midrule\multicolumn{5}{r@{}}{\textit{(continued on the next page)}}\\
\endfoot
\bottomrule
\endlastfoot
\addlinespace\multicolumn{5}{@{}l}{\makebox[0pt][l]{\textit{\textbf{Trials of one drug}}}}\\*
60 patients, delay 0, enrollment continues & LAGO, three-stage & LAGO, three-stage & LAGO 74, three-stage 72 & --\\*
60 patients, delay 0.25, enrollment continues & LAGO & LAGO, continual & LAGO 88 & --\\
60 patients, delay 0.50, enrollment continues & LAGO, continual & LAGO, continual & LAGO 87, continual 82 & --\\
100 patients, delay 0, enrollment continues & LAGO & LAGO, three-stage & LAGO 128 & --\\
100 patients, delay 0.25, enrollment continues & continual & LAGO, continual & continual 130 & yes. At 0.05: LAGO, three-stage, continual. At 0.20: LAGO.\\
100 patients, delay 0.50, enrollment continues & LAGO & LAGO, continual & LAGO 123 & --\\
200 patients, delay 0, enrollment continues & LAGO & LAGO & LAGO 287 & --\\
\end{longtable}
\par\noindent{\scriptsize The second column gives the designs chosen by the first step of the recommendation (Section~\ref{sec:methods-sim} and Table~\ref{tab:v3_one}), listed from the fewest interim decisions to the most. The column of the paired 95\% interval lists the eligible designs whose paired 95\% interval for the difference in correct selection from the fixed design lies above 0. For one drug, it leaves out the fixed design with the LAGO final rule, which Table~\ref{tab:supp_v4_one_rule} compares with the fixed design. This column uses a separate interval for each difference, but the recommendation of Table~\ref{tab:v3_recommend} uses the widened simultaneous intervals instead (Section~\ref{sec:S_further-rec} and Table~\ref{tab:supp_r65_rec}). For two drugs the fixed design is the fixed 3 by 3 factorial, and for centers it is the fixed factorial design. The next column gives the number of patients with which the fixed design reaches the correct selection of each design that the first step gives, at the same limit, delay and timing of toxicity. The number was found by interpolation on the logarithm of the number of patients between the sizes run. With continued enrollment at the limit 0.10, the sizes run were 60, 100, 200 and 300 patients. With paused enrollment, at the limits 0.05 and 0.20, or with toxicity seen at a quarter of the response delay, the sizes run were 100 and 200 patients. With 10 dose levels, only the size of 100 patients was run. When the number lies outside the sizes run, the column gives more than the largest size or fewer than the smallest size. The fixed factorial with the LAGO final rule is a fixed design for centers, and the first step considers it only where its shortfall is at most 0.05 above that of the fixed factorial. In center trials, a trade-off design is an eligible design that passes the comparison with the best design (paired 95\% interval above $-0.03$). Its shortfall, however, is more than 0.05 above that of the fixed factorial. In the rows for one and two drugs, LAGO is the LAGO design on stages of patients. In the rows for centers, LAGO with two or three stages is the LAGO design with that number of stages of centers. The other names are short forms of the names in Tables~\ref{tab:supp_v3_one} to~\ref{tab:supp_v3_centers}. The last column says whether the output of the first step changes when the limit on false selection is 0.05 or 0.20 instead of 0.10. A dash in this column means that the other limits were not run for this kind of trial or that the row is itself at the limit 0.05 or 0.20. A dash in the column of patients means that the first step gives the fixed design or that the number was not computed.\par}
\endgroup

\section{Further limitations}\label{sec:S_limits}

This section states in full the limitations of the comparison that the Discussion of the main text (Section~\ref{sec:discussion}) names only briefly.
The section first treats the outcomes and the common goal, then our changes to the designs, then the checks of our implementation.
After these, the section treats the scenarios and the tuning, the cases in which the two limits of the tuning were exceeded, the final tests, the order of the decisions and the results in the center trials, the drift of the outcome over the stages and the search for designs.

\paragraph{Outcomes and the common goal}
All simulated outcomes were binary.
In the drug trials, the outcomes were response and toxicity.
In the center trials, the outcome was whether the mother received oxytocin after birth.
The results therefore do not cover continuous or time-to-event outcomes.
Every simulated design was scored by the same definition of a correct selection (Section~\ref{sec:S_sim-measures}).
A selected dose or pair is correct when it is safe and its true response probability is from 0.50 to 0.60.
A dose or pair is safe when its true toxicity probability is at most 0.30.
The goal dose is the lowest safe dose whose true response probability is at least 0.50.
The goal pair is the safe pair with the smallest total dose whose true response probability is at least 0.50.
The total dose of a pair is the sum of its two doses.
Ties between pairs are broken as in Section~\ref{sec:S_sim-trials}.
A selected package is correct when its true outcome probability is from 0.60 to 0.65 and it costs at most 1.10 times as much as the goal package.
The goal package is the cheapest package whose true outcome probability is at least 0.60.
The published designs aimed at targets other than this common goal.
The published target closest to the common goal is the criterion of the first LAGO papers, used in our center trials, the cheapest package whose outcome probability reaches a prespecified value. The LAGO design also allows other criteria (Section~\ref{sec:S_designs-components}).
Section~\ref{sec:S_designs} gives the published target of every design.
The stochastic approximation design was published for a target probability of toxicity \citep{xu2022dose}.
In our trials, the stochastic approximation design aims at the dose whose response probability is closest to 0.50, which need not be the goal dose (Section~\ref{sec:S_designs-dose}).
The three-stage, continual and correlated Beta designs were published for a utility function defined in their papers \citep{benest2022mathematical,benest2022correlated}.
The quasi-likelihood design was published for the minimum effective dose \citep{tian2024bayesian}.
That paper defines the minimum effective dose as the dose whose true response probability is closest to the true placebo response probability plus a prespecified clinically important difference.
In the simulations of \citet{tian2024bayesian}, which have a continuous outcome, this difference is 0.4.
The authors' code uses a difference of 0.20 for binary outcomes.

\paragraph{Our changes to the designs}
We changed each simulated published design so that the dose, pair or package that it selects approximates the common goal.
We made a change where a paper aims at another target or uses inputs that our trials do not provide.
For the design of Willard et al., these inputs are patient subgroups and a prior guess of the dose-response surface.
For the three-stage, continual and correlated Beta designs, these inputs are graded toxicity outcomes, which enter the utility of these designs.
Every design was then tuned anew in each kind of trial over its tuning settings (Section~\ref{sec:S_tuning}).
A tuning setting is one combination of values of the tuning constants of a design.
For each tuning setting, a cutoff of the final selection rule was set on the tuning scenarios without a goal.
The cutoff was chosen so that the largest false selection over these scenarios equaled the limit on false selection.
The limit on false selection was 0.10 unless stated otherwise for a kind of trial.
Where the steps of the cutoff did not allow equality, the largest false selection was the highest value below the limit that these steps allowed.
In the trials of one drug, every design met the limit in every kind of trial.
Among the settings whose mean proportion of patients on unsafe doses or pairs over the random tuning curves was at most 0.20, the setting with the highest mean correct selection on these curves was chosen.
We also added a shared safety rule, which Section~\ref{sec:S_sim-trials} gives in full.
In the trials of one drug, every design followed the shared safety rule.
In these trials, the quasi-likelihood and stochastic approximation designs also applied their own toxicity rules, in addition to the shared safety rule.
In the trials of two drugs, the fixed 3 by 3 factorial, the fixed 5 by 5 factorial and the LAGO design on stages of patients followed the shared safety rule.
The designs of Jim\'enez and Tighiouart and of Willard et al.\ applied their own toxicity rules in place of the shared safety rule.
The LAGO design was published for stages of centers, and its use on stages of patients in the drug trials is our adaptation.
In this adaptation, the patients of each stage may be spread over the chosen dose and the doses next to it, so that the slope of the dose-response curve can be estimated.
The tuning decided whether they are, and it chose this spread in 12 of the 23 kinds of trial of one drug, but not in the planned trial.

We also added rules that the published designs do not have, and Section~\ref{sec:S_impl} lists every change.
Every design may select only a dose or pair at which at least three patients not on placebo had an observed response outcome.
The stochastic approximation and correlated Beta designs, and randomization among listed doses, have a selection threshold that we added.
With this threshold, a design selects a dose only if the posterior probability that the response probability of that dose is at least 0.50 reaches the threshold.
For randomization among listed doses, the tuning could instead choose a rule on the posterior mean response probability, and it did so in 11 of the 17 kinds of trial in which the design was run.
This threshold is the cutoff of the final selection rule of these designs, and the tuning sets it (Section~\ref{sec:S_tuning}).
The threshold held the stochastic approximation design back, because the same allocation with the final rule of the LAGO design selected a correct dose more often in every kind of trial in which the design was run (Section~\ref{sec:S_further-rule}).
In its chosen tuning setting, the correlated Beta design includes the patients on placebo in its model as patients on dose 0 (Section~\ref{sec:S_impl} and Table~\ref{tab:supp_v3_tuning}).
The stochastic approximation design also stops and selects no dose when two conditions hold.
The first condition is that the highest dose has at least a minimum number of patients, which is a tuning constant.
The second condition is that the isotonic estimate of the response probability at the highest dose lies below the lower limit of a Wald interval centered at 0.50.
The isotonic estimates are the observed response rates made nondecreasing in dose.
The level of the Wald interval is a tuning constant, and Section~\ref{sec:S_impl} gives the form of the interval.
As a tuning option that we added, the stochastic approximation design may also select a higher dose in place of the dose that its selection rule gives.
That dose is the lowest dose at or above the posterior mean of the dose at which the fitted dose-response line of the design reaches 0.50.
At least three patients not on placebo must also have an observed outcome at the higher dose (Section~\ref{sec:S_impl}).
The chosen tuning setting of the stochastic approximation design uses this option in 17 of the 19 kinds of trial in which the design was run (Table~\ref{tab:supp_v3_tuning}).
In the trials of two drugs, the LAGO design on stages of patients spreads its first stage over the starting pair and four corner pairs.
The four corner pairs are the corners of the region of pairs that the first part of the shared safety rule allows and that this rule has not closed to further patients.
In Scenario 2 of the trials of two drugs, the correct pairs are only at the highest doses.
In this scenario, the LAGO design on stages of patients selected a correct pair in a proportion of at most 0.009 of the simulated trials, in each kind of trial of two drugs.
We did not establish the reason for this result.
The design of Willard et al.\ fits Gaussian process models, which are nonparametric regression models for the response and the toxicity probabilities over the pairs (Section~\ref{sec:S_designs-two}).
The design may assign patients only to the pairs inside a box of allowed pairs, and this box grows during the trial.
In our trials, the design assigns the starting pair to every patient not on placebo until two patients not on placebo have an observed outcome.
The box of allowed pairs grows only at decisions at which the models of the design were fitted to observed outcomes.
Because our scenarios give no prior guess of the dose-response surface, the prior mean of each model is a plane in the two doses in four of the six kinds of trial and a constant in the other two (Table~\ref{tab:supp_v3_tuning}).
This plane is refitted at each decision to the outcomes observed up to that decision.

We also used the following components in place of the published ones.
The stochastic approximation design was driven by response instead of toxicity.
The quasi-likelihood design aimed at a response probability of 0.50 instead of a gain over placebo.
The quasi-likelihood design does not use the authors' step that sets the share of patients on placebo, because every fifth patient receives placebo in all designs.
In the three-stage, continual and correlated Beta designs, we replaced the utility of their papers by the fitted response probability, capped at 0.50, less a tuned cost per unit of dose times the dose.
The design of Willard et al.\ modeled the binary outcomes as if they were continuous.
The papers of Jim\'enez and Tighiouart and of Willard et al.\ fit their models by Markov chain Monte Carlo, and we computed the posterior by importance sampling instead.
Section~\ref{sec:S_impl} reports how closely the two computations agree.
For the design of Jim\'enez and Tighiouart, we compared our computation of the final selection, in 30 simulated trials, with a reference computation that used the same adaptive importance sampling with more draws.
The compared trials had 100 patients and a delay ratio of 0.
Half of the compared trials were in Scenario 1 and half in Scenario 3 of the trials of two drugs.
Our computation and the reference computation each used four rounds of adaptive importance sampling.
Each round had 5,000 draws in our computation and 20,000 draws in the reference computation.
The two computations selected the same pair in a proportion 0.70 of the trials (binomial standard error 0.084).
Two reference computations with different random numbers selected the same pair in a proportion 0.83 of the trials (binomial standard error 0.068).
The reported operating characteristics of the design of Jim\'enez and Tighiouart therefore include the Monte Carlo error of our posterior computation.
With 200 patients, the reported results use a final computation with 16 times as many draws, and two such computations with different random numbers selected the same pair in 0.933 of 30 trials (Section~\ref{sec:S_further-two}).
With 100 patients, the reported results use the smaller computation, and at the limit 0.05 the design was no longer better than the fixed 5 by 5 factorial with the larger one (Section~\ref{sec:S_further-two}).
The design of \citet{heath2020a} was published for three listed combinations of two drugs.
We used the design of Heath et al.\ as randomization among three listed doses of one drug and among three listed packages in the center trials.
In place of its multinomial model, we used independent Beta(1,~1) priors.
In the center trials, the published model-based variance of the LAGO design ignores the correlation of outcomes within a center.
The tuning of each LAGO design there could therefore choose, for its final selection, the CR2 variance by center, which is a sandwich variance corrected for a small number of centers (Section~\ref{sec:S_impl-centers}).
At the limit 0.10, the tuning chose the CR2 variance in six of the 12 combinations of a LAGO design and a kind of center trial (Table~\ref{tab:supp_v3_tuning}).
The results therefore describe the designs with these changes, not the designs exactly as published.

\paragraph{Checks of our implementation}
We implemented each simulated design in R.
We followed its paper and, where the paper left a step open, the authors' code.
Each design was checked against at least one result of its paper, of the authors' code or of their saved output (Table~\ref{tab:S_checks}).
We ran 22 checks of the simulated designs, and each check has a pass rule.
For a simulated number, the pass rule is a difference of at most twice the combined Monte Carlo standard error.
The combined standard error is the square root of the sum of the squared standard errors of our value and of the published value.
Section~\ref{sec:S_checks} gives this rule in full and each failed check with the size of its difference.
Of these checks, three did not meet their pass rule.
There was one failed check each for the stochastic approximation design, the design of Jim\'enez and Tighiouart and the design of Willard et al.
The check of the confidence set of the LAGO design met its pass rule when all simulated trials were counted, but would not meet it without the trials whose final fit does not reach the outcome target (Section~\ref{sec:S_checks}).
Our comparison does not use this set.
The check of the stochastic approximation design used the worked example of \citet{xu2022dose}.
The checked quantity was the posterior mean of the dose at which the fitted line of the design reaches the target toxicity probability.
After each of cohorts 6 to 10, our value was below the value printed in the paper, by 0.027 to 0.033.
For the design of Jim\'enez and Tighiouart, the failed check concerns the mean rate of dose-limiting toxicity over the whole trial.
Our rate was 0.341, against 0.333 in the paper and 0.335 in the authors' saved run of 1,000 trials \citep{jimenez2022combining}.
In the first stage, our rate was 0.273 against 0.276 in the saved run, and in the second stage it was 0.410 against 0.394.
In the second stage, our rate was higher by 0.016 (standard error of the difference 0.0034).
For the design of Willard et al., we ran the setting of their paper with 500 prior draws of the model hyperparameters per trial.
The checked quantity was the proportion of simulated trials that selected the best combination for the group of patients with severe obstructive sleep apnea.
Our value was 0.712 (Monte Carlo standard error 0.0143).
\citet{willard2026bayesian} report 0.77.
Our simulation study used 2000 prior draws per trial.
With that number of draws, the same check met its pass rule (Section~\ref{sec:S_checks}).

\paragraph{Scenarios and tuning}
We chose the scenarios ourselves, and the scenarios were not drawn from a set of real trials.
The drug trials use dose-response curves that have no effect, rise, rise and then level off, rise only slowly, or rise and then fall (Table~\ref{tab:S_scenarios_full}).
The trials of one drug also use 5,000 dose-response curves drawn at random from Emax and sigmoid Emax shapes, of which 20\% fall after a peak.
The trials of two drugs use 5,000 random surfaces of the response probability over the pairs (Section~\ref{sec:S_sim-trials}).
The center trials are simulated from a logistic model that has a random center intercept and was fitted to the data of the BetterBirth trial.
Scenarios other than ours may change which design has the highest probability of correct selection.
The tuning scenarios and random tuning curves are not among the reported ones (Section~\ref{sec:S_tuning}).
A design used in a real trial would have its constants tuned before the trial, for the trial as it is planned.
In our simulation, the reference kind of trial at which the constants are tuned is called the planned trial.
In the drug trials, the planned trial has 100 patients, an outcome delay of 0.25 times the enrollment period, enrollment that continues while outcomes are pending and a limit on false selection of 0.10.
In the center trials, the planned trial is the main center trial at an intracluster correlation of 0.10.
The trial that is then run may differ from the planned trial in any of the settings that define a kind of trial.
Section~\ref{sec:S_tuning} therefore also gives the false selection of each design when its constants are tuned at the planned trial and applied unchanged in other kinds of trial.
Section~\ref{sec:S_results} gives the correct selection of the designs with these constants.

\paragraph{Where the two limits were exceeded}
The tuning limited false selection and the proportion of patients on unsafe doses or pairs.
The limit on false selection was judged on 1,000 simulated trials per tuning scenario without a goal.
The limit on the proportion of patients on unsafe doses or pairs was judged on the 1,000 random tuning curves.
The two limits were judged for each tuning setting of a design, with at most 24 settings per design and kind of trial.
Neither limit was imposed on the reported scenarios.
Unless stated otherwise, a limit counts as exceeded when a value is more than two Monte Carlo standard errors above it.
With the chosen setting of each design, the limits were exceeded in the reported scenarios named next.
The counts below are over the reported scenarios and the random curves of every kind of trial.
In the trials of one drug, the scenarios without a goal dose are Scenarios 0, 6 and 7.
These three scenarios form 636 combinations of design, kind of trial and scenario.
In none of these combinations was the estimated false selection above its limit.
In the kinds of trial with a limit of 0.10, the largest false selection in these scenarios was 0.089 (Monte Carlo standard error 0.006), for the quasi-likelihood design with 60 patients and no delay.
On the random curves without a goal dose, false selection did not exceed its limit for any design in any kind of trial, and it was at most 0.076 at a limit of 0.10.

For the proportion of patients on unsafe doses in the trials of one drug, a value counts as above the limit when its estimate is above 0.20, whatever its Monte Carlo standard error.
The counts are therefore larger than those in the summary of the tuning at the start of this supplement, which count only values more than two Monte Carlo standard errors above the limit.
The proportion was above 0.20 in 105 of the 1,908 combinations of design, kind of trial and Scenarios 0 to 8.
Of these, 96 were in Scenario 7, in which only an unsafe dose reaches 0.50.
The values above the limit in Scenario 7 came from 18 of the 23 kinds of trial, and every design had at least one of them.
The largest value was 0.424, for the continual design with 60 patients and an outcome delay of half the enrollment period.
With this delay, the chosen setting of the continual design draws doses at random before any outcome has been observed.
The remaining nine values above the limit were those of randomization among listed doses in Scenarios 0, 1 and 6 and of the continual design in the same kind of trial in Scenarios 0, 1, 4 and 6, and they were at most 0.264.
On the random curves, the mean proportion of patients on unsafe doses was at most 0.140 for every design in every kind of trial.

In the trials of two drugs, the scenarios without a goal pair are Scenarios 0 and 6 and a scenario of synergy shape in which no safe pair reaches 0.50.
False selection never exceeded the limit in Scenario 0.
In the other two scenarios, false selection exceeded the limit in 24 of the 60 combinations of design, kind of trial and scenario.
Of these, 12 were of the LAGO design on stages of patients, in both scenarios and in every kind of trial of two drugs.
Of the remaining exceedances, five were of the fixed 5 by 5 factorial, five of the design of Jim\'enez and Tighiouart and two of the fixed 3 by 3 factorial.
The largest value was 0.291 (Monte Carlo standard error 0.010).
This largest value was that of the LAGO design on stages of patients with 200 patients and a limit of 0.20, in the scenario of synergy shape.
As in the trials of one drug, a proportion of patients on unsafe pairs counts as above the limit when its estimate is above 0.20, whatever its Monte Carlo standard error.
This was the case in 37 of the 330 combinations of design, kind of trial and scenario.
Of these, 31 were of the design of Willard et al., with values of at most 0.406.
The remaining values above the limit were those of the fixed 5 by 5 factorial and the design of Jim\'enez and Tighiouart, and they were at most 0.235.

In the center trials, false selection in Scenarios 0 and 7 was below the limit in every kind of center trial and at every limit.
At a limit of 0.10, false selection was at most 0.037 (Monte Carlo standard error 0.003).
The largest value was that of the LAGO design with two stages in Scenario 7 of the main center trial at an intracluster correlation of 0.362.

\paragraph{Final tests}
The final test of the drug trials is carried out only when a dose or pair is selected, and it does not adjust for the adaptive selection.
The final test of the center trials does not adjust for the adaptive selection either.
The final test of the intervention centers against the control centers is carried out in every center trial, whether or not a package is selected.
The level of the final test is 0.025 in the drug trials and the main center trial, and 0.020 in the larger center trial.
In Scenario 0 of the center trials, no package has an effect.
In this scenario, the rejection rate of this test under no effect was more than two Monte Carlo standard errors above its level in three kinds of center trial, for every design run in them.
The three kinds were the main center trial at an intracluster correlation of 0.362 and the larger center trial at 0.10 and at 0.362 (Section~\ref{sec:S_further-test} and Table~\ref{tab:supp_v4_ctr_test}).
In the main center trial at an intracluster correlation of 0.362, the rejection rate under no effect ranged over the designs from 0.030 to 0.033.
In the larger center trial, the rate ranged over the designs from 0.026 to 0.027 at an intracluster correlation of 0.10 and from 0.031 to 0.032 at 0.362.
The Monte Carlo standard errors of these rates were at most 0.003.
In the other kinds of center trial, the rate was within two Monte Carlo standard errors of its level for every design.
At the limit 0.10 on false selection, the probability of a false positive conclusion, which also requires a selected package, was at most 0.003 in Scenario 0 of every kind of center trial.

\paragraph{The order of the decisions and the results in the center trials}
The first step of the recommendation was fixed before the tuned designs were run on the random center models, which give the correct selection that we compare.
Trials of numbered scenarios with the same random numbers had been run earlier, among them trials of Scenario 7, which enters the condition on false selection.
The option of a stage term (Section~\ref{sec:S_sim-designs}), the comparison with the fixed factorial with the LAGO final rule, the allowance for the number of designs, the variance between tunings and the second step of the recommendation were added after results had been seen.
In the center trials, the option of a stage term changed which designs were better.

\paragraph{Drift of the outcome over the stages}
Correct selection in the center trials is reported on random center models in which the outcome does not drift over the stages.
At the limit 0.10, the chosen model had no stage term in 28 of 30 combinations of a design and a kind of center trial.
In Scenario~5, which has a drift, factorial screening, then roll-out, selected a package below the goal in 0.856 of the main center trials at 0.02 and in 0.642 of the larger center trials at 0.10, the two kinds of trial in which it is recommended.
We did not tune any design on scenarios with a drift, so our results do not show which design to choose when a drift is expected.

\paragraph{Designs simulated and the search}
Section~\ref{sec:S_designs} describes 14 published designs.
We simulated eight of these adaptive designs.
Section~\ref{sec:S_search-choice} gives the reason why each of the other published designs was not simulated.
In the trials of one drug, we simulated seven adaptive designs, which come from six of the simulated published designs.
The three-stage and continual designs come from one paper and were run as two designs.
The designs of Jim\'enez and Tighiouart and of Willard et al.\ were used only in the trials of two drugs.
The trials of one drug compare nine designs: the seven adaptive designs and two standard designs, which are the fixed design and the fixed design with one interim analysis.
After results had been seen, we added a third fixed design, the fixed design with the LAGO final rule (Section~\ref{sec:S_further-rule}).
We searched the databases PubMed and Europe PMC for methods, where a method is a design for an adaptive clinical trial or a new analysis method for adaptive trials.
A method was included only when its first paper appeared in 2021 or later.
The first paper of a method is its first journal paper or, if it has none, its first preprint.
We also screened three preprints on the LAGO design that neither database indexes.
The search also covered the publications that cite the two published LAGO papers \citep{nevo2021analysis,bing2023learnasyougo}.
We also searched the reference lists of the first papers of 15 methods.
The search of these reference lists added five papers.
The 15 methods were chosen by the rule of Section~\ref{sec:S_search-search} from the methods that had been included when the reference lists were searched.
The rule considered the included methods whose first paper had at most 30 citations.
Of these methods, the rule retained those used in at most three trials.
A method scored one point for each of three features.
The first feature is publicly available software that its paper names.
The second is a type I error rate or a coverage shown by a proof or by simulation.
The third is use of real trial data or use in a trial.
The rule took the two methods with the highest score for each of the eight kinds of adaptation of Section~\ref{sec:S_search-search}.
For the components of an intervention, the rule took the only included method of that kind other than the LAGO design, which is described in Section~\ref{sec:S_designs} whatever the rule chooses.
The same rule chooses 15 methods from the final included methods.
The reference lists of nine of these methods had been searched.
The reference lists of the other six methods had not been searched.
Designs found in none of these sources, or first published before 2021, are therefore not included.
The full texts of 169 of the 487 papers whose full texts were sought could not be obtained.
The 169 papers without a full text were not included, even when their titles and abstracts did not exclude them (Section~\ref{sec:S_search-search}).

Future research could extend the comparison to continuous and time-to-event outcomes and to goals defined by a gain over placebo.
Future research could also cover center trials with more than 48 intervention centers.
\section{Further analyses of the simulated trials}\label{sec:S_further}

This section answers questions that the tables of Section~\ref{sec:S_results} leave open.
Each subsection states its question, the method used to answer it and the result.
Every design was tuned as in Section~\ref{sec:S_tuning}, and the limit on false selection is 0.10 unless another limit is stated.
Over the random dose-response curves or random center models with a goal, correct selection is the proportion of simulated trials that selected a correct dose or package.
Each difference between two designs is the mean, over these curves or models, of the paired difference between the two designs on the same simulated trials, computed before rounding.
Each interval is the paired 95\% interval of the difference unless a simultaneous interval is named.
The planned trial of one drug has 100 patients, a delay ratio of 0.25, continued enrollment and the limit 0.10.
The main center trial has 24 intervention and eight control centers, and the larger center trial has 48 intervention and 16 control centers.

\subsection{Trials of one drug: what the designs select when they do not select a correct dose}\label{sec:S_further-cat}

When a design does not select a correct dose, does it select no dose, a dose below the goal, a dose above the correct window or an unsafe dose?
Each simulated trial on a random curve with a goal falls in one of five classes.
The five classes are that the design selected no dose, a safe dose whose true response probability is below 0.50, a correct dose, a safe dose whose true response probability is above 0.60, or a dose whose true toxicity probability is above 0.30.
Table~\ref{tab:supp_v4_one_cat} gives the five proportions for every design.

For every design, the most frequent class was that no dose was selected.
Over the 23 kinds of trial, the fixed design selected no dose in 0.462 of the trials and a correct dose in 0.339.
It selected a dose below the goal in 0.082, a dose above the window in 0.110 and an unsafe dose in 0.008.
For the LAGO design on stages of patients, the five proportions were 0.437, 0.058, 0.382, 0.119 and 0.005.
This LAGO design thus selected no dose and a dose below the goal less often than the fixed design, and a dose above the window more often.

Does the difference in correct selection between the LAGO design on stages of patients and the fixed design depend on where the goal dose lies?
The random curves with a goal were split by whether the goal dose lies below, at or above the planned starting dose 0.6 (Table~\ref{tab:supp_v4_one_goalpos}).
In the planned trial, 745 curves have the goal dose below 0.6, 596 at 0.6 and 456 above it.
When the goal dose was the starting dose, this LAGO design selected a correct dose more often than the fixed design, by \ensuremath{+}0.146.
When the goal dose was above the starting dose, the difference was \ensuremath{-}0.096, and when it was below, it was \ensuremath{+}0.011.
With 200 patients and delay 0.25, the three differences were \ensuremath{+}0.099, \ensuremath{+}0.039 and \ensuremath{-}0.011.
In Scenario~2, whose only correct dose is 1.0, this LAGO design never selected a correct dose in the planned trial, against 0.070 of the simulated trials for the fixed design.
In the planned trial, the tuning chose two stages without spread for it.
With this setting, the second stage cannot give dose 1.0, because no design gives a dose more than one level above the highest dose given so far (Section~\ref{sec:S_sim-trials}).
In six of the 23 kinds of trial, this LAGO design never selected a correct dose in Scenario~2.

\subsection{Trials of one drug: differences from the fixed design when all designs are compared at once}\label{sec:S_further-mult}

Do the intervals for the differences from the fixed design still lie above or below 0 when they hold jointly for all designs of a kind of trial?
In each kind of trial, the differences of up to eight designs from the fixed design were compared.
Bonferroni intervals hold jointly at 95\% for these differences.
Max-t intervals also hold jointly at 95\%. These intervals use the 0.95 quantile of the largest absolute value of a normal vector whose correlation is that of the estimated differences.
The differences are positively correlated through the shared fixed design, so the critical value of max-t, from 2.52 to 2.69, was smaller than that of Bonferroni, from 2.58 to 2.73.
Table~\ref{tab:supp_v4_one_paired} gives the three intervals for the LAGO design on stages of patients, the three-stage design and the continual design in the kinds of trial with continued enrollment.

Of the 166 differences of a design from the fixed design in a kind of trial, 31 had a paired 95\% interval above 0, 22 a Bonferroni interval above 0 and 24 a max-t interval above 0.
The paired interval was below 0 in 54, the Bonferroni interval in 45 and the max-t interval in 45.
For seven differences, the paired interval was above 0 but the max-t interval included 0.
Two of them were the three-stage design without delay, with 60 and with 100 patients.
Two were the continual design, with 60 patients and delay 0.25 and with 100 patients and delay 0.50.
One was the LAGO design on stages of patients in the planned trial, and the last two were the fixed design with one interim analysis and the three-stage design with 10 dose levels.
All these intervals are those of a single tuning, and they compare each design only with the fixed design.
Whether a design is better is decided by the wider intervals of Section~\ref{sec:S_further-tuning}, against each of the three fixed designs.
In the planned trial, the difference of this LAGO design from the fixed design was \ensuremath{+}0.028, with paired 95\% interval (0.004, 0.053) and max-t interval (\ensuremath{-}0.005, 0.062).
The LAGO design on stages of patients had a max-t interval above 0 in 18 of the 23 kinds of trial.
The five other kinds of trial were the planned trial, the trials with 100 and 200 patients at the limit 0.05 and the trials with 100 and 200 patients, delay 0.50 and toxicity seen at a quarter of the response delay.
Of the 12 kinds of trial with continued enrollment, five doses, the limit 0.10 and toxicity seen with the response, the stochastic approximation design selected a correct dose less often than the fixed design in 11, with a paired interval below 0 in nine.

\subsection{Trials of one drug: the allocation and the final rule of the LAGO design}\label{sec:S_further-rule}

Does the gain of the LAGO design on stages of patients come from its allocation or from its final rule?
To separate the two, we added a design after results had been seen. This design, called the fixed design with the LAGO final rule, allocates patients as the fixed design does and selects a dose as the LAGO design on stages of patients does.
It is the third of the three fixed designs with which every adaptive design is compared (Section~\ref{sec:S_further-rec}).
Its patients, placebo share and safety rule are those of the fixed design.
At the end, it fits the two-parameter logistic model of the LAGO design on stages of patients to all observed patients.
Among the open safe doses with at least three observed patients, it selects the lowest whose one-sided Wald lower bound for the response probability reaches 0.50.
Its confidence level was tuned as for every other design, and ranged from 0.44 to 0.89 over the kinds of trial.
Its largest false selection in the scenarios not used for tuning was at least 0.033 below the limit in every kind of trial, so it was eligible in all 23.
Table~\ref{tab:supp_v4_one_rule} gives, in every kind of trial, its correct selection, its difference from the fixed design and the difference of the LAGO design on stages of patients from it.

In most kinds of trial, the final rule alone did not select a correct dose more often than the fixed design.
The difference of the fixed design with the LAGO final rule from the fixed design had an interval including 0 in 16 of the 23 kinds of trial.
Its interval was below 0 in five: the three kinds of trial with 60 patients and the trials with 100 and 200 patients at the limit 0.05.
Its interval was above 0 in two: the trial with 300 patients and no delay and the trial with 200 patients at the limit 0.20.
In the planned trial, the difference was \ensuremath{-}0.010 (\ensuremath{-}0.027, 0.007).
The difference of the LAGO design on stages of patients from the fixed design with the LAGO final rule had an interval above 0 in 20 of the 23 kinds of trial.
In the planned trial, it was \ensuremath{+}0.038 (0.014, 0.062).
Its interval included 0 in the trial with 200 patients at the limit 0.20 and in the two trials with delay 0.50 and toxicity seen at a quarter of the response delay.
In most kinds of trial, the gain of the LAGO design on stages of patients over the fixed design therefore does not come from its final rule alone.
The trial with 200 patients at the limit 0.20 is an exception.
There the final rule alone gave a difference of \ensuremath{+}0.045 from the fixed design, which is 76\% of the difference of \ensuremath{+}0.058 of the LAGO design on stages of patients.
The LAGO design on stages of patients exceeded the fixed design with the LAGO final rule by only 0.014 (95\% interval \ensuremath{-}0.010 to 0.037).
On the second distribution of random curves, the gain with 200 and 300 patients also came from the final rule (Section~\ref{sec:S_further-curves}).
Over the kinds of trial, the fixed design with the LAGO final rule selected a dose below the goal in 0.043 of the trials, against 0.082 for the fixed design.
It selected a dose above the window in 0.131 of the trials, against 0.110 (Table~\ref{tab:supp_v4_one_cat}).
Its mean correct selection over the numbered scenarios with a goal was 0.297, against 0.329 for the fixed design and 0.382 for the LAGO design on stages of patients.

Does the gain of the LAGO design on stages of patients need an interim analysis?
We answered this question with a LAGO design with one stage, which we added after results had been seen.
It gives the patients not on placebo, in turn, the dose next below the planned starting dose, the starting dose and the dose next above it, and it never changes this allocation.
It selects a dose by the final rule of the LAGO design on stages of patients, with a cutoff tuned once in each kind of trial (Table~\ref{tab:supp_onedrug_onestage}).
Over the 23 kinds of trial, its mean difference from the fixed design was \ensuremath{+}0.024, against \ensuremath{+}0.043 for the LAGO design on stages of patients.
More than half of the mean gain, 57\%, is therefore also obtained without any interim analysis.
The paired interval of its difference from the fixed design was above 0 in 14 kinds of trial.
The LAGO design on stages of patients had a paired interval above 0 against the design with one stage in nine kinds of trial.
It exceeded the design with one stage by 0.037 (0.008) with 300 patients and delay 0.50, and by 0.015 (0.008) with 10 dose levels.
These are the two kinds of trial in which it was better than every fixed design, and in the second of them this paired interval included 0.

With a delay of half the enrollment period, an early interim analysis has few outcomes or none to act on.
In the kinds of trial with this delay, continued enrollment and three stages, no response outcome is due at the first of the two interim analyses.
With 60 patients and this delay, the LAGO design on stages of patients has two stages, and its trials on the random curves gave the same selections as those of the design with one stage.
Its difference from the fixed design there is therefore not a result of adaptation.

Did the selection threshold that we added hold the stochastic approximation design back?
This threshold uses only the outcomes at the selected dose, whereas the LAGO final rule uses a model fitted to all observed patients.
We therefore ran the stochastic approximation design with the LAGO final rule in place of our threshold, in the 19 kinds of trial in which the design was run (Table~\ref{tab:supp_onedrug_bsalago}).
We added this version after results had been seen.
With the same allocation of patients, it selected a correct dose more often than the design with our threshold in each of these kinds of trial, by \ensuremath{+}0.024 to \ensuremath{+}0.171 with a mean of \ensuremath{+}0.080.
The selection threshold that we added therefore held the stochastic approximation design back.
The mean difference of this version from the fixed design was \ensuremath{+}0.045, with a paired interval above 0 in 15 kinds of trial.
Its mean difference from the LAGO design on stages of patients was \ensuremath{+}0.004, and it had the higher correct selection of the two in 10 kinds of trial.
This version is not the published design, and it was not a candidate for recommendation.
Its Bonferroni interval without the variance between tunings lay above 0 against all three fixed designs in nine kinds of trial.
We did not measure its variance between tunings, so we do not say whether it is better than the fixed designs in any of them.

\subsection{Trials of one drug: tuning without the toxic tuning scenario}\label{sec:S_further-nulls}

Do the comparisons change when the cutoffs are tuned without the toxic tuning scenario?
In the toxic tuning scenario, every dose whose true response probability reaches 0.50 is unsafe (Section~\ref{sec:S_tuning}).
In the trials of one drug, the largest false selection of every setting on the tuning scenarios occurred in this scenario (Section~\ref{sec:S_tuning}).
We therefore set the cutoff of each design anew on the other two tuning scenarios without a goal.
Each design kept the learning setting chosen by the tuning on all three tuning scenarios without a goal, and its selections in the same simulated trials for reporting were recomputed at the new cutoff.
The fixed design was tuned the same way.
Table~\ref{tab:supp_v4_one_nulls} gives the best design under both tunings.

Without the toxic scenario, the cutoff was less strict in 188 of the 189 chosen settings.
In the other one, that of the quasi-likelihood design with 200 patients at the limit 0.20, the cutoff was at its least strict value under both tunings.
Mean correct selection over the kinds of trial rose from 0.339 to 0.384 for the fixed design and from 0.382 to 0.472 for the LAGO design on stages of patients.
False selection in the scenarios not used for tuning rose as well.
Its mean over the chosen settings was 0.006 in Scenario~0, 0.090 in Scenario~6 and 0.107 in Scenario~7.
In Scenario~7, as in the toxic tuning scenario, the only dose whose true response probability reaches 0.50 is unsafe.
The largest false selection in the scenarios not used for tuning exceeded the limit plus 0.03 in 25 chosen settings, and 157 chosen settings were eligible, against 179 with the toxic scenario.

The best design of the first step of the recommendation changed in nine of the 23 kinds of trial.
Table~\ref{tab:supp_v4_one_nulls} also lists the eligible designs whose max-t interval of a single tuning (Section~\ref{sec:S_further-mult}) for the difference from the fixed design lies above 0.
Their number rose from 21 to 28 of 166 differences.
In 13 cases a design came to have such an interval, and in six it ceased to.
At least one eligible adaptive design had such an interval in 17 kinds of trial with the toxic scenario and in 17 without it.
We measured the variance between tunings only with the toxic scenario, so we do not say which designs would be better without it.
The learning settings were not chosen anew without the toxic scenario, and another learning setting could then have had a higher correct selection.

\subsection{Trials of one drug: a wider window of correct doses}\label{sec:S_further-window}

Do the comparisons change when a correct dose may have a true response probability up to 0.65 or 0.70 instead of 0.60?
We scored the selections of the same simulated trials again, with the upper end of the window of correct doses at 0.65 and at 0.70 and with the constants chosen by the tuning (Table~\ref{tab:supp_v4_one_window}).
Mean correct selection rose with the window for every design.
For the fixed design, it was 0.339, 0.417 and 0.444 with the window to 0.60, 0.65 and 0.70.
For the LAGO design on stages of patients, it was 0.382, 0.467 and 0.496.
The number of differences from the fixed design with a paired interval above 0 was 31, 30 and 32 at the three windows, and 21 differences changed verdict between them.
The LAGO design on stages of patients had an interval above 0 in 19 of the 23 kinds of trial at each window.
With the window to 0.65, it lost this verdict with 60 patients and no delay and gained it with 200 patients, delay 0.50 and toxicity seen at a quarter of the response delay.
With the window to 0.70, it lost it with 60 patients and delay 0 or 0.25, and gained it in both trials with delay 0.50 and toxicity seen at a quarter of the response delay.

\subsection{Trials of one drug: the planned starting dose}\label{sec:S_further-start}

Do the gains of the adaptive designs depend on the planned starting dose?
We ran the trials with 100 and 200 patients, delay 0.25 and continued enrollment again, with the planned starting dose 0.4 instead of 0.6. We also ran the trial with 100 patients with the starting dose 0.8.
Every design was tuned anew for each starting dose and reported on the same random curves (Table~\ref{tab:supp_v4_one_start}).
The fixed design, the fixed design with one interim analysis and the fixed design with the LAGO final rule give every dose from the first block of patients, so their results do not depend on the starting dose.

With the starting dose 0.6, the difference of the LAGO design on stages of patients from the fixed design was \ensuremath{+}0.028 (0.004, 0.053) with 100 patients and \ensuremath{+}0.038 (0.013, 0.064) with 200.
With the starting dose 0.4, it was \ensuremath{+}0.018 (\ensuremath{-}0.007, 0.043) with 100 patients and \ensuremath{+}0.015 (\ensuremath{-}0.010, 0.040) with 200.
With the starting dose 0.8 and 100 patients, it was \ensuremath{+}0.024 (\ensuremath{-}0.001, 0.049).
With the starting dose 0.8, the correlated Beta design had a correct selection of 0.307 and a difference from the fixed design of \ensuremath{+}0.026 (0.002, 0.050).
In these kinds of trial, the continual and quasi-likelihood designs were not run at the starting doses 0.4 and 0.8 with the tuning options and the final rule of Section~\ref{sec:S_tuning}, so Table~\ref{tab:supp_v4_one_start} does not list them.
With the starting dose 0.4 and 100 patients, 160 curves have the goal dose below 0.4, 585 at 0.4 and 1,052 above it.
The LAGO design on stages of patients selected a correct dose in 0.610 of the trials with the goal at the starting dose and in 0.105 with the goal above it.
With the starting dose 0.6, these proportions were 0.404 and 0.072.

Do the results of the two kinds of trial with a better design hold at other starting doses?
We ran both kinds of trial again with the planned starting doses 0.4 and 0.8, and every adaptive design was tuned anew for each of them (Table~\ref{tab:supp_onedrug_start}).
We added these trials after results had been seen.
With the starting dose 0.4 or 0.8, no adaptive design was better than every fixed design in either kind of trial.
With 300 patients and delay 0.50, the difference of the LAGO design on stages of patients from the fixed design was \ensuremath{+}0.062 (0.013) at the starting dose 0.6, \ensuremath{+}0.002 (0.013) at 0.4 and \ensuremath{+}0.013 (0.014) at 0.8.
With 10 dose levels, it was \ensuremath{+}0.074 (0.012), \ensuremath{+}0.045 (0.012) and \ensuremath{+}0.033 (0.012) at the same three starting doses.
The difference of the continual design with 10 dose levels was \ensuremath{+}0.078 (0.012), \ensuremath{+}0.055 (0.012) and \ensuremath{+}0.052 (0.012).
Of the three starting doses that we ran, both results therefore hold only at the planned one, 0.6.
We did not run these starting doses in the kinds of trial without a better design, except for the planned trial and the trial with 200 patients described above.

\subsection{Trials of one drug: a second distribution of random curves}\label{sec:S_further-curves}

Do the comparisons hold on random curves drawn from another distribution?
We drew a second set of 5,000 random curves that differ from those of Section~\ref{sec:S_sim-trials} in three ranges.
The ED50 is uniform on 0.3 to 1.5 instead of 0.1 to 1.0, and the effect at dose 1.0 is uniform on 0 to 0.35 instead of 0 to 0.45.
The placebo response probability is uniform on 0.20 to 0.35 instead of 0.15 to 0.35.
Every design of the trials with 100, 200 and 300 patients, delay 0.25 and continued enrollment was run on these curves with the constants tuned on curves of the first kind, without new tuning (Table~\ref{tab:supp_v4_one_curves}).

Of the second curves, 0.245 have a goal dose, against 0.359 of the first.
The goal dose is below the starting dose 0.6 in 0.153 of the second curves with a goal, against 0.415 of the first.
Every design selected a correct dose less often on the second curves than on the first.
The difference of the LAGO design on stages of patients from the fixed design on the second curves was \ensuremath{-}0.014 (\ensuremath{-}0.043, 0.015) with 100 patients, \ensuremath{+}0.037 (0.006, 0.068) with 200 and \ensuremath{+}0.031 (\ensuremath{-}0.001, 0.063) with 300.
On the first curves, these differences were \ensuremath{+}0.028, \ensuremath{+}0.038 and \ensuremath{+}0.047.
With 300 patients, the three-stage design, the continual design and the correlated Beta design selected a correct dose less often than the fixed design on the second curves, with differences of \ensuremath{-}0.039, \ensuremath{-}0.016 and \ensuremath{-}0.034.
The fixed design with the LAGO final rule selected a correct dose more often than the fixed design on the second curves with 200 and 300 patients, by \ensuremath{+}0.029 (0.012, 0.047) and \ensuremath{+}0.029 (0.011, 0.048).
On the second curves, the difference of the LAGO design on stages of patients from the fixed design with the LAGO final rule was \ensuremath{-}0.006 (\ensuremath{-}0.033, 0.022) with 100 patients, \ensuremath{+}0.007 (\ensuremath{-}0.023, 0.038) with 200 and \ensuremath{+}0.002 (\ensuremath{-}0.029, 0.032) with 300.
On these curves, most of the gain of the LAGO design on stages of patients over the fixed design with 200 and 300 patients thus came from its final rule, and its allocation was not shown to add to it.

\subsection{Trials of one drug: repeating the tuning}\label{sec:S_further-tuning}

How much do the differences from the fixed design depend on the random draws of the tuning?
In the planned trial, we repeated the whole tuning five times for the fixed design, the LAGO design on stages of patients, the three-stage design and the continual design.
Each repetition used new simulated trials in the tuning scenarios without a goal and new random tuning curves, and chose the setting and the cutoff of each design anew.
All tunings were reported on the same random curves (Table~\ref{tab:supp_v4_one_tuning}).

The difference of the LAGO design on stages of patients from the fixed design was above 0 in all six tunings, with a mean of \ensuremath{+}0.033, a range of \ensuremath{+}0.006 to \ensuremath{+}0.058 and a standard deviation of 0.022.
Its paired interval was above 0 in four of the six tunings.
For the three-stage design, the mean difference was \ensuremath{+}0.002, with standard deviation 0.013 and no interval above 0.
For the continual design, the mean difference was \ensuremath{+}0.022, with standard deviation 0.023 and an interval above 0 in four of the tunings.
For each of the three designs, the standard deviation of the difference over the tunings was larger than its mean Monte Carlo standard error.
This mean error was 0.013 for the LAGO design on stages of patients, 0.012 for the three-stage design and 0.013 for the continual design.
A difference reported from one tuning therefore varies from tuning to tuning by more than its Monte Carlo standard error shows.
Over the six tunings, the fixed design, the LAGO design on stages of patients and the three-stage design each chose four different settings, and the continual design chose five.

We repeated the whole tuning five times in the same way, for the fixed design and the LAGO design on stages of patients only, in three more kinds of trial with delay 0.25 and continued enrollment: with 60, 200 and 300 patients (Table~\ref{tab:supp_v5_tuning}).
Every one of these tunings met the limit on false selection and the limit on patients on unsafe doses.
With 60 patients, the difference of the LAGO design on stages of patients from the fixed design ranged from \ensuremath{-}0.009 to \ensuremath{+}0.047, with a standard deviation of 0.020, and its paired interval was above 0 in five of the six tunings.
With 200 patients, it ranged from \ensuremath{+}0.014 to \ensuremath{+}0.046, with a standard deviation of 0.011, and its paired interval was above 0 in five of the six tunings.
With 300 patients, it ranged from \ensuremath{+}0.037 to \ensuremath{+}0.057, with a standard deviation of 0.008, smaller than its Monte Carlo standard error of 0.013, and its paired interval was above 0 in all six tunings.

The variance between tunings enters the intervals that decide whether a design is better.
We measured it separately for each adaptive design that could be better, in the same kind of trial and against each of the three fixed designs.
Adding a variance can only widen an interval.
A design can therefore be better only if its Bonferroni interval without the variance between tunings already lies above 0 against all three fixed designs.
This condition was met in 15 combinations of a design and a kind of trial, 12 of the LAGO design on stages of patients and three of the continual design.
In two of them, the LAGO design with paused enrollment and delay 0.50, the design was not eligible because of its duration.
In each of these combinations, we ran the whole tuning of the design and of the three fixed designs 10 times, the reported tuning included (Table~\ref{tab:supp_v5_tau}).
Every one of these tunings met the limit on false selection and the limit on patients on unsafe doses.

Let $d$ be the reported difference of a design from a fixed design, $m$ its paired Monte Carlo standard error and $s^2$ the variance of the 10 differences, with divisor nine.
The widened interval is $d \pm c\,(m^2+s^2)^{1/2}$.
The critical value $c$ is the quantile $1-0.025/K$ of a $t$ distribution, where $K$ is the number of designs compared with the fixed design in the kind of trial.
Its degrees of freedom, by the approximation of Satterthwaite, are $(m^2+s^2)^2/(s^4/9)$.
The number $K$ does not count the fixed design with the LAGO final rule, and no verdict changes when it does.
We subtract no Monte Carlo error from $s^2$.
All tunings were reported on the same simulated trials, so most of their reporting noise is shared and does not enter $s^2$.
Over the designs, kinds of trial and fixed designs, $s$ ranged from 0.005 to 0.028.

Table~\ref{tab:supp_v5_widened} gives the widened intervals.
An eligible adaptive design was better than every fixed design in two of the 23 kinds of trial.
With 300 patients and delay 0.50, this was the LAGO design on stages of patients.
Its widened intervals were 0.013 to 0.111 against the fixed design, 0.013 to 0.111 against the fixed design with one interim analysis and 0.020 to 0.106 against the fixed design with the LAGO final rule.
With 10 dose levels, these were the LAGO design on stages of patients and the continual design.
Against the same three fixed designs, the lower ends were 0.022, 0.009 and 0.019 for the LAGO design and 0.013, 0.012 and 0.010 for the continual design.
In the other 21 kinds of trial, no adaptive design was better, and the fixed design is recommended.
The LAGO design on stages of patients selected a correct dose more often than the fixed design in 22 of the 23 kinds of trial, but in most of them the difference was within the uncertainty from the simulation and the tuning.

Some verdicts are close.
With 300 patients and no delay, the lower end of the interval of the LAGO design against the fixed design with the LAGO final rule was \ensuremath{-}0.0003.
Without the variance between tunings, an eligible adaptive design would be better in 11 kinds of trial.
In five kinds of trial, the widened interval against the fixed design alone was above 0.
The comparison with the other two fixed designs removes three of them, the trials with 200 and 300 patients and no delay and the trial with 200 patients, paused enrollment and delay 0.25.
The verdicts use the difference of the reported tuning.
If an interval of the same width were centered on the mean of the 10 tunings, the LAGO design would stay better in both kinds of trial, with lowest lower ends of 0.002 and 0.007.
The continual design with 10 dose levels would not stay better, with a lowest lower end of \ensuremath{-}0.021.
Its reported tuning gave the largest of its 10 differences from the fixed design, \ensuremath{+}0.078 against a mean of \ensuremath{+}0.050.

One of the two results also depends on how false selection is made equal.
The tuning makes it equal in the tuning scenarios, and on the random curves without a goal the LAGO design with 300 patients and delay 0.50 had a false selection of 0.058, against 0.028 for the fixed design.
As a check, we moved the cutoff of one of the two designs until both had the same false selection on these curves.
With 300 patients and delay 0.50, the difference of the LAGO design from the fixed design was then \ensuremath{+}0.029 (widened interval \ensuremath{-}0.021 to 0.080) when the cutoff of the fixed design was moved and \ensuremath{-}0.046 (\ensuremath{-}0.096 to 0.004) when that of the LAGO design was moved, so the LAGO design was no longer better.
With 10 dose levels, the LAGO design stayed better than each of the three fixed designs in both ways, with a lowest lower end of 0.014. We did not make this check for the continual design.
We added this check after results had been seen, and it sets the cutoffs on the curves that we use for reporting, so no verdict rests on it.

We added the allowance for the number of designs, the variance between tunings and the comparison with the second and the third fixed design after results had been seen.
Each of these three rules can only reduce the number of better designs.
Each variance comes from 10 tunings and has nine degrees of freedom, so it is itself uncertain.

\subsection{Trials of one drug with 10 dose levels: a fixed design on five of the doses}\label{sec:S_further-ten}

With 10 dose levels, do the adaptive designs also gain over the fixed design that a team would plan?
A team with 10 dose levels might give only five of them in a fixed design.
We therefore added a fixed design that gives the doses 0.2, 0.4, 0.6, 0.8 and 1.0 and is otherwise the fixed design. This design was tuned as every other design was.
A selection is correct when the selected dose is safe and its true response probability lies from 0.50 to 0.60, with the goal judged at the 10 doses for every design (Table~\ref{tab:supp_v4_one_tendose}).

The fixed design on five doses selected a correct dose in 0.272 of the trials, and the fixed design on the 10 doses in 0.237. The difference of the second from the first was \ensuremath{-}0.034 (\ensuremath{-}0.058, \ensuremath{-}0.011).
Against the fixed design on five doses, the LAGO design on stages of patients had a difference of \ensuremath{+}0.039 (0.015, 0.064) and the continual design of \ensuremath{+}0.043 (0.019, 0.068).
Both max-t intervals of a single tuning were above 0, (0.006, 0.073) and (0.009, 0.077).
The tuning of this added design was not repeated.
If the variance between tunings of each design's difference from the fixed design on the 10 doses is used in its place, with the critical value of that comparison (Section~\ref{sec:S_further-tuning}), the intervals are \ensuremath{-}0.013 to 0.091 for the LAGO design on stages of patients and \ensuremath{-}0.022 to 0.108 for the continual design.
Neither design was therefore shown to be better than the fixed design on five of the doses.
Against the fixed design with one interim analysis on the 10 doses, their widened lower ends were 0.009 and 0.012.
Against the fixed design on the 10 doses, their differences were \ensuremath{+}0.074 and \ensuremath{+}0.078.
Their differences from the fixed design on five doses were thus 0.53 and 0.56 times their differences from the fixed design on the 10 doses.

\subsection{Center trials: the stage term, the final rule and the allocation of the LAGO designs}\label{sec:S_further-ctrrule}

In the center trials, how do the outcome model, the final rule and the allocation change the correct selection of a design?
A design whose outcome model has a term for each stage estimates more coefficients than the same design without this term.
The tuning therefore chose for the fixed factorial design, factorial screening, then roll-out, and the LAGO designs alike whether the model has a stage term (Section~\ref{sec:S_sim-designs}).
We added this option after we had seen results in which the fixed factorial design and factorial screening always had a stage term and the LAGO designs with two and with three stages never had one.

To separate the final rule from the allocation, we added a design, called the fixed factorial with the LAGO final rule, that allocates centers as the fixed factorial design does and selects a package as the LAGO designs do.
It computes a path of cheapest packages from its fitted model and selects the first package on this path whose one-sided Wald lower bound for the outcome probability reaches 0.60.
The bound uses either the model-based variance or the CR2 variance by center.
The tuning chose the variance and the stage term and set the confidence level as for every other design.
Table~\ref{tab:supp_v4_ctr_rule} compares it with the fixed factorial design, and Table~\ref{tab:supp_v4_ctr_alloc} compares each LAGO design with it.

The fixed factorial with the LAGO final rule selected a correct package more often than the fixed factorial design, with a paired interval above 0, in three of the six kinds of center trial.
These are the main center trial at intracluster correlation 0.10, with a difference of \ensuremath{+}0.027, the main center trial at 0.362, with \ensuremath{+}0.031, and the larger center trial at 0.10, with \ensuremath{+}0.023.
In the larger center trial at 0.02, it selected a correct package less often, with a difference of \ensuremath{-}0.073 (\ensuremath{-}0.085, \ensuremath{-}0.062).
Its shortfall was higher than that of the fixed factorial design in every kind of center trial, by \ensuremath{+}0.033 to \ensuremath{+}0.113.
The excess was more than the allowance of 0.05 in four of the six, all but the main center trial at 0.10 and at 0.362.
In these two kinds of trial, the fixed factorial with the LAGO final rule counts as a fixed design with which every adaptive design is compared, and it is the recommended design.
In the main center trial at 0.10, its excess shortfall was within the allowance in only one of 10 tunings, the reported one.
The choice between the two fixed designs is therefore uncertain there, but no adaptive design was better than the fixed factorial design in that kind of trial either.

Against the fixed factorial with the LAGO final rule, the LAGO designs selected a correct package more often, with a paired interval above 0, only at intracluster correlation 0.02.
There, the difference of the LAGO design with three stages was \ensuremath{+}0.037 (0.018, 0.056) in the main center trial and \ensuremath{+}0.073 (0.055, 0.091) in the larger one.
For the LAGO design with two stages, the difference was 0.000 (\ensuremath{-}0.020, 0.019) in the main center trial and \ensuremath{+}0.091 (0.073, 0.110) in the larger one.
At intracluster correlations 0.10 and 0.362, the difference of the LAGO design with three stages ranged from \ensuremath{-}0.023 to \ensuremath{-}0.007, with an interval below 0 in three of the four kinds of center trial.
At these correlations, the difference of the LAGO design with two stages ranged from \ensuremath{-}0.047 to \ensuremath{-}0.032, with an interval below 0 in all four.

The LAGO design with three stages was better than the fixed designs only in the main center trial at 0.02, where its difference from the fixed factorial design was \ensuremath{+}0.038.
Of this difference, \ensuremath{+}0.001 (MCSE 0.006) came from the final rule and \ensuremath{+}0.037 (MCSE 0.010) from the allocation.
In the larger center trial at 0.02, the final rule changed correct selection by \ensuremath{-}0.073 and the allocation with three stages by \ensuremath{+}0.073, so the two effects offset each other.

\paragraph{Results when the outcome drifts over the stages.}
In Scenario~5, the log odds of the outcome in every center rise by 0.3 from the first to the last stage.
The true outcome probability of a package is defined without this rise.
A model without a stage term is fitted to the outcomes of all stages together, so its fitted outcome probability includes part of the rise, and the design can select a package whose true outcome probability is below the goal.
In the main center trial at 0.02, factorial screening, then roll-out, selected a package below the goal in 0.856 of the trials of this scenario, against 0.623 for the fixed factorial design and 0.843 for the LAGO design with three stages.
In the larger center trial at 0.10, these shortfalls were 0.642, 0.423 and 0.645.
In the larger center trial at 0.02, they were 0.995, 0.880 and 0.980, so the fixed factorial design, which is recommended there, also fell short of the goal in most trials.
In the main center trial at 0.10, they were 0.268, 0.269 and 0.417.
At 0.362, they were 0.088, 0.117 and 0.236 in the main center trial, where the fixed factorial design has a stage term, and 0.179, 0.199 and 0.308 in the larger one.
The Monte Carlo standard error of each of these shortfalls is at most 0.012, and Table~\ref{tab:supp_v5_scen_ctr} gives the results of every design in this scenario.
The recommendation of factorial screening, then roll-out, therefore assumes that the outcome does not drift over the stages.
The tuning could not take this risk into account, because no tuning scenario and no random tuning model has a drift.

\subsection{Center trials: intracluster correlation 0.362 with matched effects}\label{sec:S_further-icc}

Is the lower correct selection of every design at intracluster correlation 0.362 due to the variance between centers or to the smaller effects of the packages on the probability scale?
At a higher intracluster correlation, the same conditional effects give smaller marginal effects, averaged over the centers.
We multiplied every conditional effect of the model that generates the outcomes at 0.362 by one factor, chosen so that the effect that gives the marginal outcome probability 0.60 at 0.10 also gives 0.60 at 0.362.
Over the packages of every scenario of these trials, the marginal outcome probabilities then differ from those at 0.10 by at most 0.0063.
The goal package is the same as at 0.10 in every scenario except Scenario~9, in which it lies one step away on the grid of packages.
The same 4,472 random center models as at 0.10 have a goal package, against 4,140 at 0.362 without the matching.
Every design was tuned anew in the main and the larger center trial (Table~\ref{tab:supp_v4_ctr_icc}).

With matched effects, correct selection changed by \ensuremath{-}0.002 to \ensuremath{+}0.030 over the designs, and it stayed below that at 0.10 for every design.
For the LAGO design with three stages, it was 0.081 in the main center trial, against 0.067 without the matching and 0.198 at 0.10.
In the larger center trial, it was 0.141, against 0.123 and 0.356.
For no design did the matching recover more than 21\% of the difference in correct selection between 0.10 and 0.362.
The lower correct selection at 0.362 is therefore due mainly to the variance between centers, not to the smaller marginal effects.
With matched effects, no adaptive design was better than the fixed designs in the main or the larger center trial, at any of the three limits.
In the larger center trial at the limit 0.20, the simultaneous interval of factorial screening, then roll-out, lay above 0 with the reported tuning alone, but it included 0 once the variance over 10 tunings was added (Section~\ref{sec:S_further-ctrtuning}).
At the limit 0.10, the differences of the LAGO design with three stages from the fixed factorial design were \ensuremath{-}0.004 (\ensuremath{-}0.015, 0.007) in the main center trial and \ensuremath{-}0.005 (\ensuremath{-}0.019, 0.009) in the larger one.
Those of factorial screening, then roll-out, were \ensuremath{-}0.041 (\ensuremath{-}0.051, \ensuremath{-}0.031) and \ensuremath{-}0.021 (\ensuremath{-}0.034, \ensuremath{-}0.008).
The fixed factorial with the LAGO final rule had the highest correct selection in both, with differences of \ensuremath{+}0.019 and \ensuremath{+}0.016, but its shortfall exceeded the allowance in both.
At the limit 0.10, the fixed factorial design is recommended in both.

\subsection{Center trials: repeating the tuning}\label{sec:S_further-ctrtuning}

How much do the differences from the fixed factorial design depend on the random draws of the tuning?
We repeated the whole tuning nine times in five of the six kinds of center trial, so that each has 10 tunings with the reported one.
Each repetition used new simulated trials in the tuning scenarios without a goal package and new random tuning models, and it chose every tuning constant anew (Table~\ref{tab:supp_v4_ctr_tuning}).
We repeated the tuning of both fixed designs and of every adaptive design whose simultaneous interval with the reported tuning alone lay above 0 at one of the three limits.
An adaptive design whose interval does not lie above 0 without the variance between tunings cannot be better with it.
In the main center trial at 0.362, no adaptive design had an interval above 0, so no tuning was repeated there.

A design is better when the lower end of its interval lies above 0 against every fixed design with which it is compared.
The interval is $d \pm c\,(m^2+\tau^2)^{1/2}$, where $d$ is the difference with the reported tuning, $m$ is its paired Monte Carlo standard error and $\tau^2$ is the variance of the differences over the 10 tunings of that design in that kind of trial, with divisor nine.
The critical value $c$ is the quantile of the $t$ distribution at $1-0.025/K$, where $K$ is the number of designs compared with the fixed factorial design in the kind of trial.
Its degrees of freedom are $(m^2+\tau^2)^2/\{\tau^4/(n-1)\}$, where $n$ is the number of tunings.
We added the variance between tunings and the comparison with both fixed designs after the results had been seen.

At the limit 0.10 in the main center trial at 0.02, the difference of factorial screening, then roll-out, from the fixed factorial design had a mean of \ensuremath{+}0.129 over the 10 tunings, a range of \ensuremath{+}0.121 to \ensuremath{+}0.140 and a standard deviation of 0.005.
Its interval was 0.104 to 0.158.
In the larger center trial at 0.10, the mean was \ensuremath{+}0.111, the range \ensuremath{+}0.097 to \ensuremath{+}0.120, the standard deviation 0.007 and the interval 0.072 to 0.131.
For the LAGO design with three stages in the main center trial at 0.02, the mean was \ensuremath{+}0.033, the range \ensuremath{+}0.021 to \ensuremath{+}0.044, the standard deviation 0.008 and the interval 0.005 to 0.071.
This lower end is close to 0, and an interval of the same width around the mean over the tunings would have a lower end of \ensuremath{-}0.0001.
In the larger center trial at 0.02, the shortfall of factorial screening, then roll-out, was more than 0.05 above that of the fixed factorial design in seven of the 10 tunings, and its interval was \ensuremath{-}0.013 to 0.050.

At the limit 0.10, the variance between tunings changed no verdict, and an adaptive design was better in two of the six kinds of center trial with and without it.
At the limit 0.05, an adaptive design was better in two kinds of center trial, and at 0.20 in five.
Factorial screening, then roll-out, was better in each of these kinds of trial, and it is recommended in each if the outcome is not expected to drift over the stages.
The LAGO design with three stages was also better at 0.05 in the main center trial at 0.02, and it was not recommended there.

\subsection{Center trials: the allowance for shortfall}\label{sec:S_further-allow}

Does the recommendation depend on the allowance of 0.05 for shortfall?
We applied the first step of the recommendation with the allowances 0.02, 0.03, 0.05 and 0.10, at the limit 0.10 (Table~\ref{tab:supp_v4_ctr_allow}).
The best design was the same at every allowance in every kind of center trial.
Whether the best design was recommended by the first step or was a trade-off did depend on the allowance.
The best design was a trade-off at the allowance 0.02 in three of the six kinds of center trial and at 0.05 in one, and the first step recommended it in all six at 0.10.
In the two kinds of trial in which factorial screening, then roll-out, is recommended, the first step recommended it at every allowance.
The larger center trial at intracluster correlation 0.02 is the kind of trial in which the best design was a trade-off at 0.05.
The best design there was factorial screening, then roll-out, and its shortfall was 0.347, against 0.289 for the fixed factorial design.
With the allowance 0.10, the first step would recommend it there, but the second step would not, because its interval included 0.

\subsection{Final tests and Monte Carlo error}\label{sec:S_further-test}

Does the final test keep its level when no dose or package has an effect, and how large is the Monte Carlo error of correct selection?
In the trials of one drug, the probability of a false positive conclusion in Scenario~0 (Section~\ref{sec:S_sim-measures}) was at most 0.0092, for the quasi-likelihood design with 60 patients, no delay and continued enrollment.
In the center trials, the final test compares the intervention centers with the control centers.
Table~\ref{tab:supp_v4_ctr_test} gives its rejection rate in Scenario~0, in which no package has an effect.
In the main center trial at intracluster correlation 0.02, the rejection rates were 0.022 to 0.025, at most the level 0.025.
In the larger center trial, whose test level is 0.020, the rates at intracluster correlation 0.02 were 0.022 to 0.023.
At 0.10, the rates were 0.025 to 0.027 in the main center trial and 0.026 to 0.027 in the larger one.
At 0.362, they were 0.030 to 0.033 and 0.031 to 0.032.
The test with the CR2 variance thus rejected more often than its level in five of the six kinds of center trial, all but the main center trial at 0.02. The largest excess, 0.012, was in the larger center trial at 0.362. Its rejection rate was more than two Monte Carlo standard errors above the level in three of them, for every design (Section~\ref{sec:S_tabnotes1}, note j).
With matched effects, the rates are the same, because Scenario~0 has no effect to match.

Over the designs and kinds of center trial, the Monte Carlo standard error of correct selection was at most 0.0112 in the numbered scenarios with a goal package.
Over all random center models with a goal package, it was at most 0.0075.
When the random center models were split by the position of the goal package, it was at most 0.0252 in the smallest group.

\subsection{Center trials: differences from the fixed factorial design when all designs are compared at once}\label{sec:S_further-ctrmult}

Do the intervals for the differences from the fixed factorial design still lie above 0 when they hold jointly for all designs of a kind of center trial?
Table~\ref{tab:supp_v4_ctr_simul} gives the paired, Bonferroni and max-t intervals, defined as in Section~\ref{sec:S_further-mult}, at the limit 0.10.
Of the seven differences from the fixed factorial design with a paired interval above 0, six also had a Bonferroni and a max-t interval above 0.
The difference that did not was that of factorial screening, then roll-out, in the larger center trial at intracluster correlation 0.02.
Of the six, three are differences of the fixed factorial with the LAGO final rule, two are of factorial screening, then roll-out, and one is of the LAGO design with three stages.
These intervals use the reported tuning alone, and Section~\ref{sec:S_further-ctrtuning} adds the variance between tunings.

\subsection{Correct selection in each numbered scenario}\label{sec:S_further-scen}

How does each design do in each numbered scenario, given that the mean over the scenarios hides the differences between scenarios?
Tables~\ref{tab:supp_v5_scen_one}, \ref{tab:supp_v5_scen_two} and~\ref{tab:supp_v5_scen_ctr} give the correct selection of every design in every numbered scenario with a goal, with its Monte Carlo standard error, in every kind of trial of one drug, every kind of trial of two drugs and every kind of center trial.
Each scenario was run in 2,000 simulated trials, with the constants chosen by the tuning in the kind of trial.
With 300 patients and delay 0.25, in Scenario~5 the LAGO design on stages of patients selected a correct dose in 0.429 of the trials, against 0.564 for the fixed design and 0.642 for the three-stage design.
In Scenario~2 of the planned trial, it selected a correct dose in 0.000 of the trials, against 0.070 for the fixed design.

\begingroup\scriptsize\setlength{\tabcolsep}{5pt}
\begin{longtable}{@{}>{\raggedright\arraybackslash}p{4.2cm}rrrrrr@{}}
\caption{Trials of one drug: where the selections fall, on the random curves with a goal}\label{tab:supp_v4_one_cat}\\
\toprule
Design & \shortstack{Kinds\\of trial} & None & \shortstack{Below\\the goal} & Correct & \shortstack{Above\\the window} & Unsafe \\
\midrule
\endfirsthead
\multicolumn{7}{@{}l}{\textit{(continued)}}\\
\toprule
Design & \shortstack{Kinds\\of trial} & None & \shortstack{Below\\the goal} & Correct & \shortstack{Above\\the window} & Unsafe \\
\midrule
\endhead
\midrule\multicolumn{7}{r@{}}{\textit{(continued on the next page)}}\\
\endfoot
\bottomrule
\endlastfoot
\addlinespace\multicolumn{7}{@{}l}{\makebox[0pt][l]{\textit{Mean over the kinds of trial in which the design was run}}}\\*
Fixed design & 23 & 0.462 & 0.082 & 0.339 & 0.110 & 0.008\\*
Fixed design with one interim analysis & 23 & 0.458 & 0.078 & 0.336 & 0.117 & 0.011\\
Fixed design with the LAGO final rule & 23 & 0.481 & 0.043 & 0.335 & 0.131 & 0.011\\
LAGO design on stages of patients & 23 & 0.437 & 0.058 & 0.382 & 0.119 & 0.005\\
Three-stage design & 23 & 0.444 & 0.101 & 0.351 & 0.095 & 0.008\\
Continual design & 19 & 0.428 & 0.109 & 0.359 & 0.096 & 0.008\\
Correlated Beta design & 19 & 0.462 & 0.097 & 0.343 & 0.091 & 0.006\\
Stochastic approximation design & 19 & 0.544 & 0.079 & 0.305 & 0.069 & 0.002\\
Quasi-likelihood design & 23 & 0.586 & 0.118 & 0.240 & 0.052 & 0.004\\
Randomization among listed doses & 17 & 0.440 & 0.092 & 0.294 & 0.163 & 0.011\\
\addlinespace\multicolumn{7}{@{}l}{\makebox[0pt][l]{\textit{100 patients, delay 0.25, enrollment continues (planned trial)}}}\\*
Fixed design & 1 & 0.514 & 0.075 & 0.280 & 0.122 & 0.008\\*
Fixed design with one interim analysis & 1 & 0.505 & 0.067 & 0.288 & 0.129 & 0.012\\
Fixed design with the LAGO final rule & 1 & 0.533 & 0.034 & 0.270 & 0.149 & 0.013\\
LAGO design on stages of patients & 1 & 0.499 & 0.048 & 0.309 & 0.141 & 0.003\\
Three-stage design & 1 & 0.497 & 0.097 & 0.298 & 0.100 & 0.008\\
Continual design & 1 & 0.469 & 0.095 & 0.328 & 0.099 & 0.009\\
Correlated Beta design & 1 & 0.516 & 0.076 & 0.296 & 0.108 & 0.004\\
Stochastic approximation design & 1 & 0.608 & 0.068 & 0.250 & 0.070 & 0.003\\
Quasi-likelihood design & 1 & 0.634 & 0.121 & 0.198 & 0.043 & 0.003\\*
Randomization among listed doses & 1 & 0.522 & 0.081 & 0.234 & 0.152 & 0.011\\
\end{longtable}
\par\noindent{\scriptsize Each entry is a proportion of the simulated trials on the random dose-response curves with a goal dose. None: no dose was selected. Below the goal: the selected dose is safe and its true response probability is below 0.50. Correct: as in Section~\ref{sec:S_sim-measures}. Above the window: the selected dose is safe and its true response probability is above 0.60. Unsafe: the true toxicity probability of the selected dose is above 0.30. The five proportions add to 1. Every design has the constants chosen by the tuning of Section~\ref{sec:S_tuning}, at the limit of each kind of trial. The fixed design with the LAGO final rule is described in Section~\ref{sec:S_further-rule}.\par}
\endgroup
\begingroup\scriptsize\setlength{\tabcolsep}{5pt}
\begin{longtable}{@{}>{\raggedright\arraybackslash}p{4.6cm}rrr@{}}
\caption{Trials of one drug: correct selection by whether the goal dose is below, at or above the planned starting dose 0.6}\label{tab:supp_v4_one_goalpos}\\
\toprule
Design & \shortstack{Goal below 0.6\\(745 curves)} & \shortstack{Goal at 0.6\\(596 curves)} & \shortstack{Goal above 0.6\\(456 curves)} \\
\midrule
\endfirsthead
\multicolumn{4}{@{}l}{\textit{(continued)}}\\
\toprule
Design & \shortstack{Goal below 0.6\\(745 curves)} & \shortstack{Goal at 0.6\\(596 curves)} & \shortstack{Goal above 0.6\\(456 curves)} \\
\midrule
\endhead
\midrule\multicolumn{4}{r@{}}{\textit{(continued on the next page)}}\\
\endfoot
\bottomrule
\endlastfoot
\addlinespace\multicolumn{4}{@{}l}{\makebox[0pt][l]{\textit{100 patients, delay 0.25, enrollment continues (planned trial)}}}\\*
Fixed design & 0.366 (0.018) & 0.258 (0.018) & 0.169 (0.018)\\*
Fixed design with one interim analysis & 0.376 (0.018) & 0.258 (0.018) & 0.182 (0.018)\\
Fixed design with the LAGO final rule & 0.303 (0.017) & 0.292 (0.019) & 0.189 (0.018)\\
LAGO design on stages of patients & 0.377 (0.018) & 0.404 (0.020) & 0.072 (0.012)\\
Three-stage design & 0.389 (0.018) & 0.289 (0.019) & 0.160 (0.017)\\
Continual design & 0.452 (0.018) & 0.280 (0.018) & 0.186 (0.018)\\
Correlated Beta design & 0.396 (0.018) & 0.285 (0.019) & 0.147 (0.017)\\
Stochastic approximation design & 0.357 (0.018) & 0.267 (0.018) & 0.055 (0.011)\\
Quasi-likelihood design & 0.239 (0.016) & 0.201 (0.016) & 0.127 (0.016)\\
Randomization among listed doses & 0.234 (0.016) & 0.319 (0.019) & 0.123 (0.015)\\
\addlinespace\multicolumn{4}{@{}l}{\makebox[0pt][l]{\textit{300 patients, delay 0.50, enrollment continues}}}\\*
Fixed design & 0.605 (0.018) & 0.436 (0.020) & 0.265 (0.021)\\*
Fixed design with one interim analysis & 0.605 (0.018) & 0.436 (0.020) & 0.265 (0.021)\\
Fixed design with the LAGO final rule & 0.497 (0.018) & 0.515 (0.020) & 0.336 (0.022)\\
LAGO design on stages of patients & 0.589 (0.018) & 0.581 (0.020) & 0.346 (0.022)\\
Three-stage design & 0.634 (0.018) & 0.446 (0.020) & 0.283 (0.021)\\
Continual design & 0.601 (0.018) & 0.477 (0.020) & 0.318 (0.022)\\
Correlated Beta design & 0.565 (0.018) & 0.433 (0.020) & 0.248 (0.020)\\
Stochastic approximation design & 0.530 (0.018) & 0.482 (0.020) & 0.184 (0.018)\\*
Quasi-likelihood design & 0.466 (0.018) & 0.280 (0.018) & 0.191 (0.018)\\
\end{longtable}
\par\noindent{\scriptsize Each entry is the proportion of simulated trials that selected a correct dose, with its Monte Carlo standard error in parentheses, over the random dose-response curves whose goal dose is below, at or above the planned starting dose 0.6. The two kinds of trial have the same curves. The limit on false selection is 0.10.\par}
\endgroup
\begingroup\scriptsize\setlength{\tabcolsep}{5pt}
\begin{longtable}{@{}>{\raggedright\arraybackslash}p{4.6cm}rrrr@{}}
\caption{Trials of one drug with continued enrollment: difference in correct selection from the fixed design, with paired, Bonferroni and max-t intervals of a single tuning}\label{tab:supp_v4_one_paired}\\
\toprule
Design & Difference & \shortstack{Paired 95\%\\interval} & \shortstack{Bonferroni\\interval} & \shortstack{Max-t\\interval} \\
\midrule
\endfirsthead
\multicolumn{5}{@{}l}{\textit{(continued)}}\\
\toprule
Design & Difference & \shortstack{Paired 95\%\\interval} & \shortstack{Bonferroni\\interval} & \shortstack{Max-t\\interval} \\
\midrule
\endhead
\midrule\multicolumn{5}{r@{}}{\textit{(continued on the next page)}}\\
\endfoot
\bottomrule
\endlastfoot
\addlinespace\multicolumn{5}{@{}l}{\makebox[0pt][l]{\textit{60 patients, delay 0}}}\\*
LAGO design on stages of patients & \ensuremath{+}0.031 & (0.008, 0.053) & (\ensuremath{-}0.0001, 0.061) & (0.001, 0.061)\\*
Three-stage design & \ensuremath{+}0.027 & (0.003, 0.050) & (\ensuremath{-}0.005, 0.059) & (\ensuremath{-}0.004, 0.058)\\
Continual design & \ensuremath{-}0.011 & (\ensuremath{-}0.033, 0.011) & (\ensuremath{-}0.041, 0.019) & (\ensuremath{-}0.041, 0.018)\\
\addlinespace\multicolumn{5}{@{}l}{\makebox[0pt][l]{\textit{60 patients, delay 0.25}}}\\*
LAGO design on stages of patients & \ensuremath{+}0.045 & (0.022, 0.068) & (0.013, 0.077) & (0.014, 0.076)\\*
Three-stage design & \ensuremath{+}0.012 & (\ensuremath{-}0.011, 0.035) & (\ensuremath{-}0.019, 0.044) & (\ensuremath{-}0.018, 0.043)\\
Continual design & \ensuremath{+}0.031 & (0.008, 0.055) & (\ensuremath{-}0.001, 0.063) & (\ensuremath{-}0.0001, 0.062)\\
\addlinespace\multicolumn{5}{@{}l}{\makebox[0pt][l]{\textit{60 patients, delay 0.50}}}\\*
LAGO design on stages of patients & \ensuremath{+}0.047 & (0.025, 0.069) & (0.017, 0.078) & (0.018, 0.077)\\*
Three-stage design & \ensuremath{+}0.013 & (\ensuremath{-}0.008, 0.035) & (\ensuremath{-}0.016, 0.043) & (\ensuremath{-}0.016, 0.042)\\
Continual design & \ensuremath{+}0.041 & (0.018, 0.063) & (0.009, 0.072) & (0.010, 0.071)\\
\addlinespace\multicolumn{5}{@{}l}{\makebox[0pt][l]{\textit{100 patients, delay 0}}}\\*
LAGO design on stages of patients & \ensuremath{+}0.045 & (0.020, 0.069) & (0.010, 0.079) & (0.011, 0.078)\\*
Three-stage design & \ensuremath{+}0.027 & (0.002, 0.051) & (\ensuremath{-}0.007, 0.060) & (\ensuremath{-}0.006, 0.060)\\
Continual design & \ensuremath{+}0.014 & (\ensuremath{-}0.010, 0.039) & (\ensuremath{-}0.020, 0.049) & (\ensuremath{-}0.019, 0.048)\\
\addlinespace\multicolumn{5}{@{}l}{\makebox[0pt][l]{\textit{100 patients, delay 0.25}}}\\*
LAGO design on stages of patients & \ensuremath{+}0.028 & (0.004, 0.053) & (\ensuremath{-}0.006, 0.063) & (\ensuremath{-}0.005, 0.062)\\*
Three-stage design & \ensuremath{+}0.017 & (\ensuremath{-}0.007, 0.041) & (\ensuremath{-}0.016, 0.050) & (\ensuremath{-}0.015, 0.050)\\
Continual design & \ensuremath{+}0.047 & (0.023, 0.072) & (0.013, 0.082) & (0.014, 0.081)\\
\addlinespace\multicolumn{5}{@{}l}{\makebox[0pt][l]{\textit{100 patients, delay 0.50}}}\\*
LAGO design on stages of patients & \ensuremath{+}0.033 & (0.009, 0.058) & (\ensuremath{-}0.001, 0.067) & (0.0002, 0.067)\\*
Three-stage design & \ensuremath{-}0.002 & (\ensuremath{-}0.025, 0.021) & (\ensuremath{-}0.034, 0.030) & (\ensuremath{-}0.034, 0.029)\\
Continual design & \ensuremath{+}0.027 & (0.004, 0.051) & (\ensuremath{-}0.006, 0.060) & (\ensuremath{-}0.005, 0.060)\\
\addlinespace\multicolumn{5}{@{}l}{\makebox[0pt][l]{\textit{200 patients, delay 0}}}\\*
LAGO design on stages of patients & \ensuremath{+}0.058 & (0.032, 0.083) & (0.022, 0.093) & (0.023, 0.093)\\*
Three-stage design & \ensuremath{+}0.001 & (\ensuremath{-}0.026, 0.027) & (\ensuremath{-}0.036, 0.037) & (\ensuremath{-}0.035, 0.036)\\
Continual design & \ensuremath{+}0.019 & (\ensuremath{-}0.007, 0.044) & (\ensuremath{-}0.017, 0.055) & (\ensuremath{-}0.016, 0.054)\\
\addlinespace\multicolumn{5}{@{}l}{\makebox[0pt][l]{\textit{200 patients, delay 0.25}}}\\*
LAGO design on stages of patients & \ensuremath{+}0.038 & (0.013, 0.064) & (0.003, 0.074) & (0.004, 0.073)\\*
Three-stage design & \ensuremath{+}0.016 & (\ensuremath{-}0.010, 0.042) & (\ensuremath{-}0.020, 0.052) & (\ensuremath{-}0.019, 0.051)\\
Continual design & \ensuremath{+}0.022 & (\ensuremath{-}0.003, 0.048) & (\ensuremath{-}0.013, 0.058) & (\ensuremath{-}0.013, 0.057)\\
\addlinespace\multicolumn{5}{@{}l}{\makebox[0pt][l]{\textit{200 patients, delay 0.50}}}\\*
LAGO design on stages of patients & \ensuremath{+}0.054 & (0.028, 0.080) & (0.018, 0.090) & (0.019, 0.089)\\*
Three-stage design & \ensuremath{+}0.004 & (\ensuremath{-}0.021, 0.030) & (\ensuremath{-}0.031, 0.040) & (\ensuremath{-}0.031, 0.040)\\
Continual design & \ensuremath{-}0.005 & (\ensuremath{-}0.030, 0.020) & (\ensuremath{-}0.040, 0.030) & (\ensuremath{-}0.040, 0.030)\\
\addlinespace\multicolumn{5}{@{}l}{\makebox[0pt][l]{\textit{300 patients, delay 0}}}\\*
LAGO design on stages of patients & \ensuremath{+}0.067 & (0.041, 0.093) & (0.031, 0.103) & (0.032, 0.102)\\*
Three-stage design & \ensuremath{+}0.010 & (\ensuremath{-}0.016, 0.036) & (\ensuremath{-}0.025, 0.045) & (\ensuremath{-}0.024, 0.044)\\
Continual design & \ensuremath{-}0.002 & (\ensuremath{-}0.027, 0.024) & (\ensuremath{-}0.037, 0.034) & (\ensuremath{-}0.036, 0.033)\\
\addlinespace\multicolumn{5}{@{}l}{\makebox[0pt][l]{\textit{300 patients, delay 0.25}}}\\*
LAGO design on stages of patients & \ensuremath{+}0.047 & (0.021, 0.073) & (0.011, 0.082) & (0.012, 0.082)\\*
Three-stage design & \ensuremath{+}0.022 & (\ensuremath{-}0.004, 0.048) & (\ensuremath{-}0.013, 0.058) & (\ensuremath{-}0.012, 0.057)\\
Continual design & \ensuremath{+}0.013 & (\ensuremath{-}0.013, 0.038) & (\ensuremath{-}0.022, 0.048) & (\ensuremath{-}0.022, 0.047)\\
\addlinespace\multicolumn{5}{@{}l}{\makebox[0pt][l]{\textit{300 patients, delay 0.50}}}\\*
LAGO design on stages of patients & \ensuremath{+}0.062 & (0.036, 0.088) & (0.026, 0.098) & (0.027, 0.097)\\*
Three-stage design & \ensuremath{+}0.019 & (\ensuremath{-}0.007, 0.046) & (\ensuremath{-}0.017, 0.056) & (\ensuremath{-}0.016, 0.055)\\
Continual design & \ensuremath{+}0.025 & (\ensuremath{-}0.002, 0.052) & (\ensuremath{-}0.012, 0.062) & (\ensuremath{-}0.011, 0.061)\\
\addlinespace\multicolumn{5}{@{}l}{\makebox[0pt][l]{\textit{100 patients, delay 0.25, limit on false selection 0.05}}}\\*
LAGO design on stages of patients & \ensuremath{+}0.019 & (\ensuremath{-}0.002, 0.041) & (\ensuremath{-}0.011, 0.050) & (\ensuremath{-}0.010, 0.049)\\*
Three-stage design & \ensuremath{+}0.015 & (\ensuremath{-}0.007, 0.037) & (\ensuremath{-}0.015, 0.045) & (\ensuremath{-}0.014, 0.045)\\
Continual design & \ensuremath{+}0.021 & (\ensuremath{-}0.001, 0.042) & (\ensuremath{-}0.009, 0.051) & (\ensuremath{-}0.009, 0.050)\\
\addlinespace\multicolumn{5}{@{}l}{\makebox[0pt][l]{\textit{100 patients, delay 0.25, limit on false selection 0.20}}}\\*
LAGO design on stages of patients & \ensuremath{+}0.045 & (0.019, 0.070) & (0.008, 0.081) & (0.009, 0.080)\\*
Three-stage design & \ensuremath{+}0.001 & (\ensuremath{-}0.026, 0.027) & (\ensuremath{-}0.036, 0.037) & (\ensuremath{-}0.035, 0.036)\\
Continual design & \ensuremath{+}0.008 & (\ensuremath{-}0.018, 0.034) & (\ensuremath{-}0.028, 0.044) & (\ensuremath{-}0.028, 0.043)\\
\addlinespace\multicolumn{5}{@{}l}{\makebox[0pt][l]{\textit{200 patients, delay 0.25, limit on false selection 0.05}}}\\*
LAGO design on stages of patients & \ensuremath{-}0.005 & (\ensuremath{-}0.029, 0.019) & (\ensuremath{-}0.039, 0.029) & (\ensuremath{-}0.038, 0.028)\\*
Three-stage design & \ensuremath{+}0.023 & (\ensuremath{-}0.002, 0.049) & (\ensuremath{-}0.012, 0.059) & (\ensuremath{-}0.011, 0.058)\\
Continual design & \ensuremath{+}0.017 & (\ensuremath{-}0.007, 0.042) & (\ensuremath{-}0.017, 0.052) & (\ensuremath{-}0.016, 0.051)\\
\addlinespace\multicolumn{5}{@{}l}{\makebox[0pt][l]{\textit{200 patients, delay 0.25, limit on false selection 0.20}}}\\*
LAGO design on stages of patients & \ensuremath{+}0.058 & (0.032, 0.085) & (0.022, 0.095) & (0.023, 0.094)\\*
Three-stage design & \ensuremath{-}0.017 & (\ensuremath{-}0.043, 0.009) & (\ensuremath{-}0.054, 0.019) & (\ensuremath{-}0.053, 0.019)\\
Continual design & \ensuremath{+}0.004 & (\ensuremath{-}0.022, 0.030) & (\ensuremath{-}0.033, 0.041) & (\ensuremath{-}0.032, 0.040)\\
\addlinespace\multicolumn{5}{@{}l}{\makebox[0pt][l]{\textit{100 patients, delay 0.50, toxicity seen at a quarter of the response delay}}}\\*
LAGO design on stages of patients & \ensuremath{+}0.007 & (\ensuremath{-}0.017, 0.031) & (\ensuremath{-}0.027, 0.040) & (\ensuremath{-}0.026, 0.039)\\*
Three-stage design & \ensuremath{-}0.030 & (\ensuremath{-}0.054, \ensuremath{-}0.006) & (\ensuremath{-}0.063, 0.003) & (\ensuremath{-}0.062, 0.002)\\
Continual design & \ensuremath{+}0.014 & (\ensuremath{-}0.010, 0.039) & (\ensuremath{-}0.020, 0.049) & (\ensuremath{-}0.019, 0.048)\\
\addlinespace\multicolumn{5}{@{}l}{\makebox[0pt][l]{\textit{200 patients, delay 0.50, toxicity seen at a quarter of the response delay}}}\\*
LAGO design on stages of patients & \ensuremath{+}0.025 & (\ensuremath{-}0.001, 0.051) & (\ensuremath{-}0.011, 0.061) & (\ensuremath{-}0.010, 0.060)\\*
Three-stage design & \ensuremath{-}0.009 & (\ensuremath{-}0.035, 0.017) & (\ensuremath{-}0.045, 0.027) & (\ensuremath{-}0.044, 0.027)\\
Continual design & \ensuremath{+}0.005 & (\ensuremath{-}0.021, 0.031) & (\ensuremath{-}0.031, 0.041) & (\ensuremath{-}0.030, 0.040)\\
\addlinespace\multicolumn{5}{@{}l}{\makebox[0pt][l]{\textit{100 patients, delay 0.25, 10 dose levels}}}\\*
LAGO design on stages of patients & \ensuremath{+}0.074 & (0.050, 0.097) & (0.041, 0.107) & (0.042, 0.106)\\*
Three-stage design & \ensuremath{+}0.029 & (0.005, 0.052) & (\ensuremath{-}0.004, 0.061) & (\ensuremath{-}0.004, 0.061)\\*
Continual design & \ensuremath{+}0.078 & (0.054, 0.101) & (0.044, 0.111) & (0.045, 0.110)\\
\end{longtable}
\par\noindent{\scriptsize The intervals allow for the designs run besides the fixed design, seven with 60 or 300 patients and eight with 100 or 200. Each difference is the mean over the random curves with a goal of the paired difference in correct selection between the design and the fixed design, on the same simulated trials. The paired 95\% interval holds for one difference. The Bonferroni and max-t intervals hold jointly, at 95\%, for the differences from the fixed design of all designs of the kind of trial except the fixed design with the LAGO final rule. The max-t interval uses the 0.95 quantile of the largest absolute value of a normal vector with the correlation of the estimated differences. These intervals omit the variance between tunings and the comparison with the other fixed designs, so no design is called better from this table (Table~\ref{tab:supp_v5_widened}).\par}
\endgroup
\begingroup\widetablesize\setlength{\tabcolsep}{1.5pt}
\begin{longtable}{@{}>{\raggedright\arraybackslash}p{4.35cm}rrrrr@{}}
\caption{Trials of one drug: the fixed design with the LAGO final rule, against the fixed design and the LAGO design on stages of patients}\label{tab:supp_v4_one_rule}\\
\toprule
Kind of trial & \shortstack{Fixed\\design} & \shortstack{Fixed design\\with the LAGO\\final rule} & \shortstack{LAGO design\\on stages\\of patients} & \shortstack{Fixed design with the LAGO\\final rule minus fixed\\design (95\% interval)} & \shortstack{LAGO design on stages minus\\fixed design with the LAGO\\final rule (95\% interval)} \\
\midrule
\endfirsthead
\multicolumn{6}{@{}l}{\textit{(continued)}}\\
\toprule
Kind of trial & \shortstack{Fixed\\design} & \shortstack{Fixed design\\with the LAGO\\final rule} & \shortstack{LAGO design\\on stages\\of patients} & \shortstack{Fixed design with the LAGO\\final rule minus fixed\\design (95\% interval)} & \shortstack{LAGO design on stages minus\\fixed design with the LAGO\\final rule (95\% interval)} \\
\midrule
\endhead
\midrule\multicolumn{6}{r@{}}{\textit{(continued on the next page)}}\\
\endfoot
\bottomrule
\endlastfoot
60 patients, delay 0, enrollment continues & 0.228 & 0.210 & 0.258 & \ensuremath{-}0.017 (\ensuremath{-}0.033, \ensuremath{-}0.002) & \ensuremath{+}0.048 (0.026, 0.070)\\
60 patients, delay 0.25, enrollment continues & 0.220 & 0.196 & 0.265 & \ensuremath{-}0.024 (\ensuremath{-}0.039, \ensuremath{-}0.008) & \ensuremath{+}0.069 (0.046, 0.092)\\
60 patients, delay 0.50, enrollment continues & 0.200 & 0.171 & 0.248 & \ensuremath{-}0.029 (\ensuremath{-}0.044, \ensuremath{-}0.014) & \ensuremath{+}0.076 (0.055, 0.097)\\
100 patients, delay 0, enrollment continues & 0.301 & 0.284 & 0.345 & \ensuremath{-}0.017 (\ensuremath{-}0.034, 0.0002) & \ensuremath{+}0.061 (0.037, 0.085)\\
100 patients, delay 0.25, enrollment continues & 0.280 & 0.270 & 0.309 & \ensuremath{-}0.010 (\ensuremath{-}0.027, 0.007) & \ensuremath{+}0.038 (0.014, 0.062)\\
100 patients, delay 0.50, enrollment continues & 0.266 & 0.252 & 0.299 & \ensuremath{-}0.014 (\ensuremath{-}0.031, 0.003) & \ensuremath{+}0.047 (0.024, 0.070)\\
200 patients, delay 0, enrollment continues & 0.427 & 0.437 & 0.485 & \ensuremath{+}0.009 (\ensuremath{-}0.007, 0.026) & \ensuremath{+}0.048 (0.025, 0.072)\\
200 patients, delay 0.25, enrollment continues & 0.406 & 0.402 & 0.445 & \ensuremath{-}0.004 (\ensuremath{-}0.022, 0.013) & \ensuremath{+}0.043 (0.020, 0.066)\\
\end{longtable}
\par\noindent{\scriptsize The first three numeric columns give correct selection on the random curves with a goal. The last two give the paired difference in correct selection with its paired 95\% interval. The fixed design with the LAGO final rule allocates patients as the fixed design does and selects a dose as the LAGO design on stages of patients does (Section~\ref{sec:S_further-rule}). Neither fixed design pauses enrollment, so in a kind of trial with paused enrollment their entries are those of the kind of trial of the same size and delay with continued enrollment. The limit on false selection is 0.10 unless the first column gives another. The paired intervals omit the variance between tunings, which Table~\ref{tab:supp_v5_widened} includes.\par}
\endgroup
\begingroup\widetablesize\setlength{\tabcolsep}{5pt}
\begin{longtable}{@{}>{\raggedright\arraybackslash}p{4.00cm}rrrrrr@{}}
\caption{Trials of one drug: the LAGO design with one stage, which has no interim analysis}\label{tab:supp_onedrug_onestage}\\
\toprule
Kind of trial & \shortstack{Correct\\selection} & \shortstack{False,\\not used\\to tune} & \shortstack{Minus the\\fixed design\\(MCSE)} & \shortstack{Minus fixed, one\\interim analysis\\(MCSE)} & \shortstack{Minus fixed,\\LAGO final rule\\(MCSE)} & \shortstack{LAGO on stages\\minus one stage\\(MCSE)} \\
\midrule
\endfirsthead
\multicolumn{7}{@{}l}{\textit{(continued)}}\\
\toprule
Kind of trial & \shortstack{Correct\\selection} & \shortstack{False,\\not used\\to tune} & \shortstack{Minus the\\fixed design\\(MCSE)} & \shortstack{Minus fixed, one\\interim analysis\\(MCSE)} & \shortstack{Minus fixed,\\LAGO final rule\\(MCSE)} & \shortstack{LAGO on stages\\minus one stage\\(MCSE)} \\
\midrule
\endhead
\midrule\multicolumn{7}{r@{}}{\textit{(continued on the next page)}}\\
\endfoot
\bottomrule
\endlastfoot
60 patients, delay 0, enrollment continues & 0.254 & 0.053 & \ensuremath{+}0.026 (0.012) & \ensuremath{+}0.016 (0.011) & \ensuremath{+}0.043 (0.011) & \ensuremath{+}0.004 (0.011)\\
60 patients, delay 0.25, enrollment continues & 0.254 & 0.051 & \ensuremath{+}0.034 (0.012) & \ensuremath{+}0.029 (0.011) & \ensuremath{+}0.058 (0.011) & \ensuremath{+}0.011 (0.011)\\
60 patients, delay 0.50, enrollment continues & 0.248 & 0.051 & \ensuremath{+}0.047 (0.011) & \ensuremath{+}0.045 (0.011) & \ensuremath{+}0.076 (0.011) & 0.000 (0.000)\\
100 patients, delay 0, enrollment continues & 0.302 & 0.035 & \ensuremath{+}0.001 (0.012) & \ensuremath{-}0.011 (0.012) & \ensuremath{+}0.018 (0.011) & \ensuremath{+}0.043 (0.011)\\
100 patients, delay 0.25, enrollment continues & 0.284 & 0.035 & \ensuremath{+}0.003 (0.012) & \ensuremath{-}0.004 (0.012) & \ensuremath{+}0.013 (0.011) & \ensuremath{+}0.025 (0.011)\\
100 patients, delay 0.50, enrollment continues & 0.273 & 0.036 & \ensuremath{+}0.007 (0.012) & \ensuremath{+}0.007 (0.012) & \ensuremath{+}0.021 (0.011) & \ensuremath{+}0.027 (0.010)\\
200 patients, delay 0, enrollment continues & 0.454 & 0.031 & \ensuremath{+}0.026 (0.013) & \ensuremath{+}0.036 (0.013) & \ensuremath{+}0.017 (0.012) & \ensuremath{+}0.032 (0.011)\\
200 patients, delay 0.25, enrollment continues & 0.438 & 0.033 & \ensuremath{+}0.032 (0.013) & \ensuremath{+}0.055 (0.013) & \ensuremath{+}0.036 (0.012) & \ensuremath{+}0.007 (0.009)\\
\end{longtable}
\par\noindent{\scriptsize The LAGO design with one stage gives the patients not on placebo, in turn, the dose next below the planned starting dose, the starting dose and the dose next above it, and it never changes this allocation. It selects a dose by the final rule of the LAGO design on stages of patients. Its cutoff was tuned once in each kind of trial as for every other design. The columns of differences give paired differences in correct selection on the random curves with a goal, with paired Monte Carlo standard errors (MCSE). The second numeric column gives the largest false selection over Scenarios 0, 6 and 7. This version was added after results had been seen. It is not one of the published designs, it was not a candidate for recommendation, and its variance between tunings was not estimated.\par}
\endgroup
\begingroup\widetablesize\setlength{\tabcolsep}{1.9pt}
\begin{longtable}{@{}>{\raggedright\arraybackslash}p{3.13cm}rrrrrrrr@{}}
\caption{Trials of one drug: the stochastic approximation design with the LAGO final rule}\label{tab:supp_onedrug_bsalago}\\
\toprule
Kind of trial & \shortstack{Correct,\\our\\threshold} & \shortstack{Correct,\\LAGO\\final rule} & \shortstack{False,\\not used\\to tune} & \shortstack{Minus\\our threshold\\(MCSE)} & \shortstack{Minus the\\fixed design\\(MCSE)} & \shortstack{Minus fixed,\\one interim\\(MCSE)} & \shortstack{Minus fixed,\\LAGO rule\\(MCSE)} & \shortstack{Minus LAGO\\on stages\\(MCSE)} \\
\midrule
\endfirsthead
\multicolumn{9}{@{}l}{\textit{(continued)}}\\
\toprule
Kind of trial & \shortstack{Correct,\\our\\threshold} & \shortstack{Correct,\\LAGO\\final rule} & \shortstack{False,\\not used\\to tune} & \shortstack{Minus\\our threshold\\(MCSE)} & \shortstack{Minus the\\fixed design\\(MCSE)} & \shortstack{Minus fixed,\\one interim\\(MCSE)} & \shortstack{Minus fixed,\\LAGO rule\\(MCSE)} & \shortstack{Minus LAGO\\on stages\\(MCSE)} \\
\midrule
\endhead
\midrule\multicolumn{9}{r@{}}{\textit{(continued on the next page)}}\\
\endfoot
\bottomrule
\endlastfoot
60 patients, delay 0, enrollment continues & 0.163 & 0.258 & 0.059 & \ensuremath{+}0.095 (0.012) & \ensuremath{+}0.031 (0.012) & \ensuremath{+}0.020 (0.012) & \ensuremath{+}0.048 (0.012) & 0.000 (0.010)\\
60 patients, delay 0.25, enrollment continues & 0.155 & 0.252 & 0.049 & \ensuremath{+}0.097 (0.010) & \ensuremath{+}0.032 (0.011) & \ensuremath{+}0.027 (0.011) & \ensuremath{+}0.056 (0.011) & \ensuremath{-}0.013 (0.010)\\
60 patients, delay 0.50, enrollment continues & 0.175 & 0.246 & 0.060 & \ensuremath{+}0.071 (0.010) & \ensuremath{+}0.046 (0.011) & \ensuremath{+}0.043 (0.011) & \ensuremath{+}0.075 (0.010) & \ensuremath{-}0.002 (0.010)\\
100 patients, delay 0, enrollment continues & 0.240 & 0.338 & 0.053 & \ensuremath{+}0.097 (0.010) & \ensuremath{+}0.037 (0.013) & \ensuremath{+}0.026 (0.013) & \ensuremath{+}0.054 (0.013) & \ensuremath{-}0.007 (0.011)\\
100 patients, delay 0.25, enrollment continues & 0.250 & 0.350 & 0.044 & \ensuremath{+}0.100 (0.010) & \ensuremath{+}0.070 (0.012) & \ensuremath{+}0.062 (0.012) & \ensuremath{+}0.080 (0.012) & \ensuremath{+}0.041 (0.010)\\
100 patients, delay 0.50, enrollment continues & 0.252 & 0.312 & 0.040 & \ensuremath{+}0.060 (0.009) & \ensuremath{+}0.046 (0.012) & \ensuremath{+}0.046 (0.012) & \ensuremath{+}0.060 (0.012) & \ensuremath{+}0.012 (0.009)\\
200 patients, delay 0, enrollment continues & 0.349 & 0.439 & 0.036 & \ensuremath{+}0.090 (0.009) & \ensuremath{+}0.012 (0.013) & \ensuremath{+}0.021 (0.013) & \ensuremath{+}0.002 (0.013) & \ensuremath{-}0.046 (0.011)\\
200 patients, delay 0.25, enrollment continues & 0.393 & 0.456 & 0.034 & \ensuremath{+}0.063 (0.010) & \ensuremath{+}0.050 (0.013) & \ensuremath{+}0.073 (0.013) & \ensuremath{+}0.055 (0.012) & \ensuremath{+}0.012 (0.012)\\
\end{longtable}
\par\noindent{\scriptsize The patients are allocated by the stochastic approximation design. In place of the selection threshold that we added to this design, the final selection is that of the LAGO design on stages of patients. The setting and the cutoff were tuned once in each kind of trial as for every other design. The first two numeric columns give correct selection on the random curves with a goal with each of the two final rules, and the third gives the largest false selection over Scenarios 0, 6 and 7 with the LAGO final rule. The other columns give paired differences in correct selection of the version with the LAGO final rule, with paired Monte Carlo standard errors (MCSE). This version was added after results had been seen. It is not a published design, it was not a candidate for recommendation, and its variance between tunings was not estimated. No design is therefore called better from this table.\par}
\endgroup
\begingroup\widetablesize\setlength{\tabcolsep}{4.3pt}
\begin{longtable}{@{}>{\raggedright\arraybackslash}p{3.65cm}>{\raggedright\arraybackslash}p{2.26cm}>{\raggedright\arraybackslash}p{2.26cm}>{\raggedright\arraybackslash}p{3.13cm}>{\raggedright\arraybackslash}p{3.13cm}@{}}
\caption{Trials of one drug: best design and designs with a max-t interval of a single tuning above 0 against the fixed design, with the cutoffs tuned with and without the toxic tuning scenario}\label{tab:supp_v4_one_nulls}\\
\toprule
Kind of trial & \shortstack{Best design,\\three tuning\\scenarios} & \shortstack{Best design,\\toxic scenario\\left out} & \shortstack{Max-t interval of\\a single tuning above 0,\\three tuning scenarios} & \shortstack{Max-t interval of\\a single tuning above 0,\\toxic scenario left out} \\
\midrule
\endfirsthead
\multicolumn{5}{@{}l}{\textit{(continued)}}\\
\toprule
Kind of trial & \shortstack{Best design,\\three tuning\\scenarios} & \shortstack{Best design,\\toxic scenario\\left out} & \shortstack{Max-t interval of\\a single tuning above 0,\\three tuning scenarios} & \shortstack{Max-t interval of\\a single tuning above 0,\\toxic scenario left out} \\
\midrule
\endhead
\midrule\multicolumn{5}{r@{}}{\textit{(continued on the next page)}}\\
\endfoot
\bottomrule
\endlastfoot
60 patients, delay 0, enrollment continues & LAGO on stages (0.258) & correlated Beta (0.296) & LAGO on stages & none\\
60 patients, delay 0.25, enrollment continues & LAGO on stages (0.265) & continual (0.319) & LAGO on stages & continual\\
60 patients, delay 0.50, enrollment continues & LAGO on stages (0.248) & LAGO on stages (0.350) & LAGO on stages and continual & LAGO on stages\\
100 patients, delay 0, enrollment continues & LAGO on stages (0.345) & LAGO on stages (0.451) & LAGO on stages & fixed with an interim analysis and LAGO on stages\\
100 patients, delay 0.25, enrollment continues & continual (0.328) & fixed with an interim analysis (0.370) & continual & none\\
100 patients, delay 0.50, enrollment continues & LAGO on stages (0.299) & fixed (0.366) & LAGO on stages & none\\
200 patients, delay 0, enrollment continues & LAGO on stages (0.485) & LAGO on stages (0.568) & LAGO on stages & LAGO on stages\\
200 patients, delay 0.25, enrollment continues & LAGO on stages (0.445) & LAGO on stages (0.516) & LAGO on stages & LAGO on stages\\
200 patients, delay 0.50, enrollment continues & LAGO on stages (0.434) & LAGO on stages (0.496) & LAGO on stages & LAGO on stages\\
300 patients, delay 0, enrollment continues & LAGO on stages (0.560) & LAGO on stages (0.558) & LAGO on stages & LAGO on stages\\
300 patients, delay 0.25, enrollment continues & LAGO on stages (0.521) & LAGO on stages (0.558) & LAGO on stages & LAGO on stages and stochastic approximation\\
300 patients, delay 0.50, enrollment continues & LAGO on stages (0.525) & LAGO on stages (0.568) & LAGO on stages & LAGO on stages and continual\\
100 patients, delay 0.25, enrollment paused & LAGO on stages (0.329) & fixed with an interim analysis (0.391) & LAGO on stages & fixed with an interim analysis\\
100 patients, delay 0.50, enrollment paused & fixed (0.266) & fixed (0.366) & none & none\\
200 patients, delay 0.25, enrollment paused & LAGO on stages (0.457) & LAGO on stages (0.560) & LAGO on stages and three-stage & LAGO on stages and three-stage\\
200 patients, delay 0.50, enrollment paused & fixed with an interim analysis (0.397) & fixed with an interim analysis (0.531) & none & fixed with an interim analysis\\
100 patients, delay 0.25, enrollment continues, limit 0.05 & continual (0.230) & continual (0.344) & none & continual and correlated Beta\\
100 patients, delay 0.25, enrollment continues, limit 0.20 & LAGO on stages (0.416) & LAGO on stages (0.456) & LAGO on stages & LAGO on stages and stochastic approximation\\
200 patients, delay 0.25, enrollment continues, limit 0.05 & three-stage (0.362) & LAGO on stages (0.461) & none & LAGO on stages\\
200 patients, delay 0.25, enrollment continues, limit 0.20 & LAGO on stages (0.504) & stochastic approximation (0.515) & LAGO on stages and stochastic approximation & LAGO on stages, correlated Beta and stochastic approximation\\
100 patients, delay 0.50, enrollment continues, toxicity seen at a quarter of the response delay & continual (0.311) & LAGO on stages (0.404) & none & LAGO on stages\\
200 patients, delay 0.50, enrollment continues, toxicity seen at a quarter of the response delay & LAGO on stages (0.445) & LAGO on stages (0.515) & none & LAGO on stages\\*
100 patients, delay 0.25, enrollment continues, 10 dose levels & continual (0.315) & LAGO on stages (0.405) & LAGO on stages and continual & LAGO on stages and continual\\
\end{longtable}
\par\noindent{\scriptsize The best design is the eligible design with the highest correct selection on the random curves with a goal, given in parentheses. A design is listed in the last two columns when it is eligible and its max-t 95\% interval of a single tuning for the difference from the fixed design lies above 0, an interval that holds jointly with those of the other designs of the kind of trial (Section~\ref{sec:S_further-mult}). These two columns omit the variance between tunings and the comparison with the other fixed designs, so a design listed there need not be better in the sense of Section~\ref{sec:methods-sim}. Under each tuning, the fixed design is tuned the same way. With the toxic scenario left out, the cutoff of every design is tuned on the other two tuning scenarios without a goal, with the learning setting chosen by the tuning on all three. The fixed design with the LAGO final rule is not in this table. LAGO on stages: the LAGO design on stages of patients.\par}
\endgroup
\begingroup\widetablesize\setlength{\tabcolsep}{5pt}
\begin{longtable}{@{}>{\raggedright\arraybackslash}p{4.00cm}rrrrrrr@{}}
\caption{Trials of one drug: correct selection with the upper end of the correct window at 0.60, 0.65 and 0.70}\label{tab:supp_v4_one_window}\\
\toprule
Design & \shortstack{Kinds\\of trial} & \shortstack{Correct,\\0.60} & \shortstack{Correct,\\0.65} & \shortstack{Correct,\\0.70} & \shortstack{Paired interval\\above 0, 0.60} & \shortstack{Paired interval\\above 0, 0.65} & \shortstack{Paired interval\\above 0, 0.70} \\
\midrule
\endfirsthead
\multicolumn{8}{@{}l}{\textit{(continued)}}\\
\toprule
Design & \shortstack{Kinds\\of trial} & \shortstack{Correct,\\0.60} & \shortstack{Correct,\\0.65} & \shortstack{Correct,\\0.70} & \shortstack{Paired interval\\above 0, 0.60} & \shortstack{Paired interval\\above 0, 0.65} & \shortstack{Paired interval\\above 0, 0.70} \\
\midrule
\endhead
\midrule\multicolumn{8}{r@{}}{\textit{(continued on the next page)}}\\
\endfoot
\bottomrule
\endlastfoot
Fixed design & 23 & 0.339 & 0.417 & 0.444 & -- & -- & --\\
Fixed design with one interim analysis & 23 & 0.336 & 0.417 & 0.448 & 1 & 1 & 2\\
Fixed design with the LAGO final rule & 23 & 0.335 & 0.427 & 0.460 & 2 & -- & --\\
LAGO design on stages of patients & 23 & 0.382 & 0.467 & 0.496 & 19 & 19 & 19\\
Three-stage design & 23 & 0.351 & 0.420 & 0.443 & 5 & 3 & 3\\
Continual design & 19 & 0.359 & 0.427 & 0.451 & 5 & 4 & 2\\
Correlated Beta design & 19 & 0.343 & 0.409 & 0.430 & 0 & 0 & 1\\
Stochastic approximation design & 19 & 0.305 & 0.355 & 0.372 & 1 & 1 & 1\\
Quasi-likelihood design & 23 & 0.240 & 0.278 & 0.291 & 0 & 0 & 0\\*
Randomization among listed doses & 17 & 0.294 & 0.390 & 0.438 & 0 & 2 & 4\\
\end{longtable}
\par\noindent{\scriptsize A dose is counted as correct when it is safe and its true response probability lies from 0.50 to the upper end given in the column heading. The upper end 0.60 is that of the definition of Section~\ref{sec:S_sim-measures}. The columns headed Correct give the correct selection on the random curves with a goal, averaged over the kinds of trial in which the design was run. The last three columns give the number of these kinds of trial in which the paired 95\% interval of a single tuning for the difference from the fixed design lies above 0. For the fixed design with the LAGO final rule, this interval was computed only for the upper end 0.60. The designs keep the constants chosen by the tuning, which used the window to 0.60.\par}
\endgroup
\begingroup\widetablesize\setlength{\tabcolsep}{1.5pt}
\begin{longtable}{@{}>{\raggedright\arraybackslash}p{3.13cm}rrrrrr@{}}
\caption{Trials of one drug with 100 and 200 patients: correct selection with the planned starting dose 0.6, 0.4 and 0.8}\label{tab:supp_v4_one_start}\\
\toprule
Design & \shortstack{Start 0.6:\\correct} & \shortstack{Start 0.6: difference from\\fixed (95\% interval)} & \shortstack{Start 0.4:\\correct} & \shortstack{Start 0.4: difference from\\fixed (95\% interval)} & \shortstack{Start 0.8:\\correct} & \shortstack{Start 0.8: difference from\\fixed (95\% interval)} \\
\midrule
\endfirsthead
\multicolumn{7}{@{}l}{\textit{(continued)}}\\
\toprule
Design & \shortstack{Start 0.6:\\correct} & \shortstack{Start 0.6: difference from\\fixed (95\% interval)} & \shortstack{Start 0.4:\\correct} & \shortstack{Start 0.4: difference from\\fixed (95\% interval)} & \shortstack{Start 0.8:\\correct} & \shortstack{Start 0.8: difference from\\fixed (95\% interval)} \\
\midrule
\endhead
\midrule\multicolumn{7}{r@{}}{\textit{(continued on the next page)}}\\
\endfoot
\bottomrule
\endlastfoot
\addlinespace\multicolumn{7}{@{}l}{\makebox[0pt][l]{\textit{100 patients, delay 0.25, enrollment continues}}}\\*
Fixed design & 0.280 & -- & 0.280 & -- & 0.280 & --\\*
Fixed design with one interim analysis & 0.288 & \ensuremath{+}0.007 (\ensuremath{-}0.008, 0.022) & 0.288 & \ensuremath{+}0.007 (\ensuremath{-}0.008, 0.022) & 0.288 & \ensuremath{+}0.007 (\ensuremath{-}0.008, 0.022)\\
LAGO design on stages of patients & 0.309 & \ensuremath{+}0.028 (0.004, 0.053) & 0.299 & \ensuremath{+}0.018 (\ensuremath{-}0.007, 0.043) & 0.304 & \ensuremath{+}0.024 (\ensuremath{-}0.001, 0.049)\\
Three-stage design & 0.298 & \ensuremath{+}0.017 (\ensuremath{-}0.007, 0.041) & 0.275 & \ensuremath{-}0.005 (\ensuremath{-}0.029, 0.019) & 0.301 & \ensuremath{+}0.020 (\ensuremath{-}0.004, 0.044)\\
Correlated Beta design & 0.296 & \ensuremath{+}0.016 (\ensuremath{-}0.009, 0.040) & 0.282 & \ensuremath{+}0.001 (\ensuremath{-}0.023, 0.025) & 0.307 & \ensuremath{+}0.026 (0.002, 0.050)\\
Stochastic approximation design & 0.250 & \ensuremath{-}0.030 (\ensuremath{-}0.055, \ensuremath{-}0.005) & 0.220 & \ensuremath{-}0.061 (\ensuremath{-}0.085, \ensuremath{-}0.036) & 0.183 & \ensuremath{-}0.097 (\ensuremath{-}0.122, \ensuremath{-}0.073)\\
Randomization among listed doses & 0.234 & \ensuremath{-}0.047 (\ensuremath{-}0.073, \ensuremath{-}0.021) & 0.244 & \ensuremath{-}0.036 (\ensuremath{-}0.062, \ensuremath{-}0.011) & 0.255 & \ensuremath{-}0.025 (\ensuremath{-}0.051, 0.001)\\
\end{longtable}
\par\noindent{\scriptsize Correct selection on the random curves with a goal, and the paired difference from the fixed design with its paired 95\% interval. Every design was tuned anew for each starting dose, at the limit 0.10. The fixed design, the fixed design with one interim analysis and the fixed design with the LAGO final rule give every dose from the first block of patients, so their trials do not depend on the starting dose. With 200 patients, the starting dose 0.8 was not run. The continual and quasi-likelihood designs are not listed, because in these kinds of trial they were not run at the other starting doses with the options and the final rule of Section~\ref{sec:S_tuning}. Table~\ref{tab:supp_onedrug_start} gives them in the two kinds of trial with a better design. The paired intervals omit the variance between tunings.\par}
\endgroup
\begingroup\widetablesize\setlength{\tabcolsep}{5pt}
\begin{longtable}{@{}>{\raggedright\arraybackslash}p{3.83cm}rrrrr@{}}
\caption{Starting doses 0.4 and 0.8 in the two kinds of trial of one drug in which an adaptive design was better at the planned starting dose 0.6}\label{tab:supp_onedrug_start}\\
\toprule
Design & \shortstack{Correct\\selection} & Tunings & \shortstack{Minus the\\fixed design} & \shortstack{Minus fixed, one\\interim analysis} & \shortstack{Minus fixed,\\LAGO final rule} \\
\midrule
\endfirsthead
\multicolumn{6}{@{}l}{\textit{(continued)}}\\
\toprule
Design & \shortstack{Correct\\selection} & Tunings & \shortstack{Minus the\\fixed design} & \shortstack{Minus fixed, one\\interim analysis} & \shortstack{Minus fixed,\\LAGO final rule} \\
\midrule
\endhead
\midrule\multicolumn{6}{r@{}}{\textit{(continued on the next page)}}\\
\endfoot
\bottomrule
\endlastfoot
\addlinespace\multicolumn{6}{@{}l}{\makebox[0pt][l]{\textit{300 patients, delay 0.50, enrollment continues, starting dose 0.6}}}\\*
LAGO design on stages of patients & 0.525 & 10 & \ensuremath{+}0.062 (0.013, 0.111) & \ensuremath{+}0.062 (0.013, 0.111) & \ensuremath{+}0.063 (0.020, 0.106)\\*
Three-stage design & 0.482 & 1 & \ensuremath{+}0.019 [\ensuremath{-}0.017] & \ensuremath{+}0.019 [\ensuremath{-}0.017] & \ensuremath{+}0.021 [\ensuremath{-}0.017]\\
Continual design & 0.488 & 1 & \ensuremath{+}0.025 [\ensuremath{-}0.012] & \ensuremath{+}0.025 [\ensuremath{-}0.012] & \ensuremath{+}0.026 [\ensuremath{-}0.010]\\
Correlated Beta design & 0.441 & 1 & \ensuremath{-}0.022 [\ensuremath{-}0.057] & \ensuremath{-}0.022 [\ensuremath{-}0.057] & \ensuremath{-}0.021 [\ensuremath{-}0.057]\\
Stochastic approximation design & 0.426 & 1 & \ensuremath{-}0.037 [\ensuremath{-}0.075] & \ensuremath{-}0.037 [\ensuremath{-}0.075] & \ensuremath{-}0.036 [\ensuremath{-}0.073]\\
Quasi-likelihood design & 0.334 & 1 & \ensuremath{-}0.129 [\ensuremath{-}0.166] & \ensuremath{-}0.129 [\ensuremath{-}0.166] & \ensuremath{-}0.127 [\ensuremath{-}0.167]\\
\addlinespace\multicolumn{6}{@{}l}{\makebox[0pt][l]{\textit{300 patients, delay 0.50, enrollment continues, starting dose 0.4}}}\\
\end{longtable}
\par\noindent{\scriptsize Every adaptive design was tuned anew for each starting dose. The three fixed designs give every dose from the first block of patients, so they do not depend on the starting dose. Each difference is in correct selection on the random curves with a goal. Where the column Tunings gives 10, the parentheses give the simultaneous 95\% interval widened by the variance between these tunings (Section~\ref{sec:S_further-tuning}). Where it gives 1, the square brackets give the lower end of the Bonferroni interval without that variance. That lower end was not above 0 against all three fixed designs, so no repeated tunings were run. With starting dose 0.4 or 0.8, no design has an interval above 0 against all three fixed designs. These trials were added after results had been seen, and only for these two kinds of trial.\par}
\endgroup
\begingroup\scriptsize\setlength{\tabcolsep}{5pt}
\begin{longtable}{@{}>{\raggedright\arraybackslash}p{4.6cm}rrr@{}}
\caption{Trials of one drug: correct selection on the random curves of Section~\ref{sec:S_sim-trials} and on a second set of random curves}\label{tab:supp_v4_one_curves}\\
\toprule
Design & \shortstack{Correct,\\first curves} & \shortstack{Correct,\\second curves} & \shortstack{Second curves: difference from\\fixed design (95\% interval)} \\
\midrule
\endfirsthead
\multicolumn{4}{@{}l}{\textit{(continued)}}\\
\toprule
Design & \shortstack{Correct,\\first curves} & \shortstack{Correct,\\second curves} & \shortstack{Second curves: difference from\\fixed design (95\% interval)} \\
\midrule
\endhead
\midrule\multicolumn{4}{r@{}}{\textit{(continued on the next page)}}\\
\endfoot
\bottomrule
\endlastfoot
\addlinespace\multicolumn{4}{@{}l}{\makebox[0pt][l]{\textit{100 patients, delay 0.25, enrollment continues}}}\\*
Fixed design & 0.280 & 0.237 & --\\*
Fixed design with one interim analysis & 0.288 & 0.229 & \ensuremath{-}0.007 (\ensuremath{-}0.024, 0.010)\\
Fixed design with the LAGO final rule & 0.270 & 0.229 & \ensuremath{-}0.008 (\ensuremath{-}0.025, 0.008)\\
LAGO design on stages of patients & 0.309 & 0.223 & \ensuremath{-}0.014 (\ensuremath{-}0.043, 0.015)\\
Three-stage design & 0.298 & 0.231 & \ensuremath{-}0.006 (\ensuremath{-}0.035, 0.023)\\
Continual design & 0.328 & 0.240 & \ensuremath{+}0.003 (\ensuremath{-}0.026, 0.033)\\
Correlated Beta design & 0.296 & 0.215 & \ensuremath{-}0.022 (\ensuremath{-}0.051, 0.007)\\
Stochastic approximation design & 0.250 & 0.180 & \ensuremath{-}0.057 (\ensuremath{-}0.086, \ensuremath{-}0.028)\\
Quasi-likelihood design & 0.198 & 0.117 & \ensuremath{-}0.120 (\ensuremath{-}0.147, \ensuremath{-}0.093)\\
Randomization among listed doses & 0.234 & 0.222 & \ensuremath{-}0.015 (\ensuremath{-}0.045, 0.016)\\
\addlinespace\multicolumn{4}{@{}l}{\makebox[0pt][l]{\textit{200 patients, delay 0.25, enrollment continues}}}\\*
Fixed design & 0.406 & 0.321 & --\\*
Fixed design with one interim analysis & 0.383 & 0.335 & \ensuremath{+}0.014 (\ensuremath{-}0.006, 0.034)\\
Fixed design with the LAGO final rule & 0.402 & 0.350 & \ensuremath{+}0.029 (0.012, 0.047)\\
LAGO design on stages of patients & 0.445 & 0.358 & \ensuremath{+}0.037 (0.006, 0.068)\\
Three-stage design & 0.422 & 0.319 & \ensuremath{-}0.002 (\ensuremath{-}0.032, 0.029)\\
Continual design & 0.428 & 0.308 & \ensuremath{-}0.013 (\ensuremath{-}0.044, 0.018)\\
Correlated Beta design & 0.412 & 0.304 & \ensuremath{-}0.017 (\ensuremath{-}0.048, 0.014)\\
Stochastic approximation design & 0.393 & 0.267 & \ensuremath{-}0.054 (\ensuremath{-}0.085, \ensuremath{-}0.023)\\
Quasi-likelihood design & 0.293 & 0.185 & \ensuremath{-}0.136 (\ensuremath{-}0.167, \ensuremath{-}0.104)\\
Randomization among listed doses & 0.352 & 0.322 & \ensuremath{+}0.002 (\ensuremath{-}0.030, 0.033)\\
\addlinespace\multicolumn{4}{@{}l}{\makebox[0pt][l]{\textit{300 patients, delay 0.25, enrollment continues}}}\\*
Fixed design & 0.475 & 0.392 & --\\*
Fixed design with one interim analysis & 0.478 & 0.387 & \ensuremath{-}0.005 (\ensuremath{-}0.024, 0.014)\\
Fixed design with the LAGO final rule & 0.490 & 0.421 & \ensuremath{+}0.029 (0.011, 0.048)\\
LAGO design on stages of patients & 0.521 & 0.423 & \ensuremath{+}0.031 (\ensuremath{-}0.001, 0.063)\\
Three-stage design & 0.497 & 0.353 & \ensuremath{-}0.039 (\ensuremath{-}0.071, \ensuremath{-}0.007)\\
Continual design & 0.487 & 0.376 & \ensuremath{-}0.016 (\ensuremath{-}0.047, 0.016)\\
Correlated Beta design & 0.485 & 0.358 & \ensuremath{-}0.034 (\ensuremath{-}0.067, \ensuremath{-}0.002)\\
Stochastic approximation design & 0.490 & 0.341 & \ensuremath{-}0.051 (\ensuremath{-}0.083, \ensuremath{-}0.018)\\*
Quasi-likelihood design & 0.375 & 0.243 & \ensuremath{-}0.149 (\ensuremath{-}0.180, \ensuremath{-}0.117)\\
\end{longtable}
\par\noindent{\scriptsize The table gives correct selection on the random curves with a goal of each set. The first set has 1,797 such curves and the second 1,225. On the second curves, ED50 is uniform on 0.3 to 1.5, the effect at dose 1.0 is uniform on 0 to 0.35 and the placebo response probability is uniform on 0.20 to 0.35. Everything else is as for the first curves. Every design keeps the constants chosen by the tuning on curves of the first kind. No design was tuned anew. Randomization among listed doses was run with 100 and 200 patients only. The paired intervals omit the variance between tunings.\par}
\endgroup
\begingroup\widetablesize\setlength{\tabcolsep}{1.5pt}
\begin{longtable}{@{}>{\raggedright\arraybackslash}p{1.74cm}>{\raggedright\arraybackslash}p{1.65cm}r>{\raggedright\arraybackslash}p{1.65cm}rrrr@{}}
\caption{Planned trial of one drug: the whole tuning repeated five times with new random draws}\label{tab:supp_v4_one_tuning}\\
\toprule
Tuning & \shortstack{Fixed:\\setting} & \shortstack{Fixed:\\correct} & \shortstack{LAGO on\\stages:\\setting} & \shortstack{LAGO on\\stages:\\correct} & \shortstack{LAGO on stages minus\\fixed (95\% interval)} & \shortstack{Three-stage minus\\fixed (95\% interval)} & \shortstack{Continual minus\\fixed (95\% interval)} \\
\midrule
\endfirsthead
\multicolumn{8}{@{}l}{\textit{(continued)}}\\
\toprule
Tuning & \shortstack{Fixed:\\setting} & \shortstack{Fixed:\\correct} & \shortstack{LAGO on\\stages:\\setting} & \shortstack{LAGO on\\stages:\\correct} & \shortstack{LAGO on stages minus\\fixed (95\% interval)} & \shortstack{Three-stage minus\\fixed (95\% interval)} & \shortstack{Continual minus\\fixed (95\% interval)} \\
\midrule
\endhead
\midrule\multicolumn{8}{r@{}}{\textit{(continued on the next page)}}\\
\endfoot
\bottomrule
\endlastfoot
First tuning & trend test at 0.20 & 0.280 & two stages, no spread & 0.309 & \ensuremath{+}0.028 (0.004, 0.053) & \ensuremath{+}0.017 (\ensuremath{-}0.007, 0.041) & \ensuremath{+}0.047 (0.023, 0.072)\\
Repetition 1 & no trend test & 0.296 & three stages, no spread & 0.341 & \ensuremath{+}0.045 (0.019, 0.071) & \ensuremath{-}0.003 (\ensuremath{-}0.026, 0.021) & \ensuremath{+}0.030 (0.004, 0.056)\\
Repetition 2 & trend test at 0.30 & 0.304 & two stages, spread & 0.363 & \ensuremath{+}0.058 (0.033, 0.084) & \ensuremath{-}0.004 (\ensuremath{-}0.028, 0.020) & \ensuremath{+}0.037 (0.011, 0.063)\\
Repetition 3 & no trend test & 0.318 & three stages, spread & 0.324 & \ensuremath{+}0.006 (\ensuremath{-}0.019, 0.031) & \ensuremath{+}0.002 (\ensuremath{-}0.023, 0.026) & \ensuremath{-}0.012 (\ensuremath{-}0.036, 0.012)\\
Repetition 4 & trend test at 0.05 & 0.282 & three stages, spread & 0.333 & \ensuremath{+}0.051 (0.026, 0.076) & \ensuremath{+}0.016 (\ensuremath{-}0.008, 0.041) & \ensuremath{+}0.028 (0.003, 0.053)\\
Repetition 5 & trend test at 0.30 & 0.302 & three stages, no spread & 0.313 & \ensuremath{+}0.011 (\ensuremath{-}0.015, 0.036) & \ensuremath{-}0.017 (\ensuremath{-}0.040, 0.007) & \ensuremath{+}0.001 (\ensuremath{-}0.023, 0.025)\\
\midrule
Mean over the tunings & -- & 0.297 & -- & 0.331 & \ensuremath{+}0.033 & \ensuremath{+}0.002 & \ensuremath{+}0.022\\*
Standard deviation & -- & 0.015 & -- & 0.020 & 0.022 & 0.013 & 0.023\\
\end{longtable}
\par\noindent{\scriptsize The planned trial has 100 patients, delay 0.25, continued enrollment and the limit 0.10. Each repetition draws new simulated trials for the tuning scenarios without a goal and new random tuning curves, and chooses the setting and the cutoff of each design anew. Correct selection and the paired differences, with paired 95\% intervals, are on the same random curves for reporting in every tuning. Fixed: the fixed design, whose setting is whether it applies the trend test of MCP-Mod and at which level. LAGO on stages: the LAGO design on stages of patients. Spread: the patients of a stage are given the chosen dose and its neighbors in turn. The standard deviation is over the six tunings. Table~\ref{tab:supp_v5_tau} gives 10 tunings for the designs whose interval without the variance between tunings lay above 0 against all three fixed designs. In the planned trial, the continual design is the only such design.\par}
\endgroup
\begingroup\scriptsize\setlength{\tabcolsep}{5pt}
\begin{longtable}{@{}>{\raggedright\arraybackslash}p{1.9cm}>{\raggedright\arraybackslash}p{2.1cm}r>{\raggedright\arraybackslash}p{2.6cm}rrr@{}}
\caption{Trials of one drug with 60, 200 and 300 patients: the whole tuning repeated five times with new random draws}\label{tab:supp_v5_tuning}\\
\toprule
Tuning & \shortstack{Fixed:\\setting} & \shortstack{Fixed:\\correct} & \shortstack{LAGO on stages:\\setting} & \shortstack{LAGO on\\stages:\\correct} & \shortstack{LAGO on stages minus\\fixed (95\% interval)} & \shortstack{Monte\\Carlo\\error} \\
\midrule
\endfirsthead
\multicolumn{7}{@{}l}{\textit{(continued)}}\\
\toprule
Tuning & \shortstack{Fixed:\\setting} & \shortstack{Fixed:\\correct} & \shortstack{LAGO on stages:\\setting} & \shortstack{LAGO on\\stages:\\correct} & \shortstack{LAGO on stages minus\\fixed (95\% interval)} & \shortstack{Monte\\Carlo\\error} \\
\midrule
\endhead
\midrule\multicolumn{7}{r@{}}{\textit{(continued on the next page)}}\\
\endfoot
\bottomrule
\endlastfoot
\addlinespace\multicolumn{7}{@{}l}{\makebox[0pt][l]{\textit{60 patients, delay 0.25, continued enrollment}}}\\*
First tuning & no trend test & 0.220 & three stages, no spread & 0.265 & \ensuremath{+}0.045 (0.022, 0.068) & 0.012 \\*
Repetition 1 & trend test at 0.30 & 0.227 & three stages, spread & 0.255 & \ensuremath{+}0.028 (0.005, 0.052) & 0.012 \\
Repetition 2 & no trend test & 0.237 & two stages, no spread & 0.228 & \ensuremath{-}0.009 (\ensuremath{-}0.032, 0.013) & 0.011 \\
Repetition 3 & trend test at 0.30 & 0.225 & two stages, spread & 0.254 & \ensuremath{+}0.028 (0.006, 0.051) & 0.011 \\
Repetition 4 & no trend test & 0.238 & two stages, spread & 0.263 & \ensuremath{+}0.025 (0.002, 0.048) & 0.012 \\
Repetition 5 & no trend test & 0.225 & three stages, spread & 0.273 & \ensuremath{+}0.047 (0.024, 0.071) & 0.012 \\
\addlinespace\multicolumn{7}{@{}l}{\makebox[0pt][l]{\textit{200 patients, delay 0.25, continued enrollment}}}\\
\end{longtable}
\par\noindent{\scriptsize Each kind of trial has delay 0.25, continued enrollment and the limit 0.10. Table~\ref{tab:supp_v4_one_tuning} gives the planned trial, with 100 patients, and Table~\ref{tab:supp_v5_tau} gives the 10 tunings from which the widened intervals were computed. Each repetition draws new simulated trials for the tuning scenarios without a goal and new random tuning curves, and chooses the setting and the cutoff of the fixed design and of the LAGO design on stages of patients anew. Correct selection and the paired differences, with paired 95\% intervals and paired Monte Carlo standard errors, are on the same random curves for reporting in every tuning. Fixed: the fixed design, whose setting is whether it applies the trend test of MCP-Mod and at which level. Spread: the patients of a stage are given the chosen dose and its neighbors in turn.\par}
\endgroup

\begingroup\widetablesize\setlength{\tabcolsep}{2.7pt}
\begin{longtable}{@{}>{\raggedright\arraybackslash}p{2.78cm}>{\raggedright\arraybackslash}p{2.35cm}rrrrrrr@{}}
\caption{Trials of one drug: 10 repeated tunings in each kind of trial in which a design needed them}\label{tab:supp_v5_tau}\\
\toprule
Design & Against & \shortstack{Reported\\difference\\(MCSE)} & \shortstack{Mean of 10\\tunings} & Range & \shortstack{Standard\\deviation\\between\\tunings} & \shortstack{Degrees\\of\\freedom} & \shortstack{Critical\\value} & \shortstack{Lower end\\centered on\\the mean} \\
\midrule
\endfirsthead
\multicolumn{9}{@{}l}{\textit{(continued)}}\\
\toprule
Design & Against & \shortstack{Reported\\difference\\(MCSE)} & \shortstack{Mean of 10\\tunings} & Range & \shortstack{Standard\\deviation\\between\\tunings} & \shortstack{Degrees\\of\\freedom} & \shortstack{Critical\\value} & \shortstack{Lower end\\centered on\\the mean} \\
\midrule
\endhead
\midrule\multicolumn{9}{r@{}}{\textit{(continued on the next page)}}\\
\endfoot
\bottomrule
\endlastfoot
\addlinespace\multicolumn{9}{@{}l}{\makebox[0pt][l]{\textit{60 patients, delay 0.25, enrollment continues}}}\\*
LAGO design on stages of patients & Fixed & \ensuremath{+}0.045 (0.012) & \ensuremath{+}0.025 & \ensuremath{-}0.009 to \ensuremath{+}0.047 & 0.016 & 23 & 2.96 & \ensuremath{-}0.033\\*
 & Fixed with an interim analysis & \ensuremath{+}0.040 (0.012) & \ensuremath{+}0.025 & \ensuremath{-}0.006 to \ensuremath{+}0.051 & 0.019 & 17 & 3.06 & \ensuremath{-}0.043\\
 & Fixed with the LAGO final rule & \ensuremath{+}0.069 (0.012) & \ensuremath{+}0.044 & \ensuremath{+}0.007 to \ensuremath{+}0.069 & 0.018 & 19 & 3.02 & \ensuremath{-}0.020\\
\addlinespace\multicolumn{9}{@{}l}{\makebox[0pt][l]{\textit{60 patients, delay 0.50, enrollment continues}}}\\*
LAGO design on stages of patients & Fixed & \ensuremath{+}0.047 (0.011) & \ensuremath{+}0.038 & \ensuremath{+}0.005 to \ensuremath{+}0.069 & 0.021 & 15 & 3.12 & \ensuremath{-}0.037\\*
 & Fixed with an interim analysis & \ensuremath{+}0.045 (0.011) & \ensuremath{+}0.036 & \ensuremath{+}0.006 to \ensuremath{+}0.053 & 0.016 & 21 & 2.99 & \ensuremath{-}0.023\\
 & Fixed with the LAGO final rule & \ensuremath{+}0.076 (0.011) & \ensuremath{+}0.057 & \ensuremath{+}0.035 to \ensuremath{+}0.080 & 0.017 & 17 & 3.05 & \ensuremath{-}0.004\\
\end{longtable}
\par\noindent{\scriptsize Each repeated tuning draws new simulated trials for the tuning scenarios without a goal and new random tuning curves, and chooses the setting and the cutoff of the design and of the three fixed designs anew. Every tuning is reported on the same random curves for reporting. The reported tuning is the first of the 10. Repeated tunings were run for each adaptive design whose Bonferroni interval without the variance between tunings lay above 0 against all three fixed designs, because no other design can be better. The standard deviation between tunings is the square root of the variance of the 10 differences, with divisor 9. The degrees of freedom are those of Satterthwaite for the sum of this variance and the squared paired Monte Carlo standard error (MCSE), and the critical value is the $t$ quantile at $1-0.025/K$, where $K$ is the number of designs compared with the fixed design. The last column gives the lower end of an interval of the same width centered on the mean of the 10 tunings in place of the reported difference. The verdicts use the reported difference (Table~\ref{tab:supp_v5_widened}). The rule for repeated tunings was added after results had been seen.\par}
\endgroup
\begingroup\widetablesize\setlength{\tabcolsep}{1.6pt}
\begin{longtable}{@{}>{\raggedright\arraybackslash}p{2.17cm}>{\raggedright\arraybackslash}p{1.39cm}rrrrrrr@{}}
\caption{Trials of one drug: intervals for the difference in correct selection from each of the three fixed designs, widened by the variance between tunings}\label{tab:supp_v5_widened}\\
\toprule
Kind of trial & Design & \shortstack{Minus the\\fixed design\\(MCSE)} & \shortstack{Widened\\interval} & \shortstack{Minus fixed,\\one interim\\(MCSE)} & \shortstack{Widened\\interval} & \shortstack{Minus fixed,\\LAGO rule\\(MCSE)} & \shortstack{Widened\\interval} & Better \\
\midrule
\endfirsthead
\multicolumn{9}{@{}l}{\textit{(continued)}}\\
\toprule
Kind of trial & Design & \shortstack{Minus the\\fixed design\\(MCSE)} & \shortstack{Widened\\interval} & \shortstack{Minus fixed,\\one interim\\(MCSE)} & \shortstack{Widened\\interval} & \shortstack{Minus fixed,\\LAGO rule\\(MCSE)} & \shortstack{Widened\\interval} & Better \\
\midrule
\endhead
\midrule\multicolumn{9}{r@{}}{\textit{(continued on the next page)}}\\
\endfoot
\bottomrule
\endlastfoot
60 patients, delay 0, enrollment continues & LAGO on stages & \ensuremath{+}0.031 (0.011) & [\ensuremath{-}0.0001] & \ensuremath{+}0.020 (0.012) & [\ensuremath{-}0.011] & \ensuremath{+}0.048 (0.011) & [0.017] & no\\
60 patients, delay 0.25, enrollment continues & LAGO on stages & \ensuremath{+}0.045 (0.012) & (\ensuremath{-}0.013, 0.103) & \ensuremath{+}0.040 (0.012) & (\ensuremath{-}0.028, 0.108) & \ensuremath{+}0.069 (0.012) & (0.005, 0.133) & no\\
60 patients, delay 0.50, enrollment continues & LAGO on stages & \ensuremath{+}0.047 (0.011) & (\ensuremath{-}0.028, 0.122) & \ensuremath{+}0.045 (0.011) & (\ensuremath{-}0.014, 0.103) & \ensuremath{+}0.076 (0.011) & (0.015, 0.137) & no\\
 & Continual & \ensuremath{+}0.041 (0.012) & (\ensuremath{-}0.035, 0.117) & \ensuremath{+}0.038 (0.012) & (\ensuremath{-}0.012, 0.088) & \ensuremath{+}0.070 (0.011) & (0.005, 0.134) & no\\
100 patients, delay 0, enrollment continues & LAGO on stages & \ensuremath{+}0.045 (0.013) & [0.010] & \ensuremath{+}0.033 (0.012) & [\ensuremath{-}0.0005] & \ensuremath{+}0.061 (0.012) & [0.028] & no\\
100 patients, delay 0.25, enrollment continues (planned trial) & Continual & \ensuremath{+}0.047 (0.013) & (\ensuremath{-}0.023, 0.118) & \ensuremath{+}0.040 (0.013) & (\ensuremath{-}0.040, 0.120) & \ensuremath{+}0.057 (0.013) & (\ensuremath{-}0.014, 0.129) & no\\
100 patients, delay 0.50, enrollment continues & LAGO on stages & \ensuremath{+}0.033 (0.012) & [\ensuremath{-}0.001] & \ensuremath{+}0.033 (0.012) & [\ensuremath{-}0.001] & \ensuremath{+}0.047 (0.012) & [0.015] & no\\
200 patients, delay 0, enrollment continues & LAGO on stages & \ensuremath{+}0.058 (0.013) & (0.007, 0.108) & \ensuremath{+}0.067 (0.013) & (0.006, 0.128) & \ensuremath{+}0.048 (0.012) & (\ensuremath{-}0.011, 0.108) & no\\
\end{longtable}
\par\noindent{\scriptsize A design is better when it is eligible and all three widened intervals lie above 0. The table lists every adaptive design with repeated tunings (Table~\ref{tab:supp_v5_tau}). The widened interval is the reported difference plus and minus the critical value times the square root of the sum of the squared paired Monte Carlo standard error (MCSE) and the variance between 10 tunings. In a kind of trial without repeated tunings, the table gives the eligible adaptive design whose smallest lower end was the largest. For it, the square brackets give the lower end of the Bonferroni interval without the variance between tunings, and at least one of these lower ends is not above 0. Adding the variance between tunings can only lower them, so no design is better there. An entry n.e.\ marks a design that was not eligible. The limit on false selection is 0.10 unless the row gives another. Table~\ref{tab:v3_recommend} and the daggers of Table~\ref{tab:v3_one} of the main text use these intervals.\par}
\endgroup
\begingroup\scriptsize\setlength{\tabcolsep}{5pt}
\begin{longtable}{@{}>{\raggedright\arraybackslash}p{4.8cm}rrrr@{}}
\caption{Trials of one drug with 10 dose levels: every design against a fixed design on five of the 10 doses}\label{tab:supp_v4_one_tendose}\\
\toprule
Design & \shortstack{Correct\\(MCSE)} & \shortstack{Difference from the\\fixed design on\\five doses} & \shortstack{Paired 95\%\\interval} & \shortstack{Max-t\\interval} \\
\midrule
\endfirsthead
\multicolumn{5}{@{}l}{\textit{(continued)}}\\
\toprule
Design & \shortstack{Correct\\(MCSE)} & \shortstack{Difference from the\\fixed design on\\five doses} & \shortstack{Paired 95\%\\interval} & \shortstack{Max-t\\interval} \\
\midrule
\endhead
\midrule\multicolumn{5}{r@{}}{\textit{(continued on the next page)}}\\
\endfoot
\bottomrule
\endlastfoot
Fixed design on five of the 10 doses & 0.272 (0.010) & -- & -- & --\\
Fixed design on the 10 doses & 0.237 (0.010) & \ensuremath{-}0.034 & (\ensuremath{-}0.058, \ensuremath{-}0.011) & (\ensuremath{-}0.067, \ensuremath{-}0.002)\\
Fixed design with one interim analysis & 0.257 (0.010) & \ensuremath{-}0.015 & (\ensuremath{-}0.039, 0.010) & (\ensuremath{-}0.048, 0.019)\\
LAGO design on stages of patients & 0.311 (0.011) & \ensuremath{+}0.039 & (0.015, 0.064) & (0.006, 0.073)\\
Three-stage design & 0.266 (0.010) & \ensuremath{-}0.006 & (\ensuremath{-}0.030, 0.018) & (\ensuremath{-}0.039, 0.027)\\
Continual design & 0.315 (0.011) & \ensuremath{+}0.043 & (0.019, 0.068) & (0.009, 0.077)\\
Correlated Beta design & 0.250 (0.010) & \ensuremath{-}0.022 & (\ensuremath{-}0.046, 0.003) & (\ensuremath{-}0.055, 0.012)\\
Stochastic approximation design & 0.180 (0.009) & \ensuremath{-}0.091 & (\ensuremath{-}0.115, \ensuremath{-}0.067) & (\ensuremath{-}0.124, \ensuremath{-}0.058)\\
Quasi-likelihood design & 0.133 (0.008) & \ensuremath{-}0.139 & (\ensuremath{-}0.163, \ensuremath{-}0.115) & (\ensuremath{-}0.172, \ensuremath{-}0.106)\\*
Randomization among listed doses & 0.226 (0.010) & \ensuremath{-}0.045 & (\ensuremath{-}0.070, \ensuremath{-}0.021) & (\ensuremath{-}0.079, \ensuremath{-}0.012)\\
\end{longtable}
\par\noindent{\scriptsize The kind of trial has 100 patients, delay 0.25, continued enrollment, the limit 0.10 and the doses 0.1, 0.2, \ldots, 1.0. The fixed design on five of the 10 doses gives the doses 0.2, 0.4, 0.6, 0.8 and 1.0 and is otherwise the fixed design. This design was tuned as every other design was. A selection is correct when the selected dose is safe and its true response probability lies from 0.50 to 0.60, and the goal is judged at the 10 doses for every design. The max-t intervals hold jointly for the nine differences. Both intervals are those of a single tuning.\par}
\endgroup
\begingroup\widetablesize\setlength{\tabcolsep}{1.5pt}
\begin{longtable}{@{}>{\raggedright\arraybackslash}p{3.83cm}rrrrrr@{}}
\caption{Center trials: the fixed factorial with the LAGO final rule against the fixed factorial design}\label{tab:supp_v4_ctr_rule}\\
\toprule
Kind of trial & \shortstack{Fixed\\factorial:\\correct} & \shortstack{Fixed\\factorial:\\shortfall} & \shortstack{With the LAGO\\final rule:\\correct} & \shortstack{With the LAGO\\final rule:\\shortfall} & \shortstack{Difference in correct\\selection (95\% interval)} & \shortstack{Difference in\\shortfall (95\% interval)} \\
\midrule
\endfirsthead
\multicolumn{7}{@{}l}{\textit{(continued)}}\\
\toprule
Kind of trial & \shortstack{Fixed\\factorial:\\correct} & \shortstack{Fixed\\factorial:\\shortfall} & \shortstack{With the LAGO\\final rule:\\correct} & \shortstack{With the LAGO\\final rule:\\shortfall} & \shortstack{Difference in correct\\selection (95\% interval)} & \shortstack{Difference in\\shortfall (95\% interval)} \\
\midrule
\endhead
\midrule\multicolumn{7}{r@{}}{\textit{(continued on the next page)}}\\
\endfoot
\bottomrule
\endlastfoot
24 + 8 centers, intracluster correlation 0.02 & 0.448 & 0.232 & 0.449 & 0.308 & \ensuremath{+}0.001 (\ensuremath{-}0.012, 0.013) & \ensuremath{+}0.076 (0.067, 0.085)\\
24 + 8 centers, intracluster correlation 0.10 & 0.195 & 0.133 & 0.221 & 0.181 & \ensuremath{+}0.027 (0.016, 0.038) & \ensuremath{+}0.048 (0.042, 0.055)\\
24 + 8 centers, intracluster correlation 0.362 & 0.059 & 0.120 & 0.090 & 0.153 & \ensuremath{+}0.031 (0.020, 0.041) & \ensuremath{+}0.033 (0.022, 0.044)\\
48 + 16 centers, intracluster correlation 0.02 & 0.593 & 0.289 & 0.520 & 0.402 & \ensuremath{-}0.073 (\ensuremath{-}0.085, \ensuremath{-}0.062) & \ensuremath{+}0.113 (0.104, 0.123)\\
48 + 16 centers, intracluster correlation 0.10 & 0.340 & 0.148 & 0.363 & 0.249 & \ensuremath{+}0.023 (0.009, 0.037) & \ensuremath{+}0.101 (0.092, 0.110)\\*
48 + 16 centers, intracluster correlation 0.362 & 0.131 & 0.120 & 0.142 & 0.174 & \ensuremath{+}0.011 (\ensuremath{-}0.001, 0.022) & \ensuremath{+}0.055 (0.047, 0.063)\\
\end{longtable}
\par\noindent{\scriptsize Correct selection and shortfall on the random center models with a goal package, at the limit 0.10. Shortfall is the proportion of trials whose selected package has a true outcome probability below 0.60. The differences are those of the fixed factorial with the LAGO final rule from the fixed factorial design, paired on the same simulated trials, with paired 95\% intervals. The fixed factorial with the LAGO final rule allocates centers as the fixed factorial design does and selects a package as the LAGO designs do (Section~\ref{sec:S_further-ctrrule}). The tuning chose for both designs whether the outcome model has a stage term, and only the model of the fixed factorial design at 24 + 8 centers and intracluster correlation 0.362 has it.\par}
\endgroup
\begingroup\scriptsize\setlength{\tabcolsep}{5pt}
\begin{longtable}{@{}>{\raggedright\arraybackslash}p{5.6cm}rr@{}}
\caption{Center trials: difference of each LAGO design from the fixed factorial with the LAGO final rule}\label{tab:supp_v4_ctr_alloc}\\
\toprule
Design & \shortstack{Difference in correct\\selection (95\% interval)} & \shortstack{Difference in\\shortfall (95\% interval)} \\
\midrule
\endfirsthead
\multicolumn{3}{@{}l}{\textit{(continued)}}\\
\toprule
Design & \shortstack{Difference in correct\\selection (95\% interval)} & \shortstack{Difference in\\shortfall (95\% interval)} \\
\midrule
\endhead
\midrule\multicolumn{3}{r@{}}{\textit{(continued on the next page)}}\\
\endfoot
\bottomrule
\endlastfoot
\addlinespace\multicolumn{3}{@{}l}{\makebox[0pt][l]{\textit{24 + 8 centers, intracluster correlation 0.02}}}\\*
LAGO design with three stages & \ensuremath{+}0.037 (0.018, 0.056) & \ensuremath{-}0.062 (\ensuremath{-}0.078, \ensuremath{-}0.046)\\*
LAGO design with two stages & 0.000 (\ensuremath{-}0.020, 0.019) & \ensuremath{-}0.142 (\ensuremath{-}0.157, \ensuremath{-}0.126)\\
\addlinespace\multicolumn{3}{@{}l}{\makebox[0pt][l]{\textit{24 + 8 centers, intracluster correlation 0.10}}}\\*
LAGO design with three stages & \ensuremath{-}0.023 (\ensuremath{-}0.039, \ensuremath{-}0.007) & \ensuremath{-}0.009 (\ensuremath{-}0.023, 0.005)\\*
LAGO design with two stages & \ensuremath{-}0.032 (\ensuremath{-}0.048, \ensuremath{-}0.016) & \ensuremath{-}0.013 (\ensuremath{-}0.027, 0.001)\\
\addlinespace\multicolumn{3}{@{}l}{\makebox[0pt][l]{\textit{24 + 8 centers, intracluster correlation 0.362}}}\\*
LAGO design with three stages & \ensuremath{-}0.023 (\ensuremath{-}0.034, \ensuremath{-}0.012) & \ensuremath{-}0.002 (\ensuremath{-}0.016, 0.013)\\
\end{longtable}
\par\noindent{\scriptsize Paired differences on the random center models with a goal package, at the limit 0.10, with paired 95\% intervals. The LAGO designs and the fixed factorial with the LAGO final rule select a package by the same kind of rule, but they differ in how they allocate centers. The tuning chose the variance of the lower confidence bound and the stage term separately for each design. The outcome model has a stage term only where the row says so.\par}
\endgroup
\begingroup\widetablesize\setlength{\tabcolsep}{1.5pt}
\begin{longtable}{@{}>{\raggedright\arraybackslash}p{3.13cm}rrrrrrr>{\raggedright\arraybackslash}p{1.65cm}@{}}
\caption{Center trials at intracluster correlation 0.362 with the effects on the probability scale matched to those at 0.10}\label{tab:supp_v4_ctr_icc}\\
\toprule
Design & \shortstack{Correct\\(MCSE)} & \shortstack{Short-\\fall} & \shortstack{Scenario\\mean} & \shortstack{False,\\not used\\to tune} & \shortstack{Difference from the fixed\\factorial (95\% interval)} & \shortstack{Max-t\\interval} & \shortstack{Correct,\\effects not\\matched} & \shortstack{Rule\\output} \\
\midrule
\endfirsthead
\multicolumn{9}{@{}l}{\textit{(continued)}}\\
\toprule
Design & \shortstack{Correct\\(MCSE)} & \shortstack{Short-\\fall} & \shortstack{Scenario\\mean} & \shortstack{False,\\not used\\to tune} & \shortstack{Difference from the fixed\\factorial (95\% interval)} & \shortstack{Max-t\\interval} & \shortstack{Correct,\\effects not\\matched} & \shortstack{Rule\\output} \\
\midrule
\endhead
\midrule\multicolumn{9}{r@{}}{\textit{(continued on the next page)}}\\
\endfoot
\bottomrule
\endlastfoot
\addlinespace\multicolumn{9}{@{}l}{\makebox[0pt][l]{\textit{24 + 8 centers, intracluster correlation 0.362, effects matched to 0.10}}}\\*
Fixed factorial design & 0.085 (0.004) & 0.102 & 0.099 & 0.011 & -- & -- & 0.059 & best, recommended\\*
Fixed factorial with the LAGO final rule & 0.104 (0.005) & 0.161 & 0.111 & 0.011 & \ensuremath{+}0.019 (0.009, 0.030) & (0.006, 0.033) & 0.090 & --\\
Factorial screening, then roll-out$^{s}$ & 0.044 (0.003) & 0.120 & 0.065 & 0.021 & \ensuremath{-}0.041 (\ensuremath{-}0.051, \ensuremath{-}0.031) & (\ensuremath{-}0.053, \ensuremath{-}0.028) & 0.046 & --\\
LAGO design with three stages & 0.081 (0.004) & 0.155 & 0.075 & 0.035 & \ensuremath{-}0.004 (\ensuremath{-}0.015, 0.007) & (\ensuremath{-}0.017, 0.010) & 0.067 & trade-off\\
LAGO design with two stages & 0.073 (0.004) & 0.137 & 0.064 & 0.036 & \ensuremath{-}0.012 (\ensuremath{-}0.023, \ensuremath{-}0.001) & (\ensuremath{-}0.025, 0.001) & 0.043 & recommended\\
\addlinespace\multicolumn{9}{@{}l}{\makebox[0pt][l]{\textit{48 + 16 centers, intracluster correlation 0.362, effects matched to 0.10}}}\\*
Fixed factorial design & 0.146 (0.005) & 0.108 & 0.149 & 0.003 & -- & -- & 0.131 & best, recommended\\
\end{longtable}
\par\noindent{\scriptsize The model that generates the outcomes has its conditional effects multiplied by one factor, chosen so that the effect that gives a marginal outcome probability of 0.60 at intracluster correlation 0.10 also gives 0.60 at 0.362, with the marginal probability averaged over the center effects. Every design was tuned anew, at the limit 0.10. Correct selection and shortfall are on the random center models with a goal package. Scenario mean is over the numbered scenarios with a goal package, and the next column gives the largest false selection over the scenarios without a goal package that were not used to tune. The max-t intervals hold jointly for the four differences. The column before the last gives correct selection at intracluster correlation 0.362 without the matching (Table~\ref{tab:supp_v3_centers}). The last column gives the output of the first step of the recommendation. The fixed factorial with the LAGO final rule enters this step only when its shortfall is at most 0.05 above that of the fixed factorial design. Letter $^{s}$ marks a design whose chosen outcome model has a stage term.\par}
\endgroup
\begingroup\widetablesize\setlength{\tabcolsep}{5pt}
\begin{longtable}{@{}>{\raggedright\arraybackslash}p{2.00cm}rrrrrrr@{}}
\caption{Center trials: the whole tuning repeated nine times with new random draws}\label{tab:supp_v4_ctr_tuning}\\
\toprule
Tuning & \shortstack{Fixed\\factorial:\\cutoff} & \shortstack{Fixed\\factorial:\\correct} & \shortstack{Fixed\\factorial:\\shortfall} & \shortstack{Factorial with the\\LAGO final rule:\\difference} & \shortstack{Screening,\\roll-out:\\difference} & \shortstack{LAGO, three\\stages:\\difference} & \shortstack{LAGO, two\\stages:\\difference} \\
\midrule
\endfirsthead
\multicolumn{8}{@{}l}{\textit{(continued)}}\\
\toprule
Tuning & \shortstack{Fixed\\factorial:\\cutoff} & \shortstack{Fixed\\factorial:\\correct} & \shortstack{Fixed\\factorial:\\shortfall} & \shortstack{Factorial with the\\LAGO final rule:\\difference} & \shortstack{Screening,\\roll-out:\\difference} & \shortstack{LAGO, three\\stages:\\difference} & \shortstack{LAGO, two\\stages:\\difference} \\
\midrule
\endhead
\midrule\multicolumn{8}{r@{}}{\textit{(continued on the next page)}}\\
\endfoot
\bottomrule
\endlastfoot
\addlinespace\multicolumn{8}{@{}l}{\makebox[0pt][l]{\textit{24 + 8 centers, intracluster correlation 0.02}}}\\*
First tuning & 0.019 & 0.448 & 0.232 & \ensuremath{+}0.001 (0.006) & \ensuremath{+}0.131 (0.009) & \ensuremath{+}0.038 (0.010) & --\\*
Repetition 1 & 0.019 & 0.450 & 0.230 & \ensuremath{-}0.002 (0.006) & \ensuremath{+}0.123 (0.009) & \ensuremath{+}0.021 (0.010) & --\\
Repetition 2 & 0.021 & 0.448 & 0.219 & \ensuremath{-}0.002 (0.007) & \ensuremath{+}0.125 (0.009) & \ensuremath{+}0.038 (0.010) & --\\
Repetition 3 & 0.021 & 0.449 & 0.218 & 0.000 (0.006) & \ensuremath{+}0.130 (0.009) & \ensuremath{+}0.035 (0.010) & --\\
Repetition 4 & 0.020 & 0.450 & 0.229 & 0.000 (0.006) & \ensuremath{+}0.130 (0.009) & \ensuremath{+}0.036 (0.010) & --\\
Repetition 5 & 0.022 & 0.442 & 0.203 & \ensuremath{+}0.011 (0.007) & \ensuremath{+}0.129 (0.010) & \ensuremath{+}0.042 (0.010) & --\\
Repetition 6 & 0.019 & 0.448 & 0.232 & \ensuremath{-}0.002 (0.006) & \ensuremath{+}0.121 (0.009) & \ensuremath{+}0.023 (0.010) & --\\
\end{longtable}
\par\noindent{\scriptsize The limit on false selection is 0.10. The last four columns give the difference in correct selection from the fixed factorial design, with its paired Monte Carlo standard error in parentheses. Each repetition draws new simulated trials for the tuning scenarios without a goal package and new random tuning models, and chooses the setting and the cutoff of each design anew. The designs are compared on the same simulated trials for reporting in every tuning. The standard deviation is over the 10 tunings. The widened interval is centered at the difference of the first tuning. It adds the variance between the 10 tunings to the squared Monte Carlo standard error, and its critical value is the $t$ quantile of Section~\ref{sec:S_further-ctrtuning}. A dash marks an adaptive design whose tuning was not repeated, because its simultaneous interval of a single tuning did not lie above 0 against every fixed design at any of the three limits. The tuning was not repeated with 24 + 8 centers at intracluster correlation 0.362, where this held for every adaptive design.\par}
\endgroup
\begingroup\widetablesize\setlength{\tabcolsep}{3.6pt}
\begin{longtable}{@{}>{\raggedright\arraybackslash}p{2.44cm}>{\raggedright\arraybackslash}p{3.04cm}>{\raggedright\arraybackslash}p{3.04cm}>{\raggedright\arraybackslash}p{3.04cm}>{\raggedright\arraybackslash}p{3.04cm}@{}}
\caption{Center trials: output of the first step of the recommendation with the shortfall allowance 0.02, 0.03, 0.05 and 0.10}\label{tab:supp_v4_ctr_allow}\\
\toprule
Kind of trial & Allowance 0.02 & Allowance 0.03 & Allowance 0.05 & Allowance 0.10 \\
\midrule
\endfirsthead
\multicolumn{5}{@{}l}{\textit{(continued)}}\\
\toprule
Kind of trial & Allowance 0.02 & Allowance 0.03 & Allowance 0.05 & Allowance 0.10 \\
\midrule
\endhead
\midrule\multicolumn{5}{r@{}}{\textit{(continued on the next page)}}\\
\endfoot
\bottomrule
\endlastfoot
24 + 8 centers, intracluster correlation 0.02 & Best: screening then roll-out. Recommended: screening then roll-out & Best: screening then roll-out. Recommended: screening then roll-out & Best: screening then roll-out. Recommended: screening then roll-out & Best: screening then roll-out. Recommended: screening then roll-out\\
24 + 8 centers, intracluster correlation 0.10 & Best: fixed factorial with the LAGO final rule. Recommended: none. Trade-off: fixed factorial with the LAGO final rule & Best: fixed factorial with the LAGO final rule. Recommended: none. Trade-off: fixed factorial with the LAGO final rule & Best: fixed factorial with the LAGO final rule. Recommended: fixed factorial with the LAGO final rule & Best: fixed factorial with the LAGO final rule. Recommended: fixed factorial with the LAGO final rule\\
24 + 8 centers, intracluster correlation 0.362 & Best: fixed factorial with the LAGO final rule. Recommended: none. Trade-off: fixed factorial with the LAGO final rule & Best: fixed factorial with the LAGO final rule. Recommended: none. Trade-off: fixed factorial with the LAGO final rule & Best: fixed factorial with the LAGO final rule. Recommended: fixed factorial with the LAGO final rule & Best: fixed factorial with the LAGO final rule. Recommended: fixed factorial with the LAGO final rule\\
48 + 16 centers, intracluster correlation 0.02 & Best: screening then roll-out. Recommended: LAGO with two stages. Trade-off: screening then roll-out & Best: screening then roll-out. Recommended: LAGO with two stages. Trade-off: screening then roll-out & Best: screening then roll-out. Recommended: LAGO with two stages. Trade-off: screening then roll-out & Best: screening then roll-out. Recommended: screening then roll-out and LAGO with two stages\\
\end{longtable}
\par\noindent{\scriptsize The limit on false selection is 0.10. The allowance is the largest excess of a design's shortfall over that of the fixed factorial design at which the first step still recommends the design. The allowance 0.05 is that of Section~\ref{sec:methods-sim} of the main text. A trade-off is a design that the first step would recommend if its shortfall were not counted. The fixed factorial with the LAGO final rule is among the designs only where its shortfall is at most 0.05 above that of the fixed factorial design, whatever the allowance of the column. Recommended designs are listed with fewer interim analyses first. The second step, which requires a design to be better than the fixed designs, is not applied in this table.\par}
\endgroup
\begingroup\scriptsize\setlength{\tabcolsep}{5pt}
\begin{longtable}{@{}>{\raggedright\arraybackslash}p{6.0cm}rrrrr@{}}
\caption{Center trials: rejection rate of the final test in Scenario 0, in which no package has an effect}\label{tab:supp_v4_ctr_test}\\
\toprule
Kind of trial & Level & \shortstack{Fixed\\factorial} & \shortstack{LAGO, two\\stages} & \shortstack{All designs,\\lowest to highest} & MCSE \\
\midrule
\endfirsthead
\multicolumn{6}{@{}l}{\textit{(continued)}}\\
\toprule
Kind of trial & Level & \shortstack{Fixed\\factorial} & \shortstack{LAGO, two\\stages} & \shortstack{All designs,\\lowest to highest} & MCSE \\
\midrule
\endhead
\midrule\multicolumn{6}{r@{}}{\textit{(continued on the next page)}}\\
\endfoot
\bottomrule
\endlastfoot
24 + 8 centers, intracluster correlation 0.02 & 0.025 & 0.022 & 0.025 & 0.022 to 0.025 & 0.002\\
24 + 8 centers, intracluster correlation 0.10 & 0.025 & 0.026 & 0.027 & 0.025 to 0.027 & 0.002\\
24 + 8 centers, intracluster correlation 0.362 & 0.025 & 0.030 & 0.033 & 0.030 to 0.033 & 0.002\\
48 + 16 centers, intracluster correlation 0.02 & 0.020 & 0.023 & 0.022 & 0.022 to 0.023 & 0.002\\
48 + 16 centers, intracluster correlation 0.10 & 0.020 & 0.027 & 0.026 & 0.026 to 0.027 & 0.002\\
48 + 16 centers, intracluster correlation 0.362 & 0.020 & 0.032 & 0.031 & 0.031 to 0.032 & 0.002\\
24 + 8 centers, intracluster correlation 0.362, effects matched to 0.10 & 0.025 & 0.030 & 0.033 & 0.030 to 0.033 & 0.002\\*
48 + 16 centers, intracluster correlation 0.362, effects matched to 0.10 & 0.020 & 0.032 & 0.031 & 0.031 to 0.032 & 0.002\\
\end{longtable}
\par\noindent{\scriptsize The final test compares the intervention centers with the concurrent control centers, one-sided, with the CR2 variance by center. Each rate is the proportion of 5,000 simulated trials in Scenario 0 in which the test rejected, at the limit 0.10. The test does not use the packages, so designs that place the same centers in each stage have the same rejection rate. The MCSE is that of the rate of the fixed factorial.\par}
\endgroup
\begingroup\scriptsize\setlength{\tabcolsep}{5pt}
\begin{longtable}{@{}>{\raggedright\arraybackslash}p{5.2cm}rrrr@{}}
\caption{Center trials: difference in correct selection from the fixed factorial design, with paired, Bonferroni and max-t intervals}\label{tab:supp_v4_ctr_simul}\\
\toprule
Design & Difference & \shortstack{Paired 95\%\\interval} & \shortstack{Bonferroni\\interval} & \shortstack{Max-t\\interval} \\
\midrule
\endfirsthead
\multicolumn{5}{@{}l}{\textit{(continued)}}\\
\toprule
Design & Difference & \shortstack{Paired 95\%\\interval} & \shortstack{Bonferroni\\interval} & \shortstack{Max-t\\interval} \\
\midrule
\endhead
\midrule\multicolumn{5}{r@{}}{\textit{(continued on the next page)}}\\
\endfoot
\bottomrule
\endlastfoot
\addlinespace\multicolumn{5}{@{}l}{\makebox[0pt][l]{\textit{24 + 8 centers, intracluster correlation 0.02, four designs besides the fixed factorial}}}\\*
Fixed factorial with the LAGO final rule & \ensuremath{+}0.001 & (\ensuremath{-}0.012, 0.013) & (\ensuremath{-}0.015, 0.017) & (\ensuremath{-}0.014, 0.016)\\*
Factorial screening, then roll-out & \ensuremath{+}0.131 & (0.113, 0.149) & (0.108, 0.154) & (0.109, 0.154)\\
LAGO design with three stages & \ensuremath{+}0.038 & (0.019, 0.057) & (0.013, 0.063) & (0.014, 0.062)\\
LAGO design with two stages & 0.000 & (\ensuremath{-}0.019, 0.020) & (\ensuremath{-}0.024, 0.025) & (\ensuremath{-}0.023, 0.024)\\
\addlinespace\multicolumn{5}{@{}l}{\makebox[0pt][l]{\textit{24 + 8 centers, intracluster correlation 0.10, seven designs besides the fixed factorial}}}\\*
Fixed factorial with the LAGO final rule & \ensuremath{+}0.027 & (0.016, 0.038) & (0.011, 0.042) & (0.012, 0.041)\\*
Factorial screening, then roll-out & \ensuremath{+}0.011 & (\ensuremath{-}0.004, 0.026) & (\ensuremath{-}0.010, 0.032) & (\ensuremath{-}0.009, 0.031)\\
\end{longtable}
\par\noindent{\scriptsize Paired differences in correct selection on the random center models with a goal package, at the limit 0.10, with the constants of the first tuning. The Bonferroni and max-t intervals hold jointly, at 95\%, for the differences of all designs of the kind of trial from the fixed factorial design. The group heading gives their number. These intervals do not include the variance between tunings, which Table~\ref{tab:supp_v4_ctr_tuning} adds.\par}
\endgroup
\begingroup\widetablesize\setlength{\tabcolsep}{5pt}
%
\par\noindent{\scriptsize Correct selection in the numbered scenarios with a goal dose of Table~\ref{tab:S_scenarios_full}, with its Monte Carlo standard error in parentheses, from 2,000 simulated trials of each scenario. Scenario 1 has the goal at the planned starting dose 0.6. Every design has the constants chosen by the tuning in its kind of trial, as in Table~\ref{tab:supp_v3_one}, and a design not listed in a kind of trial was not run there. With 10 dose levels, the numbered scenarios have the same shapes on 10 doses. Eligibility and the differences from the fixed design on the random curves are in Table~\ref{tab:v3_one} and Table~\ref{tab:supp_v4_one_paired}.\par}
\endgroup
\begingroup\widetablesize\setlength{\tabcolsep}{2.2pt}

\par\noindent{\scriptsize Correct selection in the numbered scenarios with a goal pair, which are Scenarios 1 to 5 of Table~\ref{tab:S_scenarios_full} and Scenarios 7 to 9 of Table~\ref{tab:scenarios} of the main text, with its Monte Carlo standard error in parentheses, from 2,000 simulated trials of each scenario. The outcome delay is a quarter of the enrollment period and enrollment continues. Every design has the constants chosen by the tuning in its kind of trial. No pair of the 3 by 3 grid is correct in Scenario 8, so the fixed 3 by 3 factorial cannot select a correct pair there. With 200 patients, the design of Jim\'enez and Tighiouart uses the larger final computation of Section~\ref{sec:S_further-two}, and with 100 patients it uses that of Section~\ref{sec:S_impl-two}. Table~\ref{tab:v3_two_centers} gives the eligibility of each design.\par}
\endgroup
\begingroup\widetablesize\setlength{\tabcolsep}{1.2pt}

\par\noindent{\scriptsize Correct selection in the numbered scenarios with a goal package of Table~\ref{tab:S_scenarios_full}, with its Monte Carlo standard error in parentheses, from 2,000 simulated trials of each scenario, at the limit 0.10 on false selection. In Scenario 5, the log odds of the outcome rise from the first to the last stage. For this scenario, the table also gives the shortfall, the proportion of trials whose selected package has a true outcome probability below 0.60. Scenario 1, full effects, is the scenario with the full estimated log odds ratios. The Monte Carlo standard error of a shortfall in this table is at most 0.012. Scenarios 2 and 6 were run only at intracluster correlation 0.10, and an entry -- marks a scenario that was not run. Scenario 4 was run only in the main center trial at 0.10. It has no column, because no design selected a correct package in any of its trials. The fixed package and both lists of packages were run only in the main center trial at 0.10. The fixed factorial with the LAGO final rule assigns centers as the fixed factorial design does and selects a package as the LAGO designs do (Section~\ref{sec:S_further-ctrrule}). At this limit, the outcome model has a stage term only for the fixed factorial design and the LAGO design with two stages in the main center trial at 0.362. Eligibility is in Table~\ref{tab:supp_v3_centers}.\par}
\endgroup
\subsection{Trials of two drugs: final computation of one design, repeated tunings and the minimum of three patients}\label{sec:S_further-two}

Our version of the design of \citet{jimenez2022combining} computes its posterior by importance sampling (Section~\ref{sec:S_impl-two}).
With the draws of Section~\ref{sec:S_impl-two}, two computations with different random numbers on the same trial selected the same final pair in 0.767 to 0.800 of 30 trials with 100 and with 200 patients.
With 16 times as many draws at the final selection (80,000 efficacy draws in each of four rounds), the two computations agreed in 0.933 of the trials at both sizes.
More draws did not raise the agreement to 0.95 at both sizes, because a small difference in the computation changes the selected pair when the posterior probability of a pair is close to the cutoff.
The allocation during the trial is the same as in Section~\ref{sec:S_impl-two}.
With 200 patients, the design was tuned again and run again on the reporting surfaces with the larger final computation, and its correct selection changed by at most 0.006.
Every result that we report for this design with 200 patients uses the larger final computation, unless the text says otherwise.
We made this change after the results with the smaller computation had been seen.
With 100 patients, every reported result uses the smaller computation of Section~\ref{sec:S_impl-two}, unless the text says otherwise.
We also tuned the design with the larger computation at this size.
With 100 patients, the tuning with the larger computation chose the same setting at the limit 0.05, another learning setting at the limit 0.10, and the same learning setting with another rule for the final selection at the limit 0.20.
After results had been seen, we ran the design with the larger computation on the reporting surfaces with 100 patients at the limit 0.05, where its result was narrow.
This run is a sensitivity analysis, and we decided before it that it would not change the recommendation.
The correct selection of the design was then 0.308, against 0.317 with the smaller computation (paired difference \ensuremath{-}0.009, 95\% interval \ensuremath{-}0.017 to \ensuremath{-}0.0001).
It was higher than that of the fixed 3 by 3 factorial by 0.058 (0.012), and the widened interval of 0.024 to 0.091 lay above 0.
It was higher than that of the fixed 5 by 5 factorial by 0.035 (0.012), but the widened interval of \ensuremath{-}0.006 to 0.076 included 0.
With the larger computation, the design was therefore not better than both fixed factorials.
These intervals use the variance between tunings of the smaller computation, because the design was tuned only once with the larger one.
With the larger computation, the check against the paper (Section~\ref{sec:S_checks}) gave a rate of dose-limiting toxicity in the second stage of 0.410, against 0.394 in the authors' saved run.
This rate was the same as with the draws of Section~\ref{sec:S_impl-two}, so the check failed with both computations.
With 200 patients, we also tuned this design over all seven of its learning settings and ran the chosen settings on the reporting surfaces, and we ran more trials in Scenarios 6 and 10. The next two paragraphs give the results.

When the tuning chose among all seven learning settings, it chose a setting other than the reported one at the limits 0.05 and 0.10, and the same setting at 0.20 (Table~\ref{tab:supp_v5_two_rep}).
At the limit 0.05, the setting that rounds each dose down instead of to the nearest dose raised correct selection on the tuning surfaces from 0.417 to 0.458, each with a Monte Carlo standard error of 0.016.
On the reporting surfaces, its difference from the reported setting was \ensuremath{+}0.022 (paired 95\% interval \ensuremath{-}0.002 to 0.045), and its largest false selection in Scenarios 6 and 10 was 0.095, above the bound 0.08, so it was not eligible.
It met the limit on the tuning scenarios without a goal, but not on these two scenarios.
At the limit 0.10, the setting with a first stage of three quarters of the patients raised correct selection on the tuning surfaces from 0.501 to 0.503, each with a Monte Carlo standard error of 0.016. On the reporting surfaces, its difference from the reported setting was \ensuremath{-}0.016 (paired 95\% interval \ensuremath{-}0.036 to 0.004).
It was eligible, and its difference from the fixed 3 by 3 factorial was \ensuremath{+}0.045.
We did not repeat the tuning over all seven settings.
With the variance between tunings of the reported version, the interval for this difference ran from \ensuremath{-}0.004 to 0.095, so the design with this setting was not better than the fixed 3 by 3 factorial.
With this setting, the second step would recommend the fixed 3 by 3 factorial with 200 patients at the limit 0.10.
The recommendations at the limits 0.05 and 0.20 are the same with either setting.
Tables~\ref{tab:v3_two_centers} and~\ref{tab:v3_recommend} of the main text keep the reported setting, which was chosen from two settings.

With 200 patients at the limit 0.10 and 2{,}000 reporting trials in each of Scenarios 6 and 10, the largest false selection of this design in these scenarios was 0.128 (Monte Carlo standard error 0.007), close to the bound 0.13 for eligibility. The largest false selection of the fixed 5 by 5 factorial was 0.141, above the bound.
We ran 6{,}000 more trials in each of the two scenarios for this design, for its version with the other learning setting and for the fixed 5 by 5 factorial, with the same cutoffs and new random numbers (Table~\ref{tab:supp_v5_two_elig}).
With all 8{,}000 trials, the largest false selection was 0.128 (0.004) for this design, 0.120 for its version with the other learning setting and 0.149 for the fixed 5 by 5 factorial.
This design stayed eligible, with its largest false selection 0.43 standard errors below the bound, so its 95\% interval for this false selection reaches the bound. The fixed 5 by 5 factorial stayed not eligible.
With the 8{,}000 trials, both steps of the recommendation give the same design as before.

We repeated the whole tuning five times in every kind of trial of two drugs, for all five designs, and computed the result of every tuning on the same surfaces (Table~\ref{tab:supp_v5_two_tune}).
Each difference in correct selection thus has six values, that of the reported tuning and those of the five repetitions.
The variance between tunings is the variance of these six differences, with divisor 5 and no Monte Carlo error subtracted.
It was computed separately for each design, for each of the two fixed factorials it is compared with, and in each kind of trial.
Its square root was 0.0020 to 0.0205.
The interval of a difference is centered at the difference of the reported tuning.
Its variance is the sum of the squared Monte Carlo standard error and the variance between tunings.
Its critical value is a quantile of the $t$ distribution with the Satterthwaite degrees of freedom of this sum, at the level that allows for the four designs other than the fixed 3 by 3 factorial (Table~\ref{tab:supp_two_int}).
We added the variance between tunings and this critical value after results had been seen.

With these intervals, an eligible adaptive design was better than every eligible fixed design in three of the six kinds of trial of two drugs.
With the Monte Carlo error only and the normal critical value, an adaptive design was better in the same three kinds of trial, and in one of them, with 100 patients at the limit 0.05, the LAGO design on stages of patients was better too.
The difference of this LAGO design from the fixed 5 by 5 factorial ranged from \ensuremath{-}0.001 to \ensuremath{+}0.044 over the six tunings, and with the variance between tunings added its interval included 0.

With 100 patients at the limit 0.05, the tuning chose the same learning setting of the design of Jim\'enez and Tighiouart every time.
Its difference from the fixed 5 by 5 factorial ranged from \ensuremath{+}0.028 to \ensuremath{+}0.059, with a mean of \ensuremath{+}0.044 and a standard deviation of 0.0099.
The lower end of the interval was 0.0025, and it would be 0 if the variance between tunings were 1.2 times the measured value.
With 200 patients at the limit 0.10, the tuning chose two learning settings of this design.
Its difference from the fixed 3 by 3 factorial ranged from \ensuremath{+}0.026 to \ensuremath{+}0.062, with a mean of \ensuremath{+}0.050 and a standard deviation of 0.0125.
The difference of the reported tuning was the largest of the six.
The lower end of the interval was 0.012, and it would be 0 if the variance between tunings were 1.8 times the measured value.
If the interval were centered at the mean of the six tunings, its lower end would be 0.0007.
With 200 patients at the limit 0.20, the tuning chose four learning settings of the design of Willard et al.
Its difference from the fixed 3 by 3 factorial ranged only from \ensuremath{+}0.055 to \ensuremath{+}0.062, and its difference from the fixed 5 by 5 factorial from \ensuremath{+}0.084 to \ensuremath{+}0.097.
A variance computed from six tunings has five degrees of freedom and is itself uncertain.
If the six differences are normal, the 95\% interval for the true variance runs from 0.39 to 6.0 times the measured value.
Both results for the design of Jim\'enez and Tighiouart would therefore be lost at values of the variance that this uncertainty does not exclude.

Every design, the goal pair and the scoring use the same order of pairs of equal total dose, the order that defines the goal pair (Section~\ref{sec:S_sim-trials}).
We made this order the same everywhere after results had been seen.
In Scenarios 1 and 2, the correct selection of the LAGO design on stages of patients was at most 0.157 and 0.009 (Table~\ref{tab:supp_v5_scen_two}).
Its model is a plane on the logit scale without an interaction, which may be one reason, but we did not test this.

The minimum of three patients with an observed outcome at the selected pair is our own rule.
We added it after a first set of simulations had been seen and before the designs were tuned for the results reported here.
The published design of Willard et al.\ does not have it.
After results had been seen, we also computed the results without this minimum, with the setting and the cutoff of every design tuned anew and with the same rules for eligibility and for the recommendation (Table~\ref{tab:supp_two_nomin}).
The minimum lowered the correct selection of the design of Willard et al.\ in every kind of trial.
With 200 patients at the limit 0.10, its correct selection was 0.425 with the minimum and 0.503 without it.
The correct selection of the design of Jim\'enez and Tighiouart was 0.489 and 0.493, and that of the fixed 5 by 5 factorial was 0.438 and 0.437.
Without the minimum, the design of Willard et al.\ would be recommended in three kinds of trial, with 100 patients at the limit 0.05 and with 200 patients at the limits 0.10 and 0.20.
In the first two of these, it would be recommended instead of the design of Jim\'enez and Tighiouart.
With 200 patients at the limits 0.10 and 0.20, the design of Jim\'enez and Tighiouart would also be better than every eligible fixed design, but the first step would give only the design of Willard et al.
In the other kinds of trial, the same fixed factorial would be recommended as with the minimum.
Without the minimum, up to 0.294 of all trials on the random surfaces with the design of Willard et al.\ selected a pair at which fewer than three patients had an observed outcome.

\subsection{The recommendation in two steps}\label{sec:S_further-rec}

Table~\ref{tab:v3_recommend} of the main text recommends designs in two steps.
The first step is the rule of Section~\ref{sec:methods-sim} of the main text, which was fixed before the tuned designs were run on the random curves, surfaces and center models. Trials of numbered scenarios with the same random numbers had been run before it was fixed.
It takes the eligible design with the highest correct selection and every eligible design whose paired 95\% interval for the difference from it lies above $-$0.03.
In the center trials, it also requires that the shortfall of a design be at most 0.05 above that of the fixed factorial design.
The second step, which we added after results had been seen, keeps an adaptive design of the first step only when it is better than every eligible fixed design.
In this paper, an adaptive design is better when its simultaneous 95\% interval for the difference in correct selection lies above 0 against every eligible fixed design of the kind of trial.
This interval, called the widened interval below, adds the variance between tunings to the variance of the difference and allows for the number of designs of the kind of trial (Sections~\ref{sec:S_further-tuning}, \ref{sec:S_further-ctrtuning} and~\ref{sec:S_further-two}).
For one drug, the fixed designs are the fixed design, the fixed design with one interim analysis and the fixed design with the LAGO final rule (Section~\ref{sec:S_further-rule}).
All three were eligible in every kind of trial of one drug.
We added the allowance for the number of designs, the variance between tunings and the comparison with every fixed design after results had been seen.
The paired 95\% intervals of Section~\ref{sec:S_results} and the intervals of a single tuning (Sections~\ref{sec:S_further-mult} and~\ref{sec:S_further-ctrmult}) only describe differences.
When no adaptive design remains, a fixed design is recommended.
For one drug, this is always the design called the fixed design, also where another of the three fixed designs had a higher correct selection.
For two drugs and for centers, it is the eligible fixed design with the higher correct selection.
Table~\ref{tab:supp_r65_rec} gives the output of both steps in every kind of trial.
In the trials of two drugs, false selection in Scenario~0 never exceeded the larger of the false selections in Scenarios 6 and 10.
The largest false selection over Scenarios 0, 6 and 10 in Table~\ref{tab:supp_v3_two} is therefore the largest over Scenarios 6 and 10, the scenarios that the rule uses.

An eligible adaptive design was better than every eligible fixed design in seven of the 35 kinds of trial.
These are two of the 23 kinds of trial of one drug, three of the six of two drugs and two of the six kinds of center trial.
In the center trials, factorial screening, then roll-out, counts among the adaptive designs, because it changes the package once in response to the outcomes of the first stage.
The fixed designs for centers are the fixed factorial design and, where its shortfall is at most 0.05 above that of the fixed factorial design, the fixed factorial with the LAGO final rule.
Factorial screening, then roll-out, is recommended in two kinds of center trial and no LAGO design in any.
In the other four, a fixed design is recommended, the fixed factorial design in two and the fixed factorial with the LAGO final rule in two.
In the larger center trial at intracluster correlation 0.02, the first step gives the LAGO design with two stages, whose interval was \ensuremath{-}0.005 to 0.042, so the fixed factorial design is recommended.
The recommendation of factorial screening, then roll-out, assumes that the outcome does not drift over the stages (Section~\ref{sec:S_further-ctrrule}).
A fixed design is recommended in 28 kinds of trial, 21 of one drug, three of two drugs and four of centers.
An adaptive design is recommended in the other seven, the kinds of trial in which an adaptive design was better.
For one drug, the first step gives an adaptive design in 21 kinds of trial, and the second step keeps an adaptive design in two of them.
In the planned trial of one drug, the first step gives the continual design.
Its widened interval for the difference from the fixed design was \ensuremath{-}0.023 to 0.118, so the fixed design is recommended.
With 200 patients, paused enrollment and delay 0.50, the first step gives the fixed design with one interim analysis.
The second step keeps only adaptive designs, so the fixed design is recommended there too.
For one drug, the first step compared the designs that were run before results had been seen, and it gives the same designs when the fixed design with the LAGO final rule is added to them.
In the center trials at the limit 0.10, adding the fixed factorial with the LAGO final rule changes the designs that the first step gives in the main center trial at 0.10 and at 0.362, where it then gives this fixed design alone.

\subsection{Numbers of tuning settings}\label{sec:S_further-settings}

Table~\ref{tab:supp_r65_settings} gives the number of settings tried for each design.
A learning setting changes how patients or centers are allocated, and a variant of the final selection changes only how the dose, pair or package is selected at the end.
Each design had at most 14 learning settings and up to 24 settings in all.
The numbers differ between designs.
In the trials of one drug, the correlated Beta design had 10 learning settings and the LAGO design on stages of patients five.
The continual design had seven learning settings without an outcome delay and 14 with one, because its rule before the first observed outcome was then also tuned (Section~\ref{sec:S_impl}).
The number of stages was tuned only for the LAGO design on stages of patients, while the three-stage and quasi-likelihood designs have three stages in every setting.
With 10 dose levels, the tuning chose two stages for the LAGO design.
Its best setting with three stages had a difference of \ensuremath{+}0.066 (0.012) from the fixed design, and the lowest lower end of its widened intervals against the three fixed designs was 0.001, with the variance between tunings of the reported design in place of its own.
In the trials of two drugs, the LAGO design on stages of patients had eight learning settings, the design of \citet{willard2026bayesian} six and our version of the design of \citet{jimenez2022combining} two.
Because the chosen setting is the best of these settings on the tuning curves, a design with more settings could fit the distribution of the tuning curves more closely (Section~\ref{sec:S_tuning}).

\begingroup\widetablesize\setlength{\tabcolsep}{5pt}
\begin{longtable}{@{}>{\raggedright\arraybackslash}p{2.26cm}>{\raggedright\arraybackslash}p{1.57cm}rrrrrr@{}}
\caption{Trials of two drugs with 200 patients: the design of Jim\'enez and Tighiouart with the learning setting that the tuning over seven settings chose, on the reporting surfaces}\label{tab:supp_v5_two_rep}\\
\toprule
Learning setting & \shortstack{Final\\selection} & Cutoff & \shortstack{Correct,\\tuning\\surfaces} & \shortstack{Correct,\\reporting\\surfaces} & \shortstack{Largest false\\selection,\\Scenarios 6, 10} & Eligible & \shortstack{Minus the fixed 3 by 3\\factorial (widened\\interval)} \\
\midrule
\endfirsthead
\multicolumn{8}{@{}l}{\textit{(continued)}}\\
\toprule
Learning setting & \shortstack{Final\\selection} & Cutoff & \shortstack{Correct,\\tuning\\surfaces} & \shortstack{Correct,\\reporting\\surfaces} & \shortstack{Largest false\\selection,\\Scenarios 6, 10} & Eligible & \shortstack{Minus the fixed 3 by 3\\factorial (widened\\interval)} \\
\midrule
\endhead
\midrule\multicolumn{8}{r@{}}{\textit{(continued on the next page)}}\\
\endfoot
\bottomrule
\endlastfoot
\addlinespace\multicolumn{8}{@{}l}{\makebox[0pt][l]{\textit{200 patients, limit 0.05}}}\\*
first stage half (reported) & posterior probability & 0.870 & 0.417 (0.016) & 0.424 (0.011) & 0.056 (0.005) & yes & \ensuremath{+}0.058 (\ensuremath{-}0.016, 0.132) \\*
doses rounded down & posterior probability & 0.756 & 0.458 (0.016) & 0.445 (0.011) & 0.095 (0.007) & no & \ensuremath{+}0.080 (0.006, 0.154) \\
\addlinespace\multicolumn{8}{@{}l}{\makebox[0pt][l]{\textit{200 patients, limit 0.10}}}\\*
first stage half (reported) & posterior probability & 0.764 & 0.501 (0.016) & 0.489 (0.011) & 0.128 (0.007) & yes & \ensuremath{+}0.062 (0.012, 0.111) \\*
first stage three quarters & posterior probability & 0.771 & 0.503 (0.016) & 0.473 (0.011) & 0.119 (0.007) & yes & \ensuremath{+}0.045 (\ensuremath{-}0.004, 0.095) \\
\end{longtable}
\par\noindent{\scriptsize Reported: the learning setting chosen among the two settings of our tuning and used in Table~\ref{tab:v3_recommend} of the main text. The other row of each limit gives the setting with the highest correct selection on the tuning surfaces when the tuning chose among all seven settings, run with the cutoff of that tuning. The table gives correct selection on the 1{,}000 tuning surfaces and on the reporting surfaces with a goal, with its Monte Carlo standard error in parentheses. The false selection is over 2{,}000 trials in each of Scenarios 6 and 10, with its binomial Monte Carlo standard error. A design is eligible when its largest false selection is at most the limit plus 0.03. The widened interval is that of Section~\ref{sec:S_further-two}. We did not repeat the tuning over seven settings, so the interval of the other setting uses the variance between tunings of the reported version at the same limit. With 200 patients at the limit 0.20, the tuning over seven settings chose the reported setting.\par}
\endgroup

\begingroup\scriptsize\setlength{\tabcolsep}{5pt}

\par\noindent{\scriptsize False selection, with its binomial Monte Carlo standard error in parentheses. The new trials use new random numbers and the same cutoffs. A design is eligible when its largest false selection in the two scenarios is at most the bound 0.13, the limit plus 0.03.\par}
\endgroup

\begingroup\scriptsize\setlength{\tabcolsep}{5pt}
%
\par\noindent{\scriptsize Each tuning draws new simulated trials for the tuning scenarios without a goal and new random tuning surfaces, and chooses the setting and the cutoff of every design anew, the fixed factorials included. The differences are computed on the same reporting surfaces with a goal in every tuning. The last column gives the number of different learning settings that the tunings chose for the design. The fixed factorials have one learning setting. The reported tuning is the one used in every other table. Table~\ref{tab:supp_two_int} gives the standard deviation over the six tunings and the interval of each difference. With 200 patients, the design of Jim\'enez and Tighiouart uses the larger final computation of Section~\ref{sec:S_further-two}, and with 100 patients it uses that of Section~\ref{sec:S_impl-two}.\par}
\endgroup

\begingroup\widetablesize\setlength{\tabcolsep}{5pt}

\par\noindent{\scriptsize Difference in correct selection of the reported tuning, with its paired Monte Carlo standard error (MCSE) in parentheses. The interval is the difference plus and minus the critical value times the square root of the sum of two variances, the squared Monte Carlo standard error and the variance of the difference over six tunings. The critical value is the quantile of the $t$ distribution at $1 - 0.025/4$, for the four designs other than the fixed 3 by 3 factorial, with the Satterthwaite degrees of freedom of the sum. An adaptive design is better when it is eligible and its interval lies above 0 against every eligible fixed factorial. The two fixed factorials are not adaptive designs, so the last column has no entry for them. An end of an interval within 0.003 of 0 is given to four decimals. With 200 patients, the design of Jim\'enez and Tighiouart uses the larger final computation of Section~\ref{sec:S_further-two}, and with 100 patients it uses that of Section~\ref{sec:S_impl-two}.\par}
\endgroup

\begingroup\widetablesize\setlength{\tabcolsep}{3.4pt}

\par\noindent{\scriptsize The minimum of three patients with an observed outcome at the selected pair is our own rule (Section~\ref{sec:S_sim-measures}). For this table, the setting and the cutoff of every design were tuned anew without this minimum, and the rules for eligibility, for the first step and for a better design are the same as in the rest of the paper. Correct selection is on the random surfaces with a goal pair, with its Monte Carlo standard error (MCSE) in parentheses. The largest false selection is over Scenarios 6 and 10. The column of selected pairs with fewer than three patients gives the proportion of all trials on the random surfaces that selected such a pair without the minimum. The intervals are for the difference in correct selection from each fixed factorial without the minimum, from six tunings, as in Table~\ref{tab:supp_two_int}. With 200 patients at the limit 0.10, the fixed 5 by 5 factorial is not eligible, with and without the minimum. With 200 patients, the design of Jim\'enez and Tighiouart uses the larger final computation of Section~\ref{sec:S_further-two}, and with 100 patients it uses that of Section~\ref{sec:S_impl-two}.\par}
\endgroup
\begingroup\widetablesize\setlength{\tabcolsep}{5pt}
\begin{longtable}{@{}>{\raggedright\arraybackslash}p{3.83cm}>{\raggedright\arraybackslash}p{3.65cm}>{\raggedright\arraybackslash}p{3.65cm}>{\raggedright\arraybackslash}p{3.13cm}@{}}
\caption{Recommendation in two steps in every kind of trial}\label{tab:supp_r65_rec}\\
\toprule
Kind of trial & First step: designs that it gives & Eligible adaptive designs better than every eligible fixed design (widened interval above 0) & Recommended in Table~\ref{tab:v3_recommend} \\
\midrule
\endfirsthead
\multicolumn{4}{@{}l}{\textit{(continued)}}\\
\toprule
Kind of trial & First step: designs that it gives & Eligible adaptive designs better than every eligible fixed design (widened interval above 0) & Recommended in Table~\ref{tab:v3_recommend} \\
\midrule
\endhead
\midrule\multicolumn{4}{r@{}}{\textit{(continued on the next page)}}\\
\endfoot
\bottomrule
\endlastfoot
\addlinespace\multicolumn{4}{@{}l}{\makebox[0pt][l]{\textit{Trials of one drug}}}\\*
60 patients, no delay, enrollment continues & LAGO design on stages of patients and three-stage design & None & Fixed design \\*
60 patients, delay 0.25, enrollment continues & LAGO design on stages of patients & None (without the variance between tunings: LAGO design on stages of patients) & Fixed design \\
60 patients, delay 0.50, enrollment continues & LAGO design on stages of patients and continual design & None (without the variance between tunings: LAGO design on stages of patients and continual design) & Fixed design \\
100 patients, no delay, enrollment continues & LAGO design on stages of patients & None & Fixed design \\
100 patients, delay 0.25, enrollment continues (planned trial) & Continual design & None (without the variance between tunings: continual design) & Fixed design \\
100 patients, delay 0.50, enrollment continues & LAGO design on stages of patients & None & Fixed design \\
200 patients, no delay, enrollment continues & LAGO design on stages of patients & None (without the variance between tunings: LAGO design on stages of patients) & Fixed design \\
200 patients, delay 0.25, enrollment continues & LAGO design on stages of patients & None (without the variance between tunings: LAGO design on stages of patients) & Fixed design \\
200 patients, delay 0.50, enrollment continues & LAGO design on stages of patients & None (without the variance between tunings: LAGO design on stages of patients) & Fixed design \\
300 patients, no delay, enrollment continues & LAGO design on stages of patients & None (without the variance between tunings: LAGO design on stages of patients) & Fixed design \\
300 patients, delay 0.25, enrollment continues & LAGO design on stages of patients & None & Fixed design \\
300 patients, delay 0.50, enrollment continues & LAGO design on stages of patients & LAGO design on stages of patients & LAGO design on stages of patients \\
100 patients, delay 0.25, enrollment paused & LAGO design on stages of patients & None (without the variance between tunings: LAGO design on stages of patients) & Fixed design \\
100 patients, delay 0.50, enrollment paused & Fixed design & None & Fixed design \\
200 patients, delay 0.25, enrollment paused & LAGO design on stages of patients & None (without the variance between tunings: LAGO design on stages of patients) & Fixed design \\
200 patients, delay 0.50, enrollment paused & Fixed design with one interim analysis & None & Fixed design \\
100 patients, delay 0.25, enrollment continues, limit 0.05 & LAGO design on stages of patients, three-stage design and continual design & None & Fixed design \\
100 patients, delay 0.25, enrollment continues, limit 0.20 & LAGO design on stages of patients & None & Fixed design \\
200 patients, delay 0.25, enrollment continues, limit 0.05 & Three-stage design & None & Fixed design \\
200 patients, delay 0.25, enrollment continues, limit 0.20 & LAGO design on stages of patients & None & Fixed design \\
100 patients, delay 0.50, enrollment continues, toxicity seen at a quarter of the response delay & Continual design & None & Fixed design \\
200 patients, delay 0.50, enrollment continues, toxicity seen at a quarter of the response delay & LAGO design on stages of patients & None & Fixed design \\
100 patients, delay 0.25, enrollment continues, 10 dose levels & LAGO design on stages of patients and continual design & LAGO design on stages of patients and continual design & LAGO design on stages of patients and continual design \\
\addlinespace\multicolumn{4}{@{}l}{\makebox[0pt][l]{\textit{Trials of two drugs, delay 0.25, enrollment continues}}}\\*
100 patients, limit 0.10. Fixed design: fixed 3 by 3 factorial & Design of Jim\'enez and Tighiouart and design of Willard et al. & None & Fixed 3 by 3 factorial \\*
100 patients, limit 0.05. Fixed design: fixed 5 by 5 factorial & LAGO design on stages of patients and design of Jim\'enez and Tighiouart & Design of Jim\'enez and Tighiouart (without the variance between tunings: LAGO design on stages of patients and design of Jim\'enez and Tighiouart) & Design of Jim\'enez and Tighiouart \\
100 patients, limit 0.20. Fixed design: fixed 5 by 5 factorial & Design of Jim\'enez and Tighiouart and design of Willard et al. & None & Fixed 5 by 5 factorial \\
200 patients, limit 0.10. Fixed design: fixed 3 by 3 factorial & Design of Jim\'enez and Tighiouart & Design of Jim\'enez and Tighiouart & Design of Jim\'enez and Tighiouart \\
200 patients, limit 0.05. Fixed design: fixed 5 by 5 factorial & Fixed 5 by 5 factorial & None & Fixed 5 by 5 factorial \\
200 patients, limit 0.20. Fixed design: fixed 3 by 3 factorial & Design of Willard et al. & Design of Willard et al. & Design of Willard et al. \\
\addlinespace\multicolumn{4}{@{}l}{\makebox[0pt][l]{\textit{Center trials, limit 0.10}}}\\*
Main center trial, intracluster correlation 0.02 & Factorial screening then roll-out & Factorial screening then roll-out and LAGO design with three stages & Factorial screening then roll-out \\*
Main center trial, intracluster correlation 0.10 & Fixed factorial with the LAGO final rule & None & Fixed factorial with the LAGO final rule \\
Main center trial, intracluster correlation 0.362 & Fixed factorial with the LAGO final rule & None & Fixed factorial with the LAGO final rule \\
Larger center trial, intracluster correlation 0.02 & LAGO design with two stages & None & Fixed factorial design \\
Larger center trial, intracluster correlation 0.10 & Factorial screening then roll-out & Factorial screening then roll-out & Factorial screening then roll-out \\*
Larger center trial, intracluster correlation 0.362 & Fixed factorial design & None & Fixed factorial design \\
\end{longtable}
\par\noindent{\scriptsize The first step is the rule of Section~\ref{sec:methods-sim} of the main text. For centers, it includes the shortfall condition. The second step keeps an adaptive design of the first step only when its widened simultaneous 95\% interval lies above 0 against every eligible fixed design, and a fixed design is recommended when none remains. The widened interval adds the variance between tunings to the variance of each difference and uses a $t$ critical value that allows for the number of designs of the kind of trial (Sections~\ref{sec:S_further-tuning}, \ref{sec:S_further-ctrtuning} and~\ref{sec:S_further-two}). The variance between tunings is that of the design itself in the same kind of trial. For one drug, the fixed designs are the fixed design, the fixed design with one interim analysis and the fixed design with the LAGO final rule. For two drugs, they are the two fixed factorials, and the row names the eligible one with the higher correct selection. For centers, they are the fixed factorial design and, where its shortfall is at most 0.05 above that of the fixed factorial design, the fixed factorial with the LAGO final rule. Where the verdict without the variance between tunings differs, it is given in parentheses. Factorial screening then roll-out counts among the adaptive designs, because it changes the package once. Its recommendation assumes that the outcome does not drift over the stages (Section~\ref{sec:S_further-ctrrule}). The limit on false selection is 0.10 unless the row gives another.\par}
\endgroup
\begingroup\scriptsize\setlength{\tabcolsep}{5pt}
\begin{longtable}{@{}>{\raggedright\arraybackslash}p{6.5cm}rr@{}}
\caption{Numbers of tuning settings tried for each design in each kind of trial}\label{tab:supp_r65_settings}\\
\toprule
Design & \shortstack{Learning\\settings} & \shortstack{Settings\\in all} \\
\midrule
\endfirsthead
\multicolumn{3}{@{}l}{\textit{(continued)}}\\
\toprule
Design & \shortstack{Learning\\settings} & \shortstack{Settings\\in all} \\
\midrule
\endhead
\midrule\multicolumn{3}{r@{}}{\textit{(continued on the next page)}}\\
\endfoot
\bottomrule
\endlastfoot
\addlinespace\multicolumn{3}{@{}l}{\makebox[0pt][l]{\textit{Trials of one drug}}}\\*
Fixed design & 1 & 6 \\*
Fixed design with one interim analysis & 1 & 6 \\
LAGO design on stages of patients & 5 & 5 \\
Three-stage design & 7 & 7 \\
Continual design, no outcome delay & 7 & 7 \\
Continual design, with an outcome delay & 14 & 14 \\
Fixed design with the LAGO final rule & 1 & 1 \\
Correlated Beta design & 10 & 10 \\
Stochastic approximation design & 2 & 4 \\
Quasi-likelihood design & 4 & 8 \\
Randomization among listed doses & 4 & 8 \\
\addlinespace\multicolumn{3}{@{}l}{\makebox[0pt][l]{\textit{Trials of two drugs}}}\\*
Fixed 3 by 3 factorial & 1 & 3 \\*
Fixed 5 by 5 factorial & 1 & 3 \\
LAGO design on stages of patients & 8 & 8 \\
Design of Jim\'enez and Tighiouart & 2 & 12 \\
Design of Willard et al. & 6 & 24 \\
\addlinespace\multicolumn{3}{@{}l}{\makebox[0pt][l]{\textit{Center trials}}}\\*
Fixed factorial design & 1 & 2 \\*
Fixed factorial with the LAGO final rule & 1 & 6 \\
Factorial screening, then roll-out & 5 & 10 \\
LAGO design with three stages & 2 & 6 \\
LAGO design with two stages & 1 & 6 \\
Fixed package & 1 & 1 \\
Randomization among listed packages & 4 & 4 \\*
Randomization among a second list of packages & 4 & 4 \\
\end{longtable}
\par\noindent{\scriptsize A learning setting is one combination of the values of the constants that change the allocation. Settings in all counts each learning setting with each variant of the final selection. Each number is the same in every kind of trial in which the design was run, except for the continual design, which has two rows.\par}
\endgroup
\section{Further points of the discussion}\label{sec:S_disc_overflow}

This section gives five points of the Discussion of the main text (Section~\ref{sec:discussion}) for which the main text has no room.

\paragraph{Final test of the center trials with no package effect}
In Scenario 0 of the center trials, no package has an effect, so every rejection of the final test of the intervention centers against the control centers is a type I error.
The proof for the LAGO design (Section~\ref{sec:S_tabnotes1}, note j) shows that adaptation does not change this error asymptotically.
The proof does not show that the error equals the level of the test in a trial of finite size.
In three kinds of center trial, the rejection rate of every design was more than two Monte Carlo standard errors above the level.
The paragraph Final tests of Section~\ref{sec:S_limits} gives these rates at the limit 0.10 and the levels of the test.
In the main center trial at an intracluster correlation of 0.362, the rejection rate closest to the level was 2.1 Monte Carlo standard errors above it.
In the larger center trial, the rejection rate closest to the level was 2.7 Monte Carlo standard errors above it at 0.10 and 4.3 Monte Carlo standard errors above it at 0.362.
The fixed factorial design, which does not adapt, was among the designs above the level in all three kinds of trial.
Adaptation alone therefore does not explain the excess.
In the main center trial at 0.362, however, the rejection rate of the LAGO design with two stages was 0.033, higher than the rate of 0.030 for the fixed factorial design.
The fixed package and randomization among listed packages were run only in the main center trial at 0.10.
In that kind of trial, the rejection rate of no design was more than two Monte Carlo standard errors above the level.

\paragraph{Recommendation for each center trial}
At the limit 0.10, factorial screening, then roll-out, is recommended in the main center trial at an intracluster correlation of 0.02 and in the larger center trial at 0.10.
Both steps of the recommendation give it there, and this recommendation assumes that the outcome does not drift over the stages (Section~\ref{sec:S_further-ctrrule}).
In the main center trial at 0.02, the LAGO design with three stages was also better than the fixed factorial design, but the first step did not give it, because its correct selection was 0.486, against 0.579 for factorial screening, then roll-out.
In the larger center trial at 0.02, factorial screening, then roll-out, had the highest correct selection.
Its shortfall, the proportion of trials whose selected package is below the goal, was more than 0.05 above that of the fixed factorial design (0.347 against 0.289).
The first step gave the LAGO design with two stages there, which was not better than the fixed factorial design, so the fixed factorial design is recommended (Section~\ref{sec:S_further-rec}).
In the main center trial at 0.10 and at 0.362, no adaptive design was better, and the recommended fixed design is the fixed factorial with the LAGO final rule.
In the larger center trial at 0.362, no adaptive design was better, and the fixed factorial design is recommended.
In five of the six kinds of center trial, the designs that the first step gives at the limit 0.05 or 0.20 differ from those it gives at 0.10 (Table~\ref{tab:supp_v3_rec}).

\paragraph{Trials of one drug with 10 dose levels}
The trial with 10 dose levels is otherwise the planned trial of one drug, with 100 patients, an outcome delay of a quarter of the enrollment period, continued enrollment and the limit 0.10.
With 10 dose levels, the correct selection of the continual design and that of the LAGO design on stages of patients exceeded that of the fixed design by more than in the planned trial.
The correct selection of the LAGO design on stages of patients was higher than that of the fixed design by 0.074 with 10 dose levels and by 0.028 in the planned trial.
The correct selection of the continual design was higher than that of the fixed design by 0.078 with 10 dose levels and by 0.047 in the planned trial.
On the random curves with a goal, the fixed design selected a correct dose in a proportion 0.237 of the trials with 10 dose levels and 0.280 of the trials with five doses.
These two proportions come from different random curves, so their difference is not a paired difference.
A possible reason, which we did not test, is that the fixed design divides its patients not on placebo equally among all 10 dose levels.
A design that assigns more patients to the doses with the highest estimated response can then exceed the correct selection of the fixed design by a larger margin with 10 dose levels than with five doses.

\paragraph{Error probabilities of cutoffs set by simulation}
A trial that uses one of the three designs whose final cutoff was set by simulation to control an error probability at one configuration of the null hypothesis should also estimate this error probability at other configurations.

\paragraph{Results without an established reason}
A design is better when its simultaneous 95\% interval for the difference in correct selection, widened by the variance between tunings, lies above 0 against every eligible fixed design (Section~\ref{sec:methods-sim} and Section~\ref{sec:S_further-rec}).
We did not establish why, in the trials of one drug at the limit 0.05, the LAGO design on stages of patients gained less over the fixed design than at the limits 0.10 and 0.20.
Nor did we establish why, in four of the six kinds of center trial at the limit 0.10, no adaptive design was better than the fixed factorial design.
\section{Details of the methods and designs}\label{sec:S_methods_r70}

This section gives details that Sections~\ref{sec:methods} and~\ref{sec:designs} of the main text give only in outline. It covers the search, the choice of the designs, the common goal, the kinds of trial, the LAGO design as we ran it, the tuning, the recommendation, the proofs and the limitations.

\paragraph{Search.}
The search had no terms for dose finding (Section~\ref{sec:S_search-search}).
Of the 487 papers whose full texts were sought from the databases, 169 were excluded because their full text could not be obtained.
Of the 46 methods that mainly change the dose, 13 are phase I designs, and two of the chosen designs for one drug, the design of \citet{lee2023flexible} and the stochastic approximation design of \citet{xu2022dose}, are phase I designs (Section~\ref{sec:S_search-choice}).

\paragraph{Choice of the designs.}
We chose among the 38 methods that change the dose and whose first paper had at most 10 citations.
A chosen design also had to state every step of its dose rule and aim at a prespecified target dose or at estimating the dose-response curve.
Among these, we chose, by judgment, designs that change the dose after each patient, after each cohort, at stages fixed in advance, or once (Section~\ref{sec:S_search-choice}).

\paragraph{The common goal.}
For centers, the true outcome probability of a package is averaged over the random center effect and is taken at a new center of mean birth volume.
Of the designs that we changed to aim at the common goal, the quasi-likelihood design was built for the minimum effective dose and the dose of highest utility, and it keeps its test of any dose against placebo.

\paragraph{Kinds of trial.}
For one drug, the 23 kinds of trial vary the number of patients, the outcome delay, the limit on false selection, the number of doses, the toxicity delay and the pausing of enrollment.
For two drugs, the kinds of trial vary the number of patients and the limit.
For centers, they vary the number of centers and the intracluster correlation.
Correct selection is estimated from one simulated trial on each random curve, surface or model of package effects that has a goal.

\paragraph{The LAGO design on stages of patients.}
For drug trials, we adapted the LAGO design \citep{nevo2021analysis}, published for stages of centers, to stages of patients.
We know of no published use of the LAGO design to choose doses for patients (Section~\ref{sec:S_sim-designs}).
For one drug, its first stage receives the planned starting dose, 0.6.
Each later stage receives the lowest allowed dose, or for two drugs the lowest allowed pair, estimated to reach 0.50.
When no dose or pair reaches 0.50, the next dose comes from the shrinkage rule of \citet{bing2025learn}, which moves the dose of the previous stage toward the highest dose by a fraction that grows with the estimated slope (Section~\ref{sec:S_impl}).
The tuning could also spread the patients of each stage over the chosen dose and the doses next to it, so that the slope of the dose-response curve can be estimated (Section~\ref{sec:S_sim-designs}).

\paragraph{The final selection of the LAGO design in the center trials.}
After each stage, the LAGO design as we ran it, with the criterion of its first papers, recommends the cheapest package estimated to reach a prespecified outcome probability (Section~\ref{sec:S_designs-components} names the other criteria).
When no package does, its shrinkage rule moves each component toward its highest level in proportion to how far its estimated effect exceeds a cutoff (note j to Table~\ref{tab:designs}).
At the end of our center trials, in place of the published recommendation, the LAGO design selects the first package, if any, on its estimated path of cheapest packages whose one-sided lower confidence bound for the outcome probability reaches 0.60.
The bound uses, as chosen in tuning, the published model-based variance or the CR2 cluster-robust variance by center \citep{clubsandwich}, which allows for correlation within a center (Section~\ref{sec:S_tabnotes1}, note j).

\paragraph{The stage term in the center trials.}
The outcome model of the final selection can have a term for each stage, which allows for a drift in the outcome over the stages.
The tuning chose whether the model has this term, in the same way for the fixed factorial design, the fixed factorial with the LAGO final rule, factorial screening, then roll-out, and both LAGO designs (Section~\ref{sec:S_sim-designs}).
We added this option after results had been seen (Section~\ref{sec:S_further-ctrrule}).

\paragraph{Tuning.}
For each design, we tried at most 14 settings of the tuning constants that change the allocation, and up to 24 settings in all (Table~\ref{tab:supp_r65_settings}). Section~\ref{sec:S_tuning} gives every step of the tuning.
For each setting, we tuned the cutoff of the final selection to put the largest false selection over the tuning scenarios without a goal at the limit or, where the steps of the cutoff did not allow this, just below.
For one drug, these are a weak curve, a near miss and a curve on which only unsafe doses reach 0.50, and for every setting the largest false selection occurred in the last (Sections~\ref{sec:S_tuning} and~\ref{sec:S_further-nulls}).
Among the settings with at most 0.20 of patients on unsafe doses on average, we chose the one with the highest correct selection on 1,000 random curves not used for reporting.
For one drug, every design met the limit on false selection in every kind of trial.
The quasi-likelihood design needed a cutoff of up to 0.99998 for this, because its cutoff acts on a test of any dose against placebo, which the unsafe doses pass in the last tuning scenario.

\paragraph{Recommendation.}
A design was eligible when its largest false selection in the scenarios without a goal that were held out from tuning was at most the limit plus 0.03.
For two drugs, these are Scenarios 6 and 10. Scenario 0, in which no pair has an effect, is not among them. For no design and no kind of trial of two drugs was the false selection in Scenario 0 above the larger of those in Scenarios 6 and 10, so adding it would change no verdict.
In the drug trials, the proportion of patients not on placebo who received an unsafe dose or pair, averaged over the random curves or surfaces, also had to be at most 0.20.
With paused enrollment, the trials of a design also had to last on average at most 1.5 times as long as those of the fixed design.

The first step of the recommendation keeps in each kind of trial the eligible design with the highest correct selection and every eligible design whose paired 95\% interval for the difference from that design lies above $-$0.03.
In the center trials, the shortfall of a design, the proportion of trials that select a package below the goal, also had to be at most 0.05 above that of the fixed factorial design.
The second step keeps an adaptive design only when it is better, and otherwise recommends a fixed design.

An adaptive design is better when its simultaneous 95\% interval for the difference in correct selection lies above 0 against every eligible fixed design.
For one drug, the fixed designs are the fixed design, the fixed design with one interim analysis and the fixed design with the LAGO final rule (Section~\ref{sec:S_further-rule}).
For two drugs, they are the fixed 3 by 3 and 5 by 5 factorials.
For centers, they are the fixed factorial design and, where its shortfall is at most 0.05 above that of the fixed factorial design, the fixed factorial with the LAGO final rule. Its shortfall met this condition in two of the six kinds of center trial (Section~\ref{sec:S_further-ctrrule}).
The interval allows for the number of designs of the kind of trial, and to the variance of each difference it adds the variance of the same difference over repeated tunings, in the same kind of trial and at the same limit.
The variance over repeated tunings was measured for every design that could be better, from 10 tunings for one drug, six for two drugs and 10 for centers.
No Monte Carlo error was subtracted from it, since all tunings were reported on the same trials (Sections~\ref{sec:S_further-tuning}, \ref{sec:S_further-two} and~\ref{sec:S_further-ctrtuning}).
The critical value of the interval is a quantile of the $t$ distribution with the Satterthwaite degrees of freedom of the summed variance.

We fixed the first step before the tuned designs were run on the random curves, surfaces and center models, but after trials of numbered scenarios with the same random numbers had been run.
We added the second step, this interval, the two fixed designs with the LAGO final rule and the comparison with every eligible fixed design after results had been seen.
The shortfall allowance of the center trials is discussed in Section~\ref{sec:S_further-allow}.

\paragraph{Proofs and error control.}
Table~\ref{tab:designs} gives, for each design, what its authors prove or how they set its cutoff, and Section~\ref{sec:S_tabnotes1} gives the details.
The LAGO design has a proof about the type I error of its final test.
The quasi-likelihood design and the designs of Heath et al.\ and Kotecha et al.\ have a cutoff set by simulation, and the other 10 designs have neither a proof about an error probability nor such a cutoff.
The proof about the type I error of the final test of the LAGO design requires that the arm of each center not depend on earlier outcomes, which holds in our center trials.
With no package effect, the test rejected more often than its nominal level, with and without adaptation, in five of the six kinds of center trial.
The excess was more than two Monte Carlo standard errors in three of them (Section~\ref{sec:S_further-test}).

\paragraph{Limitations named briefly in the Discussion.}
Our results cover only binary outcomes and the scenarios of Table~\ref{tab:scenarios} of the main text.
They cover our versions of the designs and one definition of false selection, which was controlled only in the tuning scenarios.
They also cover only the settings of the tuning constants that we tried, whose number differed between designs (Section~\ref{sec:S_further-settings}).
Our programs for two of the simulated designs did not reproduce a value printed in the paper of the design. For the stochastic approximation design, the value is the posterior mean of the target dose in a worked example. For the design of Jim\'enez and Tighiouart, it is the mean rate of dose-limiting toxicity, which was 0.341 in our simulation and is 0.333 in the paper. The check of the design of Willard et al.\ failed with 500 prior draws and passed with the 2000 used in our trials.
The check of the quasi-likelihood design passed only after a second set of runs, not planned in advance, was pooled with the first (Section~\ref{sec:S_checks}).
With no package effect, the final test of intervention against control centers rejected in up to 0.033 of trials at level 0.025 in the main center trial and 0.032 at level 0.020 in the larger one, whose level we lowered after runs at 0.025 (Section~\ref{sec:S_further-test}).
The proof for the LAGO design covers the asymptotic type I error of this test, not its error in trials of our size (Section~\ref{sec:S_disc_overflow}).
\section{Notes to the tables and figures of the main text}\label{sec:S_tabnotes}

Each table of the main text has a short note, and this section gives the full note of each of the five tables.

\subsection{Notes to Table~\ref{tab:designs}}\label{sec:S_tabnotes1}

PKIDS stands for pharmacokinetics integrated dose-schedule finding.
In the PKIDS design, the drug exposure of each pair of dose and schedule is the area under the concentration-time curve under a pharmacokinetic model.
Column ``Proof, or cutoff set by simulation'': Proof names a property of the design that its authors prove or state as proved (notes b and d say where the proof is incomplete or not available).
A cutoff set by simulation is a decision cutoff that the authors chose so that one error probability takes a stated value at one configuration of the null hypothesis (notes e, h and l). A configuration is one set of true probabilities under which the null hypothesis holds.
For Kotecha et al., there is one cutoff of this kind for each allocation rule and scenario (note l).
\citet{lee2023flexible} states posterior consistency for the maximum tolerated dose as a theorem (note b). \citet{xu2022dose} state coherence without a proof in their main text, and convergence with no proof (note d). For the quasi-likelihood design and the designs of \citet{heath2020a} and \citet{kotecha2024uncertainty}, the authors chose the cutoff of the final decision by simulation. Each cutoff sets one error probability to a stated value at one configuration of the true probabilities under the null hypothesis (notes e, h and l), and none of the three papers proves a bound at other configurations. For the LAGO design, when no package has an effect, the final test keeps the asymptotic type I error it has without adaptation, provided that the arm of each center does not depend on earlier outcomes, which holds in our center trials. The LAGO design's estimators of the component effects are proved consistent and asymptotically normal under conditions that include independence of outcomes given the package and center characteristics, which fails in our center trials with random center effects (note j).
None means neither a proof nor a cutoff set by simulation.
The entry None includes designs whose error probabilities the authors estimated by simulation without choosing a cutoff to fix one of them.
For the PKIDS design and the design of Kaplan and Murray, the entry None means that the authors set cutoffs by simulation, but not to fix an error probability.
In the design of Kaplan and Murray, calibration is the period, up to one year, in which the stimulator is reprogrammed at monthly visits, and calibration ends early when a stopping rule is met. The authors set the stopping cutoffs by weighing the probability that the patient prefers the final setting to the truly best setting against the duration of calibration.
Section~\ref{sec:S_designs} describes each design, and Table~\ref{tab:S_methods_full} adds, for each design, the outcomes that drive its changes, an advantage and a disadvantage.
For each design marked No in column Compared, Table~\ref{tab:S_methods_full} also says why the design was not simulated. Each of these designs needs data that the simulated trials lack, or aims at a target other than the goal dose, pair or package of Section~\ref{sec:methods-sim}.
A kind of trial is one combination of the settings of the simulated trials (Section~\ref{sec:methods-sim}). The chosen tuning setting of a simulated design is the setting of its tuning constants that we chose by the rule of Section~\ref{sec:methods-sim} in each kind of trial (Table~\ref{tab:supp_v3_tuning}).

\emph{Note a.} Code: Yes means code made available by the authors, No that no software is given, and Not stated that the paper does not say whether code exists.
Compared: Yes means that Section~\ref{sec:results} compares the design by simulation with the other designs and with the standard designs of Section~\ref{sec:methods-sim}. Both means that Section~\ref{sec:results} compares both the continual and the three-stage design. The main operating characteristic of this comparison is the probability of selecting a correct dose, pair or package.

\emph{Note b.} The maximum tolerated dose is the highest dose whose probability of a dose-limiting toxicity, a prespecified severe side effect, is at most a target probability.
Xu et al.\ take instead the dose whose probability is closest to the target (Section~\ref{sec:intro}).
The design of Lee measures toxicity on a continuous scale, and a dose-limiting toxicity is then a value at or above a prespecified cut point.
In the design of \citet{lee2023flexible}, the level of the posterior quantile that sets the next dose ranges from 0.001 to 0.1 in the paper.
Lee states posterior consistency for the maximum tolerated dose as a theorem proved with Doob's theorem, a general result of Bayesian theory on when posterior distributions concentrate at the true value.
A proof by Doob's theorem holds only under a correct model and for almost every true maximum tolerated dose under the prior.
In this design each dose is chosen from earlier outcomes.
The general form of Doob's theorem then needs the true maximum tolerated dose to be a measurable function of the infinite sequence of doses and outcomes.
The main text of Lee's paper does not establish this condition (Section~\ref{sec:S_designs-dose}).
In the design of \citet{jimenez2022combining}, the maximum tolerated dose curve is the set of dose pairs with probability 0.33 of a dose-limiting toxicity.
In its first stage, each new dose of one drug is set at a percentile of the posterior distribution of the maximum tolerated dose of that drug, given the dose of the other drug.
We rounded its doses to the nearest of the 25 pairs of the 5 by 5 grid, in place of the paper's continuous doses.
In this design, we set the target probability of a dose-limiting toxicity to 0.30, in place of the paper's 0.33.
The tuning also included a first stage with a quarter of the patients not on placebo, in place of the paper's half. The chosen tuning setting keeps the paper's half in five of the six kinds of trial of two drugs (Table~\ref{tab:supp_v3_tuning}).
From the authors' code, we took the percentiles of its first stage and a cap of 0.2 on each dose increase.
The tuning of the reported version did not include the stopping rules of the paper (Section~\ref{sec:S_designs-two}).

\emph{Note c.} The utility of a dose is a score computed by a formula fixed before the trial. The formula uses the probability of response at that dose and, except in one form of the correlated Beta design, its toxicity. A dose of higher utility is preferred.
In the continual and three-stage designs \citep{benest2022mathematical}, the utility of a dose has two terms. The first is a fixed weight times the probability of an immune response at that dose. The second, subtracted from the first, is the expected disability weight of the grade of side effects at that dose.
A disability weight is a number, fixed before the trial for each grade of side effects from 0 to 3, that increases with the grade.
The three-stage design spreads the doses of its first third of patients evenly over the dose range. The design then draws the doses of the second third with probability increasing in predicted utility.
In the last third, it draws doses closer to the dose of highest predicted utility than in the second third (Section~\ref{sec:S_designs-dose}).
In the correlated Beta design \citep{benest2022correlated}, the utility is either the response probability or a function of the response and toxicity probabilities. The second form is used when toxicity is also measured, and target values chosen by clinicians set its shape.
In the pharmacometrics-enabled design \citep{yuan2024pharmacometrics}, the utility of a dose is the expected value of a score of each patient's outcome. The score is 1 for response without toxicity and 0 for toxicity without response. The scores of response with toxicity and of neither outcome are to be elicited from clinicians, and the authors set them provisionally to 0.6 and 0.4.
The phase II of this design randomizes cohorts among an optional control arm and the doses whose posterior probabilities of acceptable toxicity and of response both met their cutoffs in phase I. After each cohort, each arm's probability is proportional to its posterior probability of the highest utility.
In the quasi-likelihood design, the utility is the mean response less a fixed weight times the toxicity probability.
\citet{tian2024bayesian} give a weight of 2 in their text, and their R code uses 1, both for the randomization and for the choice of the dose of highest utility.
The tuning included both weights. The chosen tuning setting uses 2 in the planned trial and in four other kinds of trial of one drug, and 1 in the remaining kinds (Table~\ref{tab:supp_v3_tuning}).
In our simulations, in place of the papers' utilities, the utility of dose $d$ in the continual, three-stage and correlated Beta designs is $\min\{p(d), 0.50\} - \kappa\,d$. A response probability above 0.50 thus adds no utility, and the term $\kappa\,d$ favors lower doses. Our utility has no toxicity term, so toxicity enters these three designs only through the safety rule shared by all designs for one drug.
We also ran the correlated Beta design with cohorts of three patients not on placebo, in place of the paper's cohorts of six.
Here $p(d)$ is the fitted response probability of the design's dose-response model, or in the correlated Beta design a posterior draw of it. The cost per unit of dose, $\kappa$, is a tuning constant, and Table~\ref{tab:supp_v3_tuning} gives its chosen value for each design (Section~\ref{sec:S_impl}).

\emph{Note d.} In the design of Xu et al., patients are treated in cohorts of three patients, and the dose starts at the lowest level and moves up one level per cohort until the first dose-limiting toxicity.
The doses are rescaled to the range 0 to 1, which is split into a fixed number of equal intervals.
After the first dose-limiting toxicity, the design fits a straight line for the toxicity probability against dose to the patients in the interval that holds the current dose.
Coherence, as the authors state it for single outcomes, means that the dose is not raised after a dose-limiting toxicity at the current dose and not lowered after an outcome without one.
The authors state that the design is coherent and refer to a proof outside the main text.
The target toxicity probability is 0.20 or 0.30 in the paper of \citet{xu2022dose}.
Once at least 12 patients have received the current dose, a second rule applies.
The second rule compares the isotonic estimate of the probability of a dose-limiting toxicity at that dose with a 90\% Wald-type interval around the target, on the logit scale.
The isotonic estimate is the observed proportion at each dose, made non-decreasing in dose.
When the estimate lies inside the interval, the rule based on the fitted line sets the next dose.
An estimate above the interval lowers the next dose by one level or stops the trial at the lowest dose, and an estimate below it raises the next dose by one level.
The second rule is not coherent: it can raise the dose after a cohort with a dose-limiting toxicity and lower it after a cohort without one. Coherence can therefore hold at most for the rule based on the fitted line.
We simulated the design with the binary response in place of the paper's toxicity outcome and the response goal of 0.50 in place of the paper's target toxicity probability.
We added a selection threshold on the posterior probability that the response probability of the dose is at least 0.50 (Section~\ref{sec:S_tabnotes2}).
The chosen tuning setting adds a rule of ours in 17 of the 19 kinds of trial in which this design was run. The rule moves the selected dose up when the posterior mean of the dose at which the fitted line reaches 0.50 lies above the selected dose.
The dose then moves to the lowest dose at or above this posterior mean at which at least three patients not on placebo have an observed outcome, if there is one.
The dose is selected only if its posterior probability of a response probability of at least 0.50 reaches the selection threshold (Section~\ref{sec:S_designs-dose}).

\emph{Note e.} The quasi-likelihood design treats a response scaled to the range 0 to 1 as if it were binary.
The error probability that its cutoff fixes is the familywise type I error.
The familywise type I error is the probability of concluding that at least one dose is more effective than placebo when no dose is.
The authors call this conclusion establishing proof of concept.
\citet{tian2024bayesian} report setting this error to 0.05 for a continuous outcome only, with all doses as effective and as toxic as placebo.
The authors report neither the configuration of the null hypothesis used for binary or ordinal outcomes nor the error at other configurations.
Our trials of one drug have a binary response, so we made the cutoff for proof of concept a tuning constant.
The chosen cutoff is 0.99912 in the planned trial of one drug, which has 100 patients, an outcome delay of a quarter of the enrollment period and a limit of 0.10 on false selection. The chosen cutoff lies above 0.991, the value in the R code of \citet{tian2024bayesian}, in 22 of the 23 kinds of trial of one drug (Table~\ref{tab:supp_v3_tuning}).
In this design, the minimum effective dose is the dose, among those not dropped, whose posterior mean response is closest to that of placebo plus a prespecified clinically important difference.
The minimum effective dose of this design can therefore lie below the dose that reaches that difference.
In our trials, the design uses the response probability 0.50 in place of the paper's target, in the allocation and in the selection.
In the chosen tuning setting, a dose is selected only when proof of concept is established.
The selected dose is then the lowest dose not dropped, with at least three patients not on placebo with an observed outcome, whose posterior mean response reaches 0.50, if there is one.
The authors call the dose of highest utility the maximum utility dose (note c).
The randomization probability of a dose increases with the mean of two posterior probabilities: that the dose is the minimum effective dose, and that it is the dose of highest utility.
The toxicity rule of Section~\ref{sec:designs-dose}, on toxicity above that of placebo by more than a set margin, follows the authors' R code. So does the return of a dropped dose, on which the paper is silent. The paper also does not make clear whether its margin bounds the increase in the toxicity probability over placebo or the toxicity probability itself.

\emph{Note f.} The design of Fayette et al.\ chooses compound D-optimal doses and visit times, which maximize a product of criteria over four candidate dose-response curves. The curves are the linear, log-linear, Emax and sigmoid Emax curves, because the shape of the curve is unknown.
An Emax curve rises and then levels off, and a sigmoid Emax curve adds a steepness parameter.
Each factor is the determinant of the Fisher information matrix of the population parameters under one curve, raised to the power one over the number of parameters of that curve and then to a weight. A larger determinant means a smaller generalized variance of the parameter estimates.
The weight is 1/4 for every curve in the first stage, because no outcomes are available yet. In the second stage, the weight of a curve is its Akaike weight, proportional to $\exp(-\mathrm{AIC}/2)$, where AIC is the Akaike information criterion of its fit to the data of the first stage.
In the second stage, the Fisher information matrix is that of both stages together, evaluated at the parameter estimates of the first stage. The second stage may instead use the D-optimal criterion of the single curve with the smallest Akaike information criterion \citep{fayette2023robust}.

\emph{Note g.} Patient subgroups are defined before the trial by a discrete baseline covariate, for example disease severity, with two subgroups in the examples of the paper.
The design fits two Gaussian process models, one for the response and one for the toxicity outcome, to the outcomes of all subgroups after each cohort. Each treats the mean outcome as a smooth random function of the doses and the subgroup covariate, a function that need not rise with dose.
Each subgroup has a limit, set before the trial, on the mean toxicity outcome. The best pair of a subgroup is the pair of largest mean response among the pairs whose mean toxicity is at or below that limit.
The allowed region is a rectangle of dose pairs from the lowest dose of each drug up to a highest allowed dose. The highest allowed dose grows by a fixed step after each cohort, whatever toxicity has been observed. In each posterior draw of the two models, the current best response of a subgroup is the largest drawn response among allowed pairs whose drawn toxicity is within the subgroup's limit.
The expected improvement of a pair is the posterior expected amount by which its response exceeds the current best response, counted as zero when it does not.
The constrained expected improvement of a pair is this expected improvement times the posterior probability that the pair's toxicity is at or below the limit of the subgroup. After each cohort, the next cohort of each subgroup receives the allowed pair with the largest constrained expected improvement.

Our trials of two drugs have no patient subgroups, so we ran the design with one group in place of the paper's subgroups. In place of the paper's continuous outcomes, we entered our binary response and toxicity in its models as if they were continuous, and we entered patients on placebo at the pair (0, 0).
We used cohorts of three patients not on placebo in place of two per subgroup. The first cohort received the planned starting pair of our trials of two drugs, (0.6, 0.6), in place of the lowest pair, and the highest allowed dose of each drug was never below 0.6.
The growth step, on a dose scale whose highest dose is 1, was a tuning constant that differs between kinds of trial (Table~\ref{tab:supp_v3_tuning}). The step chosen in the planned trial of two drugs, 0.25, opens the whole grid from the fourth refit on. We used the paper's stop for toxicity, which has no stated cutoff, at every refit. A pair could not be given when the posterior probability that its toxicity probability exceeds 0.30 was above a tuning constant, 0.80 in every chosen tuning setting.
The paper selects at the end the posterior mode of the best pair, the pair that is best in the largest share of posterior draws. In place of it, the design selected the pair of smallest total dose with posterior mean response probability at least 0.50 plus a margin, the cutoff of this design.
The posterior probability that the toxicity probability of that pair is at most 0.30 also had to be at least the probability of safety, another tuning constant that differs between kinds of trial.

\emph{Note h.} At the final analysis, \citet{heath2020a} select the pair of highest posterior mean success probability, where success is adequate sedation of a child given one of three pairs of doses of two sedatives.
The non-inferiority margin of Heath et al.\ is 0.178. The selected pair is declared non-inferior to standard care when the posterior probability that standard care has a success probability higher by at least this margin is at most a cutoff, 0.037.
The authors set this cutoff so that the probability of a false claim of non-inferiority is 0.05 at one configuration of the null hypothesis, on the non-inferiority boundary.
In this configuration, the true success probability is 0.97 on standard care and 0.792 on the pair with the highest true success probability, lower by exactly the margin. The true success probability is 0.742 and 0.692 on the other two pairs.

\emph{Note i.} We simulated the design of Heath et al.\ without its non-inferiority test.
In place of the paper's multinomial model, the response or outcome probability of each listed dose or package had an independent Beta(1, 1) prior.
The design was published for three listed pairs of doses of two drugs, but we did not run it in the trials of two drugs. We ran it as randomization among three listed doses, 0.2, 0.6 and 1.0, in the trials of one drug and among three listed packages in the center trials (Section~\ref{sec:S_sim-designs}).

\emph{Note j.} The shrinkage rule keeps a component at its current level if its estimated effect is at or below a cutoff, and otherwise moves it toward its highest level in proportion to the excess.
The cutoff is half of a reference effect.
The reference effect is the effect this component would need, at its highest level, for the package to just reach the outcome goal when the other components are at their most effective levels.
The cutoff therefore changes with the estimates at each stage.
The estimators of the component effects are consistent and asymptotically normal as the numbers of patients of all centers grow in proportion, with the number of centers fixed.
The proof assumes that the logistic model is correct and that the recommended packages converge in probability to fixed packages.
The proof also assumes that outcomes depend on earlier stages only through the recommended package and are independent given the package and the center characteristics.
The proof further assumes that the delivered package is not related to other causes of the outcome given these characteristics. The proof also needs technical conditions: bounded covariates, a compact parameter space, no separation in the data and a unique optimal package.
The intracluster correlation is the share of the outcome variance, on the latent logistic scale, due to differences between centers.
The intracluster correlation is 0.10 in the main center trial, with 24 intervention and eight control centers, and 0.02 or 0.362 in the other kinds of center trial with the same numbers of centers. The outcomes of one center share its random center effect, so in none of these trials are the outcomes independent given the package and the center characteristics.
The proof for the test of intervention against control centers rests on a condition other than these.
This condition is that the assignment of centers to intervention or control does not depend on earlier outcomes. Under it, when no package has an effect, the asymptotic type I error of the test equals its nominal level, as without adaptation.
In our center trials, the stage and arm of each center are fixed before enrollment, so this condition holds.
The rejection rate is the proportion of simulated trials in which this test, the final test of the center trials, is significant.
A Monte Carlo standard error is the standard error of a simulation estimate.
Under no effect, the rejection rate was more than two Monte Carlo standard errors above the level in three of the six kinds of center trial, for every design.
The three kinds are the larger center trial, with 48 intervention and 16 control centers, at intracluster correlations 0.10 and 0.362, and the main center trial at 0.362.
The fixed factorial design, which assigns the intervention centers to nine packages in blocks of nine and does not adapt, also has a rejection rate above the level, so adaptation alone does not explain the excess.
With these numbers of centers, the asymptotic result of the proof does not describe the actual rejection rate of the test.
The level of the test was 0.020 in the larger center trial, in place of 0.025.
We lowered it because the rejection rate under no effect was 0.030 to 0.036 in separate runs of that trial at level 0.025 with the fixed package, that is, with the planned package given by every intervention center.
In the larger center trial at level 0.020, the rejection rate was 0.026 to 0.027 over the designs at intracluster correlation 0.10 and 0.031 to 0.032 at 0.362.
In the main center trial at intracluster correlation 0.362, the rejection rate at level 0.025 was 0.030 to 0.033 over the designs.
The Monte Carlo standard errors of these rates were at most 0.003 (Section~\ref{sec:S_limits}).
In our center trials, in place of the paper's final recommendation, the LAGO design selects at the end the first package on its estimated path of cheapest packages whose one-sided lower confidence bound for the outcome probability is at least 0.60.
The bound is computed for an intervention center with the mean birth volume, that is, the mean number of births per month.
The confidence level is a tuning constant (Section~\ref{sec:S_impl}).
We ran two forms of the LAGO design in the center trials, with three stages and with two stages.
The tuning chose for each form whether the outcome model has a term of ours for each stage.
With this term, the tuning also chose whether the bound is for a center of the first or of the latest stage.
The published model-based variance of the bound ignores the correlation of outcomes within a center.
In tuning, each form could use this variance or the CR2 cluster-robust variance with centers as clusters \citep{clubsandwich}, which allows for the correlation of outcomes within a center.

\emph{Note k.} We count the two parameters that a setting of the stimulator fixes, its frequency and its pulse width, as the components of the intervention. The design therefore changes components, like the LAGO design, but for one patient.

\emph{Note l.} The design of Kotecha et al.\ has both a proof and a cutoff set by simulation.
After every patient, the design sets the randomization probability of each combination proportional to the expected reduction that one more outcome on that combination would give in one of four quantities of posterior uncertainty. The proof concerns one of these four allocation rules, the one based on the total posterior variance of the model coefficients.
Under this rule, the allocation proportions converge almost surely to a fixed allocation as the number of patients grows. The proof concerns the allocation, not the probability of a false recommendation.
The conditions are a correct logistic model with fixed true coefficients, a uniform prior, randomization probabilities bounded away from zero and a unique solution of the equations that define this allocation.
At the end, the design recommends a combination only if its posterior probability of a higher response probability than control exceeds a cutoff, and otherwise recommends control. The authors set this cutoff by simulation, separately for each allocation rule and scenario.
A false recommendation is the recommendation of any combination other than control when every combination has the control response probability of that scenario. The cutoff makes the probability of a false recommendation 0.10, estimated by the proportion of simulated trials that recommend a combination other than control.

\subsection{Note to Table~\ref{tab:scenarios}}\label{sec:S_tabnotes2}

A goal of None means that no safe dose or pair has a true response probability of at least 0.50, or that no package has a true outcome probability of at least 0.60. Emax curves rise and then level off, and sigmoid Emax curves add a steepness parameter. One trial was simulated on each random curve or surface. A correct dose or pair is safe and has a true response probability from 0.50 to 0.60. On 54 of the curves with a goal dose, every safe dose with a true response probability of at least 0.50 has a true response probability above 0.60. No dose is correct on these 54 curves, so no design can select a correct dose on them, and they are counted in the mean correct selection over the 1,797 curves with a goal dose. A design is eligible for recommendation only if it meets every condition of Section~\ref{sec:methods-sim}. One condition is that its largest false selection in the scenarios without a goal that were not used for tuning is at most the limit plus 0.03. For one drug, the scenarios without a goal that were not used for tuning are Scenarios 0, 6 and 7. For two drugs, they are Scenarios 6 and 10, and in the center trials, they are Scenarios 0 and 7. The eligibility rule was set before the tuned designs were run on the random curves, surfaces and center models, but after trials of numbered scenarios with the same random numbers had been run, and it does not use Scenario 0 for two drugs.

\emph{Trials of one or two drugs.} The doses of each drug are 0.2, 0.4, 0.6, 0.8 and 1.0, as fractions of the highest dose. In the kind of trial with 10 dose levels, the doses are 0.1, 0.2, \ldots, 1.0. The planned starting dose is 0.6, and the planned starting pair is (0.6, 0.6). Every fifth patient in order of enrollment receives placebo. Every drug trial enrolls two patients per week, so a trial of 100 patients enrolls over 50 weeks. Each patient has a binary response and a binary toxicity outcome, which are independent given the dose. The planned trial of one drug has 100 patients, an outcome delay of a quarter of the enrollment period and a limit of 0.10 on false selection. In the planned trial, both outcomes are therefore observed 12.5 weeks after enrollment. In the two kinds of trial with 100 and 200 patients and a response delay of half the enrollment period, toxicity is observed at a quarter of the response delay. Enrollment continues while outcomes are pending, except in the kinds of trial in which it pauses at each interim analysis (Section~\ref{sec:methods-sim}). Each patient drops out with probability 0.10, and the outcomes of a patient who drops out are never observed. Section~\ref{sec:S_sim} gives every setting of the simulated trials in full.

\emph{Safety and selection.} A dose or pair is safe when its true toxicity probability is at most 0.30. For one drug, dose 1.0 is the only unsafe dose in Scenarios 0, 1 and 3 to 6. No dose is unsafe in Scenarios 2 and 8, and doses 0.8 and 1.0 are unsafe in Scenario 7. Every design for one drug follows a shared safety rule of ours. For two drugs, the fixed 3 by 3 and 5 by 5 factorials and the LAGO design on stages of patients follow it too. The shared safety rule has two parts. First, no patient receives a dose more than one level above the highest dose given so far, and the planned starting dose counts as given. For pairs, this first part applies to each drug separately. Second, a dose and every higher dose are closed for the rest of the trial when the posterior probability that the toxicity probability of the dose exceeds 0.30 is above 0.80. Section~\ref{sec:S_sim-trials} gives the prior of this posterior and the minimum number of patients needed for closing. Closing a pair closes every pair at least as high in both doses. A dose or pair that is not closed is open. Enrollment stops when no dose or pair is open. A selected dose or pair that is closed at the end of the trial counts as no selection. A dose or pair is selectable when it is open and at least three patients not on placebo have an observed outcome at it at the end of the trial. The minimum of three patients with an observed outcome is ours. Every design for drugs applies its own selection rule only among the selectable doses or pairs.

Four designs for drugs have rules for toxicity of their own. The quasi-likelihood and stochastic approximation designs apply their own rules in addition to the shared safety rule. The design of Jim\'enez and Tighiouart uses escalation with overdose control \citep{babb1998cancer} in place of the shared safety rule. In the first stage of that design, each new dose of one drug is a percentile, at or below the median, of a posterior distribution. The distribution is that of the maximum tolerated dose of that drug, given the current dose of the other drug (note b to Table~\ref{tab:designs}). We did not use the stopping rules of the paper of Jim\'enez and Tighiouart. The design of Willard et al.\ also uses its own toxicity rules in place of the shared safety rule (Section~\ref{sec:S_impl}).

\emph{Two drugs.} Scenarios 0 to 6 for two drugs are built from the scenarios for one drug with the same numbers. In these scenarios, the true response probability of a pair $(d_1, d_2)$ is that of the scenario for one drug at the combined dose $\{(d_1+d_2)/2 + (d_1 d_2)^{1/2}\}/2$. The combined dose is the mean of the arithmetic and geometric means of $d_1$ and $d_2$. The true toxicity probability of a pair is that of the same scenario at the mean dose $(d_1+d_2)/2$. In Scenarios 0 to 6, the two drugs are therefore interchangeable, and the response depends on them only through the combined dose. Except in Scenario 2, the toxicity curve of the scenario for one drug reaches 0.30 between doses 0.9 and 1.0 (Table~\ref{tab:S_scenarios_full}). So only the pair (1.0, 1.0) is unsafe, and the pair of doses 0.8 and 1.0, with mean dose 0.9, is safe. In Scenario 2, no pair is unsafe. Table~\ref{tab:scenarios} of the main text gives the true response probability of each pair in Scenarios 7 to 10. Six pairs are unsafe in Scenario 7: the pairs (0.4, 1.0) and (0.6, 1.0) and the four pairs with both doses at least 0.8. In Scenarios 8 to 10, only the pair (1.0, 1.0) is unsafe. Each random surface applies an Emax or sigmoid Emax curve to a combination of the two doses. Depending on the surface, both drugs act, one drug acts alone, or the drugs act in synergy or antagonism. The goal pair is the safe pair with the smallest total dose whose true response probability is at least 0.50, with ties broken as in Section~\ref{sec:S_sim-trials}. The fixed 3 by 3 factorial gives only the pairs of the doses 0.2, 0.6 and 1.0. The goal pair of the fixed 3 by 3 factorial is defined in the same way among these pairs. The goal pair of the 5 by 5 grid can differ from it (Table~\ref{tab:S_scenarios_full}). The selections of the fixed 3 by 3 factorial are still scored by the same definition of a correct pair as those of every other design. On 42 of the 2,046 surfaces with a goal pair no pair is correct, and on 172 of them no pair of the 3 by 3 grid is correct.

\emph{Standard designs for drugs.} The standard designs, against which the adaptive designs are compared, are designs in common use for trials of one or two drugs. For one drug, they are the fixed design and the fixed design with an interim analysis, and for two drugs the fixed 3 by 3 and 5 by 5 factorials. For one drug, we added a third fixed design after results had been seen, the fixed design with the LAGO final rule. It allocates patients as the fixed design does and selects a dose as the LAGO design on stages of patients does (Section~\ref{sec:S_further-rule}). For one drug, the fixed design gives every dose equally often to the patients not on placebo and selects a dose only at the end. The fixed design selects the lowest open dose whose fitted response probability is at least 0.50 plus a margin, a tuning constant. The fitted response probability is the average, with Akaike weights, of the fits of the four candidate models of MCP-Mod \citep{bretz2005combining,pinheiro2014model}: the linear, Emax, sigmoid Emax and quadratic models. The tuning also chose whether the fixed design selects a dose only after a significant MCP-Mod test for a dose-response trend, and at which level. In the planned trial, the setting of the fixed design chosen by the tuning uses this test. The fixed design with an interim analysis drops doses once, when half of the patients not on placebo are enrolled. At this interim analysis, it drops every dose whose posterior probability of a response probability of at least 0.50 is below 0.10. The fixed design with an interim analysis then applies the selection rule of the fixed design to the doses not dropped. The tuning chose separately for this design whether it uses the MCP-Mod test (Section~\ref{sec:S_sim-designs}). When every dose is dropped, enrollment stops and no dose is selected. For two drugs, the fixed 3 by 3 and 5 by 5 factorials give every pair of their grids equally often. At the end, each factorial fits a logistic regression of response on the two doses and their product. Each factorial selects the open pair with the smallest total dose that meets two conditions. First, the fitted response probability of the pair is at least 0.50 plus a margin, a tuning constant that can be 0. Second, the one-sided lower confidence bound for the response probability of the pair is also at least 0.50. The confidence level of this bound is set in each kind of trial to meet the limit on false selection. Section~\ref{sec:S_sim-designs} gives the rules of the standard designs in full.

\emph{Adaptive designs.} For one drug, the adaptive designs are the three-stage, continual, correlated Beta, stochastic approximation and quasi-likelihood designs, randomization among listed doses, and the LAGO design on stages of patients. The three-stage and continual designs are two rules from one paper and count as one published design. For two drugs, the adaptive designs are the design of Jim\'enez and Tighiouart, the design of Willard et al.\ and the LAGO design on stages of patients. For centers, the adaptive designs are randomization among listed packages and two forms of the LAGO design, with three stages and with two stages. The supplementary tables name these forms ``LAGO design with three stages'' and ``LAGO design with two stages''. Table~\ref{tab:v3_two_centers} shortens them to ``LAGO, three stages'' and ``LAGO, two stages''. The tuning chose for each form, and for the fixed factorial design, the fixed factorial with the LAGO final rule and factorial screening, then roll-out, whether the outcome model has a stage term, which is a term for each stage that allows for a drift in the outcome over the stages. We added this option after results had been seen. Factorial screening, then roll-out, is a standard design, but it changes the package once in response to outcomes, so it counts among the adaptive designs when we count the kinds of trial in which an adaptive design was better. The design of \citet{kotecha2024uncertainty} was not simulated, because its rule does not aim at the goal of our trials.

\emph{Adaptive designs, continued.} For one drug, the number of stages of the LAGO design on stages of patients is a tuning constant (Table~\ref{tab:supp_v3_tuning}). The tuning chose three stages in 15 of the 23 kinds of trial and two stages in the others. The planned trial is one of the kinds of trial with two stages, and each of its stages has 40 patients not on placebo. With 100 patients, the three-stage and quasi-likelihood designs have three stages of 27, 26 and 27 patients not on placebo. The three stages are ours for the quasi-likelihood design, which was published with five stages for a binary outcome. The correlated Beta and stochastic approximation designs change the allocation after each cohort of three patients not on placebo. The cohort size is ours for the correlated Beta design, which was published with cohorts of six.

Two simulated designs do not aim at the goal. The first is the stochastic approximation design, which as published aims at a dose with a target toxicity probability. We ran it on the binary response, so that it aims at the dose with response probability 0.50. The design fits a dose-response line. A rule of ours also moves the selected dose up when the posterior mean of the dose at which this line reaches 0.50 lies above the selected dose (note d to Table~\ref{tab:designs}). The tuning chose this rule in 17 of the 19 kinds of trial in which the stochastic approximation design was run. The second design that does not aim at the goal is randomization among listed doses, our use of the design of \citet{heath2020a} on the doses 0.2, 0.6 and 1.0 of one drug. The design of Heath et al.\ was published for three combinations of two drugs. We ran it without its non-inferiority test and with Beta(1, 1) priors in place of the paper's multinomial model. Randomization among listed doses changes the randomization among these three doses and can select only one of them. So randomization among listed doses cannot select dose 0.8, which is the goal dose and the only correct dose in Scenario 4 for one drug. Randomization among listed packages applies the same design to three listed packages (Section~\ref{sec:S_sim-designs}). None of the listed packages is correct in any numbered scenario of the center trials, so randomization among listed packages cannot make a correct selection in these scenarios.

The stochastic approximation design, the correlated Beta design and randomization among listed doses select a dose only if the posterior probability that its response probability is at least 0.50 reaches a selection threshold. We added this threshold, and the tuning set it. For the correlated Beta design, the threshold is used in place of the paper's selection rule. For randomization among listed doses, the tuning could instead choose a rule on the posterior mean response probability. The tuning chose this rule in 11 of the 17 kinds of trial in which the design was run (Section~\ref{sec:S_impl}). In every kind of trial in which the correlated Beta design was run, the setting chosen by the tuning includes the outcomes of placebo patients in its model as outcomes at dose 0. The inclusion of the placebo patients is our addition.

\emph{Center trials.} A package has 1 to 5 launch days of coaching on site, at \$800 per day, and 1 to 40 later coaching visits, at \$170 per visit \citep{nevo2021analysis}. The planned starting package is three launch days and five visits, except in Scenario 2, in which it is one launch day and one visit. The log odds of the outcome of a patient are linear in the numbers of launch days and visits that the patient's center delivers. The log odds are also linear in the birth volume of the center, in hundreds of births per month. A normal random effect of the center, with variance $\sigma_u^2$, is added to the log odds. Scenarios 4, 5 and 8 change this model as their rows state (Section~\ref{sec:S_sim-trials}). We refitted the logistic regression of \citet{nevo2021analysis}, which has no center effect, to the BetterBirth data. In Scenario 1, the log odds ratios given the center effect are half of these estimates: 0.512 per launch day and 0.0126 per visit. The intracluster correlation defined in Section~\ref{sec:methods-sim} is $\sigma_u^2/(\sigma_u^2+\pi^2/3)$ on the latent logistic scale. The main and the larger center trial were each run at intracluster correlations 0.02, 0.10 and 0.362. The goal package is the cheapest package whose true outcome probability is at least 0.60 at a new center of mean birth volume, averaged over the random center effect. The launch days and visits of the goal package need not be whole numbers. The goal and correct packages are computed at the intracluster correlation of the trial, and the Goal column gives the goal package at 0.10. Table~\ref{tab:S_scenarios_full} gives the goal package of Scenario 1 at the other intracluster correlations and how the goal package is defined in Scenarios 5 and 9. At the end of a center trial, both forms of the LAGO design select a package by a rule of ours in place of the published rule. Each form computes a path of cheapest packages from its fitted outcome model. Each form selects the first package on this path whose one-sided lower confidence bound is at least 0.60. The bound is for the outcome probability of an intervention center of mean birth volume, and its confidence level is a tuning constant. When the outcome model has no stage term, the bound does not depend on the stage. When the model has a stage term, the tuning chose whether the bound is for a center of the first or of the latest stage. At limit 0.10, the tuning chose a stage term for a LAGO design only in the main center trial at 0.362, for the design with two stages, with the bound for the first stage. The tuning also chose the variance of this bound. One choice is the published model-based variance, which ignores the intracluster correlation. The other choice is the CR2 variance \citep{clubsandwich}, which treats the centers as clusters and corrects for a small number of centers. Table~\ref{tab:supp_v3_tuning} gives the variance and the stage term that the tuning chose.

\emph{Numbers of centers and the final tests.} In the main center trial, 24 intervention and eight control centers enter in three stages, and each center has a mean of 100 births. The LAGO design with two stages enters the same numbers of centers in two stages. The larger center trial has 48 intervention and 16 control centers. In the drug trials, the final test compares the patients at the selected dose or pair with all placebo patients by a one-sided pooled $z$ test at level 0.025. In the center trials, the final test comes from a logistic regression of the outcomes on arm, stage and birth volume, with the CR2 variance and a one-sided Satterthwaite $t$ test. The final test of the center trials compares all intervention centers, whatever their package, with all control centers, so it does not test the selected package. The final test of the center trials is at level 0.025, except in the larger center trial, in which it is at level 0.020. The rejection rate under no effect is the proportion of simulated trials in Scenario 0 with a significant final test. Over the designs and the three intracluster correlations, it was 0.022 to 0.033 in the main center trial at level 0.025. In the larger center trial at level 0.020, it was 0.022 to 0.032 over the same designs and correlations. The Monte Carlo standard errors of these rates are at most 0.003. In the larger center trial, the estimated rate of every design was above the level at all three intracluster correlations. In the main center trial, the estimated rate of every design was above the level at 0.362, and that of every design but randomization among listed packages was above the level at 0.10.

\emph{Standard designs for centers.} The fixed package gives the planned starting package to every intervention center. The fixed package selects this package when the fitted outcome probability of an intervention center of mean birth volume in the first stage is at least 0.60 plus a margin, a tuning constant. The fixed factorial design assigns the intervention centers, in blocks of nine in random order, to nine packages. Each of these packages has 1, 3 or 5 launch days and 1, 20.5 or 40 visits. The fixed factorial design selects the cheapest package whose fitted outcome probability at a center of mean birth volume is at least 0.60 plus a margin, a tuning constant. The tuning also chose whether its outcome model has a stage term, and with this term the probability is that of a center in the first stage. Factorial screening, then roll-out, gives the centers of the first stage the four packages of the lowest and highest levels of the two components. All later centers receive the package that the rule of the fixed factorial design selects from the first stage, and the final selection applies the same rule to all stages. Section~\ref{sec:S_sim-designs} gives the rules of these designs in full, among them the package given when no package meets the rule.

\emph{Kinds of trial.} Section~\ref{sec:methods-sim} lists the kinds of trial. Every design was tuned anew in each kind of trial in which it was run. For one drug, the continual, correlated Beta and stochastic approximation designs were not run in the kinds of trial in which enrollment pauses. These three designs change the dose before each patient or cohort, so with paused enrollment a trial would last about the number of patients or cohorts times the outcome delay (Section~\ref{sec:S_sim}). Randomization among listed doses was run only with 100 and 200 patients. Randomization among listed doses cannot select dose 0.8, and in an earlier simulation its correct selection was below that of the fixed design in six of seven kinds of trial. Randomization among listed packages and the fixed package cannot select a correct package in any numbered scenario. These two designs were run only in the main center trial at intracluster correlation 0.10, for the rejection rate of its final test. Every scenario was run in each kind of trial, except three scenarios of the center trials. In the center trials, Scenarios 2 and 6 were run only at intracluster correlation 0.10, and Scenario 4 was run only in the main center trial at 0.10. We also applied tuned constants in other kinds of trial without new tuning (Section~\ref{sec:S_tuning}). The constants applied in this way were tuned for the planned trial of one drug and for two drugs at 100 patients. For centers, the constants were tuned at intracluster correlation 0.10 in the center trial of the same size.

\emph{Numbers of simulated trials.} For each design and kind of trial, we ran at most 14 settings of the constants that change the allocation, and up to 24 settings in all (Table~\ref{tab:supp_r65_settings}). Each setting was run on 1,000 simulated trials in each tuning scenario without a goal and on 1,000 random tuning curves or surfaces with a goal, for one drug, two drugs and centers alike. Section~\ref{sec:S_tuning} describes the tuning scenarios without a goal. Each scenario of Table~\ref{tab:scenarios} was simulated 2,000 times. Scenario 0 for one drug and Scenarios 0 and 7 in the center trials were instead simulated 5,000 times each, and two designs of two drugs had more trials in Scenarios 6 and 10 (Section~\ref{sec:S_further-two}). With the tuned constants, the Monte Carlo standard error of a correct or false selection is at most 0.012 for one drug and 0.012 for two drugs, over all scenarios and random curves. For centers, it is at most 0.0112 in the numbered scenarios and 0.0075 on the random center models with a goal package (Section~\ref{sec:S_further-test}). For one drug, the Monte Carlo standard error of a paired difference in correct selection from the fixed design on the random curves is at most 0.015. Table~\ref{tab:S_scenarios_full} gives the toxicity curves and how the random curves were drawn.

\emph{Checks of our implementations.} We checked our implementation of each simulated design against values printed in its paper or produced by its authors' code. We also checked the authors' code of the design of Kaplan and Murray against its paper. The design of Kaplan and Murray was not simulated, in part because this check failed (Section~\ref{sec:S_search}). Of the 26 checks in all, six did not meet the pass rule set for each check in Section~\ref{sec:S_checks}. The failed checks belong to four designs, three of which we simulated (Sections~\ref{sec:S_impl} and~\ref{sec:S_checks}).

\subsection{Note to Table~\ref{tab:v3_one}}\label{sec:S_tabnotes3}

Each row is one kind of trial, planned for the number of patients shown. Delay is the time from a patient's enrollment to the response, as a fraction of the enrollment period. Correct selection is the proportion of simulated trials that selected a correct dose, one that is safe (true toxicity probability at most 0.30) with a true response probability from 0.50 to 0.60. One trial was simulated on each of the 1,797 of 5,000 random dose-response curves on which a safe dose has a true response probability of at least 0.50. With 10 dose levels, 1,856 curves had a goal. In each row, every design was tuned anew so that its largest false selection over three tuning scenarios without a goal was at most the limit on false selection. This false selection equaled the limit or came as close below it as the steps of the cutoff allowed, for every design in every row. The limit is 0.10 unless a row heading gives another. Each column to the right of the fixed design gives the difference in correct selection between that design and the fixed design on the same simulated trials, computed before rounding. The Monte Carlo standard error of a difference in the table is at most 0.015. An entry n.e. marks a design that was not eligible by the conditions of Section~\ref{sec:methods-sim}. The fixed design has no interim analysis, and the differences between delays in its column come largely from the tuning of its cutoff, which was tuned anew in each kind of trial. Bold marks the designs that the first step of the rule of that section recommends.

A dagger, $^{\dagger}$, marks an adaptive design that is better than every fixed design. The three fixed designs are the fixed design, the fixed design with one interim analysis and the fixed design with the LAGO final rule, and all three were eligible in every row. A design is better when its simultaneous 95\% interval for the difference in correct selection lies above 0 against each of them. The interval is widened by the variance between 10 tunings of that design in that kind of trial, and its critical value is a $t$ quantile with a Bonferroni allowance for the number of designs (Sections~\ref{sec:S_further-mult} and~\ref{sec:S_further-tuning}). Table~\ref{tab:supp_v5_widened} gives these intervals. The dagger, the comparison with the second and third fixed designs and the variance between tunings were added after results had been seen. Table~\ref{tab:v3_recommend} recommends a bold adaptive design only when it is marked by $^{\dagger}$, and otherwise the fixed design (Section~\ref{sec:S_further-rec}).

An entry -- marks a design that was not run in this kind of trial. The continual, correlated Beta and stochastic approximation designs were not run when enrollment pauses, as they change the dose after each patient or cohort. Randomization among listed doses was run only with 100 and 200 patients. Full results are in Tables~\ref{tab:supp_v3_one} and~\ref{tab:supp_v3_rec}.

\subsection{Note to Table~\ref{tab:v3_two_centers}}\label{sec:S_tabnotes4}

The upper part gives trials of two drugs, with outcomes seen after a quarter of the enrollment period and continued enrollment. One trial was simulated on each of the 2,046 of 5,000 random dose-response surfaces on which a safe dose pair has a true response probability of at least 0.50. Correct selection, of a pair or a package, is defined in Section~\ref{sec:methods-sim}. Limit is the limit on false selection. With 200 patients and limit 0.20, the largest false selection of the fixed 5 by 5 factorial over the tuning scenarios without a goal could not reach the limit. At the least strict cutoff of its selection rule, it was 0.070. With 200 patients, the design of Jim\'enez and Tighiouart uses the larger final computation of Section~\ref{sec:S_further-two}, and with 100 patients it uses that of Section~\ref{sec:S_impl-two}. With 100 patients at the limit 0.05, the lower end of its interval against the fixed 5 by 5 factorial was 0.0025, so the result is narrow. In the same row, the interval of the LAGO design on stages of patients against the fixed 5 by 5 factorial included 0. With 200 patients at the limit 0.05, that of the design of Willard et al.\ did so too. The lower part gives center trials. Centers gives the numbers of intervention and control centers, and ICC is the intracluster correlation. One trial was simulated on each random center model with a goal package. Depending on the row, 4,140 to 4,526 of the 5,000 models have one. All six rows are at the limit 0.10. Shortfall is the proportion of these trials whose selected package has a true outcome probability below 0.60. Shortfall is given for the fixed factorial and for the best design, the one with the highest correct selection among the designs that the first step of the rule considers. Letter $^{a}$ marks factorial screening, then roll-out, letter $^{b}$ the fixed factorial with the LAGO final rule and letter $^{c}$ the fixed factorial itself. The first step considers the fixed factorial with the LAGO final rule only where its shortfall is at most 0.05 above that of the fixed factorial. Letter $^{s}$ marks a center design whose outcome model, as chosen by the tuning, has a term for each stage. Each difference is from the fixed design named in the heading, on the same simulated trials, computed before rounding. The Monte Carlo standard error of a difference is at most 0.014 for two drugs and 0.010 for centers. An entry n.e. marks a design that was not eligible by the rule of Section~\ref{sec:methods-sim}. Bold marks the designs that the first step of this rule recommends. Italic marks an eligible adaptive center design that the rule would recommend by its comparison with the best design, with the margin $0.03$, but whose shortfall is more than 0.05 above that of the fixed factorial. A dagger, $^{\dagger}$, marks a design whose simultaneous 95\% interval for the difference from the fixed design, computed with a critical value that allows for the number of designs and with the variance between tunings added to the variance of the difference, lies above 0 (Sections~\ref{sec:S_further-two} and~\ref{sec:S_further-ctrtuning}). Table~\ref{tab:v3_recommend} recommends a bold adaptive design only when it is marked by $^{\dagger}$, and otherwise the fixed design. For two drugs, it also requires this interval to lie above 0 against the fixed 5 by 5 factorial when that design is eligible (Section~\ref{sec:S_further-rec}). For centers, the dagger and the recommendation also require this interval to lie above 0 against the fixed factorial with the LAGO final rule where the first step considers that design (Section~\ref{sec:S_further-ctrtuning}). An entry -- marks a design that was not run. The fixed package and both lists of packages were run only in the main trial, with 32 centers and ICC 0.10. Listed packages is randomization among a list of three packages, and Second list is the same design with a second list of three packages. Full results are in Tables~\ref{tab:supp_v3_two}, \ref{tab:supp_v3_centers} and~\ref{tab:supp_v3_rec}.

\subsection{Note to Table~\ref{tab:v3_recommend}}\label{sec:S_tabnotes5}

Table~\ref{tab:supp_rec_full} is the full version of Table~\ref{tab:v3_recommend} of the main text. It adds two columns, the other eligible adaptive designs and the cautions. This note applies to both tables.

\begin{sidewaystable}
\centering
\caption{Recommended designs by the planned features of the trial, with the other designs and the cautions (full version of Table~\ref{tab:v3_recommend} of the main text), trials of one drug}
\label{tab:supp_rec_full}
\scriptsize
\setlength{\tabcolsep}{3pt}
\begin{tabular}{@{}>{\raggedright\arraybackslash}p{0.14\linewidth}>{\raggedright\arraybackslash}p{0.11\linewidth}>{\raggedright\arraybackslash}p{0.15\linewidth}>{\raggedright\arraybackslash}p{0.21\linewidth}>{\raggedright\arraybackslash}p{0.10\linewidth}>{\raggedright\arraybackslash}p{0.24\linewidth}@{}}
\toprule
Kind of trial & Recommended design & Best eligible adaptive design: difference in correct selection from the fixed design (paired Monte Carlo standard error) & Other adaptive designs, by their difference from the fixed design & Cost of the recommended design & Caution \\
\midrule
\multicolumn{6}{@{}p{0.98\linewidth}@{}}{\textit{One drug, limit on false selection 0.10 unless stated}}\\*
Enrollment continues, delay half, 300 patients
 & LAGO design on stages of patients
 & The recommended design: \ensuremath{+}0.062 (0.013)
 & Above 0: three-stage and continual. Below 0: correlated Beta \ensuremath{-}0.022, stochastic approximation \ensuremath{-}0.037 and quasi-likelihood \ensuremath{-}0.129. Listed doses not run
 & Two interim analyses, and a mean duration less than three weeks longer than that of the fixed design
 & The result holds at the planned starting dose of 0.6. With a starting dose of 0.4 or 0.8, no adaptive design was better (Table~\ref{tab:supp_onedrug_start}). The result does not hold when both designs have the same false selection on the random curves without a goal (Section~\ref{sec:S_further-tuning}) \\
Enrollment continues, all other delays and numbers of patients except the planned trial (10 kinds)
 & Fixed design
 & LAGO, stages: \ensuremath{+}0.031 to \ensuremath{+}0.067 (at most 0.014)
 & Three-stage: above 0 in nine of 10, down to \ensuremath{-}0.002. Continual: above 0 in seven of 10, down to \ensuremath{-}0.011. Correlated Beta: above 0 in eight of 10, down to \ensuremath{-}0.010. Stochastic approximation: above 0 in one of 10, down to \ensuremath{-}0.078. Below 0 wherever run: quasi-likelihood down to \ensuremath{-}0.135 and listed doses down to \ensuremath{-}0.083
 & None
 & Every widened interval of an eligible adaptive design included 0 or lay below 0 against at least one fixed design. With 300 patients and no delay, the lower end of the interval of the LAGO design against the fixed design with the LAGO final rule was \ensuremath{-}0.0003 \\
Planned trial: enrollment continues, delay a quarter, 100 patients
 & Fixed design
 & Continual: \ensuremath{+}0.047 (0.013)
 & Above 0: LAGO, stages, three-stage and correlated Beta. Below 0: stochastic approximation \ensuremath{-}0.030, quasi-likelihood \ensuremath{-}0.082 and listed doses \ensuremath{-}0.047
 & None
 & The reported tuning of the continual design gave the largest of 10 differences from the fixed design, whose mean was \ensuremath{+}0.018 \\
Enrollment paused at each interim analysis, delay a quarter, 100 and 200 patients
 & Fixed design
 & LAGO, stages: \ensuremath{+}0.048 (0.013) and \ensuremath{+}0.051 (0.013)
 & Above 0 in both: three-stage. Below 0 in both: quasi-likelihood down to \ensuremath{-}0.119. Not eligible: listed doses. Continual, correlated Beta and stochastic approximation not run
 & None
 & This kind of trial was simulated only at limit 0.10. The widened interval of the LAGO design included 0 against the fixed design with one interim analysis \\
Enrollment paused at each interim analysis, delay half, 100 and 200 patients
 & Fixed design
 & No adaptive design was eligible. Fixed design with one interim analysis: \ensuremath{-}0.063 (0.010) and \ensuremath{+}0.018 (0.012)
 & Not eligible: LAGO, stages, three-stage, quasi-likelihood and listed doses. Continual, correlated Beta and stochastic approximation not run
 & None
 & Every adaptive design had more than 1.5 times the mean duration of the fixed design \\
\bottomrule
\end{tabular}
\end{sidewaystable}

\begin{sidewaystable}
\addtocounter{table}{-1}\renewcommand{\theHtable}{S\arabic{table}.1}
\centering
\caption[]{Recommended designs by the planned features of the trial, with the other designs and the cautions (continued), trials of one drug}
\scriptsize
\setlength{\tabcolsep}{3pt}
\begin{tabular}{@{}>{\raggedright\arraybackslash}p{0.14\linewidth}>{\raggedright\arraybackslash}p{0.11\linewidth}>{\raggedright\arraybackslash}p{0.15\linewidth}>{\raggedright\arraybackslash}p{0.21\linewidth}>{\raggedright\arraybackslash}p{0.10\linewidth}>{\raggedright\arraybackslash}p{0.24\linewidth}@{}}
\toprule
Kind of trial & Recommended design & Best eligible adaptive design: difference in correct selection from the fixed design (paired Monte Carlo standard error) & Other adaptive designs, by their difference from the fixed design & Cost of the recommended design & Caution \\
\midrule
\multicolumn{6}{@{}p{0.98\linewidth}@{}}{\textit{One drug, limit on false selection 0.10 unless stated}}\\*
Limit 0.05, delay a quarter, 100 and 200 patients
 & Fixed design
 & Continual, with 100 patients: \ensuremath{+}0.021 (0.011). Three-stage, with 200: \ensuremath{+}0.023 (0.013)
 & Above 0 in both: three-stage and continual. LAGO, stages: above 0 in one of two, down to \ensuremath{-}0.005. Correlated Beta: above 0 in one of two, down to \ensuremath{-}0.007. Below 0 in both: stochastic approximation down to \ensuremath{-}0.068, quasi-likelihood down to \ensuremath{-}0.147 and listed doses down to \ensuremath{-}0.043
 & None
 & No eligible adaptive design was better \\
Limit 0.20, delay a quarter, 100 and 200 patients
 & Fixed design
 & LAGO, stages: \ensuremath{+}0.045 (0.013) and \ensuremath{+}0.058 (0.013)
 & Above 0 in both: continual and stochastic approximation. Three-stage: above 0 in one of two, down to \ensuremath{-}0.017. Below 0 in both: correlated Beta down to \ensuremath{-}0.018, quasi-likelihood down to \ensuremath{-}0.066 and listed doses down to \ensuremath{-}0.063
 & None
 & With 200 patients, the fixed design with the LAGO final rule differed from the fixed design by \ensuremath{+}0.045 (0.010), and the LAGO design exceeded it by 0.014 (0.012) \\
Toxicity seen at a quarter of the response delay, response delay half, 100 and 200 patients
 & Fixed design
 & Continual, with 100 patients: \ensuremath{+}0.014 (0.013). LAGO, stages, with 200: \ensuremath{+}0.025 (0.013)
 & Above 0 in both: LAGO, stages and continual. Correlated Beta: above 0 in one of two, down to \ensuremath{-}0.006. Below 0 in both: three-stage down to \ensuremath{-}0.030, stochastic approximation down to \ensuremath{-}0.050, quasi-likelihood down to \ensuremath{-}0.151 and listed doses down to \ensuremath{-}0.080
 & None
 & No eligible adaptive design was better \\
Delay a quarter, 10 dose levels, 100 patients
 & LAGO design on stages of patients, or the continual design
 & Continual: \ensuremath{+}0.078 (0.012). LAGO, stages: \ensuremath{+}0.074 (0.012)
 & Above 0: three-stage and correlated Beta. Below 0: stochastic approximation \ensuremath{-}0.057, quasi-likelihood \ensuremath{-}0.105 and listed doses \ensuremath{-}0.011
 & LAGO, stages: one interim analysis. Continual: a mean of 79 dose decisions
 & This kind of trial was simulated only with 100 patients and one delay. The result holds at the planned starting dose of 0.6 and not at 0.4 or 0.8. The result of the continual design is lost when its interval is centered on the mean of its 10 tunings (Section~\ref{sec:S_further-tuning}) \\
\bottomrule
\end{tabular}
\end{sidewaystable}

\begin{sidewaystable}
\addtocounter{table}{-1}\renewcommand{\theHtable}{S\arabic{table}.2}
\centering
\caption[]{Recommended designs by the planned features of the trial, with the other designs and the cautions (continued), trials of two drugs}
\scriptsize
\setlength{\tabcolsep}{3pt}
\begin{tabular}{@{}>{\raggedright\arraybackslash}p{0.14\linewidth}>{\raggedright\arraybackslash}p{0.11\linewidth}>{\raggedright\arraybackslash}p{0.15\linewidth}>{\raggedright\arraybackslash}p{0.21\linewidth}>{\raggedright\arraybackslash}p{0.10\linewidth}>{\raggedright\arraybackslash}p{0.24\linewidth}@{}}
\toprule
Kind of trial & Recommended design & Best eligible adaptive design: difference in correct selection from the fixed design (paired Monte Carlo standard error) & Other adaptive designs, by their difference from the fixed design & Cost of the recommended design & Caution \\
\midrule
\multicolumn{6}{@{}p{0.98\linewidth}@{}}{\textit{Two drugs, delay a quarter, enrollment continues}}\\*
Limit 0.10, 100 patients
 & Fixed 3 by 3 factorial
 & Willard et al.: \ensuremath{+}0.017 (0.012)
 & Above 0: Jim\'enez and Tighiouart, \ensuremath{+}0.013. Not eligible: LAGO, stages
 & None
 & No eligible design was better \\
Limit 0.05 with 100 patients, or limit 0.10 with 200 patients
 & Our version of the design of Jim\'enez and Tighiouart
 & Jim\'enez and Tighiouart: \ensuremath{+}0.066 (0.012) and \ensuremath{+}0.062 (0.013), and from the 5 by 5 \ensuremath{+}0.043 (0.012) and \ensuremath{+}0.051 (0.013)
 & With 100 patients, LAGO, stages: \ensuremath{+}0.067 (0.012), and \ensuremath{+}0.044 (0.012) from the fixed 5 by 5 factorial, not better. Willard et al.: \ensuremath{+}0.029. With 200 patients, Willard et al.: \ensuremath{-}0.003. Not eligible: LAGO, stages, and the fixed 5 by 5 factorial
 & A mean of 26.0 or 53.0 dose decisions
 & With 100 patients, the result is narrow: the lower end of the interval against the fixed 5 by 5 factorial was 0.0025. With the larger final computation of this design, this interval included 0 (Section~\ref{sec:S_further-two}). This design and the LAGO design on stages of patients both had a correct selection of 0.317. With 200 patients, the fixed 5 by 5 factorial was not eligible, and the interval against it included 0. Tuned over all seven of its allocation settings, instead of two of them, this design was not better there. Without our minimum of three observed patients at the selected pair, the design of Willard et al.\ would be recommended in both kinds. The check of our version of this design against the published results failed. It put up to 0.138 and 0.205 of patients on unsafe pairs in a numbered scenario, against 0.150 and 0.118 for the fixed 3 by 3 factorial \\
Limit 0.20, 200 patients
 & Design of Willard et al.
 & Willard et al.: \ensuremath{+}0.058 (0.013), and from the 5 by 5 \ensuremath{+}0.086 (0.013)
 & Not eligible: LAGO, stages, and Jim\'enez and Tighiouart
 & A mean of 53.0 dose decisions
 & This design put up to 0.315 of patients on unsafe pairs in a numbered scenario, against 0.118 for the fixed 3 by 3 factorial \\
Limit 0.05 with 200 patients, or limit 0.20 with 100 patients
 & Fixed 5 by 5 factorial
 & From the 5 by 5: Jim\'enez and Tighiouart \ensuremath{-}0.008 (0.013) at 0.05, Willard et al. \ensuremath{+}0.007 (0.013) at 0.20
 & From the fixed 3 by 3 factorial, at 0.05: Jim\'enez and Tighiouart \ensuremath{+}0.058, Willard et al. \ensuremath{+}0.040. At 0.20: Jim\'enez and Tighiouart \ensuremath{+}0.030, Willard et al. \ensuremath{+}0.031. Not eligible: LAGO, stages
 & None
 & No eligible design was better. With 100 patients, the fixed 5 by 5 factorial put up to 0.235 of patients on unsafe pairs in a numbered scenario, against 0.150 for the fixed 3 by 3 factorial \\
\bottomrule
\end{tabular}
\end{sidewaystable}

\begin{sidewaystable}
\addtocounter{table}{-1}\renewcommand{\theHtable}{S\arabic{table}.3}
\centering
\caption[]{Recommended designs by the planned features of the trial, with the other designs and the cautions (continued), center trials}
\scriptsize
\setlength{\tabcolsep}{3pt}
\begin{tabular}{@{}>{\raggedright\arraybackslash}p{0.14\linewidth}>{\raggedright\arraybackslash}p{0.11\linewidth}>{\raggedright\arraybackslash}p{0.15\linewidth}>{\raggedright\arraybackslash}p{0.21\linewidth}>{\raggedright\arraybackslash}p{0.10\linewidth}>{\raggedright\arraybackslash}p{0.24\linewidth}@{}}
\toprule
Kind of trial & Recommended design & Best eligible adaptive design: difference in correct selection from the fixed design (paired Monte Carlo standard error) & Other adaptive designs, by their difference from the fixed design & Cost of the recommended design & Caution \\
\midrule
\multicolumn{6}{@{}p{0.98\linewidth}@{}}{\textit{Center trials, limit 0.10: main trial with 24 intervention and eight control centers, larger trial with 48 intervention and 16 control centers}}\\*
Main trial at intracluster correlation 0.02 and larger trial at 0.10, no change of the outcome expected over the stages
 & Factorial screening, then roll-out
 & Screening, roll-out: \ensuremath{+}0.131 (0.009) in the main trial and \ensuremath{+}0.102 (0.009) in the larger trial
 & LAGO, three stages: also better in the main trial, \ensuremath{+}0.038 (0.010), and \ensuremath{+}0.017 (0.009) in the larger trial. LAGO, two stages: 0.000 (0.010) and \ensuremath{-}0.012 (0.009)
 & One interim analysis
 & This recommendation assumes that the outcome does not change over the stages. In Scenario 5, the outcome improves over the stages, and screening selected a package below the goal in 0.856 of the main trials and 0.642 of the larger trials, against 0.623 and 0.423 for the fixed factorial design \\
Main trial, intracluster correlation 0.10
 & Fixed factorial with the LAGO final rule
 & Screening, roll-out: \ensuremath{+}0.011 (0.008)
 & LAGO, two stages: \ensuremath{-}0.005 (0.008). LAGO, three stages: \ensuremath{+}0.004 (0.008). Fixed package and both lists of packages: \ensuremath{-}0.194, \ensuremath{-}0.190 and \ensuremath{-}0.191
 & None
 & The recommended design differed from the fixed factorial design by \ensuremath{+}0.027 (0.006). Its shortfall was within the allowance of 0.05 in one of 10 tunings, the reported one. Without it among the fixed designs, the fixed factorial design is recommended \\
Larger trial, intracluster correlation 0.02
 & Fixed factorial design
 & Screening, roll-out: \ensuremath{+}0.019 (0.009)
 & LAGO, two stages: \ensuremath{+}0.018 (0.009). LAGO, three stages: 0.000 (0.009)
 & None
 & No adaptive design was better. The shortfall of screening was 0.347, against 0.289 for the fixed factorial design. The first step gives the LAGO design with two stages, whose interval included 0 \\
Intracluster correlation 0.362, the value estimated from the BetterBirth data
 & Main trial: fixed factorial with the LAGO final rule. Larger trial: fixed factorial design
 & LAGO, three stages: \ensuremath{+}0.008 (0.005) in the main trial. LAGO, three stages: \ensuremath{-}0.008 (0.007) in the larger trial
 & Main trial: screening \ensuremath{-}0.013 (0.005), LAGO with two stages \ensuremath{-}0.016 (0.005). Larger trial: screening \ensuremath{-}0.017 (0.007), LAGO with two stages \ensuremath{-}0.021 (0.007)
 & None
 & No adaptive design was better. In the main trial, the recommended design differed from the fixed factorial design by \ensuremath{+}0.031 (0.005), and its tuning was not repeated \\
\bottomrule
\end{tabular}

\vspace{4pt}
\begin{minipage}{\linewidth}
\scriptsize
This table is Table~\ref{tab:v3_recommend} of the main text with two more columns, the other eligible adaptive designs and the cautions. Section~\ref{sec:S_tabnotes5} gives the note to both tables. Every number in the third and fourth columns is a cell of Tables~\ref{tab:v3_one} and~\ref{tab:v3_two_centers} of the main text or its paired Monte Carlo standard error, except the differences from the fixed 5 by 5 factorial, which come from the same simulated trials (Table~\ref{tab:supp_two_int}). Differences are computed before rounding.
\end{minipage}
\end{sidewaystable}

Every design was tuned anew in each kind of trial. The tuning used three scenarios in which no dose or package is correct for one drug and for centers, and two in which no pair is correct for two drugs. The tuning set the cutoff of each design so that its largest false selection over these scenarios equaled the limit on false selection, or came as close to it as the design allowed (Section~\ref{sec:S_tuning}). In this table, designs are recommended in two steps. The first step was fixed before the tuned designs were run on the random curves, surfaces and center models, but after trials of numbered scenarios with the same random numbers had been run (Section~\ref{sec:methods-sim}). It takes the eligible design with the highest correct selection and every eligible design whose paired 95\% interval for the difference from it lies above $-$0.03. For centers, it also requires that the shortfall, the proportion of trials whose selected package is below the goal, be at most 0.05 above that of the fixed factorial design. The second step, added after results had been seen, keeps an adaptive design of the first step only when its simultaneous 95\% interval for the difference in correct selection lies above 0 against every eligible fixed design. This interval allows for the number of designs of the kind of trial and adds the variance between tunings to the variance of the difference (Section~\ref{sec:S_further-rec}). Where no adaptive design remains, a fixed design is recommended. Section~\ref{sec:S_further-rec} and Table~\ref{tab:supp_r65_rec} give the output of both steps in every kind of trial. For one drug, the variance between tunings was measured from 10 tunings, separately for each adaptive design that could be better, in the same kind of trial and against each of the three fixed designs. For two drugs, it was measured from six tunings of every design in every kind of trial for two drugs. The value of a design against a fixed design was added to the variance of the same difference. For centers, it was measured from 10 tunings, separately for each adaptive design that could be better, in the five kinds of trial that had such a design at one of the three limits (Section~\ref{sec:S_further-ctrtuning}). Each value comes from few tunings, so it is itself uncertain (Sections~\ref{sec:S_further-tuning}, \ref{sec:S_further-ctrtuning} and~\ref{sec:S_further-two}). For one drug, the fixed designs are the fixed design, the fixed design with one interim analysis and the fixed design with the LAGO final rule, and a design is better only when its interval lies above 0 against each of them. We added the comparison with the second and the third of them after results had been seen.

The difference is the correct selection of a design, as defined in the notes to Tables~\ref{tab:v3_one} and~\ref{tab:v3_two_centers}, less that of the fixed design on the same simulated trials, computed before rounding. For two drugs, the difference is from the fixed 3 by 3 factorial unless the cell names the fixed 5 by 5 factorial. For centers, it is from the fixed factorial design. Where a row gives two differences for one design, the first is for the smaller trial and the second for the larger trial. Where a column gives a range of differences, the paired Monte Carlo standard error given is the largest of their standard errors. Where the fixed design is recommended, the third column gives the largest difference of a design that is eligible by the conditions of Section~\ref{sec:methods-sim}. The widened interval of that design includes 0 or lies below 0 against at least one eligible fixed design. For centers, the adaptive designs of the third column include factorial screening, then roll-out, which changes the package once. In the main center trial at an intracluster correlation of 0.02 and in the larger center trial at 0.10, both steps recommend factorial screening, then roll-out, and this recommendation assumes that the outcome does not drift over the stages. In the larger center trial at 0.02, this design had the highest correct selection, but its shortfall was 0.347, against 0.289 for the fixed factorial design. The first step gave the LAGO design with two stages there, whose widened interval includes 0, so the fixed factorial design is recommended. In the main center trial at 0.10 and at 0.362, the first step gave the fixed factorial with the LAGO final rule, which is a fixed design, and it is recommended. The column of the cost gives the mean number of interim analyses or dose decisions of the recommended design and, where stated, its duration compared with that of the fixed design. Table~\ref{tab:supp_v3_rec} gives every kind of trial with every design that the first step recommends at each limit.

The third column names the eligible adaptive design with the highest correct selection in the kinds of trial of the row and gives its difference from the fixed design. The exception is the trial of two drugs with 100 patients at the limit 0.05, where the third column gives the recommended design and the LAGO design on stages of patients had a slightly higher correct selection. The fourth column of Table~\ref{tab:supp_rec_full} names every other eligible adaptive design of the kinds of trial of the row, with the sign of its printed difference from the fixed design in Tables~\ref{tab:v3_one} and~\ref{tab:v3_two_centers} and its largest loss in the row, and names the designs that were not eligible or not run. A design is said to be better only when its widened interval lies above 0 against every eligible fixed design, and a difference above 0 alone does not show a gain. The column of cautions of Table~\ref{tab:supp_rec_full} gives, for the recommended design or the best adaptive design, the conditions on which its result depends, a failed check against its published results or a large share of patients on unsafe doses or pairs. The paragraphs below give, row by row, the further results that the main text and the table leave out.

\paragraph{One drug, continued enrollment.}
In the first row, the LAGO design on stages of patients was better than every fixed design with 300 patients and a delay of half the enrollment period. Its trials lasted on average less than three weeks longer than those of the fixed design. No response outcome is due at the first of its two interim analyses, so the design changes the dose in response to outcomes only once. The LAGO design with one stage, which has no interim analysis, differed from the fixed design by \ensuremath{+}0.025 (0.014) in this kind of trial (Section~\ref{sec:S_further-rule}). With the starting dose 0.4 or 0.8, no adaptive design was better (Section~\ref{sec:S_further-start}). The LAGO design was also not better when it and the fixed design had the same false selection on the random curves without a goal (Section~\ref{sec:S_further-tuning}). In the second row, the LAGO design on stages of patients had a higher correct selection than the fixed design in each kind of trial, but in none of them did its interval lie above 0 against all three fixed designs. With 200 or 300 patients and no delay, its interval lay above 0 against the fixed design and the fixed design with one interim analysis, but not against the fixed design with the LAGO final rule. With 300 patients, the lower end of this last interval was \ensuremath{-}0.0003. With 60 patients, the first step also gives the three-stage design without delay and the continual design with a delay of half the enrollment period. Over the 19 kinds of trial with continued enrollment, the stochastic approximation design selected a correct dose less often than the fixed design in 16, with a paired 95\% interval below 0 in 13. The selection threshold that we added held this design back (Section~\ref{sec:S_further-rule}). The quasi-likelihood design selected a correct dose less often than the fixed design in all 23 kinds of trial, with every paired interval below 0. With the constants tuned in the planned trial and applied without new tuning, the largest false selection on the tuning scenarios rose above 0.10 with 60 patients, up to 0.202 (Sections~\ref{sec:S_tuning} and~\ref{sec:S_results-one}).

\paragraph{One drug, the planned trial.}
In the planned trial, the first step gives the continual design, whose correct selection was 0.328, against 0.280 for the fixed design. Its widened interval against the fixed design was \ensuremath{-}0.023 to 0.118. Over 10 tunings, its mean difference from the fixed design was \ensuremath{+}0.018, and the reported tuning gave the largest difference. The LAGO design on stages of patients had a correct selection of 0.309. Its difference from the fixed design was \ensuremath{+}0.146 on the random curves whose goal was the planned starting dose and \ensuremath{-}0.096 on those whose goal was above it (Section~\ref{sec:S_further-cat}). With a lower starting dose its difference was \ensuremath{+}0.018, with a higher starting dose \ensuremath{+}0.024, and on a second distribution of random curves \ensuremath{-}0.014, each with a paired 95\% interval including 0 (Sections~\ref{sec:S_further-start} and~\ref{sec:S_further-curves}). Over six tunings of the planned trial, its difference ranged from \ensuremath{+}0.006 to \ensuremath{+}0.058. Over the same tunings, the mean difference was \ensuremath{+}0.002 for the three-stage design and \ensuremath{+}0.022 for the continual design, with standard deviations 0.013 and 0.023 (Section~\ref{sec:S_further-tuning}). On average over the numbered scenarios with a goal, the LAGO design on stages of patients exceeded the fixed design by \ensuremath{+}0.003 to \ensuremath{+}0.101 in the 12 kinds of trial with continued enrollment, five doses, the limit 0.10 and toxicity seen with the response, and it was not the best design in five of them (Section~\ref{sec:S_further-scen}).

\paragraph{One drug, paused enrollment.}
These kinds of trial were simulated at the limit 0.10 only. With a delay of a quarter, the LAGO design on stages of patients was not better than every fixed design. With 200 patients, its widened interval was above 0 against the fixed design and against the fixed design with the LAGO final rule, but it was \ensuremath{-}0.007 to 0.092 against the fixed design with one interim analysis (Section~\ref{sec:S_further-tuning}). Its trials then lasted about 1.4 times as long as those of the fixed design. With a delay of half the enrollment period, no adaptive design was eligible at its chosen setting, because each lasted too long. The LAGO design with two stages would have met the condition on duration but was not better than the fixed design (Section~\ref{sec:S_results-one}). The continual, correlated Beta and stochastic approximation designs were not run with paused enrollment, because they change the dose before each patient or cohort.

\paragraph{One drug, other limits on false selection.}
At the limit 0.05, the first step gives the LAGO design on stages of patients and the three-stage and continual designs with 100 patients and the three-stage design with 200. No eligible adaptive design was better. At the limit 0.20, no adaptive design was better either. With 200 patients at this limit, the fixed design with the LAGO final rule gained \ensuremath{+}0.045 over the fixed design, most of the gain of \ensuremath{+}0.058 of the LAGO design on stages of patients (Section~\ref{sec:S_further-rule}). Our version of the stochastic approximation design gained \ensuremath{+}0.051 over the fixed design there. Against the fixed design with the LAGO final rule, the lower ends of the Bonferroni intervals of these two adaptive designs were below 0 even without the variance between tunings.

\paragraph{One drug, toxicity seen sooner and 10 dose levels.}
With toxicity seen at a quarter of the response delay, the first step gives the continual design with 100 patients and the LAGO design on stages of patients with 200, and neither was better than the fixed design. Toxicity seen sooner also raised the correct selection of the fixed design, from 0.266 to 0.297 with 100 patients. With 10 dose levels, the fixed design gives about eight patients to each dose, and the LAGO design on stages of patients and the continual design were better than every fixed design on the 10 doses. With the starting dose 0.4 or 0.8, neither was better (Section~\ref{sec:S_further-start}). The continual design does not keep its result when its interval is centered on the mean of its 10 tunings, because its reported tuning gave the largest difference from the fixed design (Section~\ref{sec:S_further-tuning}). The LAGO design on stages of patients exceeded the LAGO design with one stage by only 0.015 (0.008), so most of its gain does not need an interim analysis (Section~\ref{sec:S_further-rule}). Against a fixed design on five of the doses, the differences of the continual design and the LAGO design on stages of patients were \ensuremath{+}0.043 and \ensuremath{+}0.039, and neither was shown to be better than that design (Section~\ref{sec:S_further-ten}).

\paragraph{Two drugs.}
An adaptive design was better than every eligible fixed design in three of the six kinds of trial. Table~\ref{tab:supp_two_int} gives every interval, and Section~\ref{sec:S_further-two} gives the repeated tunings. With 100 patients at the limit 0.10, the first step gives the design of Willard et al.\ and our version of the design of Jim\'enez and Tighiouart, and the intervals of both included 0. With 100 patients at the limit 0.05, the first step gives the LAGO design on stages of patients and the design of Jim\'enez and Tighiouart, and only the second was better than both fixed factorials. This result is narrow, because the lower end of the interval against the fixed 5 by 5 factorial was 0.0025, and it does not hold with the larger final computation of this design, with which this interval included 0 (Section~\ref{sec:S_further-two}). With 200 patients at the limit 0.10, the design of Jim\'enez and Tighiouart was better than the fixed 3 by 3 factorial, the only eligible fixed design. Its interval against the fixed 5 by 5 factorial, which was not eligible, was \ensuremath{-}0.0016 to 0.104 and included 0. With 8{,}000 trials in each of Scenarios 6 and 10, the largest false selection of the design was 0.128 (0.004), against the bound 0.13. Two independent computations of its posterior agreed on the final pair in 0.933 of 30 trials, and its check against the paper failed (Sections~\ref{sec:S_further-two} and~\ref{sec:S_checks}). The reported setting was chosen from two of its seven learning settings. When the tuning chose from all seven with 200 patients at the limit 0.10, this design was not better than the fixed 3 by 3 factorial, and the second step would recommend that fixed design. With 200 patients at the limit 0.05, the first step gives only the fixed 5 by 5 factorial. The correct selection of the design of Jim\'enez and Tighiouart differed from that of this factorial by \ensuremath{-}0.008 (0.013). Without our minimum of three observed patients at the selected pair, the design of Willard et al.\ would be recommended in three kinds of trial, in two of them instead of the design of Jim\'enez and Tighiouart (Table~\ref{tab:supp_two_nomin}). The LAGO design on stages of patients was eligible in one kind of trial, with 100 patients at the limit 0.05, and was not better there. In the other five kinds of trial, its largest false selection in Scenarios 6 and 10 was above the limit plus 0.03 (Table~\ref{tab:supp_v3_two}).

\paragraph{Center trials.}
At the limit 0.10, an adaptive design was better in two of the six kinds of center trial. Factorial screening, then roll-out, was better in both, and the LAGO design with three stages was also better in one of them, the main trial at 0.02. No LAGO design is recommended in any kind of center trial. In the main trial at 0.02, correct selection was 0.579 for factorial screening, then roll-out, 0.486 for the LAGO design with three stages and 0.448 for the fixed factorial design, and the shortfall was 0.180, 0.246 and 0.232. In the larger trial at 0.10, correct selection was 0.441, 0.356 and 0.340, and the shortfall was 0.131, 0.193 and 0.148.

These results come from trials in which the outcome does not drift over the stages, and the recommendation of factorial screening, then roll-out, assumes that it does not. In Scenario~5, which has a drift, this design selected a package below the goal in 0.856 of the main trials at 0.02 and in 0.642 of the larger trials at 0.10, against 0.623 and 0.423 for the fixed factorial design (Section~\ref{sec:S_further-ctrrule}). For the fixed factorial design, the fixed factorial with the LAGO final rule, factorial screening, then roll-out, and both LAGO designs, the tuning chose whether the outcome model has a stage term. We added this option after results had been seen, and the tuning left the stage term out in 28 of 30 combinations of a design and a kind of trial.

In the main trial at 0.10, the recommended fixed factorial with the LAGO final rule selected a correct package 0.027 (0.006) more often than the fixed factorial design, with a shortfall of 0.181 against 0.133. Its excess shortfall was within the allowance in one of 10 tunings only, the reported one, so the choice between the two fixed designs is uncertain there. In the main trial at 0.362, it selected a correct package 0.031 (0.005) more often than the fixed factorial design, with a shortfall of 0.153 against 0.120. At 0.362, the largest difference of an adaptive design from the fixed factorial design was that of the LAGO design with three stages in the main trial, \ensuremath{+}0.008 (0.005), and its interval included 0. With the effects at 0.362 rescaled to their marginal size at 0.10, correct selection rose by at most 0.030 (Section~\ref{sec:S_further-icc}).

\subsection{Notes to the figures}\label{sec:S_fignotes}

\emph{Figure~\ref{fig:v3_one}.} Trials of one drug with five dose levels, a limit of 0.10 on false selection, toxicity seen with the response and continued enrollment. Each point is the difference in correct selection of a design from the fixed design. The horizontal axis gives the number of patients, and the panels give the outcome delay as a fraction of the enrollment period. Correct selection is the proportion of simulated trials that selected a correct dose. One trial was simulated on each of the 1,797 of 5,000 random dose-response curves on which a safe dose has a true response probability of at least 0.50. Every design was tuned anew in each kind of trial so that its largest false selection over the three tuning scenarios without a goal (Section~\ref{sec:methods-sim}) was at most 0.10. The false selection equaled 0.10 where the steps of the design's cutoff allowed. A point above the dashed line at 0 means that the design selected a correct dose more often than the fixed design. Vertical bars are paired 95\% Monte Carlo intervals, the estimate $\pm$ 1.96 paired Monte Carlo standard errors, from the same simulated trials. These bars omit the variation between tunings, the adjustment for comparing several designs and the comparison with the other two fixed designs, so a bar above 0 does not show that a design is better. The verdicts of Tables~\ref{tab:v3_one} and~\ref{tab:v3_recommend} use wider intervals against all three fixed designs (Section~\ref{sec:methods-sim} and Table~\ref{tab:supp_v5_widened}). Randomization among listed doses, which can select only three of the five doses, was run only with 100 and 200 patients, and in all six of these kinds of trial it selected a correct dose less often than the fixed design. With delay 1/2 and at least 100 patients, the fixed design with one interim analysis gave the same results as the fixed design, so its points at 0 have no bar. The fixed design's correct selection is given in Table~\ref{tab:v3_one}.

\emph{Figure~\ref{fig:v3_two}.} Trials of two drugs with outcomes seen after a quarter of the enrollment period. Each point is the difference in correct selection of a design from the fixed 3 by 3 factorial, by number of patients. Correct selection is the proportion of simulated trials that selected a correct dose pair. One trial was simulated on each of the 2,046 of 5,000 random dose-response surfaces on which a safe pair has a true response probability of at least 0.50. Every design was tuned anew in each kind of trial so that its largest false selection over the tuning scenarios without a goal was within 0.001 of 0.10. A point above the dashed line at 0 means that the design selected a correct pair more often than the fixed 3 by 3 factorial. Vertical bars are paired 95\% Monte Carlo intervals, the estimate $\pm$ 1.96 paired Monte Carlo standard errors. These bars omit the variation between tunings and the adjustment for comparing all designs at once. The verdicts of Tables~\ref{tab:v3_two_centers} and~\ref{tab:v3_recommend} use wider intervals (Section~\ref{sec:methods-sim}). The LAGO design on stages of patients is drawn, but it was not eligible in either kind of trial shown. The fixed 3 by 3 factorial gives each pair of the doses 0.2, 0.6 and 1.0 of the two drugs equally often, and the fixed 5 by 5 factorial gives all pairs of its grid equally often. With 200 patients, the fixed 5 by 5 factorial was not eligible, because its largest false selection in the scenarios without a goal that were not used for tuning was 0.149, above the bound of 0.13 (Table~\ref{tab:supp_v3_two}).

\emph{Figure~\ref{fig:v3_centers}.} Center trials. Each point is the difference of a design from the fixed factorial design in correct selection (top) or in shortfall (bottom), by intracluster correlation. The main trial has 24 intervention and eight control centers, and the larger trial has 48 and 16. The axis value 0.36 stands for 0.362, the value estimated from the BetterBirth data. Correct selection is the proportion of simulated trials that selected a correct package. One trial was simulated on each random center model with a goal package. Depending on the intracluster correlation, 4,140 to 4,526 of the 5,000 models have one. Shortfall is the proportion of these trials whose selected package has a true outcome probability below 0.60. A shortfall difference below 0 means that the design selected a package below the goal less often than the fixed factorial design. Every design was tuned anew in each kind of trial so that its largest false selection over the three tuning scenarios without a goal (Section~\ref{sec:methods-sim}) was at most 0.10. Vertical bars are paired 95\% Monte Carlo intervals, the estimate $\pm$ 1.96 paired Monte Carlo standard errors. These bars omit the variation between tunings and the adjustment for comparing all designs at once. The verdicts of Tables~\ref{tab:v3_two_centers} and~\ref{tab:v3_recommend} use wider intervals (Section~\ref{sec:methods-sim}). The fixed package and randomization among either list of packages were run only in the main trial at 0.10 and are not drawn. For each design drawn, the tuning chose whether its outcome model has a term for each stage. The term was chosen only in the main trial at 0.362, for the fixed factorial design and the LAGO design with two stages.

\end{document}